\documentclass[11pt,reqno]{amsart}
\usepackage[T1]{fontenc}
\usepackage{lmodern}
\usepackage{microtype}
\usepackage[letterpaper,textwidth=6.25in,textheight=9.05in,centering]{geometry}
\usepackage{amsmath,amssymb,mathtools,bm}
\usepackage{enumitem,booktabs,array,tikz,xcolor}
\usepackage{placeins}
\usetikzlibrary{arrows.meta,positioning,calc,patterns}
\usepackage{aliascnt}
\usepackage[numbers,sort&compress]{natbib}
\makeatletter
\let\NAT@BibitemShut@orig\BibitemShut
\def\BibitemShut{\unskip\NAT@BibitemShut@orig}
\makeatother
\usepackage{url}
\usepackage[hidelinks,bookmarksnumbered]{hyperref}
\usepackage[capitalise,noabbrev]{cleveref}
\numberwithin{equation}{section}
\newtheorem{theorem}{Theorem}[section]
\newaliascnt{proposition}{theorem}
\newtheorem{proposition}[proposition]{Proposition}
\aliascntresetthe{proposition}
\newaliascnt{lemma}{theorem}
\newtheorem{lemma}[lemma]{Lemma}
\aliascntresetthe{lemma}
\newaliascnt{corollary}{theorem}
\newtheorem{corollary}[corollary]{Corollary}
\aliascntresetthe{corollary}
\newtheorem{problem}{Problem}
\theoremstyle{definition}
\newaliascnt{assumption}{theorem}

\aliascntresetthe{assumption}
\newaliascnt{condition}{theorem}

\aliascntresetthe{condition}
\newaliascnt{definition}{theorem}
\newtheorem{definition}[definition]{Definition}
\aliascntresetthe{definition}
\newaliascnt{background}{theorem}

\aliascntresetthe{background}
\theoremstyle{remark}
\newaliascnt{remark}{theorem}
\newtheorem{remark}[remark]{Remark}
\aliascntresetthe{remark}
\crefname{background}{background theorem}{background theorems}
\Crefname{background}{Background theorem}{Background theorems}
\crefname{condition}{condition}{conditions}
\Crefname{condition}{Condition}{Conditions}
\crefname{assumption}{assumption}{assumptions}
\Crefname{assumption}{Assumption}{Assumptions}
\DeclareMathOperator{\Tr}{Tr}
\DeclareMathOperator{\supp}{supp}
\DeclareMathOperator{\dist}{dist}
\DeclareMathOperator{\ad}{ad}
\DeclareMathOperator{\sgn}{sgn}
\DeclareMathOperator{\Var}{Var}
\DeclareMathOperator{\id}{id}
\DeclareMathOperator{\diam}{diam}

\newcommand{\one}{\mathbf 1}
\newcommand{\R}{\mathbb R}
\newcommand{\C}{\mathbb C}
\newcommand{\Z}{\mathbb Z}
\newcommand{\N}{\mathbb N}
\newcommand{\EE}{\mathbb E}
\newcommand{\PP}{\mathbb P}

\newcommand{\norm}[1]{\left\lVert#1\right\rVert}

\newcommand{\tmix}{t_{\mathrm{mix}}}
\makeatletter
\g@addto@macro\UrlBreaks{\do\_\do a\do b\do c\do d\do e\do f\do g\do h\do i\do j\do k\do l\do m\do n\do o\do p\do q\do r\do s\do t\do u\do v\do w\do x\do y\do z\do A\do B\do C\do D\do E\do F\do G\do H\do I\do J\do K\do L\do M\do N\do O\do P\do Q\do R\do S\do T\do U\do V\do W\do X\do Y\do Z}
\makeatother
\setlist[enumerate]{label=\textup{(\roman*)},leftmargin=2.25em,itemsep=3pt,topsep=4pt}
\makeatletter
\renewcommand\paragraph{\@startsection{paragraph}{4}{\z@}%
  {1.2ex \@plus .3ex \@minus .2ex}{-.7em}{\normalfont\bfseries}}
\newcommand\proofstep{\@startsection{paragraph}{4}{\z@}%
  {1.2ex \@plus .3ex \@minus .2ex}{-.7em}{\normalfont\itshape}*}
\makeatother
\allowdisplaybreaks[2]
\usepackage{todonotes}

\hypersetup{pdftitle={Mixing of Quantum Gibbs Samplers Across the Phase Transition of the Transverse-Field Ising Model}}
\title[Quantum Gibbs Samplers Across the TFIM Phase Transition]{Mixing of Quantum Gibbs Samplers Across the Phase Transition of the Transverse-Field Ising Model}
\newcommand{\authorwithcontact}[5]{%
  \author[#1]{#1\textsuperscript{$#2$}}%
  \thanks{\scriptsize\hangindent=\dimexpr\parindent+.75em\relax
    \rightskip=0pt plus 1fil\relax
    \makebox[.75em][l]{\textsuperscript{$#2$}}#3,
    \mbox{#4. Email: \href{mailto:#5}{\texttt{#5}}}}%
}
\authorwithcontact{Hongrui Chen}{\ast}
  {Department of Mathematics, Stanford University}
  {Stanford, CA 94305, USA}{hongrui@stanford.edu}
\authorwithcontact{Zhiyan Ding}{\dagger}
  {Department of Mathematics, University of Michigan}
  {Ann Arbor, MI 48109, USA}{zyding@umich.edu}
\authorwithcontact{Jianfeng Lu}{\ddagger}
  {Departments of Mathematics, Physics, and Chemistry, Duke University}
  {Durham, NC 27708, USA}{jianfeng@math.duke.edu}
\date{\today}

\begin{document}
\begin{abstract}
Efficiently implementable quantum Gibbs samplers based on Lindblad dynamics are available for general Hamiltonians. For noncommuting Hamiltonians in two or more dimensions, however, most known rapid-mixing results are perturbative. We determine how the mixing time of the Gaussian CKG sampler, proposed in~\cite{CKG,CKBG2025}, depends on the phase of the ferromagnetic transverse-field Ising model (TFIM) at fixed dimensionless transverse field $g>0$. With order-one update strength per site, we prove that, in every dimension $d\ge2$, the sampler satisfies a modified logarithmic Sobolev inequality (MLSI) with a size-independent rate throughout the disordered phase, implying a mixing time of $O(\log N)$ for $N$ spins at fixed accuracy. In two dimensions, we complete the mixing phase diagram by proving polynomial mixing along the critical curve and a mixing time of $e^{\Theta(\sqrt N)}$ throughout the ordered phase.
\end{abstract}
\maketitle

\begin{center}
\begin{minipage}{\dimexpr\textwidth-6pc\relax}
\small\textbf{\textit{AI usage.}} \textit{The main results of this paper were obtained with the use of AI tools. The initial version of the results was proved with the model ChatGPT Astra~6.2 in November, 2026. Since then, through further interaction with the model, we have strengthened the results, in particular on the critical curve. The full proofs remain long and technical.
As an independent check, we used Lean~4 to verify the derivations of the two-dimensional results in Theorem~\ref{thm:intro-tfim}, with explicit hypotheses drawn from the literature.
For the polynomial upper bound on the mixing time at criticality, these hypotheses are the sharpness theorem of Bj\"ornberg and Grimmett~\cite{BG2009} and the correlation inequality of Ding, Song and Sun~\cite{DSS2023}. The Lean code will be available at {\upshape\url{https://github.com/jianfenglu/tfim-phase-diagram}}. The main text, Sections~\ref{sec:introduction}--\ref{sec:general-proof}, was written by the authors. The AI tools are used for reference checking, proofreading and figures. The appendices contain the detailed proofs and were prepared with substantial AI assistance. While preparing this manuscript, we learned of the GitHub repository of Tai-Hsuan Yang~\cite{Yang2026}, which uses ChatGPT Astra~6.3 to obtain, among other results, an equivalence between the MLSI and a boundary-insensitivity property of Gibbs states closely related to strong LPPL (Definition~\ref{def:intro-slppl}), for a CKG sampler with a Metropolis-type transition weight.}
\end{minipage}
\end{center}

\bigskip

\section{Introduction}\label{sec:introduction}

Quantum Gibbs sampling, the task of preparing the thermal state of a quantum many-body system at a prescribed temperature, is a central problem in quantum algorithms. It serves as a starting point for quantum simulations in condensed-matter physics and quantum chemistry~\cite{PW2009,TOV2011,MST2020,CKBG2025}, and as a subroutine in optimization and machine learning tasks such as solving semidefinite programs and training quantum Boltzmann machines~\cite{BS2017,KW2017,AAR2018,vAGGdW2020}.

Given a Hamiltonian $H$ on a finite lattice $\Lambda\subset\mathbb{Z}^d$, the Gibbs state at inverse temperature $\beta>0$ is
\[
  \sigma_\beta=\frac{e^{-\beta H}}{\Tr\bigl(e^{-\beta H}\bigr)}.
\]
When $H$ is classical, i.e., diagonal in a product basis, preparing $\sigma_\beta$ reduces to sampling a spin configuration from the classical Gibbs distribution and preparing the corresponding product state. Classical Gibbs sampling via Markov chain Monte Carlo is well understood~\cite{Metropolis1953,Glauber1963,SW1987,Martinelli1999}, but the quantum analogue is considerably more challenging because the terms of the Hamiltonian need not commute. Early proposals for quantum Gibbs samplers include Davies generators~\cite{Davies1974,Davies1976} and the quantum Metropolis algorithm~\cite{TOV2011}. Davies generators, a quantum generalization of continuous-time Glauber dynamics, have a simple Lindbladian structure but are not known to admit an efficient implementation, while the mixing time of the quantum Metropolis algorithm is difficult to analyze. Chen, Kastoryano and Gily\'en (CKG)~\cite{CKG} introduced a Gaussian Gibbs sampler generated by Lindblad dynamics~\cite{Lindblad1976} that can be implemented efficiently for general Hamiltonians, with mixing-time bounds already known for several model classes~\cite{RFAThermalization,TZ,BC2025,CD2026,CDL2026}. Since the construction and simulation of such Lindbladian samplers are now well understood~\cite{CKG,DLL,GCDK2024,CKBG2025,CW2017,LW2023,DLLSimulation2024,CGWZ2026,LJL}, the main bottleneck for efficient Gibbs-state preparation is their mixing time. We focus on the Gaussian CKG sampler in the lattice normalization with order-one update strength per site, where rapid mixing means reaching fixed trace-distance accuracy from any initial state in time $O(\log|\Lambda|)$.

For classical spin systems, the efficiency of local Markov chains is closely tied to the equilibrium phase. The best-understood example is single-site Glauber dynamics for the ferromagnetic Ising model on an $L\times L$ lattice~\cite{MO1994a,MOS1994,Martinelli1999,CGMS1996,LS2012,BD2024}, summarized in Table~\ref{fig:intro-classical-ising}. Above the critical temperature $T_c$, the influence of boundary conditions decays exponentially and the dynamics mixes in time $O(\log L)$. At $T_c$, spin correlations decay only as a power of the distance and the mixing time is polynomial in $L$. Below $T_c$, the coexistence of two phases creates a bottleneck and the mixing time is $e^{\Theta(L)}$. The dynamics therefore changes from rapid to slow mixing exactly at the thermal phase transition. More generally, rapid mixing of Glauber dynamics follows from spatial-mixing properties of the Gibbs measure~\cite{AH1987,MO1994a}, such as Dobrushin's uniqueness condition~\cite{Dobrushin1970} and its spectral refinement~\cite{Hayes2006}, spectral independence~\cite{ALO2020,CLV} and \emph{strong spatial mixing} (SSM)~\cite{DS1987,MO1994b,MOS1994,Martinelli1999}. SSM requires the influence of a single boundary spin on a local marginal to decay exponentially with its distance from the region, uniformly over the values of all other boundary spins. For finite-range lattice spin systems with bounded interactions, it yields an $O(\log|\Lambda|)$ mixing time at fixed accuracy when each site updates at rate one~\cite{SZ1992,MO1994b,DSVW2004,CP2021}.

\begin{table}[!t]
\centering
\small
\renewcommand{\arraystretch}{1.2}
\begin{tabular*}{\linewidth}{@{\extracolsep{\fill}}lcccc@{}}
\toprule
& \multicolumn{2}{c}{\textbf{Classical Ising model}}
& \multicolumn{2}{c}{\textbf{Quantum TFIM (this work)}} \\
\cmidrule(lr){2-3}\cmidrule(l){4-5}
Phase & Temperature & Glauber mixing time & Coupling & CKG mixing time \\
\midrule
Disordered & $T>T_c$ & $O(\log L)$ & $K<K_*$ & $O(\log L)$ \\
Critical   & $T=T_c$ & Polynomial in $L$ & $K=K_*$ & Polynomial in $L$ \\
Ordered    & $T<T_c$ & $e^{\Theta(L)}$ & $K>K_*$ & $e^{\Theta(L)}$ \\
\bottomrule
\smallskip
\end{tabular*}
\caption{Worst-case mixing times on an $L\times L$ lattice at error $1/4$ in total variation (classical) or trace distance (quantum). The classical column is for rate-one single-site Glauber dynamics on the zero-field Ising torus~\cite{Thomas1989,MO1994a,Martinelli1999,LS2012,BD2024}, parameterized by $K=\beta J$ with critical coupling $K_c=\frac12\log(1+\sqrt2)$. The TFIM, parameterized by $K=\beta J$ and $g=\beta|h|$, reduces to this model at $g=0$, where $K_*(0,2)=K_c$. At fixed $g>0$ (along a vertical line in Figure~\ref{fig:phase}, which depicts the critical curve $K_*=K_*(g,2)$), Theorem~\ref{thm:intro-tfim} gives the quantum bounds for free or periodic boundaries with order-one CKG update strength per site, via strong LPPL below $K_*$ (Theorem~\ref{thm:tfim-disordered-slppl}) and spectral-gap bounds at and above $K_*$ (Theorems~\ref{thm:tfim-slow-gap} and~\ref{thm:tfim-critical-gap}, and Corollary~\ref{cor:tfim-gap-exp}).}
\label{fig:intro-classical-ising}
\end{table}

In the quantum setting, much less is known about how equilibrium phases govern the mixing time of Gibbs samplers. For commuting Hamiltonians, substantial progress has been made using Davies and heat-bath generators~\cite{KB2016,RFDS2026,YK2026,BCGLPR2024,KCAR,CGKR}, including quantum error-correcting codes at every fixed positive temperature: Davies dynamics for the 2D toric code mixes rapidly~\cite{StengeleCSS}, and local heat-bath dynamics for stabilizer Hamiltonians without local redundancies (such as Haah's cubic code, which has no bulk thermodynamic phase transition) mixes in time $O(N)$ for $N$ qubits~\cite{YLPK2026}. For noncommuting Hamiltonians, CKG samplers mix rapidly at every fixed positive temperature for translation-invariant, finite-range spin chains in one dimension~\cite{CD2026,CDL2026}, reflecting the absence of thermal phase transitions due to the analyticity of their free energy~\cite{Araki1969}. In two or more dimensions, however, earlier rapid-mixing results for noncommuting Hamiltonians are perturbative: they require high temperature, weak interactions between sites or, for the 2D TFIM, a weak transverse field (see Section~\ref{sec:related}).

In particular, no prior work establishes a transition from rapid to slow mixing for a quantum Gibbs sampler at a finite-dimensional thermal phase transition. A natural testbed is the transverse-field Ising model (TFIM), which reduces to the classical Ising model at zero transverse field.
\begin{problem}\label{prob:main}
Does the mixing time of the CKG sampler for the 2D TFIM undergo a phase transition analogous to that of Glauber dynamics for the classical 2D Ising model?
\end{problem}

\begin{figure}[!ht]
\centering
\begin{tikzpicture}[font=\footnotesize,scale=1.05]
\fill[blue!7] (0,0) -- (0,1.6) .. controls (1.5,1.75) and (3,2.6) .. (5.6,4.1) -- (6.4,4.1) -- (6.4,0) -- cycle;
\fill[orange!10] (0,1.6) .. controls (1.5,1.75) and (3,2.6) .. (5.6,4.1) -- (0,4.1) -- cycle;
\fill[pattern=north east lines,pattern color=blue!55!black] (0,0) -- (0.6,0) .. controls (0.6,0.8) and (0.3,1.4) .. (0,1.6) -- cycle;
\draw[blue!55!black] (0.6,0) .. controls (0.6,0.8) and (0.3,1.4) .. (0,1.6);
\fill[pattern=north west lines,pattern color=orange!75!black] (0,2.9) -- (0.45,2.9) .. controls (0.55,3.4) and (0.62,3.8) .. (0.68,4.1) -- (0,4.1) -- cycle;
\draw[orange!75!black] (0,2.9) -- (0.45,2.9) .. controls (0.55,3.4) and (0.62,3.8) .. (0.68,4.1);
\node[anchor=west,blue!55!black] at (0.62,0.35) {\cite{RFDS2026}};
\node[anchor=west,orange!75!black] at (0.68,3.9) {\cite{GKZ2024}};
\draw[very thick,red!70!black] (0,1.6) .. controls (1.5,1.75) and (3,2.6) .. (5.6,4.1);
\draw[-{Latex[length=2mm]}] (0,0) -- (6.6,0) node[below] {$g=\beta|h|$};
\draw[-{Latex[length=2mm]}] (0,0) -- (0,4.4) node[left] {$K=\beta J$};
\node[left] at (0,1.6) {$K_c$};
\node[align=center] at (4.65,0.95) {Disordered phase\\Theorem~\ref{thm:intro-tfim}~\ref{it:intro-tfim-disordered}};
\node[align=center] at (2.15,3.3) {Ordered phase\\Theorem~\ref{thm:intro-tfim}~\ref{it:intro-tfim-ordered}};
\node[align=center,red!70!black] (critical) at (4.85,2.25) {$K=K_*(g,2)$\\Theorem~\ref{thm:intro-tfim}~\ref{it:intro-tfim-critical}};
\draw[->,red!70!black] (critical.north west) -- (3.23,2.72);
\end{tikzpicture}
\caption{Schematic phase diagram for the Gaussian CKG sampler of the 2D TFIM. The phase bounds apply for $g>0$, and the critical lower bound also holds at $g=0$, where $K_*(0,2)=K_c=\frac12\log(1+\sqrt2)$~\cite{Onsager1944,Yang1952,LML1972,FV2017}. The hatched regions show earlier results. Lower left: for $K<K_c$ and $g$ below a threshold that depends on $K$, a block sampler different from the CKG sampler mixes in time $O(\log L+\log(1/\varepsilon))$~\cite[Section~6.2]{RFDS2026}. Upper left: for sufficiently large $K$ and sufficiently small $g/K$, the CKG sampler needs time $\exp(L^{1-o(1)})$~\cite[v3, Corollary~1.6]{GKZ2024}.}
\label{fig:phase}
\end{figure}
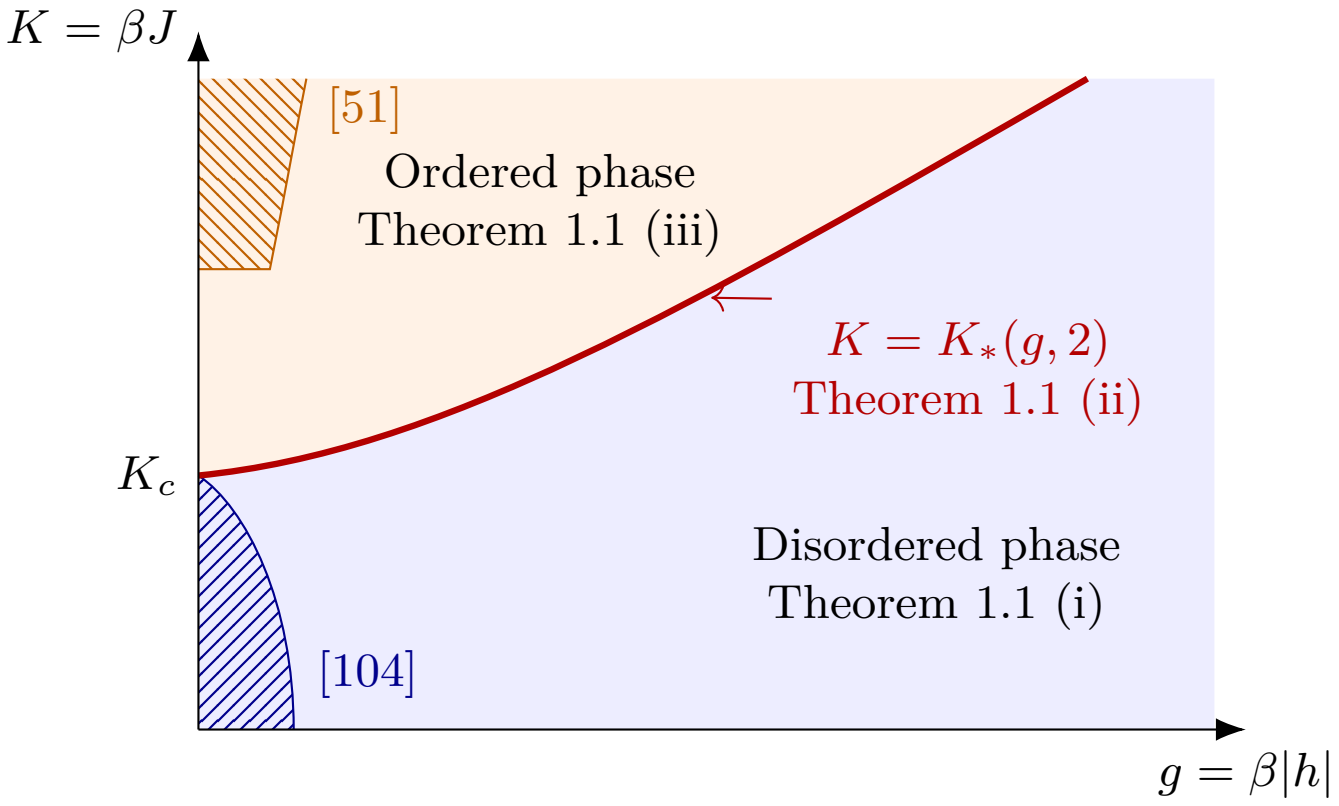

We answer Problem~\ref{prob:main} affirmatively in two dimensions (up to the exact critical exponent) and prove rapid mixing throughout the disordered phase in every dimension $d\ge2$. On the $d$-dimensional cubic lattice $\Lambda$, the nearest-neighbor ferromagnetic transverse-field Ising model (TFIM) has the Hamiltonian
\[
 Q = -K\sum_{\langle x,y\rangle} Z_x Z_y \;-\; g\sum_{x\in\Lambda} X_x ,
\]
where the first sum runs over nearest-neighbor bonds and $K\ge0$ and $g\ge0$ are the ferromagnetic coupling and transverse field in units of temperature. The ferromagnetic interaction favors alignment of neighboring spins along $Z$, while the transverse field favors alignment along $X$, and the two terms do not commute when $K,g>0$. At $g=0$ the TFIM is the classical Ising model. At fixed dimensionless transverse field $g$ and dimension $d\ge2$, the thermal critical coupling $K_*(g,d)$ (Definition~\ref{def:Kstar}) marks the onset of spontaneous $Z$-magnetization on $\mathbb Z^d$~\cite{BG2009}. This gives a natural notion of a disordered phase ($K<K_*$) and an ordered phase ($K>K_*$) for the TFIM, separated by the critical curve $K=K_*(g,d)$. We prove that in two dimensions, $K_*(g,2)$ is exactly the threshold at which the CKG Gibbs sampler switches from rapid to slow mixing. (See Figure~\ref{fig:phase}.) Specifically, for every $g>0$ we show:
\begin{itemize}
\item \emph{Disordered phase.} For $d\ge2$ and $K<K_*(g,d)$, the CKG sampler mixes rapidly: $t_{\mathrm{mix}}=O(\log L)$.
\item \emph{Ordered phase.} For $d=2$ and $K>K_*(g,2)$, the CKG sampler mixes exponentially slowly: $t_{\mathrm{mix}}=e^{\Theta(L)}$.
\item \emph{Critical point.} For $d=2$ and $K=K_*(g,2)$, the CKG sampler mixes in polynomial time: $t_{\mathrm{mix}}=L^{\Theta(1)}$.
\end{itemize}

Among quantum lattice models, the TFIM stands out for having an equilibrium theory that is more amenable to rigorous analysis: its path-integral and random-cluster representations describe the Gibbs state by a classical Ising model in one more dimension~\cite{Bjornberg2009}, and Bj\"ornberg and Grimmett used them to prove that the phase transition is sharp~\cite{BG2009}. Although the equilibrium phase diagram of the TFIM is well understood, prior mixing-time results in two dimensions cover only the two hatched corners of Figure~\ref{fig:phase}, leaving most of the phase diagram and the entire critical curve open.

Our proof of rapid mixing in the disordered phase relies on a strong form of the principle that \emph{local perturbations perturb locally} (LPPL) for Gibbs states (Definition~\ref{def:intro-slppl}), a quantum analogue of classical strong spatial mixing. We show that strong LPPL along a path from a product state implies a modified logarithmic Sobolev inequality (MLSI) with a system-size-independent rate, and hence rapid mixing of the Gaussian CKG sampler (Theorem~\ref{thm:informal}). We then verify strong LPPL throughout the disordered phase of the TFIM (Theorem~\ref{thm:tfim-disordered-slppl}). More generally, this argument gives a direct way to deduce rapid mixing of the CKG sampler from equilibrium spatial mixing of noncommuting Gibbs states.


\subsection{Main results}\label{sec:intro-results}
We now state our main result for the TFIM informally; precise statements appear in Section~\ref{sec:setup-model}.

\begin{theorem}[Mixing of the TFIM sampler, informal]\label{thm:intro-tfim}
Consider the Gaussian CKG sampler on a cube of side $L$ with free or periodic boundary conditions. At fixed couplings, its worst-case mixing time satisfies the following bounds.
\begin{enumerate}
\item\label{it:intro-tfim-disordered} \emph{Disordered phase.} For $d\ge2$, $g>0$ and $K<K_*(g,d)$, $\tmix(\varepsilon)=O(\log L+\log(1/\varepsilon))$ for $0<\varepsilon<1$.
\item\label{it:intro-tfim-critical} \emph{Critical point in 2D.} For $g\ge0$ and $K=K_*(g,2)$, $\tmix(1/4)\ge cL^2/(\log L)^2$ for $L\ge8$. If $g>0$, then moreover $\tmix(\varepsilon)\le C(L+2)^{C}\bigl(1+\log(1/\varepsilon)\bigr)$ for $0<\varepsilon<1$.
\item\label{it:intro-tfim-ordered} \emph{Ordered phase in 2D.} For $g>0$ and $K>K_*(g,2)$, $\tmix(1/4)\ge e^{cL}$ for all sufficiently large $L$. Moreover $\tmix(1/4)\le e^{CL}$ for all $L\ge3$.
\end{enumerate}
The constants $c,C>0$ depend only on $K$ and $g$, and are uniform in the system size.
\end{theorem}

Theorem~\ref{thm:intro-tfim} establishes the quantum counterpart of Table~\ref{fig:intro-classical-ising}, with the thermal critical coupling $K_*(g,2)$~\cite{BG2009,HW2016} replacing $T_c$ as the exact threshold between rapid and slow mixing. The rapid mixing in part~\ref{it:intro-tfim-disordered} is non-perturbative. It holds throughout the disordered phase for every fixed $g>0$ and every dimension $d\ge2$. We prove it by establishing an MLSI that guarantees exponential decay of relative entropy from every initial state at a rate independent of the system size (Section~\ref{sec:setup-model}). The lower bounds in~\ref{it:intro-tfim-critical} and~\ref{it:intro-tfim-ordered} follow from upper bounds on the spectral gap of the sampler and extend beyond the low-temperature, weak-field regime of~\cite{GKZ2024}. Together with the upper bounds, they show that the mixing time grows polynomially in $L$ along the critical curve and as $e^{\Theta(L)}$ throughout the ordered phase. As in the classical Ising model, the slow mixing at and above $K_*(g,2)$ concerns worst-case initial states and reflects the dynamics of the sampler rather than computational hardness of the model (Section~\ref{sec:related}).

\subsection{Strategy of the proofs}\label{sec:intro-strategy}

\paragraph*{Rapid mixing from strong LPPL}
Earlier rapid-mixing proofs for noncommuting Hamiltonians in two or more dimensions perturb around infinite temperature, around weak interactions between sites, or around a classical model. At a fixed $g>0$, none of these perturbative arguments reaches the critical coupling of the TFIM. We instead derive rapid mixing from an equilibrium property of the Gibbs states, which we can verify throughout the disordered phase. For classical spin systems, such a property is \emph{strong decay of correlations} (SDOC)~\cite{Alexander1998,BCP2025,YK2026}: fixing the configuration of all spins at distance at least $r$ from a bounded region changes the marginal on that region by at most $f(r)$ in $\ell^1$ distance (Definition~\ref{def:classical-sdoc}). When the terms do not commute, there is no configuration of distant spins to condition on; instead, we perturb the Hamiltonian far away, leading to a strong form of the LPPL principle.

Let $K$ be a finite-range spin Hamiltonian on $\Lambda$, with the inverse temperature absorbed into its coefficients, and write $\sigma_K=e^{-K}/\Tr e^{-K}$. (In the general results, $K$ denotes a Hamiltonian; for the TFIM, $K$ is the coupling and $Q$ the Hamiltonian.) To test how much the spins in a small region $A$ depend on their surroundings, we perturb the Hamiltonian outside a buffer around $A$. We write $(\sigma_K)_A=\Tr_{A^c}\sigma_K$ for the marginal on $A$. Distances and diameters in the definition below use the maximum coordinate distance, with periodic distance on a torus.

\begin{figure}[!h]
\centering
\begin{tikzpicture}[x=.61cm,y=.54cm,font=\small]
  \fill[orange!22] (0,0) rectangle (7,4);
  \fill[white] (1,0.65) rectangle (6,3.35);
  \draw[gray!65,dashed] (1,0.65) rectangle (6,3.35);
  \filldraw[fill=blue!23,draw=blue!65!black] (3,1.55) rectangle (4,2.45);
  \node at (3.5,2) {$A$};
  \draw[<->,>=Stealth] (3.5,2.46) -- node[right] {$r$} (3.5,3.34);
  \draw[gray!75] (0,0) rectangle (7,4);
  \node[anchor=west] at (8.2,3.1) {Distant perturbation $F$};
  \draw[thin,gray!80] (8.1,3.1) -- (6.55,3.1);
  \node[anchor=west] at (8.2,1.0) {Unperturbed buffer};
  \draw[thin,gray!80] (8.1,1.0) -- (5.35,1.0);
\end{tikzpicture}
\caption{The perturbation $F$ may act jointly on the shaded exterior. Strong LPPL bounds the change measured in $A$ as the width $r$ of the unperturbed buffer increases.}
\label{fig:intro-slppl}
\end{figure}
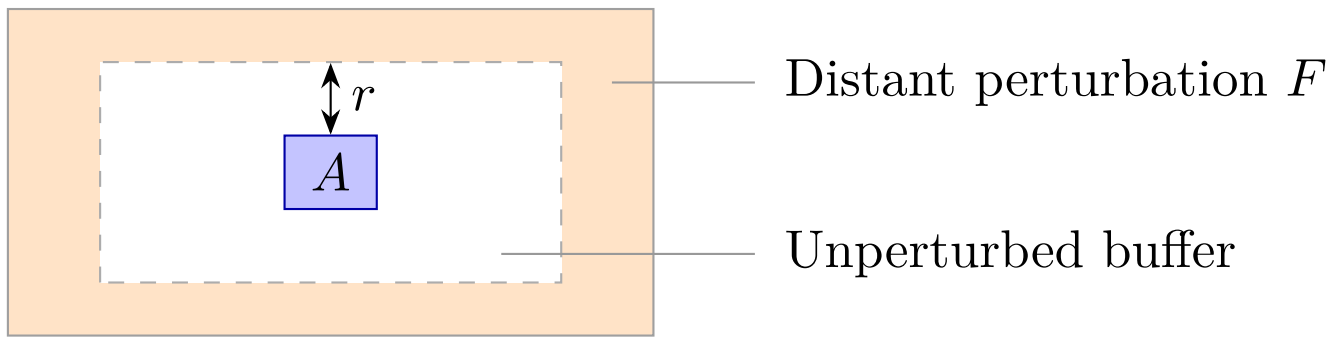

\begin{definition}[Strong LPPL for Gibbs states]\label{def:intro-slppl}
Fix $a>0$. A family of Gibbs states satisfies \emph{strong LPPL} at observation diameter $a$ if there are constants $M,\xi>0$ such that
\[
 \big\|(\sigma_{K+F})_A-(\sigma_K)_A\big\|_1 \le M e^{-r/\xi}
\]
in every volume $\Lambda$, for every $A\subset\Lambda$ with $\diam(A)\le a$, every $r\ge1$, and every Hermitian $F$ with $\dist(A,\operatorname{supp}F)\ge r$ (see Figure~\ref{fig:intro-slppl}).
\end{definition}

\FloatBarrier

By trace-norm duality, the left-hand side in Definition~\ref{def:intro-slppl} is the largest change in expectation of an observable on $A$ of operator norm at most one. For finite-range classical spin systems, strong LPPL is equivalent to exponential SDOC in the sense of Yin and Khemani~\cite[Definition~3]{YK2026} (Lemma~\ref{lem:classical-sdoc-slppl}). The uniformity in the norm and support of $F$ is essential: in the proof, $F$ is determined by the state of the sampler far from $A$, so we have no control over its norm or support size (see Section~\ref{sec:related} for a comparison with earlier LPPL estimates).

Our general theorem assumes that strong LPPL holds uniformly along a path, with the same $M,\xi$ for all $s$ and all volumes. Theorem~\ref{thm:general-slppl} gives the formal statement.

\begin{theorem}[Informal]\label{thm:informal}
Let $(K_s)_{s\in[0,1]}$ be a $C^1$ path of finite-range spin Hamiltonians on $\Lambda\subset\mathbb Z^d$, with $d\ge2$ fixed, whose interaction terms are supported on sets of diameter at most $a$, such that the local strengths of the interaction terms and of their derivatives in $s$ are bounded uniformly in $s$ and in the volume. Assume $K_0$ is a sum of single-site terms. Suppose strong LPPL for diameter $a$, defined in Definition~\ref{def:intro-slppl}, holds uniformly along the path. Then for each $s\in[0,1]$, the Gaussian CKG sampler for $K_s$ satisfies the MLSI with a rate independent of the system size.
\end{theorem}

By the trace-norm bound of Kastoryano and Temme~\cite[Theorem~22(2)]{KT}, a size-independent MLSI rate implies that on $N$ spins the Gaussian CKG sampler reaches trace distance $\varepsilon$ from equilibrium in time $O(\log N+\log(1/\varepsilon))$ from any initial state (Proposition~\ref{prop:conversions}\ref{it:mlsi-mix}).

The proof transports the product structure of the Gibbs state at $s=0$ along the path, following Chen, Ding and Lu~\cite{CDL2026} and Yin and Khemani~\cite{YK2026}. First, we construct a quasi-local unitary evolution $(\mathsf U_s)$ on the doubled space with $\mathsf U_s\Omega_0=\Omega_s$, where $\Omega_s$ purifies the Gibbs state of $K_s$ (Section~\ref{sec:general-unitary}). Its generator runs the CKG dynamics in a ball around each interaction term, fixing $\Omega_s$ and driving the state near the term close to a Gibbs state perturbed only outside the ball; strong LPPL makes the resulting error exponentially small in the radius. Second, we transport the excitation number operator of the purified product state using $\mathsf U_s$ (Section~\ref{sec:ckg-gap}). Since this operator has spectral gap one, it suffices to bound it by a size-independent multiple of the negative CKG generator, which we prove at each fixed $s$ by the same regional equilibration mechanism. (By contrast, in dimensions $d\ge 2$ the perturbative argument of~\cite{CDL2026} transports the generator itself and requires sufficiently weak interactions.) Third, we bound the relative entropy by a size-independent multiple of the expectation of the transported excitation number operator (Section~\ref{sec:comparison-mlsi}), verifying the bound at $s=0$ from a product-state entropy inequality and propagating it along the path via the entropy derivative formula of~\cite{CDL2026}. Combining this with the second step bounds the relative entropy by a constant multiple of the CKG Dirichlet form, and hence by the entropy production, yielding the MLSI.


\paragraph*{Strong LPPL in the disordered TFIM}
Fix $g>0$ and increase $K$ from zero, where the spins are independent, to any $K_1<K_*(g,d)$. For any observable $O$ of norm at most one on a region $A$ of bounded diameter, our goal is to show that
\[
 \big|\Tr(O\sigma_{Q+F})-\Tr(O\sigma_Q)\big|\le Ce^{-cr}
 \qquad\text{whenever }\dist(A,\supp F)\ge r,
\]
uniformly along the path, no matter how strong the perturbation $F$ may be.

Before turning to the quantum case, we first consider the classical setting. When $g=0$, the unperturbed Gibbs state $\sigma_Q$ is diagonal in the $Z$ basis, and its diagonal entries give the classical Ising measure on spin configurations $\omega\in\{\pm1\}^{\Lambda}$, $\mu(\omega)=\langle\omega|\sigma_Q|\omega\rangle$. If both $O$ and $F$ are diagonal in the $Z$ basis, we can rewrite
\begin{equation}\label{eqn:intro-classical-perturbation}
 \Tr(O\sigma_{Q+F})
 =\frac{\sum_{\omega}\mu(\omega)\,O(\omega)e^{-F(\omega)}}
       {\sum_{\omega}\mu(\omega)\,e^{-F(\omega)}}
 =\frac{\EE_\mu[O\,e^{-F}]}{\EE_\mu[e^{-F}]},
\end{equation}
where $O(\omega)=\langle\omega|O|\omega\rangle$ and $F(\omega)=\langle\omega|F|\omega\rangle$. The perturbation $F$ enters only through the reweighting factor $e^{-F}/\EE_\mu[e^{-F}]$, which depends solely on the spins in $\supp F$ and therefore leaves the conditional law of the remaining spins unchanged. Strong LPPL for diagonal observables and perturbations thus reduces to exponential SDOC: conditioning on any configuration of distant spins changes the local marginal by an amount exponentially small in the distance~\cite{YK2026,DSS2023} (Lemma~\ref{lem:classical-sdoc-slppl}).

For $g>0$, the transverse field couples spin configurations that differ by a single spin flip in the $Z$ basis. To keep track of these transitions, we introduce a spin trajectory in imaginary time at each site. With $\delta=1/T$, the Lie--Trotter product formula gives
\[
 \Tr e^{-Q}=\lim_{T\to\infty}\Tr M_\delta^T,\qquad
 M_\delta=e^{\delta K\sum_{\langle x,y\rangle}Z_xZ_y}
           e^{\delta g\sum_{x\in\Lambda}X_x}.
\]
Inserting a resolution of the identity in the $Z$ basis between consecutive copies of $M_\delta$ expresses $\Tr M_\delta^T$ as a sum of positive weights over periodic spin trajectories $\omega\in\{\pm1\}^{\Lambda\times\Z_T}$
\[
\begin{aligned}
 \Tr M_\delta^T
 &=\sum_{\omega}\prod_{t=0}^{T-1}
 \langle\omega_t|M_\delta|\omega_{t+1}\rangle\\
 &=\sum_{\omega}\prod_{t=0}^{T-1}\left[
 e^{\delta K\sum_{\langle x,y\rangle}\omega_{x,t}\omega_{y,t}}
 \prod_{x\in\Lambda}\langle\omega_{x,t}|e^{\delta gX}|\omega_{x,t+1}\rangle
 \right],\qquad \omega_T=\omega_0.
\end{aligned}
\]
Normalizing these weights gives the space--time Ising measure $\mu_{\Lambda,T}$. See~\eqref{eqn:space-time-Ising} in Appendix~\ref{sec:tfim-framework} for details. An analogue of~\eqref{eqn:intro-classical-perturbation} expresses $\Tr(O\sigma_{Q+F})$ in terms of this unperturbed measure, with the perturbation $F$ entering only as a weight supported on the exterior rather than modifying $\mu_{\Lambda,T}$ itself. This lets us resample spin trajectories inside the unperturbed buffer and control the effect of $F$ via exponential decay of correlations (Appendix~\ref{sec:disordered}).

\paragraph*{Critical and ordered slowing down in two dimensions}
When $K\geq K_*(g,2)$, we obtain lower bounds on the mixing time by upper-bounding the spectral gap $\lambda_L$ of the CKG sampler.

On the critical curve $K=K_*(g,2)$, we follow Masaoka, Soejima and Watanabe~\cite[Section~3.2]{MSW2025Ising} and use an upper bound on the correlation length in terms of the CKG spectral gap $\lambda_L$. Specifically, there are constants $C,a>0$, independent of $L$, such that for all $x,y\in\Lambda_L$,
\[
  |\Tr(\sigma Z_xZ_y)|\le C\exp\!\big[-a\,d(x,y)\min\{\sqrt{\lambda_L},1\}\big],
\]
where $d(x,y)$ denotes the graph distance between $x$ and $y$. This bound is the quantum analogue of the classical estimate in~\cite{MSW2025Ising}. On the other hand, there exist $x,y\in\Lambda_L$ with $d(x,y)=\Theta(L)$ and $|\Tr(\sigma Z_xZ_y)|=\Omega(1/L)$. Together, these bounds force $L\sqrt{\lambda_L}=O(\log L)$, i.e., $\lambda_L=O((\log L)^2/L^2)$, which yields the mixing-time lower bound (Appendix~\ref{sec:tfim-critical-outline}).

In the ordered phase $K>K_*(g,2)$, the same correlation-length argument yields only a polynomial lower bound, even when $\Tr(\sigma Z_xZ_y)\ge c>0$ at distance $d(x,y)=\Theta(L)$. To prove exponentially slow mixing, we adapt the classical bottleneck argument to the quasi-local CKG dynamics, following the quantum extensions developed in~\cite{GKZ2024,RPBK2026}. We construct a macroscopic diagonal observable $F$ taking values in $\{-1,0,1\}$ that distinguishes the two ordered phases and satisfies $\Var_\sigma(F)=\Omega(1)$, yet is unchanged by flipping the spins inside any ball of radius $r=\Theta(L)$ except on an event of probability at most $Ce^{-cL}$. By quasi-locality of the CKG generator, the Dirichlet form of $F$ is exponentially small in $L$, so the variational characterization of the spectral gap yields $\lambda_L=O(e^{-cL})$ and hence the mixing-time lower bound (Appendix~\ref{sec:tfim-ordered-outline}).

\paragraph*{Polynomial mixing on the critical curve}
For the upper bound at $K=K_*(g,2)$ with $g>0$, we compare the CKG sampler with a classical Glauber dynamics, the \emph{trajectory heat bath}, on the spin trajectories of the space--time Ising model. This classical chain is strictly local in space: it resamples the entire spin trajectory at one site conditioned only on its nearest neighbors. Following Lubetzky and Sly~\cite{LS2012}, we recursively split the lattice into overlapping blocks to obtain an inverse-polynomial lower bound on its spectral gap, and then transfer this bound to the CKG sampler (Appendix~\ref{sec:tfim-critical-upper}). One estimate in the comparison erases the inside of a square at a cost exponential in its perimeter; applied to the full lattice, it yields $\lambda_L\ge e^{-C(L+1)}$ at every coupling (Corollary~\ref{cor:tfim-gap-exp}) and thus the mixing-time upper bound in the ordered phase.

\subsection{Related work}\label{sec:related}
\paragraph*{Gibbs samplers for the TFIM and dynamical phase diagrams}
The closest rapid-mixing result for the TFIM is due to Rouz\'e and Stilck Fran\c{c}a~\cite[Section~6.2]{RFDS2026}. Starting from the classical Ising model on the $L\times L$ torus at a fixed coupling below $K_c$ (where strong spatial mixing holds), they introduce a block sampler combining local Gibbs resets with quantum belief propagation~\cite{Hastings2007}, and show that it mixes in trace distance in time $O(\log(N/\varepsilon))$ once the transverse field is below a threshold that depends on the coupling. Theorem~\ref{thm:intro-tfim}\ref{it:intro-tfim-disordered} instead concerns the Gaussian CKG generator with order-one update strength per site, holds at every fixed $g>0$ throughout $K<K_*(g,d)$, and gives a size-independent MLSI.

At criticality in 2D, a size-independent MLSI is no longer possible because the CKG spectral gap closes. To obtain a polynomial upper bound on the mixing time, we compare this gap with that of Glauber dynamics on spin trajectories in the space--time Ising model.

In the ordered phase, our lower bound on the mixing time builds on quantum versions of the bottleneck argument~\cite{GKZ2024,RPBK2026}. Gamarnik, Kiani and Zlokapa~\cite[v3, Theorem~1.5 and Corollary~1.6]{GKZ2024} combined such an argument with a Peierls estimate to show that the CKG sampler for the 2D TFIM has mixing time at least $\exp(N^{1/2-o(1)})$ at sufficiently low temperature and sufficiently weak transverse field. In Theorem~\ref{thm:intro-tfim}\ref{it:intro-tfim-ordered}, we extend this result to the entire ordered phase of the 2D TFIM, proving exponentially slow mixing. Huang~\cite{Huang2026} also proved exponentially slow mixing of the CKG sampler for the quantum Curie--Weiss model at low temperature and weak transverse field. More generally, Rakovszky et al.~\cite{RPBK2026} proved a bottleneck theorem for quantum Markov channels and used it to relate nontrivial finite-temperature phases to slow mixing of every quasi-local Gibbs sampler.

A complete dynamical phase diagram is known for the mean-field Heisenberg model. Basso et al.~\cite{BBLRS2026} showed that for $n$ spins the spectral gap of the Davies generator is $\Theta(1)$ above the critical temperature and $\Theta(n^{-1})$ below it. Raikovich et al.~\cite{RMCG2026} proved that the gap is $\Theta(n^{-1/2})$ at criticality and established the same phase diagram for other Gibbs samplers satisfying Kubo--Martin--Schwinger (KMS) detailed balance, including the CKG sampler~\cite{CKG}.


\paragraph*{Rapid mixing for noncommuting Hamiltonians}
For quantum systems, spatial mixing criteria for commuting Hamiltonians have led to gap and entropy bounds for Gibbs samplers~\cite{KB2016,CRF,KCAR}. For noncommuting Hamiltonians, provable rapid-mixing results are generally perturbative or apply where no phase transition occurs. For example, quantum Gibbs samplers mix rapidly at sufficiently high temperature~\cite{RFAThermalization,RFA,BLMT}, and at a fixed temperature once the interactions between sites are sufficiently weak, both for spin systems~\cite{SMBBRapid} and for fermions~\cite{TZ,SMBBFast}. For one-dimensional spin chains with bounded finite-range interactions, mixing-time bounds for the Gaussian CKG sampler are known at every fixed positive temperature~\cite{BC2025,CD2026,CDL2026}. In this setting, the sampler satisfies a size-independent MLSI~\cite{CDL2026,gao2026complete}. Several other samplers and system--bath protocols are also efficient in one dimension, with rates and cost measures that differ from ours~\cite{Kim2026,CPS2026,RFDS2026,DLZ2026}. For Davies generators, Basso et al.~\cite{BGSSSV2025} compared quantum and classical spectral gaps under a condition on the energy spectrum.

\paragraph*{Spatial mixing, locality and Gibbs-state preparation}
For classical spin systems, bounds on the influence of distant boundary conditions lead to logarithmic Sobolev inequalities and mixing-time bounds for Glauber dynamics~\cite{MO1994a,Martinelli1999,BD2024}. Yin and Khemani~\cite{YK2026} used SDOC to construct a quasi-local unitary that prepares a purification of the Gibbs state and to prove a size-independent spectral gap for Glauber dynamics. They extended SDOC to commuting quantum Hamiltonians using a recovery map.

To include noncommuting Hamiltonians, we measure how much a distant perturbation changes the Gibbs state on a fixed region (Definition~\ref{def:intro-slppl}). This approach has its origins in the study of gapped ground states~\cite{BMNS2012,DRS2015}, where Henheik, Teufel and Wessel~\cite[Theorem~3]{HTW2022} proved strong LPPL for weakly interacting spin systems.

For Gibbs states, LPPL is known at high temperature~\cite{KGKRE2014}. More generally, Capel et al.~\cite{CMTW} derived LPPL from decay of correlations, with a bound that can depend on the strength and support size of the perturbation. We need a bound uniform in both for two Gibbs states in the same finite volume. Becker, Singh and Teufel~\cite[Theorems~3.7 and~3.10]{BST2026} proved strong LPPL for weakly interacting fermions. Their finite-volume estimate also depends on the distance to the boundary because they compare with an infinite-volume state.

Our proof of rapid mixing starts from spatial mixing. At criticality we reverse the argument and ask what a spectral gap would imply for equilibrium correlations. Kastoryano and Eisert~\cite[Theorem~9]{KE2013} showed that for a class of local quantum dynamics, a size-independent spectral gap implies exponential decay of correlations. Following Gosset and Huang~\cite{GH2016} and Masaoka, Soejima and Watanabe~\cite{MSW2025Ising}, we use a quantitative form of this implication to show that correlations between distant spins force the CKG spectral gap to close (Appendix~\ref{sec:tfim-critical-outline}).

Spatial mixing also enables direct preparation of Gibbs states by quantum circuits. Brand\~ao and Kastoryano~\cite{BK2019} constructed a logarithmic-depth circuit of local channels assuming that exponential clustering and an approximate Markov property hold on every subregion. Chen and Rouz\'e~\cite{CR2025} later proved a local Markov property at every temperature, allowing them to construct a preparation algorithm under uniform clustering alone.

\paragraph*{Classical algorithms for the TFIM}
The slow mixing in Theorem~\ref{thm:intro-tfim}\ref{it:intro-tfim-critical}--\ref{it:intro-tfim-ordered} does not reflect computational hardness of the TFIM itself. Equilibrium properties of ferromagnetic transverse-field Ising models on arbitrary graphs can be approximated classically in polynomial time at every temperature~\cite{Bravyi2015,BG2017}, and worldline Markov chains and related classical algorithms are provably efficient at sufficiently high temperature or strong transverse field~\cite{CS2025,SV2026,Vuong2026}. The classical Ising model behaves the same way: its partition function can be approximated efficiently at every temperature~\cite{JS1993}, although its Glauber dynamics needs time $e^{\Theta(L)}$ below $T_c$.

\subsection{Organization of the paper}\label{sec:intro-organization}
Section~\ref{sec:setup} sets up the Gaussian CKG sampler and states the main theorems: the results for the TFIM in Section~\ref{sec:setup-model} and the general criterion in Section~\ref{sec:setup-main}. Section~\ref{sec:general-proof} proves the general criterion, with details in Appendices~\ref{app:source-regional}--\ref{app:general-entropy}; Appendix~\ref{app:source-regional} also contains the preliminary results of Section~\ref{sec:setup}, and Appendix~\ref{sec:classical-reduction} relates strong LPPL to strong decay of correlations for classical Hamiltonians. Appendix~\ref{sec:tfim-framework} outlines the proofs for the TFIM: rapid mixing in the disordered phase in Appendix~\ref{sec:disordered}, the lower and upper bounds at criticality in Appendices~\ref{sec:tfim-critical-outline} and~\ref{sec:tfim-critical-upper}, and the ordered phase in Appendix~\ref{sec:tfim-ordered-outline}. The remaining technical estimates for the TFIM are carried out in Appendices~\ref{sec:fk-prelim}--\ref{sec:ordered}.

\section{Setup and main results}\label{sec:setup}\label{sec:notation}

Fix the spatial dimension $d\ge2$ and the on-site dimension $q$. Let $\Lambda$ be a finite subset of $\mathbb Z^d$ or a cubic torus, and let $\mathcal H=(\C^q)^{\otimes\Lambda}$.

\subsection{Vectorization and Gibbs purifications}\label{sec:notation-hs}
We write $\mathcal B(\mathcal H)$ for the algebra of operators on $\mathcal H$ and $I$ or $\one$ for its identity. A state is a positive semidefinite matrix of trace one, and is \emph{faithful} if it is positive definite. On $\mathcal B(\mathcal H)$ we use the Hilbert--Schmidt inner product and its induced norm
\[
 \langle X,Y\rangle_{\mathrm{HS}}=\Tr(X^*Y),\qquad
 \|Y\|_2=\sqrt{\langle Y,Y\rangle_{\mathrm{HS}}}\,,
\]
where $X^*$ is the conjugate transpose of $X$. More generally, $\|Y\|_p=(\Tr|Y|^p)^{1/p}$ denotes the Schatten $p$-norm, and $\|Y\|$ denotes the operator norm. All logarithms are natural, $0\log0=0$, and $\N=\{0,1,2,\dots\}$.

We use calligraphic letters for linear maps from $\mathcal B(\mathcal H)$ to itself. For $A,B\in\mathcal B(\mathcal H)$, left and right multiplication are the maps
\[
 \mathcal L_A[Y]=AY,\qquad \mathcal R_B[Y]=YB.
\]
These maps commute, have Hilbert--Schmidt adjoints $\mathcal L_{A^*}$ and $\mathcal R_{B^*}$, and have induced $2\to2$ norms $\|A\|$ and $\|B\|$, respectively.

In a fixed product basis, vectorization defines the Hilbert-space isomorphism
\[
 \mathcal B(\mathcal H)\ \xrightarrow{\ \operatorname{vec}\ }\
 \mathfrak h:=\bigotimes_{x\in\Lambda}
       \bigl(\C^q_{x,\mathrm l}\otimes\C^q_{x,\mathrm r}\bigr),
 \qquad Y\longmapsto |Y\rangle
    =\sum_{i,j}Y_{ij}|i\rangle_{\mathrm l}\otimes|j\rangle_{\mathrm r}.
\]
An operator $\mathsf T$ on $\mathfrak h$ is \emph{supported in $S\subseteq\Lambda$} if $\mathsf T=\mathsf T_S\otimes\one_{S^c}$, where $\mathsf T_S$ acts on the paired sites in $S$ and $\one_{S^c}$ is the identity on both copies outside $S$. Operators with disjoint supports commute.

Vectorization preserves the Hilbert--Schmidt inner product, $\langle X|Y\rangle=\langle X,Y\rangle_{\mathrm{HS}}$, and maps each superoperator $\mathcal T$ to an operator $\mathsf T$ on $\mathfrak h$ via $\mathsf T|Y\rangle=|\mathcal T[Y]\rangle$, so that $\|\mathsf T\|=\|\mathcal T\|_{2\to2}$. We also identify $Y$ with $|Y\rangle$ (with vector norm $\|Y\|_2$). In particular, $|AYB\rangle=(A\otimes B^{\mathsf T})|Y\rangle$, giving $\mathsf L_A=A\otimes I$ and $\mathsf R_B=I\otimes B^{\mathsf T}$, where the transpose is taken in the chosen basis. Maps on $\mathcal B(\mathfrak h)$ are likewise denoted by calligraphic letters.

For a density matrix $\sigma$, its canonical purification is the unit vector $\Omega=|\sqrt{\sigma}\rangle\in\mathfrak h$ (since $\|\sqrt{\sigma}\|_2^2=\Tr\sigma=1$). Because $\Tr_{\mathrm r}(|Y\rangle\langle Y|)=YY^*$, where $\Tr_{\mathrm r}$ traces out the right copy, we have $\Tr_{\mathrm r}(\Omega\Omega^*)=\sigma$; when $\sigma=\bigotimes_x\sigma_x$ is a product state, $\Omega=\bigotimes_x|\sqrt{\sigma_x}\rangle$.

\subsection{The Gaussian CKG generator}\label{sec:setup-sampler}
For a Hamiltonian $H$ at inverse temperature $\beta>0$, the Gaussian CKG sampler~\cite{CKG} has Gibbs state $\sigma_\beta=e^{-\beta H}/\Tr e^{-\beta H}$. At each site $x$, let $\{S_{x,u}\}_{u=1}^{q^2-1}$ be a basis of the traceless Hermitian matrices on $\mathbb C_x^q$, normalized by $q^{-1}\Tr_x(S_{x,u}S_{x,v})=\delta_{uv}$ and extended by the identity outside $x$; for qubits we take the three Pauli matrices. Following~\cite[Eqs.~(3.5)--(3.7)]{CDL2026}, the generator on states is
\begin{equation}\label{eq:ckg-state}
 \mathcal L_{\beta,*}(\rho)=-i[H_\beta^{\mathrm{coh}},\rho]
 +\sum_{x,u}\int_\R\gamma_\beta(\omega)
 \Bigl(J_{x,u}^\beta(\omega)\rho J_{x,u}^\beta(\omega)^*
 -\tfrac12\bigl\{J_{x,u}^\beta(\omega)^*J_{x,u}^\beta(\omega),\rho\bigr\}\Bigr)\,d\omega ,
\end{equation}
where $\gamma_\beta(\omega)=e^{-(\beta\omega+1)^2/2}$ and the jump operators are
\begin{equation}\label{eq:ckg-jumps}
 J_{x,u}^\beta(\omega)=\frac{(2/\pi)^{1/4}}{\sqrt{2\pi\beta}}
 \int_\R e^{-t^2/\beta^2-i\omega t}\,e^{itH}S_{x,u}e^{-itH}\,dt .
\end{equation}
The coherent term is
\[
 H_\beta^{\mathrm{coh}}=\frac i2\tanh\!\Bigl(\frac{\beta}{4}\ad_H\Bigr)(R_\beta),
 \qquad R_\beta=\sum_{x,u}\int_\R\gamma_\beta(\omega)
 J_{x,u}^\beta(\omega)^*J_{x,u}^\beta(\omega)\,d\omega ,
\]
where $\ad_H(A)=[H,A]$. The generator on observables is the trace adjoint,
\begin{equation}\label{eq:ckg-obs}
 \mathcal L_\beta(A)=i[H_\beta^{\mathrm{coh}},A]
 +\sum_{x,u}\int_\R\gamma_\beta(\omega)
 \Bigl(J_{x,u}^\beta(\omega)^* A J_{x,u}^\beta(\omega)
 -\tfrac12\bigl\{J_{x,u}^\beta(\omega)^*J_{x,u}^\beta(\omega),A\bigr\}\Bigr)\,d\omega .
\end{equation}
The generator does not depend on the choice of orthonormal coupling basis $\{S_{x,u}\}$ at each site: any two such bases differ by a real orthogonal matrix, and since $J^\beta_{x,u}(\omega)$ is linear in $S_{x,u}$, the sums over $u$ in~\eqref{eq:ckg-state} and $R_\beta$ are invariant. When each site carries $m$ qubits ($q=2^m$), the $q^2-1$ nonidentity Pauli strings form such a basis, so our generator coincides with that of~\cite{CDL2026} (where the local dimension is written $2^q$, with $q$ counting qubits per site). We use the extensive lattice normalization of~\cite[Appendix~C]{CKG}, with order-one coupling strength per site; for $N$ qubits, $\sum_{x,u} S_{x,u}^* S_{x,u}=3NI$, so dividing the couplings by $\sqrt{3N}$ recovers the normalization of~\cite[Eq.~(1.2)]{CKG}, divides the generator by $3N$ and multiplies mixing times by $3N$. For a dimensionless Hamiltonian $Q$, we take $H=Q$ and $\beta=1$ in these formulas and omit the inverse-temperature index.

Write $\mathcal L=\sum_x\mathcal L_x$, where $\mathcal L_x$ contains the couplings at $x$ and their contribution to the coherent term. In the matrix coordinates $Y=\sigma^{1/4}A\sigma^{1/4}$, the negative generator is represented by
\begin{equation}\label{eqn:def_G}
 \mathsf G=\sum_x\mathsf G_x,\qquad
 \mathcal G_x[Y]=-\sigma^{1/4}\mathcal L_x\bigl(\sigma^{-1/4}Y\sigma^{-1/4}\bigr)\sigma^{1/4}.
\end{equation}
Here $\mathsf G_x|Y\rangle=|\mathcal G_x[Y]\rangle$ as in Section~\ref{sec:notation-hs}. Because $\mathcal{L}_x$ satisfies KMS detailed balance with respect to $\sigma$ (Section~\ref{sec:notation-kms}), $\mathcal{G}_x$ is positive semidefinite with respect to the Hilbert--Schmidt inner product, and $\mathsf{G}_x$ is self-adjoint and positive semidefinite on $\mathfrak h$.

\subsection{Locality and quasi-locality}\label{sec:quasi-locality}

\begin{definition}[Quasi-local operators and unitary evolutions]\label{def:quasi-locality}
Fix a decay function $f(r)\downarrow0$, and write $X^{(r)}=\{y\in\Lambda:\dist_\infty(y,X)\le r\}$ and $B(x,r)=\{x\}^{(r)}$ for the closed neighborhood and ball in maximum coordinate distance (periodic on the torus). The bounds below are uniform in the volume.
An operator $\mathsf T$ on $\mathfrak h$ is quasi-local around $X$ with decay $f$ if for every $r\ge0$ there is a $\mathsf T_r$ supported on $X^{(r)}$ such that $\|\mathsf T-\mathsf T_r\|_{2\to2}\le C f(r)$, where $\|\mathsf T\|_{2\to2}=\sup_{\|Y\|_2=1}\|\mathsf T|Y\rangle\|$.
A unitary evolution $(\mathsf U_s)$ on $\mathfrak h$ is quasi-local with decay $f$ if, for every $\mathsf T$ supported on $X$, both $\mathsf U_s^*\mathsf T\mathsf U_s$ and $\mathsf U_s\mathsf T\mathsf U_s^*$ satisfy this bound with $C=C_{|X|}\|\mathsf T\|_{2\to2}$, uniformly in $s$.
\end{definition}

An interaction $Q=\sum_Z q_Z$ has range at most $a$ and local strength at most $b$ if $\diam(Z)\le a$ whenever $q_Z\ne0$ and $\sup_{x\in\Lambda}\sum_{Z\ni x}\|q_Z\|\le b$. The following lemma gives the positivity and quasi-locality of the site terms in the Gaussian CKG generator.

\begin{lemma}[Local structure of the Gaussian CKG generator]\label{lem:ckg-local-structure}
Let $Q$ have range at most $a$ and local strength at most $b$. Construct $\mathsf G_x$ as in Section~\ref{sec:setup-sampler} with $\sigma=e^{-Q}/\Tr e^{-Q}$ and $\beta=1$. Each $\mathsf G_x$ satisfies $0\le\mathsf G_x\le C I$ and $\mathsf G_x\Omega=0$, and is quasi-local around $x$ with decay $f(r)=e^{-cr}$ in the sense of Definition~\ref{def:quasi-locality}. In particular, for every $r\ge1$, constructing the Lindbladian as in Section~\ref{sec:setup-sampler} with the truncated Hamiltonian $Q_{B(x,r)}=\sum_{Z\subseteq B(x,r)}q_Z$ gives an operator $\mathsf G_x^{(r)}$ supported on the two copies of $B(x,r)$ such that $\|\mathsf G_x-\mathsf G_x^{(r)}\|_{2\to2}\le Ce^{-cr}$. The constants depend only on $d,q,a,b$. The same holds, with the same constants, for $Q+F$ with $F$ Hermitian and supported outside $B(x,r_F)$, for $1\le r\le r_F$, since the constant in $\mathsf G_x\le CI$ is independent of $Q$ and $F$ commutes with the evolutions under $Q_{B(x,r)}$.
\end{lemma}
The proof, which writes $\mathsf G_x$ as an integral of squares of quasi-local operators annihilating $\Omega$ and applies the Lieb--Robinson bound, is given in Appendix~\ref{app:ckg-local}.

\subsection{Functional inequalities and entropy decay}\label{sec:notation-entropy}
\subsubsection{KMS detailed balance}\label{sec:notation-kms}
The generator $\mathcal L$ acts on observables, and its Hilbert--Schmidt adjoint $\mathcal L_*$ acts on states.
\begin{definition}[KMS detailed balance]\label{def:kms-balance}
A Lindblad generator $\mathcal L$ satisfies KMS detailed balance with respect to a faithful state $\sigma$ if it is self-adjoint in the inner product $\langle A,B\rangle_\sigma=\Tr(A^*\sigma^{1/2}B\sigma^{1/2})$, that is, if
\begin{equation}\label{eq:kms}
 \langle A,\mathcal L(B)\rangle_\sigma=\langle\mathcal L(A),B\rangle_\sigma
 \qquad\text{for all } A,B\in\mathcal B(\mathcal H).
\end{equation}
\end{definition}
Equivalently, $\mathcal L_*(\sigma^{1/2}A\sigma^{1/2})=\sigma^{1/2}\mathcal L(A)\sigma^{1/2}$ for every $A$; setting $A=I$ gives $\mathcal L_*(\sigma)=0$. The Gaussian CKG generator satisfies this condition~\cite{CKG}. The map $\mathcal W_\sigma(A)=\sigma^{1/4}A\sigma^{1/4}$ carries $\langle\cdot,\cdot\rangle_\sigma$ to the Hilbert--Schmidt inner product and sends $I$ to $\sqrt\sigma$. In these coordinates $-\mathcal L$ has a positive self-adjoint representative
\begin{equation}\label{eq:parent-def}
 \mathsf G|Y\rangle=|\mathcal G[Y]\rangle,\qquad \mathcal G=-\widehat{\mathcal L}_\sigma,\qquad
 \widehat{\mathcal L}_\sigma
 =\mathcal W_\sigma\mathcal L\mathcal W_\sigma^{-1}
 =\mathcal W_\sigma^{-1}\mathcal L_*\mathcal W_\sigma.
\end{equation}
The sampler is primitive, meaning that $\ker\mathcal L=\mathbb C I$, or equivalently $\ker\mathsf G=\mathbb C\Omega$ (Lemma~\ref{lem:ckg-primitive}).

For $Y=\mathcal W_\sigma(A)$, define its energy as the Dirichlet form
\begin{equation}\label{eq:dirichlet}
 \langle Y|\mathsf G|Y\rangle=-\langle A,\mathcal L(A)\rangle_\sigma .
\end{equation}

\subsubsection{\texorpdfstring{Spectral gap and modified logarithmic Sobolev inequality}{Spectral gap and modified logarithmic Sobolev inequality}}

For a primitive KMS-symmetric generator with invariant state $\sigma$, we use two rates of convergence to equilibrium~\cite{KT}, \cite[Sec.~2.4]{CDL2026}. The spectral gap governs relaxation in the KMS norm. In the coordinates of~\eqref{eq:parent-def}, a centered observable evolves as $|Y_t\rangle=e^{-t\mathsf G}|Y_0\rangle$ with $\langle\Omega|Y_0\rangle=0$, so
\[
 -\frac12\frac{d}{dt}\|Y_t\|_2^2=\langle Y_t|\mathsf G|Y_t\rangle .
\]
The spectral gap is the largest $\lambda$ for which this form is at least $\lambda\|Y_t\|_2^2$.
\begin{definition}[KMS spectral gap]\label{def:gap}
For a primitive KMS-symmetric generator, the KMS spectral gap is
\[
 \lambda(\mathcal L):=\min_{\substack{0\neq Y\in\mathcal B(\mathcal H)\\ \langle\Omega|Y\rangle=0}}\frac{\langle Y|\mathsf G|Y\rangle}{\|Y\|_2^2}
 =\inf_{\substack{A\neq0\\ \Tr(\sigma A)=0}}\frac{-\langle A,\mathcal L(A)\rangle_\sigma}{\langle A,A\rangle_\sigma}>0 .
\]
\end{definition}
The modified logarithmic Sobolev inequality governs the exponential decay of relative entropy along $\rho_t=e^{t\mathcal L_*}\rho$. For a state $\rho$ and a faithful equilibrium state $\sigma$, the Umegaki relative entropy is
\[
 D(\rho\Vert\sigma)=\Tr\bigl[\rho\log\rho-\rho\log\sigma\bigr]\in[0,\infty),
\]
which is defined and continuous for every state $\rho$. For a faithful state $\rho$ the \emph{entropy production} is
\[
 \operatorname{EP}(\rho):=-\Tr\bigl[\mathcal L_*(\rho)(\log\rho-\log\sigma)\bigr]
 =-\frac{d}{dt}D\bigl(e^{t\mathcal L_*}\rho\Vert\sigma\bigr)\Big|_{t=0}\geq0 .
\]
The MLSI bounds this instantaneous dissipation rate from below in terms of the relative entropy itself.
\begin{definition}[Modified logarithmic Sobolev inequality]\label{def:mlsi}
We say that $\mathcal L$ satisfies the modified logarithmic Sobolev inequality (MLSI) with rate $\alpha\geq0$ if
\begin{equation}\label{eq:mlsi}
 \alpha\,D(\rho\Vert\sigma)\leq\operatorname{EP}(\rho)\qquad\text{for every faithful state }\rho .
\end{equation}
The optimal MLSI rate $\alpha(\mathcal L)$ is the largest such $\alpha$.
\end{definition}
Along the evolution,~\eqref{eq:mlsi} gives $\frac{d}{dt}D(\rho_t\Vert\sigma)\le-\alpha D(\rho_t\Vert\sigma)$. Equivalently, for every initial state $\rho$ and every $t\ge0$,
\[
 D(\rho_t\Vert\sigma)\le e^{-\alpha t}D(\rho\Vert\sigma)
\]
(Proposition~\ref{prop:conversions}). In the normalization of~\cite[Eq.~(2.13)]{CDL2026}, our optimal decay rate is $\alpha=2\alpha_1$.

We use the following pointwise comparison of entropy production and energy.

\begin{lemma}[Entropy production and energy]\label{lem:ep-energy}
Let $\mathcal L$ be a Lindblad generator on a finite-dimensional system that satisfies KMS detailed balance~\eqref{eq:kms} with respect to a faithful state $\sigma$, and let $\mathsf G$ be its representative~\eqref{eq:parent-def}. Then for every faithful state $\rho$,
\begin{equation}\label{eq:gw-ep}
 \operatorname{EP}(\rho)\geq\langle\sqrt\rho\,|\,\mathsf G\,|\sqrt\rho\rangle .
\end{equation}
\end{lemma}
Gao and Wang~\cite[Theorem~5.1]{GW2026} state a stronger result, with the constant $\pi$ in front of the right side of~\eqref{eq:gw-ep}. We only need the constant one, and we give a self-contained proof by complex interpolation in Appendix~\ref{app:ep-energy}. The lemma applies to $\mathcal L\otimes\id_{\mathcal R}$ for an idle reference system $\mathcal R$: this generator satisfies KMS detailed balance with respect to $\sigma\otimes\tau$ for every faithful state $\tau$ on $\mathcal R$, and its representative is $\mathsf G\otimes\one_{\mathcal R}$.

\subsubsection{Spectral gap, entropy decay and mixing time}\label{sec:notation-conversions}
Given $\mathcal{L}_*$, we define the worst-case mixing time in trace distance as
\[
 \tmix(\varepsilon):=\inf\Bigl\{t\geq0:\ \sup_{\rho}\tfrac12\bigl\|e^{t\mathcal L_*}\rho-\sigma\bigr\|_1\leq\varepsilon\Bigr\},
\]
where the supremum is over all states.

The following relations hold for every primitive Lindblad generator $\mathcal L$ on a finite-dimensional system that satisfies KMS detailed balance~\eqref{eq:kms} with respect to a faithful state $\sigma$.

\begin{proposition}[Gap, MLSI and mixing]\label{prop:conversions}
Let $\lambda=\lambda(\mathcal L)$.
\begin{enumerate}
\item\label{it:mlsi-gap} If $\mathcal L$ satisfies the MLSI with rate $\alpha$, then $\alpha\leq2\lambda$.
\item\label{it:mix-gap} There is a pure state $\rho$ such that $\frac12\|e^{t\mathcal L_*}\rho-\sigma\|_1\geq\frac12e^{-\lambda t}$ for all $t\geq0$. In particular $\tmix(1/4)\geq\log2/\lambda$.
\item\label{it:mlsi-all} If $\mathcal L$ satisfies the MLSI with rate $\alpha$, then $D(e^{t\mathcal L_*}\rho\Vert\sigma)\leq e^{-\alpha t}D(\rho\Vert\sigma)$ for every state $\rho$ and every $t\geq0$.
\item\label{it:mlsi-mix} If $\mathcal L$ satisfies the MLSI with rate $\alpha>0$ and $D(\rho\Vert\sigma)\leq\mathcal B$ for every state $\rho$, then for every $\varepsilon\in(0,1]$,
\[
 \tmix(\varepsilon)\leq\frac{\log(1+\mathcal B)+2\log(1/\varepsilon)}{\alpha}.
\]
If $\sigma=e^{-Q}/\Tr e^{-Q}$ on $\mathcal H=(\C^q)^{\otimes N}$, one can take $\mathcal B=N\log q+2\|Q\|$.
\item\label{it:gap-mix} For every state $\rho$ and every $t\geq0$,
\[
 \tfrac12\bigl\|e^{t\mathcal L_*}\rho-\sigma\bigr\|_1\leq\tfrac12\lambda_{\min}(\sigma)^{-1/2}e^{-\lambda t}.
\]
Hence $\tmix(\varepsilon)\leq\lambda^{-1}\bigl[\frac12\log\lambda_{\min}(\sigma)^{-1}+\log(1/(2\varepsilon))\bigr]$ for $0<\varepsilon\leq\frac12$. If $\sigma=e^{-Q}/\Tr e^{-Q}$ on $\mathcal H=(\C^q)^{\otimes N}$, then $\log\lambda_{\min}(\sigma)^{-1}\leq N\log q+2\|Q\|$.
\item\label{it:gap-mlsi} The optimal MLSI rate satisfies $\alpha(\mathcal L)\geq\lambda/\bigl(2(2+\log\lambda_{\min}(\sigma)^{-1})\bigr)$.
\end{enumerate}
\end{proposition}
Items~\ref{it:mlsi-gap}, \ref{it:mlsi-all} and~\ref{it:mlsi-mix} are due to Kastoryano and Temme~\cite[Theorem~16, Lemma~21(2) and Theorem~22(2)]{KT}, and item~\ref{it:mix-gap} to Leditto, Chen and Hsieh~\cite[Appendix~E]{LCH2026}. Item~\ref{it:gap-mix} follows from the variational formula in Definition~\ref{def:gap}, and item~\ref{it:gap-mlsi} from that formula and~\eqref{eq:gw-ep}. Appendix~\ref{app:conversions} gives the details.

\subsection{Main results for the TFIM}\label{sec:setup-model}
Let $E_{L,b}$ denote the set of interacting pairs in the box $\Lambda_L=\{0,\ldots,L-1\}^d$. With free boundaries ($b=\mathrm{free}$), it contains the nearest-neighbor pairs inside the box. With periodic boundaries ($b=\mathrm{per}$), it also includes bonds joining corresponding sites on opposite faces. The TFIM Hamiltonian and its Gibbs state are
\begin{equation}\label{eq:tfim}
 Q=Q^{K,g}_{L,b}=-K\sum_{\{x,y\}\in E_{L,b}}Z_xZ_y-g\sum_{x\in\Lambda_L}X_x,\qquad
 \sigma=\frac{e^{-Q}}{\Tr e^{-Q}} .
\end{equation}
Here $K=\beta J$ and $g=\beta|h|$ for exchange coupling $J\ge0$ and transverse field $h$ at inverse temperature $\beta$.

\begin{definition}[Thermal critical coupling~\cite{BG2009}]\label{def:Kstar}
Fix $d\ge2$. On the free box $B_R=[-R,R]^d\cap\mathbb Z^d$, introduce a uniform longitudinal field $v>0$ and write
\[
 Q_{R,v}=-K\!\sum_{\substack{\langle x,y\rangle\\x,y\in B_R}}Z_xZ_y
           -g\sum_{x\in B_R}X_x-v\sum_{x\in B_R}Z_x,\qquad
 \langle Z_0\rangle_{R,v}=\frac{\Tr(Z_0 e^{-Q_{R,v}})}{\Tr e^{-Q_{R,v}}}.
\]
The spontaneous magnetization and the thermal critical coupling~\cite[Section~6]{BG2009} are
\[
 m^*(K,g)=\lim_{v\downarrow0}\lim_{R\to\infty}\langle Z_0\rangle_{R,v},
 \qquad K_*(g,d)=\inf\{K\ge0:m^*(K,g)>0\}.
\]
\end{definition}
By Lemma~\ref{lem:static-mono}, $\langle Z_0\rangle_{R,v}$ is nondecreasing in $R$, $K$ and $v$. Hence the limits exist in every dimension, $m^*$ is nondecreasing in $K$, and $m^*(K,g)=0$ for $K<K_*(g,d)$ (see Proposition~\ref{prop:Kstar} for $d=2$).

The most technical step in proving rapid mixing in the disordered phase is showing that the TFIM satisfies the strong LPPL condition throughout that regime.

\begin{theorem}[Strong LPPL in the disordered Ising phase]\label{thm:tfim-disordered-slppl}
Fix $d\ge2$ and $g>0$. The Gibbs states of $Q^{K,g}_{L,b}$ satisfy strong LPPL (Definition~\ref{def:intro-slppl}) for every $0\le K<K_*(g,d)$ and every fixed diameter $a>0$. The constants are uniform in $L$, in the choice of free or periodic boundary conditions, and in $K$ on each compact subinterval of $[0,K_*(g,d))$.
\end{theorem}

As described in Section~\ref{sec:setup-main}, strong LPPL along a path from an on-site Hamiltonian implies a size-independent MLSI (Theorem~\ref{thm:general-slppl}). Applying this to the path that increases the coupling from zero, Theorem~\ref{thm:tfim-disordered-slppl} yields the rapid-mixing bound in Theorem~\ref{thm:intro-tfim}\ref{it:intro-tfim-disordered} (see the discussion after Theorem~\ref{thm:general-slppl}). Theorem~\ref{thm:tfim-disordered-slppl} is proved in Appendices~\ref{sec:disordered} and~\ref{app:tfim-disordered}.

In 2D, the spectral gap closes in the thermodynamic limit along the critical curve and throughout the ordered phase.

\begin{theorem}[Spectral gap at and above the critical coupling]\label{thm:tfim-slow-gap}
Let $\lambda_L$ and $\alpha_L$ denote the KMS spectral gap and the optimal MLSI rate, respectively, of the Gaussian CKG sampler on an $L\times L$ square with free or periodic boundary conditions.
\begin{enumerate}
\item\label{it:slow-gap-critical} \emph{Critical point.} For $g\ge0$ and $K=K_*(g,2)$, there is a constant $C>0$ such that $\lambda_L\le C\log^2(L+2)/L^2$ for $L\ge8$.
\item\label{it:slow-gap-ordered} \emph{Ordered phase.} For $g>0$ and $K>K_*(g,2)$, there are constants $C,c>0$ such that $\lambda_L\le Ce^{-cL}$ for all sufficiently large $L$.
\end{enumerate}
The constants are independent of $L$ and the boundary condition.
\end{theorem}

Combined with $\tmix(1/4)\ge (\log 2)/\lambda_L$ (Proposition~\ref{prop:conversions}\ref{it:mix-gap}), parts~\ref{it:slow-gap-critical} and~\ref{it:slow-gap-ordered} of Theorem~\ref{thm:tfim-slow-gap} give the mixing-time lower bounds in Theorem~\ref{thm:intro-tfim}\ref{it:intro-tfim-critical} and~\ref{it:intro-tfim-ordered}. Their proofs are outlined in Appendices~\ref{sec:tfim-critical-outline} and~\ref{sec:tfim-ordered-outline} and completed in Appendices~\ref{sec:critical} and~\ref{sec:ordered}.

At the critical coupling with positive transverse field, the spectral gap closes at most polynomially in $L$.

\begin{theorem}[Polynomial spectral gap at the critical coupling]\label{thm:tfim-critical-gap}
Fix $g>0$ and $K=K_*(g,2)$. There are constants $c,C>0$, depending only on $g$, such that $\lambda_L\geq c(L+2)^{-C}$ and $\alpha_L\geq c(L+2)^{-C-2}$ for every $L\geq1$ with free boundary conditions and every $L\geq3$ with periodic boundary conditions. Consequently, for these $L$, with $N=L^2$, and for $0<\varepsilon\leq\frac12$,
\begin{equation}\label{eq:tfim-critical-mix}
 \tmix(\varepsilon)\leq c^{-1}(L+2)^{C}\Bigl[\frac N2\bigl(\log2+4K+2g\bigr)+\log\frac1{2\varepsilon}\Bigr].
\end{equation}
\end{theorem}
Together with Theorem~\ref{thm:tfim-slow-gap}\ref{it:slow-gap-critical}, at the critical coupling $c(L+2)^{-C}\leq\lambda_L\leq C'\log^2(L+2)/L^2$ and $c(L+2)^{-C-2}\leq\alpha_L\leq2C'\log^2(L+2)/L^2$ for $L\geq8$ and either boundary condition. The lower bound on $\alpha_L$ and the mixing-time bound follow from the lower bound on $\lambda_L$ by Proposition~\ref{prop:conversions}\ref{it:gap-mlsi} and~\ref{it:gap-mix}, at the cost of a factor of order $N$; the upper bound on $\alpha_L$ follows from that on $\lambda_L$ by Proposition~\ref{prop:conversions}\ref{it:mlsi-gap}, as in Theorem~\ref{thm:tfim-slow-gap}. The mixing-time bound~\eqref{eq:tfim-critical-mix} gives the upper bound in Theorem~\ref{thm:intro-tfim}\ref{it:intro-tfim-critical}, since $N\leq(L+2)^2$ and $\tmix(\varepsilon)$ is nonincreasing in $\varepsilon$. The argument (outlined in Appendix~\ref{sec:tfim-critical-upper}) gives no control of these constants as $g\to\infty$ and does not apply at $g=0$.

Applied to the whole system, the comparison argument gives an exponential lower bound on the gap at every coupling, which is sharp in the ordered phase.

\begin{corollary}[Exponential lower bound on the spectral gap]\label{cor:tfim-gap-exp}
Fix $g>0$ and $K\geq0$. There is $C>0$ such that $\lambda_L\geq e^{-C(L+1)}$ and $\alpha_L\geq e^{-C(L+1)}$ for every $L\geq1$ with free boundary conditions and every $L\geq3$ with periodic boundary conditions. Consequently $\tmix(\varepsilon)\leq e^{C(L+1)}\bigl(1+\log(1/\varepsilon)\bigr)$ for these $L$ and $0<\varepsilon<1$.
\end{corollary}
For $K>K_*(g,2)$, Theorem~\ref{thm:tfim-slow-gap}\ref{it:slow-gap-ordered} and Corollary~\ref{cor:tfim-gap-exp} show that $\lambda_L$, $\alpha_L$ and $\tmix(1/4)^{-1}$ are $e^{-\Theta(L)}$ throughout the ordered phase, using $\alpha_L\leq2\lambda_L$ for the upper bound on $\alpha_L$. Corollary~\ref{cor:tfim-gap-exp} is proved in Appendix~\ref{cu-sec-every-coupling} by applying the perimeter-cost estimate~\eqref{eq:cu-s25-4} (Appendix~\ref{cu-erasing-the-inside-of-a-square-at-perimeter-cost}) to the entire system, which requires neither criticality nor spatial mixing.

\subsection{Rapid mixing from strong LPPL}\label{sec:setup-main}
Consider a continuously differentiable path $K_s=\sum_{X\in\mathcal I_\Lambda} k_X(s)$, $0\le s\le1$, of finite-range Hamiltonians, whose terms $k_X(s)$ are continuously differentiable in $s$. Here $\mathcal I_\Lambda$ is a fixed set of nonempty subsets $X\subseteq\Lambda$, the interaction supports, such that $k_X$ is not identically zero on $[0,1]$ for each $X\in\mathcal I_\Lambda$. Each term $k_X(s)$ is Hermitian and acts only on $X$. Throughout, $X$ ranges over $\mathcal I_\Lambda$. For fixed $a,b_{\rm path}$, assume
\begin{equation}\label{eq:general-path-bounds}
 \diam(X)\le a,\qquad
 \sup_{\Lambda,s,x}\sum_{X\ni x}\bigl(\|k_X(s)\|+\|\partial_s k_X(s)\|\bigr)\le b_{\rm path} .
\end{equation}
Write $\sigma_s=e^{-K_s}/\Tr e^{-K_s}$, $\Omega_s=|\sqrt{\sigma_s}\rangle$, and let $\mathcal L_s$ be the Gaussian CKG generator for $K_s$.

\begin{theorem}[Formal statement of Theorem~\ref{thm:informal}]\label{thm:general-slppl}
Let $(K_s)_{0\le s\le1}$ satisfy~\eqref{eq:general-path-bounds}, with $K_0$ a sum of single-site terms. Suppose strong LPPL for diameter $a$ (Definition~\ref{def:intro-slppl}) holds uniformly along the path, with the same constants $M,\xi$ for all $s$ and all volumes $\Lambda$. Then the following hold.
\begin{enumerate}
\item There is a unitary evolution $(\mathsf U_s)$ on the doubled space $\mathfrak h$ with $\mathsf U_0=I$ and $\mathsf U_s\Omega_0=\Omega_s$ for every $s$. It is quasi-local with decay $f(r)=\exp[-c r^\nu]$ for some $\nu=\nu(d)>0$ (one can take $\nu=1/[2d(2d+1)]$) in the sense of Definition~\ref{def:quasi-locality}, with $C_{|X|}\le C|X|$ and with $c,C>0$ independent of $s$ and $\Lambda$.
\item For every $s$, the generator $\mathcal L_s$ has KMS spectral gap $\lambda(\mathcal L_s)\ge\lambda_*>0$.
\item For every $s$, the generator $\mathcal L_s$ satisfies the MLSI with rate $\alpha_*>0$. In particular, for every state $\rho$ and $t\ge0$,
\[
 D(e^{t\mathcal L_{s,*}}\rho\Vert\sigma_s)\le e^{-\alpha_*t}D(\rho\Vert\sigma_s).
\]
\end{enumerate}
The rates $\lambda_*,\alpha_*$ depend only on $d,q,a,b_{\rm path},M,\xi$. Consequently, $\tmix(\varepsilon)=O\bigl(\log(1+|\Lambda|)+\log(1/\varepsilon)\bigr)$ for $0<\varepsilon<1$, uniformly along the path.
\end{theorem}

Returning to the TFIM notation (where $K$ is the coupling and $Q$ is the Hamiltonian), the Hamiltonian is on-site at $K=0$, and for fixed $g>0$ and $0\le K_1<K_*(g,d)$ the path $s\mapsto Q^{sK_1,g}_{L,b}$, $s\in[0,1]$, satisfies~\eqref{eq:general-path-bounds} with $a=1$ and $b_{\rm path}=4dK_1+g$. Theorem~\ref{thm:tfim-disordered-slppl} on $[0,K_1]$ supplies uniform strong LPPL along this path, so Theorem~\ref{thm:general-slppl} yields the rapid-mixing bound in Theorem~\ref{thm:intro-tfim}\ref{it:intro-tfim-disordered}.

\section{Strong LPPL implies the MLSI}\label{sec:general-proof}

This section proves Theorem~\ref{thm:general-slppl} in three stages, deferring the proofs of the intermediate lemmas to Appendices~\ref{app:source-regional}--\ref{app:general-entropy}: Section~\ref{sec:general-unitary} constructs a quasi-local unitary flow transporting the purified product state at $s=0$ to $\Omega_s$, Section~\ref{sec:ckg-gap} derives the spectral gap by comparing the CKG generator with the transported excitation number operator, and Section~\ref{sec:comparison-mlsi} bounds the relative entropy by the CKG energy to obtain the MLSI.

\subsection{Construction of the quasi-local unitary flow}\label{sec:general-unitary}

We work along the Hamiltonian path of Theorem~\ref{thm:general-slppl}. To construct a unitary $\mathsf U_s$ with $\mathsf U_s\Omega_0=\Omega_s$, we seek an anti-Hermitian generator $\mathsf J_s$ on $\mathfrak h$ such that $\mathsf J_s\Omega_s=\partial_s\Omega_s$ and define $\mathsf U_s$ by
\[
 \partial_s\mathsf U_s=\mathsf J_s\mathsf U_s,\qquad \mathsf U_0=\one.
\]
For each term $k_X(s)$ in $K_s=\sum_X k_X(s)$ (Section~\ref{sec:setup-main}), we construct an anti-Hermitian operator $\mathsf J_X(s)$ such that $\mathsf J_X(s)\Omega_s$ is the contribution of $\partial_s k_X(s)$ to $\partial_s\Omega_s$, and then set $\mathsf J_s=\sum_X\mathsf J_X(s)$.

\subsubsection{The derivative of the purified Gibbs state}

Along a general path, $K_s$ and $\partial_sK_s$ need not commute, so in general $\partial_s\Omega_s\neq -\frac12\partial_sK_s\Omega_s$. Duhamel's formula, $\partial_s e^{-K_s}=-\int_0^1 e^{-tK_s}\partial_s K_s e^{-(1-t)K_s}\,dt$, together with differentiation of the normalization factor, expresses $\partial_s\Omega_s$ as a sum of contributions quasi-localized near each interaction term (proved in Appendix~\ref{app:unitary-source}).
\begin{lemma}[Local contributions to the derivative]\label{lem:general-source}
Let $\varphi(u)=\tanh(u/4)/(u/4)$ for $u\ne0$ and $\varphi(0)=1$. For each interaction term, set $h_X=\partial_s k_X(s)$ and $\Theta_X=\varphi(\ad_{K_s})h_X-\Tr(\sigma_s h_X)I$, where $\sigma_s=e^{-K_s}/\Tr e^{-K_s}$. Using the left and right multiplication operators of Section~\ref{sec:notation-hs}, define $\mathsf S_X$ on $\mathfrak h$ by
\[
 \mathsf S_X=-\tfrac14(\mathsf L_{\Theta_X}+\mathsf R_{\Theta_X}).
\]
Then $\partial_s\Omega_s=\sum_X\mathsf S_X\Omega_s$. Each $\mathsf S_X$ is self-adjoint, satisfies $\langle\Omega_s|\mathsf S_X|\Omega_s\rangle=0$, and admits approximants on $X^{(r)}$ with error at most $C\|h_X\|e^{-cr}$ in operator norm on $\mathfrak h$.
\end{lemma}

\subsubsection{Regional equilibration and the commutator decomposition}

Although $\mathsf S_X$ from Lemma~\ref{lem:general-source} is quasi-local, it is self-adjoint rather than anti-Hermitian, and thus cannot generate a unitary evolution. To construct such a generator, we recall $\Omega_s=\sqrt{\sigma_s}$ and define $\Pi_{\Omega_s}=\Omega_s\Omega_s^*$. Centering yields
\[
 [\mathsf S_X,\Pi_{\Omega_s}]\Omega_s
 =\mathsf S_X\Omega_s-\Omega_s\underbrace{\langle\Omega_s|\mathsf S_X|\Omega_s\rangle}_{=0}
 =\mathsf S_X\Omega_s,
\]
and summing over $X$ produces
\[
 \partial_s\Omega_s
 =\Bigl(\sum_X[\mathsf S_X,\Pi_{\Omega_s}]\Bigr)\Omega_s.
\]
Each commutator $[\mathsf S_X,\Pi_{\Omega_s}]$ is anti-Hermitian, but $\Pi_{\Omega_s}$ acts on the entire lattice.

To replace $\Pi_{\Omega_s}$ by a quasi-local substitute, we run the CKG dynamics, which is both primitive and quasi-local, on successively larger balls around $X$. When we need to distinguish whether the site updates use the full Hamiltonian $K_s$ or its restriction to a region $D\supseteq B$, we write
\[
\quad
\mathcal L_B^\Lambda=\sum_{x\in B}\mathcal L_x[K_s],
\qquad
\mathcal L_B^D=\sum_{x\in B}\mathcal L_x[K_{s,D}],
\qquad
K_{s,D}=\sum_{Z\subseteq D}k_Z(s)\,,
\]
where $\mathcal L_x[K]$ is the CKG update with coupling at site $x$ and Hamiltonian $K$.

For each interaction support $X$ fix, once and for all, a site $x_X\in X$, and center the balls $B_j=B(i,R_j)$ at $i=x_X$. Choose $A$ sufficiently large, and then $R_0$ sufficiently large compared with the interaction range and $A$, with rapidly growing radii and evolution times $R_{j+1}=\lceil R_j^{2d+1}\rceil$ and $t_j=\exp[A(1+R_j)^{2d}]$ (Appendix~\ref{sec:constants-order} records the complete order in which the constants are chosen). At fixed $s$, define $\mathcal L_{B_j,s}=\mathcal L_{B_j}^{\Lambda}=\sum_{x\in B_j}\mathcal L_x[K_s]$ as the sum of the CKG generators with centers in $B_j$, and put
\[
 \mathcal F_j=e^{t_j\mathcal L_{B_j,s}},\qquad
 \mathsf G_{B_j,s}=\sum_{x\in B_j}\mathsf G_{s,x},\qquad
 \mathsf T_j=e^{-t_j\mathsf G_{B_j,s}} .
\]
Here $\mathsf G_{s,x}$ is the representative of $-\mathcal L_x[K_s]$ on the doubled space, as defined in~\eqref{eq:parent-def}, $\mathcal F_j$ acts on physical observables and $\mathsf T_j$ is its finite-time contraction on the doubled space. Running these regional updates for time $t_j$ on successively larger balls $B_j$ approximates the projection onto $\Omega_s$ by fixing the equilibrium component and damping excitations in $B_j$.

Since $\mathsf T_0\Omega_s=\Omega_s$, we can split off the part removed by the first ball as $(\one-\mathsf T_0)\mathsf S_X\Omega_s=[\mathsf S_X,\mathsf T_0]\Omega_s$, writing
\begin{equation}\label{eq:general-flow-split}
 \mathsf S_X\Omega_s=[\mathsf S_X,\mathsf T_0]\Omega_s+\mathsf T_0\mathsf S_X\Omega_s .
\end{equation}
Setting $h_X=\partial_s k_X(s)$ and $h_X^{(0)}=h_X-\Tr(\sigma_s h_X)I$, we track the observable left after each regional update via the following decomposition.

\begin{lemma}[Regional commutator decomposition]\label{lem:regional-commutator-decomposition}
At scale $j$, set $h_X^{(j+1)}=\mathcal F_j[h_X^{(j)}]$ and define the Hermitian matrix $\Phi_j=[2\cosh(\ad_{K_s}/4)]^{-1}h_X^{(j)}$. Write $\mathsf M_j=(\mathsf L_{\Phi_j}+\mathsf R_{\Phi_j})/2$. Iterating the regional updates through scale $J\ge0$ gives
\begin{equation}\label{eq:regional-updated-source}
 \mathsf T_0\mathsf S_X\Omega_s=\left(-[\mathsf S_X,\mathsf T_0]+\mathsf L_{B_X}-\mathsf R_{B_X}+\sum_{j=0}^{J}[\mathsf T_j,\mathsf M_j]\right)\Omega_s-\tfrac12\big|\sigma_s^{1/4}h_X^{(J+1)}\sigma_s^{1/4}\big\rangle .
\end{equation}
Every operator in parentheses is anti-Hermitian. Here $B_X=w(\ad_{K_s})h_X$, where
$w(u)=1/(4\sinh(u/4))-1/u$ for $u\ne0$ and $w(0)=0$.
\end{lemma}

Substituting~\eqref{eq:regional-updated-source} from Lemma~\ref{lem:regional-commutator-decomposition} (proved in Appendix~\ref{app:unitary-commutators}) into~\eqref{eq:general-flow-split} cancels $[\mathsf S_X,\mathsf T_0]\Omega_s$ and motivates defining the unitary evolution by
\begin{equation}\label{eq:general-channel-generator}
 \mathsf J_X(s)=\mathsf L_{B_X}-\mathsf R_{B_X}
       +\sum_{j\ge0}[\mathsf T_j,\mathsf M_j],\qquad
 \partial_s\mathsf U_s=\Big(\sum_X\mathsf J_X(s)\Big)\mathsf U_s,
 \quad \mathsf U_0=\one .
\end{equation}
Truncating the sum at $j=J$ gives $\mathsf J_{X,\le J}$ with error $\mathsf S_X\Omega_s-\mathsf J_{X,\le J}\Omega_s=-\tfrac12|\sigma_s^{1/4}h_X^{(J+1)}\sigma_s^{1/4}\rangle$ according to Corollary~\ref{cor:appab-finite-tangent}. To justify the flow we must show that this remainder vanishes and that the discarded commutators are small in operator norm.

\begin{lemma}[Truncation of the generator]\label{lem:general-iterated-remainder}
Under the hypotheses of Theorem~\ref{thm:general-slppl}, the series for $\mathsf J_X$ converges in operator norm, and for every $J\ge0$,
\[
 \|h_X^{(J+1)}\|+\|\mathsf J_X-\mathsf J_{X,\le J}\|\le C\|h_X\|e^{-cR_J}
\]
with $c,C$ independent of $s,X,J$ and the volume.
\end{lemma}

To see why the remainder $h_X^{(J+1)}=\mathcal F_J\cdots\mathcal F_0[h_X^{(0)}]$ is small, we first ask what a sequence of such updates would leave in a classical Gibbs distribution. Indeed, thermalization in a classical ball $B_k$ with its exterior fixed sends an observable to its conditional expectation given the spins on $B_k^c$. Since $B_k\subset B_J$ for $k<J$, the tower property gives
\[
 \mathbb E_\pi\!\left[\mathbb E_\pi[h_X\mid\sigma_{B_k^c}]\mid\sigma_{B_J^c}\right]
 =\mathbb E_\pi[h_X\mid\sigma_{B_J^c}].
\]
Thus after all the updates, the centered observable at exterior configuration $\eta$ is just $\mathbb E_\pi[h_X\mid\sigma_{B_J^c}=\eta]-\mathbb E_\pi h_X$, which SDOC makes small uniformly in $\eta$ (Definition~\ref{def:classical-sdoc}).

The quantum argument parallels these two steps. First, a state equilibrated in $B_J$ changes little under a subsequent update in a smaller ball $B_k$, yielding the approximate tower property $\mathcal F_J\mathcal F_k\approx\mathcal F_J$ that removes smaller updates one by one. It remains to bound $\mathcal F_J[h_X^{(0)}]$. For any initial state $\rho$, put $\rho_{\rm out}=\mathcal F_{J,*}[\rho]$. At most times $u$ close to $t_J$, regional equilibration brings $e^{u\mathcal L_{B_J,s,*}}[\rho]$ close, near $X$, to a Gibbs state perturbed by a Hermitian operator $F$ supported outside $B_J$; strong LPPL (Definition~\ref{def:intro-slppl}) then controls the effect of $F$ near $X$, playing the role of classical spatial mixing. Passing to $u=t_J$ via a semigroup smoothing estimate (Lemma~\ref{lem:smoothing}), Lemma~\ref{lem:physical-heat} yields
\[
 \bigl|\Tr(h_X\rho_{\rm out})-\Tr(h_X\sigma_s)\bigr|\le C\|h_X\|e^{-cR_J}.
\]
Since $\Tr(h_X^{(0)}\rho_{\rm out})=\Tr(h_X\rho_{\rm out})-\Tr(h_X\sigma_s)$ and $\rho$ is arbitrary, this bounds $\|\mathcal F_J[h_X^{(0)}]\|$ and hence $\|h_X^{(J+1)}\|$. Because each commutator $[\mathsf T_j,\mathsf M_j]$ has norm at most $\|h_X^{(j)}\|$, summing over the discarded scales yields the generator bound of Lemma~\ref{lem:general-iterated-remainder} (details in Appendix~\ref{app:flow-truncation}).

Taking $J\to\infty$ gives $\mathsf J_X\Omega_s=\mathsf S_X\Omega_s$ and hence $\partial_s\Omega_s=(\sum_X\mathsf J_X)\Omega_s$, so uniqueness for the evolution~\eqref{eq:general-channel-generator} implies $\mathsf U_s\Omega_0=\Omega_s$.

\subsubsection{Locality of the flow}

The remainder estimate controls the error from discarding scales above $J$; truncating the retained terms of~\eqref{eq:general-channel-generator} in space then establishes quasi-locality of the flow (proved in Appendix~\ref{app:unitary-locality}).

\begin{lemma}[Quasi-local transport]\label{lem:general-flow}
Let $\nu=1/[2d(2d+1)]$. Then $\mathsf J_X$ admits an approximant on $X^{(r)}$ with error $C\|h_X\|e^{-cr^\nu}$. The unitary $\mathsf U_s$ of~\eqref{eq:general-channel-generator} has stretched-exponential decay $e^{-c'r^\nu}$, with $C_{|X|}\le C|X|$ in Definition~\ref{def:quasi-locality}, and satisfies $\mathsf U_s\Omega_0=\Omega_s$. The constants are uniform in $s$ and the volume. Moreover, each $\mathsf J_X(s)$ commutes with the antilinear map $|Y\rangle\mapsto|Y^*\rangle$, so $\mathsf U_s$ maps Hermitian matrices to Hermitian matrices.
\end{lemma}

\subsection{The CKG spectral gap}\label{sec:ckg-gap}

To bound the spectral gap of the Gaussian CKG generator, we compare the negative generator $\mathsf G_s$ defined in~\eqref{eqn:def_G} with the number of excitations above the product state, transported by the unitary $\mathsf U_s$ of Lemma~\ref{lem:general-flow}. Recall that, when $s=0$, the Hamiltonian is on-site, so the purified Gibbs state is a product vector $\Omega_0=\bigotimes_i\omega_i$ and the CKG Lindbladian is a sum of on-site Lindbladians. In this case, the projection $\mathsf n_i=\one-|\omega_i\rangle\langle\omega_i|$ detects an excitation at site $i$. Transporting these commuting projections gives
\[
 \mathsf D_i(s)=\mathsf U_s\mathsf n_i\mathsf U_s^*,\qquad
 \mathsf N_s=\sum_i\mathsf D_i(s),\qquad
 \ker\mathsf N_s=\mathbb C\Omega_s .
\]

The eigenvalues of $\mathsf N_0=\sum_i\mathsf n_i$ count excited sites, so its smallest positive eigenvalue is one, and unitary conjugation preserves this gap. It therefore suffices to prove the first inequality in
\begin{equation}\label{eq:general-count-target}
 \mathsf G_s\ \ge\ \lambda_*\mathsf N_s\
 \ge\ \lambda_*(\one-|\Omega_s\rangle\langle\Omega_s|).
\end{equation}
In the perturbative high-temperature regime, Chen, Ding and Lu~\cite[Lemma~D.7]{CDL2026} transport the infinite-temperature generator $\mathsf G_0$ along their unitary flow and show that the transported generator is at most $4\mathsf G_s$. Their proof controls the variation of the transported jump gradients in the infinite-temperature energy norm, which requires small $\beta J$ and therefore does not reach the entire disordered phase.

We instead work directly at a fixed $s$. Since $\langle Y|\mathsf N_s|Y\rangle=\sum_i\|\mathsf D_i(s)Y\|_2^2$, we ask how much of the excitation at $i$ can be removed by thermalizing a ball around it. At the product point $s=0$, let $B=B(i,R)$, $\omega_B=\bigotimes_{x\in B}\omega_x$, and $\Pi_i(R)=\mathbf 1-\prod_{x\in B(i,R)}(\mathbf 1-\mathsf n_x)$. The projection onto states with no excitation in $B$ removes the excitation at center site $i$ exactly, since $i\in B$ and $\mathsf n_i(\one-\mathsf n_i)=0$. Thus
\[
 \one-\Pi_i(R)
 =\prod_{x\in B}(\one-\mathsf n_x)
 =|\omega_B\rangle\langle\omega_B|\otimes\one_{B^c},
 \qquad
 \mathsf n_i\bigl(\one-\Pi_i(R)\bigr)=0 .
\]
For the interacting sampler, we run the CKG updates centered in $B(i,R)$ for a finite time,
\[
 \mathsf T_i=e^{-t_R\mathsf G_{B(i,R),s}},\qquad
 t_R=\exp[A(1+R)^{2d}].
\]
The regional evolution leaves every vector in $\ker\mathsf G_{B(i,R),s}$ unchanged and multiplies each eigenvector with eigenvalue $u>0$ by $e^{-t_Ru}$. Suppose first that it removed the excitation at center site $i$ completely, so that $\mathsf D_i(s)\mathsf T_iY=0$. Then the entire excitation would be controlled by the energy, defined in~\eqref{eq:dirichlet}, in the ball:
\[
 \|\mathsf D_i(s)Y\|_2=\|\mathsf D_i(s)(\one-\mathsf T_i)Y\|_2
 \le\|(\one-\mathsf T_i)Y\|_2
 \le\sqrt{t_R\langle Y|\mathsf G_{B(i,R),s}|Y\rangle}.
\]
The last inequality follows from $(1-e^{-t_Ru})^2\le t_Ru$ and holds for every $Y$. For the actual evolution the excitation left at the center is $\mathsf D_i(s)\mathsf T_iY$. Recall $\mathsf N_s=\sum_i \mathsf D_i(s)$ and write $\mathsf D_i(s)Y=\mathsf D_i(s)(\one-\mathsf T_i)Y+\mathsf D_i(s)\mathsf T_iY$. Taking the $\ell^2$ norm over centers gives
\[
 \sqrt{\langle Y|\mathsf N_s|Y\rangle}
 \le \sqrt{C_dt_R(1+R)^d\langle Y|\mathsf G_s|Y\rangle}
       +\Big(\sum_i\|\mathsf D_i(s)\mathsf T_iY\|_2^2\Big)^{1/2}.
\]
The volume factor $C_d(1+R)^d$ counts the balls containing a given update site. If the last term is at most half the left-hand side, moving it to the left and squaring proves~\eqref{eq:general-count-target}. The next lemma (proved in Appendix~\ref{app:gap-single}) reduces this global summed residual to the single-ball norm $\|\mathsf D_i(s)\mathsf T_i\|_{2\to2}$ by undoing the flow and counting how many centers can detect a given excitation.

\begin{lemma}[From a single ball to the global comparison]\label{lem:general-single}
There are $c_1>0$ and $R_1$, depending only on $d,q,a,b_{\rm path},M,\xi$, with the following property. Let $R\ge R_1$ and suppose $\sup_{i,\Lambda,s}\|\mathsf D_i(s)\mathsf T_i\|_{2\to2}\le c_1(1+R)^{-d^2}$. Then for every $Y\in\mathfrak h$,
\begin{equation}\label{eq:general-count-absorb}
 \sum_i\|\mathsf D_i(s)\mathsf T_iY\|_2^2\le\tfrac14\langle Y|\mathsf N_s|Y\rangle .
\end{equation}
Consequently~\eqref{eq:general-count-target} holds with $\lambda_*=[4C_dt_R(1+R)^d]^{-1}$, uniformly in the volume.
\end{lemma}

It remains to show that thermalizing one ball suppresses its central excitation to the accuracy required by Lemma~\ref{lem:general-single}. Intuitively, for a fixed finite volume, the ball $B(i,R)$ eventually covers the whole system, so $\mathsf T_i$ approaches the projection onto the Gibbs state as $R,t_R\to\infty$. Since this projection removes the excitation at site $i$, we have $\mathsf D_i(s)\mathsf T_iY\to0$. Our goal is to quantify how fast $\|\mathsf D_i(s)\mathsf T_i\|_{2\to2}$ tends to zero as $R\to\infty$, uniformly in the volume. Write $B=B(i,R)$ and $Z=\mathsf T_iY$. After time $t_R$, the energy left in $B$ satisfies
\[
 \langle Z|\mathsf G_{B,s}|Z\rangle
 \le \frac{\|Y\|_2^2}{2et_R},
\]
since $u e^{-2t_Ru}\le (2et_R)^{-1}$ for every eigenvalue $u\ge0$ of $\mathsf G_{B,s}$. So $Z$ is nearly in $\ker\mathsf G_{B,s}$. For $Y\ge0$ with $\|Y\|_2=1$, Lemma~\ref{lem:general-regional-equilibration} gives a Hermitian $F$ supported on $B^c$ such that
\[
 \big\|Z-\|Z\|_2\sqrt{\sigma_{K_s+F}}\big\|_2\le Ce^{-R/4}.
\]
For general $Y$, we decompose it into positive matrices, each possibly yielding a different $F$. To measure how much excitation any such $F$ can produce at site $i$, we write $\Omega_{K_s+F}=|\sqrt{\sigma_{K_s+F}}\rangle$ and set
\[
 a_s(R)=\sup_{\Lambda,i,\,F=F^*:\,\operatorname{supp}F\subseteq B(i,R)^c}
           \|\mathsf D_i(s)\Omega_{K_s+F}\|_2 .
\]
For a positive unit input, $\|Z\|_2\le1$, so applying $\mathsf D_i(s)$ to the approximation above gives $\|\mathsf D_i(s)Z\|_2\le a_s(R)+Ce^{-R/4}$.

To see why $a_s(R)$ should be small, recall that $\mathsf D_i(s)=\mathsf U_s\mathsf n_i\mathsf U_s^*$. At $s=0$, the Gibbs state is a product and $F$ acts only outside $B$, so the factor at $i$ is still $\omega_i$; thus $\mathsf n_i\Omega_{K_0+F}=0$ and $a_0(R)=0$. For $s>0$, strong LPPL bounds how much $F$ changes local expectations near $i$, which we use along the path $K_s$ to show that $a_s(R)$ decays faster than any inverse power of $R$ (Lemma~\ref{lem:general-tilted}, proved in Appendix~\ref{app:gap-residual}).

\begin{lemma}[Regional equilibration and the effect of an exterior perturbation]\label{lem:general-tilted}
Under the hypotheses of Theorem~\ref{thm:general-slppl}, for the flow of Section~\ref{sec:general-unitary} and the regional evolution at time $t_R$,
\[
 \sup_{\Lambda,i}\|\mathsf D_i(s)\mathsf T_i\|_{2\to2}
 \le 2a_s(R)+Ce^{-R/4},\qquad
 \sup_{0\le s\le1}a_s(R)\le C_m(1+R)^{-m}\quad(m>0).
\]
For each fixed $m$, the constants are independent of the volume and of $R$.
\end{lemma}

To conclude the spectral gap estimate~\eqref{eq:general-count-target}, choose $m>d^2$. For all sufficiently large $R$, Lemma~\ref{lem:general-tilted} gives
\[
 \sup_{\Lambda,s,i}\|\mathsf D_i(s)\mathsf T_i\|_{2\to2}
 \le 2C_m(1+R)^{-m}+Ce^{-R/4}\le c_1(1+R)^{-d^2}.
\]
Fix such an $R$ with $R\ge R_1$. Lemma~\ref{lem:general-single} then bounds the residual~\eqref{eq:general-count-absorb} by one quarter of the excitation count. Substituting this into the regional energy estimate gives, for every $Y\in\mathfrak h$,
\[
 \tfrac12\sqrt{\langle Y|\mathsf N_s|Y\rangle}
 \le\sqrt{C_dt_R(1+R)^d\langle Y|\mathsf G_s|Y\rangle}.
\]
Squaring gives $\mathsf G_s\ge\lambda_*\mathsf N_s$ with $\lambda_*=[4C_dt_R(1+R)^d]^{-1}$, and since $\mathsf N_s$ has gap one and kernel $\mathbb C\Omega_s$, this establishes~\eqref{eq:general-count-target}.

\subsection{Local comparison and the MLSI}\label{sec:comparison-mlsi}

To deduce the MLSI, we follow Chen, Ding and Lu~\cite[Sections~4 and~7]{CDL2026}, using the unitary flow of Section~\ref{sec:general-unitary} to transport the $L^2$ logarithmic Sobolev inequality from the product state at $s=0$ to $\sigma_s$. Specifically, we prove
\[
 D(Y^2\Vert\sigma_s)\le C_2\langle Y|\mathsf G_s|Y\rangle
 \qquad (Y=Y^*,\ \Tr Y^2=1),
\]
with $C_2$ independent of $s$ and the system size.

Take any Hermitian $Y_0$ with $\Tr Y_0^2=1$. The unitary of Section~\ref{sec:general-unitary} transports both the purified Gibbs state, $\mathsf U_s\Omega_0=\Omega_s$, and the test vector, $|Y_s\rangle=\mathsf U_s|Y_0\rangle$. By~\eqref{eq:general-count-target}, $\mathsf G_s\ge\lambda_*\mathsf N_s$, so it suffices to bound the entropy by the transported excitation count,
\begin{equation}\label{eq:sec5-entropy-target}
 D(Y_s^2\Vert\sigma_s)\le C\langle Y_s|\mathsf N_s|Y_s\rangle .
\end{equation}
At $s=0$ this is the product inequality~\eqref{e:all-product-entropy} of Lemma~\ref{lem:product-entropy} (applied with $b=b_{\rm path}$), with constant $C_{\rm prod}$. Since $\langle Y_s|\mathsf N_s|Y_s\rangle=\langle Y_0|\mathsf N_0|Y_0\rangle$,~\eqref{eq:sec5-entropy-target} follows from the differential bound
\begin{equation}\label{eq:sec5-transport-goal}
 \left|\frac{d}{ds}D(Y_s^2\Vert\sigma_s)\right|\le C_{\rm ent}\langle Y_s|\mathsf N_s|Y_s\rangle\,,
\end{equation}
where $C_{\rm ent}$ is independent of the volume. Indeed, integrating~\eqref{eq:sec5-transport-goal} from $0$ to $s$ yields~\eqref{eq:sec5-entropy-target} with $C=C_{\rm prod}+sC_{\rm ent}$, and combining with~\eqref{eq:general-count-target} yields the $L^2$ inequality with $C_2=(C_{\rm prod}+C_{\rm ent})/\lambda_*$ for $0\le s\le1$. Setting $Y=\sqrt\rho$ for any faithful state $\rho$ and invoking~\eqref{eq:gw-ep} (by KMS detailed balance of $\mathcal L_s$ with respect to $\sigma_s$) then gives $\operatorname{EP}(\rho)\ge\langle\sqrt\rho|\mathsf G_s|\sqrt\rho\rangle\ge D(\rho\Vert\sigma_s)/C_2$, i.e., the MLSI with rate $1/C_2$.

To establish~\eqref{eq:sec5-transport-goal}, we first bound the entropy derivative by quasi-local operators annihilating $\Omega_s$, and then control those operators by the excitation count $\langle Y_s|\mathsf N_s|Y_s\rangle$.

\paragraph{Locality of the entropy differential.}
Following~\cite[Eq.~(5.8) and Condition~6.3]{CDL2026}, for an operator $A$, a site $x$ and $p\ge0$, define the quasi-local norm centered at $x$ by
\[
 \|A\|_{p,x}=\inf_{\substack{A=\sum_{r\ge0}A_r\\ \operatorname{supp} A_r\subseteq B(x,r)}}
      \sum_{r\ge0}(1+r)^p\|A_r\|.
\]
For each interaction support $X$, let $x_X\in X$ be the site fixed in Section~\ref{sec:general-unitary}. For a family $\mathsf R=(\mathsf R_{s,X})$ with each $\mathsf R_{s,X}$ localized around $x_X$, define
\[
 M_p(\mathsf R)^2=\sup_{s,x}\sum_{X:x_X=x}\|\mathsf R_{s,X}\|_{p,x}^2 .
\]
\begin{lemma}[Quasi-local bound on the entropy differential]\label{lem:sec5-entropy-locality}
Fix $p>d+2$, as required by Lemma~\ref{lem:sec5-local-actions} below. There exist a positive measure $\varpi$ and two families of maps $\mathsf R_{s,X}(\omega)$ and $\mathsf S_{s,X}(\omega)$ such that
\[
 \left|\frac{d}{ds}D(Y_s^2\Vert\sigma_s)\right|
 \le \int
 \Big(\sum_X\|\mathsf R_{s,X}(\omega)|Y_s\rangle\|_2^2\Big)^{1/2}
 \Big(\sum_X\|\mathsf S_{s,X}(\omega)|Y_s\rangle\|_2^2\Big)^{1/2}\,d\varpi(\omega).
\]
Both families are quasi-local around $x_X$ and satisfy
\[
 \mathsf R_{s,X}(\omega)\Omega_s=\mathsf S_{s,X}(\omega)\Omega_s=0,
 \qquad
 \int M_p(\mathsf R(\omega))\,M_p(\mathsf S(\omega))\,d\varpi(\omega)\le C'_p
\]
with $C'_p$ independent of the volume.
\end{lemma}
The construction (Appendix~\ref{app:entropy-representation}, Lemma~\ref{lem:app-explicit-entropy}) applies the entropy derivative representation of~\cite[Lemma~C.3 and Appendix~C.2, Eqs.~(C.27)--(C.29)]{CDL2026} (stated as~\eqref{eq:cdl-identity}) to our regional updates and bounds the sum over scales uniformly in the volume.

\paragraph{Local comparison.}
It remains to control the squared actions of these operators on $Y_s$ by the excitation count.

\begin{lemma}[General local comparison]\label{lem:sec5-local-actions}
Let $p>d+2$. For any family $\mathsf R_{s,X}$ localized around $x_X$, possibly with an auxiliary output at its center, suppose $\mathsf R_{s,X}\Omega_s=0$ for every $s,X$. Write $M_p=M_p(\mathsf R)$. Then for every $s$ and $|Y\rangle\in\mathfrak h$,
\begin{equation}\label{eq:sec5-local-actions}
 \sum_X\|\mathsf R_{s,X}|Y\rangle\|_2^2\le C_p M_p^2\langle Y|\mathsf N_s|Y\rangle
 \le (C_p M_p^2/\lambda_*)\langle Y|\mathsf G_s|Y\rangle .
\end{equation}
The constant $C_p$ is independent of $s$, the volume and the number of operators at each site.
\end{lemma}
The proof (Appendix~\ref{app:local-comparison-proof}) conjugates the maps back to the product point, verifies the required locality bound for our flow and applies the argument of~\cite[Lemma~D.6]{CDL2026}; the second inequality then follows from~\eqref{eq:general-count-target}.

Fixing $p>d+2$ and applying Lemma~\ref{lem:sec5-local-actions} to both $\mathsf R(\omega)$ and $\mathsf S(\omega)$ in Lemma~\ref{lem:sec5-entropy-locality} gives
\[
 \left|\frac{d}{ds}D(Y_s^2\Vert\sigma_s)\right|
 \le C_p\langle Y_s|\mathsf N_s|Y_s\rangle
       \int M_p(\mathsf R(\omega))\,M_p(\mathsf S(\omega))\,d\varpi(\omega).
\]
By the integral bound in Lemma~\ref{lem:sec5-entropy-locality}, this establishes~\eqref{eq:sec5-transport-goal} with $C_{\rm ent}=C_pC'_p$, completing the proof of the MLSI.

\begin{proof}[Proof of Theorem~\ref{thm:general-slppl}]
Item~(i) is Lemma~\ref{lem:general-flow}. Item~(ii) follows from~\eqref{eq:general-count-target}. Item~(iii) is the MLSI just proved. In each step the radius $R$, the time $t_R$ and the remaining constants depend only on $d,q,a,b_{\rm path},M,\xi$, and so do $\lambda_*$ and $\alpha_*$. Finally, $\|K_s\|\le b_{\rm path}|\Lambda|$, so Proposition~\ref{prop:conversions}\ref{it:mlsi-mix} applies with $\mathcal B=|\Lambda|\log q+2b_{\rm path}|\Lambda|$ and gives the mixing-time bound.
\end{proof}

\section*{Acknowledgments}
The work of J.L. is supported in part by National Science Foundation via grant DMS-2309378. 
Z.D. gratefully acknowledges support from the NSF under Grant No.~CDS\&E-2552598.

\newpage
\appendix
\crefalias{section}{appendix}
\crefalias{subsection}{appendix}
\crefalias{subsubsection}{appendix}
\section{Mixing of the TFIM}\label{sec:tfim-framework}
In this appendix we prove the mixing-time bounds of Theorem~\ref{thm:intro-tfim} for the Gaussian CKG sampler. We use the path integral to express Gibbs expectations for the TFIM in terms of the space--time Ising measure. The role of this measure depends on the phase.
\begin{itemize}
\item \emph{Disordered phase (Appendix~\ref{sec:disordered}).}
For $d\ge2$ and $g>0$, we resample spin trajectories between a local observable and a distant quantum perturbation. Exponential decay of spin correlations then gives strong LPPL along the path from zero to the target coupling. Theorem~\ref{thm:general-slppl} yields $\tmix(1/4)=O(\log L)$.

\item \emph{Critical point in 2D (Appendices~\ref{sec:tfim-critical-outline} and~\ref{sec:tfim-critical-upper}).}
In the Fortuin--Kasteleyn (FK) representation, the correlation of two spins is the probability that they belong to the same cluster. We use correlations over distances of order $L$ to prove $\tmix(1/4)\ge cL^2/(\log L)^2$. For $g>0$, comparison with Glauber dynamics that resamples one spin trajectory at a time gives a polynomial upper bound.

\item \emph{Ordered phase in 2D (Appendix~\ref{sec:tfim-ordered-outline}).}
For $g>0$, we use FK clusters to show that a local change is exponentially unlikely to alter the sign of an observable distinguishing the two phases. This gives $\tmix(1/4)\ge e^{cL}$. The comparison on the whole lattice gives the matching upper bound $\tmix(1/4)\le e^{CL}$.
\end{itemize}

\paragraph{From the Gibbs trace to a space--time Ising measure.}
Let $Q=Q^{K',g}_{L,b}$ be the Hamiltonian in~\eqref{eq:tfim} with coupling $K'$ and transverse field $g\ge0$. For a region $D\subseteq\Lambda_L$, let $Q_D$ be the sum of the terms of $Q$ supported in $D$.
Start with the partition function $\Tr e^{-Q_D}$ of the TFIM restricted to $D$. The Lie-Trotter formula splits the exchange and transverse-field terms into $T$ steps of length $\delta=1/T$:
\begin{equation}\label{eqn:Trace_converge}
 \Tr e^{-Q_D}=\lim_{T\to\infty}\Tr M_\delta^T,\qquad
 M_\delta=e^{\delta K'\sum_{\langle x,y\rangle\subset D}Z_xZ_y}
           e^{\delta g\sum_{x\in D}X_x}.
\end{equation}
Here the bond sum uses the boundary condition of $Q$.
Inserting the resolution of the identity in the $Z$ basis between consecutive factors of $M_\delta^T$ writes $\Tr M_\delta^T$ as a sum over periodic paths $\omega=(\omega_{x,t})_{x\in D,\,t\in\Z_T}$ of spin configurations, the Suzuki--Trotter representation~\cite{Suzuki1976}. The exchange factor of $M_\delta$ is diagonal in this basis, and the transverse-field factor acts on each site through the single-spin matrix element
\[
 k(a,b):=\langle a|e^{\delta gX}|b\rangle
 =\begin{cases}\cosh(\delta g),&a=b,\\ \sinh(\delta g),&a\ne b.\end{cases}
\]
Every summand is positive for $g>0$, so dividing it by the trace gives its probability:
\begin{equation}\label{eqn:space-time-Ising}
 \mu_{D,T}(\omega)=\frac{1}{\Tr M_\delta^T}
 \prod_{t=0}^{T-1}\left[
 e^{\delta K'\sum_{\langle x,y\rangle\subset D}\omega_{x,t}\omega_{y,t}}
 \prod_{x\in D}k(\omega_{x,t},\omega_{x,t+1})\right],
 \qquad \omega\in\Omega_D:=\{\pm1\}^{D\times\Z_T}.
\end{equation}
The exponential couples neighbors in each time slice. The factor $k(a,b)$ couples consecutive slices at the same site. $k(a,b)$ is proportional to $e^{J_T ab}$ with $J_T=\tfrac12\log\coth(\delta g)$, giving the space-time Ising model~\cite{Suzuki1976}. This is the zero-field case of the Trotter-FK representation of Lemma~\ref{lem:trotter-fk} in Appendix~\ref{sec:fk-prelim}, which has the same temporal coupling $J_T$ and adds a ghost vertex for longitudinal fields.

At $g=0$ only trajectories constant in time have nonzero weight.
For all $g\ge0$, restricting the path sum to
$\omega_{\cdot,0}=z$ and applying the Lie-Trotter formula
as in~\eqref{eqn:Trace_converge} gives, on the full lattice,
\begin{equation}\label{eqn:space-time-Ising_limit}
 \mu_{\Lambda_L,T}(\omega_{\cdot,0}=z)
 =\frac{\langle z|M_\delta^T|z\rangle}{\Tr M_\delta^T}
 \xrightarrow[T\to\infty]{}
 \frac{\langle z|e^{-Q}|z\rangle}{\Tr e^{-Q}}
 =:\pi(z).
\end{equation}
Thus $\pi$ is the limiting distribution of a single time slice.

\subsection{Rapid mixing in the disordered phase}\label{sec:disordered}

Fix $g>0$ and increase the exchange coupling from $0$ to $K<K_*(g,d)$. The spins are independent at the start of this path, so Theorem~\ref{thm:general-slppl} will give rapid mixing once we prove strong LPPL uniformly along it.

We use the graph distance on $(\Lambda_L,E_{L,b})$ for $\dist$ and $\diam$, and write $C_d$ for constants depending only on $d$.~For convenience, we prove the following equivalent formulation
of strong LPPL~(\cref{def:intro-slppl}) in the proposition, which compares two arbitrary exterior perturbations.
The equivalence follows by setting $V_2=0$ in one direction
and applying the triangle inequality in the other.

\begin{proposition}[Exterior perturbations in the disordered phase]\label{prop:tfim-field}
Fix $d\ge2$, $g>0$, $0\le K<K_*(g,d)$ and $a>0$. There are constants $C_a,c>0$, depending only on $d,K,g,a$, with the following property. Let $L\geq1$, $b\in\{\mathrm{free},\mathrm{per}\}$, $K'\in[0,K]$ and $Q=Q^{K',g}_{L,b}$. Let $A\subseteq\Lambda_L$ with $\diam(A)\le a$, let $r\ge1$, and let $V_1,V_2$ be Hermitian operators supported in $\{y\in\Lambda_L:\dist(y,A)\ge r\}$. Then
\begin{equation}\label{eq:tfim-field}
 \|(\sigma_{Q+V_1})_A-(\sigma_{Q+V_2})_A\|_1\le C_a e^{-cr}.
\end{equation}
\end{proposition}

To prove~\eqref{eq:tfim-field}, we must show that changing the Hamiltonian far from $A$ has little effect on the expectation of any observable on $A$.~We express the perturbed Gibbs expectation in terms of the
unperturbed space-time Ising measure defined in~\eqref{eqn:space-time-Ising}. Tracing out the spins
in $A$ represents the observable as a function of the trajectories
adjacent to $A$. Similarly, tracing out the exterior region
represents the perturbation as a weight depending only on the
trajectories at the outer boundary of the buffer.
It therefore remains to show that the influence of this exterior
weight on the local expectation decays exponentially with the
width of the buffer.

For $1\le r\le2$ the trace norm on the left of~\eqref{eq:tfim-field} is at most $2$, so we may take $r>2$ in the path representation. Fix a Hermitian perturbation $V$ at distance at least $r$ from $A$.

\paragraph{The Gibbs trace with a distant perturbation.}
We first compute $\Tr e^{-(Q+V)}$ to see how the perturbation changes the path weights above. Since $V$ acts outside $U=\{x:\operatorname{dist}(x,A)<r\}$, we can still expand the spins in $U$ in the $Z$ basis and leave the trace over $U^c$ until the end. Split off the transverse field $gX_U=g\sum_{x\in U}X_x$ in the Trotter formula:
\[
 \Tr e^{-(Q+V)}
 =\lim_{T\to\infty}\Tr\!\left[
   \left(\underbrace{e^{\delta[-(Q+V)-gX_U]}e^{\delta gX_U}}_{M_{\delta,V}}\right)^T\right].
\]
Evaluate the trace first in the basis on $U$ and insert $\sum_s |s\rangle\langle s|\otimes I_{U^c}=I$ between successive factors. At fixed $T$ this gives
\[
\begin{aligned}
 \Tr M_{\delta,V}^T
 &=\sum_{s_0}\Tr_{U^c}\langle s_0|M_{\delta,V}^T|s_0\rangle=\sum_{s_0,\ldots,s_{T-1}}\Tr_{U^c}\!\left[
 \langle s_0|M_{\delta,V}|s_1\rangle\cdots
 \langle s_{T-1}|M_{\delta,V}|s_0\rangle\right].
\end{aligned}
\]
Each matrix element here still acts on $U^c$. To compute it, consider the first exponent, $\hat D_V:=-(Q+V)-gX_U$. Only $Z$ operators and identities act on $U$ in $\hat D_V$. For a fixed configuration $s$, an internal bond gives $s_xs_y I$ and a crossing bond gives $s_xZ_y$. Thus
\[
\begin{aligned}
 \langle s|\hat D_V|b\rangle
 &=\mathbf 1_{\{s=b\}}D_V(s),\\
 D_V(s)&=H_U(s)I-Q_{U^c}-V+
 K'\!\!\sum_{\substack{\langle x,y\rangle\\x\in U,\,y\in U^c}}s_xZ_y ,
 \qquad H_U(s)=K'\!\sum_{\langle x,y\rangle\subset U}s_xs_y ,
\end{aligned}
\]
where $\mathbf 1_{\{s=b\}}$ is the indicator of $s=b$ and
$Q_{U^c}$ contains the terms of $Q$ entirely in the exterior. Exponentiating each diagonal block and inserting the basis between the two exponentials now yields
\[
\begin{aligned}
 \langle s|M_{\delta,V}|s'\rangle
 &=\sum_b\langle s|e^{\delta\hat D_V}|b\rangle
             \langle b|e^{\delta gX_U}|s'\rangle\\
 &=\sum_b\mathbf 1_{\{s=b\}}e^{\delta D_V(s)}
                  \prod_{x\in U}k(b_x,s'_x)
 =e^{\delta D_V(s)}\prod_{x\in U}k(s_x,s'_x).
\end{aligned}
\]
Substitute this into the trace, write $\omega_t=s_t$ with $\omega_T=\omega_0$, and pull the scalar $e^{\delta H_U(\omega_t)}$ out of each exterior matrix:
\[
\begin{aligned}
 \Tr M_{\delta,V}^T
 &=\sum_{\omega\in\Omega_U}
 \left(\prod_t\prod_{x\in U}k(\omega_{x,t},\omega_{x,t+1})\right)
 \Tr_{U^c}\!\left[\prod_t e^{\delta D_V(\omega_t)}\right]\\
 &=\sum_{\omega\in\Omega_U}
 \underbrace{\prod_t\left[e^{\delta H_U(\omega_t)}
       \prod_{x\in U}k(\omega_{x,t},\omega_{x,t+1})\right]}_{\text{unperturbed space-time Ising weight}}
 \underbrace{\Tr_{U^c}\!\left[\prod_t
 e^{\delta(D_V(\omega_t)-H_U(\omega_t)I)}\right]}_{B_{V,T}(\omega)}\\
 &:=\sum_{\omega\in\Omega_U}m_V(\omega).
\end{aligned}
\]
Here, $B_{V,T}(\omega)$ depends only on the trajectories at sites of $U$ adjacent to $U^c$. This formula helps us separate the contributions of the unperturbed space-time Ising weight and the exterior factor.

The above formula also helps to express perturbed quantum Gibbs expectations using the unperturbed classical space–time Ising measure. By cyclicity, $\Tr M_{\delta,V}^T=\Tr[(e^{\delta gX_U/2}e^{\delta\hat D_V}e^{\delta gX_U/2})^T]>0$. Products in $t$ are ordered from $0$ to $T-1$. Set $Z_V:=\sum_{\omega\in\Omega_U}m_V(\omega)$. Although the weights $m_V(\omega)$ can be complex, for any $F\colon\Omega_U\to\mathbb C$ we can still define the `expectation' of $F$ by
\begin{equation}\label{eqn:Phi_V}
 \Phi_V^{(T)}(F):=\frac{\sum_\omega m_V(\omega)F(\omega)}{Z_V}
 =\frac{\mathbb E_{\mu_{U,T}}[B_{V,T}F]}{\mathbb E_{\mu_{U,T}}[B_{V,T}]} .
\end{equation}
Here, $\mu_{U,T}$ is the unperturbed space-time Ising measure defined in~\eqref{eqn:space-time-Ising}.


\paragraph{The Gibbs expectation of a local observable.}
We now compute the expectation that enters strong LPPL. For an observable $O$ on $A$ the Trotter limit gives
\[
 \Tr[(O\otimes I)\sigma_{Q+V}]
 =\lim_{T\to\infty}\frac{\Tr[(O\otimes I)M_{\delta,V}^T]}{Z_V}=\lim_{T\to\infty}\frac{\Tr[(O\otimes I)M_{\delta,V}^T]}{\sum_{\omega\in\Omega_U}m_V(\omega)}.
\]
To see what $O$ changes in the numerator, expand the trace on $U'=U\setminus A$ first. Inserting $\sum_s|s\rangle\langle s|=I_{U'}$ between the steps gives
\[
\begin{aligned}
 \Tr[(O\otimes I)M_{\delta,V}^T]
 &=\sum_{s_0}\Tr_{A,U^c}\!\left[(O\otimes I_{U^c})
             \langle s_0|M_{\delta,V}^T|s_0\rangle\right]\\
 &=\sum_{s_0,\ldots,s_{T-1}}\Tr_{A,U^c}\!\left[(O\otimes I_{U^c})
       \prod_{t=0}^{T-1}\langle s_t|M_{\delta,V}|s_{t+1}\rangle\right],
 \qquad s_T=s_0 .
\end{aligned}
\]
Fix $\omega'_t=s_t$ on $U'$. Inserting $I_A=\sum_a|a\rangle\langle a|$ gives
\[
\begin{aligned}
 &\Tr_{A,U^c}\!\left[(O\otimes I_{U^c})
               \prod_t\langle s_t|M_{\delta,V}|s_{t+1}\rangle\right]\\
 &\quad=\sum_{a,b}\langle a|O|b\rangle\,\Tr_{U^c}\!\left[
       \langle b|\Big(\prod_t\langle s_t|M_{\delta,V}|s_{t+1}\rangle\Big)|a\rangle\right]\\
 &\quad=\sum_{a,b}\langle a|O|b\rangle
       \sum_{\substack{b_1,\ldots,b_{T-1}\\ b_0=b,\,b_T=a}}
       \Tr_{U^c}\!\left[\prod_t
       \langle b_t,s_t|M_{\delta,V}|b_{t+1},s_{t+1}\rangle\right].
\end{aligned}
\]
Write $\eta_t=s_t|_{\partial_{\rm out}A}$, where $\partial_{\rm out}A$ consists of the sites outside $A$ adjacent to $A$. Since $r>2$, these sites lie in $U'$. Splitting the bonds inside $U$ according to whether they meet $A$ gives
\[
 H_U(b_t,s_t)=H_{U'}(s_t)+
 \underbrace{K'\!\sum_{\langle x,y\rangle\subset A}b_{x,t}b_{y,t}
 +K'\!\!\sum_{\substack{\langle x,y\rangle\\x\in A,\,y\notin A}}
 b_{x,t}\eta_{y,t}}_{H_A^{\eta_t}(b_t)} .
\]
Substitute this split into the one-step matrix element above. For each fixed path on $A$,
\[
\begin{aligned}
 &\Tr_{U^c}\!\left[\prod_t
       \langle b_t,s_t|M_{\delta,V}|b_{t+1},s_{t+1}\rangle\right]\\
 &\quad=
 \underbrace{B_{V,T}(\omega')\prod_t\left[e^{\delta H_{U'}(s_t)}
       \prod_{x\in U'}k(s_{x,t},s_{x,t+1})\right]}_{c_V(\omega')}
 \prod_t\left[e^{\delta H_A^{\eta_t}(b_t)}
        \prod_{x\in A}k(b_{x,t},b_{x,t+1})\right].
\end{aligned}
\]
The factor $c_V(\omega')$ depends only on the fixed path. With $X_A=\sum_{x\in A}X_x$, we have
\[
 \prod_{x\in A}k(b_{x,t},b_{x,t+1})
 =\langle b_t|e^{\delta gX_A}|b_{t+1}\rangle .
\]
Summing over the intermediate configurations on $A$ therefore gives
\begin{equation}\label{eq:tfim-path-W}
\begin{aligned}
 &\sum_{\substack{b_1,\ldots,b_{T-1}\\ b_0=b,\,b_T=a}}
 \prod_t\left[e^{\delta H_A^{\eta_t}(b_t)}
        \prod_{x\in A}k(b_{x,t},b_{x,t+1})\right]\\
 &\quad=\sum_{b_1,\ldots,b_{T-1}}\prod_t
 \langle b_t|e^{\delta H_A^{\eta_t}(Z)}e^{\delta gX_A}|b_{t+1}\rangle
 =\langle b|\underbrace{\prod_t
 (e^{\delta H_A^{\eta_t}(Z)}e^{\delta gX_A})}_{W_A(\eta)}|a\rangle .
\end{aligned}
\end{equation}
Substituting back into the numerator yields
\[
 \Tr[(O\otimes I)M_{\delta,V}^T]
 =\sum_{\omega'}c_V(\omega')\sum_{a,b}\langle a|O|b\rangle
                      \langle b|W_A(\eta)|a\rangle
 =\sum_{\omega'}c_V(\omega')\Tr_A(OW_A(\eta)).
\]
Here, we separate the dependence on the local observable $O$ from the dependence on the distant perturbation $V$.

For $O=I$, $\langle a|I|b\rangle=\mathbf 1_{\{a=b\}}$ closes the path on $A$. Thus $c_V(\omega')\Tr_A W_A(\eta)=\sum_{\omega_A}m_V(\omega_A\vee\omega')$, the total weight of all periodic paths extending $\omega'$. Here $\vee$ joins the two paths. For general $O$, multiply and divide by $\Tr_A W_A(\eta)>0$ in each summand to obtain
\begin{equation}\label{eq:tfim-path-f}
\begin{aligned}
 \frac{\Tr[(O\otimes I)M_{\delta,V}^T]}{Z_V}
 &=\frac{1}{Z_V}\sum_{\omega'}
    \underbrace{\frac{\Tr_A(OW_A(\eta))}{\Tr_A W_A(\eta)}}_{f_O(\eta)}
    \sum_{\omega_A}m_V(\omega_A\vee\omega')=\Phi_V^{(T)}(f_O)\,,
\end{aligned}
\end{equation}
where we use~\eqref{eqn:Phi_V} in the last equality. The sum over $\omega'$ includes all neighbor trajectories $\eta$. The same $f_O$ occurs for both exterior perturbations because $W_A$ uses only these neighbors. Subtracting the two expectations therefore gives
\begin{equation}\label{eq:tfim-path-difference}
 \Tr[(O\otimes I)(\sigma_{Q+V_1}-\sigma_{Q+V_2})]
 =\lim_{T\to\infty}\big(\Phi_{V_1}^{(T)}-\Phi_{V_2}^{(T)}\big)(f_O).
\end{equation}

For $Y\subseteq U$, let $\omega_Y$ denote the restriction of $\omega$ to $Y\times\Z_T$ and define
\[
 \mathcal F_Y
 :=\bigl\{F:\Omega_U\to[-1,1]\;\big|\;
 F(\omega)=F(\omega')\ \text{whenever }\omega_Y=\omega'_Y\bigr\}.
\]
Thus $\mathcal F_{\partial_{\rm out} A}$ consists of the bounded functions in this definition that depend only on the trajectories at the sites outside $A$ adjacent to $A$. The following lemma reduces strong LPPL to bounding the difference of the two path functionals on this class.

\begin{lemma}[Path representation of local observables]\label{lem:dis-path}
Let $\Xi^{(T)}(F):=\Phi_{V_1}^{(T)}(F)-\Phi_{V_2}^{(T)}(F)$ and let $e_A$ denote the number of edges in $E_{L,b}$ with at least one endpoint in $A$. Then
\[
 \|(\sigma_{Q+V_1})_A-(\sigma_{Q+V_2})_A\|_1
 \le 2e^{2K'e_A+g|A|}\,\liminf_{T\to\infty}\,
 \sup_{F\in\mathcal F_{\partial_{\rm out} A}}|\Xi^{(T)}(F)|.
\]
\end{lemma}
The proof bounds the function $f_O$ of~\eqref{eq:tfim-path-f} uniformly in $T$ and uses trace-norm duality. It is given in Appendix~\ref{app:dis-path}.

Since $e_A\le 2d|A|$ and $A$ has bounded diameter, the prefactor is independent of $r$. By~\cref{lem:dis-path}, it suffices to bound
the influence of exterior perturbations on the expectations
of bounded functions of the trajectories on
$\partial_{\rm out}A$. We establish this bound below.

\begin{lemma}[Influence of the exterior on local trajectories]\label{lem:dis-path-influence}
With $A,U$ as above, there are $c,C_a>0$ and an integer $m\ge1$ such that, for all sufficiently large multiples $T$ of $m$ and all Hermitian perturbations $V_1,V_2$ supported in $U^c=\{x\in\Lambda_L:\operatorname{dist}(x,A)\ge r\}$,
\[
 \sup_{F\in\mathcal F_{\partial_{\rm out} A}}
 \big|\Phi_{V_1}^{(T)}(F)-\Phi_{V_2}^{(T)}(F)\big|\le C_a e^{-cr}.
\]
The constants are uniform over $0\le K'\le K$, the volume, and both exterior perturbations. The threshold for $T$ may depend on the volume and $K'$.
\end{lemma}

We use the same resampling inside the buffer for both perturbations. Exponential decay of spin correlations lets us reduce $F$ to a common constant with probability $1-O(e^{-cr})$. This constant cancels, and Appendices~\ref{sec:dis-single}--\ref{app:dis-influence} bound the remaining contribution even for complex exterior weights.

Restricting to multiples of $m$ can only increase the $\liminf$ in Lemma~\ref{lem:dis-path}. Lemma~\ref{lem:dis-path-influence} therefore gives
\[
 \|(\sigma_{Q+V_1})_A-(\sigma_{Q+V_2})_A\|_1
 \le 2e^{2K'e_A+g|A|} C_a e^{-cr}\le C'_a e^{-cr}.
\]
This proves Proposition~\ref{prop:tfim-field}. Taking $V_2=0$ gives strong LPPL uniformly in $0\le K'\le K$. For the distance in Definition~\ref{def:intro-slppl}, replace $a$ by $da$ in~\eqref{eq:tfim-field} since $\dist_\infty\le d_{\rm gr}\le d\,\dist_\infty$. This proves Theorem~\ref{thm:tfim-disordered-slppl}. Theorem~\ref{thm:general-slppl} now gives the MLSI and rapid mixing in Theorem~\ref{thm:intro-tfim}\ref{it:intro-tfim-disordered}.

\subsection{Critical slowing down in two dimensions}\label{sec:tfim-critical-outline}

For the rest of this appendix take $d=2$, $K'=K$ and $V=0$, and write $K_*(g)=K_*(g,2)$ and $\sigma=e^{-Q}/\Tr e^{-Q}$. We first prove the lower bound at $K=K_*(g)$ for $g\ge0$. Following~\cite{MSW2025Ising}, we compare a lower bound on the correlation of two distant spins with the upper bound imposed by the CKG spectral gap.

\paragraph{The FK representation.}
We use the same representation for the lower bounds at criticality and in the ordered phase. It groups spins into clusters so that we can read off both two-point correlations and the signs of block magnetizations from the clusters. For $T\ge3$, let $G_T=(V_T,E_T)$ be the space--time graph
with vertex set $V_T=\Lambda_L\times\Z_T$, where $\mathbb Z_T=\mathbb Z/T\mathbb Z$.
The edge set $E_T$ consists of two types of edges:
\begin{enumerate}
  \item Spatial edges $\{(x,t),(y,t)\}$ with
  $\{x,y\}\in E_{L,b}$ and $t\in\Z_T$.
  \item Temporal edges $\{(x,t),(x,t+1)\}$ with
  $x\in\Lambda_L$ and $t\in\Z_T$.
\end{enumerate}
For $g>0$, sample a spin configuration
$\omega\sim\mu_{\Lambda_L,T}$.
Conditional on $\omega$, sample an edge configuration
$\eta\in\{0,1\}^{E_T}$ independently over edges according to
\[
 \PP_T(\eta_e=1\mid\omega)
 =(1-e^{-2J_e})\one_{\{\omega_u=\omega_v\}},
 \qquad e=\{u,v\}\in E_T.
\]
Here $\PP_T$ is the joint law of spins and edges, with $J_e=K/T$ on spatial edges and $J_e=J_T=\tfrac12\log\coth(g/T)$ on temporal edges.
We call an edge $e$ \emph{open} if $\eta_e=1$ and \emph{closed} if $\eta_e=0$.
The connected components of the graph $(V_T,\{e\in E_T:\eta_e=1\})$ are the Fortuin--Kasteleyn (FK) clusters.
Since an edge can be open only when its endpoints have the same spin, all spins in each cluster agree.
At $g=0$ the trajectories are constant and the construction takes place on the spatial lattice.

Since there is no longitudinal field, conditional on $\eta$ the clusters have independent spins, each uniform on $\{\pm1\}$~\cite[Chapter~1]{Grimmett2006}.
For $u,v\in V_T$, write $u\leftrightarrow v$ if an open path connects $u$ and $v$.
If $u$ and $v$ belong to the same cluster, then $\omega_u\omega_v=1$.
Otherwise, their spins are independent and each has mean zero. Thus
\[
 \EE_{\PP_T}[\omega_u\omega_v\mid\eta]=\one_{\{u\leftrightarrow v\}}.
\]
Averaging over the edge marginal $\phi_T$ of $\PP_T$ gives $\EE_{\mu_{\Lambda_L,T}}[\omega_u\omega_v]=\phi_T(u\leftrightarrow v)$.
Taking $u=(x,0)$ and $v=(y,0)$ and using the convergence of the time-zero marginal in~\eqref{eqn:space-time-Ising_limit}, we obtain for $g>0$
\[
\begin{aligned}
 \Tr(\sigma Z_xZ_y)=\lim_{T\to\infty}\EE_{\mu_{\Lambda_L,T}}[\omega_{x,0}\omega_{y,0}]=\lim_{T\to\infty}\phi_T\big((x,0)\leftrightarrow(y,0)\big).
\end{aligned}
\]

\paragraph{Lower bound on the correlation.}
At criticality we need just one pair of distant sites with a sufficiently large probability of belonging to the same cluster.

\begin{proposition}[Longitudinal correlations at criticality]\label{prop:signal}
At $K=K_*(g)$, for every $L\ge8$ and either free or periodic boundary conditions, there are $x,y\in\Lambda_L$ with
\[
 d_{\rm gr}(x,y)\ge L/8,\qquad
 \Tr(\sigma Z_xZ_y)\ge c_*/L,\qquad c_*=(8K_*(g)e^{2g})^{-1}>0,
\]
where $d_{\rm gr}$ is the graph distance.
\end{proposition}

The key is to approach $K_*(g)$ from the ordered phase, where the spontaneous magnetization is positive.
To find the two spins, consider two boxes $B\subset B_R$ centered at $x$.
Let $Q_{B_R}$ be the TFIM Hamiltonian~\eqref{eq:tfim} on $B_R$ with free boundary conditions.
We apply a weak longitudinal field of strength $v>0$ on $W=B_R\setminus B$.
The resulting Hamiltonian is
\[
 Q_{B_R}^{W,v}=Q_{B_R}-v\sum_{z\in W} Z_z.
\]
Write $P(u)=\langle Z_u\rangle_{B_R}^{W,v}$ for the magnetization at site $u$ in this Gibbs state.
Since the field acts only outside $B$, its influence on $x$ must pass through a bond leaving $B$.
The Simon--Lieb inequality bounds the magnetization at $x$ by a sum over such bonds,
\[
 P(x)\le K\sum_{\substack{y\in B,\,z\notin B\\y\sim z}}
 \overline C_{x,y}^{B}\,P(z),
 \qquad
 \overline C_{x,y}^{B}:=\int_0^1\langle Z_x(u)Z_y\rangle_B\,du .
\]
Here $Z_x(u)=e^{uQ_B}Z_xe^{-uQ_B}$, and the correlation in the free box $B$ is computed at zero longitudinal field.

Restoring the field on $B$ changes the magnetization by at most $e^{2v|B|}-1$, uniformly in $R$. Keeping $B$ fixed, let $R\to\infty$ and then $v\downarrow0$. This gives
\[
 m^*(K,g)\le K\,m^*(K,g)
 \sum_{\substack{y\in B,\,z\notin B\\y\sim z}}\overline C_{x,y}^{B}.
\]
In the ordered phase the spontaneous magnetization $m^*(K,g)$ of Definition~\ref{def:Kstar} is positive, so we can divide both sides by it.
In the FK representation the probability that all temporal bonds at $y$ are open is at least $e^{-2g}$. On this event a connection to $y$ at any time gives a connection to $y$ at time zero. Positive association therefore gives $\overline C_{x,y}^{B}\le e^{2g}\langle Z_xZ_y\rangle_B$, and hence
\[
 1\le K e^{2g}\sum_{\substack{y\in B,\,z\notin B\\y\sim z}}\langle Z_x Z_y\rangle_B ,
\]
where only finite-volume correlations remain. By continuity in $K$ the bound holds at $K_*(g)$ even if the spontaneous magnetization vanishes there.

Take $B$ to be the square of radius $r=\lfloor L/4\rfloor$ centered at $x$. There are $4(2r+1)$ bonds leaving $B$. At least one interior endpoint $y$ therefore satisfies
\[
 \langle Z_xZ_y\rangle_B\ge\frac{1}{4(2r+1)K_*(g)e^{2g}}\ge\frac{c_*}{L}.
\]
We can embed $B$ in $\Lambda_L$ with $d_{\rm gr}(x,y)\ge L/8$. Adding the remaining bonds only increases this correlation. Appendix~\ref{app:critical-static} gives the proof.

\paragraph{Upper bound on the correlation.}
To determine how fast the spectral gap must close, we need the dependence of the correlation length on $\lambda_L$.

\begin{theorem}[Longitudinal correlation length and the spectral gap]\label{thm:sqrt-clustering}
For every $K,g\ge0$ there are $C,a>0$ such that for all $L\ge3$, both boundary conditions and all $x,y\in\Lambda_L$,
\[
 |\Tr(\sigma Z_xZ_y)|\le C\exp\!\big[-a\,d_{\rm gr}(x,y)\min\{\sqrt{\lambda_L},1\}\big].
\]
\end{theorem}

The proof combines two estimates. Write
$A=\mathsf L_{Z_x}\Omega$, $Y=\mathsf L_{Z_y}\Omega$,
and $r=d_{\rm gr}(x,y)$, so that
$\Tr(\sigma Z_xZ_y)=\langle A,Y\rangle$.
By spin-flip symmetry,
$\langle\Omega,Y\rangle=\Tr(\sigma Z_y)=0$. First, the spectral gap allows us to approximate the projection
onto $\Omega$ by a degree-$m$ Chebyshev polynomial $P_m$
in $e^{-\mathsf G}$. Since $Y$ is orthogonal to $\Omega$,
this gives
\[
 |\langle A,P_m(e^{-\mathsf G})Y\rangle|
 \le 2e^{-cm\min\{\sqrt{\lambda_L},1\}}.
\]
Second, locality of the CKG heat semigroup ensures that,
for $m$ a sufficiently small multiple of $r$,
\[
 |\langle A,Y\rangle-
 \langle A,P_m(e^{-\mathsf G})Y\rangle|
 \le Ce^{-c'r}.
\]
Thus the filtered correlation is both small and close to the
original correlation. Combining these two estimates by the
triangle inequality gives the stated bound.
See Appendix~\ref{app:critical-clustering} for the full proof.

For the pair in Proposition~\ref{prop:signal}, the two inequalities give
\[
 \frac{c_*}{L}\le C e^{-aL\min\{\sqrt{\lambda_L},1\}/8}
 \quad\Longrightarrow\quad
 \lambda_L\le C'\frac{\log^2(L+2)}{L^2}.
\]
Since $\tmix(1/4)\ge(\log 2)/\lambda_L$, this gives the critical mixing-time lower bound of Theorem~\ref{thm:intro-tfim}\ref{it:intro-tfim-critical}.

\subsection{Polynomial mixing at criticality by comparison with Glauber dynamics}\label{sec:tfim-critical-upper}

At criticality the gap closes. If a path from an on-site Hamiltonian to this critical point satisfied the hypotheses of Theorem~\ref{thm:general-slppl}, the gap would be bounded below uniformly in $L$. For the upper bound at criticality we instead compare the CKG sampler with Glauber dynamics for the space--time Ising measure. We will show that a polynomial relaxation time for this classical dynamics suffices, and then prove the required classical bound. Throughout this subsection $g>0$ and $K=K_*(g)$.

\subsubsection{Glauber dynamics on spin trajectories}\label{sec:rod-heat-bath}

Recall that the path integral in~\eqref{eqn:space-time-Ising} gives a classical Ising model on $T$ time slices. Take $D=\Lambda_L$ with $N=L^2$ sites and $\delta=1/T$. Grouping the factors $k$ by spatial site gives
\[
 \mu_{\Lambda_L,T}(\omega)\ \propto\
 \prod_{x\in\Lambda_L}\prod_{n=0}^{T-1} k(\omega_{x,n},\omega_{x,n+1})
 \exp\!\left(K\sum_{\{x,y\}\in E_{L,b}}\delta\sum_{n=0}^{T-1}
                      \omega_{x,n}\omega_{y,n}\right),
 \qquad \omega_{x,T}=\omega_{x,0}.
\]
Set $\omega_x(t)=\omega_{x,n}$ for $n/T\le t<(n+1)/T$ and $\omega_x(1)=\omega_x(0)$. As $T\to\infty$ at fixed $L,K,g$, the law of these paths converges weakly to
\begin{equation}\label{eq:rod-measure}
 \pi_{\rm traj}(d\omega)=\frac{1}{Z_{\rm traj}}
 \exp\!\left(K\sum_{\{x,y\}\in E_{L,b}}\int_0^1\omega_x(t)\omega_y(t)\,dt\right)
 \prod_{x\in\Lambda_L}\nu_g(d\omega_x).
\end{equation}
Here $\omega=(\omega_x)_{x\in\Lambda_L}$ consists of periodic, right-continuous spin trajectories with values in $\{\pm1\}$. Each bond in $E_{L,b}$ is counted once, and $Z_{\rm traj}=\Tr(e^{-Q})/(2\cosh g)^N$ for $Q=Q^{K,g}_{L,b}$. For a uniform sign $\varepsilon\in\{\pm1\}$ and an independent Poisson process $N_g$ of rate $g$ starting at zero, the single-site law is
\[
 \nu_g=\operatorname{Law}\!\left(
   \big(\varepsilon(-1)^{N_g(t)}\big)_{0\le t\le1}
   \,\middle|\, N_g(1)\in2\Z\right).
\]

In~\eqref{eq:rod-measure} the variable at $x$ is the entire trajectory $\omega_x$. At rate one, site $x$ keeps $\omega_{-x}=(\omega_y)_{y\ne x}$ fixed and draws a new trajectory $\eta$ from
\[
 \pi_{\rm traj}(d\eta\mid\omega_{-x})\ \propto\
 \exp\!\left(K\int_0^1\eta(t)\sum_{y\sim x}\omega_y(t)\,dt\right)\nu_g(d\eta).
\]
Only the neighboring trajectories enter this update. With expectations and variances taken under $\pi_{\rm traj}$, the generator and spectral gap of this \emph{trajectory heat bath} are
\begin{equation}\label{eq:traj-gap-definition}
 \mathcal L_{\rm traj}F=\sum_x\big(\EE[F\mid\omega_{-x}]-F\big),
 \qquad
 \lambda_{\rm traj}
 =\inf_{\substack{F\in L^2(\pi_{\rm traj})\\\Var(F)>0}}
   \frac{\sum_x\EE\Var(F\mid\omega_{-x})}{\Var(F)} .
\end{equation}

The following comparison reduces the mixing-time upper bound to a lower bound on $\lambda_{\rm traj}$.

\begin{theorem}[Comparison with the trajectory heat bath]\label{thm:critical-comparison}
Fix $g>0$ and $K=K_*(g,2)$. The spectral gap $\lambda_L$ of the Gaussian CKG sampler satisfies
\begin{equation}\label{eq:rod-gap-comparison-overview}
 \boxed{\displaystyle
 \lambda_L\ge c\left(\frac{\min\{1,\lambda_{\rm traj}\}}{N+2}\right)^C}
\end{equation}
for all $L\ge1$ with free boundary conditions and all $L\ge3$ with periodic boundary conditions. The constants $c,C>0$ depend only on $g$.
\end{theorem}

\subsubsection{Matching the variances}\label{sec:rod-gap-comparison}

The CKG variational formula in Definition~\ref{def:gap} involves a matrix $Y$. To use~\eqref{eq:traj-gap-definition}, we need a function of the trajectories with the same variance. Write $S=\sqrt{\sigma}$. Measuring both copies of the purification $|S\rangle$ in the $Z$ basis gives a pair $(y,z)$ with probability $S_{yz}^2$. The same pair occurs on two time slices of a single trajectory configuration. Cutting the time circle at $0$ and $1/2$ gives
\begin{equation}\label{eq:rod-pair}
 \pi_{\rm traj}\big(\omega(1/2)=y,\ \omega(0)=z\big)
 =\frac{\langle y|e^{-Q/2}|z\rangle\langle z|e^{-Q/2}|y\rangle}
        {\Tr e^{-Q}}=S_{yz}^2 .
\end{equation}
Appendix~\ref{cu-sec:paths} proves this identity and the limit in~\eqref{eq:rod-measure}.
Since $g>0$, every pair of configurations can be joined by spin flips in time $1/2$, so $S_{yz}>0$. For $y=\omega(1/2)$ and $z=\omega(0)$, set $f_Y(\omega)=Y_{yz}/S_{yz}$. Then $f_S=1$ and
\[
 \Var(f_Y)=\sum_{y,z}S_{yz}^2\left|\frac{Y_{yz}}{S_{yz}}\right|^2
 -\left|\sum_{y,z}S_{yz}Y_{yz}\right|^2
 =\|Y\|_2^2-|\langle S,Y\rangle_{\rm HS}|^2 .
\]
This is the squared distance from $Y$ to the span of $S$, the denominator in the CKG variational formula after centering. The trajectory Poincar\'e inequality now gives
\[
 \lambda_{\rm traj}\big(\|Y\|_2^2-|\langle S,Y\rangle_{\rm HS}|^2\big)
 \le \sum_x\EE\Var(f_Y\mid\omega_{-x}).
\]
We need to control the right-hand side by the CKG energy.

\begin{remark}[Why use trajectories?]\label{rem:rod-pair-difficulty}
One could apply the same change of variables directly to the CKG evolution. For pairs of configurations $a,b$, writing $Y_a=S_a f(a)$ and using $\mathsf G|S\rangle=0$ gives
\[
 -\frac{(\mathsf G|Y\rangle)_a}{S_a}
 =\sum_{b\ne a}\left(-\mathsf G_{ab}\frac{S_b}{S_a}\right)\big(f(b)-f(a)\big).
\]
The coefficients need not be nonnegative, and even a single spin flip can give a ratio depending on distant spins. The trajectory heat bath has the same two-slice marginal and uses only neighboring trajectories in each update.
\end{remark}

\subsubsection{Controlling the effect of one update}

Resampling $\omega_x$ changes at most $y_x$ and $z_x$ in $f_Y$. Write $y^x$ for $y$ with the spin at $x$ flipped. For the first of the two spins,
\[
 S_{y^x z}\big(f_Y(y^x,z)-f_Y(y,z)\big)
 =Y_{y^x z}-\frac{S_{y^x z}}{S_{yz}}Y_{yz}.
\]
Squaring and summing over $y,z$ gives the mean squared change under~\eqref{eq:rod-pair}, by exchanging $y$ and $y^x$. Flipping $z_x$ gives the same cost for Hermitian $Y$. Each of the four values of $(y_x,z_x)$ has conditional probability bounded below for fixed $g>0$, and two flips suffice to connect any pair of values. We can therefore bound the conditional variance by controlling these differences.

\begin{lemma}[Effect of resampling one trajectory]\label{lem:one-update}
Under the assumptions of Theorem~\ref{thm:critical-comparison}, there are constants $c,C>0$ and integers $p\ge2$ (even), $r_0\ge1$ depending only on $g$ such that, for every $Y\ge0$ with $\|Y\|_2=1$, every site $x$, and every integer $r_0\le r<L/6$,
\[
 \big(\EE\Var(f_Y\mid\omega_{-x})\big)^{1/2}
 \le C e^{Cr}\langle Y|\mathsf G|Y\rangle^{1/p}+C e^{-cr}.
\]
\end{lemma}

The first term measures the cost of replacing $Y$ locally in a square of radius $r$ around $x$. The second bounds the influence of spins outside the square.
\begin{itemize}
\item \emph{Inside the square.}
Write $R=(Y^2)^{1/p}$, so that $Y=R^{p/2}$. If $Y=S$, then $Re^{Q/p}$ is a scalar. When the CKG energy is small, we can recover this property inside the square $D$ by replacing $R$ with a matrix $R'$ satisfying
\[
 R'e^{Q/p}=I_D\otimes T_{D^c},\qquad
 \|R-R'\|_p\le Ce^{Cr}\langle Y|\mathsf G|Y\rangle^{1/p}.
\]
Here $\|\cdot\|_p$ is the Schatten $p$-norm and $T_{D^c}$ acts only on the exterior. The cost is exponential in the perimeter because only $O(r)$ bonds cross the boundary of $D$.

\item \emph{Influence of the exterior.}
Writing $Y=\big((Re^{Q/p})e^{-Q/p}\big)^{p/2}$ gives $p/2$ path integrals of length $1/p$. After the replacement, the identity on $D$ joins the interior paths into a single interval of length $1/2$. The ratio $S_{y^x z}/S_{yz}$ also compares paths on this interval, with one endpoint spin changed. We need the effect of the exterior on that change to be exponentially small in $r$.
\end{itemize}

Why is there exponential decay at criticality? The critical coupling is defined on the full time circle. The complementary half of the circle provides extra FK connections near the endpoints, enough to compensate for a fixed decrease in the spatial coupling. More precisely, writing $K_*=K_*(g)$, for some $\delta(g)>0$ we have
\[
 \langle\sigma_a\sigma_b\rangle_{\rm half,K_*}
 \le \langle\sigma_a\sigma_b\rangle_{\rm circle,K_*-\delta(g)} .
\]
Here $a,b$ are space--time points in the same finite free spatial box at times in $[0,1/2]$, and $\sigma_{(x,t)}=\omega_x(t)$. Both correlations have zero longitudinal field, with free temporal boundaries on the left. The circle on the right is subcritical~\cite[Theorems~6.2 and~6.6]{BG2009}. The Ising correlation inequality~\cite[Corollary~1.3]{DSS2023} extends this exponential bound to connected correlations with fixed endpoints. Appendix~\ref{cu-supp-23} proves the comparison on the half interval. Appendix~\ref{cu-supp-25} uses the decay on successive annuli around $x$ to prove Lemma~\ref{lem:one-update}.

To finish the comparison, take a Hermitian eigenmatrix of $\mathsf G$ with eigenvalue $\lambda_L$. Positivity preservation of $e^{-t\mathsf G}$ allows us to normalize one of its positive or negative parts to obtain $Y\ge0$ with $\Var(f_Y)\ge1/4$ and $\langle Y|\mathsf G|Y\rangle\le4\lambda_L$. Summing Lemma~\ref{lem:one-update} over sites in~\eqref{eq:traj-gap-definition} gives
\[
 \tfrac14\lambda_{\rm traj}
 \le \sum_x\EE\Var(f_Y\mid\omega_{-x})
 \le CN\big(e^{Cr}\lambda_L^{1/p}+e^{-cr}\big)^2 .
\]
Choose $r$ to be a sufficiently large multiple of $\log((N+2)/\min\{1,\lambda_{\rm traj}\})$, rounded up. Then $2CN e^{-2cr}\le\lambda_{\rm traj}/8$, while $e^{Cr}$ grows only polynomially in $(N+2)/\min\{1,\lambda_{\rm traj}\}$. If $r\ge L/6$, replacing $R$ on the whole lattice costs $e^{O(L)}\le e^{O(r)}$ and removes the exterior error altogether. Both cases give Theorem~\ref{thm:critical-comparison} (Appendix~\ref{cu-supp-25}).

\subsubsection{The classical spectral gap at criticality}\label{sec:rod-gap-overview}

We now prove the classical bound needed in Theorem~\ref{thm:critical-comparison}. Write $\pi$ for the law of the spins at time zero, equivalently the distribution obtained by measuring $\sigma$ in the $Z$ basis.

\begin{proposition}[Polynomial lower bound on the trajectory heat-bath gap]\label{prop:rod-gap}
There are $c,C>0$ such that $\lambda_{\mathrm{traj}}\geq c(L+2)^{-C}$ for every $L\geq1$ with free boundary conditions and every $L\geq3$ with periodic boundary conditions. The single-site heat bath for $\pi$, which resamples $z_x$ at rate one from its conditional law given the other spins, has spectral gap $\lambda_{\rm meas}\geq\lambda_{\mathrm{traj}}$.
\end{proposition}

The direction of the second inequality matters. For a function of the time-zero spins, conditioning on all other trajectories can only decrease the expected conditional variance compared with conditioning on the other time-zero spins. Thus the measured gap alone gives no lower bound on $\lambda_{\rm traj}$.

\paragraph{Splitting the lattice.}
Following~\cite{Martinelli1999,LS2012}, we split a rectangle along its long side of length $s$ into two overlapping blocks $U\cup O$ and $O\cup V$. The middle strip $O$ has width $\lfloor s/4\rfloor$, with the remaining width divided as evenly as possible between $U$ and $V$. In a periodic direction we use two such strips alternating with $U$ and $V$. The point is to bound the cost of a split independently of the size of the rectangle.

\begin{lemma}[Variance on overlapping blocks]\label{lem:traj-blocks}
At $K=K_*(g,2)$, for the splits above on rectangles of aspect ratio at most two and long side at least $16$, there is $C_g<\infty$ such that
\[
 \Var(F)\le C_g\big(\EE\Var(F\mid\omega_U)+\EE\Var(F\mid\omega_V)\big).
\]
The bound holds for every square-integrable $F$ and every choice of fixed exterior trajectories. Expectations and variances are under the conditional law in the rectangle.
\end{lemma}

Conditioning on $U$ leaves $O\cup V$ to update, and conditioning on $V$ leaves $U\cup O$. Each split counts a site at most twice. After $O(\log L)$ splits the blocks have bounded size, where comparison with independent trajectories gives a constant gap. Consequently
\[
 \lambda_{\rm traj}^{-1}\le C_g(2C_g)^{O(\log L)}.
\]
Appendix~\ref{cu-supp-22} proves Lemma~\ref{lem:traj-blocks} and the resulting bound in Proposition~\ref{prop:rod-gap}.

\paragraph{Influence across the overlap.}
What keeps the cost of a split bounded even at criticality? In the planar Ising model, Lubetzky and Sly~\cite{LS2012} use crossing probabilities. The space--time graph is nonplanar. We instead bound the free energy cost of imposing opposite spins on the two faces of an overlap.

For $w$ columns of height $h$ between two fixed columns of constant trajectories, let $Z_{++}$ and $Z_{+-}$ be the partition functions with equal and opposite boundary signs, respectively. Write
\[
 F_{\rm free}(w,h)=\log\frac{Z_{++}}{Z_{+-}}
\]
for free boundary conditions in the height direction and $F_{\rm per}(w,h)$ for the same quantity with periodic boundary conditions. There is no other external field.

\begin{proposition}[Bounded interface free energy]\label{prop:wall-cost}
For every $a>0$ there is $C_{g,a}<\infty$ such that $0\leq F_{\rm free}(w,h)\leq F_{\rm per}(w,h)\leq C_{g,a}$ for all $h\geq3$ and $w\geq ah$.
\end{proposition}

After we integrate out $O$, the partition functions of the intervening strips determine how $U$ and $V$ interact. Their boundary fields are determined by the trajectories in $U,V$ and the fixed exterior. The FKG inequality and the Ising correlation inequality~\cite[Theorem~1.1]{DSS2023} let us bound the cost of this split by $\exp(\sum_i F_i)$, where $F_i$ is the zero-field interface free energy of strip $i$. Proposition~\ref{prop:wall-cost} bounds this quantity uniformly because each strip has width comparable to its height.

\paragraph{Why the interface free energy stays bounded.}
On a cylinder of circumference $h$, let $S_h$ be the transfer operator from one column of trajectories to the next, normalized to have top eigenvalue $1$. It is compact, self-adjoint and positive semidefinite. Writing $\lambda_2(S_h)$ for its second largest eigenvalue, we bound the contraction after $h$ columns.

\begin{proposition}[Gap of the column transfer operator on the scale of the circumference]\label{prop:transfer-gap}
There is $q_g<1$ such that $\lambda_2(S_h)^h\leq q_g$ for all $h\geq3$.
\end{proposition}

For periodic height, $Z_{++}$ and $Z_{+-}$ are proportional to matrix elements of $S_h^{w+1}$ between the corresponding constant columns, with the same proportionality factor. The bound on $\lambda_2(S_h)^h$ separates the leading eigenvalue from the rest on the scale $h$. Together with an association inequality for two independent copies, this controls the ratio of the two matrix elements for $w\ge ah$. Appendix~\ref{cu-supp-21} proves Proposition~\ref{prop:wall-cost} by this argument.

To prove Proposition~\ref{prop:transfer-gap}, consider a torus of $\ell$ columns and let $P$ flip all spins in a column. Reversing the couplings between the first and last columns gives the partition function ratio
\[
 D_x(\ell,h)=\frac{\Tr(P S_h^\ell)}{\Tr S_h^\ell}.
\]
In the FK representation this is the probability that no open cycle winds an odd number of times in the horizontal direction. We use this probability to rule out $\lambda_2(S_h)^h$ approaching $1$.
\begin{itemize}
\item On square tori, random currents give uniform bounds $d_g\le D_x(h,h)\le1-1/32$ with $d_g>0$. They also give a positive lower bound on the probability of an FK circuit around the hole of a square annulus at large scales.
\item The circuits control the error in a random-current identity relating $D_x(2\ell,h)$ to $D_x(\ell,h)$. If $\lambda_2(S_h)^h$ approached $1$ along a sequence, then starting at a sufficiently large fixed aspect ratio, each of a fixed number of successive doublings would increase $D_x$ by a factor of at least $3/2$. At the initial aspect ratio $D_x$ is bounded below independently of $h$, so enough doublings would contradict $D_x\le1$.
\end{itemize}
Appendices~\ref{app:cu-square} and~\ref{app:cu-annulus} give these estimates and the proof of Proposition~\ref{prop:transfer-gap}.

\paragraph{Conclusion at criticality.}
Combining Proposition~\ref{prop:rod-gap} with Theorem~\ref{thm:critical-comparison} and $N=L^2$ gives
\[
 \lambda_{\rm traj}\ge c(L+2)^{-C}
 \quad\Longrightarrow\quad
 \lambda_L\ge c'(L+2)^{-C'}.
\]
Since $\|Q\|\le(2K+g)N$, Proposition~\ref{prop:conversions}\ref{it:gap-mix} and~\ref{it:gap-mlsi} give~\eqref{eq:tfim-critical-mix} and $\alpha_L\ge c''(L+2)^{-C'-2}$. This proves Theorem~\ref{thm:tfim-critical-gap} and the polynomial upper bound in Theorem~\ref{thm:intro-tfim}\ref{it:intro-tfim-critical}.

\subsection{Exponential mixing time in the ordered phase}\label{sec:tfim-ordered-outline}

Fix $g>0$ and $K>K_*(g)$. Let $z=(z_x)_{x\in\Lambda_L}$ be the outcome of measuring $\sigma$ in the $Z$ basis, with law $\pi$.
To prove that $\lambda_L$ is exponentially small in $L$, we construct an observable $F(z)\in\{-1,0,1\}$ that distinguishes the two ordered phases. We require two properties.

First, the two signs should be equally likely and together account for almost all configurations. More precisely, for some $p\le Ce^{-cL}$,
\begin{equation}\label{eqn:F-sign-probabilities}
 \pi(F=1)=\pi(F=-1)=\frac{1-\pi(F=0)}{2}\ge\frac{1-p}{2}.
\end{equation}
Second, outside a set of probability at most $p$, changing the spins in any one ball of radius $r=\lfloor L/1000\rfloor$ should preserve the sign.
That is, there should be a set $\mathcal G$ with $\pi(\mathcal G^c)\le p$ such that for every $z\in\mathcal G$, every graph ball $B=B_{\rm gr}(x,r)$, and every configuration $z'$,
\begin{equation}\label{eqn:F-local-constancy}
 z'|_{B^c}=z|_{B^c}\quad\Longrightarrow\quad F(z')=F(z)\in\{-1,1\}.
\end{equation}

\begin{figure}[!htb]
\centering
\begin{tikzpicture}[x=.66cm,y=.66cm,font=\small]
 \node at (1.5,4.5) {One block $U$};
 \draw[black!45] (.5,2) -- (2.5,2);
 \draw[black!65] (.5,1) rectangle (2.5,3);
 \draw[black!45] (1.5,1) -- (1.5,3);
 \node at (1,2.5) {$+$}; \node at (2,2.5) {$-$};
 \node at (1,1.5) {$+$}; \node at (2,1.5) {$+$};
 \node at (1.5,.25) {$\ell_U=\sgn(3-1)=+1$};
 \foreach \boardshift/\pathsign/\offsign/\routecolor in {4.9/+/-/blue,10.0/-/+/orange}{
  \begin{scope}[shift={(\boardshift,0)}]
   \node at (2,4.5) {$F(z)=\pathsign 1$};
   \draw[draw=\routecolor!36,line width=4.3pt,line join=round]
        (0,2.5) -- (1.5,2.5) -- (1.5,1.5) -- (4,1.5);
   \draw[draw=\routecolor!36,line width=4.3pt] (2.5,0) -- (2.5,4);
   \draw[step=1,black!40] (0,0) grid (4,4);
   \draw[black!65] (0,0) rectangle (4,4);
   \foreach \col/\row in {2/0,1/1,2/1,3/1,0/2,1/2,2/2,2/3}
       \node at (\col+.5,\row+.5) {$\pathsign$};
   \foreach \col/\row in {0/0,3/0,0/1,3/2,0/3,1/3,3/3}
       \node at (\col+.5,\row+.5) {$\offsign$};
   \node at (1.5,.5) {$0$};
  \end{scope}
 }
 \begin{scope}[shift={(15.1,0)}]
  \node at (2,4.5) {$F(z)=0$};
  \draw[blue!36,line width=4.3pt] (0,3.5) -- (4,3.5);
  \draw[orange!36,line width=4.3pt] (0,.5) -- (4,.5);
  \draw[step=1,black!40] (0,0) grid (4,4);
  \draw[black!65] (0,0) rectangle (4,4);
  \foreach \col in {0,...,3}{
   \foreach \row in {2,3} \node at (\col+.5,\row+.5) {$+$};
   \foreach \row in {0,1} \node at (\col+.5,\row+.5) {$-$};
  }
 \end{scope}
\end{tikzpicture}
\caption{At left, three of the four measured spins are positive, so the whole block is labeled $+$. Each cell in the other three grids represents one block. The highlighted paths in the first two grids join left to right and bottom to top using a single sign. In the last grid each sign joins left to right, but neither joins bottom to top.}\label{fig:tfim-reading-block-signs}
\end{figure}
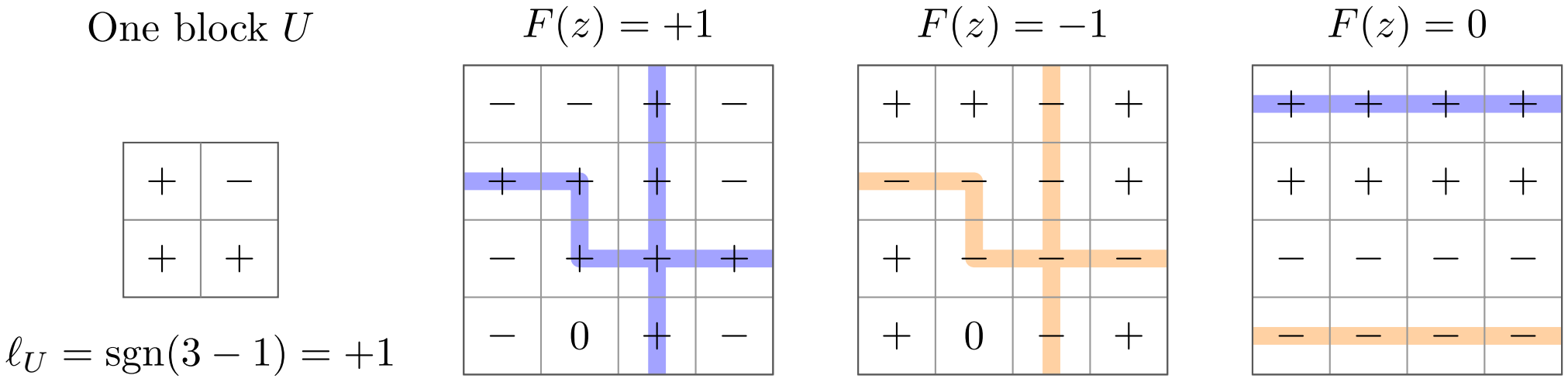

\paragraph{Construction of $F$.} We first record which sign occurs more often in each of a collection of square blocks. Fix an integer $b_0\ge1$, to be chosen independently of $L$, and set
\[
 w=\left\lfloor\frac{L}{16b_0}\right\rfloor,\qquad o=\lfloor L/4\rfloor.
\]
Starting at $
(o,o)\in\Lambda_L=\{0,\ldots,L-1\}^2$, arrange a $4w\times4w$ grid of disjoint blocks of $b_0\times b_0$ sites. We take $L$ large enough that $w\ge2$. The grid lies inside $\Lambda_L$ under either boundary condition. For each block $U$, define its sign by
\[
 \ell_U(z)=\sgn\!\left(\sum_{x\in U}z_x\right),\qquad \sgn(0)=0.
\]
Two blocks are adjacent if they share a side. A horizontal crossing of sign $s\in\{-1,1\}$ is a sequence
of blocks starting in the leftmost column and ending in the
rightmost column, such that consecutive blocks share a side
and every block in the sequence has majority sign $s$. A vertical crossing joins the bottom and top sides. We set
\[
 F(z)=
 \begin{cases}
 s & \text{if there are both horizontal and vertical crossings of sign }s,\\
 0 & \text{otherwise}.
 \end{cases}
\]
Every horizontal crossing meets every vertical crossing in at least one block. Thus the two crossings must have the same sign, and $F$ is well defined (Figure~\ref{fig:tfim-reading-block-signs}).

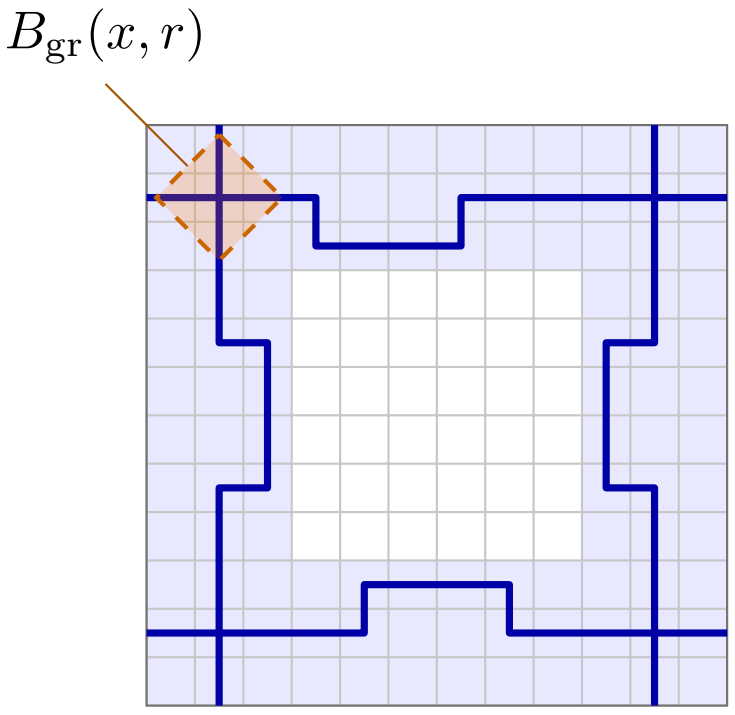
\begin{figure}[htbp]
\centering
\begin{tikzpicture}[x=.32cm,y=.32cm]
 \fill[blue!9] (0,0) rectangle (12,3) (0,9) rectangle (12,12);
 \fill[blue!9] (0,0) rectangle (3,12) (9,0) rectangle (12,12);
 \draw[step=1,black!22,thin] (0,0) grid (12,12);
 \draw[black!55] (0,0) rectangle (12,12);
 \begin{scope}[line width=1.35pt,line join=round,blue!65!black]
  \draw (0,10.5) -- (3.5,10.5) -- (3.5,9.5) -- (6.5,9.5) -- (6.5,10.5) -- (12,10.5);
  \draw (1.5,12) -- (1.5,7.5) -- (2.5,7.5) -- (2.5,4.5) -- (1.5,4.5) -- (1.5,0);
  \draw (0,1.5) -- (4.5,1.5) -- (4.5,2.5) -- (7.5,2.5) -- (7.5,1.5) -- (12,1.5);
  \draw (10.5,0) -- (10.5,4.5) -- (9.5,4.5) -- (9.5,7.5) -- (10.5,7.5) -- (10.5,12);
 \end{scope}
 \draw[orange!80!black,dashed,thick,fill=orange,fill opacity=.22]
       (1.5,11.8) -- (2.8,10.5) -- (1.5,9.2) -- (.2,10.5) -- cycle;
 \draw[orange!65!black,thin] (.85,11.15) -- (-.85,12.85)
      node[above,font=\small,text=black] {$B_{\rm gr}(x,r)$};
\end{tikzpicture}
\caption{The four blue paths use blocks of the same majority sign. The marked ball can change blocks along the top and left paths. The bottom and right paths still connect all four sides, so $F$ keeps its value.}\label{fig:tfim-strip-crossings}
\end{figure}

By spin-flip symmetry $\pi(-z)=\pi(z)$ and $F(-z)=-F(z)$, giving the equalities in~\eqref{eqn:F-sign-probabilities}.
To establish~\eqref{eqn:F-local-constancy}, we look for two crossings in each direction. Take the top and bottom $w$ rows of the grid and the leftmost and rightmost $w$ columns. Let $H_{\rm top}$ and $H_{\rm bottom}$ be the events that the top and bottom strips, respectively, contain a horizontal crossing. Similarly, let $V_{\rm left}$ and $V_{\rm right}$ be the events that the left and right strips contain a vertical crossing. As in Figure~\ref{fig:tfim-strip-crossings}, define
\[
 \mathcal G=H_{\rm top}\cap H_{\rm bottom}\cap V_{\rm left}\cap V_{\rm right}.
\]
All four crossings have the same sign because each horizontal
crossing meets both vertical crossings. Hence $|F(z)|=1$
for every $z\in\mathcal G$, and therefore
\[
 \pi(F=0)\le\pi(\mathcal G^c)=:p.
\]
It remains to bound $p$ and verify that the sign is stable on $\mathcal G$.

Opposite strips are separated by at least $2wb_0$ lattice steps, and $2wb_0>2r$ for sufficiently large $L$. Thus a graph ball $B_{\rm gr}(x,r)=\{y:d_{\rm gr}(x,y)<r\}$ can meet at most one horizontal and one vertical strip. Any change inside the ball leaves a crossing of the original sign in each direction untouched. This gives~\eqref{eqn:F-local-constancy} on $\mathcal G$.

\paragraph{Probability of a missing crossing.}
The reason adjacent blocks usually agree in sign is that the same FK cluster contributes most of the magnetization in both. To see this, condition on the FK edges. If $S_C$ is the common spin of cluster $C$ and $n_C(U)$ counts the sites $x\in U$ with $(x,0)\in C$, then
\[
 \sum_{x\in U}z_x=\sum_C S_C\,n_C(U).
\]
For two adjacent blocks, separate the clusters according to whether their spatial diameter exceeds a fixed cutoff. With high probability the same large cluster contributes more sites to each block than all the other large clusters together. The smaller clusters have independent signs, so their total contribution is unlikely to reverse either majority.

If a strip has no crossing along its length, a path in the dual grid crosses its width through edges whose two blocks fail to have the same nonzero sign. Choosing $b_0$ sufficiently large, the FK estimates for well-separated edges bound the probability of any given such path of length $k$ by $4^{-k}$. There are at most $4w-1$ choices for the first edge and at most three choices at each subsequent step. Summing over the four strips gives
\[
 p=\pi(\mathcal G^c)
 \le 4(4w-1)\sum_{k\ge w}3^{k-1}4^{-k}
 \le Cw(3/4)^w\le C'e^{-cL}.
\]
Appendices~\ref{sec:ord-observable}--\ref{sec:ord-local} give the block estimates and the counting argument.

\paragraph{Bounding the CKG energy.}
We use $F$ as a diagonal observable in the variational formula for $\lambda_L$. Its variance is at least $1-p$. The key point is that an update supported in a ball can contribute to the energy only on the exceptional set of probability $p$.

\begin{proposition}[Stable observables have small Rayleigh quotients]\label{prop:stable-to-gap}
Suppose $F$ takes values in $[-1,1]$ and $\pi(F)=0$. On a set of $\pi$-probability at least $1-p$, suppose $|F(z)|=1$ and $F(z')=F(z)$ whenever $z'$ differs from $z$ only in a ball of radius $r$. For $p<1$,
\[
 \lambda_L\le \frac{2L^2}{1-p}\big(C_0p+3C_1 e^{-\theta r}\big),
\]
where $C_0,C_1,\theta>0$ depend only on $K,g$.
\end{proposition}

Identify $F$ with the diagonal operator $\sum_z F(z)|z\rangle\langle z|$ and write $\mathsf A=\mathsf L_F$ for left multiplication by $F$, so $Y=\mathsf A\Omega$.
To bound the contribution of a site $x$, use $\mathsf G_x\Omega=0$ to write
\[
 2\langle\mathsf A\Omega,\mathsf G_x\mathsf A\Omega\rangle
 =\langle\Omega,[\mathsf A,[\mathsf G_x,\mathsf A]]\Omega\rangle .
\]
To see how stability enters, write $|z,u\rangle=\operatorname{vec}(|z\rangle\langle u|)$. Since $\mathsf A|z,u\rangle=F(z)|z,u\rangle$, for any operator $\mathsf T$ on the doubled space we have
\[
 \langle z',u'|[\mathsf A,[\mathsf T,\mathsf A]]|z,u\rangle
 =-(F(z')-F(z))^2\langle z',u'|\mathsf T|z,u\rangle .
\]
If $\mathsf T$ is supported in $B_{\rm gr}(x,r)$, a nonzero matrix element requires $z$ and $z'$ to agree outside the ball. By~\eqref{eqn:F-local-constancy}, $F(z')=F(z)$ whenever either configuration lies in $\mathcal G$. Only configurations in $\mathcal G^c$ can contribute on either side of the double commutator. Writing $\Pi=\mathsf L_{\one_{\mathcal G^c}}$ for the projection onto these configurations and using $\|\mathsf A\|\le1$, we obtain
\[
 \big|\langle\Omega,[\mathsf A,[\mathsf T,\mathsf A]]\Omega\rangle\big|
 \le 4\|\mathsf T\|\,\|\Pi\Omega\|^2
 =4\|\mathsf T\|\,\pi(\mathcal G^c)\le 4p\|\mathsf T\|.
\]
Restricting $\mathsf G_x$ to the ball gives an operator of norm at most $C_0$ with error at most $3C_1e^{-\theta r}$ by quasi-locality. Summing over sites and using $\langle\Omega,Y\rangle=\pi(F)=0$ gives the proposition (Appendix~\ref{sec:ord-transfer}).

For the crossing observable, $p\le Ce^{-cL}$ and $r=\lfloor L/1000\rfloor$. Thus
\begin{equation}\label{eqn:F-gap-bound}
 \lambda_L
 \le\frac{\sum_{x\in\Lambda_L}\langle Y,\mathsf G_xY\rangle}{\|Y\|^2}
 \le\frac{C'L^2}{1-p}\bigl(p+e^{-\theta r}\bigr)
 \le C''e^{-c'L}.
\end{equation}
The mixing-time lower bound follows from $\tmix(1/4)\ge(\log 2)/\lambda_L$.

\paragraph{Matching upper bound.}
At any fixed $K$ and $g>0$ we can perform the replacement from Appendix~\ref{sec:tfim-critical-upper} on the whole lattice. There is then no exterior, so the resulting matrix is proportional to $\sqrt{\sigma}$ and we need no decay estimate on the half interval. The cost $e^{O(L)}$ gives $\lambda_L\ge e^{-C(L+1)}$, as stated in Corollary~\ref{cor:tfim-gap-exp} and proved in Appendix~\ref{cu-sec-every-coupling}. Combining the resulting upper bound with the crossing argument yields
\[
 e^{cL}\le \tmix(1/4)\le e^{CL}
\]
for all sufficiently large $L$, completing Theorem~\ref{thm:intro-tfim}\ref{it:intro-tfim-ordered}.

\section{The Gaussian CKG generator and regional relative entropy}\label{app:source-regional}

Subsections~\ref{sec:setup-parent}--\ref{app:conversions} prove the results of Section~\ref{sec:setup}: the representation of the CKG energy as an integral of squared gradients, the local structure and primitivity of the generator, the comparison of entropy production and energy (Lemma~\ref{lem:ep-energy}), and Proposition~\ref{prop:conversions}. The remaining subsections show that a state with small CKG energy in a region $B$ is close, in relative entropy, to a Gibbs state whose Hamiltonian is perturbed only outside $B$ (Lemma~\ref{lem:source-reg}). The estimate does not depend on the size of the exterior. We deduce that the regional heat operators of Section~\ref{sec:ckg-gap} equilibrate a ball up to such an exterior perturbation (Lemma~\ref{lem:general-regional-equilibration}). Both results rest on the gradient representation of Subsection~\ref{sec:setup-parent}.

\subsection{Gradients of the Gaussian CKG generator}\label{sec:setup-parent}
In this subsection and the next, $Q$ is a dimensionless Hamiltonian, $\sigma=e^{-Q}/\Tr e^{-Q}$, $\Omega=|\sqrt\sigma\rangle$, and $a$ indexes the coupling operators, written $u$ in Section~\ref{sec:setup-sampler}; from Subsection~\ref{sec:appab-free-energy} on, $a$ is the interaction range and the coupling index is $u$. Let $J_{x,a}(z)$ be the jumps~\eqref{eq:ckg-jumps} with $H=Q$ and $\beta=1$, and let $\gamma(z)=e^{-(z+1)^2/2}$ be the rate function of Section~\ref{sec:setup-sampler}. Decompose a coupling operator into Bohr components, $S_{x,a}=\sum_\omega S_\omega$ with $e^{itQ}S_\omega e^{-itQ}=e^{i\omega t}S_\omega$. The Gaussian integral in~\eqref{eq:ckg-jumps} gives
\[
 J_{x,a}(z)=c_0\sum_\omega e^{-(z-\omega)^2/4}S_\omega,\qquad c_0=(2\pi)^{-1/4}.
\]
Write $\widetilde J$ for the conjugated jump,
\[
 \widetilde J_{x,a}(z):=e^{Q/2}J_{x,a}(z)e^{-Q/2}=e^{z/2+1/4}J_{x,a}(z+1).
\]
The second identity holds because $e^{Q/2}S_\omega e^{-Q/2}=e^{\omega/2}S_\omega$ and, on each Bohr component,
\begin{equation}\label{eq:appab-shift}
 e^{\omega/2-(\omega-z)^2/4}=e^{z/2+1/4}e^{-(\omega-z-1)^2/4}.
\end{equation}
The frequency-rescaled jump $\widehat J^\beta(z)$ of~\cite[Eq.~(3.10)]{CDL2026} equals our $J(z)$ at $\beta=1$. For $(v,z)\in\R^2$ define the \emph{gradient} on matrices and the measure $\mu$ on $\R^2$ by
\begin{equation}\label{eq:gradient}
 \mathcal B_{x,a}(v,z)[Y]=e^{ivQ}J_{x,a}(z)e^{-ivQ}Y-Ye^{ivQ}\widetilde J_{x,a}(z)e^{-ivQ},\qquad
 d\mu(v,z)=\frac{\gamma(z)}{\cosh(2\pi v)}\,dv\,dz .
\end{equation}
Write $\mathsf B_{x,a}(v,z)$ for the vectorized gradient.

\begin{lemma}[Gradient representation]\label{lem:gradient}
With $c_0$ as above, put $s_q=\max_{x,a}\|S_{x,a}\|$.
\begin{enumerate}
\item\label{it:grad-sum} $\mathsf G=\sum_{x\in\Lambda}\mathsf G_x$ with $\mathsf G_x=\sum_{a=1}^{q^2-1}\int\mathsf B_{x,a}(v,z)^*\mathsf B_{x,a}(v,z)\,d\mu(v,z)$, a Bochner integral. In particular $\mathsf G_x\geq0$, and $\mathsf G_x$ is the parent Hamiltonian of the sampler built from the coupling operators at $x$ alone.
\item\label{it:grad-dark} $\mathcal B_{x,a}(v,z)[B\sqrt\sigma]=[e^{ivQ}J_{x,a}(z)e^{-ivQ},B]\sqrt\sigma$ for every $B\in\mathcal B(\mathcal H)$; in particular $\mathsf B_{x,a}(v,z)\Omega=0$ and $\mathsf G_x\Omega=0$.
\item\label{it:grad-bound} $\|\mathsf B_{x,a}(v,z)\|\leq s_qc_0(1+e^{z/2+1/4})$, and $\|\mathsf G_x\|\leq C_0:=\frac{q^2-1}{2}s_q^2c_0^2\int\gamma(z)(1+e^{z/2+1/4})^2dz<\infty$.
\end{enumerate}
\end{lemma}

\begin{proof}
Item~\ref{it:grad-sum} is the Gaussian CKG gradient formula~\cite[Lemma~3.1]{CDL2026} in the normalization of Section~\ref{sec:setup-sampler}. We indicate where its frequency factors come from. The integral over $v$ against the density of $\mu$ is evaluated by
\begin{equation}\label{eq:appab-sech-fourier}
 \int_\R\frac{e^{iyv}}{\cosh(2\pi v)}\,dv=\frac{1}{2\cosh(y/4)}\qquad(y\in\R).
\end{equation}
By~\eqref{eq:appab-sech-fourier}, the two mixed products in $\mathsf B^*\mathsf B$ have frequency factor $(e^{\omega/2}+e^{\omega'/2})/[2\cosh((\omega-\omega')/4)]=e^{(\omega+\omega')/4}$, matching the KMS transformation. The two remaining products have multiplier $1/[2\cosh(\ad_Q/4)]$ acting on the rate operator.

For~\ref{it:grad-dark}, the definition of $\widetilde J$ gives $\sqrt\sigma\,\widetilde J=J\sqrt\sigma$, hence $\sqrt\sigma\,e^{ivQ}\widetilde Je^{-ivQ}=e^{ivQ}Je^{-ivQ}\sqrt\sigma$. This gives the commutator form. Taking $B=I$ gives $\mathsf B_{x,a}(v,z)\Omega=0$, and then $\mathsf G_x\Omega=0$ by~\ref{it:grad-sum}.

For~\ref{it:grad-bound}, \eqref{eq:ckg-jumps} gives $\|J_{x,a}(z)\|\le c_0\|S_{x,a}\|\le s_qc_0$, since $(2/\pi)^{1/4}(2\pi)^{-1/2}\int_\R e^{-t^2}dt=c_0$. The conjugation identity then gives $\|\widetilde J_{x,a}(z)\|\le s_qc_0e^{z/2+1/4}$. This proves the bound on $\mathsf B_{x,a}$. Integrating its square against $\mu$, whose density has $v$-integral $\int\cosh(2\pi v)^{-1}dv=\frac12$, gives the bound on $\|\mathsf G_x\|$.
\end{proof}

\subsection{Local structure and primitivity}\label{app:ckg-local}
We prove Lemma~\ref{lem:ckg-local-structure} and the primitivity of the sampler, with the notation of Subsection~\ref{sec:setup-parent}.

\begin{proof}[Proof of Lemma~\ref{lem:ckg-local-structure}]
According to~\cref{lem:gradient}, $\mathsf G_x$ can be written as a sum of squares of gradients that annihilate the Gibbs vector $\Omega$~\cite{CDL2026}. Their norms are bounded by $C(1+e^{\omega/2})$, whose square is integrable against the Gaussian rate. For the local approximant, restrict $Q$ to $B(x,r)$ in the same representation. The finite-range Lieb--Robinson bound~\cite{LR1972,NSY2019}, integrated against the Gaussian in~\eqref{eq:ckg-jumps}, bounds the error for a jump evolved for a further time $w$ by $C\min\{1,e^{-\mu_{\rm LR} r+v_{\rm LR}|w|}\}$. After the frequency integration, the gradient representation~\eqref{eq:gradient} averages this bound with weight $1/\cosh(2\pi w)$. Splitting at $|w|=\mu_{\rm LR} r/(2v_{\rm LR})$ gives an error at most $Ce^{-cr}$ in the doubled-space operator norm. Appendix~\ref{sec:gradient-cut} gives the integrated gradient estimate used at criticality.
\end{proof}

\begin{lemma}[Primitivity]\label{lem:ckg-primitive}
Let $\mathcal L$ be the Gaussian CKG generator of $Q$ and $\mathsf G$ its representative~\eqref{eq:parent-def}. Then $\ker\mathsf G=\mathbb C\Omega$ and $\ker\mathcal L=\mathbb C I$.
\end{lemma}

\begin{proof}
Since $\mathsf G$ represents $-\mathcal L$ in the coordinates $Y=\mathcal W_\sigma(A)$ and $\mathcal W_\sigma(I)=\sqrt\sigma$, the two statements are equivalent. Write a vector of zero energy as $Y=B\sqrt\sigma$, using faithfulness of $\sigma$. By \cref{lem:gradient}\ref{it:grad-sum}--\ref{it:grad-dark}, each commutator $[e^{ivQ}J_{x,a}(z)e^{-ivQ},B]$ vanishes for almost every $(v,z)$. It vanishes everywhere by continuity and the strictly positive density in~\eqref{eq:gradient}. At $v=0$ integrate in $z$. The Gaussian expansion in the proof of \cref{lem:gradient} gives $\int_{\R}J_{x,a}(z)\,dz=2\sqrt\pi\,(2\pi)^{-1/4}S_{x,a}$. Thus $B$ commutes with the coupling operators at every site. Together with the identity they span each on-site matrix algebra, so $B$ is scalar. Conversely $\Omega$ has zero energy by \cref{lem:gradient}\ref{it:grad-dark}.
\end{proof}

\subsection{Entropy production and energy}\label{app:ep-energy}
We prove Lemma~\ref{lem:ep-energy}. Complex powers of the positive definite matrices $\rho$ and $\sigma$ are defined by the spectral theorem.

\begin{proof}[Proof of Lemma~\ref{lem:ep-energy}]
Fix $t>0$ and put $\mathcal T_t=e^{t\mathcal L_*}$. Since $\mathcal L$ is a Lindblad generator, $\mathcal T_t$ is completely positive and trace preserving, and its dual $e^{t\mathcal L}$ is completely positive and unital. By the Russo--Dye theorem, $\|e^{t\mathcal L}(X)\|\le\|X\|$, and hence by duality $\|\mathcal T_t(X)\|_1\le\|X\|_1$, for every $X$. Exponentiating the equivalent form $\mathcal L_*(\sigma^{1/2}A\sigma^{1/2})=\sigma^{1/2}\mathcal L(A)\sigma^{1/2}$ of~\eqref{eq:kms} gives
\begin{equation}\label{eq:ep-kms-semigroup}
 \mathcal T_t(\sigma^{1/2}A\sigma^{1/2})=\sigma^{1/2}e^{t\mathcal L}(A)\sigma^{1/2}\qquad\text{for all }A,
\end{equation}
and~\eqref{eq:parent-def} gives $\mathcal W_\sigma^{-1}\mathcal T_t\mathcal W_\sigma=e^{-t\mathcal G}$.

\proofstep{Step 1: an interpolating function}
For $z\in\C$ let
\[
 f(z)=\Tr\Bigl[\rho^{z}\sigma^{-z/2}\,\mathcal T_t\bigl(\sigma^{z/2}\rho^{1-z}\sigma^{z/2}\bigr)\,\sigma^{-z/2}\Bigr].
\]
The function $f$ is entire. It is bounded on the closed strip $S=\{z:0\le\Re z\le1\}$, because every matrix entry of $\rho^{z}$, $\rho^{1-z}$ and $\sigma^{\pm z/2}$ is a linear combination of exponentials $e^{cz}$ with real $c$.

\proofstep{Step 2: $|f|\le1$ on $S$}
For real $y$, the matrices $\rho^{iy}$ and $\sigma^{\pm iy/2}$ are unitary. Hence
\[
 |f(iy)|\le\bigl\|\mathcal T_t\bigl(\sigma^{iy/2}\rho\,\rho^{-iy}\sigma^{iy/2}\bigr)\bigr\|_1\le\|\rho\|_1=1 .
\]
On the other boundary line, let $U=\sigma^{iy/2}\rho^{-iy}\sigma^{iy/2}$, which is unitary. Then the argument of $\mathcal T_t$ in $f(1+iy)$ is $\sigma^{1/2}U\sigma^{1/2}$, and~\eqref{eq:ep-kms-semigroup} gives
\[
 f(1+iy)=\Tr\bigl[\rho\,\rho^{iy}\sigma^{-iy/2}e^{t\mathcal L}(U)\sigma^{-iy/2}\bigr],\qquad
 |f(1+iy)|\le\|\rho\|_1\,\|e^{t\mathcal L}(U)\|\le1 .
\]
By the three-lines theorem, $|f|\le1$ on $S$.

\proofstep{Step 3: values at $0$ and $\frac12$, and the derivative at $0$}
First, $f(0)=\Tr\mathcal T_t(\rho)=1$. With $Y=\sqrt\rho$,
\[
 f(\tfrac12)=\Tr\bigl[Y\,\sigma^{-1/4}\mathcal T_t(\sigma^{1/4}Y\sigma^{1/4})\sigma^{-1/4}\bigr]
 =\bigl\langle Y,\mathcal W_\sigma^{-1}\mathcal T_t\mathcal W_\sigma(Y)\bigr\rangle_{\mathrm{HS}}
 =\langle\sqrt\rho\,|\,e^{-t\mathsf G}\,|\sqrt\rho\rangle ,
\]
which is real. Differentiating at $z=0$ and using cyclicity of the trace and $\Tr\mathcal T_t(X)=\Tr X$,
\[
 f'(0)=\Tr\bigl[(\log\rho-\log\sigma)\mathcal T_t(\rho)\bigr]+\Tr\bigl[\rho(\log\sigma-\log\rho)\bigr]
 =\Tr\bigl[(\mathcal T_t(\rho)-\rho)(\log\rho-\log\sigma)\bigr],
\]
which is also real.

\proofstep{Step 4: Harnack's inequality}
Let $D$ be the open disk of center $\frac12$ and radius $\frac12$. Since $D\subseteq S$, Step~2 shows that $u=\Re(1-f)$ is a nonnegative harmonic function on $D$, and $u(0)=0$ by Step~3. For $0<x\le\frac12$ the point $x$ lies at distance $\frac12-x$ from the center of $D$, so Harnack's inequality gives
\[
 u(x)\ge\frac{\frac12-(\frac12-x)}{\frac12+(\frac12-x)}\,u(\tfrac12)=\frac{x}{1-x}\,u(\tfrac12).
\]
Divide by $x$ and let $x\downarrow0$. Since $u(0)=0$ and $f'(0)$ is real, $u(x)/x\to-f'(0)$. Hence $u(\frac12)\le-f'(0)$, that is,
\[
 1-\langle\sqrt\rho\,|\,e^{-t\mathsf G}\,|\sqrt\rho\rangle\le-\Tr\bigl[(\mathcal T_t(\rho)-\rho)(\log\rho-\log\sigma)\bigr].
\]

\proofstep{Step 5: the limit $t\downarrow0$}
Since $\|\sqrt\rho\|_2=1$, the left side equals $\langle\sqrt\rho|(\one-e^{-t\mathsf G})|\sqrt\rho\rangle=t\langle\sqrt\rho|\mathsf G|\sqrt\rho\rangle+O(t^2)$. Since $\mathcal T_t(\rho)-\rho=t\mathcal L_*(\rho)+O(t^2)$, the right side equals $t\operatorname{EP}(\rho)+O(t^2)$. Dividing by $t$ and letting $t\downarrow0$ proves~\eqref{eq:gw-ep}.
\end{proof}

\subsection{Gap, MLSI and mixing}\label{app:conversions}
We prove Proposition~\ref{prop:conversions}.

\begin{proof}[Proof of Proposition~\ref{prop:conversions}]
In the normalization of Kastoryano and Temme~\cite[Eq.~(6)]{KT}, our MLSI rate is $\alpha=2\alpha_1$. Their Theorem~16 gives~\ref{it:mlsi-gap}, and their Lemma~21(2) gives~\ref{it:mlsi-all}, extending to arbitrary initial states by continuity of $D(\,\cdot\,\Vert\sigma)$. For~\ref{it:mix-gap}, Leditto, Chen and Hsieh~\cite[Appendix~E, proof of Eq.~(50)]{LCH2026} obtain the stated lower bound by taking a pure eigenstate of a Hermitian eigenobservable for $-\lambda$.

For~\ref{it:mlsi-mix}, the trace-norm estimate in~\cite[Theorem~22(2), Eq.~(106)]{KT} gives $\tfrac12\|e^{t\mathcal L_*}\rho-\sigma\|_1\leq\sqrt{\mathcal B/2}\,e^{-\alpha t/2}$, which implies the stated mixing time. For a Gibbs state, $D(\rho\Vert\sigma)\leq-\log\lambda_{\min}(\sigma)=\lambda_{\max}(Q)+\log\Tr e^{-Q}\leq N\log q+2\|Q\|$.

For~\ref{it:gap-mix}, let $\rho_t=e^{t\mathcal L_*}\rho$ and $Y_t=\mathcal W_\sigma^{-1}(\rho_t)=\sigma^{-1/4}\rho_t\sigma^{-1/4}$. By~\eqref{eq:parent-def}, $|Y_t\rangle=e^{-t\mathsf G}|Y_0\rangle$. Since $\langle\Omega|Y_0\rangle=\Tr\rho=1$ and $\mathsf G\Omega=0$, the vector $Y_t-\sqrt\sigma=e^{-t\mathsf G}(Y_0-\sqrt\sigma)$ is orthogonal to $\Omega$. By \cref{def:gap} and the orthogonal decomposition $Y_0=\sqrt\sigma+(Y_0-\sqrt\sigma)$,
\[
 \|Y_t-\sqrt\sigma\|_2\leq e^{-\lambda t}\|Y_0-\sqrt\sigma\|_2\leq e^{-\lambda t}\|Y_0\|_2\leq e^{-\lambda t}\|\sigma^{-1/4}\|^2\|\rho\|_2\leq e^{-\lambda t}\lambda_{\min}(\sigma)^{-1/2}.
\]
Since $\rho_t-\sigma=\sigma^{1/4}(Y_t-\sqrt\sigma)\sigma^{1/4}$ and $\|\sigma^{1/4}\|_4=1$, H\"older's inequality gives $\|\rho_t-\sigma\|_1\leq\|Y_t-\sqrt\sigma\|_2$. This proves the first claim, and the mixing-time bound follows by solving $\frac12\lambda_{\min}(\sigma)^{-1/2}e^{-\lambda t}\leq\varepsilon$. The bound on $\lambda_{\min}(\sigma)$ was shown above.

For~\ref{it:gap-mlsi}, let $\rho$ be a faithful state, $B=\log\lambda_{\min}(\sigma)^{-1}$ and $a=\langle\Omega|\sqrt\rho\rangle=\Tr(\sqrt\sigma\sqrt\rho)\in[0,1]$. Since $\sqrt\rho$ is a unit vector, \cref{def:gap} and~\eqref{eq:gw-ep} give $\operatorname{EP}(\rho)\geq\lambda\|\sqrt\rho-a\sqrt\sigma\|_2^2=\lambda(1-a^2)$. Write $\rho=\sum_ip_i|u_i\rangle\langle u_i|$ and $\sigma=\sum_js_j|v_j\rangle\langle v_j|$, put $c_{ij}=|\langle u_i|v_j\rangle|^2$ and $F(t)=t^2\log t^2-t^2+1$. Since $\sum_{i,j}c_{ij}(p_i-s_j)=0$,
\[
 D(\rho\Vert\sigma)=\sum_{i,j}c_{ij}s_jF\bigl(\sqrt{p_i/s_j}\bigr),\qquad
 \|\sqrt\rho-\sqrt\sigma\|_2^2=\sum_{i,j}c_{ij}s_j\bigl(\sqrt{p_i/s_j}-1\bigr)^2=2(1-a).
\]
Here $F(1)=F'(1)=0$ and $F''(t)=4+4\log t\leq4+2B$ for $0<t\leq\lambda_{\min}(\sigma)^{-1/2}$, which covers every $t=\sqrt{p_i/s_j}$. Taylor's theorem gives $F(t)\leq(2+B)(t-1)^2$, so $D(\rho\Vert\sigma)\leq2(2+B)(1-a)\leq2(2+B)(1-a^2)\leq2(2+B)\operatorname{EP}(\rho)/\lambda$.
\end{proof}

\subsection{Regional energy and constrained free energy}\label{sec:appab-free-energy}
\emph{Setting.} In this subsection $K$ is a Hamiltonian on a finite spin lattice $\Lambda$ of site dimension $q$, with range at most $a$ and local strength at most $b$ in the sense of Section~\ref{sec:quasi-locality}, $\sigma=e^{-K}/\Tr e^{-K}$, and $B\subseteq\Lambda$. Let $\mathcal L_B$ be the sum of the CKG site generators centered in $B$ built from $K$, and let $\mathsf G_B=\sum_{x\in B}\mathsf G_x$ be its doubled-space representative with respect to $\sigma$, as in~\eqref{eq:parent-def}. Write
\[
 \mathcal E_B(Y)=\langle Y|\mathsf G_B|Y\rangle\qquad(Y\in\mathcal B(\mathcal H))
\]
for the regional energy, and $\mathcal S^B_t$ for the matrix map represented by $e^{-t\mathsf G_B}$. By~\eqref{eq:parent-def},
\begin{equation}\label{eq:appab-heat-cp}
 \mathcal S^B_t=\mathcal W_\sigma\, e^{t\mathcal L_B}\,\mathcal W_\sigma^{-1}\qquad(t\ge0).
\end{equation}
Hence $\mathcal S^B_t$ is completely positive, as a composition of completely positive maps, and it preserves adjoints. It is self-adjoint for the Hilbert--Schmidt inner product because $\mathsf G_B$ is self-adjoint.

We also allow an idle reference system $\mathcal R$ of arbitrary finite dimension. Then $K$, the coupling operators and $\mathsf G_B$ act trivially on $\mathcal R$, states live on $\mathcal H\otimes\mathcal R$, $\sigma$ is replaced by $\sigma\otimes\one_{\mathcal R}/\dim\mathcal R$, and $\mathcal R$ is counted as part of the exterior $B^c$. The constants below depend only on $d,q,a,b$; in particular, they do not depend on $|\Lambda|$, on the dimension of the exterior, or on $\mathcal R$. In the proofs of Appendices~\ref{app:source-regional} and~\ref{app:unitary-construction}, $c$ and $C$ denote positive constants of this kind, unless further dependence is stated; their values may change from line to line.

\begin{lemma}[Gibbs state with prescribed exterior marginal]\label{lem:exterior-min}
Let $\rho$ be a faithful state. Among the states $\tau$ with $\tau_{B^c}=\rho_{B^c}$, the relative entropy $D(\tau\Vert\sigma)$ has a minimizer of the form $\gamma=\sigma_{K+F}$, with $F$ Hermitian and supported on $B^c$. Every such $\tau$ satisfies $D(\tau\Vert\sigma)-D(\gamma\Vert\sigma)=D(\tau\Vert\gamma)$; in particular the minimizer is unique.
\end{lemma}

\begin{proof}
For Hermitian $F'$ on $\mathcal H_{B^c}$ put $F=I_B\otimes F'$ and
\[
 \Psi(F')=\log\Tr e^{-K}-\log\Tr e^{-K-F}-\Tr(\rho_{B^c}F').
\]
For every state $\tau$ with $\tau_{B^c}=\rho_{B^c}$ we have $\Tr(\tau F)=\Tr(\rho_{B^c}F')$, hence
\begin{equation}\label{eq:appab-gibbs-var}
 D(\tau\Vert\sigma)=D(\tau\Vert\sigma_{K+F})+\Psi(F')\geq\Psi(F').
\end{equation}
The function $\Psi$ is concave, since $F'\mapsto\log\Tr e^{-K-F}$ is convex, and it is invariant under $F'\mapsto F'+cI$. It is coercive on traceless $F'$. Indeed, $-K-F\geq-\|K\|-F$ gives $\log\Tr e^{-K-F}\geq-\|K\|+|B|\log q-\lambda_{\min}(F')$, and
\[
 \Tr(\rho_{B^c}F')-\lambda_{\min}(F')\geq\lambda_{\min}(\rho_{B^c})\bigl(\lambda_{\max}(F')-\lambda_{\min}(F')\bigr),
\]
with $\lambda_{\min}(\rho_{B^c})>0$ because $\rho$ is faithful. So $\Psi$ attains its maximum at some $F'_*$. There its derivative $X\mapsto\Tr(\sigma_{K+F_*}(I_B\otimes X))-\Tr(\rho_{B^c}X)$ vanishes, that is, $\gamma:=\sigma_{K+F_*}$ satisfies $\gamma_{B^c}=\rho_{B^c}$. Then~\eqref{eq:appab-gibbs-var} with $\tau=\gamma$ and with general $\tau$ gives $D(\gamma\Vert\sigma)=\Psi(F'_*)\leq D(\tau\Vert\sigma)$ and $D(\tau\Vert\sigma)-D(\gamma\Vert\sigma)=D(\tau\Vert\gamma)$.
\end{proof}

\begin{lemma}[Regional energy controls the constrained free energy]\label{lem:source-reg}
Let $\rho$ be a faithful state and let $\gamma$ be the minimizer of Lemma~\ref{lem:exterior-min}. There is $C$, depending only on $d,q,a,b$, such that for $0<\eta<1/2$,
\begin{equation}\label{eq:source-reg-free}
 D(\rho\Vert\gamma)
 \le \eta+\exp\!\big[C(1+|B|+\log(1/\eta))^2\big]\sqrt{\mathcal E_B(\sqrt\rho)}.
\end{equation}
\end{lemma}

The proof, given after Lemmas~\ref{lem:strip-multiplier} and~\ref{lem:source-reg-mod}, compares the Hamiltonian dynamics $e^{itK}ue^{-itK}$ of an operator $u$ on $B$ with its modular dynamics $\rho^{-it}u\rho^{it}$.

\begin{lemma}[A multiplier bound on a strip]\label{lem:strip-multiplier}
Let $\Phi(v)=\sum_xe^{ivx}\Phi_x$ $(v\in\C)$ be a finite sum over real frequencies $x$, with coefficients $\Phi_x$ in a matrix algebra of any finite dimension, and put $\Delta(v)=\Phi(v)-\Phi(v-i/2)$. Then for every $t\in\R$,
\begin{equation}\label{eq:multiplier-final}
 \int_{-1}^1\|\Phi(v+t)-\Phi(v)\|_2^2\,dv
 \le c_*^2e^{4\pi|t|}\int_\R\|\Delta(v)\|_2^2
 \operatorname{sech}(2\pi v)\,dv,\qquad c_*=2e^{5\pi}\Bigl(\sum_{n\in\Z}e^{-2\pi|n|}\Bigr)^{1/2}.
\end{equation}
\end{lemma}

\begin{proof}
Since $\Phi(v-i/2)=\sum_xe^{ivx}e^{x/2}\Phi_x$,
\[
 \Delta(v)=\sum_xe^{ivx}(1-e^{x/2})\Phi_x,\qquad
 \Phi(v+t)-\Phi(v)=\sum_xe^{ivx}(e^{itx}-1)\Phi_x .
\]
Thus the increment is obtained from $\Delta$ by the Fourier multiplier
\[
 m_t(\xi)=\frac{e^{it\xi}-1}{1-e^{\xi/2}}.
\]

\proofstep{Step 1: the multiplier}
The zeros of $1-e^{\xi/2}$ form $4\pi i\Z$. The zero at $\xi=0$ is simple and is also a zero of the numerator, so it is removable. Hence $m_t$ is holomorphic on $|\Im\xi|<4\pi$. It is bounded on the closed strip $|\Im\xi|\le2\pi$. Indeed, it is bounded on the compact set $|\xi|\le1$. For $|\xi|\ge1$ in the strip, the numerator satisfies $|e^{it\xi}-1|\le e^{2\pi|t|}+1$. The denominator is bounded below there: it does not vanish, and $|1-e^{\xi/2}|$ tends to $1$ as $\Re\xi\to-\infty$ and to $\infty$ as $\Re\xi\to\infty$. On the boundary lines $\Im\xi=\pm2\pi$ we have $e^{\xi/2}=-e^{\Re\xi/2}$, so $|1-e^{\xi/2}|=1+e^{\Re\xi/2}\ge1$, and $|e^{it\xi}-1|\le2e^{2\pi|t|}$. The Phragm\'en--Lindel\"of principle for bounded holomorphic functions on a strip gives
\begin{equation}\label{eq:multiplier-strip}
 |m_t(\xi+iy)|\le2e^{2\pi|t|}\qquad(\xi\in\R,\ |y|\le2\pi).
\end{equation}

\proofstep{Step 2: inputs on a unit interval}
Use $\hat f(\xi)=\int_\R f(s)e^{-is\xi}\,ds$ for functions $f:\R\to\mathcal B(\mathcal H)$ with the Hilbert--Schmidt norm. For $|y|\le2\pi$, let $T_y$ multiply $\hat f$ by $m_t(\cdot+iy)$, and put $T=T_0$. By Plancherel's theorem for Hilbert-space-valued functions and~\eqref{eq:multiplier-strip}, $\|T_y\|_{L^2(\R)\to L^2(\R)}\le2e^{2\pi|t|}$, with no dependence on $\dim\mathcal H$. If $f$ is smooth with compact support, then $\hat f$ is entire and decays rapidly in the strip, and $\widehat{e^{y\cdot}f}(\xi)=\hat f(\xi+iy)$. Shifting the contour in the inverse Fourier integral by Cauchy's theorem therefore gives
\[
 (Tf)(v)=e^{-yv}\,\bigl(T_y(e^{y\cdot}f)\bigr)(v)\qquad(v\in\R).
\]
Let $f\in L^2(\R)$ be supported in $[n,n+1)$ with $n\in\Z$. Take $y=-2\pi$ if $n\ge0$ and $y=2\pi$ if $n<0$. Then $\sup_{|v|\le1}e^{-yv}\le e^{2\pi}$ and $\sup_{n\le s\le n+1}e^{ys}\le e^{2\pi}e^{-2\pi|n|}$. By density of smooth functions supported in $(n,n+1)$,
\begin{equation}\label{eq:multiplier-local}
 \|Tf\|_{L^2([-1,1])}\le2e^{4\pi}e^{2\pi|t|}e^{-2\pi|n|}\,
 \|f\|_{L^2(\R)} .
\end{equation}

\proofstep{Step 3: summation over intervals}
For $f\in L^2(\R)$ write $f=\sum_{n\in\Z}f_n$ with $f_n=f\one_{[n,n+1)}$. Then $Tf=\sum_nTf_n$ in $L^2(\R)$. Put $\|f\|_{\rm w}^2=\int_\R\|f(s)\|_2^2\operatorname{sech}(2\pi s)\,ds$. Since $\operatorname{sech}(2\pi s)\ge e^{-2\pi(|n|+1)}$ on $[n,n+1)$, we have $\|f_n\|_{L^2}\le e^{\pi(|n|+1)}\|f_n\|_{\rm w}$. Summing~\eqref{eq:multiplier-local} over $n$ and applying the Cauchy--Schwarz inequality gives
\begin{equation}\label{eq:multiplier-weighted}
 \|Tf\|_{L^2([-1,1])}\le c_*e^{2\pi|t|}\|f\|_{\rm w}.
\end{equation}

\proofstep{Step 4: the bounded input}
The function $\Delta$ is bounded but not square integrable. Apply~\eqref{eq:multiplier-weighted} to $f_\varepsilon(v)=e^{-\varepsilon v^2}\Delta(v)$, for which $\|f_\varepsilon\|_{\rm w}\le\|\Delta\|_{\rm w}$. For each frequency $x$, the value $T(e^{i\cdot x}e^{-\varepsilon(\cdot)^2})(v)$ is the average of $m_t(\xi)e^{iv\xi}$ over a Gaussian probability density in $\xi$ with mean $x$ and variance $2\varepsilon$. It is bounded by $2e^{2\pi|t|}$ and converges to $m_t(x)e^{ivx}$ as $\varepsilon\downarrow0$. Hence $Tf_\varepsilon\to\Phi(\cdot+t)-\Phi$ boundedly on $[-1,1]$, and dominated convergence turns~\eqref{eq:multiplier-weighted} into~\eqref{eq:multiplier-final}.
\end{proof}

\begin{lemma}[Hamiltonian and modular dynamics]\label{lem:source-reg-mod}
There is $C$, depending only on $d,q,a,b$, such that for every faithful state $\rho$, every $0<\eta<1/2$, every $t\in\R$ and every operator $u$ supported in $B$ with $\|u\|\le1$,
\begin{equation}\label{eq:source-reg-mod}
 \big\|\big(e^{itK}ue^{-itK}-\rho^{-it}u\rho^{it}\big)\sqrt\rho\big\|_2
 \le C\eta+\exp\!\big[C(1+|B|+\log(1/\eta))^2+2\pi|t|\big]\sqrt{\mathcal E_B(\sqrt\rho)}.
\end{equation}
\end{lemma}

\begin{proof}
Write $h_B=|B|$ and $\mathcal T_\tau(X)=e^{i\tau K}Xe^{-i\tau K}$ for $\tau\in\C$.

\proofstep{Step 1: the energy in a Weyl basis}
For a site $x$ and a traceless matrix $S$ on $\C^q_x$, let $\mathcal B_S(v,z)$ be the gradient~\eqref{eq:gradient} built from $S$ in place of the coupling operator $S_{x,u}$, with $Q=K$. It is complex linear in $S$. Hence $\sum_u\|\mathcal B_{S_{x,u}}(v,z)[Y]\|_2^2$ is unchanged if $\{S_{x,u}\}_u$ is replaced by another orthonormal basis of the traceless matrices for the inner product $q^{-1}\Tr(S^*S')$. We use the nonidentity on-site Weyl (clock-and-shift) unitaries $V_{x,k}$, $1\le k\le q^2-1$. They form such a basis for every $q$, so $c_0$ is unchanged. By Lemma~\ref{lem:gradient}\ref{it:grad-sum}, for every matrix $Y$,
\begin{equation}\label{eq:appab-energy-weyl}
 \mathcal E_B(Y)=\sum_{x\in B}\sum_{k=1}^{q^2-1}\int_{\R^2}\big\|\mathcal T_v(J_{x,k}(z))Y-Y\mathcal T_v\big(e^{K/2}J_{x,k}(z)e^{-K/2}\big)\big\|_2^2\,e^{-(z+1)^2/2}\operatorname{sech}(2\pi v)\,dz\,dv,
\end{equation}
where $J_{x,k}(z)=f_z(\ad_K)V_{x,k}$ and $f_z(\xi)=c_0e^{-(\xi-z)^2/4}$. By~\eqref{eq:appab-shift}, $e^{K/2}J_{x,k}(z)e^{-K/2}=e^{z/2+1/4}J_{x,k}(z+1)$.

\proofstep{Step 2: frequency decay of the jumps}
Put $c_K=2(1+b)(2a+1)^d$. For a single-site unitary $V=V_{x,k}$ we have $\|\ad_K^nV\|\le c_K^n\,n!$. Indeed, $\ad_K^nV$ is a sum over sequences of interaction terms $k_{Z_1},\dots,k_{Z_n}$ in which $Z_m$ meets the union of $\{x\}$ and $Z_1,\dots,Z_{m-1}$, a set of at most $m(2a+1)^d$ sites, since a set of diameter at most $a$ lies in a ball of radius $a$, which has at most $(2a+1)^d$ sites also on small tori. The terms meeting such a set have total norm at most $bm(2a+1)^d$, and each commutator costs a factor $2$. Hence for complex $\alpha$ with $|\alpha|\le\alpha_0:=1/(2c_K)$ the series
\[
 \mathcal T_{-i\alpha}(V)=e^{\alpha K}Ve^{-\alpha K}=\sum_{n\ge0}\frac{\alpha^n}{n!}\ad_K^n(V)
\]
converges, and $\|\mathcal T_{-i\alpha}(V)\|\le\sum_n(c_K|\alpha|)^n\le2$. In~\eqref{eq:ckg-jumps} with $\beta=1$, the integrand $e^{-\tau^2-iz\tau}\mathcal T_\tau(V)$ of $J_{x,k}(z)$ is entire in $\tau$ and decays in every horizontal strip. Shifting the contour to $\Im\tau=-\alpha_0\operatorname{sgn}z$ and using $\mathcal T_{\tau-i\alpha}=\mathcal T_\tau\circ\mathcal T_{-i\alpha}$ gives
\[
 \|J_{x,k}(z)\|\le2c_0e^{\alpha_0^2}e^{-\alpha_0|z|}.
\]

\proofstep{Step 3: frequency truncation}
Let $c_f=(2\sqrt\pi\,c_0)^{-1}$, so that $c_f\int_\R f_z(\xi)\,dz=1$ for every $\xi$ and hence $c_f\int_\R J_{x,k}(z)\,dz=V_{x,k}$. For $W\ge1$ put
\[
 A_{x,k}=c_f\int_{-W}^WJ_{x,k}(z)\,dz .
\]
By Step~2, $\|A_{x,k}-V_{x,k}\|\le ce^{-\alpha_0W}$, so $\|A_{x,k}\|\le c$. By the conjugation identity of Step~1 and $\|J_{x,k}(z)\|\le c_0\|V_{x,k}\|=c_0$ (the computation in the proof of Lemma~\ref{lem:gradient}\ref{it:grad-bound}),
\[
 \|e^{K/2}A_{x,k}e^{-K/2}\|\le c_f\int_{-W}^We^{z/2+1/4}c_0\,dz\le e^{cW}.
\]

\proofstep{Step 4: the approximant $u'$}
Expand $u=\sum_Pc_PP$ over the $q^{2h_B}$ tensor strings $P=\prod_{x\in B}V_{x,k_x}$, where $V_{x,0}=I$. The strings are orthonormal for $q^{-h_B}\Tr_B(P^*P')$, so $\sum_P|c_P|^2\le\|u\|^2\le1$, and the Cauchy--Schwarz inequality gives $\sum_P|c_P|\le q^{h_B}$. Fix an ordering of the sites of $B$. Let $P'$ be the ordered product of the factors $A_{x,k_x}$ over the sites with $k_x\ne0$, and put $u'=\sum_Pc_PP'$. Telescoping over the at most $h_B$ factors with Step~3 gives $\|P'-P\|\le h_Bc^{h_B}e^{-\alpha_0W}$. Hence
\[
 \|u'-u\|\le\eta\qquad\text{for}\qquad W=c'(1+h_B+\log(1/\eta)),
\]
with $c'$ large enough.

\proofstep{Step 5: the gradient of $u'$}
For a matrix $X$ and $v\in\R$ define
\[
 \nabla_v(X)=\mathcal T_v(X)\sqrt\rho-\sqrt\rho\,\mathcal T_v\big(e^{K/2}Xe^{-K/2}\big).
\]
Conjugation by $e^{ivK}$ and by $e^{K/2}$ is multiplicative, so for a product,
\[
 \nabla_v(X_1\cdots X_m)=\sum_{l=1}^m\mathcal T_v(X_1\cdots X_{l-1})\,\nabla_v(X_l)\,\mathcal T_v\big(e^{K/2}X_{l+1}\cdots X_me^{-K/2}\big).
\]
For $P'$, Step~3 bounds the left factors by $c^{h_B}$ and the right factors by $e^{cWh_B}$. For a single factor,
\[
 \nabla_v(A_{x,k})=c_f\int_{-W}^W\Big(\mathcal T_v(J_{x,k}(z))\sqrt\rho-\sqrt\rho\,\mathcal T_v\big(e^{K/2}J_{x,k}(z)e^{-K/2}\big)\Big)dz .
\]
We apply the Cauchy--Schwarz inequality in $z$ against the Gaussian weight of~\eqref{eq:appab-energy-weyl}, whose inverse is at most $e^{(W+1)^2/2}$ on $[-W,W]$:
\[
 \|\nabla_v(A_{x,k})\|_2^2\le2Wc_f^2e^{(W+1)^2/2}\int_\R\big\|\mathcal T_v(J_{x,k}(z))\sqrt\rho-\sqrt\rho\,\mathcal T_v\big(e^{K/2}J_{x,k}(z)e^{-K/2}\big)\big\|_2^2e^{-(z+1)^2/2}\,dz .
\]
Put $g(v)^2=\sum_{x\in B,k}\|\nabla_v(A_{x,k})\|_2^2$. By~\eqref{eq:appab-energy-weyl} with $Y=\sqrt\rho$,
\[
 \int_\R g(v)^2\operatorname{sech}(2\pi v)\,dv\le2Wc_f^2e^{(W+1)^2/2}\,\mathcal E_B(\sqrt\rho).
\]
Each string $P'$ has at most $h_B$ factors, at distinct sites, and $\nabla_v(I)=0$. The product rule and the Cauchy--Schwarz inequality give $\|\nabla_v(P')\|_2\le c^{h_B}e^{cWh_B}\sqrt{h_B}\,g(v)$, and therefore $\|\nabla_v(u')\|_2\le q^{h_B}c^{h_B}e^{cWh_B}\sqrt{h_B}\,g(v)$. Altogether,
\begin{equation}\label{eq:appab-grad-u}
 \Big(\int_\R\|\nabla_v(u')\|_2^2\operatorname{sech}(2\pi v)\,dv\Big)^{1/2}\le e^{c(W^2+h_BW+h_B)}\sqrt{\mathcal E_B(\sqrt\rho)}.
\end{equation}

\proofstep{Step 6: increments of the modular-Hamiltonian flow}
Define $\Phi(v)=\rho^{iv}\mathcal T_v(u')\rho^{-iv}\sqrt\rho$ for $v\in\C$. Expanding $\rho$ and $K$ in eigenbases gives $\Phi(v)=\sum_xe^{ivx}\Phi_x$, a finite sum over real frequencies $x$. For real $v$,
\[
 \Phi(v-i/2)=\rho^{iv}\sqrt\rho\,\mathcal T_v\big(e^{K/2}u'e^{-K/2}\big)\rho^{-iv},
 \qquad\text{so}\qquad
 \Phi(v)-\Phi(v-i/2)=\rho^{iv}\nabla_v(u')\rho^{-iv},
\]
and the Hilbert--Schmidt norm of this difference is $\|\nabla_v(u')\|_2$. Lemma~\ref{lem:strip-multiplier} and~\eqref{eq:appab-grad-u} give
\[
 \int_{-1}^1\|\Phi(v+t)-\Phi(v)\|_2^2\,dv\le c_*^2e^{4\pi|t|}e^{2c(W^2+h_BW+h_B)}\,\mathcal E_B(\sqrt\rho).
\]

\proofstep{Step 7: conclusion}
For real $v$ put $X_v=\mathcal T_v(u')$. Since $\rho^{iv}$ and $\rho^{-it}$ are unitaries commuting with $\sqrt\rho$,
\[
 \|\Phi(v+t)-\Phi(v)\|_2=\big\|\big(\rho^{it}\mathcal T_t(X_v)\rho^{-it}-X_v\big)\sqrt\rho\big\|_2
 =\big\|\big(\mathcal T_t(X_v)-\rho^{-it}X_v\rho^{it}\big)\sqrt\rho\big\|_2 .
\]
The linear map $X\mapsto(\mathcal T_t(X)-\rho^{-it}X\rho^{it})\sqrt\rho$ has norm at most $2$ from the operator norm to the Hilbert--Schmidt norm, since $\|\sqrt\rho\|_2=1$. Only the interaction terms meeting $B$ fail to commute with $u$, so $\|[K,u]\|\le2bh_B$ and $\|\mathcal T_v(u)-u\|\le2bh_B|v|$. For $|v|\le v_0:=\eta/(1+h_B)$, Step~4 therefore gives $\|X_v-u\|\le(1+2b)\eta$, and
\[
 \big\|\big(\mathcal T_t(u)-\rho^{-it}u\rho^{it}\big)\sqrt\rho\big\|_2\le2(1+2b)\eta+\|\Phi(v+t)-\Phi(v)\|_2\qquad(|v|\le v_0).
\]
Average the square of the last norm over $[-v_0,v_0]\subseteq[-1,1]$ and apply Step~6:
\[
 \big\|\big(\mathcal T_t(u)-\rho^{-it}u\rho^{it}\big)\sqrt\rho\big\|_2\le2(1+2b)\eta+\Big(\frac{1+h_B}{2\eta}\Big)^{1/2}c_*e^{2\pi|t|}e^{c(W^2+h_BW+h_B)}\sqrt{\mathcal E_B(\sqrt\rho)} .
\]
Finally, $W=c'(1+h_B+\log(1/\eta))$ gives $W^2+h_BW+h_B\le(c'^2+c'+1)(1+h_B+\log(1/\eta))^2$, and $\log[((1+h_B)/(2\eta))^{1/2}c_*]\le(1+\log c_*)(1+h_B+\log(1/\eta))^2$. This proves~\eqref{eq:source-reg-mod}; the factor $e^{2\pi|t|}$ comes from~\eqref{eq:multiplier-strip}.
\end{proof}

\begin{proof}[Proof of Lemma~\ref{lem:source-reg}]
Write $h_B=|B|$, $d_B=q^{h_B}$, and for faithful states $\tau$ put
\[
 \Psi_B(\tau)=D(\tau\Vert\sigma)-\min\{D(\gamma'\Vert\sigma):\ \gamma'_{B^c}=\tau_{B^c}\}.
\]
By Lemma~\ref{lem:exterior-min}, $\Psi_B(\rho)=D(\rho\Vert\gamma)$.

\proofstep{Step 1: regularization}
For $0<\delta<1$ set $\nu=d_B^{-1}I_B\otimes\rho_{B^c}$ and $r=(1-\delta)\rho+\delta\nu$; then $r$ is faithful and $r_{B^c}=\rho_{B^c}$. Let $\gamma'$ be a state with $\gamma'_{B^c}=\rho_{B^c}$. Pinch $\gamma'$ in a basis $\{|i\rangle\}$ of $\mathcal H_B$. The pinching inequality gives $\gamma'\le d_B\sum_i|i\rangle\langle i|\otimes\langle i|\gamma'|i\rangle$, and each diagonal block is bounded by their sum $\rho_{B^c}$. Hence
\begin{equation}
 \gamma'\le d_B I_B\otimes\rho_{B^c}=d_B^2\nu,\qquad
                   \delta\nu\le r\le d_B^2\nu .                    \label{eq:source-reg-pin}
\end{equation}
The function $r\mapsto\mathcal E_B(\sqrt r)$ is convex on states. Indeed, $\mathcal S^B_t$ is completely positive by~\eqref{eq:appab-heat-cp}; write it in Kraus form $\mathcal S^B_t[X]=\sum_lV_lXV_l^*$. By Lieb's concavity theorem~\cite{Lieb1973} each map $r\mapsto\Tr(r^{1/2}V_lr^{1/2}V_l^*)$ is concave, so $r\mapsto\langle\sqrt r,\mathcal S^B_t[\sqrt r]\rangle_{\rm HS}$ is concave. Since $\mathcal E_B(\sqrt r)=\lim_{t\downarrow0}t^{-1}(\Tr r-\langle\sqrt r,\mathcal S^B_t[\sqrt r]\rangle_{\rm HS})$, the energy is a limit of convex functions. By Lemma~\ref{lem:gradient}\ref{it:grad-bound}, $\|\mathsf G_B\|\le C_0h_B$, so $\mathcal E_B(\sqrt\nu)\le C_0h_B$. Convexity gives
\begin{equation}
         \mathcal E_B(\sqrt r)\le \mathcal E_B(\sqrt\rho)+ch_B\delta .             \label{eq:source-reg-convex}
\end{equation}

\proofstep{Step 2: second derivatives and commutators}
We bound the second $t$-derivatives of the modular and Hamiltonian flows on $\sqrt r$. Let $u$ be a unitary on $B$. In an eigenbasis of $r$ with eigenvalues $r_i$, let $\lambda_u$ be the measure that puts mass $r_j|u_{ij}|^2$ at $\omega=\log r_i-\log r_j$. It has unit mass and $\int e^\omega d\lambda_u=1$. By $u\nu u^*=\nu$ and~\eqref{eq:source-reg-pin}, $uru^*\le d_B^2\nu\le(d_B^2/\delta)r$, so
\[
 \int e^{-\omega}d\lambda_u
 =\Tr(r u^* r^{-1}u r)
 \le \|r^{-1/2}ur^{1/2}\|^2=\|r^{-1/2}uru^*r^{-1/2}\|\le d_B^2/\delta .
\]
Markov's inequality gives the tail bound $\lambda_u(|\omega|>y)\le\min(1,(1+d_B^2/\delta)e^{-y})$, and integrating it gives $(\int\omega^4 d\lambda_u)^{1/2}\le c(1+h_B+\log(1/\delta))^2$. In the eigenbasis of $r$, the $(i,j)$ entry of $r^{-it}ur^{it}\sqrt r$ is $e^{-it\omega_{ij}}u_{ij}\sqrt{r_j}$ with $\omega_{ij}=\log r_i-\log r_j$. Hence the Hilbert--Schmidt norm of its second $t$-derivative is $(\int\omega^4d\lambda_u)^{1/2}$ at every real $t$. For the Hamiltonian flow, the second derivative of $\mathcal T_t(u)\sqrt r$ is $-\mathcal T_t([K,[K,u]])\sqrt r$. By finite range, the interaction terms meeting $B$ have total norm at most $bh_B$ and their supports cover at most $(2a+1)^dh_B$ sites, so $\|[K,[K,u]]\|\le c(1+h_B)^2$.

Put $L=\log r+K$ and $g(t)=(\mathcal T_t(u)-r^{-it}ur^{it})\sqrt r$. Then $g(0)=0$ and $g'(0)=i[L,u]\sqrt r$, so Taylor's formula and the two second-derivative bounds give $\|[L,u]\sqrt r\|_2\le t^{-1}\|g(t)\|_2+ct(1+h_B+\log(1/\delta))^2$ for $0<t\le1$. We bound $\|g(t)\|_2$ by~\eqref{eq:source-reg-mod} applied to $r$ in place of $\rho$, with a parameter $0<\zeta<1/2$ in place of $\eta$, together with~\eqref{eq:source-reg-convex}. This gives
\begin{align}
 b_{\rm com}&:=\sup_{u\in\mathcal U(B)}\|[L,u]\sqrt r\|_2 \nonumber\\
 &\le t^{-1}\!\left(c\zeta+
    e^{c(1+h_B+\log(1/\zeta))^2}\sqrt{\mathcal E_B(\sqrt\rho)+ch_B\delta}\right)
                  +ct(1+h_B+\log(1/\delta))^2 .                  \label{eq:source-reg-difference}
\end{align}

\proofstep{Step 3: from commutators to the free energy}
Let $\bar L=\int_{\mathcal U(B)}gLg^*\,dg$ with normalized Haar measure, and $L'=L-\bar L=\int[L,g]g^*\,dg$. For unitaries $u,w$ on $B$ we have $[L,u]w=[L,uw]-u[L,w]$, so $\|[L,u]w\sqrt r\|_2\le2b_{\rm com}$, and hence $\|L'w\sqrt r\|_2\le2b_{\rm com}$. Taking $w=I$ gives $\Tr(rL'^2)\le4b_{\rm com}^2$. Averaging over $w$ with Haar measure, and using $\int wrw^*dw=\nu$, gives $\Tr(\nu L'^2)\le4b_{\rm com}^2$. Let $\gamma'$ be any state with $\gamma'_{B^c}=\rho_{B^c}$. By~\eqref{eq:source-reg-pin}, $|\Tr(\gamma'L')|\le(\Tr\gamma'L'^2)^{1/2}\le2d_Bb_{\rm com}$. Since $\bar L=I_B\otimes d_B^{-1}\Tr_BL$ is an exterior operator, $\Tr((r-\gamma')\bar L)=0$. Consequently
\[
 D(r\Vert\sigma)-D(\gamma'\Vert\sigma)
  =\Tr((r-\gamma')L)-D(\gamma'\Vert r)\le\Tr((r-\gamma')L')\le2(1+d_B)b_{\rm com} .
\]
Taking for $\gamma'$ the common minimizer for $r$ and $\rho$ (the constraint sets coincide) gives $\Psi_B(r)\le2(1+d_B)b_{\rm com}$.

\proofstep{Step 4: return to $\rho$}
Since the constraint sets for $\rho$ and $r$ coincide, $\Psi_B(\rho)-\Psi_B(r)=D(\rho\Vert\sigma)-D(r\Vert\sigma)=S(r)-S(\rho)+\Tr((\rho-r)K)$. Let $h_2(\delta)=-\delta\log\delta-(1-\delta)\log(1-\delta)$ denote the binary entropy. The entropy of mixing bound $S((1-\delta)\rho+\delta\nu)\le(1-\delta)S(\rho)+\delta S(\nu)+h_2(\delta)$, together with $S(\nu)-S(\rho)=\log d_B-S(B|B^c)_\rho\le2\log d_B$, gives $S(r)-S(\rho)\le h_2(\delta)+2\delta\log d_B$. Next, $\rho-r=\delta(\rho-\nu)$, and $\rho,\nu$ have the same exterior marginal, so only the interaction terms meeting $B$ contribute to $\Tr((\rho-\nu)K)$; their total norm is at most $bh_B$. Hence
\[
 \Psi_B(\rho)-\Psi_B(r)
  \le h_2(\delta)+2\delta\log d_B+2bh_B\delta .
\]
Combining this with Step~3,~\eqref{eq:source-reg-difference} and $\sqrt{x+y}\le\sqrt x+\sqrt y$ bounds $D(\rho\Vert\gamma)=\Psi_B(\rho)$ by
\[
 \kappa_{\rm en}\sqrt{\mathcal E_B(\sqrt\rho)}+\mathrm{(a)}+\mathrm{(b)}+\mathrm{(c)}+\mathrm{(d)},\qquad
 \kappa_{\rm en}=\frac{2(1+d_B)}{t}e^{c(1+h_B+\log(1/\zeta))^2},
\]
where
\begin{gather*}
 \mathrm{(a)}=\frac{2c(1+d_B)\zeta}{t},\qquad
 \mathrm{(b)}=2c(1+d_B)\,t\,(1+h_B+\log(1/\delta))^2,\qquad
 \mathrm{(c)}=\kappa_{\rm en}\sqrt{ch_B\delta},\\
 \mathrm{(d)}=h_2(\delta)+2\delta\log d_B+2bh_B\delta .
\end{gather*}

\proofstep{Step 5: choice of parameters}
Put $b_\eta=1+h_B+\log(1/\eta)$ and choose
\[
 e_0=e^{-c_2b_\eta},\qquad\delta=e^{-M_\delta b_\eta^2},\qquad
 t=\frac{e_0}{c_3(1+h_B+M_\delta b_\eta^2)^2},\qquad\zeta=\frac{te_0}{c_3},
\]
where $c_2=3+\log q$, $c_3\ge\max\{8c,1\}$ with $c\ge1$ a constant for which both~\eqref{eq:source-reg-convex} and~\eqref{eq:source-reg-difference} hold, and $M_\delta\geq2$ is fixed below. Then $0<t\le1$ and $0<\zeta<1/2$. Since $d_B=e^{h_B\log q}$ and $e^{-b_\eta}\leq\eta$, the choice of $c_2$ gives $2(1+d_B)e_0\leq4e^{-2-2h_B}e^{-b_\eta}\le\eta$. We check the four error terms.
\begin{enumerate}[label=\textup{(\alph*)}]
\item $\mathrm{(a)}=2c(1+d_B)e_0/c_3\leq\eta/4$.
\item $\mathrm{(b)}=2c(1+d_B)e_0/c_3\leq\eta/4$, because $1+h_B+\log(1/\delta)=1+h_B+M_\delta b_\eta^2$.
\item We have $1+h_B+\log(1/\zeta)\leq c_4(1+\log M_\delta)b_\eta$ with $c_4$ independent of $M_\delta$, and $t^{-1}\leq c_3(2M_\delta b_\eta^2)^2e^{c_2b_\eta}$. Hence $\kappa_{\rm en}\leq C_{M_\delta}e^{c_5(1+\log M_\delta)^2b_\eta^2}$, with $c_5$ independent of $M_\delta$ and $C_{M_\delta}\ge1$ polynomial in $M_\delta$. Therefore $\mathrm{(c)}\leq C_{M_\delta}\sqrt{ch_B}\,e^{[c_5(1+\log M_\delta)^2-M_\delta/2]b_\eta^2}\leq\eta/4$ once $M_\delta$ is so large that $M_\delta/2-c_5(1+\log M_\delta)^2\ge2+\log(4C_{M_\delta}\sqrt c)$.
\item Since $h_2(\delta)\le\delta(1+\log(1/\delta))$ for $\delta\le1/2$, $\mathrm{(d)}\leq(1+M_\delta b_\eta^2+2h_B\log q+2bh_B)e^{-M_\delta b_\eta^2}\leq\eta/4$ for $M_\delta$ large.
\end{enumerate}
Fix such an $M_\delta$, depending only on $d,q,a,b$. The four errors sum to at most $\eta$, and $\kappa_{\rm en}\leq e^{c_6b_\eta^2}$ for a constant $c_6$ depending only on $d,q,a,b$. This proves~\eqref{eq:source-reg-free} with $C=c_6$.
\end{proof}

\subsection{Regional equilibration with a prescribed exterior marginal}
We apply Lemma~\ref{lem:source-reg} to the output of the regional heat operator of Section~\ref{sec:ckg-gap}. After time $t_R$ the output has regional energy of order $1/t_R$, which makes it close to the purified Gibbs state of an exterior perturbation.

\begin{lemma}[Regional equilibration with a prescribed exterior marginal]\label{lem:general-regional-equilibration}
There are $A_1$ and $C$, depending only on $d,q,a,b_{\rm path}$, with the following property. Fix $s$, a center $i$, $R\ge1$ and $A\ge A_1$, put $B=B(i,R)$ and $t_R=\exp[A(1+R)^{2d}]$, and run the CKG updates centered in $B$ for time $t_R$. Let $Y$ be the positive square root of a density matrix and write $|Z\rangle=e^{-t_R\mathsf G_{B,s}}|Y\rangle$. Then $Z\ge0$, and there is a Gibbs state $\gamma=\sigma_{K_s+F}$ with $F$ Hermitian and supported on $B^c$ such that
\[
 \gamma_{B^c}=\frac{\Tr_B(Z^2)}{\Tr(Z^2)},\qquad
 \big\|Z^2-(\Tr Z^2)\gamma\big\|_1\le Ce^{-R/2},\qquad
 \big\|Z-\|Z\|_2\sqrt\gamma\big\|_2\le Ce^{-R/4}.
\]
If $Z$ is singular, $\gamma$ may be a limit of such Gibbs states.
\end{lemma}

\begin{proof}
We work in the setting of Subsection~\ref{sec:appab-free-energy} with $K=K_s$, $b=b_{\rm path}$, $\sigma=\sigma_s$, and write $\mathsf G=\mathsf G_{B,s}$. Since $Y\ge0$, $Z=\mathcal S^B_{t_R}[Y]\ge0$ by~\eqref{eq:appab-heat-cp}. Put $w=\Tr Z^2=\|Z\|_2^2\le1$.

We first bound the energy of the output. By the spectral theorem, $\langle Z|\mathsf G|Z\rangle=\langle Y|\mathsf Ge^{-2t_R\mathsf G}|Y\rangle\le\sup_{\lambda\ge0}\lambda e^{-2t_R\lambda}=(2et_R)^{-1}$.

Suppose next that $Z$ is invertible. Let $\gamma=\sigma_{K_s+F}$ be the minimizer of Lemma~\ref{lem:exterior-min} for the state $\rho=Z^2/w$, so that $\gamma_{B^c}=\Tr_B(Z^2)/w$. Apply~\eqref{eq:source-reg-free} to $\rho$ with $\eta=e^{-R}<1/2$. Since $\sqrt\rho=Z/\sqrt w$, we have $\mathcal E_B(\sqrt\rho)=\langle Z|\mathsf G|Z\rangle/w$, and multiplying by $w$ gives
\[
 wD(Z^2/w\Vert\gamma)
 \le w e^{-R}
   +e^{C'(1+|B|+R)^2}\sqrt{w\langle Z|\mathsf G|Z\rangle}
 \le e^{-R}+e^{C'(1+|B|+R)^2}(et_R)^{-1/2},
\]
with $C'$ the constant of Lemma~\ref{lem:source-reg}. Since $|B|\le(2R+1)^d$, we have $(1+|B|+R)^2\le C_1(1+R)^{2d}$ with $C_1$ depending only on $d$. For $A\ge A_1:=2C'C_1+2$ the last term is at most $e^{-R}$, so $wD(Z^2/w\Vert\gamma)\le2e^{-R}$. Pinsker's inequality gives $\|Z^2-w\gamma\|_1\le\sqrt{2w\,[wD(Z^2/w\Vert\gamma)]}\le2e^{-R/2}$. The Powers--St\o rmer inequality~\cite{PowersStormer1970} $\|\sqrt X-\sqrt{X'}\|_2^2\le\|X-X'\|_1$ for positive $X,X'$ then gives $\|Z-\sqrt{w\gamma}\|_2\le\sqrt2e^{-R/4}$, and $\sqrt w=\|Z\|_2$. Hence the three conclusions hold with $C=2$.

If $Z$ is singular, replace $Y$ by $Y_\varepsilon=Y+\varepsilon\sqrt\sigma$; since $e^{-t_R\mathsf G}\sqrt\sigma=\sqrt\sigma$, the output is $Z_\varepsilon=Z+\varepsilon\sqrt\sigma$, which is positive definite for every $\varepsilon>0$. The invertible case, applied with $\|Y_\varepsilon\|_2\le1+\varepsilon$ in place of $1$, gives Gibbs states $\gamma_\varepsilon=\sigma_{K_s+F_\varepsilon}$ for which the three conclusions hold up to a factor $(1+\varepsilon)^2$. By compactness of the set of states, $\gamma_{\varepsilon_k}\to\gamma$ along some $\varepsilon_k\downarrow0$, and since $Z_\varepsilon\to Z$, the marginal identity and both norm bounds pass to the limit.
\end{proof}

\section{Construction of the quasi-local unitary}\label{app:unitary-construction}
We prove the lemmas of Section~\ref{sec:general-unitary}. Subsection~\ref{sec:constants-order} first records the order in which all constants are chosen. Subsections~\ref{app:unitary-source} and~\ref{app:unitary-commutators} prove the formula for the derivative of the purification and the commutator decomposition. Subsection~\ref{sec:appab-channels} proves estimates on the physical channels: localization, smoothing, relaxation of a marginal, and approximate nesting. They give the truncation bound in Subsection~\ref{app:flow-truncation} and the locality of the flow in Subsection~\ref{app:unitary-locality}.

\emph{Lieb--Robinson bounds.} Let $K'$ be a sum of interaction terms of range at most $a$ and local strength at most $b$. By the Lieb--Robinson bound~\cite{LR1972}, in the form of~\cite[Theorem~3.1]{NSY2019} with the weighted $F$-functions of~\cite[Eq.~(3.11)]{NSY2019}, there are $\mu_{\rm LR},v_{\rm LR},C_{\rm LR}>0$, depending only on $d,a,b$, such that for operators $O_1,O_2$ supported on disjoint sets $X_1,X_2$ and $t\in\R$,
\begin{equation}\label{eq:appab-LR}
 \big\|[O_1,e^{itK'}O_2e^{-itK'}]\big\|\le C_{\rm LR}\|O_1\|\|O_2\|\min(|X_1|,|X_2|)\,e^{-\mu_{\rm LR}\dist(X_1,X_2)+v_{\rm LR}|t|}.
\end{equation}
These are the rate and velocity used in Lemma~\ref{lem:ckg-local-structure}. We use~\eqref{eq:appab-LR} through the following comparison of evolutions. Let $O$ be supported on $X$, let $\ell\ge1$, and let $K'_\ell$ be the sum of the terms of $K'$ contained in $X^{(\ell)}$. Let $H=K'_\ell+E$, where $E$ is a sum of terms of $K'$ not contained in $X^{(\ell)}$ plus a Hermitian operator acting trivially on $X^{(\ell)}$. Then for $t\in\R$,
\begin{equation}\label{eq:appab-LR-cut}
 \big\|e^{itH}Oe^{-itH}-e^{itK'_\ell}Oe^{-itK'_\ell}\big\|\le C\|O\|\,|X|(1+\ell)^d\min\{1,e^{-\mu_{\rm LR}\ell+v_{\rm LR}|t|}\},
\end{equation}
with $C$ depending only on $d,a,b$. Indeed, if $\ell<a$, then the minimum in~\eqref{eq:appab-LR-cut} is at least $e^{-\mu_{\rm LR}a}$, so the trivial bound $2\|O\|$ suffices. Let $\ell\ge a$. Duhamel's formula bounds the left side by $\int_0^{|t|}\|[E,e^{i\epsilon\tau K'_\ell}Oe^{-i\epsilon\tau K'_\ell}]\|\,d\tau$, where $\epsilon=\operatorname{sgn}t$. The evolved operator is supported in $X^{(\ell)}$, so the Hermitian part of $E$ acting trivially on $X^{(\ell)}$ commutes with it. The remaining terms $k_Z$ of $E$ that meet $X^{(\ell)}$ contain a point at distance more than $\ell$ from $X$ and have diameter at most $a$, so they are disjoint from $X$ and lie at distance at least $\ell-a$ from $X$. Their total norm is at most $b|X^{(\ell)}|\le b|X|(2\ell+1)^d$. Apply~\eqref{eq:appab-LR} to each of them, with $\min(|Z|,|X|)\le|Z|\le(2a+1)^d$; the $\tau$-integral of $e^{v_{\rm LR}\tau}$ over $[0,|t|]$ gives the factor $e^{v_{\rm LR}|t|}/v_{\rm LR}$. The trivial bound $2\|O\|$ gives the minimum.

\subsection{Order of the constants}\label{sec:constants-order}
The constants of Section~\ref{sec:general-proof} and of Appendices~\ref{app:unitary-construction}--\ref{app:general-entropy} are chosen in the following order. Each depends only on $d,q,a,b_{\rm path},M,\xi$ and on the constants chosen before it.
\begin{enumerate}
\item The constant $A$ in $t_R=\exp[A(1+R)^{2d}]$ and $t_j=t_{R_j}$, large enough for Lemmas~\ref{lem:general-regional-equilibration}, \ref{lem:physical-heat} and~\ref{lem:nest}, that is, $A\ge\max\{A_1,A_0,A_0'\}$, where $A_0$ is the constant of Lemma~\ref{lem:physical-heat} with $C_B=(3+2a)^d$.
\item The initial radius $R_0$, large compared with the interaction range and with $A$: we require $R_0\ge\max\{2,a+1\}$ and~\eqref{eq:appab-R0}. Since $\mu_{\rm cut}$ depends only on $d,q,a,b_{\rm path}$, both hold for all $R_0\ge C(1+A)$ with $C$ depending only on $d,q,a,b_{\rm path}$.
\item The constant $C_\ell$ in the scales $\ell_j=\lceil C_\ell(1+R_j)^{2d}\rceil$ of Appendices~\ref{app:unitary-locality}, \ref{app:exterior-response} and~\ref{app:general-entropy} and in the scale $\ell=\lceil C_\ell(1+R)^{2d}\rceil$ of Appendix~\ref{app:gap-single}. These truncation estimates require $C_\ell\ge6$ and $C_\ell\varrho>2A$ for each effective rate $\varrho$ of exponential decay in $r$ occurring in them: the rates denoted $\mu,\mu'$ in the proofs of Lemma~\ref{lem:general-flow}, where $\mu=\mu_{\rm cut}/6$, and of Lemma~\ref{lem:distant-source}, where $\mu=\mu_{\rm cut}/8$, and the rate $c/4$ produced by the rate $c$ of Lemma~\ref{lem:ckg-local-structure} at truncation radius $\lfloor r/4\rfloor$ in Appendix~\ref{app:gap-single}. Then $\log t_J=A(1+R_J)^{2d}\le Ar/C_\ell$ for $r\ge\ell_J$, so that $t_J(1+r)^{C}e^{-\varrho r}\le C'e^{-\varrho r/2}$ for $r\ge\ell_J$, and likewise with $t_R$ for $r\ge\ell$. These choices fix the flow $(\mathsf U_s)$ and its locality constants.
\item The constants $c_1$ and $R_1$ of Lemma~\ref{lem:general-single}.
\item The exponent $m>d^2$ in Section~\ref{sec:ckg-gap}.
\item The radius $R\ge R_1$, large depending on all of the above and on the constant $C_m$ of Lemma~\ref{lem:general-tilted}.
\end{enumerate}

\subsection{The derivative of the purification}\label{app:unitary-source}
To prove Lemma~\ref{lem:general-source}, we first represent the filter $\varphi$ in real time.

\begin{lemma}[Real-time kernel of the filter]\label{lem:appab-filter}
Let $\varphi$ be as in Lemma~\ref{lem:general-source}. Let $\mu_\varphi$ be the law of $y(V_1+V_2)$, where $y$ is uniform on $[0,1]$ and $V_1,V_2$ are independent of $y$ and of each other, with density $2/\cosh(2\pi v)$. Then for every Hamiltonian $Q$ and every matrix $h$, with $\mathcal T^Q_v(h)=e^{ivQ}he^{-ivQ}$,
\begin{equation}\label{eq:appab-phi}
 \varphi(\ad_Q)h=\int_\R\mathcal T^Q_v(h)\,\mu_\varphi(dv),\qquad\int_\R e^{\kappa|v|}\mu_\varphi(dv)\leq\Bigl(\int_\R\frac{2e^{\kappa|v|}\,dv}{\cosh(2\pi v)}\Bigr)^2<\infty\quad(0\le\kappa<2\pi).
\end{equation}
\end{lemma}

\begin{proof}
By~\eqref{eq:appab-sech-fourier}, the density $2/\cosh(2\pi v)$ has total mass one and Fourier transform $\int e^{i\omega v}2\,dv/\cosh(2\pi v)=\operatorname{sech}(\omega/4)$. Hence $\int e^{i\omega v}\mu_\varphi(dv)=\int_0^1\operatorname{sech}^2(y\omega/4)\,dy=\varphi(\omega)$. Applying this to the Bohr components of $h$, on which $\mathcal T^Q_v$ acts by $e^{i\omega v}$, gives the identity. For the moment bound, $|y(V_1+V_2)|\le|V_1|+|V_2|$ and independence give $\int e^{\kappa|v|}\mu_\varphi(dv)\le(\mathbb E e^{\kappa|V_1|})^2$.
\end{proof}

\begin{proof}[Proof of Lemma~\ref{lem:general-source}]
Fix $s$. Duhamel's formula gives
\[
 \partial_s e^{-K_s/2}
 =-\tfrac12\int_0^1 e^{-(1-u)K_s/2}(\partial_s K_s)e^{-uK_s/2}\,du .
\]
Choose an eigenbasis $K_s|m\rangle=E_m|m\rangle$. In the $(m,n)$ entry, the integral multiplies $(\partial_s K_s)_{mn}$ by the scalar
\begin{align*}
 -\tfrac12\int_0^1 e^{-(1-u)E_m/2-uE_n/2}\,du
 &=\frac{e^{-E_m/2}-e^{-E_n/2}}{E_m-E_n}\\
 &=-(e^{-E_m/2}+e^{-E_n/2})
       \frac{\tanh((E_m-E_n)/4)}{E_m-E_n}\\
 &=-\tfrac14(e^{-E_m/2}+e^{-E_n/2})\varphi(E_m-E_n).
\end{align*}
For $E_m=E_n$ the integral equals $-\tfrac12 e^{-E_m/2}$, in agreement with $\varphi(0)=1$. Since $\ad_{K_s}(|m\rangle\langle n|)=(E_m-E_n)|m\rangle\langle n|$, the factor $\varphi(E_m-E_n)$ gives precisely $\varphi(\ad_{K_s})$ acting on $\partial_s K_s$. Multiplication on the left by $e^{-K_s/2}$ supplies the factor $e^{-E_m/2}$, and multiplication on the right supplies $e^{-E_n/2}$. Thus
\[
 \partial_s e^{-K_s/2}
 =-\tfrac14\bigl\{e^{-K_s/2},\varphi(\ad_{K_s})(\partial_s K_s)\bigr\}.
\]

It remains to differentiate the normalization. For $Z_s=\Tr e^{-K_s}$, Duhamel's formula and cyclicity of the trace give
\[
 \partial_s Z_s=-\int_0^1\Tr\!\left(e^{-(1-u)K_s}(\partial_sK_s)e^{-uK_s}\right)du
 =-Z_s\Tr(\sigma_s\partial_sK_s).
\]
Apply the product rule to $\sqrt{\sigma_s}=Z_s^{-1/2}e^{-K_s/2}$ and expand $\partial_s K_s=\sum_Xh_X$:
\begin{align*}
 \partial_s\sqrt{\sigma_s}
 &=Z_s^{-1/2}\partial_s e^{-K_s/2}
      -\frac{\partial_s Z_s}{2Z_s}\sqrt{\sigma_s}\\
 &=-\tfrac14\bigl\{\varphi(\ad_{K_s})(\partial_s K_s),\sqrt{\sigma_s}\bigr\}
      +\tfrac12\Tr(\sigma_s\partial_s K_s)\sqrt{\sigma_s}\\
 &=-\tfrac14\sum_X(\Theta_X\sqrt{\sigma_s}+\sqrt{\sigma_s}\Theta_X).
\end{align*}
Vectorizing gives $\partial_s\Omega_s=\sum_X\mathsf S_X\Omega_s$ by Section~\ref{sec:notation-hs}.

For each $X$, the filter preserves Hermiticity because $\varphi$ is real and even. It preserves the entries with $E_m=E_n$ because $\varphi(0)=1$, so $\Tr(\sigma_s\varphi(\ad_{K_s})h_X)=\Tr(\sigma_sh_X)$. Thus $\Theta_X$ is Hermitian, both multiplication operators in $\mathsf S_X$ are self-adjoint on $\mathfrak h$, and
\[
 \langle\Omega_s|\mathsf S_X|\Omega_s\rangle
 =-\tfrac12\Tr(\sigma_s\Theta_X)
 =-\tfrac12\bigl[\Tr(\sigma_s\varphi(\ad_{K_s})h_X)-\Tr(\sigma_s h_X)\bigr]=0 .
\]

Finally we construct the approximants. For $r\ge1$ let $K_r=\sum_{Z\subseteq X^{(r)}}k_Z(s)$ and, keeping the same scalar,
\[
 \Theta_X^{(r)}=\int_\R\mathcal T^{K_r}_v(h_X)\,\mu_\varphi(dv)-\Tr(\sigma_sh_X)I .
\]
It is Hermitian and supported on $X^{(r)}$. By~\eqref{eq:appab-phi}, $\Theta_X-\Theta_X^{(r)}=\int(\mathcal T^{K_s}_v(h_X)-\mathcal T^{K_r}_v(h_X))\,\mu_\varphi(dv)$. By~\eqref{eq:appab-LR-cut} with $K'=K_s$, $b=b_{\rm path}$, $\ell=r$ and $|X|\le(2a+1)^d$, the integrand is at most $C\|h_X\|(1+r)^de^{-\mu_{\rm LR}r/2}$ for $|v|\le\mu_{\rm LR}r/(2v_{\rm LR})$, and at most $2\|h_X\|$ for all $v$. By~\eqref{eq:appab-phi} with $\kappa=\pi$ and Markov's inequality, $\mu_\varphi(|v|>\mu_{\rm LR}r/(2v_{\rm LR}))\le Ce^{-\pi\mu_{\rm LR}r/(2v_{\rm LR})}$. Hence $\|\Theta_X-\Theta_X^{(r)}\|\le C\|h_X\|e^{-cr}$. The operator $\mathsf S_X^{(r)}=-\tfrac14(\mathsf L_{\Theta_X^{(r)}}+\mathsf R_{\Theta_X^{(r)}})$ is supported on $X^{(r)}$, and $\|\mathsf S_X-\mathsf S_X^{(r)}\|\le\tfrac12\|\Theta_X-\Theta_X^{(r)}\|$. This proves the locality assertion, with $c,C$ depending only on $d,q,a,b_{\rm path}$.
\end{proof}

\subsection{The regional commutator decomposition}\label{app:unitary-commutators}
We prove Lemma~\ref{lem:regional-commutator-decomposition} by induction on $J$.

\begin{proof}[Proof of Lemma~\ref{lem:regional-commutator-decomposition}]
Fix $s$ and $X$, and write $K=K_s$, $\sigma=\sigma_s$, $\Omega=\Omega_s$. Two facts are used throughout. First, $\mathsf T_j\Omega=\Omega$. Second, by~\eqref{eq:parent-def}, $\mathsf T_j|\sigma^{1/4}A\sigma^{1/4}\rangle=|\sigma^{1/4}\mathcal F_j[A]\sigma^{1/4}\rangle$ for every matrix $A$. In an eigenbasis of $K$, with Gibbs weights $p_m$, the factor $[2\cosh((E_m-E_n)/4)]^{-1}$ defining $\Phi_j$ cancels against $\sqrt{p_m}+\sqrt{p_n}=2(p_mp_n)^{1/4}\cosh((E_m-E_n)/4)$. Hence $\Phi_j\sqrt\sigma+\sqrt\sigma\Phi_j=\sigma^{1/4}h_X^{(j)}\sigma^{1/4}$, that is,
\begin{equation}\label{eq:appab-MOmega}
 \mathsf M_j\Omega=\tfrac12\big|\sigma^{1/4}h_X^{(j)}\sigma^{1/4}\big\rangle,\qquad
 \mathsf T_j\mathsf M_j\Omega=\tfrac12\big|\sigma^{1/4}h_X^{(j+1)}\sigma^{1/4}\big\rangle .
\end{equation}

\proofstep{Base case $J=0$}
We first identify the generator $\mathsf L_{B_X}-\mathsf R_{B_X}$ on $\Omega$:
\begin{equation}\label{eq:appab-BX}
 [B_X,\sqrt\sigma]=-\tfrac14(\Theta_X\sqrt\sigma+\sqrt\sigma\Theta_X)+\tfrac12\sigma^{1/4}h_X^{(0)}\sigma^{1/4}.
\end{equation}
Compare the $(m,n)$ entries and write $\omega=E_m-E_n$. If $\omega=0$, the left side vanishes because $p_m=p_n$, and so does the right side, because $\Theta_X$ and $h_X^{(0)}$ have the same entries there. If $\omega\ne0$, the scalar in $\Theta_X$ and $h_X^{(0)}$ does not contribute, and dividing the entry of the right side by $\sqrt{p_n}-\sqrt{p_m}$ gives
\[
 \left[-\tfrac14\coth(\omega/4)\varphi(\omega)+\frac{1}{4\sinh(\omega/4)}\right](h_X)_{mn}
 =w(\omega)(h_X)_{mn},
\]
which is the corresponding entry of the left side divided by the same factor. Since $(\mathsf L_{B_X}-\mathsf R_{B_X})\Omega=|[B_X,\sqrt\sigma]\rangle$, \eqref{eq:appab-BX} and~\eqref{eq:appab-MOmega} give
\[
 (\mathsf L_{B_X}-\mathsf R_{B_X})\Omega=(\mathsf S_X+\mathsf M_0)\Omega .
\]
Apply $\mathsf T_0$ to this identity. Since $\mathsf T_0\mathsf M_0\Omega=\frac12|\sigma^{1/4}h_X^{(1)}\sigma^{1/4}\rangle$, this gives
\begin{equation}\label{eq:appab-base}
 \mathsf T_0\mathsf S_X\Omega
 =\mathsf T_0(\mathsf L_{B_X}-\mathsf R_{B_X})\Omega
        -\tfrac12\big|\sigma^{1/4}h_X^{(1)}\sigma^{1/4}\big\rangle .
\end{equation}
It remains to remove the prefactor $\mathsf T_0$ from the generator. Since $\mathsf T_0\Omega=\Omega$,
\begin{align*}
 (\mathsf T_0-\one)(\mathsf L_{B_X}-\mathsf R_{B_X})\Omega
 &=(\mathsf T_0-\one)(\mathsf S_X+\mathsf M_0)\Omega\\
 &=\bigl(-[\mathsf S_X,\mathsf T_0]+[\mathsf T_0,\mathsf M_0]\bigr)\Omega .
\end{align*}
Substituting this identity into~\eqref{eq:appab-base} proves~\eqref{eq:regional-updated-source} for $J=0$, with remainder $-\tfrac12|\sigma^{1/4}h_X^{(1)}\sigma^{1/4}\rangle$.

\proofstep{Induction step}
Suppose~\eqref{eq:regional-updated-source} holds for $J$. By~\eqref{eq:appab-MOmega} and $\mathsf T_{J+1}\Omega=\Omega$, its remainder satisfies
\begin{align*}
 -\tfrac12|\sigma^{1/4}h_X^{(J+1)}\sigma^{1/4}\rangle
 &=-\mathsf M_{J+1}\Omega\\
 &=[\mathsf T_{J+1},\mathsf M_{J+1}]\Omega
      -\mathsf T_{J+1}\mathsf M_{J+1}\Omega\\
 &=[\mathsf T_{J+1},\mathsf M_{J+1}]\Omega
      -\tfrac12|\sigma^{1/4}h_X^{(J+2)}\sigma^{1/4}\rangle .
\end{align*}
Substituting this into~\eqref{eq:regional-updated-source} for $J$ appends the commutator at scale $J+1$ to the sum and gives~\eqref{eq:regional-updated-source} for $J+1$.

\proofstep{Anti-Hermiticity}
The $h_X^{(j)}$ are Hermitian because the updates preserve Hermiticity. The real even filter defining $\Phi_j$ preserves Hermiticity as well, so $\mathsf M_j$ is self-adjoint. The heat operators $\mathsf T_j$ and $\mathsf S_X$ are self-adjoint, so each commutator in~\eqref{eq:regional-updated-source} is anti-Hermitian. The real odd filter $w$ gives $B_X^*=-B_X$, hence $\mathsf L_{B_X}-\mathsf R_{B_X}$ is also anti-Hermitian. This proves the anti-Hermiticity assertion.
\end{proof}

\begin{corollary}[Finite-scale tangent identity]\label{cor:appab-finite-tangent}
For every $J\ge0$, with $\mathsf J_{X,\le J}=\mathsf L_{B_X}-\mathsf R_{B_X}+\sum_{j=0}^J[\mathsf T_j,\mathsf M_j]$,
\begin{equation}\label{eq:finite-channel-tangent}
 \mathsf S_X\Omega_s=\mathsf J_{X,\le J}\Omega_s
       -\tfrac12\big|\sigma_s^{1/4}h_X^{(J+1)}\sigma_s^{1/4}\big\rangle .
\end{equation}
The proof of Lemma~\ref{lem:regional-commutator-decomposition} uses only~\eqref{eq:parent-def} and $\mathsf T_j\Omega_s=\Omega_s$. Hence~\eqref{eq:finite-channel-tangent} holds verbatim if $K_s$ is replaced throughout (in $\sigma_s$, $\Omega_s$, the filters, the source and the heat operators) by any Hamiltonian $Q$, and $h_X$ by any Hermitian operator.
\end{corollary}

\begin{proof}
Substitute~\eqref{eq:regional-updated-source} into~\eqref{eq:general-flow-split}. The commutator $[\mathsf S_X,\mathsf T_0]\Omega_s$ cancels.
\end{proof}

\subsection{Relaxation and nesting of the physical channels}\label{sec:appab-channels}
The physical channels $\mathcal F_j=e^{t_j\mathcal L_{B_j,s}}$ act on observables. For a Hamiltonian $H$, possibly acting on an idle reference system as well, and $B\subseteq\Lambda$, let $\mathcal L_B[H]$ be the sum of the CKG site generators~\eqref{eq:ckg-obs} centered in $B$ and built from $H$, and $\mathsf G_B[H]$ its doubled-space representative. For $D\subseteq\Lambda$ write $K_D=\sum_{Z\subseteq D}k_Z$ for the cut Hamiltonian. Thus $\mathcal L_B^\Lambda=\mathcal L_B[K]$ and $\mathcal L_B^D=\mathcal L_B[K_D]$ in the notation of Section~\ref{sec:general-unitary}.

\begin{lemma}[Cutting the regional channels]\label{lem:cut-channel}
Let $K$ be a Hamiltonian on $\Lambda$ with range at most $a$ and local strength at most $b$, acting trivially on an idle reference system $\mathcal R$ if one is present. Let $B\subseteq\Lambda$ and $w\ge1$. For $x\in B$ write $K_{x,w}=K_{B(x,w)}$, and put $\mathcal L_B^{(w)}=\sum_{x\in B}\mathcal L_x[K_{x,w}]$, which acts on $B^{(w)}$. Call $H$ \emph{admissible} if $H=\widetilde K+F$, where $\widetilde K$ is a sum of terms of $K$ including every term supported in $B^{(w)}$, and $F$ is Hermitian and acts trivially on $B^{(w)}$ (it may act on $\mathcal R$). There are $c_{\rm cut},\mu_{\rm cut}>0$, depending only on $d,q,a,b$, with the following properties.
\begin{enumerate}
\item For every admissible $H$ and every $t\ge0$,
\[
 \|\mathcal L_B[H]-\mathcal L_B^{(w)}\|_{\rm cb}\le c_{\rm cut}|B|(1+w)e^{-\mu_{\rm cut}w},\qquad
 \|e^{t\mathcal L_B[H]}-e^{t\mathcal L_B^{(w)}}\|_{\rm cb}\le c_{\rm cut}\,t|B|(1+w)e^{-\mu_{\rm cut}w}.
\]
In particular, the channels of two admissible Hamiltonians are at cb distance at most $2c_{\rm cut}t|B|(1+w)e^{-\mu_{\rm cut}w}$, uniformly in $F$.
\item Let $H=K+F$ with $F$ as above, and let $\mathsf G_B^{(w)}=\sum_{x\in B}\mathsf G_x^{(w)}$, where $\mathsf G_x^{(w)}$ is the site term of Lemma~\ref{lem:ckg-local-structure} built from $K_{x,w}$. Then $\mathsf G_B^{(w)}\ge0$ is supported on the two copies of $B^{(w)}$, and for $t\ge0$,
\[
 \big\|e^{-t\mathsf G_B[H]}-e^{-t\mathsf G_B^{(w)}}\big\|_{2\to2}\le c_{\rm cut}\,t|B|e^{-\mu_{\rm cut}w}.
\]
\end{enumerate}
\end{lemma}

\begin{proof}
Fix $x\in B$ and a coupling operator $S=S_{x,u}$, so $\|S\|\le s_q$. Let $H$ be admissible.

\proofstep{Step 1: the jumps}
Write $H=K_{x,w}+E$, where $E$ consists of the terms of $\widetilde K$ not contained in $B(x,w)$, plus $F$. Every term of $K$ contained in $B(x,w)$ belongs to $\widetilde K$, and $F$ acts trivially on $B(x,w)\subseteq B^{(w)}$. Hence~\eqref{eq:appab-LR-cut} with $X=\{x\}$ and $\ell=w$ gives
\begin{equation}\label{eq:appab-cut-jump}
 \big\|e^{i\tau H}Se^{-i\tau H}-e^{i\tau K_{x,w}}Se^{-i\tau K_{x,w}}\big\|\le C(1+w)^d\min\{1,e^{-\mu_{\rm LR}w+v_{\rm LR}|\tau|}\}\qquad(\tau\in\R).
\end{equation}
Let $J^H(\omega)$ and $J^{x,w}(\omega)$ be the jumps~\eqref{eq:ckg-jumps}, with $\beta=1$, built from $H$ and from $K_{x,w}$. For $v\in\R$, conjugating~\eqref{eq:ckg-jumps} by $e^{ivH}$ shows that $e^{ivH}J^H(\omega)e^{-ivH}$ is the integral of $e^{i(\tau+v)H}Se^{-i(\tau+v)H}$ against the same Gaussian weight in $\tau$, and likewise for $K_{x,w}$. Put $\kappa_1=\mu_{\rm LR}/(4v_{\rm LR})$. For $|v|\le\kappa_1w$, insert~\eqref{eq:appab-cut-jump} at time $\tau+v$ and split the $\tau$-integral at $|\tau|=\kappa_1w$; on the inner part $-\mu_{\rm LR}w+v_{\rm LR}(|\tau|+|v|)\le-\mu_{\rm LR}w/2$. This gives
\begin{equation}\label{eq:appab-cut-jump2}
 \sup_\omega\big\|e^{ivH}J^H(\omega)e^{-ivH}-e^{ivK_{x,w}}J^{x,w}(\omega)e^{-ivK_{x,w}}\big\|\le Ce^{-\kappa_2w}\qquad(|v|\le\kappa_1w),
\end{equation}
with $\kappa_2>0$ depending only on $d,a,b$. At $v=0$ this compares the jumps themselves. Moreover $\|J^H(\omega)\|\le c_0s_q$ for every $H$, as in Lemma~\ref{lem:gradient}\ref{it:grad-bound}.

\proofstep{Step 2: the coherent term}
Let $R^H=\sum_u\int\gamma(\omega)J^H(\omega)^*J^H(\omega)\,d\omega$ be the rate operator at $x$, so that the coherent term at $x$ is $\frac i2\tanh(\ad_H/4)(R^H)$. The classical integral $\int_0^\infty\sin(vy)\,dv/\sinh(2\pi v)=\frac14\tanh(y/4)$ gives
\[
 \tanh(\ad_H/4)(R^H)=4\int_0^\infty\frac{\sin(v\ad_H)(R^H)}{\sinh(2\pi v)}\,dv,\qquad
 \sin(v\ad_H)(R^H)=\frac{e^{ivH}R^He^{-ivH}-e^{-ivH}R^He^{ivH}}{2i}.
\]
Let $\Delta_v=\sin(v\ad_H)(R^H)-\sin(v\ad_{K_{x,w}})(R^{x,w})$. We use three bounds.
\begin{itemize}
\item For all $v$, $\|\Delta_v\|\le2\|R^H\|+2\|R^{x,w}\|\le c$.
\item For all $v$, $\|\Delta_v\|\le c|v|$. Indeed $\|\sin(v\ad_H)(R^H)\|\le|v|\,\|[H,R^H]\|$. Next, $[H,J^H(\omega)]$ is the Gaussian integral of $e^{i\tau H}[H,S]e^{-i\tau H}$, and $[H,S]=[\widetilde K,S]$ because $F$ commutes with $S$. Since $\|[\widetilde K,S]\|\le2bs_q$, this gives $\|[H,J^H(\omega)]\|\le2bc_0s_q$, and hence $\|[H,R^H]\|\le c$. The same holds for $K_{x,w}$.
\item For $|v|\le\kappa_1w$, $\|\Delta_v\|\le Ce^{-\kappa_2w}$. This follows from~\eqref{eq:appab-cut-jump2} at $\pm v$, since $e^{ivH}R^He^{-ivH}=\sum_u\int\gamma(\omega)(e^{ivH}J^He^{-ivH})^*(e^{ivH}J^He^{-ivH})\,d\omega$ and the jumps are bounded by $c_0s_q$.
\end{itemize}
Assume $\kappa_1w\ge1$; for smaller $w$ the claim below holds after enlarging $C$. Split the integral $4\int_0^\infty\|\Delta_v\|\,dv/\sinh(2\pi v)$ at the points $v_*=e^{-\kappa_2w}$, $1$ and $\kappa_1w$, and use $\sinh(2\pi v)\ge2\pi v$. The four pieces are at most $cv_*$, then $Ce^{-\kappa_2w}\log(1/v_*)=C\kappa_2we^{-\kappa_2w}$, then $Ce^{-\kappa_2w}$, and finally $ce^{-2\pi\kappa_1w}$. Hence
\[
 \big\|\tanh(\ad_H/4)(R^H)-\tanh(\ad_{K_{x,w}}/4)(R^{x,w})\big\|\le C(1+w)e^{-c'w}.
\]
The factor $1+w$ comes from the logarithm in the second piece.

\proofstep{Step 3: generators and semigroups}
A map $A\mapsto X_1AX_2$ has cb norm at most $\|X_1\|\|X_2\|$. Writing $J^*AJ-J'^*AJ'=J^*A(J-J')+(J-J')^*AJ'$ and similarly for the anticommutator, Steps~1 and~2 give
\[
 \|\mathcal L_x[H]-\mathcal L_x[K_{x,w}]\|_{\rm cb}\le C(1+w)e^{-c'w}+4c_0s_q\sum_u\int\gamma(\omega)\sup_{\omega'}\|J^H(\omega')-J^{x,w}(\omega')\|\,d\omega\le C(1+w)e^{-c'w}.
\]
Summing over $x\in B$ gives the generator bound in~(i). Both semigroups consist of unital completely positive maps, which have cb norm one. Duhamel's formula $e^{t\mathcal L}-e^{t\mathcal L'}=\int_0^te^{(t-v)\mathcal L}(\mathcal L-\mathcal L')e^{v\mathcal L'}\,dv$ then gives the semigroup bound. Admissible Hamiltonians include $K$, $K_D$ for every $D\supseteq B^{(w)}$, and $K_D+F$ with $F$ acting trivially on $B^{(w)}$.

\proofstep{Step 4: the doubled heat operators}
Let $H=K+F$. For $x\in B$, $F$ is supported outside $B(x,w)$, so Lemma~\ref{lem:ckg-local-structure}, with $Q=K$ and $r=w\le r_F$, gives $\|\mathsf G_x[H]-\mathsf G_x^{(w)}\|_{2\to2}\le Ce^{-cw}$. The site term $\mathsf G_x^{(w)}$ is the site term of the Hamiltonian $K_{x,w}$, so it is positive by the same lemma and supported on the two copies of $B(x,w)$. Both $\mathsf G_B[H]$ and $\mathsf G_B^{(w)}$ are positive, so their semigroups are contractions, and Duhamel's formula gives the bound in~(ii). We take $c_{\rm cut}$ and $\mu_{\rm cut}$ to cover all the constants above.
\end{proof}

\begin{lemma}[Smoothing for KMS-symmetric semigroups]\label{lem:smoothing}
Let $\mathcal L$ be a Lindblad generator on observables of a finite-dimensional system that satisfies KMS detailed balance~\eqref{eq:kms} with respect to a faithful state $\sigma$, and let $\mathcal P_t=e^{t\mathcal L}$. Then for every $t>0$,
\[
 \|\partial_t\mathcal P_t\|_{\infty\to\infty}\le\frac{e\,(1+\log\|\sigma^{-1}\|)}{t}.
\]
This applies to $\mathcal L\otimes\id_{\mathcal R}$ for an idle reference system $\mathcal R$, with $\sigma$ replaced by $\sigma\otimes\tau$ for any faithful state $\tau$ on $\mathcal R$ (Section~\ref{sec:notation-kms}).
\end{lemma}

\begin{proof}
For $p\ge2$ put $\|X\|_{p,\sigma}=\|\sigma^{1/(2p)}X\sigma^{1/(2p)}\|_p$. In the coordinates of~\eqref{eq:parent-def}, $\mathcal W_\sigma\mathcal P_\zeta\mathcal W_\sigma^{-1}=e^{-\zeta\mathcal G}$, where $\mathcal G$ is represented by $\mathsf G\ge0$; so $\mathcal P_\zeta$ is defined for complex $\zeta$ and is a contraction for $\|\cdot\|_{2,\sigma}$ whenever $\Re\zeta\ge0$. For real $\zeta\ge0$, $\mathcal P_\zeta$ is unital and completely positive, hence a contraction in operator norm.

Fix $|\psi|\le\pi/2$, put $\mathcal W_\sigma^z[A]=\sigma^{z/4}A\sigma^{z/4}$, and consider on the strip $0\le\Re z\le1$
\[
 \Xi(z)=\mathcal W_\sigma^{z}\,\mathcal P_{te^{i\psi z}}\,\mathcal W_\sigma^{-z}=\mathcal W_\sigma^{z-1}e^{-te^{i\psi z}\mathcal G}\mathcal W_\sigma^{1-z}.
\]
In finite dimension $\Xi$ is entire. It is bounded on the strip because $\Re(te^{i\psi z})\ge0$ there, so $\|e^{-te^{i\psi z}\mathcal G}\|_{2\to2}\le1$, and because $\|\sigma^{(1-z)/4}\|\le1$ and $\|\sigma^{(z-1)/4}\|\le\|\sigma^{-1}\|^{1/4}$. On the line $\Re z=0$, $\mathcal W_\sigma^{iy}$ is multiplication on both sides by the unitary $\sigma^{iy/4}$ and $te^{i\psi z}$ is real and positive, so $\Xi(iy)$ is a contraction in operator norm. On the line $\Re z=1$, $\Xi(1+iy)=\mathcal W_\sigma^{iy}e^{-te^{i\psi(1+iy)}\mathcal G}\mathcal W_\sigma^{-iy}$ is a contraction in Hilbert--Schmidt norm. The three-lines theorem for Schatten norms (Stein interpolation) gives that $\Xi(2/p)$ is a contraction for $\|\cdot\|_p$. Since $\mathcal W_\sigma^{2/p}[X]=\sigma^{1/(2p)}X\sigma^{1/(2p)}$, this says that $\mathcal P_\zeta$ is a contraction for $\|\cdot\|_{p,\sigma}$ whenever $|\arg\zeta|\le\pi/p$.

For real $t>0$, the disc of radius $t\sin(\pi/p)\ge2t/p$ about $t$ lies in this sector. Cauchy's estimate gives $\|\partial_t\mathcal P_t\|_{(p,\sigma)\to(p,\sigma)}\le p/(2t)$. By H\"older's inequality, $\|X\|_{p,\sigma}\le\|X\|_\infty\le\|\sigma^{-1}\|^{1/p}\|X\|_{p,\sigma}$. Hence $\|\partial_t\mathcal P_t\|_{\infty\to\infty}\le\|\sigma^{-1}\|^{1/p}p/(2t)$. Choosing $p=\max(2,\log\|\sigma^{-1}\|)$ gives $\|\sigma^{-1}\|^{1/p}\le e$ and the claim.
\end{proof}

\begin{lemma}[Regional relaxation of a fixed marginal]\label{lem:physical-heat}
Fix $s$ and write $K=K_s$. Assume that strong LPPL (Definition~\ref{def:intro-slppl}) holds for $K$ at observation diameter $a$, with constants $M,\xi$. Let $Y\subseteq\Lambda$ with $\diam Y\le a$, let $R\ge1$, and let $B\supseteq Y^{(R)}$ with $|B|\le C_B(1+R)^d$. There are $A_0,c,C>0$, depending only on $d,q,a,b_{\rm path},M,\xi$ and $C_B$, such that for every $A\ge A_0$, with $t_R=\exp[A(1+R)^{2d}]$,
\[
 \sup_{\rho}\big\|(e^{t\mathcal L_{B,*}^\Lambda}[\rho])_Y-(\sigma_K)_Y\big\|_1\le Ce^{-cR}\qquad(t\ge t_R),
\]
where the supremum is over all states $\rho$.
\end{lemma}

\begin{proof}
It suffices to prove the bound at $t=t_R$ for every input: for $t>t_R$ apply it to the state $e^{(t-t_R)\mathcal L^\Lambda_{B,*}}[\rho]$. The width $w\ge\max\{1,a\}$, the precision $\eta\in(0,1/2)$, the averaging fraction $\theta\in(0,1/2]$ and $A_0$ are fixed in Step~5.

\proofstep{Step 1: localization}
Let $D=B^{(w)}$, $n=|D|$, and let $\mathcal P_u=e^{u\mathcal L^D_B}$ $(u\ge0)$ be the cut Heisenberg semigroup on $\mathcal B(\mathcal H_D)$. Both $K$ and $K_D$ are admissible in Lemma~\ref{lem:cut-channel}, applied with $b=b_{\rm path}$, so
\begin{equation}\label{eq:appab-ph-loc}
 \big\|e^{t_R\mathcal L^\Lambda_B}-\mathcal P_{t_R}\otimes\id_{D^c}\big\|_{\rm cb}\le2c_{\rm cut}t_R|B|(1+w)e^{-\mu_{\rm cut}w}.
\end{equation}
For every state $\rho$ on $\mathcal H$, the marginal on $D$ of $(\mathcal P_{t_R,*}\otimes\id)(\rho)$ is $\mathcal P_{t_R,*}(\rho_D)$ with $\rho_D=\Tr_{D^c}\rho$, and $Y\subseteq D$. Hence, at the cost~\eqref{eq:appab-ph-loc}, it suffices to bound $\|(\mathcal P_{t_R,*}\rho_0)_Y-(\sigma_K)_Y\|_1$ for states $\rho_0$ on $\mathcal H_D$. By continuity in $\rho_0$ we may assume $\rho_0$ faithful.

\proofstep{Step 2: the time-averaged energy}
Put $\rho_u=\mathcal P_{u,*}\rho_0$ and $\sigma_D=\sigma_{K_D}$. The generator $\mathcal L^D_B$ satisfies KMS detailed balance with respect to the faithful state $\sigma_D$. It need not be primitive, and~\eqref{eq:gw-ep} does not require primitivity. Let $\mathcal E^D_B$ be the regional energy of Subsection~\ref{sec:appab-free-energy} for the Hamiltonian $K_D$ on the volume $D$. Each $\rho_u$ is faithful. Indeed, write $\mathcal L^D_{B,*}(\rho)=G\rho+\rho G^*+\Phi(\rho)$, with $\Phi(\rho)$ the sum of the terms $J\rho J^*$ integrated against the Gaussian rate, which is completely positive. Duhamel's formula then gives $\rho_u\ge e^{uG}\rho_0e^{uG^*}$, which is positive definite because $\rho_0$ is and $e^{uG}$ is invertible. Integrating~\eqref{eq:gw-ep} between $u_1\le u_2$ gives
\begin{equation}\label{eq:appab-ph-energy}
 \int_{u_1}^{u_2}\mathcal E^D_B(\sqrt{\rho_u})\,du
 \le D(\rho_{u_1}\Vert\sigma_D)-D(\rho_{u_2}\Vert\sigma_D)
 \le \log\|\sigma_D^{-1}\|\le c_Dn,
\end{equation}
with $c_D=\log q+2b_{\rm path}$. Here we used $D(\tau\Vert\sigma_D)\le\log\|\sigma_D^{-1}\|$ for every state $\tau$, and $\|\sigma_D^{-1}\|\le q^ne^{2\|K_D\|}$ with $\|K_D\|\le b_{\rm path}n$.

\proofstep{Step 3: comparison at a fixed time}
Fix $u\ge0$. Lemma~\ref{lem:source-reg}, applied with $K_D$ on the volume $D$ and the region $B$, gives a Hermitian $F_u$ supported on $D\setminus B$ such that $\gamma_u=\sigma_{K_D+F_u}$ satisfies
\[
 D(\rho_u\Vert\gamma_u)\le\eta+e^{C(1+|B|+\log(1/\eta))^2}\sqrt{\mathcal E^D_B(\sqrt{\rho_u})}.
\]
We realize $\gamma_u$ as a marginal of a Gibbs state in the original volume. Cancel the interaction terms crossing $\partial D$:
\[
 F'_u=F_u-\sum_{Z\cap D\ne\varnothing,\ Z\not\subseteq D}k_Z(s).
\]
Then $K+F'_u=(K_D+F_u)+K_{\Lambda\setminus D}$ is a sum of two commuting Hamiltonians on $D$ and on $\Lambda\setminus D$. Hence $\sigma_{K+F'_u}=\gamma_u\otimes\sigma_{K_{\Lambda\setminus D}}$, and $(\sigma_{K+F'_u})_Y=(\gamma_u)_Y$. Every crossing term $Z$ contains a point at distance more than $w$ from $B$ and has diameter at most $a$. Since $w\ge a$, it does not meet $B$. Thus $F'_u$ is Hermitian and supported in $\Lambda\setminus B$. Since $Y^{(R)}\subseteq B$,
\[
 \dist(Y,\supp F'_u)\ge R\ge1,
\]
and strong LPPL gives $\|(\gamma_u)_Y-(\sigma_K)_Y\|_1\le Me^{-R/\xi}$. Pinsker's inequality for $\rho_u$ and $\gamma_u$, and $\sqrt{x+y}\le\sqrt x+\sqrt y$, give
\[
 \|(\rho_u)_Y-(\sigma_K)_Y\|_1\le Me^{-R/\xi}+\sqrt{2\eta}+\sqrt2\,e^{C(1+|B|+\log(1/\eta))^2/2}\,\mathcal E^D_B(\sqrt{\rho_u})^{1/4}.
\]
Average over $u\in[(1-\theta)t_R,t_R]$. Jensen's inequality for the concave function $y\mapsto y^{1/4}$ and~\eqref{eq:appab-ph-energy} give
\begin{equation}\label{eq:appab-ph-avg}
 \frac{1}{\theta t_R}\int_{(1-\theta)t_R}^{t_R}\|(\rho_u)_Y-(\sigma_K)_Y\|_1\,du
 \le Me^{-R/\xi}+\sqrt{2\eta}
  +\sqrt2\,e^{C(1+|B|+\log(1/\eta))^2/2}\Big(\frac{c_Dn}{\theta t_R}\Big)^{1/4}.
\end{equation}

\proofstep{Step 4: the final time}
Lemma~\ref{lem:smoothing}, applied to $\mathcal L^D_B$ and $\sigma_D$, gives $\|\partial_u\mathcal P_u\|_{\infty\to\infty}\le e(1+c_Dn)/u$. Let $O$ be Hermitian on $Y$ with $\|O\|\le1$, and let $u\in[(1-\theta)t_R,t_R]$. Then
\[
 |\Tr((\rho_{t_R}-\rho_u)O)|=|\Tr(\rho_0(\mathcal P_{t_R}-\mathcal P_u)[O])|\le\int_u^{t_R}\|\partial_v\mathcal P_v\|_{\infty\to\infty}\,dv\le\frac{e(1+c_Dn)\theta}{1-\theta}\le2e(1+c_Dn)\theta .
\]
Average over $u$, combine with~\eqref{eq:appab-ph-avg}, and take the supremum over such $O$:
\begin{equation}\label{eq:appab-ph-final}
 \|(\rho_{t_R})_Y-(\sigma_K)_Y\|_1\le Me^{-R/\xi}+\sqrt{2\eta}
  +\sqrt2\,e^{C(1+|B|+\log(1/\eta))^2/2}\Big(\frac{c_Dn}{\theta t_R}\Big)^{1/4}+2e(1+c_Dn)\theta .
\end{equation}

\proofstep{Step 5: choice of the parameters}
We take the following explicit functions of $A$, $R$ and $B$; the constant $A_0$ is then fixed in~(c) below:
\begin{equation}\label{eq:appab-ph-w}
 w=c_4\bigl(R+A(1+R)^{2d}+\log(2+|B|)\bigr),\quad c_4=\max\{1,a,2/\mu_{\rm cut}\},\qquad
 \eta=e^{-(1+R)},\qquad\theta=\frac{e^{-(1+R)}}{2(1+c_Dn)} .
\end{equation}
Here $A(1+R)^{2d}=\log t_R$, and $w\ge c_4\ge\max\{1,a\}$. Since $D$ is covered by the balls of radius $w$ about the sites of $B$,
\begin{equation}\label{eq:appab-ph-n}
 n\le|B|(2w+1)^d\le C_2(1+A)^d(1+R)^{d+2d^2},
\end{equation}
which grows only polynomially in $A$. We bound the error terms.
\begin{enumerate}[label=\textup{(\alph*)}]
\item By the choice of $c_4$, $e^{-\mu_{\rm cut}w}\le e^{-2R}t_R^{-2}(2+|B|)^{-2}$, so the right side of~\eqref{eq:appab-ph-loc} is at most $2c_{\rm cut}(1+w)e^{-2R}/t_R$. For $A\ge1$, $(1+w)/t_R\le C(1+A)(1+R)^{2d}e^{-A(1+R)^{2d}}\le C$, so this term is at most $Ce^{-2R}$.
\item $\sqrt{2\eta}=\sqrt2e^{-(1+R)/2}$ and $2e(1+c_Dn)\theta=e^{-R}$.
\item By $|B|\le C_B(1+R)^d$, $(1+|B|+\log(1/\eta))^2\le C_3(1+R)^{2d}$. By~\eqref{eq:appab-ph-n}, $c_Dn/(\theta t_R)\le C_4(1+A)^{2d}(1+R)^{2d+4d^2}e^{1+R}e^{-A(1+R)^{2d}}$. Hence the third term of~\eqref{eq:appab-ph-final} is at most
\[
 \sqrt2\exp\Big[\frac{CC_3}{2}(1+R)^{2d}+\frac14\Big(\log C_4+2d\log(1+A)+(2d+4d^2)\log(1+R)+1+R-A(1+R)^{2d}\Big)\Big].
\]
Since $(1+R)^{2d}\ge\max\{R,\log(1+R)\}$, this is at most $\sqrt2e^{-R}$ for $A\ge A_0$, with $A_0$ depending only on $d,q,a,b_{\rm path}$ and $C_B$.
\end{enumerate}
Substituting~(a)--(c) into~\eqref{eq:appab-ph-loc} and~\eqref{eq:appab-ph-final} gives $\|(e^{t_R\mathcal L^\Lambda_{B,*}}[\rho])_Y-(\sigma_K)_Y\|_1\le(M+C)e^{-cR}$ for every state $\rho$, with $c=\min\{1/\xi,1/2\}$. By the reduction at the start, this proves the lemma.
\end{proof}

\begin{lemma}[Approximate nesting of the physical channels]\label{lem:nest}
There is $A_0'$, depending only on $d,q,a,b_{\rm path}$, with the following property. Let $A\ge A_0'$, and let $R_j$, $t_j$ and $\mathcal F_j=e^{t_j\mathcal L_{B_j,s}}$ be as in Section~\ref{sec:general-unitary}, where $R_0\ge2$ satisfies
\begin{equation}\label{eq:appab-R0}
 A(1+R')^{2d}+d\log(2R'+1)+\mu_{\rm cut}(R'+1)\le\frac{\mu_{\rm cut}}8R'^{2d+1}
 \quad\text{and}\quad\log(1+R')\le\frac{\mu_{\rm cut}}8R'
 \qquad(R'\ge R_0),
\end{equation}
with $\mu_{\rm cut}$ the rate of Lemma~\ref{lem:cut-channel} for $b=b_{\rm path}$. Then for every $s$, every center and all $0\le k<j$,
\begin{equation}
        \|\mathcal F_j\mathcal F_k-\mathcal F_j\|_{\rm cb}\le c e^{-c'R_j},                    \label{e:nest}
\end{equation}
where $c,c'>0$ depend only on $d,q,a,b_{\rm path}$ and $A$. No spatial mixing assumption is used.
\end{lemma}

\begin{proof}
Fix $s$, a center $i$ and $0\le k<j$. Write $K=K_s$, $R=R_j$, $B=B_j$, $B_k=B(i,R_k)$ and $B_{1/2}=B(i,\lfloor R/2\rfloor)$. On states the order of composition reverses: $(\mathcal F_j\mathcal F_k)_*=\mathcal F_{k,*}\mathcal F_{j,*}$. The cb norm of a map on observables equals the diamond norm of its predual. For all states $\rho,\gamma$, the triangle inequality and contractivity of $\mathcal F_{k,*}$ in trace norm give
\begin{equation}\label{eq:appab-nest-triangle}
 \|\mathcal F_{k,*}\mathcal F_{j,*}\rho-\mathcal F_{j,*}\rho\|_1\le2\|\mathcal F_{j,*}\rho-\gamma\|_1+\|\mathcal F_{k,*}\gamma-\gamma\|_1,
\end{equation}
and the same holds with an idle reference system.

\proofstep{Step 1: cut channels and inputs}
Let $w$ be given by~\eqref{eq:appab-ph-w} with $R=R_j$, and put $D=B^{(w)}$ and $n=|D|$; then~\eqref{eq:appab-ph-n} holds with $C_B=3^d$. Put $\mathcal F^D_j=e^{t_j\mathcal L^D_B}$ and $\mathcal F^D_k=e^{t_k\mathcal L^D_{B_k}}$. Since $B_k^{(w)}\subseteq D$, Lemma~\ref{lem:cut-channel}\,(i) applies to both channels. As in Step~5(a) of the proof of Lemma~\ref{lem:physical-heat}, and since $t_k\le t_j$, $\|\mathcal F_j-\mathcal F^D_j\|_{\rm cb}+\|\mathcal F_k-\mathcal F^D_k\|_{\rm cb}\le Ce^{-2R}$. Unital completely positive maps have cb norm one, so
\[
 \|\mathcal F_j\mathcal F_k-\mathcal F_j\|_{\rm cb}\le\|\mathcal F^D_j\mathcal F^D_k-\mathcal F^D_j\|_{\rm cb}+2Ce^{-2R}.
\]
The cut channels act on $\mathcal B(\mathcal H_D)$, tensored with $\id_{D^c}$, so the cb norm on the right is that of their restrictions to $\mathcal B(\mathcal H_D)$. Let $\Psi=\mathcal F^D_{k,*}\mathcal F^D_{j,*}-\mathcal F^D_{j,*}$. Since $\Psi\otimes\id$ preserves Hermiticity, $\|\Psi\|_\diamond\le2\sup_\rho\|(\Psi\otimes\id)\rho\|_1$, the supremum over states; by convexity, Schmidt decomposition and continuity, faithful states $\rho_0$ on $\mathcal H_D\otimes\mathcal R$ with $\dim\mathcal R=\dim\mathcal H_D$ suffice.

\proofstep{Step 2: the output is close to a tilted Gibbs state}
Fix a faithful state $\rho_0$ on $\mathcal H_D\otimes\mathcal R$ with $\dim\mathcal R=\dim\mathcal H_D$, and put $\rho_u=(e^{u\mathcal L^D_B}_*\otimes\id_{\mathcal R})\rho_0$. The generator $\mathcal L^D_B\otimes\id_{\mathcal R}$ satisfies KMS detailed balance with respect to $\hat\sigma=\sigma_{K_D}\otimes I_{\mathcal R}/\dim\mathcal R$, with representative $\mathsf G^D_B\otimes\one_{\mathcal R}$ (Section~\ref{sec:notation-kms}). Moreover $\log\|\hat\sigma^{-1}\|\le c_Dn+n\log q=:c_D'n$. As in Step~2 of the proof of Lemma~\ref{lem:physical-heat}, with $\theta=e^{-(1+R)}/[2(1+c_D'n)]$,
\[
 \int_{(1-\theta)t_j}^{t_j}\mathcal E^D_B(\sqrt{\rho_u})\,du\le c_D'n .
\]
The function $u\mapsto\mathcal E^D_B(\sqrt{\rho_u})$ is continuous, so there is $u_*\in[(1-\theta)t_j,t_j]$, depending on $\rho_0$, at which it is at most its average. Since every $\mathsf G_x\ge0$,
\[
 \mathcal E^D_{B_{1/2}}(\sqrt{\rho_{u_*}})\le\mathcal E^D_B(\sqrt{\rho_{u_*}})\le\frac{c_D'n}{\theta t_j}.
\]
Apply Lemma~\ref{lem:source-reg} with $K_D$ on the volume $D$, the idle reference $\mathcal R$, the region $B_{1/2}$ and $\eta=e^{-(1+R)}$. Its comparison state is $\hat\sigma$, the Gibbs state of $K_D\otimes I_{\mathcal R}$, so it gives a Hermitian $F$ acting trivially on $B_{1/2}$, supported on $D\setminus B_{1/2}$ together with $\mathcal R$, such that $\gamma=\sigma_{K_D+F}$ satisfies, by Pinsker's inequality,
\[
 \|\rho_{u_*}-\gamma\|_1\le\sqrt{2\eta}+\sqrt2\,e^{C(1+|B|+\log(1/\eta))^2/2}\Big(\frac{c_D'n}{\theta t_j}\Big)^{1/4}.
\]
As in Step~5(c) of the proof of Lemma~\ref{lem:physical-heat}, the right side is at most $Ce^{-R/2}$ once $A\ge A_0'$, with $A_0'$ depending only on $d,q,a,b_{\rm path}$. Lemma~\ref{lem:smoothing} for $\mathcal L^D_B\otimes\id_{\mathcal R}$ and $\hat\sigma$ gives, as in Step~4 of that proof, $\|\rho_{t_j}-\rho_{u_*}\|_1\le2e(1+c_D'n)\theta=e^{-R}$. Hence
\begin{equation}\label{eq:appab-nest-close}
 \|(\mathcal F^D_{j,*}\otimes\id_{\mathcal R})\rho_0-\gamma\|_1\le Ce^{-R/2}.
\end{equation}

\proofstep{Step 3: the tilted Gibbs state is almost invariant}
Let $\mathcal L_{B_k}[K_D+F]$ be the CKG generator with updates centered in $B_k$ built from $K_D+F$. Each of its site generators satisfies KMS detailed balance with respect to $\gamma=\sigma_{K_D+F}$, so its predual annihilates $\gamma$, and $e^{t_k\mathcal L_{B_k}[K_D+F]}_*\gamma=\gamma$. Put $w'=\lfloor R/2\rfloor-R_k$. Then $B_k^{(w')}\subseteq B_{1/2}$, so both $K_D$ and $K_D+F$ are admissible in Lemma~\ref{lem:cut-channel} for the region $B_k$ and the width $w'$: $K_D$ contains every term supported in $B_k^{(w')}\subseteq D$, and $F$ acts trivially on $B_{1/2}$. The lemma bounds the difference of the two channels uniformly in $F$:
\begin{equation}\label{eq:appab-nest-inv}
 \|(\mathcal F^D_{k,*}\otimes\id_{\mathcal R})\gamma-\gamma\|_1\le2c_{\rm cut}t_k|B_k|(1+w')e^{-\mu_{\rm cut}w'} .
\end{equation}
We now use the growth of the scales and~\eqref{eq:appab-R0}. Since $R_j\ge R_{k+1}\ge R_k^{2d+1}$ and $R_k\ge2$, we have $w'\ge R_j/2-R_k-1\ge1$. Moreover, \eqref{eq:appab-R0} with $R'=R_k$ gives $\log t_k+\log|B_k|+\mu_{\rm cut}(R_k+1)\le\mu_{\rm cut}R_j/8$, and with $R'=R_j$ it gives $\log(1+w')\le\mu_{\rm cut}R_j/8$. Hence the right side of~\eqref{eq:appab-nest-inv} is at most $2c_{\rm cut}e^{-\mu_{\rm cut}R_j/4}$.

\proofstep{Step 4: conclusion}
By~\eqref{eq:appab-nest-triangle}, \eqref{eq:appab-nest-close} and~\eqref{eq:appab-nest-inv}, $\|(\Psi\otimes\id_{\mathcal R})\rho_0\|_1\le2Ce^{-R/2}+2c_{\rm cut}e^{-\mu_{\rm cut}R/4}$ for every faithful $\rho_0$. By Step~1,
\[
 \|\mathcal F_j\mathcal F_k-\mathcal F_j\|_{\rm cb}\le2Ce^{-2R}+4Ce^{-R/2}+4c_{\rm cut}e^{-\mu_{\rm cut}R/4}\le ce^{-c'R_j},
\]
with $c'=\min\{1/2,\mu_{\rm cut}/4\}$. This proves~\eqref{e:nest}.
\end{proof}

\subsection{Truncation of the generator}\label{app:flow-truncation}
We prove Lemma~\ref{lem:general-iterated-remainder}.

\begin{proof}[Proof of Lemma~\ref{lem:general-iterated-remainder}]
Constants depend only on $d,q,a,b_{\rm path},M,\xi$ and $A$. We begin with the largest update. Apply Lemma~\ref{lem:physical-heat} with $Y=X$, $B=B_J$, $R=R_J-\diam X$ and $t=t_J$. Its hypotheses hold: $B_J=B(x_X,R_J)\supseteq X^{(R_J-\diam X)}$ because $x_X\in X$; $|B_J|\le(2R_J+1)^d\le(3+2a)^d(1+R)^d$; $R\ge R_0-a\ge1$; and $t_J\ge t_R$. Since $h_X^{(0)}=h_X-\Tr(\sigma_s h_X)I$ is Hermitian and supported on $X$, duality gives
\[
 \|\mathcal F_J[h_X^{(0)}]\|
 =\sup_\rho\big|\Tr\big[h_X\big((\mathcal F_{J,*}[\rho])_X-(\sigma_s)_X\big)\big]\big|
 \le C\|h_X\|e^{-cR_J}.
\]

For the smaller updates $k<J$, \eqref{e:nest} bounds $\|\mathcal F_J\mathcal F_k-\mathcal F_J\|_{\infty\to\infty}$ by $Ce^{-cR_J}$. Since $\mathcal F_J[h_X^{(k+1)}]-\mathcal F_J[h_X^{(k)}]=(\mathcal F_J\mathcal F_k-\mathcal F_J)[h_X^{(k)}]$, telescoping gives
\[
 h_X^{(J+1)}-\mathcal F_J[h_X^{(0)}]
 =\sum_{k=0}^{J-1}(\mathcal F_J\mathcal F_k-\mathcal F_J)[h_X^{(k)}].
\]
The updates are unital contractions, so $\|h_X^{(k)}\|\le\|h_X^{(0)}\|\le2\|h_X\|$. Consequently $\|h_X^{(J+1)}\|\le C(1+J)\|h_X\|e^{-cR_J}$. Since $R_{j+1}=\lceil R_j^{2d+1}\rceil$, $R_J\ge R_0^{(2d+1)^J}$ grows doubly exponentially in $J$, and the factor $1+J$ is absorbed by decreasing $c$. This proves the bound on $\|h_X^{(J+1)}\|$. By the Schatten--H\"older inequality, $\|\sigma_s^{1/4}h_X^{(J+1)}\sigma_s^{1/4}\|_2\le\|h_X^{(J+1)}\|$. Hence the remainder in~\eqref{eq:finite-channel-tangent} has norm at most $C\|h_X\|e^{-cR_J}$ and vanishes as $J\to\infty$.

It remains to sum the omitted commutators. By~\eqref{eq:appab-sech-fourier}, for every matrix $h$,
\[
 [2\cosh(\ad_{K_s}/4)]^{-1}h=\int_\R e^{ivK_s}he^{-ivK_s}\operatorname{sech}(2\pi v)\,dv,
\]
an average against a positive kernel of mass $\frac12$. Thus $\|\mathsf M_j\|\le\|\Phi_j\|\le\frac12\|h_X^{(j)}\|$, and since $\|\mathsf T_j\|\le1$,
\[
 \sum_{j>J}\|[\mathsf T_j,\mathsf M_j]\|
 \le\sum_{j>J}\|h_X^{(j)}\|
 \le C\|h_X\|\sum_{j>J}j e^{-cR_{j-1}}\le C'\|h_X\|e^{-c'R_J}.
\]
For the second inequality we used the bound on $\|h_X^{(J+1)}\|$ with $j-1$ in place of $J$. For the last, use $R_{j-1}\ge R_J+(j-J-1)$ and absorb $1+J$ into the exponential by decreasing $c$. This proves that the series for $\mathsf J_X$ converges in operator norm and gives the bound on $\|\mathsf J_X-\mathsf J_{X,\le J}\|$.
\end{proof}

\subsection{Locality of the unitary flow}\label{app:unitary-locality}
We prove Lemma~\ref{lem:general-flow}.

\begin{proof}[Proof of Lemma~\ref{lem:general-flow}]
Fix $s$ and $X$, and write $K=K_s$. Constants depend only on $d,q,a,b_{\rm path},M,\xi,A,R_0$ and $C_\ell$.

\proofstep{Step 0: Hermiticity}
For the last statement, $B_X^*=-B_X$ because $w$ is odd, so $\mathsf L_{B_X}-\mathsf R_{B_X}$ commutes with $|Y\rangle\mapsto|Y^*\rangle$. The same holds for $\mathsf M_j$, since $\Phi_j$ is Hermitian, and for $\mathsf T_j$, since the CKG generator preserves Hermiticity. Conjugating~\eqref{eq:general-channel-generator} by this map therefore gives a solution of the same equation with the same initial value, which equals $\mathsf U_s$ by uniqueness.

\proofstep{Step 1: localization of $B_X$}
The scalar filter of $B_X=w(\ad_K)h_X$ has the sine representation
\[
 w(y)=-2\int_0^\infty\frac{\sin(ty)}{e^{4\pi t}+1}\,dt .
\]
Indeed, expanding $(e^{4\pi t}+1)^{-1}$ in powers of $e^{-4\pi t}$ gives $2y\sum_{n\ge1}(-1)^n/((4\pi n)^2+y^2)$, which equals $1/(4\sinh(y/4))-1/y$ by the partial fraction expansion of $\operatorname{csch}$. Applying the sine representation to $\ad_K$ yields
\[
 B_X=i\int_0^\infty
    \frac{e^{itK}h_X e^{-itK}-e^{-itK}h_X e^{itK}}{e^{4\pi t}+1}\,dt .
\]
Define $B_X^{(r)}$ by using $K_{X^{(r)}}$ in place of $K$ in this integral. It is anti-Hermitian and supported on $X^{(r)}$. By~\eqref{eq:appab-LR-cut} with $b=b_{\rm path}$ and $\ell=r$, for $0\le t\le\mu_{\rm LR}r/(2v_{\rm LR})$ each difference of full and restricted evolutions is at most $C\|h_X\|(1+r)^de^{-\mu_{\rm LR}r/2}$. For larger $t$ it is at most $2\|h_X\|$, and the kernel is at most $e^{-4\pi t}$. Integrating gives
\[
 \|B_X-B_X^{(r)}\|\le C\|h_X\|e^{-c_Br},
\]
with $c_B>0$ depending only on $d,a,b_{\rm path}$. Replacing $B_X$ by $B_X^{(r)}$ in $\mathsf L_{B_X}-\mathsf R_{B_X}$ costs at most $2C\|h_X\|e^{-c_Br}$ in operator norm on $\mathfrak h$.

\proofstep{Step 2: the retained scales}
Let $\ell_j=\lceil C_\ell(1+R_j)^{2d}\rceil$ and $\mu=\mu_{\rm cut}/6$. For $r\ge\ell_j$ let $\mathcal F_j^{(r)}=e^{t_j\mathcal L_{B_j}[K_{X^{(r/3)}}]}$, a unital channel acting on $X^{(r/3)}$, and $h_X^{(j,r)}=\mathcal F_{j-1}^{(r)}\cdots\mathcal F_0^{(r)}[h_X^{(0)}]$, a Hermitian operator supported on $X^{(r/3)}$; we keep the scalar $\Tr(\sigma_sh_X)$ in $h_X^{(0)}$. We claim that for every $j$ and $r\ge\ell_j$,
\begin{equation}\label{eq:retained-cut}
 \|\mathcal F_j-\mathcal F_j^{(r)}\|_{\rm cb}\le Ce^{-\mu r/2},\qquad
 \|h_X^{(j)}-h_X^{(j,r)}\|\le C\|h_X\|e^{-\mu r/4}.
\end{equation}
Indeed, $r\ge C_\ell(1+R_j)^{2d}\ge6R_j$ since $C_\ell\ge6$. Hence $w:=r/3-R_j\ge r/6$ and $B_j^{(w)}\subseteq X^{(r/3)}$, because $B_j=B(x_X,R_j)$ with $x_X\in X$. Both $K$ and $K_{X^{(r/3)}}$ are admissible for $B_j$ and $w$, and Lemma~\ref{lem:cut-channel}\,(i) gives $\|\mathcal F_j-\mathcal F_j^{(r)}\|_{\rm cb}\le2c_{\rm cut}t_j|B_j|(1+r)e^{-\mu r}$. Since $\log t_j=A(1+R_j)^{2d}\le Ar/C_\ell$, $C_\ell\mu>2A$ and $|B_j|\le(1+r)^d$, this is at most $Ce^{-\mu r/2}$. For $k<j$ we have $\ell_k\le\ell_j\le r$, so the same bound applies to $\mathcal F_k$. Contractivity and telescoping give $\|h_X^{(j)}-h_X^{(j,r)}\|\le2j\|h_X\|Ce^{-\mu r/2}$. Since $R_0\ge2$ and $R_{j+1}\ge R_j^{2d+1}\ge R_j+1$, we have $j\le R_j\le\ell_j\le r$, and~\eqref{eq:retained-cut} follows.

For $r\ge\ell_0$ let $J=J(r)$ be the largest index with $\ell_J\le r$, and let $j\le J$. Put
\[
 \Phi_j^{(r)}=\int_\R e^{ivK_{X^{(r)}}}h_X^{(j,r)}e^{-ivK_{X^{(r)}}}\operatorname{sech}(2\pi v)\,dv,
\]
a Hermitian operator supported on $X^{(r)}$; by~\eqref{eq:appab-sech-fourier}, $\Phi_j$ is the same integral with $K$ and $h_X^{(j)}$. Apply~\eqref{eq:appab-LR-cut} to $O=h_X^{(j,r)}$, supported on $X^{(r/3)}$, with $\ell=2r/3$, so that $(X^{(r/3)})^{(2r/3)}\subseteq X^{(r)}$. Split the $v$-integral at $|v|=\mu_{\rm LR}r/(3v_{\rm LR})$ and use $\operatorname{sech}(2\pi v)\le2e^{-2\pi|v|}$. Together with~\eqref{eq:retained-cut} this gives
\[
 \|\Phi_j-\Phi_j^{(r)}\|\le\tfrac12\|h_X^{(j)}-h_X^{(j,r)}\|+C(1+r)^{2d}\|h_X\|e^{-\mu'r}\le C\|h_X\|\bigl(e^{-\mu r/4}+(1+r)^{2d}e^{-\mu'r}\bigr),
\]
with $\mu'=\min\{\mu_{\rm LR}/3,\pi\mu_{\rm LR}/(3v_{\rm LR})\}$. Let $\mathsf M_j^{(r)}=(\mathsf L_{\Phi_j^{(r)}}+\mathsf R_{\Phi_j^{(r)}})/2$. For the doubled heat operator, let $\mathsf T_j^{(r)}=e^{-t_j\mathsf G^{(r/3)}_{B_j}}$ with $\mathsf G^{(r/3)}_{B_j}$ as in Lemma~\ref{lem:cut-channel}\,(ii). It is self-adjoint, a contraction, and supported on $B_j^{(r/3)}\subseteq X^{(r)}$, and $\|\mathsf T_j-\mathsf T_j^{(r)}\|\le c_{\rm cut}t_j|B_j|e^{-2\mu r}$. The commutator $[\mathsf T_j^{(r)},\mathsf M_j^{(r)}]$ is anti-Hermitian and supported on $X^{(r)}$, and since $\|\mathsf M_j\|\le\|h_X\|$,
\[
 \big\|[\mathsf T_j,\mathsf M_j]-[\mathsf T_j^{(r)},\mathsf M_j^{(r)}]\big\|\le2\|\mathsf T_j-\mathsf T_j^{(r)}\|\,\|h_X\|+2\|\Phi_j-\Phi_j^{(r)}\| .
\]

\proofstep{Step 3: the approximants of $\mathsf J_X$}
For $r\ge\ell_0$ put
\[
 \mathsf J_X^{(r)}=\mathsf L_{B_X^{(r)}}-\mathsf R_{B_X^{(r)}}+\sum_{j\le J(r)}[\mathsf T_j^{(r)},\mathsf M_j^{(r)}],
\]
and $\mathsf J_X^{(r)}=0$ for $0\le r<\ell_0$. Each $\mathsf J_X^{(r)}$ is anti-Hermitian and supported on $X^{(r)}$. Let $r\ge\ell_0$. By Steps~1 and~2, and Lemma~\ref{lem:general-iterated-remainder} for the discarded scales $j>J$,
\[
 \|\mathsf J_X-\mathsf J_X^{(r)}\|\le C\|h_X\|\Bigl(e^{-c_Br}+(J+1)\bigl[t_J(1+r)^de^{-2\mu r}+e^{-\mu r/4}+(1+r)^{2d}e^{-\mu'r}\bigr]+e^{-cR_J}\Bigr).
\]
The bracket is exponentially small in $r$, because $J+1\le r+1$, $\log t_J\le Ar/C_\ell$ and $C_\ell\mu>2A$. For the last term, $r<\ell_{J+1}\le C_\ell(1+R_{J+1})^{2d}+1$ and $R_{J+1}\le2(1+R_J)^{2d+1}$, so $r\le C(1+R_J)^{2d(2d+1)}$ and $e^{-cR_J}\le Ce^{-c'r^\nu}$ with $\nu=1/[2d(2d+1)]$. For $r<\ell_0$, $\|\mathsf J_X\|\le2\|B_X\|+\sum_j\|h_X^{(j)}\|\le C\|h_X\|$ by Lemma~\ref{lem:general-iterated-remainder}; enlarging $C$ covers these bounded radii. Hence for all $r\ge0$,
\begin{equation}\label{eq:appab-JX-approx}
 \|\mathsf J_X-\mathsf J_X^{(r)}\|\le C\|h_X\|e^{-cr^\nu},
\end{equation}
which is the first assertion of the lemma.

\proofstep{Step 4: quasi-locality of $\mathsf U_s$}
Decompose $\mathsf J_X(s)=\sum_{m\ge0}\Delta_{X,m}(s)$ with $\Delta_{X,0}=\mathsf J_X^{(0)}$ and $\Delta_{X,m}=\mathsf J_X^{(m)}-\mathsf J_X^{(m-1)}$ for integers $m\ge1$; the series converges in norm by~\eqref{eq:appab-JX-approx}. Since $\ell_0\geq1$, $\Delta_{X,0}=\mathsf J_X^{(0)}=0$. Each $\Delta_{X,m}$ is supported on $X^{(m)}$ and satisfies $\|\Delta_{X,m}\|\le2C\|h_X\|e^{-c(m-1)^\nu}$ for $m\geq1$. It is anti-Hermitian, since $B_X^{(r)}$ is anti-Hermitian, the cut heat operators are self-adjoint and the cut $\Phi_j$ are Hermitian. It is continuous in $s$, because the terms $k_X(s)$ are $C^1$ and the integrals and series defining it converge uniformly in $s$. Define the time-dependent interaction $\Psi_s(Z)=\sum_{(X,m):\,X^{(m)}=Z}\Delta_{X,m}(s)$ on the doubled lattice. Then $\sum_Z\Psi_s(Z)=\sum_X\mathsf J_X(s)$ is the generator of $\mathsf U_s$ in~\eqref{eq:general-channel-generator}.

We bound its $F$-norm for $F(r)=(1+r)^{-d-1}e^{-c'r^\nu}$. This is an $F$-function by~\cite[Eqs.~(3.11)--(3.12)]{NSY2019}, because $(1+r)^{-d-1}$ is an $F$-function on $\Z^d$ and $r\mapsto c'r^\nu$ is nondecreasing and subadditive for $0<\nu\le1$. Let $x,y$ be sites. If $X^{(m)}$ contains $x$ and $y$, then $2m+a\ge\dist(x,y)$ and $X$ meets $B(x,m)$. By~\eqref{eq:general-path-bounds}, the terms $h_X$ with $X$ meeting $B(x,m)$ have total norm at most $b_{\rm path}(2m+1)^d$. Hence
\[
 \sum_{Z\ni x,y}\|\Psi_s(Z)\|\le\sum_{m\ge\max\{1,(\dist(x,y)-a)/2\}}2Cb_{\rm path}(2m+1)^de^{-c(m-1)^\nu}\le C'F(\dist(x,y))
\]
for $c'>0$ small enough, depending only on $c,\nu,a,d$. Thus the $F$-norm $\|\Psi\|_F=\sup_{s,x,y}F(\dist(x,y))^{-1}\sum_{Z\ni x,y}\|\Psi_s(Z)\|$ is bounded uniformly in $s$ and $\Lambda$.

Let $\mathsf T$ be supported on $X$ and $r\ge0$, and let $\mathsf b$ be an operator on the doubled space of $\Lambda\setminus X^{(r)}$. The Lieb--Robinson bound for time-dependent interactions~\cite[Theorem~3.1]{NSY2019}, applied to the Hermitian interaction $i\Psi_s$, whose propagator~\cite[Eq.~(3.5)]{NSY2019} is $\mathsf U_s$, and~\cite[Eq.~(8.21)]{NSY2019} give for $0\le s\le1$
\[
 \|[\mathsf U_s^*\mathsf T\mathsf U_s,\mathsf b]\|+\|[\mathsf U_s\mathsf T\mathsf U_s^*,\mathsf b]\|\le C\|\mathsf T\|\|\mathsf b\|\sum_{x\in X}\sum_{y\notin X^{(r)}}F(\dist(x,y))\le C\|\mathsf T\|\|\mathsf b\|\,|X|e^{-c'r^\nu};
\]
the second commutator involves the inverse dynamics~\cite[Eq.~(3.7)]{NSY2019}, which the theorem also covers. By~\cite[Lemma~4.1 and the remark following it]{NSY2019}, with $E$ the normalized partial trace over the doubled space of $\Lambda\setminus X^{(r)}$, each $\mathsf O\in\{\mathsf U_s^*\mathsf T\mathsf U_s,\mathsf U_s\mathsf T\mathsf U_s^*\}$ has the approximant $E(\mathsf O)\otimes\one$ on $X^{(r)}$ with error at most $C|X|\|\mathsf T\|e^{-c'r^\nu}$. Hence $(\mathsf U_s)$ is quasi-local with decay $e^{-c'r^\nu}$ and $C_{|X|}\le C|X|$.

\proofstep{Step 5: transport of the Gibbs vector}
Letting $J\to\infty$ in~\eqref{eq:finite-channel-tangent}, Lemma~\ref{lem:general-iterated-remainder} gives $\mathsf J_X(s)\Omega_s=\mathsf S_X\Omega_s$. Summing over $X$ and using Lemma~\ref{lem:general-source} gives $(\sum_X\mathsf J_X(s))\Omega_s=\partial_s\Omega_s$. Thus $s\mapsto\Omega_s$ and $s\mapsto\mathsf U_s\Omega_0$ solve the same linear equation, whose coefficient is continuous in $s$, with the same initial value. By uniqueness, $\mathsf U_s\Omega_0=\Omega_s$.
\end{proof}

\section{Spectral gap of the CKG sampler}\label{app:gap-proofs}
This appendix proves the two lemmas of Section~\ref{sec:ckg-gap}. Appendix~\ref{app:gap-single} reduces the global comparison to a bound on a single thermalized ball. Appendix~\ref{app:gap-residual} bounds the excitation left at the center of such a ball by the response of the transported projection to an exterior perturbation. Appendix~\ref{app:exterior-response} shows that this response decays faster than any power of the radius.

\subsection{From a regional update to the global comparison}\label{app:gap-single}
We prove Lemma~\ref{lem:general-single}. Undoing the flow turns each regional residual into an operator that annihilates the product state. Up to a quasi-local tail, such an operator acts only on configurations with an excitation near its center, and counting the centers that see a given excitation gives the bound.

\begin{proof}[Proof of Lemma~\ref{lem:general-single}]
Fix $s$ and write $\mathsf D_i=\mathsf D_i(s)$. For $Y\in\mathfrak h$ put $Y_0=\mathsf U_s^*Y$ and
\[
 \mathsf A_i=\mathsf U_s^*\mathsf D_i\mathsf T_i\mathsf U_s=\mathsf n_i\mathsf U_s^*\mathsf T_i\mathsf U_s .
\]
Since $\mathsf U_s$ is unitary, $\|\mathsf A_i\|=\|\mathsf D_i\mathsf T_i\|$, $\|\mathsf D_i\mathsf T_iY\|_2=\|\mathsf A_iY_0\|_2$ and $\langle Y|\mathsf N_s|Y\rangle=\sum_x\|\mathsf n_xY_0\|_2^2$. Thus~\eqref{eq:general-count-absorb} is equivalent to
\begin{equation}\label{eq:appc-single-target}
 \sum_i\|\mathsf A_iY_0\|_2^2\le\tfrac14\sum_x\|\mathsf n_xY_0\|_2^2 .
\end{equation}
The operator $\mathsf A_i$ annihilates the product state: $\mathsf A_i\Omega_0=\mathsf n_i\mathsf U_s^*\mathsf T_i\Omega_s=\mathsf n_i\Omega_0=0$, because $\mathsf T_i\Omega_s=\Omega_s$. Fix $\ell=\lceil C_\ell(1+R)^{2d}\rceil$, with $C_\ell$ as in Appendix~\ref{sec:constants-order}. We split $\mathsf A_iY_0$ into its part on configurations with an excitation in $B(i,\ell)$ and parts on dyadic shells.

For $r\ge0$ let $\Pi_i(r)$ be the projection onto the configurations with at least one excitation in $B=B(i,r)$. Its complement fixes precisely the vectors $\omega_B\otimes\Psi$, where $\omega_B=\bigotimes_{x\in B}\omega_x$ and $\Psi$ is an arbitrary vector on the exterior:
\[
 \one-\Pi_i(r)=\prod_{x\in B}(\one-\mathsf n_x)
   =|\omega_B\rangle\langle\omega_B|\otimes\one_{B^c},
 \qquad \Pi_i(r)\le\sum_{x\in B}\mathsf n_x.
\]
For the inequality, diagonalize the commuting site projections together. On a vector with $p$ excited sites in $B$, the two sides have eigenvalues $\mathbf 1_{\{p\ge1\}}$ and $p$. Summing over centers gives the overlap bound
\begin{equation}\label{eq:appc-overlap}
 \sum_i\Pi_i(r)\le\sum_x\#\{i:x\in B(i,r)\}\,\mathsf n_x
 \le C_d(1+r)^d\sum_x\mathsf n_x .
\end{equation}

If $\mathsf A_i$ were supported in $B(i,\ell)$, then $\mathsf A_i\Omega_0=0$ would give $\mathsf A_i(\omega_{B(i,\ell)}\otimes\Psi)=0$ for every $\Psi$, that is, $\mathsf A_i=\mathsf A_i\Pi_i(\ell)$, and the following inner-ball estimate would be the whole bound. For the actual quasi-local $\mathsf A_i$, the overlap bound~\eqref{eq:appc-overlap} at radius $\ell$ gives
\begin{equation}\label{eq:appc-inner}
 \sum_i\|\mathsf A_i\Pi_i(\ell)Y_0\|_2^2
 \le \sup_i\|\mathsf D_i\mathsf T_i\|^2\sum_i\langle Y_0|\Pi_i(\ell)|Y_0\rangle
 \le C_d(1+\ell)^d\sup_i\|\mathsf D_i\mathsf T_i\|^2\sum_x\|\mathsf n_xY_0\|_2^2 .
\end{equation}
It remains to bound the output on $\one-\Pi_i(\ell)$, where $\mathsf A_i$ is small because it nearly acts locally and annihilates $\Omega_0$.

For the local approximation, let $r\ge\ell$; then $r\ge C_\ell(1+R)^{2d}\ge4R$, since $C_\ell\ge6$. Truncate each site generator in $\mathsf G_{B(i,R),s}$ to radius $\lfloor r/4\rfloor$ as in Lemma~\ref{lem:ckg-local-structure}. The resulting heat operator $\mathsf T_i^{(r)}$ is supported in $B(i,R+r/4)\subseteq B(i,r/2)$. The site generators and their truncations are positive, so Duhamel's formula gives $\|\mathsf T_i-\mathsf T_i^{(r)}\|\le Ct_R|B(i,R)|e^{-cr/4}$, with $c$ the rate of Lemma~\ref{lem:ckg-local-structure}. By the choice of $C_\ell$ for the effective rate $c/4$ (Appendix~\ref{sec:constants-order}), this is at most $Ce^{-cr/8}$ for $r\ge\ell$. By Lemma~\ref{lem:general-flow} and Definition~\ref{def:quasi-locality} with $C_{|X|}\le C|X|$, the operator $\mathsf U_s^*\mathsf T_i^{(r)}\mathsf U_s$ has an approximant supported in $B(i,r)$ with error at most $C|B(i,r/2)|e^{-c'(r/2)^\nu}$. Multiplying this approximant by $\mathsf n_i$ gives an operator $\mathsf A_i^{(r)}$ supported in $B(i,r)$ with
\[
 \|\mathsf A_i-\mathsf A_i^{(r)}\|\le e(r):=Ce^{-c''r^\nu},
\]
where the polynomial factors have been absorbed into the stretched exponential.

On the range of $\one-\Pi_i(r)$ every vector has the form $\omega_{B(i,r)}\otimes\Psi$. Since $\mathsf A_i^{(r)}$ acts only on $B(i,r)$, its norm on this subspace equals $\|\mathsf A_i^{(r)}\Omega_0\|_2$. Using $\mathsf A_i\Omega_0=0$ gives
\begin{equation}\label{eq:appc-outer}
 \|\mathsf A_i(\one-\Pi_i(r))\|
 \le e(r)+\|\mathsf A_i^{(r)}(\one-\Pi_i(r))\|
 =e(r)+\|(\mathsf A_i^{(r)}-\mathsf A_i)\Omega_0\|_2\le 2e(r).
\end{equation}

Now put $r_q=2^q\ell$ for $q\ge0$. The projections increase with $r$, so
$\Pi_i(r_{q+1})-\Pi_i(r_q)=(\one-\Pi_i(r_q))\Pi_i(r_{q+1})$; this is the projection onto the configurations with no excitation in $B(i,r_q)$ and at least one in $B(i,r_{q+1})$. Once $B(i,r_q)$ covers $\Lambda$, we have $\Pi_i(r_q)=\one-|\Omega_0\rangle\langle\Omega_0|$, and $\mathsf A_i$ annihilates $\Omega_0$. Telescoping the projections therefore gives the finite sum
\begin{equation}\label{eq:appc-telescope}
 \mathsf A_iY_0=\mathsf A_i\Pi_i(\ell)Y_0+
 \sum_{q\ge0}\mathsf A_i(\one-\Pi_i(r_q))\Pi_i(r_{q+1})Y_0 .
\end{equation}
By~\eqref{eq:appc-outer} with $r=r_q$, the $q$th shell term has norm at most $2e(r_q)\|\Pi_i(r_{q+1})Y_0\|_2$, and the overlap bound~\eqref{eq:appc-overlap} at radius $r_{q+1}$ gives
\[
 \sum_i\|\Pi_i(r_{q+1})Y_0\|_2^2
 =\Big\langle Y_0\Big|\sum_i\Pi_i(r_{q+1})\Big|Y_0\Big\rangle
 \le C_d(1+r_{q+1})^d\sum_x\|\mathsf n_xY_0\|_2^2.
\]
Minkowski's inequality in $\ell^2$ over the centers, applied to~\eqref{eq:appc-telescope} together with~\eqref{eq:appc-inner}, yields
\begin{equation}\label{eq:appc-single-coeff}
 \Big(\sum_i\|\mathsf A_iY_0\|_2^2\Big)^{1/2}
 \le C_d\Big((1+\ell)^{d/2}\sup_i\|\mathsf D_i\mathsf T_i\|
      +\sum_{q\ge0}(1+2^{q+1}\ell)^{d/2}e(2^q\ell)\Big)
       \Big(\sum_x\|\mathsf n_xY_0\|_2^2\Big)^{1/2}.
\end{equation}

It remains to make the coefficient in~\eqref{eq:appc-single-coeff} at most $1/2$. Since $e(2^q\ell)$ decays superexponentially in $q$, the shell sum is at most $C\ell^{d/2}e^{-c''\ell^\nu}$. As $\ell\ge C_\ell(1+R)^{2d}$, $C_d$ times the shell sum is at most $1/4$ for all sufficiently large $R$. In the first term, $(1+\ell)^{d/2}\le C(1+R)^{d^2}$ with $C$ depending only on $d$ and $C_\ell$. The hypothesis $\sup_i\|\mathsf D_i\mathsf T_i\|\le c_1(1+R)^{-d^2}$ therefore makes the first term at most $1/4$ once $c_1$ is chosen small, depending only on $d$ and $C_\ell$. Hence the coefficient is at most $1/2$, and squaring proves~\eqref{eq:appc-single-target}, which is equivalent to~\eqref{eq:general-count-absorb}. The largeness condition on $R$ and the constant $c_1$ are independent of $s$, $i$ and $\Lambda$, because those of Lemmas~\ref{lem:ckg-local-structure} and~\ref{lem:general-flow} are. The final assertion of the lemma follows from~\eqref{eq:general-count-absorb} and the regional energy estimate, as shown at the end of Section~\ref{sec:ckg-gap}.
\end{proof}

\subsection{The residual after a regional update}\label{app:gap-residual}
We prove Lemma~\ref{lem:general-tilted}. For the first inequality, regional equilibration shows that the regional update brings every positive input close to a multiple of the purified Gibbs state of an exterior perturbation, whose central excitation is at most $a_s(R)$. The second inequality is proved in Appendix~\ref{app:exterior-response}.

\begin{proof}[Proof of Lemma~\ref{lem:general-tilted}]
Fix $s$, $\Lambda$ and $i$. For the first inequality, let $Y\ge0$ with $\|Y\|_2=1$, and put $|Z\rangle=\mathsf T_i|Y\rangle$. Lemma~\ref{lem:general-regional-equilibration}, applied with $B=B(i,R)$, gives $\gamma=\sigma_{K_s+F}$ with $F$ Hermitian and $\supp F\subseteq B(i,R)^c$, or a limit of such Gibbs states, such that $\|Z-\|Z\|_2\sqrt\gamma\|_2\le Ce^{-R/4}$. Since $\|\mathsf D_i(s)\|\le1$ and $\|Z\|_2\le\|Y\|_2=1$, testing this approximation with $\mathsf D_i(s)$ gives
\begin{equation}\label{eq:appc-positive-input}
 \|\mathsf D_i(s)|Z\rangle\|_2
 \le Ce^{-R/4}+\|\mathsf D_i(s)|\sqrt\gamma\rangle\|_2
 \le Ce^{-R/4}+a_s(R).
\end{equation}
The last step is the definition of $a_s(R)$; when $\gamma$ is a limit of such Gibbs states, it follows by continuity of $\gamma\mapsto\sqrt\gamma$.

Now let $Y$ be any matrix with $\|Y\|_2=1$. Write $Y=Y_1-Y_2+\mathrm i(Y_3-Y_4)$, where $Y_1,Y_2\ge0$ are the positive and negative parts of $(Y+Y^*)/2$, and $Y_3,Y_4\ge0$ those of $(Y-Y^*)/(2\mathrm i)$. The positive and negative parts of a Hermitian matrix are orthogonal, and for Hermitian $A,B$ the inner product $\langle A,\mathrm iB\rangle_{\rm HS}=\mathrm i\Tr(AB)$ is purely imaginary, so $\|A+\mathrm iB\|_2^2=\|A\|_2^2+\|B\|_2^2$. Hence
\[
 \sum_{j=1}^4\|Y_j\|_2\le\sqrt2\Big(\big\|\tfrac12(Y+Y^*)\big\|_2+\big\|\tfrac12(Y-Y^*)\big\|_2\Big)\le2.
\]
Applying~\eqref{eq:appc-positive-input} to each $Y_j/\|Y_j\|_2$ and using linearity of $\mathsf D_i(s)\mathsf T_i$ gives $\|\mathsf D_i(s)\mathsf T_iY\|_2\le2a_s(R)+2Ce^{-R/4}$. Taking the supremum over $Y$, $i$ and $\Lambda$ proves the first inequality, with $2C$ in place of $C$.
\end{proof}

\subsection{Response of the transported projection to an exterior perturbation}\label{app:exterior-response}
This subsection proves the second inequality of Lemma~\ref{lem:general-tilted}.

Recall from Section~\ref{sec:ckg-gap} that
\[
 a_s(R)=\sup_{\Lambda,i,\,F=F^*:\,\supp F\subseteq B(i,R)^c}\|\mathsf D_i(s)\Omega_{K_s+F}\|_2 .
\]
We must show that for every $m>0$ there is $C_m$, independent of $\Lambda$ and $R$, such that
\begin{equation}\label{eq:appc-target}
 \sup_{0\le s\le1}a_s(R)\le C_m(1+R)^{-m}.
\end{equation}

\paragraph{Outline}
Fix $\tau\in[0,1]$, a site $i$ and a Hermitian $F$ supported outside $B(i,R)$. At $s=0$ the projection detects no exterior perturbation, because $K_0$ is on-site. Differentiating $\|\mathsf D_i(s)\Omega_{K_s+F}\|_2^2$ along the path at fixed $F$ does not suffice. By Lemma~\ref{lem:distant-source} below, a term $k_X(s)$ whose support is far from $\supp F$ moves the perturbed Gibbs vector almost as the generator $\mathsf J_X(s)$ does, so its effect on the detected excitation cancels against the motion of $\mathsf D_i(s)$. No such control is available for terms whose supports are close to $\supp F$.

We therefore let the terms near the perturbation move along corrected directions. The corrected direction $v_k(P,E,o,b)$ of Appendix~\ref{sec:bounded-correction} depends on a Hamiltonian $P$, a nearby perturbation $E$, a source $o$ and a scalar $b$. By Lemma~\ref{lem:score-correct}, its effect on the excitation probability at $P+E$ is bounded by the effect of $o$ at $P$, up to an error of order $\|E\|^{k+1}$, the mismatch $|\Tr(\sigma_Po)-b|$ and commutator terms. When $P-K_s$ is supported far from the support of $o$, Lemma~\ref{lem:protected} bounds the effect of $o$ at $P$ and the mismatch by any fixed power of $R^{-1}$.

Appendix~\ref{sec:iteration} divides $[0,\tau]$ into $n=\lceil\sqrt R\rceil$ intervals. On each interval it freezes the terms of the path far from $i$ at their final values and lets the terms near the frozen region move along corrected directions. These directions depend on the path itself, so they are generated by a Picard iteration~\eqref{eq:picard}; each stage gains a factor $1/n$, up to a polylogarithmic factor. By Lemma~\ref{lem:ext-cut}, each direction can be computed up to any fixed power of $R^{-1}$ in a ball of polylogarithmic radius, uniformly in the exterior perturbation, so the corrections reach only a polylogarithmic distance into the protected ball. Hence the protected radius can grow from $R/2$ at time $0$ to $R$ at time $\tau$, by steps of order $\sqrt R$, one per interval (Lemma~\ref{lem:appc-step}). Summing the errors of the $n$ intervals gives~\eqref{eq:finaldefect}.

\paragraph{Distant sources}
For Hermitian $P$ write $\Omega_P=|\sqrt{\sigma_P}\rangle$, and for Hermitian $v$ let
\begin{equation}\label{eq:appc-source}
 \mathsf S^P(v)=-\tfrac14\big(\mathsf L_{\varphi(\ad_P)v}+\mathsf R_{\varphi(\ad_P)v}\big)+\tfrac12\Tr(\sigma_Pv)\one
\end{equation}
be the source of Lemma~\ref{lem:general-source} with Hamiltonian $P$ and derivative $v$. That lemma, applied to the path $t\mapsto P+tv$ (its proof uses only the differentiability of the path), gives $\frac{d}{dt}\Omega_{P+tv}\big|_{t=0}=\mathsf S^P(v)\Omega_P$. Moreover $\|\mathsf S^P(v)\|\le\|v\|$, since the real-time kernel $\mu_\varphi$ of $\varphi$ is a probability measure (Lemma~\ref{lem:appab-filter}).

\begin{lemma}[Distant sources at a perturbed Hamiltonian]\label{lem:distant-source}
Let $s\in[0,1]$, let $X$ be an interaction support, let $r\ge0$, and let $F$ be Hermitian with $\dist(X,\supp F)\ge r$. Put $P=K_s+F$ and $o=\partial_sk_X(s)$. Then
\begin{equation}\label{eq:protected-source}
 \|(\mathsf S^P(o)-\mathsf J_X(s))\Omega_P\|_2
       \le C\|o\| e^{-c r^\nu} ,
\end{equation}
where $\nu=1/[2d(2d+1)]$ is the exponent of Lemma~\ref{lem:general-flow}, and $C,c>0$ depend only on the hypotheses of Theorem~\ref{thm:general-slppl}. In particular, $C$ and $c$ are independent of $s$, $X$, $r$, $F$ (including $\|F\|$) and $\Lambda$.
\end{lemma}

\begin{proof}
The generator $\mathsf J_X(s)$ is built from the Hamiltonian $K=K_s$, while the left side of~\eqref{eq:protected-source} involves $P$. We compare both with the finite sums of Section~\ref{sec:general-unitary} computed at $K$ and at $P$; these agree up to cut errors, because $F$ is far from $X$.

For $H\in\{K,P\}$, let $\mathsf T^H_j$, $\mathcal F^H_j$, $h^{(j)}_{X,H}$, $\mathsf M^H_j$, $B^H_X=w(\ad_H)o$ and $\mathsf J^H_{X,\le J}$ denote the objects of Section~\ref{sec:general-unitary} built with $K_s$ replaced by $H$, with the same balls $B(x_X,R_j)$, the same times $t_j$, and $h_X=o$. Thus $\mathsf J^K_{X,\le J}=\mathsf J_{X,\le J}(s)$. Corollary~\ref{cor:appab-finite-tangent} with $Q=P$ and $h_X=o$ gives
\[
 (\mathsf S^P(o)-\mathsf J^P_{X,\le J})\Omega_P
 =-\tfrac12\big|\mathcal W_{\sigma_P}[h^{(J+1)}_{X,P}]\big\rangle ,
 \qquad \mathcal W_\sigma[g]=\sigma^{1/4}g\sigma^{1/4}.
\]

Let $\ell_j=\lceil C_\ell(1+R_j)^{2d}\rceil$ be the scales of the proof of Lemma~\ref{lem:general-flow}, with $C_\ell$ as in Appendix~\ref{sec:constants-order}. Let $r_0\ge2\ell_0$ be so large that $r^{1/(2d)}\le r/8-1$ for $r\ge r_0$. Suppose first that $r\ge r_0$, and let $J$ be the largest index with $\ell_J\le r/2$. Then $C_\ell(1+R_J)^{2d}\le r/2$, so $R_j\le R_J\le r^{1/(2d)}$ for $j\le J$. Inserting $h^{(J+1)}_{X,K}$ and $\mathsf J^K_{X,\le J}$ gives the splitting
\begin{align*}
 (\mathsf S^P(o)-\mathsf J_X(s))\Omega_P
 ={}&-\tfrac12\big|\mathcal W_{\sigma_P}[h^{(J+1)}_{X,P}-h^{(J+1)}_{X,K}]\big\rangle
 -\tfrac12\big|\mathcal W_{\sigma_P}[h^{(J+1)}_{X,K}]\big\rangle\\
 &+(\mathsf J^P_{X,\le J}-\mathsf J^K_{X,\le J})\Omega_P
 +(\mathsf J^K_{X,\le J}-\mathsf J_X(s))\Omega_P .
\end{align*}
Schatten H\"older gives $\|\mathcal W_{\sigma_P}[g]\|_2\le\|\sigma_P^{1/4}\|_4^2\|g\|=\|g\|$, and $\|\Omega_P\|_2=1$. Hence
\begin{equation}\label{eq:appc-ps-split}
 \|(\mathsf S^P(o)-\mathsf J_X(s))\Omega_P\|_2\le
 \tfrac12\|h^{(J+1)}_{X,P}-h^{(J+1)}_{X,K}\|+\tfrac12\|h^{(J+1)}_{X,K}\|
 +\|\mathsf J^P_{X,\le J}-\mathsf J^K_{X,\le J}\|+\|\mathsf J^K_{X,\le J}-\mathsf J_X(s)\| .
\end{equation}
We bound the four terms in turn.

For the first term, fix $j\le J$. Since $\dist(X,\supp F)\ge r$, the operator $F$ acts trivially on $B(x_X,\lfloor r/4\rfloor)\subseteq X^{(r/4)}$, which contains the neighborhood of width $\lfloor r/4\rfloor-R_j\ge r/8$ of $B(x_X,R_j)$. Hence $K$ and $P$ are admissible in Lemma~\ref{lem:cut-channel} for the region $B(x_X,R_j)$ and this width. Put $\mu=\mu_{\rm cut}/8$. Part~(i) of that lemma places $\mathcal F^K_j$ and $\mathcal F^P_j$ within $c_{\rm cut}t_J|B(x_X,R_J)|(1+r)e^{-\mu r}$ of its cut channel in completely bounded norm; the cut channel is built from $K$ alone and acts on $X^{(r/4)}$. In particular
\[
 \|\mathcal F^P_j-\mathcal F^K_j\|_{\rm cb}\le2c_{\rm cut}t_J|B(x_X,R_J)|(1+r)e^{-\mu r}.
\]

Next, $h^{(0)}_{X,H}=o-\Tr(\sigma_Ho)I$, and $\diam X\le a$. Strong LPPL (Definition~\ref{def:intro-slppl}) therefore gives
\[
 \|h^{(0)}_{X,P}-h^{(0)}_{X,K}\|=|\Tr[(\sigma_P-\sigma_K)o]|\le C\|o\|e^{-r/\xi}.
\]

Since $h^{(j+1)}_{X,H}=\mathcal F^H_j[h^{(j)}_{X,H}]$, the channels are unital contractions and $\|h^{(j)}_{X,K}\|\le2\|o\|$, telescoping through the first $J+1$ channels gives
\[
 \|h^{(J+1)}_{X,P}-h^{(J+1)}_{X,K}\|
 \le C\|o\|\big(e^{-r/\xi}+(J+1)t_J|B(x_X,R_J)|(1+r)e^{-\mu r}\big).
\]

For the third term we compare the retained generator terms. Part~(ii) of Lemma~\ref{lem:cut-channel} applies to $H\in\{K,P\}$ with the region $B(x_X,R_j)$ and width $\lfloor r/8\rfloor$, since the corresponding neighborhood also lies in $X^{(r/4)}$. Let $\mathsf T^{\rm cut}_j$ be the cut heat operator of that part at time $t_j$; it is built from $K$ alone. Then $\|\mathsf T^H_j-\mathsf T^{\rm cut}_j\|\le c_{\rm cut}t_J|B(x_X,R_J)|e^{-\mu_{\rm cut}\lfloor r/8\rfloor}\le Ct_J|B(x_X,R_J)|e^{-\mu r}$. For $\mathsf M^H_j$, we may start both recursions from the same source. Indeed, $h^{(0)}_{X,P}-h^{(0)}_{X,K}=(\Tr(\sigma_Ko)-\Tr(\sigma_Po))I$ is a scalar. The unital channels $\mathcal F^H_j$ keep it the same scalar, and the filter $[2\cosh(\ad/4)]^{-1}$ halves it, so it changes $\mathsf M^H_j$ only by a multiple of $\one$. That multiple commutes with $\mathsf T^H_j$, so the centering does not enter $[\mathsf T^H_j,\mathsf M^H_j]$, and $B^H_X=w(\ad_H)o$ does not involve it at all. Replace $h^{(j)}_{X,H}$ by the common observable computed from $o$ with the cut channels of part~(i), at the cost of the channel errors bounded in the treatment of the first term. Then apply the real-time filter $[2\cosh(\ad/4)]^{-1}$ with the Hamiltonian restricted to $X^{(r/2)}$. The buffer of width $r/4$ between $X^{(r/4)}$ and the complement of $X^{(r/2)}$ costs at most $C(1+r)^d\|o\|e^{-\mu'r}$ per filter, by the real-time Lieb--Robinson bound and the exponential tail of the kernel; again $F$ commutes with the cut evolution. The same buffer, applied to the sine representation of $w$ in the proof of Lemma~\ref{lem:general-flow}, controls $B^H_X$. The resulting errors, summed over $j\le J$, are products of polynomials in $J$, $r$ and $|B(x_X,R_J)|$ with $t_Je^{-\mu r}$, $e^{-\mu'r}$ or $e^{-cr}$. Since $C_\ell(1+R_J)^{2d}\le r/2$, we have $t_J\le e^{Ar/(2C_\ell)}$, and the choice of $C_\ell$ in Appendix~\ref{sec:constants-order} gives $C_\ell\mu>2A$ and $C_\ell\mu'>2A$. Absorbing the polynomial factors as in the proof of Lemma~\ref{lem:general-flow} gives
\[
 \|\mathsf J^P_{X,\le J}-\mathsf J^K_{X,\le J}\|\le C\|o\|e^{-c'r}.
\]

For the second and fourth terms, Lemma~\ref{lem:general-iterated-remainder} with $h_X=o$ bounds both $\|h^{(J+1)}_{X,K}\|$ and $\|\mathsf J_X(s)-\mathsf J^K_{X,\le J}\|$ by $C\|o\|e^{-cR_J}$. By the maximality of $J$ and $R_{J+1}=\lceil R_J^{2d+1}\rceil$,
\[
 r/2<\ell_{J+1}\le C(1+R_J)^{2d(2d+1)} ,
\]
so $R_J\ge cr^\nu-1$ and $e^{-cR_J}\le Ce^{-c'r^\nu}$. The first-term bound is also at most $C\|o\|e^{-cr}$, by the same absorption of $t_J$. Substituting the four bounds into~\eqref{eq:appc-ps-split} proves~\eqref{eq:protected-source} for $r\ge r_0$. For $r<r_0$ it follows, after increasing $C$, from $\|\mathsf S^P(o)\|\le\|o\|$ and $\|\mathsf J_X(s)\|\le C\|o\|$, the latter by Lemma~\ref{lem:general-iterated-remainder}.
\end{proof}

\paragraph{Matrix notation}
In the rest of this subsection we identify a vector $|Y\rangle\in\mathfrak h$ with the matrix $Y$, as in Section~\ref{sec:notation-hs}. Thus $\Omega_P=\sqrt{\sigma_P}$, the operators $\mathsf L_O$ and $\mathsf R_O$ multiply by $O$ on the left and on the right, and $\langle Y|Y'\rangle=\Tr(Y^*Y')$. The constructions of Appendices~\ref{sec:bounded-correction}--\ref{sec:appc-accuracy} apply to Hermitian matrices of any finite size.

\subsubsection{A bounded correction to the source}\label{sec:bounded-correction}
\paragraph{Real-time filters}
For a Hermitian matrix $P$ write $\ad_P(O)=[P,O]$ and $\mathcal T^P_t(O)=e^{itP}Oe^{-itP}$. For a function $\psi$ on $\R$ with an integrable Fourier kernel $\check\psi$, so that $\psi(x)=\int\check\psi(t)e^{itx}\,dt$, put $\psi_P=\psi(\ad_P)$ and $M_j(\psi)=\int |t|^j|\check\psi(t)|\,dt$. Then $\psi_P(O)=\int\check\psi(t)\mathcal T^P_t(O)\,dt$. Unitary invariance and the real-time Duhamel bound $\|\mathcal T^P_t(O')-\mathcal T^{P'}_t(O')\|\le2|t|\norm{P-P'}\norm{O'}$ give
\begin{align}
 \norm{\psi_P(O)}&\le M_0(\psi)\norm O, \nonumber\\
 \norm{\psi_P(O)-\psi_{P'}(O')}&\le M_0(\psi)\norm{O-O'}
          +2M_1(\psi)\norm{P-P'}\norm{O'}                       \label{eq:lip}
\end{align}
for all self-adjoint matrices $P,P'$ of the same size and all matrices $O,O'$.

Fix $k\ge1$ and $W>0$. Let $\chi$ be a real even compactly supported Gevrey-2 function, equal to one near zero, with support in $[-W,W]$. Choose real even compactly supported Gevrey-2 functions $f,\eta$ equal to one on $[-(3k+2)W,(3k+2)W]$ and on $[-W,W]$, respectively. Put
\begin{gather*}
 \varphi(x)=\frac{\tanh(x/4)}{x/4},\quad \varphi(0)=1,\qquad l=f/\varphi,\\
 g_0(x)=(1-\chi(x))/x,\qquad \eta_\lambda(x)=e^{-\lambda x}\eta(x)\quad(0\le\lambda\le 1/2).
\end{gather*}
Here $\varphi$ is the filter of Lemma~\ref{lem:general-source}; it is positive on $\R$, so $l$ is well defined. Constants written $C_k,c_k,e_k$ below depend only on $k$, $W$ and these cutoffs.

The kernels of $\chi,f,\varphi\chi,l$ and $\eta_\lambda$ satisfy
\begin{equation}\label{eq:appc-tail}
 \int_{|t|>T}(1+|t|)^j|\check\psi(t)|\,dt\le C_{j,k}e^{-c_k\sqrt T}\qquad(T\ge0,\ j\ge0),
\end{equation}
uniformly in $\lambda\in[0,1/2]$. Indeed, the $n$th derivative of each of these functions has $L^1$ norm at most $C^{n+1}(n!)^2$, by the Gevrey product rule and the analyticity of $\varphi$, $1/\varphi$ and $e^{-\lambda x}$ near the fixed compact supports. Integrating by parts $n$ times, with $n$ proportional to $\sqrt{|t|}$, proves~\eqref{eq:appc-tail}. The function $g_0$ is not compactly supported; instead we use $g_0\in L^2(\R)$ and $xg_0=1-\chi$. The second identity shows that, off the origin, $\check g_0'$ is a constant multiple of $\check\chi$. On each half-line $\check g_0$ therefore has a limit at infinity, because $\check g_0'$ is integrable there; the limit is zero, because $\check g_0\in L^2(\R)$. Hence $|\check g_0(t)|\le C\int_{|t'|>|t|}|\check\chi(t')|\,dt'$ for $t\ne0$. This bound is finite, and~\eqref{eq:appc-tail} for $\chi$ gives the same stretched-exponential tail for $\check g_0$, after a change of constants. Thus~\eqref{eq:lip} and~\eqref{eq:appc-tail} hold for $g_0$ as well.

\paragraph{Construction of the corrected direction}
Let $P,E,o$ be Hermitian matrices of the same size and $b\in\R$. Put $B_0=0$, $E_0=E$, and, for $1\le j\le k$,
\[
 \Gamma_j=(g_0)_P E_{j-1},\qquad \Xi_j=(I-\chi_P)E_{j-1},\qquad
 B_j=B_{j-1}+\chi_P E_{j-1}.
\]
Since $g_0$ is real and odd and $\chi$ is real and even, $\Gamma_j$ is anti-Hermitian and $\Xi_j,B_j$ are Hermitian. Moreover $[\Gamma_j,P]=-\Xi_j$, because $xg_0(x)=1-\chi(x)$. Define the Hermitian matrix $E_j$ by
\[
 e^{\Gamma_j}(P+B_{j-1}+E_{j-1})e^{-\Gamma_j}=P+B_j+E_j.
\]
To first order, the $j$th conjugation removes the part $\Xi_j$ of $E_{j-1}$ and moves the part $\chi_PE_{j-1}$, whose $P$-Bohr frequencies lie in $[-W,W]$, into $B_j$. Put
\[
 U=e^{\Gamma_k}\cdots e^{\Gamma_1},\qquad B=B_k,\qquad P_{\rm eff}=P+B,
 \qquad\text{so that}\qquad U(P+E)U^*=P_{\rm eff}+E_k.
\]
The $P$-Bohr frequencies of $B$ lie in $[-W,W]$, where $\eta\equiv1$. Hence $e^{-\lambda P}Be^{\lambda P}=(\eta_\lambda)_PB$, and $Y(\lambda)=e^{-\lambda P}e^{\lambda P_{\rm eff}}$ solves the initial value problem
\begin{equation}
 Y'(\lambda)=\big((\eta_\lambda)_P B\big)Y(\lambda),\qquad Y(0)=I \qquad(0\le\lambda\le1/2).
                                                                    \label{eq:ode}
\end{equation}
Let $Y=Y(1/2)$. Then $Y^{-1}\sqrt{\sigma_P}=e^{-P_{\rm eff}/2}/(\Tr e^{-P})^{1/2}$ is a positive multiple of $\sqrt{\sigma_{P_{\rm eff}}}$. Let $Y_k$ be the Dyson series of~\eqref{eq:ode} at $\lambda=1/2$, truncated at degree $k$. Finally put
\begin{equation}
 \alpha_0=(\varphi\chi)_P o-bI,\qquad \alpha_k=Y_k^* \alpha_0Y_k,\qquad
 v_k=v_k(P,E,o,b)=U^*\big[l_{P_{\rm eff}} \alpha_k+bI+(I-\chi_{P_{\rm eff}})o\big]U.          \label{eq:a3}
\end{equation}

For $\Theta\ge0$ we say that a matrix $O$ has \emph{$P$-band width} $\Theta$ if its $P$-Bohr frequencies lie in $[-\Theta,\Theta]$, that is, $\one_{\{x\}}(P)\,O\,\one_{\{y\}}(P)=0$ whenever $|x-y|>\Theta$. Band widths add under products, and $\psi_P(O)$ has $P$-band width $\Theta$ whenever $\supp\psi\subseteq[-\Theta,\Theta]$.

\begin{lemma}[Lipschitz bounds for the corrected direction]\label{lem:corrected-direction}
There are $e_k,C_k>0$, independent of the matrix size and of $\norm P,\norm{P'}$, with the following properties. Let $P,P',E,E',o,o'$ be Hermitian matrices of the same size and $b,b'\in\R$, with $\norm E,\norm{E'}\le e_k$, $\norm o,\norm{o'}\le1$ and $|b|,|b'|\le1$. Primes denote the matrices of the construction for $(P',E',o',b')$. The matrix $v_k(P,E,o,b)$ is Hermitian, since $l$, $\varphi\chi$ and $\chi$ are real and even, $\alpha_k$ is Hermitian and $U$ is unitary.
\begin{enumerate}[label=(\roman*)]
\item\label{it:appc-lip} The corrected direction is Lipschitz:
\begin{equation}
 \norm{v_k(P,E,o,b)-v_k(P',E',o',b')}
 \le C_k\big(\norm{P-P'}+\norm{E-E'}+\norm{o-o'}+|b-b'|\big).\label{eq:directionlip}
\end{equation}
\item\label{it:appc-zero} $v_k(P,0,o,b)=o$ and $\norm{v_k(P,E,o,b)-o}\le C_k\norm E$.
\item\label{it:appc-sizes} $\norm{E_k}\le C_k\norm E^{k+1}$, $\norm B\le C_k\norm E$, and
\begin{equation}
 \begin{gathered}
 \norm{Y^{\pm1}}\le e^{C_k\norm E},\qquad
 \norm{Y-Y_k}\le C_k\norm E^{k+1},\\
 \norm{Y-Y'}+\norm{Y^{-1}-Y'^{-1}}+\norm{Y_k-Y'_k}\le C_k\big(\norm{P-P'}+\norm{E-E'}\big).
 \end{gathered}\label{eq:dyson}
\end{equation}
\item\label{it:appc-band} $B$ has $P$-band width $W$, and $Y_k$ has $P$-band width $kW$.
\end{enumerate}
\end{lemma}

\begin{proof}
Put $\epsilon=\norm E$ and $\Delta=\norm{P-P'}+\norm{E-E'}$, and take $e_k\le1$.

Expanding $e^{\Gamma_j}Pe^{-\Gamma_j}=P+\int_0^1e^{t\ad_{\Gamma_j}}[\Gamma_j,P]\,dt$ and using $[\Gamma_j,P]=-\Xi_j$ and $E_{j-1}-\Xi_j=\chi_PE_{j-1}$ gives
\begin{equation}
 E_j=(e^{\ad_{\Gamma_j}}-I)(B_{j-1}+E_{j-1})
       -\int_0^1(e^{t\ad_{\Gamma_j}}-I)\Xi_j\,dt.                    \label{eq:cancel}
\end{equation}
For anti-Hermitian $\Gamma,\Gamma'$, $t\in[0,1]$ and matrices $O,O'$, Duhamel's formula gives
\begin{equation}\label{eq:appc-conj}
 \norm{e^{t\Gamma}Oe^{-t\Gamma}-e^{t\Gamma'}O'e^{-t\Gamma'}}\le\norm{O-O'}+2t\norm{\Gamma-\Gamma'}\norm{O'} ;
\end{equation}
in particular $\norm{(e^{t\ad_\Gamma}-I)O}\le2t\norm\Gamma\norm O$. By~\eqref{eq:lip}, $\norm{\Gamma_j}\le M_0(g_0)\norm{E_{j-1}}$, $\norm{\Xi_j}\le(1+M_0(\chi))\norm{E_{j-1}}$ and $\norm{B_j-B_{j-1}}\le M_0(\chi)\norm{E_{j-1}}$. Induction on $j$, starting from $\norm{E_0}=\epsilon$ and $B_0=0$ and using~\eqref{eq:cancel}, gives
\[
 \norm{E_j}\le C_k\epsilon^{j+1},\qquad \norm{\Gamma_j}+\norm{\Xi_j}\le C_k\epsilon^j,\qquad \norm{B_j}\le C_k\epsilon .
\]
In particular $\norm{E_k}\le C_k\epsilon^{k+1}$ and $\norm B\le C_k\epsilon$. Each $\chi_PE_{j-1}$ has $P$-band width $W$, hence so does $B$.

For the differences we show by induction on $j$ that $\norm{E_j-E'_j}+\norm{B_j-B'_j}\le C_k\Delta$. At $j=0$ the left side is $\norm{E-E'}\le\Delta$. If the bound holds for $j-1$, then~\eqref{eq:lip}, with $\norm{E'_{j-1}}\le C_k$, bounds the differences of $\Gamma_j,\Xi_j,B_j$ by $C_k\Delta$, and~\eqref{eq:appc-conj} bounds the difference of each term of~\eqref{eq:cancel} by $C_k\Delta$. Consequently the differences of $B$, $P_{\rm eff}$ and $U$ are at most $C_k\Delta$; for $U$ we use $\norm{e^{\Gamma}-e^{\Gamma'}}\le\norm{\Gamma-\Gamma'}$ for anti-Hermitian $\Gamma,\Gamma'$.

For the Dyson series, $M_0(\eta_\lambda)$ and $M_1(\eta_\lambda)$ are bounded uniformly in $\lambda$ by~\eqref{eq:appc-tail}, so~\eqref{eq:lip} gives $\sup_\lambda\norm{(\eta_\lambda)_PB}\le C_k\epsilon$ and $\sup_\lambda\norm{(\eta_\lambda)_PB-(\eta_\lambda)_{P'}B'}\le C_k\Delta$. The term of degree $p$ of the Dyson series of~\eqref{eq:ode} at $\lambda=1/2$ is an integral over an ordered simplex of volume $2^{-p}/p!$. Summing over $p$ gives the first two bounds of~\eqref{eq:dyson} for $Y$; for $Y^{-1}$ use the equation $(Y^{-1})'=-Y^{-1}(\eta_\lambda)_PB$. For the third bound, telescope the Dyson products, or subtract the two equations, whose coefficients are bounded, and use $Y^{-1}-Y'^{-1}=Y^{-1}(Y'-Y)Y'^{-1}$. Each factor $(\eta_\lambda)_PB$ of a Dyson product has $P$-band width $W$, since $\eta_\lambda$ does not enlarge the frequency support of $B$; hence $Y_k$ has $P$-band width $kW$. This proves parts~\ref{it:appc-sizes} and~\ref{it:appc-band}.

All factors in~\eqref{eq:a3} are bounded by $C_k$, by~\eqref{eq:lip} and~\eqref{eq:dyson}. Their differences are at most $C_k(\Delta+\norm{o-o'}+|b-b'|)$, by~\eqref{eq:lip} applied with $P_{\rm eff},P'_{\rm eff}$, by~\eqref{eq:dyson} and by the bound on $U-U'$. The product rule for differences then gives~\eqref{eq:directionlip}. At $E=0$ we have $\Gamma_j=0$, $B=0$, $U=Y_k=I$ and $P_{\rm eff}=P$. Since $f\chi=\chi$ and $l(0)=1$, we get $l_P(\varphi\chi)_Po=\chi_Po$ and $l_P(bI)=bI$, so~\eqref{eq:a3} gives $v_k(P,0,o,b)=o$. The bound $\norm{v_k(P,E,o,b)-o}\le C_k\norm E$ follows from~\eqref{eq:directionlip} with $P'=P$, $E'=0$, $o'=o$ and $b'=b$.
\end{proof}

\subsubsection{Spatial cuts with an arbitrary exterior perturbation}\label{sec:appc-cuts}
For an interaction $P_{\rm reg}=\sum_Zp_Z$ and $\ell\ge1$ define the regular interaction norm
\begin{equation}
 \mathfrak J_\ell=\sup_x\sum_{Z\ni x}|Z|e^{\diam Z/\ell}\norm{p_Z}.
                                                               \label{eq:localnorm}
\end{equation}
For $R\ge1$ put $u_R=1+\log(2+R)$.

\begin{lemma}[Spatial truncation of the corrected direction]\label{lem:ext-cut}
Fix $k\ge1$, $\kappa>0$ and $c_0,\mathfrak J,C_0>0$, and let $R\ge1$. Let $P=P_{\rm reg}+F$, where $F$ is Hermitian and $P_{\rm reg}=\sum_Zp_Z$ with Hermitian $p_Z$ supported on $Z$, $\diam Z\le c_0\ell$ and $\mathfrak J_\ell\le\mathfrak J$ for some $\ell\ge1$. Let $E,o$ be Hermitian and supported in a ball of radius $r'$, with $\norm E\le e_k$ and $\norm o\le1$, and let $b\in\R$ with $|b|\le1$. Assume $\ell\le c_0(1+r')$ and $r'\le C_0u_R^{C_0}$. Let $V$ be the concentric ball of radius $r_V=C_{k,\kappa}(1+r')u_R^4$, intersected with $\Lambda$, and assume $V\cap\supp F=\varnothing$. Put $P_V=\sum_{Z\subseteq V}p_Z$, with local operators embedded by the identity. Then
\begin{equation}
 \norm{v_k(P,E,o,b)-v_k(P_V,E,o,b)}\le C_{k,\kappa} R^{-\kappa}.
                                                               \label{eq:cut}
\end{equation}
The same bound holds for the differences between the full and the cut versions of
\[
 B,\quad U^{\pm1},\quad Y^{\pm1},\quad Y_k,\quad (g_0)_P o,\quad
 (g_0)_{P_{\rm eff}} o,\quad(\varphi\chi)_P o,\quad f_{P_{\rm eff}} \alpha_k .
\]
The constants depend only on $d,\mathfrak J,c_0,C_0,k,\kappa$ (besides $W$ and the cutoffs), and are uniform in $F$, in $\Lambda$ and in the local matrix sizes.
\end{lemma}

\begin{proof}
We show that each listed factor, computed with $P$ and with $P_V$, lies within $CR^{-\kappa}$ of a common operator supported in $V$; the same argument applies to $v_k$.

\proofstep{Comparison of evolutions}
Let $V'\subseteq V$ be a concentric ball, intersected with $\Lambda$, let $O$ be supported in $S\subseteq V'$, and let $\varrho=\dist(S,\Lambda\setminus V')$. Duhamel's formula compares $\mathcal T^P_tO$ with $\mathcal T^{P_{V'}}_tO$ through commutators of $\mathcal T^{P_{V'}}_{t'}O$ with $P-P_{V'}$. The term $F$ commutes exactly with this cut evolution, because $\supp F\cap V=\varnothing$, and so do the terms $p_Z$ with $Z\cap V'=\varnothing$. The remaining terms cross the boundary of $V'$. They have total norm at most $\mathfrak J|V'|$ and lie at distance at least $\varrho-c_0\ell$ from $S$. The interaction matrix $\mathfrak J_{xy}=\sum_{Z\ni x,y}\norm{p_Z}$ satisfies $\sup_x\sum_y e^{\dist(x,y)/\ell}\mathfrak J_{xy}\le \mathfrak J$. In the Lieb--Robinson expansion, each chain of $n$ intersecting interactions is counted by a path of $n$ entries of this matrix, and the weighted row sum of its $n$th power is at most $\mathfrak J^n$. Summing $(2|t|)^n/n!$ bounds the commutator of $\mathcal T^{P_{V'}}_tO$ with a crossing term $p_Z$ by $2|S|\norm O\norm{p_Z}\exp(2\mathfrak J|t|-\dist(S,Z)/\ell)$. Integrating in time gives
\begin{equation}
 \norm{\mathcal T^P_t O-\mathcal T^{P_{V'}}_tO}
 \le C\norm O\, |S|(1+|V'|)(1+|t|)
                    \exp(2\mathfrak J|t|-\varrho/\ell).                       \label{eq:lr}
\end{equation}
The same bound holds with $P$ replaced by $P_{V''}$ for any concentric ball $V''\supseteq V'$, in particular by $P_V$. If $V'=\Lambda$, then $F$ is a multiple of the identity and the two evolutions coincide.

\proofstep{Parameters}
Fix $\kappa'>\kappa+2$ and put $T=c_{k,\kappa}u_R^2$. Let $N_k$ be the maximal nesting depth of real-time filters in the computation of $v_k$ and of the listed factors; it is finite for fixed $k$ by~\eqref{eq:cancel}, \eqref{eq:ode} and~\eqref{eq:a3}. Divide the radial buffer between the ball of radius $r'$ supporting $E,o$ and the boundary of $V$ into $N_k$ successive collars of equal width, and let $V_0\subseteq V_1\subseteq\dots\subseteq V_{N_k}=V$ be the corresponding concentric balls, with $V_0$ of radius $r'$. Each collar has width at least $(r_V-r')/N_k$; since $\ell\le c_0(1+r')$, the width divided by $\ell$ is at least $(C_{k,\kappa}u_R^4-1)/(N_kc_0)$. Large enough constants $c_{k,\kappa}$ in $T$ and $C_{k,\kappa}$ in $r_V$ make the Fourier tails~\eqref{eq:appc-tail} beyond $T$, and the bound~\eqref{eq:lr} for $|t|\le T$, $S\subseteq V_q$ and $V'=V_{q+1}$, each $O(R^{-\kappa'})$. Here the volume factors in~\eqref{eq:lr} are fixed powers of $u_R$, because $r'\le C_0u_R^{C_0}$. A change of constants covers bounded $R$.

\proofstep{Induction on the nesting depth}
Say that an operator of the computation has depth $q$ if it is obtained from $E$, $o$ and $I$ by at most $q$ nested applications of real-time filters, together with products, sums, adjoints, integrals of operators with a common support, exponentials, and solutions of~\eqref{eq:ode}. These last operations take place inside a local algebra and require no collar. We prove by induction on $q\le N_k$ that each operator of depth $q$ in the full computation (with $P$), and the corresponding operator in the cut computation (with $P_V$), lie within $C_k^q(1+T)^qR^{-\kappa'}$ of a common operator supported in $V_q$. At $q=0$ the inputs $E$, $o$ and $bI$ are exactly local, so the claim holds with zero error. For the induction step, let $\vartheta$ be the error of the inputs at depth $q$, and let $\tilde O$ denote the common approximant, supported in $V_q$, of an input $O$.

A filter $\psi_P(O)$ is approximated by $\int_{|t|\le T}\check\psi(t)\mathcal T^{P_{V_{q+1}}}_t(\tilde O)\,dt$. This operator is supported in $V_{q+1}$, and it is the same for the cut computation, since $(P_V)_{V_{q+1}}=P_{V_{q+1}}$. By~\eqref{eq:lip} for the input error, \eqref{eq:lr} on $[-T,T]$ and~\eqref{eq:appc-tail} for the tail, the error is at most $C_k\vartheta+O(R^{-\kappa'})$ for either computation.

Bounded products, sums and adjoints, and conjugation by $e^{\Gamma_j}$, preserve these estimates up to factors $C_k$. Common approximants of Hermitian or anti-Hermitian operators may be taken Hermitian or anti-Hermitian, respectively, and $\norm{e^\Gamma-e^{\tilde\Gamma}}\le\norm{\Gamma-\tilde\Gamma}$ for anti-Hermitian $\Gamma,\tilde\Gamma$. For~\eqref{eq:ode}, the comparison for filters applies to $(\eta_\lambda)_PB$ uniformly in $\lambda$. Subtracting the two equations over $[0,1/2]$, or telescoping the finite Dyson polynomial, propagates the error with a factor $C_ke^{C_k\norm E}$. The inverse is handled by~\eqref{eq:dyson} and $Y^{-1}-\tilde Y^{-1}=Y^{-1}(\tilde Y-Y)\tilde Y^{-1}$.

For a filter with Hamiltonian $P_{\rm eff}=P+B$, use the real-time unitary $\Upsilon_t=e^{it(P+B)}e^{-itP}$. It satisfies
\[
 \frac{d}{dt}\Upsilon_t=i\Upsilon_t\,\mathcal T^P_t( B),\qquad
 \mathcal T^{P+B}_tO=\Upsilon_t\,\mathcal T^P_t( O)\,\Upsilon_t^* .
\]
Let $\tilde B$ be a common Hermitian approximant of $B$, supported in $V_q$, and define $\tilde\Upsilon_t$ by the same equation with $\mathcal T^{P_{V_{q+1}}}_t(\tilde B)$ in place of $\mathcal T^P_t(B)$. Since both are unitary,
\[
 \norm{\Upsilon_t-\tilde\Upsilon_t}
 \le \int_0^{|t|}
       \norm{\mathcal T^P_{\pm t'}( B)-\mathcal T^{P_{V_{q+1}}}_{\pm t'}(\tilde B)}\,dt' .
\]
After $B$ is replaced by $\tilde B$, \eqref{eq:lr} bounds the integrand. For $|t|\le T$ this costs at most $C_k(1+T)\vartheta+O((1+T)R^{-\kappa'})$, and the tail beyond $T$ is bounded as before. This completes the induction step.

\proofstep{Conclusion}
At depth $N_k$, the factor $(1+T)^{N_k}$ is a fixed power of $u_R$, so it is absorbed by $R^{\kappa'-\kappa}$, after a change of constants for bounded $R$. The triangle inequality gives~\eqref{eq:cut} and the bounds for the listed factors. The cut version $v_k(P_V,E,o,b)$ is computed with its exact Fourier integrals, so the identity $v_k(P_V,0,o,b)=o$ of Lemma~\ref{lem:corrected-direction} holds exactly.
\end{proof}

\subsubsection{Accuracy of the corrected direction}\label{sec:appc-accuracy}
Let $\mathsf D$ be an orthogonal projection on the Hilbert--Schmidt space of matrices that commutes with the antilinear map $O\mapsto O^*$. The transported projections $\mathsf D_i(s)$, conjugates of $\mathsf n_i$ by the flow, are of this kind: $\mathsf n_i$ commutes with $O\mapsto O^*$ because $\omega_i$ is Hermitian, and so does the flow by Lemma~\ref{lem:general-flow}. For Hermitian $P$ and $v$ put
\[
 z_P=\mathsf D\Omega_P,\qquad p_{\mathsf D}(P)=\norm{z_P}_2^2,\qquad
 p_{\mathsf D}'(P;v)=\frac{d}{dt}p_{\mathsf D}(P+tv)\Big|_{t=0}.
\]
The matrix $z_P$ is Hermitian, since $\Omega_P$ is Hermitian and $\mathsf D$ commutes with $O\mapsto O^*$. By~\eqref{eq:appc-source},
\begin{equation}\label{eq:appc-pprime}
 p'_{\mathsf D}(P;v)=2\operatorname{Re}\langle\Omega_P|\mathsf D\,\mathsf S^P(v)|\Omega_P\rangle
 =2\operatorname{Re}\langle z_P|\mathsf S^P(v)|\Omega_P\rangle .
\end{equation}
In particular $|p'_{\mathsf D}(P;v)|\le2\norm v$, and $p'_{\mathsf D}(P;v)$ depends linearly on $\mathsf D$. For Hermitian $P,E,o$ and $b\in\R$ define
\[
 \delta=\max_O\big(\norm{[\mathsf D,\mathsf L_O]}+\norm{[\mathsf D,\mathsf R_O]}\big),
\]
where $O$ ranges over the matrices $B,U^{\pm1},Y^{\pm1},Y_k,(g_0)_Po,(g_0)_{P_{\rm eff}}o,(\varphi\chi)_Po,f_{P_{\rm eff}}\alpha_k$ listed in Lemma~\ref{lem:ext-cut}, formed from $(P,E,o,b)$, and over their adjoints.

\begin{lemma}[Excitation derivative along the corrected direction]\label{lem:score-correct}
Let $\mathsf D$ be an orthogonal projection on the Hilbert--Schmidt space of matrices that commutes with $O\mapsto O^*$.
\begin{enumerate}[label=(\alph*)]
\item\label{it:appc-score} For all Hermitian $P$ and $v$,
\begin{equation}
 \big|p_{\mathsf D}'(P;v)+\Tr((\varphi_P v)z_P^2)
              -p_{\mathsf D}(P)\Tr(\sigma_P v)\big|
 \le \tfrac12\big(\norm{[\mathsf D,\mathsf L_{\varphi_P v}]}+\norm{[\mathsf D,\mathsf R_{\varphi_P v}]}\big).
                                                               \label{eq:score}
\end{equation}
\item\label{it:appc-correct} Let $P,E,o$ be Hermitian and $b\in\R$, with $\norm E\le e_k$, $\norm o\le1$ and $|b|\le1$, let $v_k=v_k(P,E,o,b)$, and let $\delta$ be as above. Then
\begin{equation}
 |p_{\mathsf D}'(P+E;v_k)|\le C_k\big(|p_{\mathsf D}'(P;o)|+
            |\Tr(\sigma_P o)-b|+\norm E^{k+1}+\delta\big),    \label{eq:correct}
\end{equation}
with $C_k$ independent of the matrix size, of $\norm P$ and of $\mathsf D$.
\end{enumerate}
\end{lemma}

\begin{proof}
\ref{it:appc-score} Write $h=\varphi_Pv$, which is Hermitian, and $z=z_P$. By~\eqref{eq:appc-source} and~\eqref{eq:appc-pprime},
\[
 p'_{\mathsf D}(P;v)=-\tfrac12\operatorname{Re}\langle z|(\mathsf L_h+\mathsf R_h)|\Omega_P\rangle+\Tr(\sigma_Pv)\operatorname{Re}\langle z|\Omega_P\rangle,
\]
and $\langle z|\Omega_P\rangle=p_{\mathsf D}(P)$. Since $\mathsf Dz=z$, moving $\mathsf D$ past $\mathsf L_h$ gives $\langle z|\mathsf L_h|\Omega_P\rangle=\langle z|\mathsf L_h|z\rangle+\langle z|[\mathsf D,\mathsf L_h]|\Omega_P\rangle$, and similarly for $\mathsf R_h$. As $z$ is Hermitian, $\langle z|\mathsf L_h|z\rangle=\Tr(z^*hz)=\Tr(hz^2)$ and $\langle z|\mathsf R_h|z\rangle=\Tr(z^*zh)=\Tr(hz^2)$. Since $\norm z_2\le1$ and $\norm{\Omega_P}_2=1$, this proves~\eqref{eq:score}.

\ref{it:appc-correct} Write $\epsilon=\norm E$ and
\[
 \tilde v=Uv_kU^*=l_{P_{\rm eff}}\alpha_k+bI+(I-\chi_{P_{\rm eff}})o .
\]
All matrices of the construction are bounded by $C_k$, by Lemma~\ref{lem:corrected-direction}; in particular $\norm{\tilde v}\le C_k$. We write $O_k(x)$ for a quantity bounded by $C_kx$.

\emph{Step 1: from $P+E$ to $P_{\rm eff}+E_k$.} The map $\mathsf L_U\mathsf R_{U^*}:O\mapsto UOU^*$ is unitary, and $\Omega_{UHU^*}=\mathsf L_U\mathsf R_{U^*}\Omega_H$ for every Hermitian $H$. Applying this to $H=P+E+tv_k$ and using $U(P+E)U^*=P_{\rm eff}+E_k$ gives $p'_{\mathsf D}(P+E;v_k)=p'_{\mathsf D'}(P_{\rm eff}+E_k;\tilde v)$, where $\mathsf D'=\mathsf L_U\mathsf R_{U^*}\mathsf D(\mathsf L_U\mathsf R_{U^*})^*$. Since $\norm{\mathsf D'-\mathsf D}\le\norm{[\mathsf L_U,\mathsf D]}+\norm{[\mathsf R_{U^*},\mathsf D]}\le2\delta$ and $p'$ depends linearly on the projection, \eqref{eq:appc-pprime} gives
\[
 p'_{\mathsf D}(P+E;v_k)=p'_{\mathsf D}(P_{\rm eff}+E_k;\tilde v)+O_k(\delta).
\]

\emph{Step 2: from $P_{\rm eff}+E_k$ to $P_{\rm eff}$.} For Hermitian $H$ and $G$, integrating $\frac{d}{dt}\Omega_{H+tG}=\mathsf S^{H+tG}(G)\Omega_{H+tG}$ over $[0,1]$ gives $\norm{\Omega_{H+G}-\Omega_H}_2\le\norm G$, hence $\norm{\sigma_{H+G}-\sigma_H}_1\le2\norm G$. The kernel of $\varphi$ has a finite first moment, by the exponential moment bound in~\eqref{eq:appab-phi} with exponent $1$, so~\eqref{eq:lip} and~\eqref{eq:appc-source} give $\norm{\mathsf S^{H+G}(v)-\mathsf S^H(v)}\le C\norm G\norm v$. With $H=P_{\rm eff}$, $G=E_k$ and~\eqref{eq:appc-pprime}, Lemma~\ref{lem:corrected-direction}\ref{it:appc-sizes} yields
\[
 p'_{\mathsf D}(P_{\rm eff}+E_k;\tilde v)=p'_{\mathsf D}(P_{\rm eff};\tilde v)+O_k(\norm{E_k})=p'_{\mathsf D}(P_{\rm eff};\tilde v)+O_k(\epsilon^{k+1}).
\]

\emph{Step 3: the derivative at $P_{\rm eff}$.} We treat the three terms of $\tilde v$ separately. The scalar $bI$ does not change the Gibbs state, so $p'_{\mathsf D}(P_{\rm eff};bI)=0$. Next, $(I-\chi_{P_{\rm eff}})o=[P_{\rm eff},G]$ with the anti-Hermitian matrix $G=(g_0)_{P_{\rm eff}}o$. Since $P_{\rm eff}+t[P_{\rm eff},G]$ and $e^{-tG}P_{\rm eff}e^{tG}$ agree to first order in $t$, the derivative of $\Omega$ in this direction is $-(\mathsf L_G-\mathsf R_G)\Omega_{P_{\rm eff}}$. The operator $\mathsf L_G-\mathsf R_G$ is anti-Hermitian, so $\operatorname{Re}\langle z|(\mathsf L_G-\mathsf R_G)|z\rangle=0$ for $z=z_{P_{\rm eff}}$. Commuting $\mathsf D$ past $\mathsf L_G-\mathsf R_G$ therefore gives $|p'_{\mathsf D}(P_{\rm eff};(I-\chi_{P_{\rm eff}})o)|\le2\delta$.

For the main term $l_{P_{\rm eff}}\alpha_k$ we first show
\begin{equation}\label{eq:appc-plateau}
 \norm{f_{P_{\rm eff}}\alpha_k-\alpha_k}\le C_k\epsilon^{k+1}.
\end{equation}
By Lemma~\ref{lem:corrected-direction}\ref{it:appc-band}, $\alpha_0$ has $P$-band width $W$ and $Y_k$ has $P$-band width $kW$, so $\alpha_k$ has $P$-band width $(2k+1)W$. Expand $f_{P_{\rm eff}}\alpha_k=\int\check f(t)e^{it(\ad_P+\ad_B)}\alpha_k\,dt$ by Duhamel's formula in powers of $\ad_B$. Each insertion of $\ad_B$ changes a $P$-Bohr frequency by at most $W$, so through order $k$ all visited frequencies lie in $[-(3k+1)W,(3k+1)W]$, where $f\equiv1$. In an eigenbasis of $\ad_P$, the Fourier integral of a term with $j$ insertions has as its coefficient the divided difference of $f$ at the $j+1$ visited frequencies. This follows by integrating the ordered exponential at those frequencies; repeated frequencies follow by continuity. Hence the term of order zero is $\alpha_k$, and the terms of orders $1,\dots,k$ vanish. In the remainder, keep the last evolution unexpanded; this bounds it in operator norm by $M_{k+1}(f)(2\norm B)^{k+1}\norm{\alpha_k}/(k+1)!$, which is at most $C_k\epsilon^{k+1}$ by Lemma~\ref{lem:corrected-direction}\ref{it:appc-sizes}.

Now apply~\eqref{eq:score} at $P_{\rm eff}$ with $v=l_{P_{\rm eff}}\alpha_k$. Since $\varphi l=f$, we have $\varphi_{P_{\rm eff}}v=f_{P_{\rm eff}}\alpha_k$, so the right side of~\eqref{eq:score} is at most $\delta/2$. Moreover $\Tr(\sigma_{P_{\rm eff}}l_{P_{\rm eff}}\alpha_k)=l(0)\Tr(\sigma_{P_{\rm eff}}\alpha_k)=\Tr(\sigma_{P_{\rm eff}}\alpha_k)$, because $\sigma_{P_{\rm eff}}$ commutes with $P_{\rm eff}$. With~\eqref{eq:appc-plateau} and $\norm{z_{P_{\rm eff}}}_2\le1$ this gives
\[
 p'_{\mathsf D}(P_{\rm eff};l_{P_{\rm eff}}\alpha_k)=-\Tr(\alpha_kz_{P_{\rm eff}}^2)+p_{\mathsf D}(P_{\rm eff})\Tr(\sigma_{P_{\rm eff}}\alpha_k)+O_k(\epsilon^{k+1}+\delta).
\]
To return to quantities at $P$, recall that $\Omega_{P_{\rm eff}}=\zeta Y^{-1}\Omega_P$ with $\zeta=(\Tr e^{-P}/\Tr e^{-P_{\rm eff}})^{1/2}$, and $e^{-\norm B/2}\le \zeta\le e^{\norm B/2}$ by the Gibbs variational principle. Moving $\mathsf D$ past $\mathsf L_{Y^{-1}}$ gives $z_{P_{\rm eff}}=\zeta Y^{-1}z_P+O_k(\delta)$ in Hilbert--Schmidt norm. By~\eqref{eq:dyson},
\[
 (Y^{-1})^*\alpha_kY^{-1}=(Y^{-1})^*Y_k^*\alpha_0Y_kY^{-1}=\alpha_0+O_k(\epsilon^{k+1}).
\]
Hence, using also $(\varphi\chi)(0)=1$ in the second identity,
\[
 \Tr(\alpha_kz_{P_{\rm eff}}^2)=\zeta^2\Tr(\alpha_0z_P^2)+O_k(\epsilon^{k+1}+\delta),\qquad
 \Tr(\sigma_{P_{\rm eff}}\alpha_k)=\zeta^2\big(\Tr(\sigma_Po)-b\big)+O_k(\epsilon^{k+1}).
\]
Collecting the three terms of $\tilde v$, we obtain
\begin{equation}\label{eq:appc-at-peff}
 p'_{\mathsf D}(P_{\rm eff};\tilde v)=-\zeta^2\Tr(\alpha_0z_P^2)+\zeta^2p_{\mathsf D}(P_{\rm eff})\big(\Tr(\sigma_Po)-b\big)+O_k(\epsilon^{k+1}+\delta).
\end{equation}

\emph{Step 4: the derivative at $P$.} Decompose $o=\chi_Po+(I-\chi_P)o$, where $(I-\chi_P)o=[P,(g_0)_Po]$. As in Step~3, $|p'_{\mathsf D}(P;(I-\chi_P)o)|\le2\delta$. Apply~\eqref{eq:score} at $P$ to $v=\chi_Po$, for which $\varphi_Pv=(\varphi\chi)_Po$ and $\Tr(\sigma_P\chi_Po)=\Tr(\sigma_Po)$. Since $\alpha_0=(\varphi\chi)_Po-bI$ and $\Tr(z_P^2)=p_{\mathsf D}(P)$, this gives
\[
 p'_{\mathsf D}(P;o)=-\Tr(\alpha_0z_P^2)+p_{\mathsf D}(P)\big(\Tr(\sigma_Po)-b\big)+O(\delta).
\]

\emph{Conclusion.} By Steps~1 and~2, $p'_{\mathsf D}(P+E;v_k)=p'_{\mathsf D}(P_{\rm eff};\tilde v)+O_k(\epsilon^{k+1}+\delta)$. Substituting Step~4 into~\eqref{eq:appc-at-peff} gives
\[
 p'_{\mathsf D}(P+E;v_k)=\zeta^2p'_{\mathsf D}(P;o)+\zeta^2\big(p_{\mathsf D}(P_{\rm eff})-p_{\mathsf D}(P)\big)\big(\Tr(\sigma_Po)-b\big)+O_k(\epsilon^{k+1}+\delta).
\]
Since $\zeta^2\le e^{\norm B}\le C_k$ and $0\le p_{\mathsf D}\le1$, this proves~\eqref{eq:correct}.
\end{proof}

\subsubsection{Propagation of the estimate for exterior perturbations}\label{sec:iteration}
We now prove~\eqref{eq:appc-target}.

Given $m>0$, fix an integer $k\ge1$ and $\kappa>0$ with
\[
 \kappa>d+2m+2,\qquad (k+1)/2>d+2m+2,
\]
and fix the width $W$ and the cutoffs of Appendix~\ref{sec:bounded-correction} once and for all. Unless stated otherwise, all constants below depend only on $d$, $k$, $\kappa$ and the hypotheses of Theorem~\ref{thm:general-slppl}; they are independent of $\Lambda$, $i$, $F$, $\tau$ and $R$. For $s\in[0,1]$ and an interaction support $X$ write
\[
 o_X(s)=\partial_sk_X(s),\qquad b_X(s)=\Tr(\sigma_{K_s}o_X(s)) ,
\]
so that $\norm{o_X(s)}\le b_{\rm path}$ and $|b_X(s)|\le b_{\rm path}$. By linearity of~\eqref{eq:a3} in $(o,b)$, Lemmas~\ref{lem:corrected-direction}, \ref{lem:ext-cut} and~\ref{lem:score-correct} apply to $o=o_X(s)$ and $b=b_X(s)$, after their constants are multiplied by $\max(1,b_{\rm path})$. Put
\[
 L=\big\lceil(c_\kappa\log(2+R))^{1/\nu}\big\rceil,\qquad \nu=1/[2d(2d+1)],
\]
where $\nu$ is the exponent of Lemma~\ref{lem:general-flow} and of~\eqref{eq:protected-source}, $c_\kappa=\kappa\max(1/c,\xi)$, and $c$ is the constant of~\eqref{eq:protected-source}.

The following identity will be used twice. Let $\mathsf J$ be an anti-Hermitian operator, $\mathsf D$ an orthogonal projection, $H$ and $v$ Hermitian, and $z=\mathsf D\Omega_H$. Since $\mathsf J^*=-\mathsf J$ and $\mathsf Dz=z$,
\[
 \langle\Omega_H|[\mathsf J,\mathsf D]|\Omega_H\rangle=\langle\Omega_H|\mathsf J|z\rangle-\langle z|\mathsf J|\Omega_H\rangle=-2\operatorname{Re}\langle z|\mathsf J|\Omega_H\rangle .
\]
Adding~\eqref{eq:appc-pprime} gives
\begin{equation}\label{eq:appc-split}
 \langle\Omega_H|[\mathsf J,\mathsf D]|\Omega_H\rangle+p'_{\mathsf D}(H;v)=2\operatorname{Re}\langle z|\mathsf D\big(\mathsf S^H(v)-\mathsf J\big)|\Omega_H\rangle .
\end{equation}

\begin{lemma}[Protected sources]\label{lem:protected}
Let $R\ge1$ and $s\in[0,1]$, let $i$ be a site and $X$ an interaction support with $\dist(i,X)\ge R/8$, and let $P$ be Hermitian with $P-K_s$ supported outside $X^{(2L)}$. Then
\begin{equation}
 |p'_{\mathsf D_i(s)}(P;o_X(s))|+|\Tr(\sigma_P o_X(s))-b_X(s)|\le C R^{-\kappa}.
                                                               \label{eq:protected}
\end{equation}
\end{lemma}

\begin{proof}
Write $o=o_X(s)$ and $\mathsf D=\mathsf D_i(s)$. The set $X$ has diameter at most $a$, and $\dist(X,\supp(P-K_s))>2L$. For the second term, strong LPPL (Definition~\ref{def:intro-slppl}) at $K_s$, with the perturbation $P-K_s$, gives
\[
 |\Tr(\sigma_Po)-b_X(s)|=|\Tr[(\sigma_P-\sigma_{K_s})o]|\le Cb_{\rm path}e^{-2L/\xi}.
\]
For the first term, \eqref{eq:appc-split} with $H=P$, $v=o$ and $\mathsf J=\mathsf J_X(s)$ gives
\[
 |p'_{\mathsf D}(P;o)|\le2\norm{(\mathsf S^P(o)-\mathsf J_X(s))\Omega_P}_2+\norm{[\mathsf J_X(s),\mathsf D]} .
\]
Lemma~\ref{lem:distant-source}, with $F=P-K_s$ and $r=2L$, bounds the first term by $Cb_{\rm path}e^{-c(2L)^\nu}$. For the commutator, Lemma~\ref{lem:general-flow} gives approximants of $\mathsf J_X(s)$ on $X^{(R/20)}$ and of $\mathsf D=\mathsf U_s\mathsf n_i\mathsf U_s^*$ on $B(i,R/20)$, each with error at most $Ce^{-cR^\nu}$. These approximants have disjoint supports, because $\dist(i,X)\ge R/8$, so they commute, and $\norm{[\mathsf J_X(s),\mathsf D]}\le Ce^{-cR^\nu}$. It remains to compare these bounds with $R^{-\kappa}$. Since $L\ge(c_\kappa\log(2+R))^{1/\nu}$, we have $e^{-c(2L)^\nu}\le e^{-cL^\nu}\le(2+R)^{-cc_\kappa}$. Since $L\ge1$ and $\nu\le1$, also $e^{-2L/\xi}\le e^{-L^\nu/\xi}\le(2+R)^{-c_\kappa/\xi}$. By the choice of $c_\kappa$, all three terms are at most $CR^{-\kappa}$.
\end{proof}

\paragraph{Time steps and radii}
We may assume that $R$ is an integer, since $B(i,R)=B(i,\lfloor R\rfloor)$. Fix $\tau\in[0,1]$. Let $n=\lceil\sqrt R\rceil$ and $s_q=q\tau/n$ for $0\le q\le n$, and put
\[
 \rho_q=\lfloor R/2\rfloor+\big\lfloor q(R-\lfloor R/2\rfloor)/n\big\rfloor ,\qquad
 \bar\rho_q=\lfloor(\rho_q+\rho_{q+1})/2\rfloor .
\]
Thus $\rho_0=\lfloor R/2\rfloor$, $\rho_n=R$, and $\rho_{q+1}-\rho_q\ge\sqrt R/8$ for $R\ge64$. On the interval $[s_q,s_{q+1}]$ we pass from the ball $B(i,\rho_q)$, protected at time $s_q$, to the ball $B(i,\rho_{q+1})$, protected at time $s_{q+1}$; the sphere $\partial B(i,\bar\rho_q)$ serves as the interface.

The corrections constructed below are supported in balls $B_r(X)=B(x_X,r)$, where $x_X\in X$ is the site fixed in Section~\ref{sec:general-unitary}. Their radii are $r'_0=1+L$ and
\[
 r'_{j+1}=C_{k,\kappa}\big(1+2r'_j+2L+2a\big)u_R^4\qquad(0\le j\le k),
\]
where $C_{k,\kappa}$ is the radius constant of Lemma~\ref{lem:ext-cut} for the data of stage $j$ described below. By induction, $r'_j\le Cu_R^{1/\nu+4j}$; the constants of stage $j$ depend only on earlier stages. Put
\[
 \beta_R=C_\beta(1+r'_{k+1}+L)^{2d}.
\]
Here $C_\beta\ge1$ is chosen so large that $\beta_R$ dominates $C_k$ times each counting factor used below, all of which are at most $C(1+r'_{k+1}+L)^{2d}$. Thus $L$, $r'_j$ and $\beta_R$ are all bounded by powers of $u_R$; for $\beta_R$ the power depends only on $d$ and $k$.

\begin{lemma}[One time step]\label{lem:appc-step}
There is $R_\sharp$ such that for $R\ge R_\sharp$, $\tau\in[0,1]$ and $0\le q<n$,
\begin{equation}\label{eq:appc-step}
 a_{s_{q+1}}(\rho_{q+1})^2\le a_{s_q}(\rho_q)^2+C_{k,\kappa}\,n^{-1}R^d\big[(\beta_R/n)^{k+1}+R^{-\kappa}\big].
\end{equation}
\end{lemma}

\begin{proof}
Put $\Delta_R=k(r'_{k+1}+2L+a)$. Choose $R_\sharp\ge64$ so large that, for $R\ge R_\sharp$,
\[
 \Delta_R+r'_{k+1}+2L+2a+1\le\sqrt R/16,\qquad R/8-r'_{k+1}-a\ge R/16,
\]
and $C\beta_R^2/n\le\min(1,e_k)$ for the finitely many constants $C$ used below. This is possible because $\Delta_R$, $r'_{k+1}$, $L$ and $\beta_R$ are bounded by powers of $u_R$, while $n\ge\sqrt R$.
Fix $q$, a volume $\Lambda$, a site $i$ and a Hermitian $F$ with $\supp F\subseteq B(i,\rho_{q+1})^c$. We construct a $C^1$ path of Hamiltonians $Q(s)$, $s\in[s_q,s_{q+1}]$, with
\begin{equation}\label{eq:appc-endpoints}
 Q(s_{q+1})=K_{s_{q+1}}+F,\qquad \supp\big(Q(s_q)-K_{s_q}\big)\subseteq B(i,\rho_q)^c ,
\end{equation}
and show that, for $s_q\le s\le s_{q+1}$,
\begin{equation}\label{eq:appc-deriv}
 \Big|\frac{d}{ds}p_{\mathsf D_i(s)}(Q(s))\Big|\le C_{k,\kappa}R^d\big[(\beta_R/n)^{k+1}+R^{-\kappa}\big].
\end{equation}

\proofstep{Frozen terms and the Picard iteration}
Let $\mathcal J=\{X:X\cap B(i,\bar\rho_q)\ne\varnothing\}$, and call $X\in\mathcal J$ \emph{active}. For $s\in[s_q,s_{q+1}]$ put
\[
 Q^{(0)}(s)=K_s+F+\sum_{X\notin\mathcal J}\big(k_X(s_{q+1})-k_X(s)\big).
\]
Thus the inactive terms of the path are frozen at their final values, and $\dot Q^{(0)}=\sum_{X\in\mathcal J}o_X$. The restriction $P_V$ in Lemma~\ref{lem:ext-cut} depends on the decomposition of $P$ into terms, so we keep track of one. Each summand of the Hamiltonians below carries a \emph{label}, a set containing its support: the terms $k_Y(s)$ of $K_s$ and the frozen differences $k_Y(s_{q+1})-k_Y(s)$ carry the label $Y$, the perturbation $F$ carries $\supp F$, and the correction $H_{j,X}$ defined below carries $B_{r'_j}(X)$. For a ball $V$ and such a Hamiltonian $Q'$, let $(Q')_V$ be the sum of the summands of $Q'$ whose labels lie in $V$.

Given $Q^{(j)}$, starting with $j=0$, define for $X\in\mathcal J$ and $s\in[s_q,s_{q+1}]$:
\begin{itemize}
\item $E_{j,X}(s)$, the sum of the summands of $Q^{(j)}(s)-K_s$ whose labels meet $X^{(2L)}$;
\item $P_{j,X}(s)=Q^{(j)}(s)-E_{j,X}(s)$;
\item $\bar v_{j,X}(s)=v_k\big((P_{j,X}(s))_{B_{r'_{j+1}}(X)},E_{j,X}(s),o_X(s),b_X(s)\big)$, and $\bar v_{-1,X}=o_X$.
\end{itemize}
Then, for $0\le j\le k-1$, define $Q^{(j+1)}$ by
\begin{equation}
 H_{j+1,X}(s)=-\int_s^{s_{q+1}}(\bar v_{j,X}-\bar v_{j-1,X})(s')\,ds',\qquad
 Q^{(j+1)}=Q^{(j)}+\sum_{X\in\mathcal J}H_{j+1,X}.                  \label{eq:picard}
\end{equation}
We call $j$ the stage, and we suppress the variable $s$ when no confusion can arise. The directions are continuous in $s$, so each $Q^{(j)}$ is $C^1$. The sum in~\eqref{eq:picard} telescopes, and
\[
 \dot Q^{(j)}=\sum_{X\in\mathcal J}\bar v_{j-1,X},\qquad Q^{(j)}(s_{q+1})=K_{s_{q+1}}+F .
\]
Let $Q=Q^{(k)}$; it satisfies the first condition in~\eqref{eq:appc-endpoints}.

\proofstep{Geometry of the labels}
We first locate the labels. Every $X\in\mathcal J$ lies in $B(i,\bar\rho_q+a)$, so $X^{(2L)}$ and $B_{r'_{k+1}}(X)$ lie in $B(i,\bar\rho_q+a+r'_{k+1}+2L)\subseteq B(i,\rho_{q+1})$, by the choice of $R_\sharp$. Hence the label of $F$ never meets $X^{(2L)}$, so $F$ is never a summand of $E_{j,X}$, and every cut ball $B_{r'_{j+1}}(X)$ is disjoint from $\supp F$. Moreover, a label meeting $X^{(2L)}$ is either a frozen label $Y$, with $Y\subseteq B(x_X,2L+2a)$, or a correction label $B_{r'_{j'}}(X')$ with $j'\le j$, contained in $B(x_X,2r'_j+2L+2a)$. Thus $E_{j,X}$ is supported in $B(x_X,2r'_j+2L+2a)\subseteq B_{r'_{j+1}}(X)$. Hence $\bar v_{j,X}$ is computed from matrices supported in $B_{r'_{j+1}}(X)$, so $H_{j+1,X}$ is supported in its label $B_{r'_{j+1}}(X)$; by induction on $j$, every correction is supported in its label.

Next we show that the corrections penetrate only a distance $\Delta_R$ beyond the interface. By Lemma~\ref{lem:corrected-direction}\ref{it:appc-zero}, applied on every cut, $v_k(P,0,o,b)=o$ exactly, so $\bar v_{j,X}=o_X$ whenever $E_{j,X}=0$. The summands of $E_{j-1,X}$ are among those of $E_{j,X}$. In this paragraph a summand is called nonzero if it is not identically zero on $[s_q,s_{q+1}]$; labels do not depend on $s$. If $E_{j,X}$ and, for $j\ge1$, $E_{j-1,X}$ vanish identically, then the integrand in~\eqref{eq:picard} vanishes identically, since $\bar v_{-1,X}=o_X$; hence $H_{j+1,X}=0$. Thus a nonzero $H_{j+1,X}$ requires a nonzero frozen difference or a nonzero correction $H_{j',X'}$, $j'\le j$, whose label meets $X^{(2L)}$. A frozen label lies outside $B(i,\bar\rho_q)$. If a label lies outside $B(i,t)$ and meets $X^{(2L)}$, then $x_X$ lies within $2L+a$ of a point outside $B(i,t)$, and $B_{r'_{j+1}}(X)$ lies outside $B(i,t-(r'_{k+1}+2L+a))$. By induction on the stage, every nonzero $H_{j,X}$ has its label outside $B(i,\bar\rho_q-j(r'_{k+1}+2L+a))$. Since $j\le k$, all nonzero corrections lie outside $B(i,\bar\rho_q-\Delta_R)$, and $\bar\rho_q-\Delta_R\ge\rho_q$ by the choice of $R_\sharp$.

Two consequences follow. First, $Q(s_q)-K_{s_q}$ consists of $F$, the frozen differences and the corrections, all supported outside $B(i,\rho_q)$; this is the second condition in~\eqref{eq:appc-endpoints}. Second, let $\mathcal J_c=\{X\in\mathcal J:\dist(i,X)\le\rho_q/2\}$ be the set of \emph{central} supports. For $X\in\mathcal J_c$, the set $X^{(2L)}\subseteq B(i,\rho_q/2+2L+a)$ meets no label of a nonzero summand, so $E_{j,X}=0$ for all $j$ and $\bar v_{j,X}=o_X$. Moreover $\dist(X,\supp(Q(s)-K_s))\ge\rho_q/2-a\ge R/8$.

\proofstep{The hypotheses of the lemmas at every stage}
Put $\theta_j=\sup_{X\in\mathcal J,\,s}\norm{H_{j,X}(s)}$ for $1\le j\le k$. For each site $y$ and $r\ge0$, at most $C(1+r)^d$ supports $X$ have $x_X\in B(y,r)$, since $\diam X\le a$ and $d$ are fixed. Hence at most $C(1+r'_{j'})^d$ correction labels of stage $j'$ contain a given site, at most $C(1+r'_{j'}+L)^d$ meet a given $X^{(2L)}$, and at most $C(1+r'_{j+1})^d$ lie in a given $B_{r'_{j+1}}(X)$. These counting factors, and $(1+L)^d$, are dominated by $\beta_R/C_k$.

At stage $j$ and for $X\in\mathcal J$, we apply Lemma~\ref{lem:ext-cut} with the substitution
\[
 \begin{gathered}
 P=P_{j,X},\quad P_{\rm reg}=P_{j,X}-F,\quad E=E_{j,X},\quad o=o_X,\quad b=b_X,\\
 r'=2r'_j+2L+2a,\quad \ell=c(1+r'_j+L),\quad V=B_{r'_{j+1}}(X).
 \end{gathered}
\]
Here $P_{\rm reg}$ is the sum of the labeled summands of $P_{j,X}$ other than $F$. Every labeled summand is Hermitian; for the corrections this holds because $v_k$ is Hermitian (Lemma~\ref{lem:corrected-direction}). The constants $c,c_0$ are fixed so that every label of stage at most $j$ has diameter at most $c_0\ell$ and $\ell\le c_0(1+r')$. By the definition of $r'_{j+1}$, the ball $V$ is the ball of Lemma~\ref{lem:ext-cut} for these data, and it is disjoint from $\supp F$ by the geometry of the labels. The remaining hypotheses are $\norm{E_{j,X}}\le e_k$ and $\mathfrak J_\ell\le\mathfrak J$, where $\mathfrak J=C_1+1$ and $C_1$ bounds the contribution of the terms of $K_s$ and of the frozen differences to~\eqref{eq:localnorm}; by~\eqref{eq:general-path-bounds}, $C_1$ depends only on $d,a,b_{\rm path}$. We verify them by induction on $j$, with the induction hypothesis
\[
 (\mathrm I_j)\qquad \theta_{j'}\le C\,n^{-1}\big[(\beta_R/n)^{j'}+R^{-\kappa}\big]\qquad(1\le j'\le j).
\]
The hypothesis $(\mathrm I_0)$ is empty.

Assume $(\mathrm I_j)$. A frozen difference satisfies $\norm{k_Y(s_{q+1})-k_Y(s)}\le\int_s^{s_{q+1}}\norm{o_Y(s')}\,ds'$. Grouping the frozen labels that meet $X^{(2L)}$ by a common site of $X^{(2L)}$ and using~\eqref{eq:general-path-bounds} gives $\norm{E_{0,X}}\le Cn^{-1}(1+L)^d$. The corrections of stage $j'\le j$ meeting $X^{(2L)}$ add at most $\beta_R\theta_{j'}$. This gives the second bound in~\eqref{eq:increments} below, and $(\mathrm I_j)$ then gives $\norm{E_{j,X}}\le C_k\beta_R/n\le e_k$, by the choice of $R_\sharp$. For $\mathfrak J_\ell$, a correction of stage $j'\le j$ contributes to~\eqref{eq:localnorm}, at any site, at most
\begin{equation}
 C(1+r'_j)^d\, (1+r'_j)^d e^{2r'_{j'}/\ell}\theta_{j'}
 \le C(1+r'_j)^{2d}\theta_{j'} .                                \label{eq:weighted}
\end{equation}
The two factors count the labels containing the site and the sites in such a label, and $e^{2r'_{j'}/\ell}\le C$. Removing summands to form $P_{j,X}$ only decreases~\eqref{eq:localnorm}. Hence $\mathfrak J_\ell\le C_1+\beta_R\sum_{j'\le j}\theta_{j'}\le C_1+C\beta_R^2/n\le\mathfrak J$, by the choice of $R_\sharp$. Thus Lemmas~\ref{lem:corrected-direction} and~\ref{lem:ext-cut} apply at stage $j$.

It remains to derive $(\mathrm I_{j+1})$ for $j\le k-1$. At $j=0$, Lemma~\ref{lem:corrected-direction}\ref{it:appc-zero} gives $\norm{\bar v_{0,X}-o_X}\le C_k\norm{E_{0,X}}\le Cn^{-1}(1+L)^d$, and integrating over an interval of length at most $1/n$ gives $\theta_1\le n^{-2}\beta_R$. For $j\ge1$ we compare $\bar v_{j,X}$ and $\bar v_{j-1,X}$ on the larger of their two cuts, $B_{r'_{j+1}}(X)$. Lemma~\ref{lem:ext-cut} at stage $j-1$, applied to the Hamiltonian $(P_{j-1,X})_{B_{r'_{j+1}}(X)}$ with the ball $B_{r'_j}(X)$, gives
\[
 \norm{\bar v_{j-1,X}-v_k\big((P_{j-1,X})_{B_{r'_{j+1}}(X)},E_{j-1,X},o_X,b_X\big)}\le C_{k,\kappa}R^{-\kappa}.
\]
On the common cut, the restricted $P$'s and the $E$'s differ only by the corrections $H_{j,X'}$ with labels in $B_{r'_{j+1}}(X)$, of total norm at most $C(1+r'_{j+1})^d\theta_j$. The bound~\eqref{eq:directionlip} therefore gives $\norm{\bar v_{j,X}-\bar v_{j-1,X}}\le\beta_R\theta_j+C_{k,\kappa}R^{-\kappa}$. Integrating over an interval of length at most $1/n$, we obtain
\begin{align}
 \theta_{j+1}&\le n^{-1}\big(\beta_R\theta_j+C_{k,\kappa}R^{-\kappa}\big)\quad(1\le j\le k-1),&
 \norm{E_{j,X}}&\le Cn^{-1}(1+L)^d+\beta_R\sum_{j'\le j}\theta_{j'} .       \label{eq:increments}
\end{align}
Combined with $(\mathrm I_j)$ and $\beta_R/n\le1$, the first bound gives $(\mathrm I_{j+1})$, after enlarging $C$. By induction, $(\mathrm I_k)$ holds, and the lemmas apply at every stage $j\le k$.

\proofstep{The derivative}
Fix $s\in[s_q,s_{q+1}]$ and write $\mathsf D=\mathsf D_i(s)$, $Q=Q(s)$ and $z=\mathsf D\Omega_Q$. Since $\partial_s\mathsf U_s=(\sum_X\mathsf J_X(s))\mathsf U_s$, we have $\partial_s\mathsf D_i(s)=[\sum_X\mathsf J_X(s),\mathsf D_i(s)]$. Together with $\dot Q=\sum_{X\in\mathcal J}\bar v_{k-1,X}$ and~\eqref{eq:appc-pprime}, this gives
\[
 \frac{d}{ds}p_{\mathsf D_i(s)}(Q(s))=\sum_X\langle\Omega_Q|[\mathsf J_X(s),\mathsf D]|\Omega_Q\rangle+\sum_{X\in\mathcal J}p'_{\mathsf D}(Q;\bar v_{k-1,X}) .
\]
We treat the active supports outside $\mathcal J_c$, the central supports, and the remaining commutators in turn.

Let $X\in\mathcal J\setminus\mathcal J_c$, so that $\dist(i,X)>\rho_q/2\ge R/8$. Write $P=P_{k,X}$ and $E=E_{k,X}$, so that $Q=P+E$, and let $v_X=v_k(P,E,o_X,b_X)$ be the direction in the full volume. The argument for $(\mathrm I_{j+1})$ with $j=k$ gives $\norm{\bar v_{k,X}-\bar v_{k-1,X}}\le\beta_R\theta_k+C_{k,\kappa}R^{-\kappa}$, and Lemma~\ref{lem:ext-cut} at stage $k$ gives $\norm{\bar v_{k,X}-v_X}\le C_{k,\kappa}R^{-\kappa}$. By $(\mathrm I_k)$,
\[
 \norm{\bar v_{k-1,X}-v_X}\le C\big[(\beta_R/n)^{k+1}+R^{-\kappa}\big].
\]
Since $|p'_{\mathsf D}(Q;v)|\le2\norm v$, it remains to bound $p'_{\mathsf D}(Q;v_X)$. Lemma~\ref{lem:score-correct}\ref{it:appc-correct} gives
\[
 |p'_{\mathsf D}(Q;v_X)|\le C_k\big(|p'_{\mathsf D}(P;o_X)|+|\Tr(\sigma_Po_X)-b_X|+\norm E^{k+1}+\delta\big).
\]
The summands of $P-K_s$ have labels not meeting $X^{(2L)}$, so Lemma~\ref{lem:protected} bounds the first two terms by $CR^{-\kappa}$. By the second bound in~\eqref{eq:increments} and $(\mathrm I_k)$, $\norm E\le C_k\beta_R/n$. For $\delta$, Lemma~\ref{lem:ext-cut} shows that each matrix in the definition of $\delta$ lies within $CR^{-\kappa}$ of its cut version, which is supported in $B_{r'_{k+1}}(X)$. This ball has distance at least $R/8-r'_{k+1}-a\ge R/16$ from $i$. Lemma~\ref{lem:general-flow} gives an approximant of $\mathsf D_i(s)$ on $B(i,R/32)$ with error $Ce^{-cR^\nu}$, and this approximant commutes with left and right multiplication by the cut versions. Hence $\delta\le CR^{-\kappa}$. Altogether,
\begin{equation}
 |p'_{\mathsf D_i(s)}(Q;\bar v_{k-1,X})|
         \le C_{k,\kappa}\big[(\beta_R/n)^{k+1}+R^{-\kappa}\big]\qquad(X\in\mathcal J\setminus\mathcal J_c).            \label{eq:far}
\end{equation}

Let $X\in\mathcal J_c$. Then $\bar v_{k-1,X}=o_X$ and $\dist(X,\supp(Q-K_s))\ge R/8$, by the geometry of the labels. By~\eqref{eq:appc-split} with $H=Q$, $v=o_X$ and $\mathsf J=\mathsf J_X(s)$, the contribution of $X$ is
\[
 \langle\Omega_Q|[\mathsf J_X(s),\mathsf D]|\Omega_Q\rangle+p'_{\mathsf D}(Q;o_X)
   =2\operatorname{Re}\langle z|\mathsf D\big(\mathsf S^Q(o_X)-\mathsf J_X(s)\big)|\Omega_Q\rangle ,
\]
which is at most $Ce^{-c(R/8)^\nu}$ by Lemma~\ref{lem:distant-source}, applied with $F=Q-K_s$ and $r=R/8$.

The remaining commutators are those with $X\notin\mathcal J_c$; for these, $\dist(i,X)>\rho_q/2\ge R/8$. As in the proof of Lemma~\ref{lem:protected}, $\norm{[\mathsf J_X(s),\mathsf D]}\le C\norm{o_X}e^{-c\dist(i,X)^\nu}$. By~\eqref{eq:general-path-bounds}, the sum of these bounds over $X\notin\mathcal J_c$ is at most $C\sum_{r\ge R/8-a}(1+r)^{d-1}e^{-cr^\nu}\le Ce^{-c'R^\nu}$.

Finally, every active support meets $B(i,R)$, so $|\mathcal J|\le CR^d$. Adding the three contributions, and absorbing the stretched-exponential terms into $R^{d-\kappa}$, proves~\eqref{eq:appc-deriv}.

\proofstep{Integration}
The interval $[s_q,s_{q+1}]$ has length $\tau/n\le1/n$. By~\eqref{eq:appc-endpoints}, $Q(s_q)=K_{s_q}+F'$ with a Hermitian $F'$ supported outside $B(i,\rho_q)$, so $p_{\mathsf D_i(s_q)}(Q(s_q))\le a_{s_q}(\rho_q)^2$. Integrating~\eqref{eq:appc-deriv} therefore gives
\[
 \norm{\mathsf D_i(s_{q+1})\Omega_{K_{s_{q+1}}+F}}_2^2=p_{\mathsf D_i(s_{q+1})}(Q(s_{q+1}))\le a_{s_q}(\rho_q)^2+C_{k,\kappa}\,n^{-1}R^d\big[(\beta_R/n)^{k+1}+R^{-\kappa}\big].
\]
Taking the supremum over $\Lambda$, $i$ and $F$ with $\supp F\subseteq B(i,\rho_{q+1})^c$ proves~\eqref{eq:appc-step}.
\end{proof}

\begin{proof}[Proof of the second inequality of Lemma~\ref{lem:general-tilted}]
Let $R\ge R_\sharp$ and $\tau\in[0,1]$. Recall that $a_0(\rho_0)=0$ (Section~\ref{sec:ckg-gap}). Summing~\eqref{eq:appc-step} over $0\le q<n$ and using $s_n=\tau$, $\rho_n=R$ and $n\ge\sqrt R$ gives
\begin{equation}
 a_\tau(R)^2\le C_{k,\kappa}R^d
       \big[(CR^{-1/2}\beta_R)^{k+1}+R^{-\kappa}\big].            \label{eq:finaldefect}
\end{equation}
Since $\beta_R$ is bounded by a power of $u_R$, and $\kappa>d+2m+2$ and $(k+1)/2>d+2m+2$, the right side is at most $CR^{-2m-2}u_R^{C}\le C(1+R)^{-2m}$. Hence $a_\tau(R)\le C_m(1+R)^{-m}$ for all $R\ge R_\sharp$ and $\tau\in[0,1]$. Since $a_\tau(R)\le1$, adjusting $C_m$ covers $R<R_\sharp$. The constant $C_m$ depends only on $m$ and the hypotheses of Theorem~\ref{thm:general-slppl}, through $k$ and $\kappa$. This proves~\eqref{eq:appc-target}, which is the second inequality of Lemma~\ref{lem:general-tilted}.
\end{proof}

\section{Entropy transport along a general Gibbs path}\label{app:general-entropy}

This appendix proves Lemma~\ref{lem:sec5-entropy-locality} (Appendix~\ref{app:entropy-representation}), the product-state bound~\eqref{e:all-product-entropy} used at $s=0$ (Appendix~\ref{sec:appde-product}) and Lemma~\ref{lem:sec5-local-actions} (Appendix~\ref{app:local-comparison-proof}). The two lemmas together give the differential inequality~\eqref{eq:sec5-transport-goal}.

In Appendices~\ref{app:entropy-representation} and~\ref{app:local-comparison-proof}, $c,C>0$ denote constants that depend only on $d,q,a,b_{\rm path},M,\xi$, and also on $p$ when written $c_p,C_p$; their values may change between occurrences. Diameters in the maximum distance are integers. Hence~\eqref{eq:general-path-bounds} still holds with $\lfloor a\rfloor$ in place of $a$, and strong LPPL at diameter $a$ implies it at diameter $\lfloor a\rfloor$, so we may assume $a\in\mathbb N$.

\subsection{Local directions for differentiating the entropy}\label{app:entropy-representation}
We construct the two families of Lemma~\ref{lem:sec5-entropy-locality} from the regional updates of Section~\ref{sec:general-unitary}.

\paragraph{Hermitian Kraus matrices.}
Fix $s\in[0,1]$. We work in matrix coordinates (Section~\ref{sec:notation-hs}), write $\sigma=\sigma_s$, and let $\Omega=\sqrt\sigma$ represent $\Omega_s$. For a support $X$ and a scale $j\ge0$, recall from Section~\ref{sec:general-unitary} the regional channel $\mathcal F_j=e^{t_j\mathcal L_{B_j,s}}$, the Hermitian matrix $\Phi_j=[2\cosh(\ad_{K_s}/4)]^{-1}h_X^{(j)}$ and the heat operator $\mathsf T_j$, all built around $x_X$. When the support must be shown we write $\mathcal F_{X,j}$ and $\Phi_{X,j}$. The channel $\mathcal F_{X,j}$ is unital and satisfies KMS detailed balance with respect to $\sigma$, because each CKG site generator does. By the definition of $\mathsf G_{s,x}$ in Section~\ref{sec:setup-sampler}, $\mathsf T_j$ represents $\mathcal T_{X,j}=\mathcal W_\sigma\mathcal F_{X,j}\mathcal W_\sigma^{-1}$, which is self-adjoint for the Hilbert--Schmidt inner product.

Fix a Kraus representation $\mathcal F_{X,j}[A]=\sum_\alpha F_\alpha^*AF_\alpha$; everything below holds for every such choice. Put $A_\alpha=\sigma^{1/4}F_\alpha^*\sigma^{-1/4}$. For $\kappa=(\alpha,\epsilon)$ with $\epsilon\in\{1,2\}$ define
\begin{equation}\label{eq:appde-kraus}
 H_{X,j,(\alpha,1)}=\tfrac12(A_\alpha+A_\alpha^*),\qquad
 H_{X,j,(\alpha,2)}=\tfrac1{2i}(A_\alpha-A_\alpha^*),\qquad
 W_{X,j,\kappa}=\tfrac12[\Phi_{X,j},H_{X,j,\kappa}] .
\end{equation}
The matrices $H_{X,j,\kappa}$ are Hermitian and the $W_{X,j,\kappa}$ are anti-Hermitian; all depend on $s$. We call the $H_{X,j,\kappa}$ the Hermitian Kraus matrices of $\mathsf T_j$, since $\mathcal T_{X,j}[Y]=\sum_\kappa H_{X,j,\kappa}YH_{X,j,\kappa}$ (see the proof of Lemma~\ref{lem:app-explicit-entropy}).

\paragraph{Weighted commutators and filters.}
For a matrix $V$ define the weighted commutator $\mathcal B_V$ and, for $t\in\R$, the filtered matrix $V(t)$ by
\[
 \mathcal B_V[Z]=(\sigma^{1/4}V\sigma^{-1/4})Z-Z(\sigma^{-1/4}V\sigma^{1/4}),\qquad
 V(t)=e^{-itK_s/2}\bigl(V+\tfrac14[K_s,[K_s,V]]\bigr)e^{itK_s/2}.
\]
Since $\frac12\log\sigma_s=-\frac12K_s$ up to a multiple of $I$, this is the filter of~\cite[Eq.~(C.27)]{CDL2026}. For a list $\mathbf V=(V_\kappa)_\kappa$ write $\mathbf V(t)=(V_\kappa(t))_\kappa$ and $\mathcal B_{\mathbf V}[Z]=(\mathcal B_{V_\kappa}[Z])_\kappa$, with output norm $\|(Z_\kappa)_\kappa\|^2=\sum_\kappa\|Z_\kappa\|_2^2$. Set $\mathbf H_{X,j}=(H_{X,j,\kappa})_\kappa$ and $\mathbf W_{X,j}=(W_{X,j,\kappa})_\kappa$. For fixed $(j,t,u)$, the two families, with members localized around $x_X$, are
\[
 (\mathcal B_{\mathbf H_j(t)})_{s,X}=\mathcal B_{\mathbf H_{X,j}(t)},\qquad
 (\mathcal B_{\mathbf W_j(u)})_{s,X}=\mathcal B_{\mathbf W_{X,j}(u)} .
\]
Finally, for an integer $n\ge1$ let
\[
 d\mathfrak m_n(t,u)=c_n(1+t^2)^{-n}(1+u^2)^{-n}\,dt\,du,
\]
where $c_n$ is the constant $C_N$, with $N=n$, in the Fourier bound~\cite[Eq.~(C.28)]{CDL2026}; this measure is denoted $\varpi_N$ there. The derivation of~\cite[Eq.~(C.28)]{CDL2026}, stated there for integers $N$ above a fixed threshold, uses only the bounds of~\cite[Lemma~C.4]{CDL2026} and applies verbatim to every integer $N\ge1$.

Recall from Section~\ref{sec:comparison-mlsi} that $Y_s=\mathsf U_sY_0$ for a Hermitian $Y_0$ with $\Tr Y_0^2=1$. By Lemma~\ref{lem:general-flow}, $Y_s$ is Hermitian, and $\Tr Y_s^2=1$ by unitarity.

\begin{lemma}[Explicit representation of the entropy differential]\label{lem:app-explicit-entropy}
Fix $p>d+2$, and let $n=\lfloor p\rfloor+d+3$ be the least integer with $n>p+d+2$. For every $s\in[0,1]$ and every $Y_s$ as above,
\begin{equation}\label{eq:sec5-pair-bound}
 \Bigl|\frac{d}{ds}D(Y_s^2\Vert\sigma_s)\Bigr|
 \le\sum_X\sum_{j\ge0}\sum_\kappa\int_{\mathbb R^2}\big\|\mathcal B_{W_{X,j,\kappa}(u)}[Y_s]\big\|_2\,\big\|\mathcal B_{H_{X,j,\kappa}(t)}[Y_s]\big\|_2\,d\mathfrak m_n(t,u).
\end{equation}
Every weighted commutator annihilates the Gibbs vector: $\mathcal B_V[\sqrt{\sigma_s}]=0$ for every matrix $V$. Moreover,
\begin{equation}\label{eq:sec5-summable-tests}
 \sum_{j\ge0}\int_{\mathbb R^2} M_p(\mathcal B_{\mathbf H_j(t)})\,M_p(\mathcal B_{\mathbf W_j(u)})\,d\mathfrak m_n(t,u)\le C'_p ,
\end{equation}
where $C'_p$ depends only on $p,d,q,a,b_{\rm path},M,\xi$. In particular, $C'_p$ is independent of the volume and of the choice of Kraus representations.
\end{lemma}

\begin{proof}
Fix $s$ and write $K=K_s$.

\proofstep{Representation of the derivative.}
For a Hermitian $Y$ and a positive definite $\Omega'$ put
\[
 \mathfrak D(Y,\Omega')=\Tr f(Y)-\Tr\bigl(Y^2\log\Omega'^2\bigr),\qquad f(y)=y^2\log y^2 ,
\]
so that $D(Y_s^2\Vert\sigma_s)=\mathfrak D(Y_s,\Omega_s)$. Since $f\in C^1(\R)$, the trace function $Y\mapsto\Tr f(Y)$ is continuously differentiable on Hermitian matrices, with derivative $\dot Y\mapsto\Tr(f'(Y)\dot Y)$. The map $\Omega'\mapsto\log\Omega'^2$ is smooth on positive definite matrices, so $\mathfrak D$ is $C^1$. Let $\mathcal J$ denote the matrix form of $\sum_X\mathsf J_X(s)$. By~\eqref{eq:general-channel-generator} and $\mathsf U_s\Omega_0=\Omega_s$, $\partial_sY_s=\mathcal JY_s$ and $\partial_s\Omega_s=\mathcal J\Omega_s$. The chain rule therefore gives
\[
 \frac{d}{ds}D(Y_s^2\Vert\sigma_s)=d\mathfrak D_{(Y_s,\Omega_s)}\bigl(\mathcal JY_s,\mathcal J\Omega_s\bigr).
\]

In matrix coordinates, $\mathsf L_{B_X}-\mathsf R_{B_X}$ acts by $Z\mapsto[B_X,Z]$, $\mathsf M_j$ by $\mathcal M_{X,j}[Z]=\frac12(\Phi_{X,j}Z+Z\Phi_{X,j})$, and $\mathsf T_j$ by $\mathcal T_{X,j}$. Since $\sum_XB_X=w(\ad_K)\partial_sK$,
\[
 \mathcal J=\bigl[w(\ad_K)\partial_sK,\,\cdot\,\bigr]+\sum_X\sum_{j\ge0}[\mathcal T_{X,j},\mathcal M_{X,j}],
\]
where the series over $j$ converges in operator norm by Lemma~\ref{lem:general-iterated-remainder}. The matrix $w(\ad_K)\partial_sK$ is anti-Hermitian because $w$ is real and odd. Hence the first term generates the conjugation of both $Y$ and $\Omega'$ by the same unitary. Since $\mathfrak D$ is invariant under such conjugations, this term contributes nothing. The differential $d\mathfrak D_{(Y_s,\Omega_s)}$ is linear and continuous, so
\[
 \frac{d}{ds}D(Y_s^2\Vert\sigma_s)=\sum_X\sum_{j\ge0}d\mathfrak D_{(Y_s,\Omega_s)}\bigl([\mathcal T_{X,j},\mathcal M_{X,j}]Y_s,\,[\mathcal T_{X,j},\mathcal M_{X,j}]\Omega_s\bigr).
\]

Fix $(X,j)$ and suppress it from the notation. By construction,
\[
 \mathcal T[Y]=\sigma^{1/4}\mathcal F\bigl[\sigma^{-1/4}Y\sigma^{-1/4}\bigr]\sigma^{1/4}=\sum_\alpha A_\alpha YA_\alpha^* .
\]
Since $\mathcal T$ is self-adjoint, it also equals its adjoint $Y\mapsto\sum_\alpha A_\alpha^*YA_\alpha$, and hence the average of the two expressions. Writing $A_\alpha=H_{(\alpha,1)}+iH_{(\alpha,2)}$ with the Hermitian matrices of~\eqref{eq:appde-kraus}, we get
\[
 \tfrac12\bigl(A_\alpha YA_\alpha^*+A_\alpha^*YA_\alpha\bigr)=H_{(\alpha,1)}YH_{(\alpha,1)}+H_{(\alpha,2)}YH_{(\alpha,2)},
\]
and hence $\mathcal T[Y]=\sum_\kappa H_\kappa YH_\kappa$. A direct commutator calculation then gives
\begin{equation}
 [\mathcal T,\mathcal M](Y)=
       \sum_\kappa(H_\kappa YW_\kappa-W_\kappa YH_\kappa),\qquad W_\kappa=\tfrac12[\Phi,H_\kappa] .
                                                            \label{e:heat-entropy-pairs}
\end{equation}

We use the following identity of Chen, Ding and Lu~\cite[Lemma~C.3 and Appendix~C.2, Eqs.~(C.27)--(C.29)]{CDL2026}. Let $Y$ be a Hermitian matrix with spectral projections $\Pi_\lambda$, let $V$ be Hermitian and $W$ anti-Hermitian, and consider the directions $\dot Y=VYW-WYV$ and $\dot\Omega=V\Omega W-W\Omega V$, which are Hermitian. By the chain rule, together with $\Tr(Y\dot Y)=0$, the derivative $d\mathfrak D_{(Y,\Omega)}(\dot Y,\dot\Omega)$ equals the quantity $\delta_{V,W}(Y)$ of~\cite[Eq.~(C.12)]{CDL2026}, which is defined there for every Hermitian $Y$. Then
\begin{equation}\label{eq:cdl-identity}
 d\mathfrak D_{(Y,\Omega)}(\dot Y,\dot\Omega)=\int_{\mathbb R^2}\Tr\!\Big[\mathcal B_{W(u)}[Y]\,\mathcal K_{t,u,Y}\big[\mathcal B_{V(t)}[Y]\big]\Big]\,d\mathfrak m_n(t,u),\qquad
 \mathcal K_{t,u,Y}[A]=\sum_{\lambda,\mu}\vartheta_{t,u}(\lambda,\mu)\,\Pi_\lambda A\Pi_\mu .
\end{equation}
Here $\vartheta_{t,u}$ is the Fourier transform of the factorized logarithmic kernel of~\cite[Lemma~C.4]{CDL2026}, weighted as in~\cite[Eq.~(C.26)]{CDL2026}, divided by the density of $\mathfrak m_n$. The Fourier bound~\cite[Eq.~(C.28)]{CDL2026} gives $|\vartheta_{t,u}|\le1$. By~\cite[Lemma~C.3(i)]{CDL2026} the identity holds for every Hermitian $Y$, invertible or not: zero eigenvalues are covered by the values of the kernel of~\cite[Lemma~C.4]{CDL2026} at zero arguments, and $y\mapsto y^2\log y^2$ is $C^1$.

The kernel $\vartheta_{t,u}$ does not depend on $V$ or $W$. Hence each $\mathcal K_{t,u,Y}$ is a Schur multiplier in an eigenbasis of $Y$ with entries of modulus at most one, and in particular a Hilbert--Schmidt contraction.

Each $H_\kappa$ is individually quasi-local, but summing individual bounds over $\kappa$ would count Kraus operators; the column bounds below avoid this.

Each summand of~\eqref{e:heat-entropy-pairs} has the form of $\dot Y$ in~\eqref{eq:cdl-identity}, with $(V,W)=(H_\kappa,W_\kappa)$. Summing~\eqref{eq:cdl-identity} over $\kappa$ and then over $X$ and $j$ in the preceding expansion of the derivative gives
\begin{equation}\label{eq:sec5-pair-identity}
 \frac{d}{ds}D(Y_s^2\Vert\sigma_s)
 =\sum_X\sum_{j\ge0}\sum_\kappa\int_{\mathbb R^2}\Tr\!\left[\mathcal B_{W_{X,j,\kappa}(u)}[Y_s]\,\mathcal K_{t,u,Y_s}\!\left[\mathcal B_{H_{X,j,\kappa}(t)}[Y_s]\right]\right]d\mathfrak m_n(t,u).
\end{equation}
The sums and the integral converge absolutely. Indeed, by the Cauchy--Schwarz inequality over $\kappa$, the $(X,j)$ term is bounded by $\int\|\mathcal B_{\mathbf W_{X,j}(u)}\|\,\|\mathcal B_{\mathbf H_{X,j}(t)}\|\,d\mathfrak m_n$. Since $\|\mathcal B_{\mathbf V}\|\le\|\mathcal B_{\mathbf V}\|_{p,x_X}$, the bound~\eqref{eq:sec5-summable-tests}, proved below, bounds the total by $C'_p$ times the number of supports. Since $|\Tr(A\mathcal K[B])|\le\|A\|_2\|B\|_2$ for a Hilbert--Schmidt contraction $\mathcal K$,~\eqref{eq:sec5-pair-identity} implies~\eqref{eq:sec5-pair-bound}. Finally, both terms in $\mathcal B_V[\Omega]$ equal $\sigma^{1/4}V\sigma^{1/4}$, so $\mathcal B_V[\sqrt{\sigma_s}]=0$ for every $V$.

\proofstep{Cut estimates at a fixed scale.}
Fix $X$ and $j$, suppress them again, and write $h=h_X^{(j)}$. Since $\|h_X\|\le b_{\rm path}$ by~\eqref{eq:general-path-bounds}, Lemma~\ref{lem:general-iterated-remainder} gives
\[
 \|h\|\le\delta_j,\qquad \delta_0=C,\quad \delta_j=C(1+j)e^{-cR_{j-1}}\ \ (j\ge1).
\]
By the retained-scale cut estimates~\eqref{eq:retained-cut} in the proof of Lemma~\ref{lem:general-flow}, for $r\ge\ell_j=\lceil C_\ell(1+R_j)^{2d}\rceil$ the observable $h$ has an approximant supported on $X^{(r)}$ with error at most $C\|h_X\|e^{-c'r}$, and $\mathcal F$ has a unital channel approximation acting on $X^{(r)}$ with completely bounded error at most $Ce^{-c'r}$; here $c'=\mu/4$ is the smaller of the two rates in~\eqref{eq:retained-cut}. Since $X\subseteq B(x_X,a)$, we have $X^{(r-a)}\subseteq B(x_X,r)$. Absorbing $e^{c'a}$ into $C$, we obtain for every $r\ge\ell_j+a$:
\begin{enumerate}[label=(\alph*)]
\item\label{it:appde-cut-h} a matrix $h^{(r)}$ supported on $B(x_X,r)$ with $\|h-h^{(r)}\|\le Ce^{-c'r}$;
\item\label{it:appde-cut-F} a unital channel $\mathcal F^{(r)}$ acting on $B(x_X,r)$ with $\|\mathcal F-\mathcal F^{(r)}\|_{\rm cb}\le Ce^{-c'r}$.
\end{enumerate}

For a matrix $V$ write $V^{\rm L}=\sigma^{1/4}V\sigma^{-1/4}$. If $V$ is Hermitian, then $\sigma^{-1/4}V\sigma^{1/4}=(V^{\rm L})^*$; if $V$ is anti-Hermitian, it equals $-(V^{\rm L})^*$. Thus
\[
 \mathcal B_{H_\kappa}[Z]=H_\kappa^{\rm L}Z-Z(H_\kappa^{\rm L})^*,\qquad
 \mathcal B_{W_\kappa}[Z]=W_\kappa^{\rm L}Z+Z(W_\kappa^{\rm L})^* .
\]
For a list $\mathbf G=(G_\kappa)_\kappa$ let $\|\mathbf G\|_{\rm col}=\|\sum_\kappa G_\kappa^*G_\kappa\|^{1/2}$ be the operator norm of the column $(G_\kappa)_\kappa$. Summing Hilbert--Schmidt squares gives
\[
 \sum_\kappa\|G_\kappa Z\|_2^2=\Tr\Bigl(Z^*\sum_\kappa G_\kappa^*G_\kappa\,Z\Bigr)\le\|\mathbf G\|_{\rm col}^2\|Z\|_2^2,\qquad
 \sum_\kappa\|ZG_\kappa^*\|_2^2=\Tr\Bigl(Z^*Z\sum_\kappa G_\kappa^*G_\kappa\Bigr)\le\|\mathbf G\|_{\rm col}^2\|Z\|_2^2 .
\]
Hence a map $Z\mapsto(G_\kappa Z\mp ZG_\kappa^*)_\kappa$ has norm at most $2\|\mathbf G\|_{\rm col}$, and it is supported on every set that supports all the $G_\kappa$. In particular $\|\mathcal B_{\mathbf H}\|\le2\|\mathbf H^{\rm L}\|_{\rm col}$ and $\|\mathcal B_{\mathbf W}\|\le2\|\mathbf W^{\rm L}\|_{\rm col}$, and the same bounds hold for differences of maps of this form.

\proofstep{Kraus columns.}
Set $\widetilde F_\alpha=\Omega F_\alpha^*\Omega^{-1}$. KMS detailed balance gives
\[
 \mathcal F[A]=\sigma^{-1/2}\mathcal F_*\bigl[\sigma^{1/2}A\sigma^{1/2}\bigr]\sigma^{-1/2}=\sum_\alpha\widetilde F_\alpha^*A\widetilde F_\alpha ,
\]
so the $\widetilde F_\alpha$ form another Kraus representation of $\mathcal F$. Since $\mathcal F$ is unital, $\sum_\alpha F_\alpha^*F_\alpha=\sum_\alpha\widetilde F_\alpha^*\widetilde F_\alpha=I$. By~\eqref{eq:appde-kraus},
\begin{equation}\label{eq:appde-HL}
 H_{(\alpha,1)}^{\rm L}=\tfrac12(\widetilde F_\alpha+F_\alpha),\qquad
 H_{(\alpha,2)}^{\rm L}=\tfrac1{2i}(\widetilde F_\alpha-F_\alpha),
\end{equation}
so $\sum_\kappa(H_\kappa^{\rm L})^*H_\kappa^{\rm L}=\frac12\sum_\alpha(\widetilde F_\alpha^*\widetilde F_\alpha+F_\alpha^*F_\alpha)=I$. Thus $\|\mathbf H^{\rm L}\|_{\rm col}=1$ and $\|\mathcal B_{\mathbf H}\|\le2$.

Next we localize the two columns. Let $r\ge\ell_j+a$ and let $U$ be a unitary acting on the complement of $B(x_X,r)$. Direct expansion using unitality gives
\begin{equation}
 \sum_\alpha [F_\alpha,U]^*[F_\alpha,U]
   =2I-U^*\mathcal F(U)-\mathcal F(U)^* U .
                                                            \label{e:heatkrauscolumn}
\end{equation}
Since the approximant $\mathcal F^{(r)}$ of~\ref{it:appde-cut-F} is unital and acts trivially on the complement of $B(x_X,r)$, we have $\mathcal F^{(r)}(U)=U$, and therefore $\|\mathcal F(U)-U\|\le Ce^{-c'r}$. The right side of~\eqref{e:heatkrauscolumn} equals $-U^*(\mathcal F(U)-U)-(\mathcal F(U)-U)^*U$, so its norm is at most $2Ce^{-c'r}$. Taking square roots,
\[
 \sup_U\big\|([F_\alpha,U])_\alpha\big\|_{\rm col}\le(2C)^{1/2}e^{-c'r/2}.
\]
Let $\mathbb E_r[A]=\int U^*AU\,dU$ be the average over the Haar measure of the unitary group on the complement of $B(x_X,r)$. Then $\mathbb E_r[A]$ is supported on $B(x_X,r)$, and $A-\mathbb E_r[A]=-\int U^*[A,U]\,dU$. Applying this identity to each entry of the column gives, since the column norm is convex and left multiplication by $U^*$ preserves it,
\[
 \big\|(F_\alpha-\mathbb E_r[F_\alpha])_\alpha\big\|_{\rm col}\le(2C)^{1/2}e^{-c'r/2}.
\]
The same argument applies to the Kraus representation $(\widetilde F_\alpha)_\alpha$. Put $H_\kappa^{{\rm L},r}=\mathbb E_r[H_\kappa^{\rm L}]$. Since $\mathbb E_r$ is linear,~\eqref{eq:appde-HL} and the computation after it apply to the differences, with $F_\alpha-\mathbb E_r[F_\alpha]$ and $\widetilde F_\alpha-\mathbb E_r[\widetilde F_\alpha]$ in place of $F_\alpha$ and $\widetilde F_\alpha$, so
\begin{equation}\label{eq:appde-H-cut}
 \|\mathbf H^{\rm L}-\mathbf H^{{\rm L},r}\|_{\rm col}\le(2C)^{1/2}e^{-c'r/2}\qquad(r\ge\ell_j+a).
\end{equation}

The map $Z\mapsto(H_\kappa^{{\rm L},r}Z-Z(H_\kappa^{{\rm L},r})^*)_\kappa$ is supported on $B(x_X,r)$ and differs from $\mathcal B_{\mathbf H}$ by at most $2(2C)^{1/2}e^{-c'r/2}$ in norm. In each volume it equals $\mathcal B_{\mathbf H}$ once $B(x_X,r)=\Lambda$. Let $r_0=\ell_j+a$. In the definition of $\|\cdot\|_{p,x_X}$ (Section~\ref{sec:comparison-mlsi}) use the approximant at radius $r_0$ as the first term and the differences of successive approximants for $r>r_0$. This gives
\[
 \|\mathcal B_{\mathbf H}\|_{p,x_X}\le(1+r_0)^p\bigl(2+Ce^{-c'r_0/2}\bigr)+C\sum_{r>r_0}(1+r)^pe^{-c'r/2}\le C_p(1+\ell_j)^p .
\]
For a list $\mathbf G$ let $\|\mathbf G\|_{p,x;{\rm col}}$ be defined as $\|\cdot\|_{p,x}$, with decompositions $\mathbf G=\sum_r\mathbf G_r$ whose entries are supported on $B(x,r)$ and with $\|\mathbf G_r\|_{\rm col}$ in place of the operator norm. The same decomposition of the column $\mathbf H^{\rm L}$ gives $\|\mathbf H^{\rm L}\|_{p,x_X;{\rm col}}\le C_p(1+\ell_j)^p$.

\proofstep{The matrix $\Phi^{\rm L}$.}
For $\mathbf W$ we need $\Phi^{\rm L}=\sigma^{1/4}\Phi\sigma^{-1/4}$. Since $\sigma^{1/4}A\sigma^{-1/4}=e^{-\ad_K/4}A$ and $e^{-x}/(2\cosh x)=\frac12(1-\tanh x)$, we have $\Phi^{\rm L}=\frac12h-\frac12\tanh(\ad_K/4)h$. Thus $2\Phi=\operatorname{sech}(\ad_K/4)h$ is the matrix $f_{s,Z}$ of~\cite[Lemma~C.6]{CDL2026}, with $sH$ there replaced by $K$ and $X_{s,Z}$ by $h$, and $2\Phi^{\rm L}$ is its Gibbs conjugate $\sigma_s^{1/4}f_{s,Z}\sigma_s^{-1/4}$. The proof of that lemma uses only the sine representation of $\tanh$ and the bounds~\cite[Eqs.~(B.15) and~(C.25)]{CDL2026} for a finite-range Hamiltonian. The results of~\cite{CDL2026} used in this subsection are stated with the balls of the lattice $\Z^d$; their proofs use only $|B(x,r)|\le C(1+r)^d$ and therefore apply to the balls of the maximum distance used here. By~\eqref{eq:general-path-bounds}, $K$ has range at most $a$ and local strength at most $b_{\rm path}$, so the lemma gives, for every $p\ge0$,
\begin{equation}\label{eq:appde-phiL-norm}
 \|\Phi^{\rm L}\|_{p,x_X}\le C_p\|h\|_{p+2d+2,x_X}.
\end{equation}
To bound the right side, decompose $h=h^{(r_0)}+\sum_{r>r_0}(h^{(r)}-h^{(r-1)})$ with the approximants of~\ref{it:appde-cut-h} and $r_0=\ell_j+a$, taking $h^{(r)}=h$ once $B(x_X,r)=\Lambda$. The shells have norms at most $2Ce^{-c'(r-1)}$, and $\|h^{(r_0)}\|\le\delta_j+Ce^{-c'r_0}$, so for every $p'\ge0$
\[
 \|h\|_{p',x_X}\le(1+r_0)^{p'}\bigl(\delta_j+Ce^{-c'r_0}\bigr)+C\sum_{r>r_0}(1+r)^{p'}e^{-c'r}\le C_{p'}(1+\ell_j)^{p'}\bigl(\delta_j+e^{-c'\ell_j}\bigr).
\]

\proofstep{Centered norms at a fixed scale.}
Since $\sigma^{1/4}[\Phi,H_\kappa]\sigma^{-1/4}=[\Phi^{\rm L},H_\kappa^{\rm L}]$, we have $W_\kappa^{\rm L}=\frac12[\Phi^{\rm L},H_\kappa^{\rm L}]$. Take decompositions $\Phi^{\rm L}=\sum_r\Phi_r$ and $\mathbf H^{\rm L}=\sum_{r'}\mathbf H_{r'}$ as in the definitions of $\|\cdot\|_{p,x_X}$ and $\|\cdot\|_{p,x_X;{\rm col}}$. Left or right multiplication of every entry of a column by a matrix $G$ multiplies its column norm by at most $\|G\|$. Hence the column $\frac12([\Phi_r,(\mathbf H_{r'})_\kappa])_\kappa$ has column norm at most $\|\Phi_r\|\,\|\mathbf H_{r'}\|_{\rm col}$, and its entries are supported on $B(x_X,\max\{r,r'\})$. As in the product bound~\cite[Eq.~(B.17)]{CDL2026}, $(1+\max\{r,r'\})^p\le(1+r)^p(1+r')^p$ gives $\|\mathbf W^{\rm L}\|_{p,x_X;{\rm col}}\le\|\Phi^{\rm L}\|_{p,x_X}\|\mathbf H^{\rm L}\|_{p,x_X;{\rm col}}$. Applying the column bound for maps $Z\mapsto(G_\kappa Z\mp ZG_\kappa^*)_\kappa$ to each term of a decomposition of $\mathbf W^{\rm L}$ gives $\|\mathcal B_{\mathbf W}\|_{p,x_X}\le2\|\mathbf W^{\rm L}\|_{p,x_X;{\rm col}}$. By~\eqref{eq:appde-phiL-norm}, the bound on $\|h\|_{p',x_X}$ with $p'=p+2d+2$, and the bound on $\|\mathbf H^{\rm L}\|_{p,x_X;{\rm col}}$,
\begin{equation}\label{eq:appde-W-norm}
 \|\mathcal B_{\mathbf W}\|_{p,x_X}\le2\|\Phi^{\rm L}\|_{p,x_X}\|\mathbf H^{\rm L}\|_{p,x_X;{\rm col}}\le C_p(1+\ell_j)^{2p+2d+2}\bigl(\delta_j+e^{-c'\ell_j}\bigr).
\end{equation}
Set $\gamma=\min\{c,c'\}$, $\delta'_0=C$ and $\delta'_j=C(1+j)e^{-\gamma R_{j-1}}$ for $j\ge1$. Then $\delta_j+e^{-c'\ell_j}\le\delta'_j$, since $\ell_j\ge R_{j-1}$ for $j\ge1$. Hence~\eqref{eq:appde-W-norm} gives the second bound in
\begin{equation}
 \|\mathcal B_{\mathbf H_{X,j}}\|_{p,x_X}\le C_p(1+\ell_j)^{2p+2d+2},\qquad
 \|\mathcal B_{\mathbf W_{X,j}}\|_{p,x_X}\le C_p(1+\ell_j)^{2p+2d+2}\,\delta'_j .
 \label{e:heat-entropy-weights}
\end{equation}
The first bound was proved above.

\proofstep{Filtered maps.}
It remains to control the filtered lists $\mathbf V(t)$, uniformly in the Kraus index. For every list $\mathbf V$, every site $x$, every $t\in\R$ and every $p>0$,
\begin{equation}\label{eq:appde-filtered}
 \|\mathcal B_{\mathbf V(t)}\|_{p,x}\le C_p(1+|t|)^{p+d+2}\,\|\mathcal B_{\mathbf V}\|_{p+3d+2,x},
\end{equation}
with $C_p$ depending only on $p,d,a,b_{\rm path}$. For a single matrix $V$ this is~\cite[Eq.~(C.31)]{CDL2026} with $p_0=p$, since $V(t)$ is the filter $\widehat P_t$ of~\cite[Eq.~(C.27)]{CDL2026}. Its proof applies verbatim to lists, for the following reason. Since $K$ commutes with $\sigma$, the definition of $\mathcal B_V$ gives
\[
 \mathcal B_{[K,V]}=[\ad_K,\mathcal B_V],\qquad
 \mathcal B_{e^{i\tau K}Ve^{-i\tau K}}=e^{i\tau\ad_K}\mathcal B_V\,e^{-i\tau\ad_K}\qquad(\tau\in\R),
\]
as in~\cite[Eq.~(C.30)]{CDL2026}. Here $\ad_K$ acts on matrices by $Z\mapsto[K,Z]$ and on lists componentwise. Hence
\[
 \mathcal B_{\mathbf V(t)}=e^{-it\ad_K/2}\Bigl(\mathcal B_{\mathbf V}+\tfrac14\bigl[\ad_K,[\ad_K,\mathcal B_{\mathbf V}]\bigr]\Bigr)e^{it\ad_K/2}.
\]
On $\mathfrak h$, $\ad_K$ is represented by $\mathsf L_K-\mathsf R_K=\sum_Z(\mathsf L_{k_Z}-\mathsf R_{k_Z})$. This is a finite-range Hamiltonian on the doubled lattice with range $a$ and local strength at most $2b_{\rm path}$, and it acts trivially on the list index, which is an auxiliary output at $x$. Hence the evolution and commutator bounds~\cite[Eqs.~(B.15) and~(C.25)]{CDL2026} hold for $\ad_K$ and for maps with this auxiliary output, with constants depending only on $p,d,a,b_{\rm path}$. Inserting them into the last display, as in the proof of~\cite[Eq.~(C.31)]{CDL2026}, proves~\eqref{eq:appde-filtered}.

\proofstep{Summation over scales.}
At most $N_a=2^{(2a+1)^d}$ supports $X$ satisfy $x_X=x$, since each such $X$ contains $x$ and lies in $B(x,a)$. Hence $M_p(\mathsf R)\le N_a^{1/2}\sup_{s,X}\|\mathsf R_{s,X}\|_{p,x_X}$ for every family. By~\eqref{eq:appde-filtered}, and~\eqref{e:heat-entropy-weights} with $p+3d+2$ in place of $p$,
\[
 M_p(\mathcal B_{\mathbf H_j(t)})\,M_p(\mathcal B_{\mathbf W_j(u)})
 \le C_p(1+|t|)^{p+d+2}(1+|u|)^{p+d+2}(1+\ell_j)^{4p+16d+12}\,\delta'_j .
\]
Since $n>(p+d+3)/2$, the functions $(1+|t|)^{p+d+2}(1+t^2)^{-n}$ and $(1+|u|)^{p+d+2}(1+u^2)^{-n}$ are integrable. For the sum over $j$, the recursion $R_j=\lceil R_{j-1}^{2d+1}\rceil$ gives $\ell_j\le C(1+R_{j-1})^{2d(2d+1)}$ and $R_{j-1}\ge j-1$. Since $\delta'_j=C(1+j)e^{-\gamma R_{j-1}}$, every polynomial in $\ell_j$ is summable against $\delta'_j$; in particular $(1+\ell_j)^{4p+16d+12}\delta'_j\le C_p(1+j)e^{-\gamma(j-1)/2}$ for $j\ge1$. This proves~\eqref{eq:sec5-summable-tests}.
\end{proof}

\begin{proof}[Proof of Lemma~\ref{lem:sec5-entropy-locality}]
Fix $p>d+2$ and let $n=\lfloor p\rfloor+d+3$, as in Lemma~\ref{lem:app-explicit-entropy}. Take $\omega=(j,t,u)$, and let $\varpi$ be the product of counting measure in $j\ge0$ and $\mathfrak m_n$ in $(t,u)$. In vectorized coordinates take $\mathsf R_{s,X}(\omega)=\mathcal B_{\mathbf W_{X,j}(u)}$ and $\mathsf S_{s,X}(\omega)=\mathcal B_{\mathbf H_{X,j}(t)}$, each with the list index as auxiliary output at $x_X$. Since the output norm is the $\ell^2$ norm over $\kappa$, the Cauchy--Schwarz inequality over $\kappa$ and $X$ bounds the right side of~\eqref{eq:sec5-pair-bound} by
\[
 \int\Big(\sum_X\|\mathsf R_{s,X}(\omega)|Y_s\rangle\|_2^2\Big)^{1/2}\Big(\sum_X\|\mathsf S_{s,X}(\omega)|Y_s\rangle\|_2^2\Big)^{1/2}\,d\varpi(\omega).
\]
This is the inequality of Lemma~\ref{lem:sec5-entropy-locality}. Both families are quasi-local around $x_X$ by~\eqref{e:heat-entropy-weights} and~\eqref{eq:appde-filtered}, and~\eqref{eq:sec5-summable-tests} is the required integral bound. Annihilation, $\mathsf R_{s,X}(\omega)\Omega_s=\mathsf S_{s,X}(\omega)\Omega_s=0$, is the identity $\mathcal B_V[\sqrt{\sigma_s}]=0$ of Lemma~\ref{lem:app-explicit-entropy}.
\end{proof}

\subsection{The product reference}\label{sec:appde-product}
At $s=0$ the reference state is a product of on-site Gibbs states. The next lemma bounds the relative entropy with respect to such a state by the excitation count of Section~\ref{sec:ckg-gap}. Section~\ref{sec:comparison-mlsi} applies it with $b=b_{\rm path}$. Indeed, let $h_x=q^{1-|\Lambda|}\Tr_{\Lambda\setminus\{x\}}\sum_{X\ni x}k_X(0)$, an operator on site $x$, and note that $\|h_x\|\le b_{\rm path}$ by~\eqref{eq:general-path-bounds}, since the normalized partial trace is contractive. Write $K_0=\sum_xg_x$ with $g_x$ acting on site $x$. The normalized partial trace over $\Lambda\setminus\{x\}$ maps $K_0$ to $g_x$ plus a multiple of the identity, and maps each $k_X(0)$ with $x\notin X$ to a multiple of the identity. Hence $h_x-g_x$ is a multiple of the identity, and so is $K_0-\sum_xh_x$. Hence $\sigma_0$ is the product of the on-site Gibbs states of the $h_x$. In this subsection all constants depend only on $q$ and $b$.

\begin{lemma}[Entropy bound for a product reference]\label{lem:product-entropy}
Let $\sigma_0=\bigotimes_x\sigma_x$, where each $\sigma_x=e^{-k_x}/\Tr e^{-k_x}$ is the Gibbs state of a Hermitian on-site term $k_x$ with $\|k_x\|\le b$. Let $\mathsf N_0=\sum_x\mathsf n_x$ with $\mathsf n_x=\one-|\sqrt{\sigma_x}\rangle\langle\sqrt{\sigma_x}|$. Then for every Hermitian $Y$ with $\Tr Y^2=1$,
\begin{equation}\label{e:all-product-entropy}
 D(Y^2\Vert\sigma_0)\le C_{\rm prod}\langle Y|\mathsf N_0|Y\rangle ,
\end{equation}
where $C_{\rm prod}$ depends only on $q$ and $b$.
\end{lemma}

\begin{proof}
We adapt the argument of~\cite[Lemma~A.1]{CDL2026}, which treats the tracial reference by hypercontractivity of the product depolarizing semigroup (see also~\cite{King2014} for hypercontractivity of products of unital qubit semigroups). For the weighted reference we replace hypercontractivity by a $2$-to-$4$ bound for a damped and weighted map. Complex interpolation and differentiation at the Hilbert--Schmidt endpoint then give~\eqref{e:all-product-entropy}.

\proofstep{A product basis.}
At each site choose a Hilbert--Schmidt orthonormal basis $(E_{x,m})_{m=0}^{q^2-1}$ of Hermitian matrices with $E_{x,0}=\sqrt{\sigma_x}$, and put $A_{x,m}=\sigma_x^{-1/8}E_{x,m}\sigma_x^{-1/8}$. Then $A_{x,0}=\sigma_x^{1/4}$, so $\|A_{x,0}\|_4=1$ and $\Tr(A_{x,0}^3A_{x,m})=\Tr(\sqrt{\sigma_x}E_{x,m})=0$ for $m\ne0$. The eigenvalues of $\sigma_x$ are at least $e^{-2b}/q$, so for all $m$
\[
 \|A_{x,m}\|_4\le\|\sigma_x^{-1/8}\|^2\,\|E_{x,m}\|_2\le\varkappa:=(qe^{2b})^{1/4},
\]
and $\varkappa\ge1$. Every matrix $Y$ has an expansion $Y=\sum_{\mathbf m}y_{\mathbf m}\bigotimes_xE_{x,m_x}$ with $\sum_{\mathbf m}|y_{\mathbf m}|^2=\|Y\|_2^2$; the coefficients are real when $Y$ is Hermitian. Write $|\mathbf m|=\#\{x:m_x\ne0\}$. Since $\mathsf n_x$ removes the $E_{x,0}$ component at $x$, $\mathsf N_0$ multiplies $y_{\mathbf m}$ by $|\mathbf m|$.

\proofstep{A $2$-to-$4$ bound.}
Let $t_0=\log\bigl(3\varkappa\sqrt{q^2-1}\bigr)$ and $\eta=e^{-t_0}$. We claim that for every matrix $Y$,
\begin{equation}\label{eq:appde-two-four}
 \big\|\sigma_0^{-1/8}(e^{-t_0\mathsf N_0}Y)\sigma_0^{-1/8}\big\|_4\le\|Y\|_2 .
\end{equation}
Here $e^{-t_0\mathsf N_0}$ acts on matrix coordinates, so the matrix on the left is $W=\sum_{\mathbf m}y_{\mathbf m}\eta^{|\mathbf m|}\bigotimes_xA_{x,m_x}$. Expand $\|W\|_4^4=\Tr(W^*WW^*W)$ as a sum over four multi-indices. Since the $A_{x,m}$ are Hermitian, each trace factors over sites. A local trace with exactly one nonzero index vanishes by cyclicity and $\Tr(A_{x,0}^3A_{x,m})=0$. A local trace with $k\ge2$ nonzero indices has modulus at most $\varkappa^k$ by H\"older's inequality, and the local trace with no nonzero index equals $\Tr\sigma_x=1$.

To bound this expansion, let $(\zeta_x)_x$ be independent real random variables, each equal to $2$ with probability $1/3$ and to $-1$ otherwise. Then $\mathbb E\zeta_x=0$ and $\mathbb E\zeta_x^k\ge1$ for $k=2,3,4$. Consider
\[
 S=\sum_{\mathbf m}|y_{\mathbf m}|\prod_{x:\,m_x\ne0}\eta\varkappa\zeta_x .
\]
In the expansion of $\mathbb ES^4$, a site at which $k$ of the four indices are nonzero contributes the factor $(\eta\varkappa)^k\mathbb E\zeta_x^k$. This factor is $1$ for $k=0$, $0$ for $k=1$, and at least $(\eta\varkappa)^k$ for $k\ge2$. Comparing with the bounds on the local traces term by term gives $\|W\|_4^4\le\mathbb ES^4$.

It remains to show that $\mathbb ES^4\le\|Y\|_2^4$. The variable $S$ is obtained from the nonnegative array $(|y_{\mathbf m}|)$ by applying, at each site, the map $\tau_x$ that sends a real vector $(c_m)_{m=0}^{q^2-1}$ to the random variable $c_0+\eta\varkappa\zeta_x\sum_{m\ge1}c_m$. Each $\tau_x$ is a contraction from $\ell_2^{q^2}$ to $L_4$. Indeed, put $y_0=|c_0|$, $y_1=(\sum_{m\ge1}c_m^2)^{1/2}$ and $\epsilon=\eta\varkappa\sqrt{q^2-1}=1/3$, so that $|\eta\varkappa\sum_{m\ge1}c_m|\le\epsilon y_1$. Since $\mathbb E\zeta_x=0$,
\[
 \mathbb E(\tau_xc)^4\le y_0^4+6\epsilon^2\,\mathbb E\zeta_x^2\,y_0^2y_1^2+
          4\epsilon^3\,\mathbb E|\zeta_x|^3\,y_0y_1^3+\epsilon^4\,\mathbb E\zeta_x^4\,y_1^4
 \le(y_0^2+y_1^2)^2.
\]
The last inequality follows from $2y_0y_1^3\le y_0^2y_1^2+y_1^4$ and the values $\mathbb E\zeta_x^2=2$, $\mathbb E|\zeta_x|^3=10/3$ and $\mathbb E\zeta_x^4=6$ at $\epsilon=1/3$. We apply the maps $\tau_x$ one site at a time. At each step Minkowski's inequality $\|\sum_iG_i^2\|_{L_2}\le\sum_i\|G_i\|_{L_4}^2$ and the one-site bound show that the product map is a contraction from $\ell_2$ to $L_4$. Hence $\mathbb ES^4\le(\sum_{\mathbf m}|y_{\mathbf m}|^2)^2=\|Y\|_2^4$, which proves~\eqref{eq:appde-two-four}.

\proofstep{Interpolation.}
For $z$ in the strip $0\le\Re z\le1$ define $T_zY=\sigma_0^{-z/8}(e^{-zt_0\mathsf N_0}Y)\sigma_0^{-z/8}$. On the line $\Re z=0$, $T_z$ is a Hilbert--Schmidt isometry, since the imaginary powers of $\sigma_0$ and $e^{-i(\Im z)t_0\mathsf N_0}$ are unitary. On the line $\Re z=1$, $\|T_zY\|_4\le\|Y\|_2$ by~\eqref{eq:appde-two-four} applied to $e^{-i(\Im z)t_0\mathsf N_0}Y$, which need not be Hermitian. For $0\le\theta\le1$ let $1/\varrho(\theta)=1/2-\theta/4$. Stein's interpolation theorem for Schatten classes gives
\begin{equation}\label{eq:appde-interpolated}
 \|T_\theta Y\|_{\varrho(\theta)}\le\|Y\|_2\qquad(0\le\theta\le1).
\end{equation}

\proofstep{Differentiation at $\theta=0$.}
Let $Y$ be Hermitian and invertible with $\Tr Y^2=1$. Put $Y_\theta=T_\theta Y$, which is Hermitian, and $\psi(\theta)=\log\|Y_\theta\|_{\varrho(\theta)}$. By~\eqref{eq:appde-interpolated}, $\psi\le0$ on $[0,1]$, while $\psi(0)=\log\|Y\|_2=0$. Hence $\psi'(0)\le0$. We have $\varrho(0)=2$, $\varrho'(0)=1$ and $\partial_\theta Y_\theta|_{\theta=0}=-\frac18(Y\log\sigma_0+\log\sigma_0\,Y)-t_0\mathsf N_0Y$. Since $\Tr|Y|^2=1$, differentiating $\psi=\varrho^{-1}\log\Tr|Y_\theta|^{\varrho}$ gives
\[
 \psi'(0)=\tfrac12\Bigl[\Tr\bigl(Y^2\log|Y|\bigr)+2\Tr\bigl(Y\,\partial_\theta Y_\theta|_{\theta=0}\bigr)\Bigr]
 =\tfrac14\Tr(Y^2\log Y^2)-\tfrac14\Tr(Y^2\log\sigma_0)-t_0\langle Y|\mathsf N_0|Y\rangle .
\]
Since $\Tr Y^2=1$, the first two terms equal $\frac14D(Y^2\Vert\sigma_0)$. Thus $\psi'(0)\le0$ is~\eqref{e:all-product-entropy} with
\[
 C_{\rm prod}=4t_0=4\log\bigl(3\sqrt{q^2-1}\,(qe^{2b})^{1/4}\bigr).
\]
Both sides of~\eqref{e:all-product-entropy} are continuous in $Y$, since $\sigma_0$ is faithful, and invertible Hermitian matrices are dense. Hence~\eqref{e:all-product-entropy} holds for every Hermitian $Y$ with $\Tr Y^2=1$.
\end{proof}

\subsection{Proof of the local comparison}\label{app:local-comparison-proof}
\begin{proof}[Proof of Lemma~\ref{lem:sec5-local-actions}]
Fix $s$. Let $\mathfrak a_X$ be the auxiliary output space of $\mathsf R_{s,X}$, with $\mathfrak a_X=\C$ if there is none, so that $\mathsf R_{s,X}$ maps $\mathfrak h$ to $\mathfrak h\otimes\mathfrak a_X$. Put $\varphi=\mathsf U_s^*Y$ and $\mathsf A_X=(\mathsf U_s^*\otimes\one_{\mathfrak a_X})\mathsf R_{s,X}\mathsf U_s$. Then $\mathsf A_X\Omega_0=0$ and $\|\mathsf A_X\varphi\|_2=\|\mathsf R_{s,X}Y\|_2$. Since $\mathsf N_s=\mathsf U_s\mathsf N_0\mathsf U_s^*$, the first inequality in~\eqref{eq:sec5-local-actions} reduces to
\[
 \sum_X\|\mathsf A_X\varphi\|_2^2\le C_pM_p(\mathsf R)^2\langle\varphi|\mathsf N_0|\varphi\rangle .
\]
Write $m_X=\|\mathsf R_{s,X}\|_{p,x_X}$. Then $\|\mathsf A_X\|=\|\mathsf R_{s,X}\|\le m_X$ and $\sum_{X:x_X=x}m_X^2\le M_p(\mathsf R)^2$ for every $x$.

\proofstep{Rectangular maps.}
We first check that conjugation by $\mathsf U_s$ is quasi-local for maps with an auxiliary output. Regard $\C\oplus\mathfrak a_X$ as an additional factor at the site $x_X$, and embed a map $\mathsf T:\mathfrak h\to\mathfrak h\otimes\mathfrak a_X$ as the block operator $\hat{\mathsf T}=\left(\begin{smallmatrix}0&0\\ \mathsf T&0\end{smallmatrix}\right)$ on $\mathfrak h\otimes(\C\oplus\mathfrak a_X)$. Then $\|\hat{\mathsf T}\|=\|\mathsf T\|$, and $\hat{\mathsf T}$ is supported on the support of $\mathsf T$. The evolution $\mathsf U_s\otimes\one$ is generated by $\sum_X\mathsf J_X(s)\otimes\one$, which has the same local norms and supports as $\sum_X\mathsf J_X(s)$. Hence the Lieb--Robinson bound in the proof of Lemma~\ref{lem:general-flow} applies to it with the same constants, and $\mathsf U_s\otimes\one$ has the quasi-locality of Lemma~\ref{lem:general-flow}. The lower-left block of $(\mathsf U_s^*\otimes\one)\hat{\mathsf T}(\mathsf U_s\otimes\one)$ is $(\mathsf U_s^*\otimes\one_{\mathfrak a_X})\mathsf T\mathsf U_s$. Taking the lower-left block of an approximant increases neither its error nor its support. All estimates below are therefore independent of the output dimension.

\proofstep{Local approximation after conjugation.}
Fix $r\ge1$. Choose a decomposition $\mathsf R_{s,X}=\sum_{r'\ge0}\mathsf R_{r'}$ with $\operatorname{supp}\mathsf R_{r'}\subseteq B(x_X,r')$ and $\sum_{r'}(1+r')^p\|\mathsf R_{r'}\|\le2m_X$. Keep the terms with $r'\le\lfloor r/2\rfloor$. The retained operator is supported on $B(x_X,\lfloor r/2\rfloor)$ and has norm at most $2m_X$, while the discarded terms have total norm at most $2(1+\lfloor r/2\rfloor)^{-p}m_X$. Conjugate the retained operator by $\mathsf U_s$. The quasi-locality of $\mathsf U_s$ (Lemma~\ref{lem:general-flow}; Definition~\ref{def:quasi-locality} with $C_{|X|}\le C|X|$), extended to auxiliary outputs as above, gives an approximant $\mathsf A_X^{(r)}$ supported on $B(x_X,r)$. Here $|B(x_X,\lfloor r/2\rfloor)|\le C(1+r)^d$ bounds the size of the retained support, and the buffer has width at least $r/2$. With the stretched exponent $1/[2d(2d+1)]$ of Lemma~\ref{lem:general-flow},
\begin{equation}\label{eq:appde-conj-cut}
 \|\mathsf A_X-\mathsf A_X^{(r)}\|
 \le C m_X\big[(1+\lfloor r/2\rfloor)^{-p}+(1+r)^d e^{-c r^{1/[2d(2d+1)]}}\big]
 \le C_p m_X(1+r)^{-p}.
\end{equation}

\proofstep{Quasi-local norm after conjugation.}
Put $\tilde p=(p+d)/2$. Since $p>d+2$, both $p-\tilde p-1$ and $\tilde p-1-d$ equal $(p-d-2)/2>0$. Take the approximants $\mathsf A_X^{(r)}$ of~\eqref{eq:appde-conj-cut}, with $\mathsf A_X^{(r)}=\mathsf A_X$ once $B(x_X,r)=\Lambda$. Use $\mathsf A_X^{(1)}$ and the differences $\mathsf A_X^{(r)}-\mathsf A_X^{(r-1)}$, $r\ge2$, in the definition of $\|\cdot\|_{\tilde p,x_X}$. By~\eqref{eq:appde-conj-cut} and $\|\mathsf A_X\|\le m_X$, these have norms at most $C_pm_X$ and $C_pm_X(1+r)^{-p}$, respectively. Since $p-\tilde p>1$,
\[
 \|\mathsf A_X\|_{\tilde p,x_X}\le C_pm_X\Big(2^{\tilde p}+\sum_{r\ge2}(1+r)^{\tilde p-p}\Big)\le C_pm_X .
\]

\proofstep{Comparison at the product state.}
We apply~\cite[Lemma~D.6]{CDL2026} to $\mathsf A_X$, with center $x_X$ and with $\tilde p-1$ in place of its exponent $p$. Its proof uses only $\mathsf A_X\Omega_0=0$, the product form $\Omega_0=\bigotimes_z\omega_z$, the definition of $\|\cdot\|_{\tilde p,x_X}$ and the nested-projection bound~\cite[Lemma~D.1]{CDL2026}; the latter involves only $\mathsf A_X^*\mathsf A_X$, $\|\mathsf A_X\|$ and the norms $\|\mathsf A_XP\|$ for projections $P$. The proof therefore applies verbatim to our non-tracial product vector, with the projections $Q_w$ there replaced by $\mathsf n_w$, with balls in the maximum distance, and to maps with an auxiliary output at $x_X$. Its bound~\cite[Eq.~(D.25)]{CDL2026} gives
\[
 \mathsf A_X^*\mathsf A_X\le C_p\|\mathsf A_X\|_{\tilde p,x_X}^2\sum_w(1+\dist(x_X,w))^{-(\tilde p-1)}\,\mathsf n_w .
\]
We sum over $X$ and group the supports by their centers, as in the proof of~\cite[Eq.~(D.26)]{CDL2026}:
\begin{equation}\label{eq:appde-overlap}
 \sum_X\|\mathsf A_X\varphi\|_2^2
 \le C_p\sum_w\|\mathsf n_w\varphi\|_2^2\sum_x(1+\dist(x,w))^{-(\tilde p-1)}\sum_{X:\,x_X=x}m_X^2
 \le C_pM_p(\mathsf R)^2\langle\varphi|\mathsf N_0|\varphi\rangle .
\end{equation}
The last step uses $\sum_{X:x_X=x}m_X^2\le M_p(\mathsf R)^2$ and $\sup_w\sum_x(1+\dist(x,w))^{-(\tilde p-1)}\le C_p$, which holds because $\tilde p-1>d$. This proves the reduced inequality, and hence the first inequality in~\eqref{eq:sec5-local-actions} with $M=M_p(\mathsf R)$. The constant $C_p$ depends only on $p$, $d$ and the constants of Lemma~\ref{lem:general-flow}. The second inequality in~\eqref{eq:sec5-local-actions} follows from $\mathsf G_s\ge\lambda_*\mathsf N_s$ in~\eqref{eq:general-count-target}.
\end{proof}

\section{Strong LPPL for classical Hamiltonians}\label{sec:classical-reduction}

This appendix shows that, for classical Hamiltonians with finite-range interactions, strong LPPL is equivalent to the strong decay of correlations of Yin and Khemani~\cite{YK2026} (Lemma~\ref{lem:classical-sdoc-slppl}).

Throughout, $Q$ denotes a classical Hamiltonian: a Hermitian operator on $\mathcal H$ that is diagonal in the configuration basis $\{|z\rangle:z\in\{1,\ldots,q\}^\Lambda\}$. We write $Q(z)=\langle z|Q|z\rangle$ and $\pi(z)\propto e^{-Q(z)}$ for its Gibbs distribution, so that $\sigma_Q=\sum_z\pi(z)\,|z\rangle\langle z|$. For $A\subseteq\Lambda$, $\pi_A$ denotes the marginal of $\pi$ on the spins in $A$.

Strong decay of correlations measures how much fixing all spins beyond a buffer can change the marginal inside.

\begin{definition}[Strong decay of correlations {\cite[Definition~3]{YK2026}}]\label{def:classical-sdoc}
Fix a diameter $a\ge1$ and a nonincreasing function $f$. A family of classical Gibbs distributions satisfies $(a,f)$-SDOC if, in every volume, for every $A\subseteq\Lambda$ with $\diam(A)\le a$ and every $r\ge1$, the set $\Gamma_r=\{x\in\Lambda:\dist(x,A)\ge r\}$ satisfies
\[
 \max_{\eta\in\{1,\ldots,q\}^{\Gamma_r}}
 \sum_{z_A}\bigl|\pi(z_A\mid z_{\Gamma_r}=\eta)-\pi_A(z_A)\bigr|\le f(r).
\]
The decay is exponential if $f(r)=Me^{-r/\xi}$ with $M,\xi$ independent of the volume.
\end{definition}

\begin{lemma}[Equivalence of classical SDOC and strong LPPL]\label{lem:classical-sdoc-slppl}
Fix $a\ge1$, $R\ge1$ and $M,\xi>0$. Consider a family of classical Hamiltonians $Q=\sum_Zq_Z$, with each term $q_Z$ diagonal in the product basis, such that $\diam(Z)\le R$ whenever $q_Z\ne0$.
\begin{enumerate}
\item\label{it:appde-lppl-sdoc} If the family satisfies strong LPPL at observation diameter $a$ with constants $M,\xi$ (Definition~\ref{def:intro-slppl}), then it satisfies $(a,f)$-SDOC with $f(r)=Me^{-r/\xi}$.
\item\label{it:appde-sdoc-lppl} If the family satisfies $(a,f)$-SDOC with $f(r)=Me^{-r/\xi}$, then it satisfies strong LPPL at observation diameter $a$ with constants $\max\{Me^{R/\xi},2e^{(R+1)/\xi}\}$ and $\xi$.
\end{enumerate}
\end{lemma}

\begin{proof}
For~\ref{it:appde-lppl-sdoc}, fix $A$ with $\diam(A)\le a$, $r\ge1$ and a configuration $\eta$ on $\Gamma_r$. Add the diagonal penalty $F_t=t\sum_{x\in\Gamma_r}(I-|\eta_x\rangle\langle\eta_x|)$, which is supported in $\Gamma_r$. The state $\sigma_{Q+F_t}$ is diagonal, with weights proportional to $\pi(z)e^{-t\#\{x\in\Gamma_r:z_x\ne\eta_x\}}$. As $t\to\infty$, its marginal on $A$ converges to $\pi_A(\cdot\mid z_{\Gamma_r}=\eta)$. Strong LPPL bounds the $\ell^1$ distance between this marginal and $\pi_A$ by $Me^{-r/\xi}$, uniformly in $t$ and $\eta$. Letting $t\to\infty$ gives SDOC with $f(r)=Me^{-r/\xi}$.

For~\ref{it:appde-sdoc-lppl}, fix $A$ with $\diam(A)\le a$ and a Hermitian $F$ with $\dist(A,\operatorname{supp}F)\ge r$, so that $\operatorname{supp}F\subseteq\Gamma_r$. First let $r\ge R+1$. Let $I=\{x:\dist(x,A)<r-R\}$ be the interior, which contains $A$, and $S=\Gamma_{r-R}\setminus\Gamma_r$ the separating layer. A term $q_Z$ that meets $I$ is supported in $I\cup S$, since $\diam(Z)\le R$. Let $Q_I$ be the sum of these terms and $Q_E=Q-Q_I$, which is supported in $S\cup\Gamma_r$. For a configuration $\eta$ on $S$ let $P_\eta=|\eta\rangle\langle\eta|_S\otimes\one$. The projection $P_\eta$ commutes with the diagonal $Q$ and with $F$, which acts on $\Gamma_r$. On the range of $P_\eta$,
\[
 Q+F=Q_I^\eta\otimes\one_{\Gamma_r}+\one_I\otimes(Q_E^\eta+F),
\]
where $Q_I^\eta(z_I)=Q_I(z_I,\eta)$ is diagonal on $I$ and $Q_E^\eta+F$ is Hermitian on $\Gamma_r$. Hence
\[
 e^{-(Q+F)}=\sum_\eta|\eta\rangle\langle\eta|_S\otimes e^{-Q_I^\eta}\otimes e^{-(Q_E^\eta+F)} .
\]
Taking the partial trace over $S\cup\Gamma_r$ shows that $(\sigma_{Q+F})_I$ is a mixture of the diagonal states $e^{-Q_I^\eta}/\Tr e^{-Q_I^\eta}$, with weights proportional to $\Tr e^{-Q_I^\eta}\,\Tr e^{-(Q_E^\eta+F)}$. For $F=0$ the same computation identifies $e^{-Q_I^\eta}/\Tr e^{-Q_I^\eta}$ with the conditional distribution $\pi_I(\cdot\mid z_S=\eta)$. The perturbation therefore changes only the weights. In particular $(\sigma_{Q+F})_A$ is a mixture of the marginals $\pi_A(\cdot\mid z_S=\eta)$.

Since $S\subseteq\Gamma_{r-R}$, the tower identity gives
\[
 \pi_A(\cdot\mid z_S=\eta)=\sum_{\eta'}\pi\bigl(z_{\Gamma_{r-R}}=\eta'\mid z_S=\eta\bigr)\,\pi_A\bigl(\cdot\mid z_{\Gamma_{r-R}}=\eta'\bigr),
\]
where $\eta'$ runs over the configurations on $\Gamma_{r-R}$ that agree with $\eta$ on $S$. By SDOC at distance $r-R\ge1$, each marginal $\pi_A(\cdot\mid z_{\Gamma_{r-R}}=\eta')$ lies within $Me^{-(r-R)/\xi}$ of $\pi_A$ in $\ell^1$. Hence so do $\pi_A(\cdot\mid z_S=\eta)$ and their mixture $(\sigma_{Q+F})_A$. Since $(\sigma_Q)_A=\pi_A$, we obtain $\|(\sigma_{Q+F})_A-(\sigma_Q)_A\|_1\le Me^{R/\xi}e^{-r/\xi}$. For $1\le r<R+1$ the trivial bound $2\le2e^{(R+1)/\xi}e^{-r/\xi}$ suffices. This proves~\ref{it:appde-sdoc-lppl}.
\end{proof}

\section{Space--time Ising and random-cluster estimates}\label{sec:fk-prelim}
This appendix gives the finite-volume Ising and random-cluster estimates used in Appendix~\ref{sec:tfim-framework}. We recall the Edwards--Sokal identities and three properties of the random-cluster measure. We then represent the Gibbs state of a transverse-field Ising Hamiltonian on a finite graph by Ising and random-cluster measures on a space--time graph; this is the Trotter--FK representation. It implies that magnetizations and correlations are monotone in the couplings, the fields and the graph. Finally, in two dimensions, a Peierls argument shows that the critical coupling $K_*(g)$ is finite.

\subsection{Random-cluster identities and the Trotter--FK representation}\label{sec:static-fk}
Let $G$ be a finite graph with couplings $J_e\ge0$ on its edges. Let $\mu_G$ be the zero-field Ising measure on $G$, with weights proportional to $\exp(\sum_eJ_es_{e^-}s_{e^+})$, and let $\phi_G$ be its random-cluster measure with cluster weight two and edge parameters $p_e=1-e^{-2J_e}$. A longitudinal field is represented by edges to a \emph{ghost} vertex $\mathfrak g$ of $G$ whose spin is fixed to $+1$. Writing $\mu_G^{\mathfrak g+}$ for $\mu_G$ conditioned on $s_{\mathfrak g}=+1$, the Edwards--Sokal coupling gives~\cite[Chapter~1]{Grimmett2006}
\begin{equation}\label{eq:B-es}
 \langle s_as_b\rangle_{\mu_G}=\langle s_as_b\rangle_{\mu_G^{\mathfrak g+}}=\phi_G(a\leftrightarrow b),\qquad
 \langle s_a\rangle_{\mu_G^{\mathfrak g+}}=\langle s_as_{\mathfrak g}\rangle_{\mu_G}=\phi_G(a\leftrightarrow\mathfrak g).
\end{equation}
We use three properties of this measure~\cite[Chapter~3]{Grimmett2006}.
\begin{enumerate}[label=\textup{(FK\arabic*)}]
\item\label{fk:fkg} Increasing events are positively associated by the Fortuin--Kasteleyn--Ginibre (FKG) inequality.
\item\label{fk:mono} \emph{Monotonicity.} Let $G$ be a subgraph of a finite graph $G'$, with couplings $J_e\le J'_e$ for the edges $e$ of $G$. Then the law of the restriction to the edges of $G$ of a configuration with law $\phi_{G'}$ stochastically dominates $\phi_G$: $\phi_G(A)\le\phi_{G'}(A)$ for every increasing event $A$ depending only on the edges of $G$, and the reverse inequality holds for decreasing events. In particular, increasing edge couplings or adding bonds increases connection probabilities.
\item\label{fk:fe} Conditional on all other edges, the probability that $e$ is open is at least $p_e/(2-p_e)=\tanh J_e$.
\end{enumerate}

Let $(D,E(D))$ be a finite simple graph, for instance a finite subset of $\Z^d$ with its nearest-neighbor bonds, or $(\Lambda_L,E_{L,b})$ with $L\geq3$. For couplings $\mathbf K=(K_e)_{e\in E(D)}\in[0,\infty)^{E(D)}$, a transverse field $g\geq0$ and longitudinal fields $\mathbf h=(h_x)_{x\in D}\in[0,\infty)^D$ let
\begin{equation}\label{eq:B-QK}
 Q=Q_D(\mathbf K,g,\mathbf h)=-\sum_{\{x,y\}\in E(D)}K_{xy}Z_xZ_y-g\sum_{x\in D}X_x-\sum_{x\in D}h_xZ_x .
\end{equation}
Its Gibbs state is $\langle\cdot\rangle=\Tr(\,\cdot\,e^{-Q})/\Tr e^{-Q}$, and its $Z$-basis measurement distribution is $\pi(z)=\langle z|e^{-Q}|z\rangle/\Tr e^{-Q}$ for $z\in\{\pm1\}^D$. For $u\in[0,1]$ put $Z_x(u)=e^{uQ}Z_xe^{-uQ}$. For $F\colon\{\pm1\}^D\to\R$, $F(Z)$ is the diagonal operator with $F(Z)|z\rangle=F(z)|z\rangle$, so that $\langle F(Z)\rangle=\sum_zF(z)\pi(z)$. Since $Q$ is a real symmetric matrix in the product basis,
\[
 \langle Z_x(u)Z_y\rangle=\frac{\Tr(e^{-(1-u)Q}Z_xe^{-uQ}Z_y)}{\Tr e^{-Q}}
\]
is real. The main special case is a uniform coupling $K\geq0$ and a uniform longitudinal field $v\geq0$ on a set $W\subseteq D$,
\begin{equation}\label{eq:QDv}
 Q_{D}^{W,v}=-K\sum_{\{x,y\}\in E(D)}Z_xZ_y-g\sum_{x\in D}X_x-v\sum_{x\in W}Z_x,
\end{equation}
with Gibbs state $\langle\cdot\rangle_D^{W,v}$. For a box $D\subset\Z^d$ with its nearest-neighbor bonds, $Q_D^{\varnothing,0}$ is the TFIM Hamiltonian of $D$ with free boundary conditions.

For $g>0$ and an integer $T\geq3$ (the \emph{Trotter number}) let $G_T$ be the graph with vertex set $(D\times\Z_T)\cup\{\mathfrak g\}$ and three kinds of edges:
\begin{itemize}
\item \emph{spatial} edges $\{(x,t),(y,t)\}$, $\{x,y\}\in E(D)$, $t\in\Z_T$, with coupling $K_{xy}/T$;
\item \emph{temporal} edges $\{(x,t),(x,t+1)\}$, $x\in D$, $t\in\Z_T$, with coupling $J_T=-\frac12\log\tanh(g/T)$;
\item \emph{ghost} edges $\{(x,t),\mathfrak g\}$, $x\in D$ with $h_x>0$, $t\in\Z_T$, with coupling $h_x/T$.
\end{itemize}
Since $T\geq3$, $G_T$ is a simple graph, and it is invariant under the rotation $t\mapsto t+1$ of $\Z_T$. We write $\mu_T^+=\mu_{G_T}^{\mathfrak g+}$, $\phi_T=\phi_{G_T}$, and $\sigma_{\cdot,0}=(\sigma_{x,0})_{x\in D}$ for the time-zero spins. The coupling $J_T$ is decreasing in $g$, and $\tanh J_T=(1-\tanh\frac gT)/(1+\tanh\frac gT)=e^{-2g/T}$.

\begin{lemma}[Trotter--FK representation]\label{lem:trotter-fk}
Let $(D,E(D))$ be a finite simple graph, $\mathbf K\in[0,\infty)^{E(D)}$, $\mathbf h\in[0,\infty)^D$ and $g>0$, and let $\langle\cdot\rangle$ be the Gibbs state of $Q=Q_D(\mathbf K,g,\mathbf h)$. As $T\to\infty$:
\begin{enumerate}
\item\label{it:B-tfk-law} $\mu_T^+(\sigma_{\cdot,0}=z)\to\pi(z)$ for every $z\in\{\pm1\}^D$; hence $\mu_T^+(F(\sigma_{\cdot,0}))\to\langle F(Z)\rangle$ for every $F\colon\{\pm1\}^D\to\R$;
\item\label{it:B-tfk-conn} $\phi_T((x,0)\leftrightarrow\mathfrak g)\to\langle Z_x\rangle$ and $\phi_T((x,0)\leftrightarrow(y,0))\to\langle Z_xZ_y\rangle$ for $x,y\in D$;
\item\label{it:B-tfk-time} $\phi_T((x,0)\leftrightarrow(y,t_T))\to\langle Z_x(u)Z_y\rangle$ whenever $u\in[0,1]$ and $t_T\in\{0,\dots,T-1\}$ satisfy $t_T/T\to u$.
\end{enumerate}
Moreover $\pi(z)$ and $\langle Z_x(u)Z_y\rangle$ are continuous functions of $(\mathbf K,g,\mathbf h,u)\in[0,\infty)^{E(D)}\times[0,\infty)\times[0,\infty)^D\times[0,1]$.
\end{lemma}

\begin{proof}
The lemma is the finite-volume Trotter correspondence~\cite{Suzuki1976} combined with~\eqref{eq:B-es}; see~\cite{AKN1994} and~\cite[Section~2.3, Eqs.~(2.10)--(2.11)]{BG2009} for its continuum form at zero longitudinal field. Split $Q=Q_{\rm d}-gX_D$ into its diagonal part $Q_{\rm d}=-\sum_{\{x,y\}}K_{xy}Z_xZ_y-\sum_xh_xZ_x$ and the transverse part, with $X_D=\sum_{x\in D}X_x$, and put $M_T=e^{-Q_{\rm d}/T}e^{(g/T)X_D}$. The quantitative Lie--Trotter product formula gives $\sup_{0\le k\le T}\|M_T^k-e^{-kQ/T}\|=O(1/T)$, so $M_T^{t_T}\to e^{-uQ}$ whenever $t_T\in\{0,\dots,T\}$ and $t_T/T\to u$.

For a single site and $a,a'\in\{\pm1\}$, $\langle a|e^{(g/T)X}|a'\rangle$ equals $\cosh\frac gT$ if $a=a'$ and $\sinh\frac gT$ otherwise. Since $e^{2J_T}=\coth\frac gT$, this reads
\begin{equation}\label{eq:prelim-kernel}
 \langle a|e^{(g/T)X}|a'\rangle=\Bigl(\sinh\frac gT\cosh\frac gT\Bigr)^{1/2}e^{J_Taa'} .
\end{equation}
Inserting the resolution of the identity in the $Z$-basis between consecutive factors of $M_T^T$ and applying~\eqref{eq:prelim-kernel} at each site gives the Suzuki--Trotter representation~\cite{Suzuki1976}: the weight $\prod_{t\in\Z_T}\langle\sigma_{\cdot,t}|M_T|\sigma_{\cdot,t+1}\rangle$ of $\sigma\in\{\pm1\}^{D\times\Z_T}$ is proportional to the Ising weight of $G_T$ with the ghost pinned at $+1$, the field terms of $e^{-Q_{\rm d}/T}$ becoming ghost edges. Hence the normalized weights form the measure $\mu_T^+$, and for $z\in\{\pm1\}^D$, $x,y\in D$ and $t\in\{0,\dots,T-1\}$,
\[
 \mu_T^+(\sigma_{\cdot,0}=z)=\frac{\langle z|M_T^T|z\rangle}{\Tr M_T^T},\qquad
 \mu_T^+(\sigma_{x,0})=\frac{\Tr(Z_xM_T^T)}{\Tr M_T^T},\qquad
 \mu_T^+(\sigma_{x,0}\sigma_{y,t})=\frac{\Tr(Z_xM_T^tZ_yM_T^{T-t})}{\Tr M_T^T}.
\]

Since $\Tr e^{-Q}>0$, the convergence $M_T^T\to e^{-Q}$ gives $\mu_T^+(\sigma_{\cdot,0}=z)\to\pi(z)$, and~\ref{it:B-tfk-law} follows because $F(\sigma_{\cdot,0})$ takes finitely many values. By~\eqref{eq:B-es} on $G_T$, $\phi_T((x,0)\leftrightarrow\mathfrak g)=\mu_T^+(\sigma_{x,0})$, which converges to $\langle Z_x\rangle$. Likewise $\phi_T((x,0)\leftrightarrow(y,t_T))=\mu_T^+(\sigma_{x,0}\sigma_{y,t_T})$. If $t_T/T\to u$, this converges to $\Tr(Z_xe^{-uQ}Z_ye^{-(1-u)Q})/\Tr e^{-Q}$, which equals $\langle Z_x(u)Z_y\rangle$ by cyclicity of the trace. This proves~\ref{it:B-tfk-time}, and $t_T=0$ gives the second limit in~\ref{it:B-tfk-conn}. Finally, $Q$ depends linearly on $(\mathbf K,g,\mathbf h)$, the map $(u,Q)\mapsto e^{-uQ}$ is continuous and $\Tr e^{-Q}>0$, so $\pi(z)$ and $\langle Z_x(u)Z_y\rangle$ are jointly continuous.
\end{proof}

\subsection{Monotonicity}\label{sec:static-mono}
Through Lemma~\ref{lem:trotter-fk}, the monotonicity~\ref{fk:mono} of connection probabilities becomes monotonicity of quantum magnetizations and correlations.

\begin{lemma}[Monotonicity]\label{lem:static-mono}
Let $(D,E(D))$ be a subgraph of a finite simple graph $(D',E(D'))$, and let $\langle\cdot\rangle$ and $\langle\cdot\rangle'$ be the Gibbs states of $Q_D(\mathbf K,g,\mathbf h)$ and $Q_{D'}(\mathbf K',g',\mathbf h')$, where all couplings and fields are nonnegative, $K_e\leq K'_e$ for $e\in E(D)$, $h_x\leq h'_x$ for $x\in D$, and $0\leq g'\leq g$. Then for $x,y\in D$ and $u\in[0,1]$,
\[
 0\leq\langle Z_x\rangle\leq\langle Z_x\rangle'\leq1,\qquad
 0\leq\langle Z_x(u)Z_y\rangle\leq\langle Z_x(u)Z_y\rangle'\leq1 .
\]
\end{lemma}

\begin{proof}
Let first $g'>0$, and put $t_T=\min(\lfloor uT\rfloor,T-1)$. Identifying the two ghosts, the graph $G_T$ of $(D,\mathbf K,g,\mathbf h)$ is a subgraph of that of $(D',\mathbf K',g',\mathbf h')$, with smaller couplings, since $J_T$ is decreasing in $g$. By~\ref{fk:mono}, $\phi_T((x,0)\leftrightarrow\mathfrak g)$ and $\phi_T((x,0)\leftrightarrow(y,t_T))$ are at most the corresponding probabilities for the larger graph. All four quantities in the claim are limits of such connection probabilities by Lemma~\ref{lem:trotter-fk}\ref{it:B-tfk-conn}--\ref{it:B-tfk-time}, so they lie in $[0,1]$ and satisfy the claimed inequalities. If $g'=0<g$, let $g'\downarrow0$ on the right-hand sides; if $g=g'=0$, let both tend to $0$. Both steps use the continuity in Lemma~\ref{lem:trotter-fk}.
\end{proof}

\subsection{The two-dimensional critical coupling}\label{sec:static-peierls}
In this subsection $d=2$ and $K_*(g)=K_*(g,2)$. We show that the ordered set is nonempty, so that $K_*(g)<\infty$, and record the monotonicity of the spontaneous magnetization used in Appendices~\ref{sec:critical} and~\ref{sec:ordered}. Translate the free box in Definition~\ref{def:Kstar} to $B_R=\{0,\ldots,2R\}^2$ with center $o_R=(R,R)$. Its center magnetization is
\[
 m_R(K,g,v)=\langle Z_{o_R}\rangle_{B_R}^{B_R,v},
\]
and, as in Definition~\ref{def:Kstar}, $m_\infty(K,g,v)=\lim_{R\to\infty}m_R(K,g,v)$ and $m^*(K,g)=\lim_{v\downarrow0}m_\infty(K,g,v)$. Let $\mathcal O(g)=\{K\ge0:m^*(K,g)>0\}$ be the ordered set, so that $K_*(g)=\inf\mathcal O(g)$.

\begin{proposition}[The phase boundary]\label{prop:Kstar}
Let $g\geq0$.
\begin{enumerate}
\item\label{it:prelim-Kstar-mono} $m_R(K,g,v)\in[0,1]$ is nondecreasing in $R$, $K$ and $v$, and nonincreasing in $g$. Hence the limits $m_\infty=\sup_Rm_R$ and $m^*=\inf_{v>0}m_\infty$ exist in $[0,1]$, and $m^*(K,g)$ is nondecreasing in $K$ and nonincreasing in $g$. In particular $\mathcal O(g')\subseteq\mathcal O(g)$ whenever $g\leq g'$, and $\mathcal O(g)$ is closed upwards in $K$.
\item\label{it:prelim-Kstar-finite} $K_*(g)<\infty$.
\item\label{it:prelim-Kstar-phase} $\mathcal O(g)\supseteq(K_*(g),\infty)$, $m^*(K,g)=0$ for $K<K_*(g)$, and $g\mapsto K_*(g)$ is nondecreasing.
\end{enumerate}
\end{proposition}

\begin{proof}
\ref{it:prelim-Kstar-mono} Lemma~\ref{lem:static-mono} gives $m_R\in[0,1]$ and the monotonicity in $K$, $v$ and $g$. For the monotonicity in $R$, translate $B_R$ into $B_{R+1}$ so that the centers agree and apply Lemma~\ref{lem:static-mono} again. The limits of monotone bounded functions exist and inherit the monotonicity in $K$ and $g$, and the statements about $\mathcal O(g)$ follow.

\ref{it:prelim-Kstar-finite} By Proposition~\ref{prop:peierls} below, whose proof uses only~\ref{it:prelim-Kstar-mono}, $\mathcal O(g)\neq\varnothing$.

\ref{it:prelim-Kstar-phase} If $K>K_*(g)$, there is $K_1\in\mathcal O(g)$ with $K_1<K$, and $m^*(K,g)\geq m^*(K_1,g)>0$ by~\ref{it:prelim-Kstar-mono}. If $K<K_*(g)$, then $K\notin\mathcal O(g)$, that is, $m^*(K,g)=0$. If $g\leq g'$, then $\mathcal O(g')\subseteq\mathcal O(g)$ by~\ref{it:prelim-Kstar-mono}, so $K_*(g)\leq K_*(g')$.
\end{proof}

Corollary~\ref{cor:exit-threshold} shows moreover that $K_*(g)\geq\frac14$ for every $g\geq0$, and $K_*(g)\geq g/(4\tanh g)$ for $g>0$.

\begin{proposition}[Short-slab Peierls bound]\label{prop:peierls}
For every $g\geq0$ there is $K<\infty$ with $m^*(K,g)\geq\frac67$. In particular $\mathcal O(g)\neq\varnothing$.
\end{proposition}

\begin{proof}
By Proposition~\ref{prop:Kstar}\ref{it:prelim-Kstar-mono}, $m^*(K,0)\geq m^*(K,g)$ for every $g>0$, so it suffices to treat $g>0$. Fix $\eta=64^{-8}$, an integer $n\geq2+8g/\eta$, and $K=2n\log(2/\eta)$. Fix $R\geq2$, $v>0$ and a Trotter number $T\geq2n$, and work with $\phi_T$ for $Q_{B_R}^{B_R,v}$. Let $k=\lfloor T/n\rfloor\geq2$ and $\delta=k/T\in[\frac1{2n},\frac1n]$, and call $\{0,\dots,k-1\}\subseteq\Z_T$ the \emph{window}.

\proofstep{Good bonds}
At each site $x$, the \emph{time-line segment} in the window consists of the $k-1$ temporal edges joining consecutive time slices at $x$. A bond $e=\{x,y\}\in E(B_R)$ is \emph{good} if the time-line segments at $x$ and $y$ are entirely open and at least one of the $k$ spatial copies of $e$ in the window (\emph{bridges}) is open. The \emph{cell} of $e$ is the set of edges in its two time-line segments and its bridges; cells of vertex-disjoint bonds are disjoint. By \ref{fk:fe} and successive conditioning, given any configuration off the cell of $e$, all temporal edges in the cell are open with conditional probability at least $(\tanh J_T)^{2(k-1)}\geq(\tanh J_T)^{2k}=e^{-4g\delta}\geq1-4g/n\geq1-\eta/2$. All bridges are closed with conditional probability at most $(1-\tanh\frac KT)^k\leq e^{-kK/T}=e^{-K\delta}\leq e^{-K/(2n)}=\eta/2$, where we used $1-\tanh u=e^{-u}/\cosh u\leq e^{-u}$. Hence $e$ is good with conditional probability at least $1-\eta$, whatever the configuration off its cell.

\proofstep{Peierls estimate}
Let $F$ be a set of bonds. Each bond shares an endpoint with at most seven bonds of $\Z^2$ including itself, so a greedy selection produces at least $|F|/7\geq|F|/8$ pairwise vertex-disjoint bonds in $F$. Conditioning successively on the configurations off their (disjoint) cells gives
\begin{equation}\label{eq:peierls-energy}
 \phi_T(\text{no bond of $F$ is good})\leq\eta^{|F|/8}=64^{-|F|}.
\end{equation}
Let $\mathcal C$ be the set of sites joined to $o_R$ by a path of good bonds. If $|\mathcal C|<R$, then $\mathcal C$ does not reach the boundary of $B_R$. The bonds of $\Z^2$ leaving $\mathcal C$ then all lie in $E(B_R)$, are not good, and contain a dual circuit surrounding $o_R$. A dual circuit of length $\ell$ surrounding $o_R$ crosses the horizontal half-line to the right of $o_R$ at distance less than $\ell$, so there are at most $\ell\,4^\ell$ of them. By~\eqref{eq:peierls-energy},
\[
 \phi_T(|\mathcal C|<R)\leq\sum_{\ell\geq4}\ell\,4^\ell\,64^{-\ell}\leq\sum_{\ell\geq1}\ell\,16^{-\ell}=\frac{16}{225}<\frac17 .
\]

\proofstep{Ghost response}
On $\{|\mathcal C|\geq R\}$, $o_R$ has a good bond, so the time-line segments at all sites of $\mathcal C$ are open and all window points $(x,t)$, $x\in\mathcal C$, are connected to $(o_R,0)$. Condition on all non-ghost edges, which determine $\mathcal C$. By~\ref{fk:fe} and successive conditioning, none of the at least $Rk$ ghost edges at these window points is open with conditional probability at most $(1-\tanh\frac vT)^{Rk}\leq e^{-vRk/T}\leq e^{-vR/(2n)}$. Hence
\[
 \phi_T\bigl((o_R,0)\leftrightarrow\mathfrak g\bigr)\geq\tfrac67\bigl(1-e^{-vR/(2n)}\bigr)\qquad(T\geq2n).
\]
Letting $T\to\infty$ and using Lemma~\ref{lem:trotter-fk}\ref{it:B-tfk-conn} gives $m_R(K,g,v)\geq\frac67(1-e^{-vR/(2n)})$. Letting $R\to\infty$ gives $m_\infty(K,g,v)\geq\frac67$, and letting $v\downarrow0$ gives $m^*(K,g)\geq\frac67$.
\end{proof}

\section{Strong LPPL in the disordered TFIM}\label{app:tfim-disordered}
We prove Lemmas~\ref{lem:dis-path} and~\ref{lem:dis-path-influence} for the parameters of Proposition~\ref{prop:tfim-field}. We first bound the path function representing a local observable. We then show that resampling in the buffer preserves both exterior expectations and removes dependence on the trajectories with high probability. To handle complex exterior weights we also bound the contribution of the functions that still depend on some trajectories.

\subsection{Proof of the path representation}\label{app:dis-path}
In the setting of Proposition~\ref{prop:tfim-field}, take $r>2$, write $\Xi^{(T)}=\Phi_{V_1}^{(T)}-\Phi_{V_2}^{(T)}$ and let $e_A$ count the bonds meeting $A$. The bound in Lemma~\ref{lem:dis-path} is
\[
 \|(\sigma_{Q+V_1})_A-(\sigma_{Q+V_2})_A\|_1
 \le 2e^{2K'e_A+g|A|}\liminf_{T\to\infty}
      \sup_{F\in\mathcal F_{\partial_{\rm out}A}}|\Xi^{(T)}(F)|.
\]

\begin{proof}
Fix a Hermitian $O$ on $A$ with $\|O\|\le1$. By~\eqref{eq:tfim-path-difference}, it suffices to bound $\Xi^{(T)}(f_O)$ uniformly in $T$. We estimate the numerator and denominator of $f_O$ in~\eqref{eq:tfim-path-f} for each neighbor trajectory.

Each term in the product for $W_A$ in~\eqref{eq:tfim-path-W} has nonnegative matrix entries. Its diagonal entries are at least $e^{-\delta K'e_A}$, and its row sums are at most $e^{\delta K'e_A}e^{\delta g|A|}$. Keeping the constant paths in the trace and multiplying the row-sum bounds over the $T$ terms gives
\[
\begin{aligned}
 \Tr_A W_A &\ge \sum_a(e^{-\delta K'e_A})^T=2^{|A|}e^{-K'e_A},\\
 |\Tr_A(OW_A)| &\le \sum_{a,b}|\langle a|O|b\rangle|\,\langle b|W_A|a\rangle
 \le 2^{|A|}e^{K'e_A+g|A|}.
\end{aligned}
\]
Thus $|f_O|\le C_A:=e^{2K'e_A+g|A|}$ uniformly in $T$. Both $\Re f_O/C_A$ and $\Im f_O/C_A$ belong to $\mathcal F_{\partial_{\rm out} A}$, since $f_O$ depends only on the neighbor trajectories. By linearity,
\[
 |\Xi^{(T)}(f_O)|
 \le C_A\left(\left|\Xi^{(T)}(\Re f_O/C_A)\right|
             +\left|\Xi^{(T)}(\Im f_O/C_A)\right|\right)
 \le 2C_A\sup_{F\in\mathcal F_{\partial_{\rm out} A}}|\Xi^{(T)}(F)|.
\]
For each fixed $O$, the left-hand side converges by~\eqref{eq:tfim-path-difference}. Taking the $\liminf$ on both sides and then the supremum over $O$ gives, by trace-norm duality,
\[
\begin{aligned}
 \|(\sigma_{Q+V_1})_A-(\sigma_{Q+V_2})_A\|_1
 &=\sup_{\substack{O=O^\dagger\\\|O\|\le1}}
     \lim_{T\to\infty}\,|\Xi^{(T)}(f_O)|\\
 &\le 2C_A\,\liminf_{T\to\infty}\,
       \sup_{F\in\mathcal F_{\partial_{\rm out} A}}|\Xi^{(T)}(F)|.
\end{aligned}
\]
\end{proof}

\subsection{Resampling inside the unperturbed buffer}
We suppress the superscript $(T)$ when the Trotter number is fixed. For $Y\subseteq U$ put $k_Y(\omega)=\prod_{t\in\Z_T}\prod_{y\in Y}k(\omega_{y,t},\omega_{y,t+1})$, and define $\partial_{\rm out}Y$ as for $A$.

\begin{lemma}[Heat-bath factorization]\label{lem:dis-heatbath}
Let $P\subseteq U$ with $\partial_{\rm out} P\subseteq U$. Then $m_V(\omega)=w_P(\omega_P\,|\,\omega_{\partial_{\rm out} P})\,c_V(\omega_{U\setminus P})$ with
\[
 w_P(\omega_P\,|\,\omega_{\partial_{\rm out} P})=k_P(\omega_P)\exp\Bigl(\delta K'\sum_{t\in\Z_T}\sum_{\langle y,y'\rangle:\,\{y,y'\}\cap P\neq\varnothing}\omega_{y,t}\omega_{y',t}\Bigr)>0
\]
and $c_V$ depending only on $\omega_{U\setminus P}$. Let $\pi_P(\cdot\,|\,\omega_{\partial_{\rm out} P})=w_P/\sum_{\omega_P}w_P$, and define
\[
 (\EE_PF)(\omega)=\sum_{\chi\in\{\pm1\}^{P\times\Z_T}}\pi_P(\chi\,|\,\omega_{\partial_{\rm out} P})\,F(\chi\vee\omega_{U\setminus P}).
\]
Then $\Phi_V(F)=\Phi_V(\EE_PF)$ for all $F$ and $V$, and $F\in\mathcal F_Y$ implies $\EE_PF\in\mathcal F_{(Y\setminus P)\cup\partial_{\rm out} P}$. The measure $\pi_P(\cdot\,|\,\omega_{\partial_{\rm out} P})$ does not depend on $V$. It is the Ising measure on $P\times\Z_T$ with couplings $\delta K'$ on $\{(y,t),(y',t)\}$ for bonds $\{y,y'\}\subseteq P$, couplings $J_T$ on $\{(y,t),(y,t+1)\}$, and the real field $h(y,t)=\delta K'\sum_{y'\in\partial_{\rm out} P,\,y'\sim y}\omega_{y',t}$, which may take either sign.
\end{lemma}

\begin{proof}
A bond meeting $P$ has both endpoints in $P\cup\partial_{\rm out} P\subseteq U$, so its contribution to $\delta D_V(\omega_t)$ is a scalar and factors out of $e^{\delta D_V(\omega_t)}$. This gives the factorization. Summing first over $\omega_P$ gives $\sum_\omega m_VF=\sum_\omega m_V\EE_PF$. The Ising form follows from~\eqref{eq:prelim-kernel} with $g/T=\delta g$.
\end{proof}

Since $\Phi_V(1)=1$ for every $V$, the difference $\Xi^{(T)}$ vanishes on constants. For a test function that still depends on the trajectories in $Y$, the next lemma bounds $\Phi_V$ uniformly in $V$, at a cost exponential in the number of remaining trajectories.

\begin{lemma}[Variation]\label{lem:dis-variation}
Let $Y\subseteq U$ and $F\in\mathcal F_Y$. Then $|\Phi_V(F)|\leq(\cosh g)^{|Y|}$.
\end{lemma}

\begin{proof}
Let $\mathcal H'=\mathcal H_{U\setminus Y}\otimes\mathcal H_{U^c}$ and $R=e^{\delta gX_{U\setminus Y}/2}\otimes I$. For $c\in\{\pm1\}^Y$ let
\[
 \Theta(c)=R\Bigl(\sum_{c'\in\{\pm1\}^{U\setminus Y}}|c'\rangle\langle c'|\otimes e^{\delta D_V(c\vee c')}\Bigr)R ,
\]
a positive definite operator on $\mathcal H'$. Expanding the trajectories in $U\setminus Y$ and using cyclicity, $\sum_{\omega_{U\setminus Y}}m_V(\omega)=k_Y(\omega_Y)\Tr[\Theta(\omega_{Y,0})\cdots \Theta(\omega_{Y,T-1})]$. By H\"older's inequality for Schatten norms and the arithmetic--geometric mean inequality, $|\Tr(\Theta_0\cdots \Theta_{T-1})|\leq\prod_t\|\Theta_t\|_T\leq\frac1T\sum_t\Tr \Theta_t^T$ for positive $\Theta_t$. For each $t$, $\sum_{\omega_Y:\omega_{Y,t}=c}k_Y(\omega_Y)=\langle c|e^{gX_Y}|c\rangle=(\cosh g)^{|Y|}$. Since $|F|\le1$ and $F$ depends only on $\omega_Y$, it follows that
\begin{equation}\label{eq:dis-var-num}
 \Bigl|\sum_\omega m_V(\omega)F(\omega)\Bigr|\leq\sum_{\omega_Y}\Bigl|\sum_{\omega_{U\setminus Y}}m_V(\omega)\Bigr|\leq(\cosh g)^{|Y|}\sum_c\Tr \Theta(c)^T .
\end{equation}
On the other hand $Z_V=\Tr[(\hat \Theta(e^{\delta gX_Y}\otimes I))^T]=\Tr\mathsf B^T$ with $\hat \Theta=\bigoplus_c\Theta(c)$ and $\mathsf B=\hat \Theta^{1/2}(e^{\delta gX_Y}\otimes I)\hat \Theta^{1/2}\geq0$. The diagonal blocks of $\mathsf B$ are $(\cosh\delta g)^{|Y|}\Theta(c)\geq \Theta(c)$. By the pinching inequality ($\Tr f(\mathsf B)\geq\Tr f(\bigoplus_c\mathsf B_{cc})$ for convex $f$), $Z_V\geq\sum_c\Tr \Theta(c)^T$. Dividing~\eqref{eq:dis-var-num} by $Z_V$ proves the bound.
\end{proof}

\subsection{Two-point decay in the disordered phase}\label{sec:dis-decay}
For a free box $D\subset\mathbb Z^d$, let $Q_D=Q_D^{\varnothing,0}$ be the free-box TFIM Hamiltonian~\eqref{eq:QDv} at coupling $K'$ and transverse field $g$, write $\langle\cdot\rangle_D$ for its Gibbs state, and put $Z_x(u)=e^{uQ_D}Z_xe^{-uQ_D}$.

\begin{lemma}[Subcritical two-point decay {\cite[Theorems~6.2 and~6.6]{BG2009}}]\label{lem:dis-decay}
Fix $d\ge2$, $g>0$ and $0\le K<K_*(g,d)$. There is $\xi_0=\xi_0(d,K,g)<\infty$ such that, for every $0\le K'\le K$, every finite free box $D$, all $x,y\in D$ and $0\le u\le1$,
\[
 0\le\langle Z_x(u)Z_y\rangle_D\le 2e^{-|x-y|_1/\xi_0}.
\]
\end{lemma}

\begin{proof}
We translate the infinite-volume decay of~\cite{BG2009} into our normalization and then compare finite boxes with infinite volume.

In the normalization of~\cite[Eq.~(1.1) and Section~6]{BG2009} with $\delta=1$, imaginary time has period $\beta=g$, the coupling parameter is $\rho=2K'/g$, and a longitudinal field $v$ corresponds to $\gamma=v/g$. For $\gamma>0$ the infinite-volume magnetization of~\cite[Section~6]{BG2009}, defined on periodic boxes, does not depend on the boundary condition~\cite[Section~6, before Eq.~(6.2)]{BG2009}. Hence their critical point $\rho_c^\beta$~\cite[Eq.~(6.2)]{BG2009} at $\beta=g$, defined through the limit $\gamma\downarrow0$, agrees with Definition~\ref{def:Kstar}: $\rho_c^g=2K_*(g,d)/g$.

Since $2K/g<\rho_c^g$, \cite[Theorems~6.2 and~6.6]{BG2009} give exponential decay in the spatial separation, uniformly in imaginary time: there is $\alpha>0$ with $\langle\sigma_{(0,0)}\sigma_{(y,t)}\rangle_+^g\le e^{-\alpha|y|_\infty}$ for all $y\in\mathbb Z^d$ and all imaginary times $t\in\mathbb R/g\mathbb Z$. (Their bound is $e^{-\alpha\|(y,t)\|}$ with $\|(y,t)\|=\max(|y|_\infty,|t|)$ for the time representative $t\in[-g/2,g/2]$, and $\|(y,t)\|\ge|y|_\infty$.) Moreover the plus magnetization $M_+^g(2K/g)$ vanishes, so by~\cite[Eq.~(6.3)]{BG2009} the infinite-volume free state at $\gamma=0$ equals the plus state, and the same bound holds for the free two-point function at coupling $K$.

To compare with a finite free box $D$, let $D\subseteq D'$ be free boxes. Lemma~\ref{lem:static-mono}, applied with the coupling $K'\le K$ on $D$, the coupling $K$ on $D'$ and the same transverse field, gives $\langle Z_x(u)Z_y\rangle_D\le\langle Z_x(u)Z_y\rangle_{D'}$. As $D'\uparrow\mathbb Z^d$ the right side increases, again by Lemma~\ref{lem:static-mono}, to the infinite-volume free two-point function at coupling $K$. After rescaling imaginary time by $g$, this is the free space--time correlation of $(x,0)$ and $(y,gu)$, which is at most $e^{-\alpha|x-y|_\infty}\le2e^{-\alpha|x-y|_1/d}$. This proves the upper bound with $\xi_0=d/\alpha$, and nonnegativity is Lemma~\ref{lem:static-mono}.
\end{proof}

\subsection{Influence of the boundary on a single spin trajectory}\label{sec:dis-single}
For $x\in\Lambda_L$ and $k\geq0$ let $\overline B_{\rm gr}(x,k)=\{y:\dist(x,y)\leq k\}$ and $S(x,k)=\{y:\dist(x,y)=k\}$, so that $|S(x,k)|\le C_S(1+k)^{d-1}$ for $k\geq1$, with $C_S$ depending only on $d$.

Fix $x$ and $\ell\geq1$ such that $\overline B_{\rm gr}(x,\ell+1)\subseteq U$ and this ball embeds isometrically about its center in $\mathbb Z^d$; at a free boundary we use the clipped ball. Fix the trajectories on a set of sites $\Upsilon\subseteq U\setminus\{x\}$ and resample in $P=\overline B_{\rm gr}(x,\ell)\setminus\Upsilon$. A site of $\partial_{\rm out}P$ either lies in $\Upsilon$ or lies on the sphere $S(x,\ell+1)$. Write $\eta$ for the fixed trajectories on $\partial_{\rm out} P\cap\Upsilon$ (the \emph{pins}) and $\kappa$ for those on $\partial_{\rm out}P\setminus\Upsilon\subseteq S(x,\ell+1)$ (the \emph{boundary trajectories}). Let $\nu_{\eta,\kappa}$ be the law of the trajectory at $x$ under the positive kernel $\pi_P(\cdot\,|\,\eta,\kappa)$ of Lemma~\ref{lem:dis-heatbath}. We vary $\kappa$ while holding $\eta$ fixed.

Let $\xi_0$ be the decay length from Lemma~\ref{lem:dis-decay}. We use exponential decay at individual times to control the law of the entire trajectory at $x$.

\begin{lemma}[Influence of the boundary on one trajectory]\label{lem:dis-column}
With $m=\lceil e^{\ell/(2\xi_0)}\rceil$, for all sufficiently large multiples $T$ of $m$,
\[
 \sup_{\eta,\kappa,\kappa'}\,\sup_{\|F\|_\infty\le1}
 \big|\nu_{\eta,\kappa}(F)-\nu_{\eta,\kappa'}(F)\big|
 \le p_\ell:=C\big[m(1+\ell)^{d-1}e^{-\ell/\xi_0}+m^{-1}\big]
 \le3C(1+\ell)^{d-1}e^{-\ell/(2\xi_0)}.
\]
Here $F$ ranges over real functions of the trajectory at $x$. The constant $C$ depends only on $d,K,g$. The threshold for $T$ may depend on the volume, $K'$ and the choice of the ball and fixed sites.
\end{lemma}

\begin{proof}[Proof of Lemma~\ref{lem:dis-column}]
We first bound the influence of $\kappa$ on the spins at $m$ equally spaced times, and then recover the whole trajectory by bridges between these times. Throughout, $T$ is a multiple of $m$ and $t_i=iT/m$ for $0\le i<m$.

\proofstep{Step 1: sampled times}
We show that for every $\Psi\colon\{\pm1\}^m\to[-1,1]$, writing $\Psi$ also for the function $\omega_x\mapsto\Psi(\omega_{x,t_0},\dots,\omega_{x,t_{m-1}})$,
\begin{equation}\label{eq:dis-sampled}
 |\nu_{\eta,\kappa}(\Psi)-\nu_{\eta,\kappa'}(\Psi)|\le 8C_dK\,m(1+\ell)^{d-1}e^{-\ell/\xi_0}
\end{equation}
for all sufficiently large $T$. Write $h_{\eta,\kappa}$ for the field of $\pi_P(\cdot\,|\,\eta,\kappa)$, and $\langle\cdot\rangle_h$ for the Ising measure on $P\times\Z_T$ of Lemma~\ref{lem:dis-heatbath} with field $h$. Changing $\kappa$ changes $h_{\eta,\kappa}$ only at the inner endpoints $y_e\in P$ of the bonds $e$ from $P$ to the sphere. There are at most $C_d(1+\ell)^{d-1}$ such bonds, and $\dist(x,y_e)=\ell$ for each of them. Let $h_\eta$ be the field due to the pins, and let $w$ add $K'/T$ at each $(y_e,t)$ for each such bond $e$. The fields $h_{\eta,\kappa}$ and $h_{\eta,\kappa'}$ both lie between $h_\eta-w$ and $h_\eta+w$, but they need not be comparable with each other.

Consider the four measures $\langle\cdot\rangle_h$ with $h=h_\eta-w$, $h_{\eta,\kappa}$, $h_{\eta,\kappa'}$ and $h_\eta+w$, and run their heat-bath dynamics with common randomness, all started from the all-plus configuration. Since the couplings are ferromagnetic, this grand coupling keeps both intermediate configurations between the two extremal ones at all times~\cite[Chapter~2]{Grimmett2006}. A subsequential limit as the dynamics time tends to $\infty$ is a coupling of the four Ising measures with $\omega^-\le\omega^\kappa,\omega^{\kappa'}\le\omega^+$. Under this coupling, at every sampled time $t_i$ where $\omega^-_{x,t_i}=\omega^+_{x,t_i}$, both intermediate configurations agree with them. Hence
\[
 |\nu_{\eta,\kappa}(\Psi)-\nu_{\eta,\kappa'}(\Psi)|\le2\sum_{i=0}^{m-1}\PP\bigl(\omega^-_{x,t_i}\neq\omega^+_{x,t_i}\bigr)
 =\sum_{i=0}^{m-1}\bigl(\langle\omega_{x,t_i}\rangle_{h_\eta+w}-\langle\omega_{x,t_i}\rangle_{h_\eta-w}\bigr),
\]
because $\omega^-\le\omega^+$ makes the disagreement probability at $(x,t_i)$ equal to half the difference of the two magnetizations. Write the difference of magnetizations as the integral over $s\in[-1,1]$ of the derivative along the fields $h_\eta+sw$; this derivative is $\sum_{(y,t)}w(y,t)$ times the covariance of $\omega_{x,t_i}$ and $\omega_{y,t}$. By~\cite[Corollary~1.3]{DSS2023}, which holds for real fields of arbitrary sign on finite graphs, each covariance is at most its value at zero longitudinal field. Therefore
\[
 |\nu_{\eta,\kappa}(\Psi)-\nu_{\eta,\kappa'}(\Psi)|
 \le \frac{2K'}{T}\sum_{i=0}^{m-1}\sum_{e}\sum_{t\in\Z_T}
       \langle \omega_{x,t_i}\omega_{y_e,t}\rangle_{P,0},
\]
where $\langle\cdot\rangle_{P,0}$ is the zero-longitudinal-field Ising measure on the Trotter graph of $P$.

Enlarge $P$ to a free lattice box $D$ containing the embedded ball $\overline B_{\rm gr}(x,\ell+1)$, with coupling $K'$ and the same temporal couplings $J_T$. By~\eqref{eq:B-es} at zero field, the correlations in the sum are connection probabilities, and the Trotter graph of $P$ is a subgraph of that of $D$ with the same couplings; so~\ref{fk:mono} shows that each correlation is at most the corresponding one in $D$. We claim that for all sufficiently large $T$ these correlations in $D$ are at most $4e^{-\ell/\xi_0}$. Otherwise there would be $T_k\to\infty$, pairs $(x,y_e)$ and time differences $t_k$ for which the corresponding Trotter correlation in $D$ exceeds $4e^{-\ell/\xi_0}$. There are finitely many pairs of sites, so we may fix one pair, and by rotation invariance and compactness of $[0,1]$ we may pass to a subsequence with $t_k/T_k\to u\in[0,1]$. Along it the Trotter correlation converges to $\langle Z_x(u)Z_{y_e}\rangle_D$ by Lemma~\ref{lem:trotter-fk}\ref{it:B-tfk-time} and~\eqref{eq:B-es}, and $\langle Z_x(u)Z_{y_e}\rangle_D\le2e^{-\ell/\xi_0}$ by Lemma~\ref{lem:dis-decay}, since the embedding is isometric. This is a contradiction. Inserting the bound $4e^{-\ell/\xi_0}$, the sum over $t$ cancels the factor $1/T$, and~\eqref{eq:dis-sampled} follows from $K'\le K$.

\proofstep{Step 2: bridges}
Condition on all trajectories in $P\setminus\{x\}$. The trajectory $v=\omega_x$ then has the law
\[
 \nu_\lambda(v)\propto\prod_{t\in\Z_T}k(v_t,v_{t+1})\,e^{\sum_t\lambda_tv_t},\qquad |\lambda_t|\le 2dK'/T,
\]
where $\lambda_t$ is $\delta K'$ times the sum of the spins at time $t$ of the neighbors of $x$. Given the sampled spins $v_{t_0},\dots,v_{t_{m-1}}$, the $m$ intervening segments are independent bridges. Define $\mathcal RF$ by averaging $F$ over the zero-longitudinal-field bridges, that is, under $\nu_0$, with those endpoints. Then $|\mathcal RF|\le1$, and $\mathcal RF$ depends only on the sampled spins and not on $\lambda$.

We compare the bridge laws under $\nu_\lambda$ and $\nu_0$ segment by segment; the $\ell^1$ distance of the two product laws is at most the sum of the distances on the segments. On one segment the tilt in the exponent is at most $2dK'/m$, so the ratio of tilted to untilted probabilities lies between $e^{-4dK'/m}$ and $e^{4dK'/m}$. The $\ell^1$ error per segment is therefore $O_{d,K}(1/m)$. For equal endpoints the zero-longitudinal-field probability of a nonconstant segment is at most
\[
 1-\frac{(\cosh(g/T))^{T/m}}{\cosh(g/m)}\le \frac{g^2}{2m^2}.
\]
In this case both laws put mass $O_{d,K,g}(m^{-2})$ off the constant segment, so their $\ell^1$ distance is $O_{d,K,g}(m^{-2})$; the at most $m$ such segments contribute $O_{d,K,g}(1/m)$. The number of segments with unequal endpoints is at most the number of flips of the full trajectory. The density of $\nu_\lambda$ with respect to $\nu_0$ is at most $e^{4dK}$, so the expected number of flips under $\nu_\lambda$ is at most $e^{4dK}$ times the zero-longitudinal-field expectation $T\sinh(g/T)\sinh((T-1)g/T)/\cosh g\le g\tanh g$. Adding the contributions of all segments gives
\[
 |\nu_\lambda(F)-\nu_\lambda(\mathcal RF)|\le C_1/m ,
\]
with $C_1$ depending only on $d,K,g$.
Since $\mathcal RF$ does not depend on $\lambda$, averaging over the trajectories in $P\setminus\{x\}$ gives $|\nu_{\eta,\kappa}(F)-\nu_{\eta,\kappa}(\mathcal RF)|\le C_1/m$, and the same with $\kappa'$.

By Step 2,
\[
 |\nu_{\eta,\kappa}(F)-\nu_{\eta,\kappa'}(F)|\le\frac{2C_1}m+|\nu_{\eta,\kappa}(\mathcal RF)-\nu_{\eta,\kappa'}(\mathcal RF)|.
\]
Since $\mathcal RF$ is a function of the sampled spins with values in $[-1,1]$, \eqref{eq:dis-sampled} with $\Psi=\mathcal RF$ bounds the last term by $8C_dKm(1+\ell)^{d-1}e^{-\ell/\xi_0}$. This proves the lemma with $C=\max\{8C_dK,2C_1\}$. The final bound follows from $m\le e^{\ell/(2\xi_0)}+1\le2e^{\ell/(2\xi_0)}$ and $m^{-1}\le e^{-\ell/(2\xi_0)}$.
\end{proof}

For a set $Y\subseteq U$ and $x\in Y$, fix the trajectories on $\Upsilon=Y\setminus\{x\}$. We separate the part of the conditional average that depends on the sphere.

\begin{lemma}[One-site resampling]\label{lem:dis-onesite}
Under the conditions of Lemma~\ref{lem:dis-column}, let $0<p<1$ with $p\ge p_\ell$. For $x\in Y$ and $F\in\mathcal F_Y$ there are $f_0\in\mathcal F_{Y\setminus\{x\}}$ and $f_1\in\mathcal F_{(Y\setminus\{x\})\cup S(x,\ell+1)}$, the same for every exterior perturbation, such that
\[
 \Phi_V(F)=(1-p)\Phi_V(f_0)+p\,\Phi_V(f_1).
\]
\end{lemma}

\begin{proof}[Proof of Lemma~\ref{lem:dis-onesite}]
Let $\Upsilon=Y\setminus\{x\}$ and $P=\overline B_{\rm gr}(x,\ell)\setminus \Upsilon$, so $P\cap Y=\{x\}$ and $\partial_{\rm out}P\subseteq\overline B_{\rm gr}(x,\ell+1)\subseteq U$. By Lemma~\ref{lem:dis-heatbath}, $\Phi_V(F)=\Phi_V(\EE_PF)$ with $\EE_PF=\nu_{\eta,\kappa}(F(\omega_{\Upsilon},\cdot))=:\Gamma(\omega_{\Upsilon},\kappa)$, where $\eta$ and $\kappa$ are the restrictions of $\omega$ to $\partial_{\rm out}P\cap\Upsilon$ and $\partial_{\rm out}P\setminus\Upsilon$. Fix a boundary configuration $\kappa_0$ and let $\gamma(\omega_{\Upsilon})$ be $\Gamma(\omega_{\Upsilon},\kappa_0)$ clipped to $[-(1-p),1-p]$. By Lemma~\ref{lem:dis-column}, $|\Gamma(\omega_\Upsilon,\kappa)-\Gamma(\omega_\Upsilon,\kappa_0)|\le p$; together with $|\Gamma|\leq1$ this gives $|\Gamma-\gamma|\leq p$. Take $f_0=\gamma/(1-p)$ and $f_1=(\Gamma-\gamma)/p$. Then $\EE_PF=(1-p)f_0+pf_1$, and the identity follows by linearity of $\Phi_V$.
\end{proof}

\subsection{Iteration through the buffer}\label{sec:dis-proof}

Write $\Xi=\Xi^{(T)}$ and start with $F_0=F$ on $Y_0=\partial_{\rm out}A$. In each round apply Lemma~\ref{lem:dis-onesite} once to each current site in turn. Choose $f_1$ with probability $p$ and $f_0$ otherwise, independently at each step. Write $F_j$ for the function after $j$ rounds and $Y_j$ for the set of sites on which it can depend.

Choosing $f_1$ adds at most $\Delta=|\{y\in\Z^d:|y|_1=\ell+1\}|$ sites. The sphere size $\Delta$ grows only polynomially in $\ell$, while $p_\ell$ decays exponentially up to a polynomial factor. By the bound on $p_\ell$ in Lemma~\ref{lem:dis-column}, we can therefore fix $\ell=\ell(d,K,g)$ with $p_\ell\Delta<1$, and take $p=p_\ell$, so that removing a site adds fewer than one new site on average.

When $Y_j$ is empty, $F_j$ is constant and $\Xi(F_j)=0$. When sites remain, the complex weights in $\Phi_V$ can amplify their contribution. We choose a round at which to stop so that even this contribution is small on average.

\begin{lemma}[Stopping the resampling inside the buffer]\label{lem:dis-stopped-resampling}
Let $V_1,V_2$ be Hermitian perturbations supported in $U^c\ne\varnothing$, and put $n=\lfloor r/[4(\ell+1)]\rfloor$. For all sufficiently large multiples $T$ of $m$ from Lemma~\ref{lem:dis-column} and every $F\in\mathcal F_{\partial_{\rm out}A}$, there is a stopping time $\tau\le n$ for the resampling choices such that
\[
 \begin{aligned}
 |\Xi(F_j)|&\le 2(\cosh g)^{|Y_j|}\one_{\{Y_j\ne\varnothing\}}
                  &&(0\le j\le\tau),\\
 \EE\!\left[(\cosh g)^{|Y_\tau|}\one_{\{Y_\tau\ne\varnothing\}}\right]
           &\le C_a e^{-cr}.
 \end{aligned}
\]
The expectation is over the resampling choices. The constants depend only on $d,K,g,a$.
\end{lemma}

\begin{proof}[Proof of Lemma~\ref{lem:dis-stopped-resampling}]
We construct the stopping time by controlling both the number of surviving sites in each generation and the total number of sites introduced by the iteration.

\proofstep{Step 1: parameters and small boxes}
The number $\Delta$ of sites at distance $\ell+1$ in $\Z^d$ bounds the number on the corresponding sphere in a free box or torus. Since $\Delta=O((1+\ell)^{d-1})$ and $p_\ell$ decays exponentially up to a polynomial factor, we can fix $\ell=\ell(d,K,g)$ with $\varrho:=p_\ell\Delta<1$. Put $p=p_\ell$ and $n=\lfloor r/[4(\ell+1)]\rfloor$.

For bounded $r$, take $\tau=0$; no resampling round is performed, and Step~2 is not needed. Lemma~\ref{lem:dis-variation} gives the first bound, since $\Xi$ vanishes on constants. Also $|Y_0|=|\partial_{\rm out}A|\le2d(2a+1)^d$, so the second bound holds after increasing $C_a$. On a torus of side $L\le4(\ell+1)$, the assumption $U^c\ne\varnothing$ implies $r\le2d(\ell+1)$, which is covered by this case. We may now take $r$ large and $L>4(\ell+1)$ on periodic boxes, so each resampling ball embeds in $\Z^d$. At a free boundary we use the clipped ball.

At fixed volume there are finitely many choices of the center and fixed sites. For every sufficiently large multiple $T$ of $m$ from Lemma~\ref{lem:dis-column}, Lemma~\ref{lem:dis-onesite} therefore applies simultaneously to all required updates. Fix such a $T$ and write $\Xi=\Xi^{(T)}$.

\proofstep{Step 2: the resampling martingale}
Let $F_0=F$ and $Y_0=\partial_{\rm out}A$. Given $F_j\in\mathcal F_{Y_j}$, generation $j+1$ processes the sites of $Y_j$ one at a time, in a fixed order. When a site $x$ is processed, the current function $G$ lies in $\mathcal F_Y$ for the current support $Y\ni x$. Lemma~\ref{lem:dis-onesite} gives $f_0$ and $f_1$. We toss a fresh coin that equals $1$ with probability $p$, independently of all earlier coins, and replace $G$ by $f_1$ if the coin is $1$ and by $f_0$ otherwise. The support becomes $(Y\setminus\{x\})\cup S(x,\ell+1)$ or $Y\setminus\{x\}$, respectively; sites that coincide are kept once. A site added by an update and not yet processed in this generation is carried forward to the next generation. After all sites of $Y_j$ are processed, let $F_{j+1}$ be the current function and $Y_{j+1}$ its support. Each generation moves the support at most $\ell+1$ steps away from $A$, so the sites of $Y_j$ lie at distance at most $1+j(\ell+1)$ from $A$. We run the procedure for $j<n$. Since $1+n(\ell+1)\le1+r/4<r$, every ball $\overline B_{\rm gr}(x,\ell+1)$ used in these generations lies in $U$, and all updates satisfy the hypotheses of Lemma~\ref{lem:dis-onesite}.

The functions $f_0,f_1$ do not depend on $V$, and the coin is independent of all earlier coins. Hence Lemma~\ref{lem:dis-onesite}, applied with $V=V_1$ and $V=V_2$, shows that the conditional expectation of $\Xi(G)$ for the new function $G$, given all earlier coins, equals $\Xi$ of the function before the update. If $Y_j=\varnothing$, then $F_j$ is constant and $\Xi(F_j)=0$. For a nonempty support, Lemma~\ref{lem:dis-variation} bounds each of the two exterior functionals uniformly in its perturbation. Together these facts give
\begin{equation}\label{eq:dis-variation}
 |\Xi(F_j)|\le2e^{c_g|Y_j|}\one_{\{Y_j\ne\varnothing\}},\qquad c_g=\log\cosh g .
\end{equation}
It remains to bound the expected weight on the right at a suitable generation.

\proofstep{Step 3: domination by a branching forest}
We construct, on the same probability space, a Galton--Watson forest with $|Y_0|$ roots and offspring distribution equal to $0$ with probability $1-p$ and to $\Delta$ with probability $p$, whose generation sizes $W_j$ satisfy $W_j\geq|Y_j|$ for $j\le n$. The nodes of generation $j$ are the sites of $Y_j$ (\emph{real} nodes) together with \emph{padding} nodes. The coin of a real node is the coin tossed when its site is processed. Every other node, that is, every padding node and every node in generation $n$ or later, receives its own independent coin with the same law. A node whose coin is $0$ has no children. A real node in generation $j<n$ whose coin is $1$, processed at $x$, has as children the sites of $S(x,\ell+1)$ that are new to the support at that update, at most $\Delta$ of them, together with padding nodes making $\Delta$ children in all. Every other node whose coin is $1$ has $\Delta$ padding children. Let $\mathcal G_j$ be the $\sigma$-algebra generated by the coins of all nodes in generations $0,\dots,j-1$. Then $F_j$ and $Y_j$ are $\mathcal G_j$-measurable, the coins of generation $j$ are independent of $\mathcal G_j$, and by Step~2 and the tower property $(\Xi(F_j))_{j\le n}$ is a martingale with respect to $(\mathcal G_j)$.

Every site of $Y_{j+1}$ entered the support as a new site during generation $j+1$ and was not removed afterwards, since only the processed sites of $Y_j$ are removed. Conversely, once added, a site is not removed again in that generation, because each site of $Y_j$ is processed only once and the unprocessed ones are still in the support. So each site is new at most once per generation, $Y_{j+1}$ is exactly the set of real nodes of generation $j+1$, and $|Y_j|\le W_j$ for $j\le n$. Each node with coin $1$ has exactly $\Delta$ children, so the forest is a Galton--Watson forest with mean offspring $\varrho=p\Delta<1$. In particular, survival up to generation $j$ has probability
\begin{equation}\label{eq:dis-survival}
 \PP(Y_j\neq\varnothing)\le\PP(W_j>0)\le\EE W_j=|Y_0|\varrho^j .
\end{equation}

The total population $N=\sum_{j\ge0}W_j$ has an exponential moment. Let $f(s)=1-p+ps^\Delta$. Since $f(1)=1$ and $f'(1)=\varrho<1$, choose $z>1$ and $\theta>0$ with $e^\theta f(z)\le z$. For one tree let $N_h$ be the number of nodes in its first $h+1$ generations. Induction on the height $h$, starting from $\EE e^{\theta N_0}=e^\theta\le e^\theta f(z)\le z$ and using the independence of the subtrees of the root, gives
\[
 \EE e^{\theta N_{h+1}}=e^\theta f\bigl(\EE e^{\theta N_h}\bigr)\le e^\theta f(z)\le z,
\]
since $f$ is increasing on $[0,\infty)$. Monotone convergence in $h$ and the independence of the $|Y_0|$ trees give
\begin{equation}\label{eq:dis-moment}
 \EE e^{\theta N}\le z^{|Y_0|}.
\end{equation}

\proofstep{Step 4: a stopping time}
To control the factor $e^{c_g|Y_j|}$ in~\eqref{eq:dis-variation}, we stop while the surviving support is small. Fix $\varepsilon>0$ with $c_g\varepsilon<\min\{-\log\varrho,\theta\}/2$, let $n_1=\lfloor n/(d+1)\rfloor$, and take $r$ so large that $\varepsilon n_1\geq1$. For $k=1,\dots,d$, \emph{block}~$k$ consists of the generations $j$ with $kn_1<j\leq(k+1)n_1$, and we put $s_k=(\varepsilon n_1)^k\geq1$. Since $(d+1)n_1\le n$, all blocks lie in $\{1,\dots,n\}$.

Define $\tau$ as the first $j$ in block $1$ with $|Y_j|\leq s_1$, if there is one; otherwise as the first $j$ in block $2$ with $|Y_j|\leq s_2$, if there is one; and so on through block $d$. For $k=1,\dots,d$ let $H_k$ be the event that $\tau$ is defined in block $k$, and let $H_0$ be the event that no block contains such a $j$; on $H_0$ put $\tau=n$. The events $H_0,\dots,H_d$ partition the probability space, and $\tau\le n$ is a bounded stopping time for $(\mathcal G_j)$.

On $H_1\cap\{Y_\tau\ne\varnothing\}$ we have $|Y_\tau|\le s_1$ and $Y_{n_1}\ne\varnothing$, since an empty support stays empty. By~\eqref{eq:dis-survival} with $j=n_1$,
\[
 \EE\bigl[e^{c_g|Y_\tau|}\one_{\{Y_\tau\ne\varnothing\}};H_1\bigr]
 \le |Y_0|\varrho^{n_1}e^{c_gs_1}\le |Y_0|e^{-n_1\log(1/\varrho)/2},
\]
where we used $s_1=\varepsilon n_1$ and $c_g\varepsilon<\log(1/\varrho)/2$.

On $H_k$ with $k\geq2$, we have $|Y_\tau|\leq s_k$, and $|Y_j|>s_{k-1}$ for all $n_1$ generations $j$ of block $k-1$. Since $W_j\ge|Y_j|$, this forces $N>n_1s_{k-1}$. By Markov's inequality and~\eqref{eq:dis-moment},
\[
 \EE\bigl[e^{c_g|Y_\tau|}\one_{\{Y_\tau\ne\varnothing\}};H_k\bigr]
 \le z^{|Y_0|}e^{-\theta n_1s_{k-1}+c_gs_k}\le z^{|Y_0|}e^{-\theta n_1/2},
\]
since $c_gs_k=c_g\varepsilon n_1s_{k-1}\le\frac\theta2n_1s_{k-1}$ and $s_{k-1}\geq1$.

On $H_0$, $|Y_j|>s_d$ for all generations $j$ of block $d$, so $N>n_1s_d=\varepsilon^dn_1^{d+1}$. The support lies in $U$, whose volume is at most $C(1+r)^d$. By Markov's inequality and~\eqref{eq:dis-moment},
\[
 \EE\bigl[e^{c_g|Y_\tau|}\one_{\{Y_\tau\ne\varnothing\}};H_0\bigr]
 \le z^{|Y_0|}\exp\bigl(c_gC(1+r)^d-\theta\varepsilon^dn_1^{d+1}\bigr).
\]
Since $n_1\ge r/[8(d+1)(\ell+1)]$ for large $r$, the exponent is at most $-r$ for all sufficiently large $r$.

Summing over $H_0,\ldots,H_d$ bounds the expected weight by $C_a e^{-cr}$, since $n_1$ grows linearly with $r$ and $|Y_0|\le2d(2a+1)^d$. Together with~\eqref{eq:dis-variation} this proves the two assertions, with constants depending only on $d,K,g,a$.
\end{proof}

\subsection{Influence of the exterior on local trajectories}\label{app:dis-influence}
We now conclude Lemma~\ref{lem:dis-path-influence}. For $0\le K'\le K<K_*(g,d)$ and Hermitian $V_1,V_2$ supported in $U^c$, the claim is
\[
 \sup_{F\in\mathcal F_{\partial_{\rm out}A}}
 \big|\Phi_{V_1}^{(T)}(F)-\Phi_{V_2}^{(T)}(F)\big|\le C_a e^{-cr}
\]
for all sufficiently large multiples $T$ of a fixed integer $m$. The constants $C_a,c,m$ are uniform in $K'$, the volume and the perturbations. The threshold for $T$ may depend on $K'$ and the volume.

\begin{proof}
If $U^c=\varnothing$, both perturbations are scalars and $\Xi^{(T)}=0$. Otherwise choose $\ell$ with $p_\ell\Delta<1$ as above. Let $T$ be a sufficiently large multiple of $m$ in Lemma~\ref{lem:dis-column}. For fixed $F\in\mathcal F_{\partial_{\rm out}A}$ use the stopping time $\tau$ of Lemma~\ref{lem:dis-stopped-resampling}. Since the functions $f_0,f_1$ in Lemma~\ref{lem:dis-onesite} are the same for $V_1$ and $V_2$, their random choice preserves $\Xi$ in expectation. Thus $\Xi(F_j)$ is a martingale up to the bounded time $\tau$. Optional stopping and the two bounds of Lemma~\ref{lem:dis-stopped-resampling} give
\begin{equation}\label{eq:dis-target}
 |\Xi(F)|=\big|\EE\,\Xi(F_\tau)\big|
 \le 2\EE\big[(\cosh g)^{|Y_\tau|}\one_{\{Y_\tau\ne\varnothing\}}\big]
 \le 2C_a e^{-cr}.
\end{equation}
The bound is uniform in $F,V_1,V_2$. Taking the supremum over $F$ proves the claim.
\end{proof}

\section{Critical slowing down in the TFIM}\label{sec:critical}
We prove the equilibrium and dynamical estimates combined in Appendix~\ref{sec:tfim-critical-outline}. Throughout this appendix $d=2$ and $K_*(g)=K_*(g,2)$.

We write $\Lambda=\Lambda_L$, $b\in\{\mathrm{free},\mathrm{per}\}$ for the boundary condition, $\sigma$ for the Gibbs state of $Q=Q^{K,g}_{L,b}$ in~\eqref{eq:tfim}, and $\lambda_L$ for the KMS spectral gap of its Gaussian CKG sampler (\cref{def:gap}). Let $d_{\rm gr}$ be the graph distance of $(\Lambda_L,E_{L,b})$, and for $k\geq1$ let $B_{\rm gr}(x,k)=\{y\in\Lambda:d_{\rm gr}(x,y)<k\}$ be the open graph ball. For integer $k$, since $d_{\rm gr}$ is at least the (periodic) $\ell^\infty$ distance, $|B_{\rm gr}(x,k)|\le(2k-1)^2$; each sphere $\{y:d_{\rm gr}(x,y)=n\}$ of radius $n\ge1$ has at most $4n$ sites.

\subsection{Longitudinal correlations at the critical point}\label{app:critical-static}
Proposition~\ref{prop:signal} asserts that for $g\ge0$, $K=K_*(g)$ and $L\ge8$, under either boundary condition there are sites $x,y\in\Lambda_L$ with
\[
 d_{\rm gr}(x,y)\ge L/8,\qquad \Tr(\sigma Z_xZ_y)\ge\frac{1}{8K_*(g)e^{2g}L}.
\]
We first bound the sum of the correlations from the center of a free box to its boundary and then choose one boundary site.

\subsubsection{The exit inequality at the phase boundary}\label{sec:static-exit}
In this part of the proof, $K$ and $g$ vary, and we display the dependence on them. We use the boxes $B_r=\{0,\dots,2r\}^2$ with centers $o_r=(r,r)$, the magnetizations $m_R$, $m_\infty$, $m^*$ and the ordered set $\mathcal O(g)$ of Appendix~\ref{sec:static-peierls}.

For an integer $r\geq0$ let $\partial_EB_r$ be the set of the $4(2r+1)$ nearest-neighbor bonds $e=\{a_e,b_e\}$ of $\Z^2$ with $a_e\in B_r$ and $b_e\notin B_r$. For $a\in B_r$ let
\[
 C^{(r)}_{a}(K,g):=\langle Z_{o_r}Z_a\rangle_{B_r}^{\varnothing,0},\qquad
 \overline C^{(r)}_a(K,g):=\int_0^1\langle Z_{o_r}(u)Z_a\rangle_{B_r}^{\varnothing,0}\,du
\]
be the equal-time and the imaginary-time averaged longitudinal two-point functions in the free box $B_r$ at zero longitudinal field, that is, in the Gibbs state of the Hamiltonian $Q_{B_r}^{\varnothing,0}$ of~\eqref{eq:QDv}. By the continuity statement of Lemma~\ref{lem:trotter-fk}, both are continuous in $(K,g)\in[0,\infty)^2$.

\begin{proposition}[Exit inequality]\label{prop:exit}
Let $K,g\geq0$ with $m^*(K,g)>0$. Then for every integer $r\geq0$,
\begin{equation}\label{eq:exit}
 1\leq K\sum_{e\in\partial_EB_r}\overline C^{(r)}_{a_e}(K,g)\leq Ke^{2g}\sum_{e\in\partial_EB_r}C^{(r)}_{a_e}(K,g).
\end{equation}
\end{proposition}

The time average $\overline C^{(r)}_a$ appears naturally in the proof of the exit inequality, and the following lemma compares it with $C^{(r)}_a$.

\begin{lemma}[Comparison of imaginary-time and equal-time correlations]\label{lem:time-compression}
Let $(D,E(D))$, $\mathbf K$ and $\mathbf h$ be as in Lemma~\ref{lem:trotter-fk}, and let $x,y\in D$. If $g>0$, then $\phi_T((x,0)\leftrightarrow(y,t))\leq e^{2g}\phi_T((x,0)\leftrightarrow(y,0))$ for all $T\geq3$ and $t\in\Z_T$. For every $g\geq0$ and $u\in[0,1]$, $\langle Z_x(u)Z_y\rangle\leq e^{2g}\langle Z_xZ_y\rangle$. In particular $\overline C^{(r)}_a(K,g)\leq e^{2g}C^{(r)}_a(K,g)$ for all $K,g\geq0$, $r\geq0$ and $a\in B_r$.
\end{lemma}

\begin{proof}
Let $g>0$ and $T\geq3$, and let $\mathcal R_y$ be the event that all $T$ temporal edges at $y$ are open. By \ref{fk:fe} and successive conditioning, $\phi_T(\mathcal R_y)\geq(\tanh J_T)^T=e^{-2g}$. On $\mathcal R_y$ all points $(y,s)$, $s\in\Z_T$, are connected to each other, so $\{(x,0)\leftrightarrow(y,t)\}\cap\mathcal R_y\subseteq\{(x,0)\leftrightarrow(y,0)\}$. Both events on the left are increasing, so \ref{fk:fkg} gives
\[
 \phi_T\bigl((x,0)\leftrightarrow(y,0)\bigr)\geq\phi_T\bigl((x,0)\leftrightarrow(y,t)\bigr)\,\phi_T(\mathcal R_y)\geq e^{-2g}\phi_T\bigl((x,0)\leftrightarrow(y,t)\bigr).
\]
This is the first claim. For the second, let first $g>0$, take $t=t_T=\min(\lfloor uT\rfloor,T-1)$, so that $t_T/T\to u$, and let $T\to\infty$ using Lemma~\ref{lem:trotter-fk}\ref{it:B-tfk-conn}--\ref{it:B-tfk-time}. At $g=0$ the inequality follows by letting $g\downarrow0$, using the continuity statement of Lemma~\ref{lem:trotter-fk}. The last claim is the case $D=B_r$, uniform coupling $K$, $\mathbf h=0$, $x=o_r$ and $y=a$, integrated over $u\in[0,1]$.
\end{proof}

The proof of the exit inequality applies a Simon--Lieb inequality to the space--time graph. Inequalities of this type go back to Simon~\cite{Simon1980} and Lieb~\cite{Lieb1980}. For infinite-volume plus states on transitive graphs, the inequality below, with the factor $\tanh J_e$, is~\cite[Lemma~2.7]{DCT2016}, where it is proved with random currents. We need it on finite graphs, where a ghost is an ordinary vertex, and give a short switching proof.

\begin{lemma}[Simon--Lieb inequality]\label{lem:B-simon-lieb}
Let $G=(V,E)$ be a finite graph without loops, possibly with parallel edges, with couplings $J_e\geq0$. Let $A\subseteq V$, $a\in A$ and $b\in V\setminus A$, let $\partial_EA$ be the set of edges $e$ with one endpoint $u_e\in A$ and the other $w_e\notin A$, and let $G_A$ be the subgraph induced by $A$, with the same couplings. Then
\[
 \phi_G(a\leftrightarrow b)\leq\sum_{e\in\partial_EA}\tanh(J_e)\,\phi_{G_A}(a\leftrightarrow u_e)\,\phi_G(w_e\leftrightarrow b).
\]
Equivalently, $\langle s_as_b\rangle_{\mu_G}\leq\sum_{e\in\partial_EA}\tanh(J_e)\langle s_as_{u_e}\rangle_{\mu_{G_A}}\langle s_{w_e}s_b\rangle_{\mu_G}$. In particular, if $b=\mathfrak g$ is a ghost, then $\langle s_a\rangle_{\mu_G^{\mathfrak g+}}\leq\sum_{e\in\partial_EA}\tanh(J_e)\langle s_as_{u_e}\rangle_{\mu_{G_A}}\langle s_{w_e}\rangle_{\mu_G^{\mathfrak g+}}$.
\end{lemma}

\begin{proof}
The three forms are equivalent by~\eqref{eq:B-es}; we prove the second through the high-temperature expansion. For a finite graph $G'=(V',E')$ with couplings $J_e\geq0$ and $F\subseteq E'$, let $t^F=\prod_{e\in F}t_e$ with $t_e=\tanh J_e$, and let $\partial F$ be the set of vertices of odd degree in $(V',F)$. Expanding $e^{J_es_{e^-}s_{e^+}}=\cosh J_e\,(1+t_es_{e^-}s_{e^+})$ gives $\langle s_cs_d\rangle_{\mu_{G'}}=Z_{G'}(\{c\}\triangle\{d\})/Z_{G'}(\varnothing)$, where $Z_{G'}(S)=\sum_{F\subseteq E':\,\partial F=S}t^F$ and $Z_{G'}(\varnothing)\geq1$. Let $E_A$ be the edge set of $G_A$. Dividing the following inequality by $Z_G(\varnothing)Z_{G_A}(\varnothing)$ gives the claim, so it suffices to show
\begin{equation}\label{eq:B-sl-ht}
 Z_G(\{a,b\})\,Z_{G_A}(\varnothing)\leq\sum_{e\in\partial_EA}t_e\,Z_G(\{w_e\}\triangle\{b\})\,Z_{G_A}(\{a\}\triangle\{u_e\}).
\end{equation}

We first attach to each $H\subseteq E$ with $\partial H=\{a,b\}$ an exit edge and a path. Let $C$ be the set of vertices joined to $a$ by paths of edges in $H\cap E_A$, so $a\in C\subseteq A$ and $b\notin C$. Summing degrees over $C$, the number of edges of $H$ with exactly one endpoint in $C$ has the parity of $|C\cap\partial H|=1$, so there is such an edge. It is not in $E_A$, since its other endpoint would then lie in $C$; hence it lies in $\partial_EA$, with endpoint $u_e\in C$. Fix, for every such $H$, one such edge $e_H$ and the edge set $P_H\subseteq H\cap E_A$ of a self-avoiding path from $a$ to $u_{e_H}$, so that $\partial P_H=\{a\}\triangle\{u_{e_H}\}$.

The left side of~\eqref{eq:B-sl-ht} is the sum of $t^{F_1}t^{F_2}$ over pairs with $\partial F_1=\{a,b\}$, $F_2\subseteq E_A$ and $\partial F_2=\varnothing$. For such a pair let $H=F_1\triangle F_2$, so $\partial H=\{a,b\}$, and map $(F_1,F_2)$ to $(e_H,\,F_1\triangle P_H\triangle\{e_H\},\,F_2\triangle P_H)$. The image is a term of the right side: the boundaries are $\{a,b\}\triangle\bigl(\{a\}\triangle\{u_{e_H}\}\bigr)\triangle\{u_{e_H},w_{e_H}\}=\{w_{e_H}\}\triangle\{b\}$ and $\{a\}\triangle\{u_{e_H}\}$, and $F_2\triangle P_H\subseteq E_A$. The map is injective: the symmetric difference of the last two entries and $\{e_H\}$ is $H$, which determines $P_H$ and then $(F_1,F_2)$. It preserves weights: $e_H\in H\setminus E_A$ lies in $F_1\setminus F_2$; each edge of $P_H\subseteq H$ lies in exactly one of $F_1,F_2$ and is moved to the other; all other edges keep their membership. Thus $t^{F_1}t^{F_2}=t_{e_H}\,t^{F_1\triangle P_H\triangle\{e_H\}}\,t^{F_2\triangle P_H}$, and~\eqref{eq:B-sl-ht} follows since all weights are nonnegative.
\end{proof}

\begin{proof}[Proof of Proposition~\ref{prop:exit}]
The second inequality is Lemma~\ref{lem:time-compression}. For the first, fix $r$, an integer $R>r$ and $v>0$, and center $B_r$ inside $B_R$, so that $o_r$ is identified with $o_R$. Let $W=B_R\setminus B_r$ and abbreviate $P(z)=\langle Z_z\rangle_{B_R}^{W,v}$, the magnetization at $z$ when the field $v$ acts only outside the hole $B_r$.

\proofstep{Step 1: a finite Simon--Lieb inequality}
Let $g>0$, $T\geq3$, and let $G_T$ be the Trotter graph of $Q_{B_R}^{W,v}$. Apply Lemma~\ref{lem:B-simon-lieb} with $A=B_r\times\Z_T$, $a=(o_R,0)$ and $b=\mathfrak g\notin A$. Since $W\cap B_r=\varnothing$, no ghost edge meets $A$, and $\partial_EA$ consists of the spatial edges $\{(a_e,t),(b_e,t)\}$, $e\in\partial_EB_r$, $t\in\Z_T$, all with coupling $K/T$ ($b_e\in B_R$ as $R>r$). The graph $G_A$ is the Trotter graph of $Q_{B_r}^{\varnothing,0}$ without its isolated ghost; write $\phi_T^{B_r}$ for its random-cluster measure. By rotation invariance, $\phi_T((b_e,t)\leftrightarrow\mathfrak g)=\phi_T((b_e,0)\leftrightarrow\mathfrak g)$. Since $\tanh\frac KT\leq\frac KT$ and $\frac1T\sum_{t\in\Z_T}f(t)=\int_0^1f(\lfloor uT\rfloor)\,du$, Lemma~\ref{lem:B-simon-lieb} gives
\[
 \phi_T\bigl((o_R,0)\leftrightarrow\mathfrak g\bigr)\leq K\sum_{e\in\partial_EB_r}\Bigl(\int_0^1\phi^{B_r}_T\bigl((o_R,0)\leftrightarrow(a_e,\lfloor uT\rfloor)\bigr)\,du\Bigr)\,\phi_T\bigl((b_e,0)\leftrightarrow\mathfrak g\bigr).
\]
Let $T\to\infty$. The two connection probabilities to $\mathfrak g$ converge to $P(o_R)$ and $P(b_e)$ by Lemma~\ref{lem:trotter-fk}\ref{it:B-tfk-conn}, and the integral converges to $\overline C^{(r)}_{a_e}(K,g)$ by Lemma~\ref{lem:trotter-fk}\ref{it:B-tfk-time} and dominated convergence. Hence
\begin{equation}\label{eq:exit-finite}
 P(o_R)\leq K\sum_{e\in\partial_EB_r}\overline C^{(r)}_{a_e}(K,g)\,P(b_e).
\end{equation}
Both sides are continuous in $g\in[0,\infty)$ by Lemma~\ref{lem:trotter-fk}, so~\eqref{eq:exit-finite} also holds at $g=0$.

\proofstep{Step 2: restoring the field in the hole}
For $g>0$, the measures $\mu_T^+$ of $Q_{B_R}^{W,v}$ and of $Q_{B_R}^{B_R,v}$ differ by a density proportional to $\exp(\frac vT\sum_{x\in B_r,\,t\in\Z_T}\sigma_{x,t})$, which takes values in $[e^{-v|B_r|},e^{v|B_r|}]$. Hence the normalized density lies in $[e^{-2v|B_r|},e^{2v|B_r|}]$, and the expectations of $\sigma_{o_R,0}$ differ by at most $\epsilon_r(v):=e^{2v(2r+1)^2}-1$. By Lemma~\ref{lem:trotter-fk}\ref{it:B-tfk-law}, first for $g>0$ and then by continuity for $g\geq0$, $P(o_R)\geq m_R(K,g,v)-\epsilon_r(v)$.

\proofstep{Step 3: thermodynamic limits}
For each $e\in\partial_EB_r$, $b_e$ is at $\ell^\infty$-distance $r+1$ from $o_R$, so $B_R$ is contained in the translate of $B_{R+r+1}$ centered at $b_e$. Since $W\subseteq B_R$, Lemma~\ref{lem:static-mono} and translation invariance give $P(b_e)\leq\langle Z_{b_e}\rangle_{B_R}^{B_R,v}\leq m_{R+r+1}(K,g,v)$. Since $K\overline C^{(r)}_{a_e}(K,g)\geq0$ by Lemma~\ref{lem:static-mono}, we may insert this bound and Step~2 into~\eqref{eq:exit-finite}. Letting $R\to\infty$ gives
\[
 m_\infty(K,g,v)-\epsilon_r(v)\leq K\sum_{e\in\partial_EB_r}\overline C^{(r)}_{a_e}(K,g)\,m_\infty(K,g,v).
\]
Letting $v\downarrow0$ gives $m^*\leq K\sum_e\overline C^{(r)}_{a_e}\,m^*$, and dividing by $m^*>0$ gives the first inequality of~\eqref{eq:exit}.
\end{proof}

\begin{corollary}[Exit inequality at the threshold]\label{cor:exit-threshold}
For every $g\geq0$ and every integer $r\geq0$, the inequalities~\eqref{eq:exit} hold at $K=K_*(g)$. Consequently $K_*(g)\geq\frac14$ for every $g\geq0$, and more precisely $K_*(g)\geq\frac{g}{4\tanh g}$ for $g>0$.
\end{corollary}

\begin{proof}
By Proposition~\ref{prop:Kstar}\ref{it:prelim-Kstar-finite},\ref{it:prelim-Kstar-phase}, $K_*(g)<\infty$ and $K_n:=K_*(g)+1/n\in\mathcal O(g)$ for $n\geq1$. Thus Proposition~\ref{prop:exit} applies at each $K_n$. Since $K\mapsto\overline C^{(r)}_a(K,g)$ and $K\mapsto C^{(r)}_a(K,g)$ are continuous,~\eqref{eq:exit} passes to the limit $n\to\infty$. This proves the first assertion.

For the lower bounds on $K_*(g)$ take $r=0$. Then $B_0=\{o_0\}$, all four exit bonds have $a_e=o_0$, and $C^{(0)}_{o_0}=\langle Z_{o_0}^2\rangle=1$. At $g=0$ the second inequality of~\eqref{eq:exit} thus reads $1\leq4K_*(0)$, and $K_*(g)\geq K_*(0)\geq\frac14$ by Proposition~\ref{prop:Kstar}\ref{it:prelim-Kstar-phase}. For $g>0$, $Q_{B_0}^{\varnothing,0}=-gX$ and $ZXZ=-X$ give $\Tr(e^{(1-u)gX}Ze^{ugX}Z)=\Tr e^{(1-2u)gX}=2\cosh((1-2u)g)$, so
\[
 \overline C^{(0)}_{o_0}(K,g)=\int_0^1\frac{\cosh((1-2u)g)}{\cosh g}\,du=\frac{\tanh g}g .
\]
The first inequality of~\eqref{eq:exit} at $r=0$ thus reads $1\leq4K_*(g)\tanh(g)/g$, which is the last assertion.
\end{proof}

\subsubsection{A lower bound on the critical two-point function}\label{sec:static-signal}
\begin{proof}[Proof of Proposition~\ref{prop:signal}]
Let $r=\lfloor L/4\rfloor\geq2$. By Corollary~\ref{cor:exit-threshold}, the second inequality of~\eqref{eq:exit} holds at $K_*(g)$. Since $|\partial_EB_r|=4(2r+1)\leq8(r+1)$ and $r+1\leq L$, there is $e\in\partial_EB_r$ with $C^{(r)}_{a_e}(K,g)\geq(8(r+1)K_*e^{2g})^{-1}\geq c_*/L$. Since $2r+1\leq L$, the box $B_r$ embeds into $\Lambda_L$ as $\{0,\dots,2r\}^2$; let $x,y$ be the images of $o_r$ and $a_e$. The embedding maps $(B_r,E(B_r))$ onto a subgraph of $(\Lambda_L,E_{L,b})$, so Lemma~\ref{lem:static-mono} (with $u=0$) gives $\Tr(\sigma Z_xZ_y)\geq C^{(r)}_{a_e}\geq c_*/L$. Finally $a_e$ lies on the boundary of $B_r$, so one coordinate of $y-x$ equals $\pm r$. Since $r\leq L/4$, the distance of this coordinate in $\Z_L$ is also $r$, so $d_{\rm gr}(x,y)\geq r\geq L/8$ for $L\geq8$.
\end{proof}

\begin{remark}\label{rem:signal-classical}
At $g=0$, \cref{prop:signal} is the familiar statement that the critical classical Ising model has two sites at distance at least $L/8$ with two-point function at least $c/L$. For the classical model, Lemma~\ref{lem:B-simon-lieb} applied directly gives $4\tanh K_*(0)\geq1$, i.e.\ $K_*(0)\geq\frac12\log\frac53$, which is slightly better than the bound $K_*(0)\geq\frac14$ of Corollary~\ref{cor:exit-threshold}. The loss occurs in Step~1 of the proof of Proposition~\ref{prop:exit}, where Lemma~\ref{lem:B-simon-lieb} treats the $T$ time copies of an exit bond as separate edges and pays $T\tanh\frac KT\to K$ instead of $\tanh K<K$.

For $g>0$, the analogous inputs in~\cite{BG2009} come from sharpness of the transition. The argument here uses only the definition of $K_*(g)$ as an infimum, monotonicity, the Peierls bound and the finite-volume Simon--Lieb inequality. Since only the finite-box correlations $C^{(r)},\overline C^{(r)}$ are passed to the limit, it needs no continuity of $m^*$ in $K$, no information on $m^*(K_*(g),g)$ and no infinite-volume susceptibility.
\end{remark}

\subsection{From the CKG spectral gap to the correlation length}\label{app:critical-clustering}

We prove Theorem~\ref{thm:sqrt-clustering}. For fixed $K,g\ge0$, there are $C,a>0$ such that for $L\ge3$ and either boundary condition,
\[
 |\Tr(\sigma Z_xZ_y)|\le C\exp\!\left[-a\,d_{\rm gr}(x,y)\min\{\sqrt{\lambda_L},1\}\right]
 \qquad (x,y\in\Lambda_L).
\]

Our strategy follows Masaoka, Soejima and Watanabe~\cite{MSW2025,MSW2025Ising}. For Glauber dynamics of the critical classical Ising model on tori of any dimension, they combined a Simon--Lieb lower bound on correlations with the theorem of Gosset and Huang~\cite{GH2016} that the correlation length of a gapped frustration-free Hamiltonian is at most of order the inverse square root of its gap. Applied to the local frustration-free Hamiltonian associated with the dynamics, this gives $\lambda_L\le C(\log L/L)^2$~\cite[Eq.~(38)]{MSW2025Ising}. The parent Hamiltonian $\mathsf G$ of the Gaussian CKG sampler is frustration-free, since $\mathsf G_x\Omega=0$ for every $x$, but for $g>0$ it is only quasi-local. The new ingredient is therefore a locality bound for the heat semigroup $e^{-t\mathsf G}$ (\cref{def:heat-local}), which we prove at every $(K,g)$ (\cref{thm:heat-local}). The resulting \cref{thm:sqrt-clustering} is a quantitative form, for the parent Hamiltonian of a Gibbs sampler, of the principle that a spectral gap implies decay of correlations~\cite{HK2006,NS2006}.

\subsubsection{Filtering the heat operator}\label{sec:crit-filter}
We first show that a locality bound for matrix elements of the heat semigroup $e^{-k\mathsf G}$ (\cref{def:heat-local}) turns a spectral gap $\lambda_L$ into decay of $\Tr(\sigma Z_xZ_y)$ on the length scale $\max(\lambda_L^{-1/2},1)$ (\cref{prop:heat-to-cluster}). From here to the end of the section, $K,g\geq0$ are fixed, and all constants depend only on $(K,g)$.

For $x\in\Lambda$ let $\mathsf Z_x:=\mathsf L_{Z_x}$, an operator on $\mathfrak h$ of norm one supported in $\{x\}$. Since $\Tr(\sigma Z_x)=0$ by the global spin-flip symmetry $\prod_xX_x$,
\begin{equation}\label{eq:born-hs}
 \langle\Omega|\mathsf Z_x|\Omega\rangle=0,\qquad\|\mathsf Z_x\Omega\|=1,\qquad \langle\Omega|\mathsf Z_x\mathsf Z_y|\Omega\rangle=\Tr\bigl(\sigma^{1/2}Z_xZ_y\sigma^{1/2}\bigr)=\Tr(\sigma Z_xZ_y).
\end{equation}

\begin{definition}[Locality bound for heat-semigroup matrix elements]\label{def:heat-local}
We say that the Gaussian CKG sampler of the TFIM at $(K,g)$ satisfies the \emph{locality bound for heat-semigroup matrix elements} with constants $C,\varkappa\geq0$ and $\varrho>0$ if, for all $L\geq3$, both boundary conditions, all $x,y\in\Lambda_L$ and all $k\in\N$,
\[
 \bigl|\langle\Omega|\mathsf Z_xe^{-k\mathsf G}\mathsf Z_y|\Omega\rangle-\langle\Omega|\mathsf Z_x\mathsf Z_y|\Omega\rangle\bigr|\leq Ce^{\varkappa k-\varrho\,d_{\rm gr}(x,y)} .
\]
We take $L\geq3$ so that $(\Lambda_L,E_{L,\mathrm{per}})$ is a simple graph.
\end{definition}

\begin{proposition}[From semigroup locality to decay of longitudinal correlations]\label{prop:heat-to-cluster}
If the bound of \cref{def:heat-local} holds at $(K,g)$ with constants $(C,\varkappa,\varrho)$, then for all $L\geq3$, both boundary conditions and all $x,y\in\Lambda_L$,
\[
 |\Tr(\sigma Z_xZ_y)|\leq(2C+2e)\exp\bigl(-a\,d_{\rm gr}(x,y)\min(\sqrt{\lambda_L},1)\bigr),\qquad a=\frac\varrho{4(\varkappa+4)}.
\]
\end{proposition}

\begin{proof}
Fix $L$, $b$ and $x,y\in\Lambda_L$, and let $\ell=d_{\rm gr}(x,y)$ and $\bar\lambda_L=\min(\sqrt{\lambda_L},1)$. We apply Proposition~\ref{prop:signal-estimate} below to $\mathsf G$ on $\mathfrak h$, with $A=\mathsf Z_x\Omega$, $Y=\mathsf Z_y\Omega$ and a degree $m$ proportional to $\ell$. Its hypotheses hold with $\delta=\lambda_L>0$: $\mathsf G\geq0$ is self-adjoint with $\mathsf G\Omega=0$ by~\eqref{eq:parent-def} and \cref{lem:gradient}\ref{it:grad-dark}, $\langle\psi|\mathsf G|\psi\rangle\geq\lambda_L\|\psi\|^2$ for $\psi\perp\Omega$ by \cref{def:gap}, and $\|A\|=\|Y\|=1$ and $Y\perp\Omega$ by~\eqref{eq:born-hs}. Moreover, since $\mathsf Z_x$ is self-adjoint, $\langle A,Y\rangle=\langle\Omega|\mathsf Z_x\mathsf Z_y|\Omega\rangle$ and $\langle A|e^{-k\mathsf G}|Y\rangle=\langle\Omega|\mathsf Z_xe^{-k\mathsf G}\mathsf Z_y|\Omega\rangle$.

Let $\xi=\varrho/(2(\varkappa+4))$ and $m=\lfloor\xi\ell\rfloor$. Since $\varkappa\geq0$, \cref{def:heat-local} bounds the moment errors for $0\leq k\leq m$ by $\varepsilon=Ce^{\varkappa m-\varrho\ell}$. Using $m+1\leq e^m$, $7\leq e^2$, $(\varkappa+3)m\leq(\varkappa+4)\xi\ell=\varrho\ell/2$ and $a\leq\varrho/2$,
\[
 2(m+1)7^m\varepsilon\leq2Ce^{(\varkappa+3)m-\varrho\ell}\leq2Ce^{-\varrho\ell/2}\leq2Ce^{-a\ell\bar\lambda_L}.
\]
Since $m>\xi\ell-1$, $\bar\lambda_L\leq1$ and $a=\xi/2$, the second term of Proposition~\ref{prop:signal-estimate} satisfies $2e^{-m\bar\lambda_L/2}\leq2e^{\bar\lambda_L/2}e^{-\xi\ell\bar\lambda_L/2}\leq2e\,e^{-a\ell\bar\lambda_L}$. Adding the two bounds and using $\langle A,Y\rangle=\Tr(\sigma Z_xZ_y)$ from~\eqref{eq:born-hs} proves the claim.
\end{proof}

The proof of \cref{prop:heat-to-cluster} rests on the following estimate for an abstract nonnegative operator with a spectral gap. Chebyshev polynomials in $e^{-\mathsf G}$ achieve the decay rate $\sqrt{\lambda_L}$ on $\Omega^\perp$, whereas powers of $e^{-\mathsf G}$ achieve only the rate $\lambda_L$. This square-root gain, familiar from the detectability lemma and approximate ground-state projections~\cite{AALV2009,AKLV2013}, produces the length scale $\lambda_L^{-1/2}$.

\begin{proposition}[Bounding the overlap by heat-semigroup moments]\label{prop:signal-estimate}
Let $\mathsf G\geq0$ be a self-adjoint operator on a finite-dimensional Hilbert space with $\mathsf G\Omega=0$ for a unit vector $\Omega$, and let $\delta>0$ satisfy $\langle\psi|\mathsf G|\psi\rangle\geq\delta\|\psi\|^2$ for all $\psi\perp\Omega$. Let $A,Y$ be vectors with $\|A\|,\|Y\|\leq1$ and $Y\perp\Omega$, let $m\in\N$ and $\varepsilon\geq0$, and suppose $|\langle A|e^{-k\mathsf G}|Y\rangle-\langle A,Y\rangle|\leq\varepsilon$ for $0\leq k\leq m$. Then
\[
 |\langle A,Y\rangle|\leq2(m+1)7^m\varepsilon+2e^{-m\min(\sqrt\delta,1)/2}.
\]
\end{proposition}

\begin{proof}
Let $\mathsf M=e^{-\mathsf G}$, whose spectrum lies in $[0,1]$. We use the filter $P_{m,\eta}$ of Lemma~\ref{lem:cheb-filter} and the moment estimate of Lemma~\ref{lem:moment-read}, both proved at the end of this subsection. Let $\bar\delta=\min(\delta,1)$, $\eta=1-e^{-\bar\delta}\in[0,1)$ and $P=P_{m,\eta}$. Since $\eta\geq\bar\delta-\bar\delta^2/2\geq\bar\delta/2$ for $\bar\delta\leq1$, we have $\sqrt\eta\geq\frac12\min(\sqrt\delta,1)$. The subspace $\Omega^\perp$ is invariant under $\mathsf M$, and the spectrum of $\mathsf M|_{\Omega^\perp}$ lies in $[0,e^{-\delta}]\subseteq[0,1-\eta]$. By Lemma~\ref{lem:cheb-filter} and the spectral theorem, $\|P(\mathsf M)Y\|\leq2e^{-m\sqrt\eta}\|Y\|\leq2e^{-m\min(\sqrt\delta,1)/2}$. Write
\[
 \langle A,Y\rangle=\bigl(\langle A,Y\rangle-\langle A|P(\mathsf M)|Y\rangle\bigr)+\langle A|P(\mathsf M)|Y\rangle .
\]
By Lemma~\ref{lem:cheb-filter}, $P$ satisfies the hypotheses of Lemma~\ref{lem:cheb-expansion}, and $\mathsf M^k=e^{-k\mathsf G}$, so Lemma~\ref{lem:moment-read} bounds the first term by $2(m+1)7^m\varepsilon$. The second term is at most $\|A\|\,\|P(\mathsf M)Y\|\leq2e^{-m\min(\sqrt\delta,1)/2}$.
\end{proof}

It remains to prove the lemmas used in the proof of \cref{prop:signal-estimate}. Let $\mathrm T_m$ denote the Chebyshev polynomials of the first kind, $\mathrm T_m(\cos\phi)=\cos(m\phi)$. Thus $\mathrm T_0=1$, $\mathrm T_1(s)=s$, $|\mathrm T_m|\leq1$ on $[-1,1]$, $\mathrm T_m(1)=1$, $\mathrm T_m(\cosh u)=\cosh(mu)$, and $\mathrm T_{m+2}(s)=2s\mathrm T_{m+1}(s)-\mathrm T_m(s)$.

\begin{lemma}[Chebyshev filter]\label{lem:cheb-filter}
For $m\in\N$ and $\eta\in[0,1)$ let
\[
 P_{m,\eta}(s)=\frac{\mathrm T_m\bigl(\frac{2s}{1-\eta}-1\bigr)}{\mathrm T_m\bigl(\frac{1+\eta}{1-\eta}\bigr)} .
\]
Then $P_{m,\eta}$ is a real polynomial of degree at most $m$ with $P_{m,\eta}(1)=1$, $|P_{m,\eta}|\leq1$ on $[0,1]$, and $|P_{m,\eta}|\leq2e^{-m\sqrt\eta}$ on $[0,1-\eta]$.
\end{lemma}

\begin{proof}
On $[0,1-\eta]$ the argument of the numerator lies in $[-1,1]$, so $|P_{m,\eta}|\leq\mathrm T_m(\frac{1+\eta}{1-\eta})^{-1}\leq1$. On $[1-\eta,1]$ the argument lies in $[1,\frac{1+\eta}{1-\eta}]$, where $\mathrm T_m$ is positive and nondecreasing, so $0<P_{m,\eta}\leq P_{m,\eta}(1)=1$. Finally $\cosh\sqrt\eta\leq e^{\eta/2}\leq(1-\eta)^{-1}\leq\frac{1+\eta}{1-\eta}$, hence $\mathrm T_m(\frac{1+\eta}{1-\eta})\geq\cosh(m\sqrt\eta)\geq\frac12e^{m\sqrt\eta}$, which gives the bound on $[0,1-\eta]$.
\end{proof}

\begin{lemma}[Bounded Chebyshev expansion]\label{lem:cheb-expansion}
Let $P$ be a real polynomial of degree at most $m$ with $|P|\leq1$ on $[0,1]$ and $P(1)=1$. Then $P(s)=\sum_{j=0}^mc_j\mathrm T_j(2s-1)$ with $|c_j|\leq2$ and $\sum_jc_j=1$.
\end{lemma}

\begin{proof}
The polynomial $p(u)=P(\frac{1+u}2)$ has degree at most $m$ and $|p|\leq1$ on $[-1,1]$, so $p=\sum_{j\leq m}c_j\mathrm T_j$ with $c_0=\frac1\pi\int_0^\pi p(\cos\phi)\,d\phi$ and $c_j=\frac2\pi\int_0^\pi p(\cos\phi)\cos(j\phi)\,d\phi$ for $j\geq1$. Hence $|c_j|\leq2$. Evaluating at $u=1$ gives $\sum_jc_j=p(1)=1$.
\end{proof}

\begin{lemma}[Bounding polynomial matrix elements by moments]\label{lem:moment-read}
Let $\mathsf M$ be a bounded operator on a Hilbert space, $A,Y$ vectors, $m\in\N$ and $\varepsilon\geq0$ with $|\langle A|\mathsf M^k|Y\rangle-\langle A,Y\rangle|\leq\varepsilon$ for $0\leq k\leq m$. Then for every $P$ as in Lemma~\ref{lem:cheb-expansion},
\[
 \bigl|\langle A|P(\mathsf M)|Y\rangle-\langle A,Y\rangle\bigr|\leq2(m+1)7^m\varepsilon .
\]
\end{lemma}

\begin{proof}
Let $F(n,k)=\langle A|\mathsf M^k\mathrm T_n(2\mathsf M-1)|Y\rangle-\langle A,Y\rangle$. We show by induction on $n$ that
\begin{equation}\label{eq:crit-moment-induction}
 |F(n,k)|\leq7^n\varepsilon\qquad\text{whenever }n+k\leq m .
\end{equation}
For $n=0$ this is the hypothesis, since $\mathrm T_0=1$. For $n=1$, $\mathrm T_1(2\mathsf M-1)=2\mathsf M-1$ gives $F(1,k)=2F(0,k+1)-F(0,k)$, so $|F(1,k)|\leq3\varepsilon$ for $k+1\leq m$. For the induction step, the recursion for $\mathrm T_n$ gives
\[
 \mathsf M^k\mathrm T_{n+2}(2\mathsf M-1)=4\mathsf M^{k+1}\mathrm T_{n+1}(2\mathsf M-1)-2\mathsf M^k\mathrm T_{n+1}(2\mathsf M-1)-\mathsf M^k\mathrm T_n(2\mathsf M-1),
\]
and since $4-2-1=1$,
\[
 F(n+2,k)=4F(n+1,k+1)-2F(n+1,k)-F(n,k).
\]
Assume~\eqref{eq:crit-moment-induction} for $n$ and $n+1$, and let $n+2+k\leq m$. The three terms on the right have index sums at most $m$, so $|F(n+2,k)|\leq(4\cdot7+2\cdot7+1)7^n\varepsilon\leq7^{n+2}\varepsilon$. This closes the induction. By Lemma~\ref{lem:cheb-expansion} and $\sum_jc_j=1$, $\langle A|P(\mathsf M)|Y\rangle-\langle A,Y\rangle=\sum_jc_jF(j,0)$, which~\eqref{eq:crit-moment-induction} with $k=0$ bounds by $2\sum_{j\leq m}7^j\varepsilon\leq2(m+1)7^m\varepsilon$.
\end{proof}

\subsubsection{Truncation of the gradients}\label{sec:gradient-cut}
This subsection shows that the gradients of \cref{lem:gradient}, and hence the terms $\mathsf G_x$ of the parent Hamiltonian, are approximated exponentially well by the same objects built from the Hamiltonian restricted to a graph ball around $x$ (\cref{lem:cut}). As a consequence, $\mathsf G_z$ almost annihilates $\mathsf Z_x\Omega$ when $z$ is far from $x$ (\cref{lem:near-parent}).

We use the gradients $\mathsf B_{x,a}(v,z)$ and the measure $\mu$ of~\eqref{eq:gradient}. For the TFIM the coupling operators are the three Pauli matrices at each site, so $a\in\{1,2,3\}$ and $s_q=1$ in \cref{lem:gradient}; $c_0=(2\pi)^{-1/4}$ and $C_0$ are the constants of \cref{lem:gradient}\ref{it:grad-bound}. For $x\in\Lambda$ and an integer $k\geq1$ let $Q^{(k)}$ be the restriction of $Q$ to $B_{\rm gr}(x,k)$, that is, the sum of the terms of~\eqref{eq:tfim} that act only on sites of $B_{\rm gr}(x,k)$. A superscript $(k)$ indicates that $Q$ is replaced by $Q^{(k)}$ throughout the construction of Appendix~\ref{sec:setup-parent}. This gives the jumps $J^{(k)}_{x,a}(z)$ and $\widetilde J^{(k)}_{x,a}(z)=e^{Q^{(k)}/2}J^{(k)}_{x,a}(z)e^{-Q^{(k)}/2}$, the gradients $\mathsf B^{(k)}_{x,a}(v,z)$ and the operator $\mathsf G_x^{(k)}=\sum_a\int\mathsf B^{(k)}_{x,a}(v,z)^*\mathsf B^{(k)}_{x,a}(v,z)\,d\mu(v,z)$, all supported in $B_{\rm gr}(x,k)$. Here and in Appendix~\ref{sec:ordered}, a superscript $(k)$ on $Q$, $J$, $\mathsf B$, $\mathsf G_x$ or $\mathcal A_x$ denotes the open-ball truncation, not the $\ell^\infty$ truncation of Lemma~\ref{lem:ckg-local-structure}.

We compare the two dynamics by a Lieb--Robinson bound. For the Pauli matrices $S_{x,a}$ at $x$ write $\tau_t(S_{x,a})=e^{itQ}S_{x,a}e^{-itQ}$ and $\tau^{(k)}_t(S_{x,a})=e^{itQ^{(k)}}S_{x,a}e^{-itQ^{(k)}}$. There are $\hat C,\hat\mu,\hat v>0$ such that
\begin{equation}\label{eq:crit-lr-cut}
 \bigl\|\tau_t(S_{x,a})-\tau^{(k)}_t(S_{x,a})\bigr\|\leq\hat C\min\bigl(1,e^{-\hat\mu k+\hat v|t|}\bigr)\qquad\text{for all }t\in\R,\ k\geq1 .
\end{equation}
Indeed, by Duhamel's formula the left side is at most $\int_0^{|t|}\|[Q-Q^{(k)},\tau^{(k)}_{\epsilon u}(S_{x,a})]\|\,du$, where $\epsilon=\operatorname{sgn}t$, and $\tau^{(k)}_{\epsilon u}(S_{x,a})$, which is supported in $B_{\rm gr}(x,k)$, commutes with every term of $Q-Q^{(k)}$ except the at most $16k$ bond terms $-KZ_yZ_w$ with $d_{\rm gr}(x,y)=k-1$ and $d_{\rm gr}(x,w)=k$. For $k\geq2$ these bonds lie at $\ell^\infty$ distance at least $(k-1)/2$ from $x$, since the graph distance is at most twice the $\ell^\infty$ distance, so~\eqref{eq:appab-LR} with $K'=Q^{(k)}$ bounds the integrand by $16kKC_{\rm LR}e^{-\mu_{\rm LR}(k-1)/2+v_{\rm LR}|u|}$; integrating, absorbing the factor $k$ into $e^{-\mu_{\rm LR}k/4}$, and using the trivial bound $2$, which also covers $k=1$, gives~\eqref{eq:crit-lr-cut} with $\hat\mu=\mu_{\rm LR}/4$ and $\hat v=v_{\rm LR}$.

\begin{lemma}[Spatially truncated gradients]\label{lem:cut}
There are $C_1<\infty$ and $\theta\in(0,1)$ depending only on $K,g$ such that for all $L,b,x,a$, all $k\geq1$ and all $(v,z)\in\R^2$, $\|\mathsf B^{(k)}_{x,a}(v,z)\|\leq c_0(1+e^{z/2+1/4})$, and
\[
 \int\bigl(\|\mathsf B_{x,a}(v,z)\|+\|\mathsf B^{(k)}_{x,a}(v,z)\|\bigr)\bigl\|\mathsf B_{x,a}(v,z)-\mathsf B^{(k)}_{x,a}(v,z)\bigr\|\,d\mu(v,z)\leq C_1e^{-\theta k}.
\]
Consequently $\|\mathsf G_x-\mathsf G_x^{(k)}\|\leq3C_1e^{-\theta k}$. Moreover $\|\mathsf G_x^{(k)}\|\leq C_0$, by \cref{lem:gradient}\ref{it:grad-bound} applied to $Q^{(k)}$.
\end{lemma}

\begin{proof}
Fix $L,b,x,a,k$, and write $J,\widetilde J,\mathsf B$ for $J_{x,a},\widetilde J_{x,a},\mathsf B_{x,a}$ and similarly for the truncated objects. The bound $\|\mathsf B^{(k)}(v,z)\|\leq c_0(1+e^{z/2+1/4})$ follows from \cref{lem:gradient}\ref{it:grad-bound} applied to $Q^{(k)}$ in place of $Q$, with $s_q=1$; the same lemma gives $\|\mathsf B(v,z)\|\leq c_0(1+e^{z/2+1/4})$.

We next bound $\|\mathsf B(v,z)-\mathsf B^{(k)}(v,z)\|$ pointwise. By~\eqref{eq:gradient}, $\mathsf B(v,z)-\mathsf B^{(k)}(v,z)$ is the difference of a left multiplication by $e^{ivQ}J(z)e^{-ivQ}-e^{ivQ^{(k)}}J^{(k)}(z)e^{-ivQ^{(k)}}$ and a right multiplication by the corresponding difference for $\widetilde J$, so its norm is at most the sum of the norms of these two differences. For the term with $J(z)$, insert the real-time Gaussian integral~\eqref{eq:ckg-jumps} at $\beta=1$: $e^{ivQ}J(z)e^{-ivQ}=c\int e^{-t^2-izt}\tau_{v+t}(S_{x,a})\,dt$ with $c=(2/\pi)^{1/4}(2\pi)^{-1/2}$, so the Pauli evolution runs for time $v+t$, and likewise for $Q^{(k)}$. By~\eqref{eq:crit-lr-cut} and $\min(1,e^{\alpha+\beta})\leq e^\beta\min(1,e^\alpha)$ for $\beta\geq0$, this difference has norm at most
\[
 c\hat C\int e^{-t^2}\min\bigl(1,e^{-\hat\mu k+\hat v|v+t|}\bigr)\,dt\leq C'\min\bigl(1,e^{-\hat\mu k+\hat v|v|}\bigr),
\]
where $C'=c\hat C\int e^{-t^2+\hat v|t|}\,dt$.
For the term with $\widetilde J(z)$, the identity $\widetilde J(z)=e^{z/2+1/4}J(z+1)$ of Appendix~\ref{sec:setup-parent} holds for every Hamiltonian, in particular for $Q^{(k)}$. It turns the imaginary-time conjugation into a real-time jump at frequency $z+1$, so the same argument bounds this difference by $C'e^{z/2+1/4}\min(1,e^{-\hat\mu k+\hat v|v|})$. Hence
\[
 \|\mathsf B(v,z)-\mathsf B^{(k)}(v,z)\|\leq C'(1+e^{z/2+1/4})\min\bigl(1,e^{-\hat\mu k+\hat v|v|}\bigr).
\]

With the norm bounds of the first paragraph, the integrand in the claim is at most $2c_0C'(1+e^{z/2+1/4})^2\min(1,e^{-\hat\mu k+\hat v|v|})$. Since $d\mu(v,z)=\gamma(z)\cosh(2\pi v)^{-1}dv\,dz$, the integral factorizes. The frequency integral $\int\gamma(z)(1+e^{z/2+1/4})^2dz$ is finite because $\gamma$ is Gaussian. In the integral over $v$, use $\min(1,e^{-\hat\mu k+\hat v|v|})\leq e^{-\hat\mu k/2}$ for $|v|\le\hat\mu k/(2\hat v)$ together with $\int\cosh(2\pi v)^{-1}dv=\frac12$, and the exponential tail $\cosh(2\pi v)^{-1}\leq2e^{-2\pi|v|}$ outside. This gives the claimed estimate for every $\theta\in(0,1)$ with $\theta\leq\min(\hat\mu/2,\pi\hat\mu/\hat v)$ and a suitable $C_1$.

Finally $\mathsf G_x-\mathsf G_x^{(k)}=\sum_{a=1}^3\int(\mathsf B^*\mathsf B-\mathsf B^{(k)*}\mathsf B^{(k)})\,d\mu$, and $\mathsf B^*\mathsf B-\mathsf B^{(k)*}\mathsf B^{(k)}=\mathsf B^*(\mathsf B-\mathsf B^{(k)})+(\mathsf B-\mathsf B^{(k)})^*\mathsf B^{(k)}$ has norm at most $(\|\mathsf B\|+\|\mathsf B^{(k)}\|)\|\mathsf B-\mathsf B^{(k)}\|$. Summing the integral estimate over the three values of $a$ gives $\|\mathsf G_x-\mathsf G_x^{(k)}\|\leq3C_1e^{-\theta k}$.
\end{proof}

\begin{lemma}[Action of a distant parent-Hamiltonian term]\label{lem:near-parent}
Let $U=\max(6C_1,C_0)$. For all $L,b$ and $x,z\in\Lambda_L$, $\|\mathsf G_z\mathsf Z_x\Omega\|\leq Ue^{-\theta d_{\rm gr}(z,x)}$.
\end{lemma}

\begin{proof}
If $x=z$, use $\|\mathsf G_z\|\leq C_0$ (\cref{lem:gradient}\ref{it:grad-bound}) and $\|\mathsf Z_x\Omega\|=1$. Otherwise let $k=d_{\rm gr}(z,x)\geq1$. Then $x\notin B_{\rm gr}(z,k)$, so $\mathsf Z_x$ commutes with $\mathsf G_z^{(k)}$, which is supported in $B_{\rm gr}(z,k)$. Since $\mathsf G_z\Omega=0$, $\mathsf G_z\mathsf Z_x\Omega=[\mathsf G_z,\mathsf Z_x]\Omega=[\mathsf G_z-\mathsf G_z^{(k)},\mathsf Z_x]\Omega$, whose norm is at most $2\|\mathsf G_z-\mathsf G_z^{(k)}\|\leq6C_1e^{-\theta k}$ by \cref{lem:cut}.
\end{proof}

\subsubsection{Auxiliary Lindblad dynamics on the doubled space}\label{sec:crit-lift}
The vectors in $\mathfrak h$ have no support, so locality of $e^{-t\mathsf G}$ cannot be expressed directly for them. This subsection moves the problem to operators on $\mathfrak h$, which do have supports. It represents the heat semigroup of a partial sum $\sum_{x\in S}\mathsf G_x$, $S\subseteq\Lambda$, on vectors $\mathsf T\Omega$ by a unital completely positive semigroup acting on $\mathsf T$ (\cref{lem:dark-lift}). This is a Heisenberg semigroup built from the gradients $\mathsf B_{x,a}(v,z)$, which are quasi-local by \cref{lem:cut}, and Appendix~\ref{sec:crit-lr} proves a Lieb--Robinson bound for it.

For $\mathsf J\in\mathcal B(\mathfrak h)$, define the dissipator acting on operators $\mathsf T\in\mathcal B(\mathfrak h)$ by
\[
 \mathcal D_{\mathsf J}(\mathsf T)=2\mathsf J^*\mathsf T\mathsf J-\mathsf J^*\mathsf J\mathsf T-\mathsf T\mathsf J^*\mathsf J .
\]
It satisfies $\|\mathcal D_{\mathsf J}\|\leq4\|\mathsf J\|^2$. For $S\subseteq\Lambda$ let $\mathsf G_S=\sum_{x\in S}\mathsf G_x$ and
\begin{equation}\label{eq:dark-lift-gen}
 \mathcal A_S=\sum_{x\in S}\mathcal A_x,\qquad
 \mathcal A_x=\sum_{a=1}^3\int\mathcal D_{\mathsf B_{x,a}(v,z)}\,d\mu(v,z).
\end{equation}
This is a Bochner integral in $\mathcal B(\mathcal B(\mathfrak h))$: the integrand is continuous in $(v,z)$, and by \cref{lem:gradient}\ref{it:grad-bound} its norm is at most $4c_0^2(1+e^{z/2+1/4})^2$, which is $\mu$-integrable.

\begin{lemma}[Lindblad representation of the parent-Hamiltonian semigroup]\label{lem:dark-lift}
For every $S\subseteq\Lambda$, every $\mathsf T\in\mathcal B(\mathfrak h)$ and every $t\in\R$,
\[
 e^{t\mathcal A_S}(\mathsf T)\,\Omega=e^{-t\mathsf G_S}(\mathsf T\Omega).
\]
Moreover, for $t\geq0$, $e^{t\mathcal A_S}$ is unital and completely positive on $\mathcal B(\mathfrak h)$, hence a contraction in operator norm, and $e^{-t\mathsf G_S}$ is a self-adjoint contraction on $\mathfrak h$.
\end{lemma}

\begin{proof}
By \cref{lem:gradient}\ref{it:grad-dark}, every $\mathsf B_{x,a}(v,z)$ annihilates $\Omega$, so
\[
 \mathcal D_{\mathsf B_{x,a}(v,z)}(\mathsf T)\Omega=-\mathsf B_{x,a}(v,z)^*\mathsf B_{x,a}(v,z)\mathsf T\Omega .
\]
Integrating and using \cref{lem:gradient}\ref{it:grad-sum} gives $\mathcal A_S(\mathsf T)\Omega=-\mathsf G_S(\mathsf T\Omega)$. Applying this to $\mathcal A_S^k(\mathsf T)$, induction on $k$ gives $\mathcal A_S^k(\mathsf T)\Omega=(-\mathsf G_S)^k(\mathsf T\Omega)$, and summing the exponential series proves the identity.

For the second assertion let $t\geq0$, and write $\mathcal A_S=\mathcal C_S+\mathcal K_S$ with
\[
 \mathcal C_S(\mathsf T)=2\sum_{x\in S}\sum_{a=1}^3\int\mathsf B_{x,a}^*\mathsf T\mathsf B_{x,a}\,d\mu,\qquad
 \mathcal K_S(\mathsf T)=-\mathsf G_S\mathsf T-\mathsf T\mathsf G_S .
\]
Since $\mathcal D_{\mathsf J}(\one)=0$ for every $\mathsf J$, $\mathcal A_S(\one)=0$, so $e^{t\mathcal A_S}$ is unital. The map $\mathcal C_S$ is completely positive and $\mathcal K_S(\mathsf T)=\mathsf V^*\mathsf T+\mathsf T\mathsf V$ with $\mathsf V=-\mathsf G_S$, so $\mathcal A_S$ is a bounded generator in Lindblad form on $\mathcal B(\mathfrak h)$, and $e^{t\mathcal A_S}$ is completely positive by Lindblad's theorem~\cite{Lindblad1976}. By the Russo--Dye theorem a positive map $\Phi$ between unital $C^*$-algebras satisfies $\|\Phi\|=\|\Phi(\one)\|$, so $\|e^{t\mathcal A_S}\|=1$. Finally $\mathsf G_S\geq0$ by \cref{lem:gradient}\ref{it:grad-sum}, so $e^{-t\mathsf G_S}$ is a self-adjoint contraction.
\end{proof}

\subsubsection{A Lieb--Robinson bound for the auxiliary Lindblad dynamics}\label{sec:crit-lr}
This subsection proves a Lieb--Robinson bound for the semigroups $e^{t\mathcal A_S}$ (\cref{thm:dissipative-lr}). The bound is uniform in $S$ and in the volume; for this the proof uses the contractivity of auxiliary semigroups and the norms of the shells defined below rather than the norm of $\mathcal A_S$, which grows with $|S|$.

\paragraph*{Pauli twirls}
On the doubled lattice, for $V\subseteq\Lambda$ let $\mathcal E_V$ be the average of $\mathsf T\mapsto\mathsf P\mathsf T\mathsf P$ over the $16^{|V|}$ Pauli strings $\mathsf P$ on $V\times\{\mathrm l,\mathrm r\}$, and let $\mathcal M_V=\id-\mathcal E_V$. For a single site $w$, the sixteen Pauli strings on $\{w\}\times\{\mathrm l,\mathrm r\}$ form an orthogonal basis of $\mathcal B(\C^2_{w,\mathrm l}\otimes\C^2_{w,\mathrm r})$, and each of them other than $\one$ anticommutes with exactly eight of them. Expanding $\mathsf T$ in this basis shows that $\mathcal E_{\{w\}}(\mathsf T)=\one_w\otimes\frac14\Tr_w(\mathsf T)$, with $\Tr_w$ the partial trace over the doubled site $w$. Since $\mathcal E_V$ is the composition of the $\mathcal E_{\{w\}}$, $w\in V$, the operator $\mathcal E_V(\mathsf T)$ is supported in $V^c$. Since each $\mathsf P$ is a self-adjoint unitary that commutes with every operator supported in $V^c$, moreover $\|\mathcal E_V\|\leq1$, $\|\mathcal M_V\|\leq2$, $\mathcal E_V(\mathsf T)=\mathsf T$ if $\mathsf T$ is supported in $V^c$, and $\mathcal E_V(\mathsf L\mathsf T\mathsf R)=\mathsf L\mathcal E_V(\mathsf T)\mathsf R$ for $\mathsf L,\mathsf R$ supported in $V^c$. Consequently:
\begin{enumerate}[label=\textup{(P\arabic*)}]
\item\label{it:twirl-commute} if $\mathsf J$ is supported in $V^c$, then $\mathcal M_V\circ\mathcal D_{\mathsf J}=\mathcal D_{\mathsf J}\circ\mathcal M_V$;
\item\label{it:twirl-kill} if $\mathsf J$ is supported in $V$, then $\mathcal D_{\mathsf J}\circ\mathcal E_V=0$, i.e.\ $\mathcal D_{\mathsf J}=\mathcal D_{\mathsf J}\circ\mathcal M_V$, because $\mathcal D_{\mathsf J}(\mathsf C)=0$ whenever $\mathsf C$ commutes with $\mathsf J$ and $\mathsf J^*$;
\item\label{it:twirl-local} if $\mathsf T$ is supported in $\{y\}$ and $y\notin V$, then $\mathcal M_V(\mathsf T)=0$.
\end{enumerate}

\begin{theorem}[Dissipative Lieb--Robinson bound]\label{thm:dissipative-lr}
There is $\kappa\geq0$ such that for all $L$, $b$, $S\subseteq\Lambda$, nonempty $V\subseteq\Lambda$, $y\in\Lambda$, every $\mathsf T\in\mathcal B(\mathfrak h)$ supported in $\{y\}$ and every $t\geq0$,
\[
 \bigl\|\mathcal M_V\,e^{t\mathcal A_S}(\mathsf T)\bigr\|\leq2\|\mathsf T\|\,W_y(V)\,e^{\kappa t},\qquad W_y(V):=\sum_{w\in V}e^{-\theta d_{\rm gr}(w,y)/4}.
\]
\end{theorem}

\paragraph*{Shells}
For $x\in\Lambda$ and $k\geq1$ let $\mathcal A_x^{(k)}=\sum_a\int\mathcal D_{\mathsf B^{(k)}_{x,a}(v,z)}\,d\mu$, with the spatially truncated gradients of \cref{lem:cut}, and let $\mathcal A_x^{(0)}=0$. This is a Bochner integral as in~\eqref{eq:dark-lift-gen}, by the bound on $\|\mathsf B^{(k)}_{x,a}\|$ in \cref{lem:cut}. Let $r_x=1+\max_{w\in\Lambda}d_{\rm gr}(x,w)$. Then $B_{\rm gr}(x,r_x)=\Lambda$, so $\mathsf B^{(r_x)}_{x,a}=\mathsf B_{x,a}$ and $\mathcal A_x^{(r_x)}=\mathcal A_x$. The \emph{shells}
\[
 \Delta_{x,r}=\mathcal A_x^{(r+1)}-\mathcal A_x^{(r)},\qquad0\leq r<r_x,
\]
satisfy $\sum_{r<r_x}\Delta_{x,r}=\mathcal A_x$. The gradients defining $\mathcal A_x^{(r)}$ and $\mathcal A_x^{(r+1)}$ are supported in $\Lambda_{x,r}:=B_{\rm gr}(x,r+1)=\{w:d_{\rm gr}(x,w)\leq r\}$, so~\ref{it:twirl-kill} gives $\Delta_{x,r}=\Delta_{x,r}\circ\mathcal M_{\Lambda_{x,r}}$.

\begin{lemma}[Shell bound]\label{lem:shell}
There is $C_\Delta$ such that $\|\Delta_{x,r}\|\leq C_\Delta e^{-\theta r}$ for all $L$, $b$, $x\in\Lambda$ and $0\leq r<r_x$.
\end{lemma}

\begin{proof}
For $\mathsf J,\mathsf J'\in\mathcal B(\mathfrak h)$, writing $\mathsf J^*\mathsf T\mathsf J-\mathsf J'^*\mathsf T\mathsf J'=\mathsf J^*\mathsf T(\mathsf J-\mathsf J')+(\mathsf J-\mathsf J')^*\mathsf T\mathsf J'$ and similarly for $\mathsf J^*\mathsf J-\mathsf J'^*\mathsf J'$ gives $\|\mathcal D_{\mathsf J}-\mathcal D_{\mathsf J'}\|\leq4(\|\mathsf J\|+\|\mathsf J'\|)\|\mathsf J-\mathsf J'\|$. For $r\geq1$, compare both $\mathsf B^{(r+1)}_{x,a}$ and $\mathsf B^{(r)}_{x,a}$ with $\mathsf B_{x,a}$, integrate, sum over $a\in\{1,2,3\}$ and use \cref{lem:cut} with $k=r+1$ and $k=r$. This gives $\|\Delta_{x,r}\|\leq12C_1(e^{-\theta(r+1)}+e^{-\theta r})\leq24C_1e^{-\theta r}$. For $r=0$, $\Delta_{x,0}=\mathcal A_x^{(1)}$. The bound $\|\mathcal D_{\mathsf J}\|\leq4\|\mathsf J\|^2$ and the bound on $\|\mathsf B^{(1)}_{x,a}\|$ in \cref{lem:cut} give $\|\Delta_{x,0}\|\leq12c_0^2\int(1+e^{z/2+1/4})^2d\mu(v,z)=4C_0$, by $\int\cosh(2\pi v)^{-1}dv=\frac12$ and the definition of $C_0$ in \cref{lem:gradient}. Hence $C_\Delta=\max(24C_1,4C_0)$ works.
\end{proof}

\begin{proof}[Proof of Theorem~\ref{thm:dissipative-lr}]
We prove the claim with $\kappa=\sum_{r\geq0}2C_\Delta(2r+1)^4e^{-\theta r/2}<\infty$. Fix $L$, $b$, $S$, $y$ and $\mathsf T$. Index the shells by $j=(x,r)$ with center $x\in S$ and $0\leq r<r_x$, write $\Lambda_j=\Lambda_{x,r}$, and let $\mathcal A=\mathcal A_S=\sum_j\Delta_j$. For nonempty $V$ let $f_V(t)=\|\mathcal M_Ve^{t\mathcal A}(\mathsf T)\|$. We derive a system of integral inequalities for the functions $f_V$, indexed by all nonempty $V$, and close it with a weighted Gr\"onwall argument.

\proofstep{Contractive complements}
For nonempty $V$ let $\mathcal R_V=\sum_{j:\Lambda_j\cap V=\varnothing}\Delta_j$, and let $d_{\rm gr}(x,V)=\min_{w\in V}d_{\rm gr}(x,w)$. Since $\Lambda_{x,r}$ increases with $r$, $\Lambda_{x,r}\cap V=\varnothing$ if and only if $r<d_{\rm gr}(x,V)$. Since moreover $d_{\rm gr}(x,V)\leq r_x-1$, the sum over $r$ telescopes:
\[
 \mathcal R_V=\sum_{x\in S\setminus V}\mathcal A_x^{(k_x)}=\sum_{x\in S\setminus V}\sum_a\int\mathcal D_{\mathsf B^{(k_x)}_{x,a}}d\mu,\qquad k_x=d_{\rm gr}(x,V)\geq1 ;
\]
centers $x\in V$ have $k_x=0$ and contribute nothing. The gradients $\mathsf B^{(k_x)}_{x,a}(v,z)$ are supported in $B_{\rm gr}(x,k_x)\subseteq V^c$. As in the proof of Lemma~\ref{lem:dark-lift}, $e^{s\mathcal R_V}$ is unital and completely positive, hence $\|e^{s\mathcal R_V}\|\leq1$ for $s\geq0$. By~\ref{it:twirl-commute}, $\mathcal M_V\mathcal R_V=\mathcal R_V\mathcal M_V$.

\proofstep{Volterra inequality}
Differentiating $u\mapsto e^{(t-u)\mathcal R_V}\mathcal M_Ve^{u\mathcal A}(\mathsf T)$, using $\mathcal M_V\mathcal R_V=\mathcal R_V\mathcal M_V$, and integrating over $[0,t]$ gives
\[
 \mathcal M_Ve^{t\mathcal A}(\mathsf T)=e^{t\mathcal R_V}\mathcal M_V(\mathsf T)+\int_0^te^{(t-u)\mathcal R_V}\mathcal M_V(\mathcal A-\mathcal R_V)e^{u\mathcal A}(\mathsf T)\,du .
\]
Since $\mathcal A-\mathcal R_V=\sum_{j:\Lambda_j\cap V\neq\varnothing}\Delta_j\mathcal M_{\Lambda_j}$, $\|e^{s\mathcal R_V}\|\leq1$ and $\|\mathcal M_V\|\leq2$,
\begin{equation}\label{eq:volterra}
 f_V(t)\leq f_V(0)+\sum_{j:\Lambda_j\cap V\neq\varnothing}2\|\Delta_j\|\int_0^tf_{\Lambda_j}(u)\,du .
\end{equation}

\proofstep{Weighted Gr\"onwall}
For each $j=(x,r)$ with $\Lambda_j\cap V\neq\varnothing$ choose $w_j\in\Lambda_j\cap V$. Since $\diam\Lambda_{x,r}\leq2r$, $W_y(\Lambda_j)\leq|\Lambda_j|e^{\theta r/2}e^{-\theta d_{\rm gr}(w_j,y)/4}$. Group the $j$ according to $w_j$. For fixed $w$ and $r$, at most $|B_{\rm gr}(w,r+1)|\leq(2r+1)^2$ centers $x$ satisfy $w\in\Lambda_{x,r}$, and $|\Lambda_{x,r}|\leq(2r+1)^2$. With \cref{lem:shell} this gives
\begin{equation}\label{eq:row}
 \sum_{j:\Lambda_j\cap V\neq\varnothing}2\|\Delta_j\|W_y(\Lambda_j)\leq\sum_{w\in V}e^{-\theta d_{\rm gr}(w,y)/4}\sum_{r\geq0}2C_\Delta e^{-\theta r}(2r+1)^4e^{\theta r/2}=\kappa\,W_y(V).
\end{equation}
Let $\varphi(t)=\max_{V\neq\varnothing}f_V(t)/W_y(V)$, a maximum of finitely many continuous functions. By~\ref{it:twirl-local}, $f_V(0)=0$ if $y\notin V$, and $f_V(0)\leq2\|\mathsf T\|\leq2\|\mathsf T\|W_y(V)$ if $y\in V$. Inserting $f_{\Lambda_j}\leq\varphi\, W_y(\Lambda_j)$ into~\eqref{eq:volterra} and using~\eqref{eq:row} gives $f_V(t)\leq2\|\mathsf T\|W_y(V)+\kappa W_y(V)\int_0^t\varphi$ for every $V$, that is, $\varphi(t)\leq2\|\mathsf T\|+\kappa\int_0^t\varphi$. Gr\"onwall's lemma gives $\varphi(t)\leq2\|\mathsf T\|e^{\kappa t}$, which is the claim.
\end{proof}

\subsubsection{Locality of heat-semigroup matrix elements}\label{sec:crit-heat}
Throughout, $\kappa$ is the constant of \cref{thm:dissipative-lr}.

\begin{theorem}[Locality of the CKG heat semigroup]\label{thm:heat-local}
For every $K,g\geq0$, the Gaussian CKG sampler of the TFIM satisfies the locality bound of \cref{def:heat-local} with constants $\varkappa=\kappa+1$, $\varrho=\theta/24$ and some $C\geq0$.
\end{theorem}

\begin{lemma}[Error from omitting distant centers]\label{lem:omitted}
There is $C_{\rm om}$ such that for all $L,b$, $y\in\Lambda$, $R\geq0$, every $S\subseteq\Lambda$ containing $\{z:d_{\rm gr}(z,y)<R\}$, every $\mathsf T$ supported in $\{y\}$ and every $t\geq0$,
\[
 \bigl\|e^{t\mathcal A_\Lambda}(\mathsf T)-e^{t\mathcal A_S}(\mathsf T)\bigr\|\leq C_{\rm om}\,t\,e^{\kappa t-\theta R/8}\|\mathsf T\| .
\]
\end{lemma}

\begin{proof}
By Duhamel's formula $e^{t\mathcal A_\Lambda}-e^{t\mathcal A_S}=\int_0^te^{(t-u)\mathcal A_\Lambda}(\mathcal A_\Lambda-\mathcal A_S)e^{u\mathcal A_S}du$, the contractivity of $e^{s\mathcal A_\Lambda}$ (Lemma~\ref{lem:dark-lift}) and the identity $\mathcal A_\Lambda-\mathcal A_S=\sum_{z\notin S}\sum_{r<r_z}\Delta_{z,r}\mathcal M_{\Lambda_{z,r}}$,
\[
 \bigl\|e^{t\mathcal A_\Lambda}(\mathsf T)-e^{t\mathcal A_S}(\mathsf T)\bigr\|\leq\int_0^t\sum_{z\notin S}\sum_{r<r_z}\|\Delta_{z,r}\|\bigl\|\mathcal M_{\Lambda_{z,r}}e^{u\mathcal A_S}(\mathsf T)\bigr\|\,du .
\]
We bound the last factor by \cref{thm:dissipative-lr} with $V=\Lambda_{z,r}$. Since $d_{\rm gr}(w,y)\geq d_{\rm gr}(z,y)-r$ for $w\in\Lambda_{z,r}$ and $|\Lambda_{z,r}|\leq(2r+1)^2$, this factor is at most $2(2r+1)^2e^{\theta r/4}e^{-\theta d_{\rm gr}(z,y)/4}e^{\kappa u}\|\mathsf T\|$. With Lemma~\ref{lem:shell}, the sum over $r$ is at most $2U_0e^{-\theta d_{\rm gr}(z,y)/4}e^{\kappa u}\|\mathsf T\|$, where $U_0=\sum_{r\geq0}C_\Delta(2r+1)^2e^{-3\theta r/4}$. For the sum over $z$, every $z\notin S$ has $d_{\rm gr}(z,y)\geq R$, hence $e^{-\theta d_{\rm gr}(z,y)/4}\leq e^{-\theta R/8}e^{-\theta d_{\rm gr}(z,y)/8}$. Since $\#\{z:d_{\rm gr}(z,y)=n\}\leq4n+1$ for $n\geq0$,
\[
 \sum_{z\notin S}e^{-\theta d_{\rm gr}(z,y)/4}\leq e^{-\theta R/8}\sum_{n\geq0}(4n+1)e^{-\theta n/8}=:U_1e^{-\theta R/8}.
\]
Since $\int_0^te^{\kappa u}du\leq te^{\kappa t}$, the claim holds with $C_{\rm om}=2U_0U_1$.
\end{proof}

\begin{proof}[Proof of Theorem~\ref{thm:heat-local}]
Fix $L$, $b$, $x,y\in\Lambda$ and $k\in\N$, and put $t=k$, $\ell=d_{\rm gr}(x,y)$, $S=\{z:d_{\rm gr}(z,y)\leq\ell/3\}$ and $\mathsf G_S=\sum_{z\in S}\mathsf G_z$. By Lemma~\ref{lem:dark-lift} with $\Lambda$ and with $S$, and since $\mathsf G_\Lambda=\mathsf G$,
\[
 e^{-t\mathsf G}\mathsf Z_y\Omega=e^{t\mathcal A_\Lambda}(\mathsf Z_y)\Omega,\qquad
 e^{-t\mathsf G_S}\mathsf Z_y\Omega=e^{t\mathcal A_S}(\mathsf Z_y)\Omega .
\]
Adding and subtracting $\langle\Omega|\mathsf Z_xe^{t\mathcal A_S}(\mathsf Z_y)|\Omega\rangle=\langle\Omega|\mathsf Z_xe^{-t\mathsf G_S}\mathsf Z_y|\Omega\rangle$ gives the exact decomposition
\[
 \langle\Omega|\mathsf Z_xe^{-t\mathsf G}\mathsf Z_y|\Omega\rangle-\langle\Omega|\mathsf Z_x\mathsf Z_y|\Omega\rangle
 =\underbrace{\bigl\langle\Omega\big|\mathsf Z_x\bigl(e^{t\mathcal A_\Lambda}(\mathsf Z_y)-e^{t\mathcal A_S}(\mathsf Z_y)\bigr)\big|\Omega\bigr\rangle}_{\mathrm I}
 +\underbrace{\bigl\langle\Omega\big|\mathsf Z_x(e^{-t\mathsf G_S}-1)\mathsf Z_y\big|\Omega\bigr\rangle}_{\mathrm{II}} .
\]
Term~$\mathrm I$ omits the centers far from $y$, and term~$\mathrm{II}$ keeps only the centers near $y$, which almost annihilate $\mathsf Z_x\Omega$ because $x$ is far from them.

For $\mathrm I$, every $z\notin S$ satisfies $d_{\rm gr}(z,y)>\ell/3$, so Lemma~\ref{lem:omitted} with $R=\ell/3$ and $\|\mathsf Z_y\|=\|\mathsf Z_x\Omega\|=1$ give $|\mathrm I|\leq C_{\rm om}te^{\kappa t-\theta\ell/24}$. For $\mathrm{II}$, write $e^{-t\mathsf G_S}-1=-\int_0^te^{-u\mathsf G_S}\mathsf G_S\,du$. Since $\mathsf Z_x$ and $\mathsf G_S$ are self-adjoint, $\mathrm{II}=-\int_0^t\langle e^{-u\mathsf G_S}\mathsf G_S\mathsf Z_x\Omega,\mathsf Z_y\Omega\rangle\,du$, and $\|e^{-u\mathsf G_S}\|\leq1$ (Lemma~\ref{lem:dark-lift}) gives $|\mathrm{II}|\leq t\|\mathsf G_S\mathsf Z_x\Omega\|$. Every $z\in S$ satisfies $d_{\rm gr}(z,x)\geq2\ell/3$, and $|S|\leq(2\ell/3+2)^2$, so by \cref{lem:near-parent}
\[
 \|\mathsf G_S\mathsf Z_x\Omega\|\leq\sum_{z\in S}\|\mathsf G_z\mathsf Z_x\Omega\|\leq U(2\ell/3+2)^2e^{-2\theta\ell/3}\leq U'e^{-\theta\ell/3},\qquad U'=U\sup_{n\geq0}(2n/3+2)^2e^{-\theta n/3}.
\]
Adding the two bounds and using $t\leq e^t$, $\kappa\geq0$ and $\theta\ell/3\geq\theta\ell/24$ gives $|\mathrm I|+|\mathrm{II}|\leq(C_{\rm om}+U')e^{(\kappa+1)k-\theta\ell/24}$, which is the claim with $C=C_{\rm om}+U'$.
\end{proof}

\begin{proof}[Proof of Theorem~\ref{thm:sqrt-clustering}]
By \cref{thm:heat-local}, the bound of \cref{def:heat-local} holds with constants $(C_{\rm h},\kappa+1,\theta/24)$ for some $C_{\rm h}\geq0$. Proposition~\ref{prop:heat-to-cluster} then gives the claim with $C=2C_{\rm h}+2e$ and $a=\theta/(96(\kappa+5))$.
\end{proof}

\subsection{Proof of the critical bound}\label{sec:crit-proof}
In \cref{lem:log-squared}, comparing the exponential upper bound of \cref{thm:sqrt-clustering} with a polynomial lower bound gives one logarithm in the bound for $\sqrt{\lambda_L}$, and squaring gives the second.

\begin{lemma}[A spectral gap bound from a correlation lower bound]\label{lem:log-squared}
Let $K,g\geq0$ and $c,s,p>0$. There is $A_{c,s,p}<\infty$, depending only on $(K,g,c,s,p)$, such that $\lambda_L\leq A_{c,s,p}\log^2(L+2)/L^2$ for every $L\geq3$ and $b$ for which some $x,y\in\Lambda_L$ satisfy $d_{\rm gr}(x,y)\geq cL$ and $|\Tr(\sigma Z_xZ_y)|\geq sL^{-p}$.
\end{lemma}

\begin{proof}
Let $(C,a)$ be the constants of \cref{thm:sqrt-clustering} at $(K,g)$, let $\bar\lambda_L=\min(\sqrt{\lambda_L},1)$, and call a pair $(L,b)$ with $L\geq3$ admissible if it satisfies the hypothesis. For admissible $(L,b)$, \cref{thm:sqrt-clustering} gives $sL^{-p}\leq Ce^{-acL\bar\lambda_L}$, hence
\[
 \bar\lambda_L\leq\frac{p\log L+\log(C/s)}{acL}\leq D\frac{\log(L+2)}{L},\qquad D=\frac{p+|\log(C/s)|}{ac},
\]
since $\log(L+2)\geq1$. Let $L_0\geq3$ be such that $D\log(L+2)/L<1$ for $L\geq L_0$. For admissible $(L,b)$ with $L\geq L_0$, $\bar\lambda_L<1$, hence $\bar\lambda_L=\sqrt{\lambda_L}$ and $\lambda_L\leq D^2\log^2(L+2)/L^2$. There are finitely many pairs $(L,b)$ with $3\leq L<L_0$, and $\lambda_L$ is finite for each. Hence the claim holds with $A_{c,s,p}=D^2+\max_{3\leq L<L_0,\,b}\lambda_L L^2/\log^2(L+2)$, with the convention $\max\varnothing=0$.
\end{proof}

\begin{proof}[Proof of Theorem~\ref{thm:tfim-slow-gap}\ref{it:slow-gap-critical}]
Let $g\geq0$, $K=K_*(g)$, and let $c_*>0$ be the constant of \cref{prop:signal}. For $L\geq8$ and either boundary condition, \cref{prop:signal} provides $x,y\in\Lambda_L$ with $d_{\rm gr}(x,y)\geq L/8$ and $\Tr(\sigma Z_xZ_y)\geq c_*/L$. Thus every pair $(L,b)$ with $L\geq8$ satisfies the hypothesis of \cref{lem:log-squared} with $c=1/8$, $s=c_*$ and $p=1$, so $\lambda_L\leq A_{1/8,c_*,1}\log^2(L+2)/L^2$. The bound on $\alpha_L$ follows from Proposition~\ref{prop:conversions}\ref{it:mlsi-gap}.
\end{proof}

\section{Critical square tori and periodic pressure}\label{app:cu-square}
This appendix and Appendices~\ref{app:cu-annulus}--\ref{app:cu-quantum} prove Theorem~\ref{thm:tfim-critical-gap}, following the outline in Appendix~\ref{sec:tfim-critical-upper}. Throughout these four appendices $d=2$, the transverse field $0<g<\infty$ is fixed and $K=K_*(g)=K_*(g,2)$, unless a statement says otherwise. Constants $c_g,C_g,\dots$ may depend on $g$ and on fixed aspect ratios, but not on spatial sizes, Trotter numbers or boundary data. Appendix~\ref{cu-sec:paths} fixes conventions. The rest of this appendix proves the estimates on square and rectangular tori used below: the twist ratio of the square torus is bounded away from $0$ and $1$, normalized transfer traces are bounded at bounded aspect ratio, and the finite-size correction to the free energy of a periodic cylinder of circumference $h$ is of order $1/h$. Appendix~\ref{app:cu-annulus} proves Proposition~\ref{prop:transfer-gap}, Appendix~\ref{app:cu-rod} proves Propositions~\ref{prop:wall-cost} and~\ref{prop:rod-gap}, and Appendix~\ref{app:cu-quantum} proves Theorem~\ref{thm:critical-comparison} and completes the proof of Theorem~\ref{thm:tfim-critical-gap}.

\subsection{Spin trajectories, Trotter graphs and transfer operators}\label{cu-sec:paths}
We first justify the continuum limit and the two-slice law used in Appendix~\ref{sec:tfim-critical-upper}.

\begin{lemma}[The path measure and its two time slices]\label{lem:cu-path-limit}
At fixed $L,K,g$ with $g>0$, the piecewise constant paths of Appendix~\ref{sec:rod-heat-bath} under $\mu_{\Lambda_L,T}$ converge in law to~\eqref{eq:rod-measure} as $T\to\infty$. The normalization is $Z_{\rm traj}=\Tr(e^{-Q})/(2\cosh g)^N$. For any $u>0$, if $\EE_z$ denotes expectation over independent rate-$g$ spin flips started at $z$ without conditioning on the final configuration, then
\begin{equation}\label{eq:rod-open-kernel}
 \langle y|e^{-uQ}|z\rangle
 =e^{Ngu}\EE_z\!\left[\one_{\{\omega(u)=y\}}
 \exp\!\left(K\sum_{\{i,j\}\in E_{L,b}}\int_0^u\omega_i(t)\omega_j(t)\,dt\right)\right].
\end{equation}
Under $\pi_{\rm traj}$, at times $1/2$ and $0$ the joint law is $\pi_{\rm pair}(y,z)=S_{yz}^2>0$, where $S=\sqrt{\sigma}$. Its marginal at time zero is $\pi$ of~\eqref{eqn:space-time-Ising_limit}.
\end{lemma}

\begin{proof}
For one spin started at $a$, sum the Poisson probabilities for even and odd numbers of flips to get
\begin{equation}\label{eq:single-spin-transition}
 \mathbb P_a(\omega(t)=b)=e^{-gt}\langle b|e^{tgX}|a\rangle
 =e^{-gt}\begin{cases}\cosh(gt),&b=a,\\ \sinh(gt),&b=-a.\end{cases}
\end{equation}
Insert the $Z$ basis between $T$ factors of $M_{u/T}$ from~\eqref{eqn:Trace_converge}, with $D=\Lambda_L$ and $K'=K$. Multiplying the independent transition probabilities gives
\[
 \langle y|M_{u/T}^{T}|z\rangle
 = e^{Ngu}\EE_z\!\left[\one_{\{\omega(u)=y\}}
 \exp\!\left(\frac{Ku}{T}\sum_{n=1}^T\sum_{\{i,j\}\in E_{L,b}}
            \omega_i(nu/T)\omega_j(nu/T)\right)\right].
\]
At fixed volume the exponential is bounded by $e^{Ku|E_{L,b}|}$. The Lie product formula and bounded convergence give~\eqref{eq:rod-open-kernel}.

For the periodic paths set $u=1$. A spin returns to $a$ with probability $e^{-g}\cosh g$. Thus the law $\nu_g$ on the mesh, for $s_T=s_0$, gives
\[
 \nu_g\big(\omega(n/T)=s_n,\ 0\le n<T\big)
 =\frac{\prod_{n=0}^{T-1} k(s_n,s_{n+1})}{2\cosh g}.
\]
Under $\nu_g^{\otimes N}$ let $\omega^{(T)}$ be the piecewise constant path obtained by sampling $\omega$ on this mesh. Put
\[
 W(\omega)=\exp\!\left(K\sum_{\{x,y\}\in E_{L,b}}\int_0^1
                         \omega_x(t)\omega_y(t)\,dt\right).
\]
Equation~\eqref{eqn:space-time-Ising} therefore gives, for every bounded continuous path function $F$,
\[
 \EE_{\mu_{\Lambda_L,T}}F
 =\frac{\EE_{\nu_g^{\otimes N}}\big[F(\omega^{(T)})W(\omega^{(T)})\big]}
        {\EE_{\nu_g^{\otimes N}}W(\omega^{(T)})},
 \qquad
 \EE_{\nu_g^{\otimes N}}W(\omega^{(T)})=\frac{\Tr M_\delta^T}{(2\cosh g)^N}.
\]
Almost surely there are finitely many jumps and none at a prescribed time. The approximations converge in the Skorokhod topology, and $W(\omega^{(T)})\to W(\omega)$ by convergence of the Riemann sums. Bounded convergence at fixed volume and~\eqref{eqn:Trace_converge} give the asserted limit and normalization.

For even $T$, insert the two configurations in the trace at the two specified times. The Lie product formula gives
\begin{equation}\label{eq:rod-two-slices}
 \mu_{\Lambda_L,T}(\omega_{\cdot,T/2}=y,\omega_{\cdot,0}=z)
 =\frac{\langle z|M_\delta^{T/2}|y\rangle\langle y|M_\delta^{T/2}|z\rangle}{\Tr M_\delta^T}
 \longrightarrow
 \frac{\langle z|e^{-Q/2}|y\rangle\langle y|e^{-Q/2}|z\rangle}{\Tr e^{-Q}}
 =S_{yz}^2 .
\end{equation}
Every pair of endpoint configurations has positive probability under the product law when $g>0$, and $W$ is strictly positive. The entries of $S$ are nonnegative by the same product formula, hence strictly positive. Summing over $y$ gives $\pi(z)$.
\end{proof}

\medskip\noindent\textbf{Glossary for Appendices~\ref{app:cu-square}--\ref{app:cu-quantum}}\par\smallskip

\noindent\textbf{Time lines and spin trajectories.}\enspace The \emph{time line} at $x$ is $\{x\}\times(\R/\Z)$, or the set of all time slots at $x$ on a Trotter graph. The \emph{spin trajectory} $\omega_x$ assigns a spin to each point of this time line.

\noindent\textbf{Seams and double covers.}\enspace A spatial \emph{seam} consists of the bonds crossing a fixed cut of the torus at all times. Reversing their signs imposes antiperiodic boundary conditions. Write $s_e\in\mathbb F_2$ for the indicator of the seam, allowing sums of seams modulo two. More generally, a binary edge cochain is an assignment $e\mapsto s_e\in\mathbb F_2$ on the edges. In the \emph{double cover} $\widehat G_s$, each edge $e$ joins vertices on opposite sheets if $s_e=1$ and on the same sheet otherwise. The cover is \emph{unsigned} when all lifted couplings are ferromagnetic.

\noindent\textbf{Twist ratios and interface free energies.}\enspace For a seam across the $x$ direction the \emph{twist ratio} is $D_x=Z_{\rm ap}/Z_{\rm p}$, the antiperiodic partition function divided by the periodic one. The torus interface free energy is $-\log D_x$. With two fixed boundary columns the interface free energy is instead $F=\log(Z_{++}/Z_{+-})$, with $F_{\rm free}$ and $F_{\rm per}$ denoting free and periodic boundary conditions in the height direction.

\noindent\textbf{Currents and winding.}\enspace The \emph{odd part} of a current consists of the edges with odd multiplicity. For a sourceless current it has the law of the random even subgraph in the high-temperature expansion. The \emph{winding class} of a current component on the torus is the pair of sums of edge multiplicities across the two spatial seams, taken modulo two. A cycle is $x$-odd if it crosses the $x$ seam an odd number of times. We use the analogous convention for other seams.

\noindent\textbf{Hitting sets and sprinkling.}\enspace The \emph{hitting number} of a family of components is the minimum size of a set of time lines meeting every component in the family. In \emph{full-line sprinkling}, we independently select each time line with a prescribed probability and open all temporal edges on the selected lines.

Partition functions and their ratios are computed on the Trotter graphs of Appendix~\ref{sec:static-fk}, with spatial couplings $K/T$ and temporal couplings $J_T=\frac12\log\coth(g/T)$ for $T$ time slots. In these appendices the letter $T$ is also used for transfer operators, for a fixed integer in Appendix~\ref{cu-supp-16} and for the length $\frac12$ of a time interval with free temporal boundary conditions in Appendix~\ref{app:cu-quantum}, so we write $M$ for the number of time slots and $\kappa=J_M$ for the temporal coupling. Sampling trajectories with law $\nu_g$ at the mesh times gives exactly the temporal factor after normalization, and the spatial Riemann sums converge in $L^1$ at fixed spatial volume. Ratios of partition functions with equal numbers of sites, as in all cover and seam comparisons below, are the same whether $Z$ or the unnormalized trace is used. Statements on a Trotter graph are used at fixed spatial size and then passed to the continuum space--time Ising measure; along a sequence of sizes, the mesh can be chosen fine enough at each size for any finite list of tests.

Two further symbols have a second meaning in Appendices~\ref{app:cu-square}--\ref{app:cu-rod}. From Appendix~\ref{cu-supp-1} on, $N$ often denotes the sum of two independent random currents and $Q$ the odd part of a current; the number of sites is then written $L^2$, and the Hamiltonian enters only through partition functions. The top eigenvalue $\lambda_h=\|T_h\|$ of a transfer operator should not be confused with the KMS spectral gap $\lambda_L$, which appears only in Appendix~\ref{app:cu-quantum}.

The critical coupling $K_*(g)$ is that of Definition~\ref{def:Kstar}. In the normalization of~\cite{BG2009} the time circle has length $g$ and the spatial parameter is $\rho=2K/g$, so that $K_*(g)=(g/2)\rho_c$, as in the proof of Lemma~\ref{lem:dis-decay}. By Lemma~\ref{lem:ordered-inputs}\ref{it:ord-plus}, $K_*(g)$ is also the threshold for a positive magnetization of the plus state, and the sharpness theorem~\cite[Theorem~6.6]{BG2009} identifies it with the threshold at which the free susceptibility diverges.

\paragraph{External inputs.}
We use the sharpness theorem of~\cite[Theorems~6.2 and~6.6]{BG2009}, which in the period-one units above gives exponential spatial decay of free two-point functions strictly below $K_*(g)$ (Lemma~\ref{lem:dis-decay}), the finite-volume Simon--Lieb inequality of Lemma~\ref{lem:B-simon-lieb}, and the boundary correlation bound at the critical coupling (Corollary~\ref{cor:exit-threshold}). For finite ferromagnetic Ising graphs we use GKS, FKG and the random-cluster expansion with cluster weight two. We use \cite[Theorem~1.1 and Corollary~1.3]{DSS2023} for ferromagnetic graphs with arbitrary signed longitudinal backgrounds: a boundary-field response is maximal at zero background, and connected spin covariances are bounded by the corresponding free zero-field two-point function. Consistent pins are obtained by fixed-sign infinite-field limits. We use the Gaussian CKG generator of~\cite{CKG} in the normalization of Section~\ref{sec:setup-sampler}.

\paragraph{Transfer.}
For a column of height $h$, take the product law $\nu_g^{\otimes h}$ as the reference. Split the intra-column action equally on the two sides and use the full inter-column factor $\exp(K\int\sum_i x_i(t)y_i(t)\,dt)$. The column transfer $T_h$ is compact and self-adjoint. The inter-column kernel is positive semidefinite by the tensor-power expansion of $e^{K\langle x,y\rangle}$, and the two positive diagonal factors preserve that property. Its strictly positive kernel gives a simple positive Perron vector. An internal signed seam changes only those diagonal factors. For $S_h=T_h/\|T_h\|$ and $s_\ell(h)=\Tr(S_h^\ell)$, the periodic partition is $\|T_h\|^\ell s_\ell(h)$; use a superscript $\mathrm f$ when the transverse direction is free. Spin reversal $P$ commutes with the unsigned transfer. Inserting $P$ at the longitudinal seam yields
\[
 D_x=\Tr(P S_h^\ell)/s_\ell(h),\qquad
 R_x=s_{2\ell}(h)/s_\ell(h)^2\le1/s_\ell(h).
\]
The inequality follows from the spectrum lying in $[0,1]$. The relation $D_x\le R_x$ and the different current events represented by these ratios are proved below.

\subsection{Double covers and hitting sets for current components}\label{cu-supp-1}

For a spatial square torus of side $L\ge3$, any $K\ge0$ and fixed finite $g\ge0$ in dimensionless units, write $Z(n,m)$ for the TFIM trace with both spatial directions periodic, using periodic time of length one. Then there is $c(g)>0$, independent of $K,L$ and uniform on bounded field intervals, such that \begin{equation}
                 \frac{Z(2L,L)}{Z(L,L)^2}\ge c(g).                 \label{eq:cu-s1-1}
\end{equation} The numerator has ordinary positive couplings. For pressure we use the bound on the sum of the three double-cover ratios, together with the comparison of disagreement sets in \Cref{cu-supp-4}.

\subsubsection{The two-sheet current count}\label{cu-parity-conditioning-and-orientation}

On a periodic Trotter graph of size $M\ge3$ let $J_e=K/M$ spatially and $\kappa=\tfrac12\log\coth(g/M)$ on temporal edges. First take $g>0$. Any per-site Trotter prefactors cancel by equality of total spatial areas. Take two independent sourceless currents with weight $\prod J_e^{n_e}/n_e!$ and denote their sum by $N$. In its support graph (including isolated vertices), each component $C$ has a winding class $p(C)\in\mathbb F_2^2$: sum the \emph{multiplicities} mod 2 across the two spatial seams within that component. This single vector need not determine the subgroup spanned by the winding classes of cycles in the support. Put $P=\sum_C p(C)$. By independence of the two currents and Cauchy--Schwarz, $\Pr(P=0)\ge1/4$, since their individual winding classes are identically distributed on four values.

For a nonzero seam $s$, let $R_s$ be the partition function of the unsigned double cover $\widehat G_s$, divided by the base partition squared. Then \begin{equation}
 R_s=\Pr\big(s\cdot p(C)=0\text{ for all }C\big).                \label{eq:cu-s1-2}
\end{equation} Indeed for fixed $N$ with even total incident degrees, label each of the $N_e$ occurrences. In the ordinary two-copy expansion, assigning occurrences to sheets imposes the homogeneous mod-two incidence equation on sheet zero, with $2^{\sum_e N_e-|V|+k(N)}$ solutions. Here $k(N)$ counts support components. In the cover, prescribe the occurrence's sheet at its tail. The equation at the head shifts by the seam bit for that occurrence. This affine incidence problem has the same count if the shifted right-hand side sums to zero in each component, and no solutions otherwise. The sheet-one equation follows from total evenness. The factors $2^{2|V|}\prod J_e^{N_e}/N_e!$ are identical in the two expansions. This proves \eqref{eq:cu-s1-2}.

Condition now on the odd part of $N$, denoted by $Q=\{e:N_e\text{ odd}\}$. It has even degrees; its component winding classes and total $P$ are fixed. The ordinary count just derived shows the remaining positive even-edge choices have weights \[
 2^{k(Q\cup B)}\prod_{e\in B}(\cosh(2J_e)-1),\qquad B\subset E\setminus Q .
\] The omitted factors $\sinh(2J_e)$ on $Q$ are fixed. Thus each temporal edge is open with conditional probability at least $(\cosh(2\kappa)-1)/(\cosh(2\kappa)+1)=\tanh^2\kappa=e^{-4g/M}$, even given all the other choices. The graph therefore contains, in a coupling, $Q$ plus an independent product of temporal edges with this last probability. This can be done sequentially with common uniforms; edges of $Q$ are retained regardless. Adding any further even edges merges components and sums their winding classes. It cannot increase the dimension of their linear span.

We prove for every fixed $Q$ with $P=0$ that, already in this independent temporal edge process, the component winding classes have span at most one with probability at least $c_0(g)>0$.

\subsubsection{A finite hitting-set argument}\label{cu-a-finite-hitting-set-argument}

Call the three nonzero winding classes of components of $Q$ the three families. Every component of one family shares some time line with every component of either other family. Indeed the mod-two projected closed walks in two such components have nonzero homological intersection on the spatial torus. Disjoint projected supports would have zero intersection. Nearest-neighbor edges on the square torus can meet only at shared spatial vertices or along common edges, in both cases giving a shared time line.

For a family, define its hitting number to be the minimum number of time lines whose union meets every component in it, zero for an empty family. Order the three families $A,B,C$ by hitting numbers $a\le b\le c$. Each vertex in this family-level discussion is one fixed component of $Q$. It suffices to join \emph{all of $A$ and $B$ together}, possibly using vertices of $C$. All remaining groups then have winding classes either zero or of the third type. The joined group's winding class has the same property by $P=0$. This also handles $b=0$ without any joining.

Generate the temporal edges using independent Poisson cuts of mean $4g$ on each time line, closing a mesh edge if its slot contains a cut. For the construction use a first draw per time line conditioned on at least one cut. Independently, with probability $p=e^{-4g}$ per time line, remove all its cuts at a second stage (full-line sprinkling). The final cuts are exactly independent unconditioned Poisson processes, hence give the required product law. The first-stage mean count per time line is $\mu=4g/(1-p)$, bounded on bounded field intervals.

Choose fixed minimum hitting sets of $A,B$. At the first stage, the number of connected groups touching $A$ or $B$ is at most the sum of temporal segment counts in those hitting time lines. A cyclic time line with $m\ge1$ preliminary cuts has at most $m$ segments even with slot coincidences. The expected number of these groups is therefore at most $2\mu b$. With probability at least $1/2$ there are at most $4\mu b$ groups.

Given the first stage, choose one original $A$ or $B$ component in each such group. For any two representatives $i,j$ there are at least $\lceil c/2\rceil$ disjoint trials to connect them at the second stage. In a trial choose an original $C$ component not hit by any time line used in previous trials for this pair. This is possible while the number of used time lines is less than $c$. It shares one time line with $i$ and one with $j$; take these two time lines (or one if identical). Opening these time lines by full-line sprinkling connects $i$ and $j$ through that fixed connected component. The trials for the given pair use disjoint time lines and therefore fail jointly with probability at most $(1-p^2)^{\lceil c/2\rceil}$. No independence between different pairs is used. Conditional on the preliminary size bound, the union bound for failure is at most \[
           (4\mu b)^2(1-p^2)^{\lceil b/2\rceil}\qquad(c\ge b).
\] For $b\ge b_0(g)$ this is at most $1/2$, giving overall success at least $1/4$.

If $0<b<b_0(g)$, fix any one original component of $C$. For each of the at most $2b$ hitting time lines of $A,B$, select an $A$ or $B$ component it hits and one time line where that component meets the fixed $C$ component. Require full-line sprinkling to open all selected and hitting time lines. This requires at most $4b$ independent openings and joins all the required components. Thus $c_0=\min(1/4,p^{4b_0})$ suffices throughout. The choice can be uniform for $g$ in bounded intervals. At $g=0$ all time lines are uncut, or one can pass to the limit at fixed spatial size.

\subsubsection{Square conclusion and limits}\label{cu-square-conclusion-and-limits}

On the event that the component winding classes span at most a line, at least one nonzero combination of the two seam indicators annihilates them all. Equation \eqref{eq:cu-s1-2} and the conditional argument give \[
                    R_x+R_y+R_{x+y}\ge c_0/4 .
\] On a spatial square $R_x=R_y$. Also $R_{x+y}\le R_y$: the double cover for $x+y$ has the same row transfer as the ordinary $L\times2L$ torus, with last-to-first gluing shifted by $L$ around the doubled circumference. Its partition is $\operatorname{Tr}(T^L S)$ with $S$ a permutation and $T$ positive semidefinite, since the cross-row interaction matrix is a tensor product of positive semidefinite two-spin matrices sandwiched by positive diagonal row weights. The absolute trace is at most $\operatorname{Tr}T^L$. This proves \eqref{eq:cu-s1-1} with $c=c_0/12$ on every Trotter graph, then for the continuum trace by the Trotter limit.

The hitting argument works on rectangles too, but the two axial ratios need not agree there. In particular the displayed sum bound does not individually control $Z(2L,2L)/Z(2L,L)^2$. The event in \eqref{eq:cu-s1-2} tests total mod-two multiplicity in each connected component, not the absence of an odd cycle or a transverse domain wall.

\subsection{Double covers and a lower bound on the square-torus twist ratio}\label{cu-supp-4}

For the TFIM on a square spatial torus, write $Z_0(L)$ for the unsigned partition and $Z_x(L)$ for the sign reversal on all bonds through the spatial $x$ seam. The time circle has length one, $K=\beta J$, $g=\beta|h|$. For each bounded interval $0\le g\le G<\infty$ there are finite $C_G$ and positive $c_G$ such that \begin{equation}
 0\le E_L:=2\log Z_0(L)-\tfrac12\log Z_0(2L)\le C_G
   \qquad(K\ge0,\ L\ge3), \label{eq:cu-s4-1}
\end{equation} \begin{equation}
 \frac{Z_x(L)}{Z_0(L)}\ge c_G
   \qquad(0\le K\le K_*(g),\ L\ge3). \label{eq:cu-s4-2}
\end{equation} The lower bound on $D_x(L,L)$ applies up to and including the critical coupling.

\subsubsection{Positive association of the disagreement set}\label{cu-the-missing-association-inequality-for-unsigned-covers}

For a finite ferromagnetic zero-field Ising graph let $R_s$ denote the partition function of the unsigned double cover divided by the square of the ordinary partition, where crossing an edge with $s_e=1$ swaps sheets. The key inequality is \begin{equation}
                              R_{s+t}\ \ge\ R_s R_t                   \label{eq:cu-s4-3}
\end{equation} for \emph{arbitrary} binary edge cochains, with addition mod two.

Use two independent ordinary replicas $\sigma,\tau$ and set $V=\{v:\sigma_v\ne\tau_v\}$. The product interaction is $2J_e\sigma_i\sigma_j$ for edges internal to $V$ or to its complement, zero on crossing edges. A sheet exchange flips the sign of this interaction only when both endpoints belong to $V$. Consequently, with $Z(A)$ the zero-field Ising partition at doubled couplings on the induced subgraph of $A$, the law of the disagreement set is proportional to $Z(V)Z(V^c)$ and \[
 R_s=\mathbf E_V\, \phi_V(s\text{ annihilates every occupied cycle}),
\] where $\phi_V$ is the ordinary free Ising FK law at doubled couplings on $V$. Indeed the signed FK expansion retains precisely those graphs on which all the requested edge-sign constraints are consistent. This is the representation by the disagreement set of two replicas, not an equality of the full homology laws of FK and integer currents.

Here the disagreement set is positively associated. To verify this, for $v\notin A$, \[
 \frac{Z(A\cup v)}{Z(A)}
   = 2\,\big\langle \cosh\big(\sum_{i\in A} 2J_{iv}\sigma_i\big)\big\rangle_A.
\] Expand in even subsets with nonnegative coefficients (products of $\sinh$ and $\cosh$). Existing even spin correlations are nonnegative and increase on enlarging $A$ by GKS, adding isolated vertices first. Old coefficients also increase, and all new terms are nonnegative. Thus the ratio is increasing in $A$, i.e.~$Z$ is log-supermodular. Complementation preserves log-supermodularity, so the strictly positive weight of the disagreement set satisfies the FKG lattice criterion (the one-vertex increasing ratios give the lattice inequality). Conditional on $V$ the FK edges are associated and stochastically increasing in $V$ by free boundary inclusion, treating absent edges as closed. Their marginal is therefore associated by conditional covariance decomposition. Both annihilator events are decreasing and their intersection implies annihilation by $s+t$. This proves \eqref{eq:cu-s4-3}, without any independence assumption on the winding events.

\subsubsection{Applying the sum bound on both orientations of a square}\label{cu-applying-the-sum-bound-on-both-orientations-of-a-square}

Use the Trotter graph first, with spatial couplings $K/M$ and temporal coupling $\kappa=\frac12\log\coth(g/M)$ for $g>0$. The \hyperref[cu-supp-1]{double-cover argument} gives \begin{equation}
 R_x+R_y+R_{x+y}\ge a_G>0                                    \label{eq:cu-s4-4}
\end{equation} for the three nonzero combinations of seam indicators of \emph{any spatial lattice torus} whose quotient graph is an embedded nearest-neighbour grid. The constants do not depend on the aspect ratio, the Trotter number, or $K$. To recall exactly why the tilted torus qualifies: the double-current counting identity requires only a finite graph and the two mod-two seam labels. Two different nonzero homology classes in the spatial torus have intersection number one mod two in any primitive period basis. Disjoint projected components therefore cannot carry different nonzero classes; grid edges can meet only at a site or on a shared edge. The hitting-set proof uses just these shared time lines and the independent temporal edges of probability $e^{-4g/M}$ supplied after conditioning on the odd part of $N$. All of those facts hold verbatim for the quotient by the lattice generated by $(L,L)$ and $(L,-L)$.

Whenever a quarter-turn permutes the two primitive period vectors up to signs, $R_x=R_y$. Hence \eqref{eq:cu-s4-3} and \eqref{eq:cu-s4-4} give \[
 R_{x+y}\ge b_G:=\min\{a_G/3,(a_G/3)^2\}>0.
\] Indeed either the diagonal ratio is itself at least $a_G/3$, or both axial ones are. No shear estimate on the rotated lattice is needed.

Start with periods $(L,0),(0,L)$. The double cover for $x+y$ has periods $u=(L,L),v=(L,-L)$, the kernel of the sum of period coordinates mod two. A quarter-turn interchanges $u,v$ up to signs. Its double cover for $x+y$ has periods $u+v=(2L,0),u-v=(0,2L)$. Thus writing $Z_\diamond$ for the intermediate tilted torus, \[
 Z_\diamond\ge b_G Z_0(L)^2,\qquad
 Z_0(2L)\ge b_G Z_\diamond^2\ge b_G^3 Z_0(L)^4 .
\] The reverse inequality $Z_0(2L)\le Z_0(L)^4$ is the usual nonnegative transfer trace inequality along each axis. The Trotter scalar factors cancel by equal total areas in each cover comparison. Take the limit at fixed $L$, and use continuity at $g=0$. This proves \eqref{eq:cu-s4-1} with $C_G=(3/2)\log(1/b_G)$. In particular the axial ratio $Z_0(2L,2L)/Z_0(2L,L)^2$ is at least $b_G^3$ because $Z_0(2L,L)\le Z_0(L)^2$.

\subsubsection{The twist ratio below and at the critical coupling}\label{cu-the-signed-conclusion-and-why-the-side-of-the-transition-matters}

For $D_x(L,L)=Z_x(L)/Z_0(L)$ and $F_L=-\log D_x(L,L)$ the twisted double-cover identity gives \begin{equation}
                  F_L\le\tfrac12 F_{2L}+E_L.                       \label{eq:cu-s4-5}
\end{equation} For completeness, project the signed current on the double cover for $x$ to the base. Given total edge multiplicities $N$, label every occurrence; the possible assignments of occurrences to sheets solve an affine binary incidence system. If consistent there are exactly as many assignments as in the homogeneous system from two independent base currents. A sign on one lift of the seam changes by the seam character under a homogeneous cycle toggle. Its sum vanishes if any occupied $x$-odd cycle exists, and otherwise is bounded above by the unsigned assignment count. For the homogeneous base system that same no-odd-cycle probability is $D_x(L,L)$, by toggling the sign character of the first current. This proves $Z_x(2L,L)/Z_0(L)^2\le D_x(L,L)$. Taking transfer in $y$ with the signed $x$ bonds inside each row gives a positive semidefinite matrix (positive diagonal sandwich of the ferromagnetic between-row transfer), hence $Z_x(2L)\le Z_x(2L,L)^2$. This proves \eqref{eq:cu-s4-5} without dropping a possibly negative sign as an equality.

Fix $K<K_*(g)$. By \cite[Theorems 6.2 and 6.6]{BG2009}, the periodic-time two-point function in a free spatial box is at most $C e^{-c|x-y|_\infty}$, uniformly in the imaginary times. For two points on the torus separated by at least $R/4$, condition outside a box $B$ of radius $\lfloor R/8\rfloor$ about the first point. At zero boundary field the conditional mean of its spin is zero. Interpolating to the prescribed exterior paths $\eta$ gives the bound
\[
 \big|\mathbb E[\sigma_{x,t}\mid\eta]\big|
 \le K\!\sum_{\substack{u\in B,\ v\notin B\\u\sim v}}\!
       \int_0^1 \langle\sigma_{x,t}\sigma_{u,s}\rangle_{B,\mathrm{free}}\,ds
 \le C R e^{-cR}.
\]
Indeed the interpolating derivative is the connected covariance times the boundary profile of modulus at most one; \cite[Corollary 1.3]{DSS2023} bounds it by the free zero-field correlation. Multiply by the exterior spin of modulus one and average. The bound also holds with a larger constant on all sufficiently fine meshes at each fixed $R$, since Riemann weights converge in $L^1$ under trajectories sampled from $\nu_g$, uniformly for bounded tests. This proves the required estimate, uniform in the sites and imaginary times.

On a Trotter graph, $D_x(R,R)$ is the ordinary FK probability of no occupied $x$-odd cycle. Any such cycle uses a spatial seam edge whose removal leaves a path from an endpoint to a time line at distance at least $R/4$ for $R$ large. Given the rest, this seam edge is present with probability at most $2K/M$. Connecting to \emph{any} point of the distant time line costs at most $e^{2g}$ times the probability to connect to its time-zero point: use positive association and the conditional lower bound $(\tanh\kappa)^M=e^{-2g}$ for the entire target time line. Thus a union bound over $RM$ seam edges and at most $R^2$ target time lines, followed by the fixed-$R$ mesh limit, gives $1-D_x(R,R)\le C R^4 e^{-cR}$. The two-point bounds pass uniformly in mesh times at fixed finite volume by sampling the trajectories drawn from $\nu_g$ on the mesh; spatial Riemann weight errors tend to zero in $L^1$. At $g=0$ the same estimate uses uncut time lines.

Iterating \eqref{eq:cu-s4-5} at that fixed subcritical coupling now yields $F_L\le2C_G$ because the dyadic remainder vanishes. Only \emph{after} this uniform bound is obtained do we take $K\uparrow K_*(g)$ at fixed finite $L$, by continuity. This proves \eqref{eq:cu-s4-2} for $0<g\le G$. For $g=0$ and $K\le K_*(0)$, Proposition~\ref{prop:Kstar}\ref{it:prelim-Kstar-phase} gives $K\le K_*(g')$ for every $g'>0$; since $c_G$ is uniform in $g'\in(0,G]$ and $Z_x(L)/Z_0(L)$ is continuous in $g'$ at fixed $L$, letting $g'\downarrow0$ proves \eqref{eq:cu-s4-2} at $g=0$ as well. In the ordered phase the same argument has an uncontrolled remainder of order $L$; \eqref{eq:cu-s4-1} alone would not suffice there.

\subsection{The initial polynomial winding lower bound}\label{cu-supp-5}

Work at $K=K_*(g)$, $0<g<\infty$, in the positive $q=2$ FK representation with periodic time of length one. Its independent reference has spatial bridges of intensity $2K$ and time cuts of intensity $g$, reweighted by $2^{\#\text{components}}$. All connections used below traverse edges of the graph, without using boundary wiring.

\subsubsection{A free-square link}\label{cu-a-physical-critical-link-in-a-genuinely-free-centered-square}
Put $Q_r=[-r,r]^2\cap\mathbb Z^2$ with free spatial edges and full time lines. By Corollary~\ref{cor:exit-threshold}, the second inequality of~\eqref{eq:exit} holds at $K=K_*(g)$: translating the box $B_r$ of Appendix~\ref{sec:static-exit} so that its center is the origin,
\[
 1\le K_*(g)e^{2g}\sum_{e\in\partial_EQ_r}\langle Z_0Z_{a_e}\rangle_{Q_r},
\]
where $\langle\cdot\rangle_{Q_r}$ is the Gibbs state of the free box $Q_r$ at zero longitudinal field and $a_e\in Q_r$ is the inner endpoint of the exit bond $e$. There are $4(2r+1)$ exit bonds, so some boundary site $a$ satisfies $\langle Z_0Z_a\rangle_{Q_r}\ge(4(2r+1)K_*(g)e^{2g})^{-1}$, as in the proof of Proposition~\ref{prop:signal}. By Lemma~\ref{lem:trotter-fk}, this equal-time correlation is the limit of the probability, under the free FK measure of the Trotter graph of $Q_r$, that $(0,0)$ and $(a,0)$ are connected. Therefore some equal-time connection to the boundary has probability at least $c_g/r$; by square symmetry choose its end as $(r,b)$, $|b|\le r$. In a larger FK graph the conditional law on the box given the outside edges dominates the free box law. The free event uses only the box edges, so boundary wiring is never used as part of a path.

\subsubsection{A polynomial winding lower bound}\label{cu-a-true-winding-at-every-size-from-a-prescribed-rod}
On an $L\times L$ torus take $r=\lfloor(L-2)/2\rfloor$, and place the two open boxes at centers $(0,0)$ and $(2r,0)$ in the lift. Reflect the second link in $x=r$. Both link events meet at $(r,b,0)$. Each box embeds injectively since it uses only $2r+1<L$ spatial levels in each direction, and no wrap edge between its own opposite faces is included. FK association and free-box comparison give both links with probability at least $c_g/r^2$. Add the at most three remaining horizontal bonds from $(2r,0)$ to $(L,0)$, requiring uncut time lines and one bridge across each of those bonds. This has a fixed positive free local probability and joins the two links at time zero. The resulting closed walk in the graph has winding $(1,0)$; decomposing the walk into cycles gives an $x$-odd cycle in the specified component. Thus $1-D_x(L,L)\ge c_g L^{-2}$ for $L\ge4$. For finitely many smaller simple tori fix a whole horizontal circuit with the same finite-energy construction.

\subsection{The doubling recursion for winding probabilities and trace bounds}\label{cu-supp-6}

For $n\ge 3$ and $K\ge K_*(g)$ we have
\begin{equation}
 \boxed{\quad 1-\frac{Z_x(n,n)}{Z(n,n)}
          =\phi_{n,n}(\text{an occupied cycle has odd }x\text{-winding})
          \ \ge\ \frac1{32}.\quad}                                      \label{eq:cu-s6-1}
\end{equation} Here $Z$ is the ordinary thermal partition and $Z_x$ flips the sign of every spatial interaction across one $x$ seam. The constant in \eqref{eq:cu-s6-1} does not depend on the polynomial prefactor used to initiate the argument. Monotonicity extends \eqref{eq:cu-s6-1} to larger $K$ at fixed $g$. Together with the lower bound on the twist ratio in Appendix~\ref{cu-supp-4}, this bounds $D_x(n,n)$ away from both zero and one at the critical coupling. The proof also gives a lower bound on the winding probability for rectangular tori of bounded aspect ratio and an upper bound on the periodic transfer gap.

\subsubsection{The pullback inequality}\label{cu-the-pullback-inequality}

For a finite zero-field ferromagnetic Ising graph let $D_t=Z_t/Z$ for signs $(-1)^{t_e}$ on bonds, and $R_s=Z(\widehat G_s)/Z^2$ for the unsigned double cover swapping sheets on edges with $s_e=1$. Write $\widehat t$ for the pullback of $t$, i.e.~\emph{both} lifts of a $t$-negative edge are negative. Then \begin{equation}
       R_s\ge D_s,\qquad
       R_s(1-D_{\widehat t}(\widehat G_s))\le 1-D_t^2.                \label{eq:cu-s6-2}
\end{equation}

Use the labeled-occurrence count from \Cref{cu-parity-conditioning-and-orientation}, which holds on any finite base graph. Write $B_s$ for consistency of the incidence equations, i.e., even total multiplicity across $s$ in every component of the sum $N$. The only additional factor for the signed cover is the pulled-back character, giving
\[
  R_s=\Pr(B_s),\qquad
  R_s D_{\widehat t}=\mathbb E[\mathbf1_{B_s}(-1)^{\sum_e t_eN_e}].
\] The latter equality uses the pullback: the sign is independent of the sheet assignment. Without the indicator the expectation of this sign is $D_t^2$ by independence. Bounding the nonnegative quantity $1-(-1)^{\sum_e t_eN_e}$ with and without the indicator proves the second inequality in \eqref{eq:cu-s6-2}.

Also $D_s=\mathbb E(-1)^{\sum s_e(n_1)_e}$. Conditional on $N$, this character averages to zero if the support contains any $s$-odd cycle, by toggling the copy assignment of a labeled occurrence on each edge around that cycle. Otherwise the character is identically one. Absence of such a cycle implies $B_s$ since the total multigraph is Eulerian, proving the first inequality.

Apply \eqref{eq:cu-s6-2} to the Trotter graph with period one in imaginary time. Its spatial and temporal couplings are $K/M$ and $\frac12\log\coth(g/M)$, respectively. The $x$ double cover of an $n\times n$ torus is the $2n\times n$ torus. The $y$ seam on it is precisely the pullback of the $y$ seam on the base. The ratios pass to the TFIM traces at each fixed spatial size, since the Trotter factors cancel by equality of total volumes. Equivalently use trajectories sampled from $\nu_g$ and bounded convergence of the spatial energies. In the ordinary FK representation $D_t$ is the probability that every occupied cycle is $t$-even, by summing the consistent spin assignments; the same expansion with space bridges and time cuts gives the stated continuous-time identity. At $g=0$ the same count is on the spatial graph alone.

Write $D_x(m,h)=Z_x(m,h)/Z(m,h)$ and likewise for $D_y$, where the first argument is the $x$ circumference. Put $d_n=1-D_x(n,n)=1-D_y(n,n)$. By \eqref{eq:cu-s6-2}, whenever $d_n<1$, \begin{equation}
  1-D_y(2n,n)
    \le \frac{1-(1-d_n)^2}{R_x(n,n)}
    \le \frac{2d_n}{1-d_n}.                                          \label{eq:cu-s6-3}
\end{equation} Here $R_x(n,n)=Z(2n,n)/Z(n,n)^2$. The denominator $R_x(n,n)$ accounts for the normalization of the twist ratios.

\subsubsection{Squaring after rotation}\label{cu-squaring-after-rotation}

Let $T_h$ be the ferromagnetic transfer operator in the long direction with periodic transverse height $h$ and $P$ global spin flip. Use, for example, the free single-site path law $\nu_g$ and half the within-column energy on each side; all partition ratios and normalized spectra agree with the thermal trace convention. This gives a self-adjoint positive semidefinite compact operator: the between-column kernel is the exponential of $K$ times the sum of the $L^2(\R/\Z)$ inner products of corresponding trajectories, with nonnegative tensor-power expansion, sandwiched by positive diagonal factors. It commutes with $P$, and the Perron vector is even and simple by strict kernel positivity. Set $S_h=T_h/\|T_h\|$ and $s_m(h)=\operatorname{Tr}S_h^m$. These traces are finite for $m\ge2$. The nonleading eigenvalues are in $[0,1)$.

For any $m,h\ge3$, \begin{equation}
  D_x(m,h)\le R_x(m,h)
   =\frac{s_{2m}(h)}{s_m(h)^2}
   \le\frac1{s_m(h)},\qquad
  1-D_x(m,h)=\frac{2\operatorname{Tr}(P_- S_h^m)}{s_m(h)}
             \le 2(s_m(h)-1),                                       \label{eq:cu-s6-4}
\end{equation} where $P_-=(I-P)/2$. The first inequality is \eqref{eq:cu-s6-2}, and the last inequality in the first chain is $s_{2m}(h)\le s_m(h)$ \emph{after} division by the Perron power.

Rotate the $2n\times n$ rectangle before applying \eqref{eq:cu-s6-4}: $D_y(2n,n)=D_x(n,2n)$, so the power is $n$ and the transverse height is $2n$. When $d_n\le1/6$, \eqref{eq:cu-s6-3} and \eqref{eq:cu-s6-4} imply \[
  s_n(2n)-1\le D_y(2n,n)^{-1}-1
          \le \frac{2d_n}{1-3d_n}\le4d_n.
\] Keeping that \emph{same height} $2n$ and doubling the power, the contribution of all nonleading eigenvalues satisfies \[
  s_{2n}(2n)-1=\sum_{j\ge2}\lambda_j(S_{2n})^{2n}
       \le \left(\sum_{j\ge2}\lambda_j(S_{2n})^n\right)^2.
\] Another use of \eqref{eq:cu-s6-4} gives the finite-size criterion \begin{equation}
                  d_{2n}\le32d_n^2\qquad(d_n\le1/6).                 \label{eq:cu-s6-5}
\end{equation} Neither a spectral gap assumption nor the pressure bound enters \eqref{eq:cu-s6-5}.

\subsubsection{Why small winding cannot occur at criticality}\label{cu-why-small-winding-cannot-occur-at-criticality}

At the critical coupling, \Cref{cu-supp-5} gives $d_L\ge c_g L^{-2}$ for all large $L$, using paths connecting sites at the same imaginary time.

If $32d_n=q<1$ at even one size $n\ge3$, \eqref{eq:cu-s6-5} gives $32d_{2^j n}\le q^{2^j}$ for all $j$. This contradicts the polynomial lower bound. This proves \eqref{eq:cu-s6-1}. The FK event is increasing in the spatial coupling, hence the same lower bound applies at larger $K$.

\subsubsection{Rectangular tori and an odd transfer excitation}\label{cu-rectangular-tori-and-an-odd-transfer-excitation}

Here use also the bounded \hyperref[cu-supp-4]{finite-size correction to the square pressure}. In the same transfer normalization put $p=\lim_{m\to\infty}m^{-2}\log Z(m,m)$, which exists by the usual tiling bound (deleting a spatial bond changes the log partition by at most $K$). The bound on this correction iterated at $m,2m,\ldots$ gives \[
         0\le\log Z(m,m)-m^2p\le C_g,\qquad m\ge3.
\] Also $\log\|T_h\|\ge hp$: for $M$ a large multiple of $h$, repetitively applying the trace power bound in the transverse direction gives $Z(M,M)\le Z(M,h)^{M/h}$, and $M^{-1}\log Z(M,h)\to\log\|T_h\|$. For $m\le h$, use rotation and monotonicity of the $\ell^p$ norms. For nonnegative eigenvalues $(\mu_j)$ and $h\ge m$, $\sum_j\mu_j^h\le(\sum_j\mu_j^m)^{h/m}$, whether or not $h/m$ is an integer. Thus \[
  s_m(h)\le e^{-mhp}Z(h,m)
         \le e^{-mhp}Z(m,m)^{h/m}
         \le \exp(C_g h/m).
\] For $m\ge h$ use $s_m(h)\le s_h(h)$. Thus $s_{\lceil h/2\rceil}(h)\le C'_g$ at all large $h$ (absorbing small cases separately).
With $f_h=\log\|T_h\|-hp$ this also gives $0\le f_h\le C_g/h$, since $\|T_h\|^h\le\Tr T_h^h=Z(h,h)\le e^{h^2p+C_g}$.

Write $r_h$ for the largest odd eigenvalue of $S_h$. From \eqref{eq:cu-s6-1},\eqref{eq:cu-s6-4}, \[
  \frac1{64}\le\operatorname{Tr}(P_- S_h^h)
       \le r_h^{\lfloor h/2\rfloor}s_{\lceil h/2\rceil}(h).
\] Consequently $r_h\ge \exp(-C''_g/h)$, or $1-\lambda_2(T_h)/\lambda_1(T_h)\le C''_g/h$. For every fixed $A\ge1$ and $1/A\le m/h\le A$, the lower bound $2r_h^m/s_m(h)$ on the winding probability is at least $c_{g,A}>0$. The estimate does not require identifying the second eigenvalue with an odd mode.

Deleting a transverse seam can decrease the FK winding probability. The corresponding lower bound for a cylinder with free transverse boundaries therefore requires a separate argument in Appendix~\ref{cu-supp-11}.

\subsection{Separation of the double-cover and twist ratios}\label{cu-supp-7}

\subsubsection{A strict gap between two current tests}\label{cu-a-strict-gap-between-two-current-tests}

Let $p_{10},p_{11}$ be the probabilities that one sourceless current's total winding class is, respectively, $(1,0)$ and $(1,1)$. For any integer $B\ge1$ the bound on the Trotter graph is
\begin{equation}
 R_x-D_x\ge
 \big[p_{10}p_{11}-2(1-D_x)^{B+1}\big]e^{-4g(2B+1)}.
 \label{eq:cu-s7-1}
\end{equation}
Here both independent currents use the same mesh. By \Cref{cu-supp-6}, the difference counts the event that every component of the support of $N$ has even total multiplicity across the $x$ seam and at least one component contains an $x$-odd cycle.

For a single current, the edges of its odd part $Q$ have even degrees and law proportional to $\prod_{e\in Q}\tanh J_e$. Write $(X,Y)$ for their total spatial homology over $\mathbb F_2$. By the unsigned expansion with one character inserted, \[
 \Pr((X,Y)=(1,0))=\tfrac14(1-D_x+D_y-D_{x+y}),\qquad
 \Pr((X,Y)=(1,1))=\tfrac14(1-D_x-D_y+D_{x+y}).
\] Use the $(1,0)$ event for the first independent current and the $(1,1)$ event for the second.

Here is a uniform component-count estimate. For each $Q$, let $N_x(Q)$ count its connected components containing an $x$-odd cycle, not their linear rank. Then \begin{equation}
                   \Pr(N_x(Q)\ge k)\le (1-D_x)^k.                  \label{eq:cu-s7-2}
\end{equation} Indeed, augmenting $Q$ by independent bonds of probabilities $\tanh J_e$ gives ordinary zero-field FK: for each final edge set the number of admissible even subgraphs is the size of its binary cycle space. Therefore occurrence of an $x$-odd cycle in $Q$ has probability at most $1-D_x$. Explore whole components of $Q$ in deterministic remaining-root order, including isolated sites. Once the entire component of the odd part at a root is specified (all edges leaving it absent), the untouched graph still has precisely the same random even subgraph law on the induced subgraph. Stop upon finding the first component with the desired property. The remaining chance of at least one more is at most $1-D_x$ by the same augmentation and FK monotonicity under edge deletion. Iterate. This counts components of the odd part before full-line sprinkling.

The event of these two parities with both component counts at most $B$ has probability at least $p_{10}p_{11}-2(1-D_x)^{B+1}$, by \eqref{eq:cu-s7-2}. Fix the two odd parts there. Label their nonzero component winding classes $a=(1,0)$, $b=(1,1)$, and $c=(0,1)$. At least two types occur. There are at most $2B$ components of types $a,b$. Any two different types meet on a time line by the torus intersection pairing, but their space--time paths need not already touch.

If a component of type $c$ is present, choose one and select a time line it shares with each component of type $a$ or $b$. Otherwise, choose one component of each of types $a$ and $b$, select a time line they share, and select a time line joining each remaining component of nonzero winding class to the chosen component of the other type. This takes at most $2B+1$ time lines. \emph{Conditional on the odd parts of the two currents}, all remaining integer multiplicities are independent Poisson weights conditioned on their individual parities. A temporal edge not already guaranteed present in $N$ is absent with probability $\operatorname{sech}^2\kappa$, $\kappa=\frac12\log\coth(g/M)$. Hence the probability it is present is $\tanh^2\kappa=e^{-4g/M}$. Making all the selected time lines uncut costs at worst $\exp[-4g(2B+1)]$. The selection used no information about those extra multiplicities.

The joined components with odd $x$ winding have even total multiplicity across the $x$ seam. Any subsequent mergers preserve that condition and no $x$-odd cycle can be destroyed by adding edges. This proves \eqref{eq:cu-s7-1}; pass the finite-volume partition ratios to the continuum limit at fixed $B$.

\subsection{Periodic pressure and the transverse twist ratio at the critical coupling}\label{cu-supp-8}
Let $\lambda_h$ and $\lambda_h^{\rm tw}$ be the Perron roots of the column transfer operators with periodic and antiperiodic boundary conditions, respectively, in the height direction. With $p$ the bulk pressure, we prove
\begin{equation}
 \boxed{\qquad
  \frac{c_g}{h}\le f(h):=\log\lambda_h-hp\le\frac{C_g}{h},
  \qquad \lambda_h^{\rm tw}/\lambda_h\le e^{-c_g/h}.\qquad}          \label{eq:cu-s8-1}
\end{equation} In particular on every \emph{spatial torus} of length $n\ge h$, \begin{equation}
 \frac{Z_y(n,h)}{Z(n,h)}\le C_g e^{-c_g n/h},\qquad
 \frac{Z(n,2h)}{Z(n,h)^2}\le C_g e^{-c_g n/h}.                       \label{eq:cu-s8-2}
\end{equation} The first ratio is the probability of \emph{no} occupied $y$-odd cycle, the second the double-cover ratio $R_y$. This concerns transfer in $x$ with a \emph{transverse} twist, not the ordinary transfer's second eigenvalue. The same proof works for $g=0$.

\subsubsection{A lower bound on the ratio of two transfer traces}\label{cu-a-definite-amount-of-nonplateau-spectrum}

Set $S_h=T_h/\lambda_h$ and $s_m(h)=\operatorname{Tr} S_h^m$. We use the positive semidefinite transfer, the upper bound on the square pressure correction and the two-sided bounds on the twist ratio established in \hyperref[cu-supp-4]{the pressure and twist argument} and \hyperref[cu-supp-6]{the doubling recursion}. In particular, with $D_x=Z_x(h,h)/Z(h,h)$ and $R_x=Z(2h,h)/Z(h,h)^2$, \begin{equation}
   d_g\le D_x\le 1-1/32,\qquad D_x\le R_x=\frac{s_{2h}(h)}{s_h(h)^2}
                           \le\frac1{s_h(h)}.                      \label{eq:cu-s8-3}
\end{equation} We claim \begin{equation}
               \inf_{h\ge3}\log\frac{s_h(h)}{s_{2h}(h)}>0.          \label{eq:cu-s8-4}
\end{equation}

We will verify a strict comparison $R_x-D_x\ge c'_g>0$ on any putative sequence violating \eqref{eq:cu-s8-4}. This uses the \hyperref[cu-supp-7]{comparison of the two ratios}. We estimate the probabilities of the two winding classes below. Let $D_{x+y}$ denote the twist ratio with both signs reversed. It is nonnegative because $Z_{x+y}$ is a sum of positive Boltzmann weights. The upper bound $D_{x+y}\le D_x$ follows by taking the transfer in $y$ with the $x$ signs internal to each row. This is still a positive diagonal sandwich of a positive semidefinite between-row kernel, so inserting the global flip in its trace can only decrease it. By square rotation $D_x=D_y$. The odd part of a sourceless current has probabilities \begin{equation}
       p_{10}=(1-D_{x+y})/4,\qquad
       p_{11}=(1-2D_x+D_{x+y})/4                                  \label{eq:cu-s8-5}
\end{equation} of the indicated total winding classes. Formula \eqref{eq:cu-s8-5} follows by Fourier inversion of the two seam characters, initially on a Trotter graph.

If $s_h(h)-s_{2h}(h)\to0$ along a sequence, each quantity $u_i=\lambda_i(S_h)^h$ is in $[0,1]$ and $\sum_i u_i(1-u_i)\to0$. Consequently \[
              \sum_i |u_i-\mathbf1_{u_i>1/2}|\longrightarrow0 .
\] The number $d$ of retained terms is bounded by \eqref{eq:cu-s8-3}. Taking a subsequence fixes their even and odd counts $d_+,d_-$, using a basis diagonalizing spin flip. The odd trace is $(1-D_x)s_h(h)/2\ge1/64$, so $d_-\ge1$. We have $R_x\to1/d$ and $D_x\to(d_+-d_-)/d$. Then $0<d_g\le D_x\le R_x$ forces the integer $d_+-d_-=1$. Thus $d\ge3$ and both winding class probabilities in \eqref{eq:cu-s8-5} are bounded away from zero along this sequence.

By \eqref{eq:cu-s8-5}, both winding class probabilities have a positive lower bound on the proposed sequence. Choose a single $B$ large enough that the error term in \eqref{eq:cu-s7-1} is less than half their product, using $D_x\ge d_g$. This gives a strictly positive lower bound on $R_x-D_x$, contrary to the limiting values just found. At any fixed finite height an odd eigenvalue lies strictly between zero and one, by \eqref{eq:cu-s8-3} and simplicity of the Perron root. Thus \eqref{eq:cu-s8-4} holds uniformly.

\subsubsection{A lower bound on the finite-size correction to the pressure}\label{cu-the-pressure-telescope}

The \hyperref[cu-supp-6]{square pressure estimate} gives $0\le f(h)\le C_g/h$. The function $f(h)$ is nonincreasing: at a fixed large $m$, rotate to write \[
  \frac1m\log Z(m,h)-hp=\frac{h}{m} f(m)+\frac1m\log s_h(m).
\] As $m\to\infty$ the left side tends to $f(h)$ and the first term on the right vanishes. The last term is nonincreasing in $h$ because the transfer was Perron normalized.

Let $L(h)=\log s_h(h)$, bounded between $0$ and $C_g$ by \eqref{eq:cu-s8-3}. Computing $Z(2h,h)$ in both orientations gives \[
       \log s_h(2h)=\log s_{2h}(h)+2h f(h)-h f(2h).
\] Thus for some $a_g>0$ by \eqref{eq:cu-s8-4}, \begin{equation}
      a_g\le L(h)-\log s_{2h}(h)
          \le L(h)-L(2h)+2h f(h).                                  \label{eq:cu-s8-6}
\end{equation} Here $s_h(2h)\ge s_{2h}(2h)$, comparing powers at \emph{fixed doubled height}. Sum \eqref{eq:cu-s8-6} at heights $h,2h,\ldots,2^{j-1}h$. Monotonicity gives \[
                j a_g\le C_g+2(2^j-1)h f(h).
\] Choose a fixed $j>C_g/a_g$. This proves the lower bound on $f$.

\subsubsection{Exponential decay of the transverse twist ratio}\label{cu-the-signed-root-and-the-transverse-twist}

The double-cover bound in the $y$ direction $Z_y(n,h)/Z(n,h)\le Z(n,2h)/Z(n,h)^2$ is the first inequality of the pullback inequality~\eqref{eq:cu-s6-2}. Taking logarithms, dividing by $n$ and sending $n\to\infty$ gives \[
   \log(\lambda_h^{\rm tw}/\lambda_h)
       \le \log\lambda_{2h}-2\log\lambda_h
       =f(2h)-2f(h)\le -f(h)\le-c_g/h .
\] The signed column transfer still has positive kernel and nonnegative spectrum since its changed interactions are within columns. For $n\ge h$, bound its trace of power $n$ by $(\lambda_h^{\rm tw})^{n-h} Z_y(h,h)$, and use $Z_y(h,h)\le Z(h,h)\le C_g\lambda_h^h$. Alternatively the double-cover ratio itself is bounded by \[
  \frac{Z(n,2h)}{Z(n,h)^2}
    \le s_n(2h)\, e^{-n f(h)}
    \le C_g e^{-c_g n/h}
\] by the normalized rectangular trace bound at powers at least half the height. This proves \eqref{eq:cu-s8-2}.

A cycle winding in the transverse direction can use the longitudinal seam. We next study winding after that seam is removed.

\section{Cycles in annuli and the spectral gap of the periodic transfer matrix}\label{app:cu-annulus}
Fix $g>0$ and $K=K_*(g)$. We prove Proposition~\ref{prop:transfer-gap} by contradiction. Let $s$ be the $x$ seam of the torus, consisting of the bonds joining its last and first columns at every time slice.

If $\lambda_2(S_h)^h\to1$, then for every sufficiently large fixed $k$ and all large $h$ along this sequence,
\[
 D_x(2kh,h)\ge\tfrac32 D_x(kh,h),\qquad
 D_x(kh,h)=\Pr(|C\cap s|\text{ even for every open cycle }C).
\]
Iterating this inequality would give a probability greater than one. To control the error at each doubling, we use open cycles separating the two boundaries of a square annulus to connect paths that visit the same site at different times.

\subsection{The trace of the transfer matrix on a cylinder with free ends}\label{cu-supp-9}

We first bound the probability that an open cycle winds an odd number of times around a long cylinder. This also bounds the contribution of the smaller eigenvalues to the trace of the transfer matrix.
\subsubsection{Cutting the torus into strips}\label{cu-deleted-rows-give-the-right-sign-of-comparison}

For a strip of height $h$ with free transverse boundaries, let $v=\nu_g^{\otimes h}$ be the column law from~\eqref{eq:rod-measure}. On $L^2(v)$ let $Pf(\eta)=f(-\eta)$ and use the transfer kernel
\[
 T(\eta,\xi)=
 \exp\!\left(K\int_0^1\!\left[
    \sum_{j=1}^h\eta_j\xi_j+
    \tfrac12\sum_{j=1}^{h-1}(\eta_j\eta_{j+1}+\xi_j\xi_{j+1})
                          \right]dt\right).
\]
Write $u(\eta)$ for the factor involving only $\eta$ and $\langle\eta,\xi\rangle=\int_0^1\sum_j\eta_j(t)\xi_j(t)\,dt$. Then
\[
 T(\eta,\xi)=u(\eta)u(\xi)\sum_{a\ge0}\frac{K^a}{a!}
                    \langle\eta^{\otimes a},\xi^{\otimes a}\rangle .
\]
Thus $T$ is positive semidefinite. Its bounded symmetric kernel gives compactness, and strict positivity gives a simple top eigenvalue $\lambda$. Since $PT=TP$, the positive top eigenfunction is even.

For this strip put $S=T/\lambda$, $s_n=\Tr S^n$ and $P_-=(I-P)/2$. For $n\ge3$,
\[
 D_x^{\mathrm f}(n,h)=\frac{\operatorname{Tr}(P T^n)}{\operatorname{Tr} T^n}
       =\frac{Z_x(n,h;\mathrm{free\ in\ }y)}
              {Z_0(n,h;\mathrm{free\ in\ }y)}.
\]
The insertion of $P$ reverses the sign of the interaction between the last and first columns. We can bound this ratio by fitting disjoint strips into a square torus.

\begin{lemma}[Trace of the transfer matrix on a long cylinder]\label{lem:cu-strip-trace}
There exists an integer $b=b(g)\ge3$ such that for all $h\ge1$ and $n\ge bh$, with $k=\lfloor n/(bh)\rfloor$,
\[
 s_n-1\le 3^{-k},\qquad \Tr(P_-S^n)\le 6^{-k},\qquad
 1-D_x^{\mathrm f}(n,h)\le 2\cdot 6^{-k}.
\]
\end{lemma}

\begin{proof}
Cut the $n\times n$ torus into $m=\lfloor n/h\rfloor$ strips of height $h$. Delete spatial bonds between strips and in unused rows. For the $x$ seam $s$ put
\[
 E=\{|C\cap s|\equiv0\bmod 2\text{ for every open cycle }C\}.
\]
On $E$ one can assign spins consistently by reversing the sign across $s$ and keeping it unchanged along every other open edge. Closing edges preserves $E$. The strips are independent after the cut, so
\[
 \Pr_{\rm torus}(E)\le \Pr_{\rm cut}(E)
    =\prod_{i=1}^m \Pr_{{\rm strip}\ i}(E).
\]
Take the mesh limit and apply the square-torus bound of Appendix~\ref{cu-supp-4}. We obtain
\begin{equation}
 d_g\le D_x(n,n)\le D_x^{\mathrm f}(n,h)^m,\qquad
       1-D_x^{\mathrm f}(n,h)\le C_g/m.                              \label{eq:cu-s9-1}
\end{equation}

To pass from the twist ratio to the trace, use the longitudinal double-cover ratio
\[
 R_x(n,h)=\frac{\operatorname{Tr} S^{2n}}{s_n^2}
                \ \ge\ D_x^{\mathrm f}(n,h).
\]
In the coupling of Appendix~\ref{cu-supp-6}, $E$ forces the total multiplicity of edges in $s$ to be even in each component of the sum of two currents. The probability of the latter event is $R_x$. Since $s_{2n}\le s_n$,
\[
 D_x^{\mathrm f}(n,h)\le R_x(n,h)\le s_n^{-1}\le1 .
\]

By~\eqref{eq:cu-s9-1}, we can choose $b\ge3$ so that $D_x^{\mathrm f}(bh,h)\ge d_g^{1/b}\ge3/4$. At $N=bh$ we obtain
\[
 s_N-1\le1/3,\qquad \operatorname{Tr}(P_- S^N)
                 = (1-D_x^{\mathrm f}(N,h))s_N/2\le1/6.
\]
For $k=\lfloor n/N\rfloor$, each eigenvalue of $S^n$ is at most the $k$th power of the corresponding eigenvalue of $S^N$. Summing over the orthogonal complement of the leading eigenvector and over the odd subspace, respectively, gives
\[
 s_n-1\le(s_N-1)^k,\qquad \Tr(P_-S^n)\le\big(\Tr(P_-S^N)\big)^k.
\]
The last assertion follows from $1-D_x^{\mathrm f}(n,h)=2\Tr(P_-S^n)/s_n$. In particular, if $\psi_0$ is the unit eigenvector of $S$ for eigenvalue one, the bound on $s_{bh}-1$ gives $\|S^h|_{\psi_0^\perp}\|\le 3^{-1/b}$.
\end{proof}

\subsection{Components that cross a seam an odd number of times}\label{cu-supp-10}

For cylinders of bounded aspect ratio we need a lower bound on the winding probability. We compare a torus with the cylinder obtained by cutting one seam. To keep track of which winding components survive the cut, we first describe how to sample them independently from a larger collection.
\subsubsection{Sampling the components on a finite graph}\label{cu-the-skeleton-identity-on-a-finite-graph}

For a zero-field Ising graph write $t_e=\tanh J_e$, $w(Q)=\prod_{e\in Q}t_e$ and \[
  H_G=\sum_{\partial Q=0} w(Q),\qquad
  H_G^-=\sum_{\partial Q=0} w(Q)(-1)^{|Q\cap s|}.
\]
Here $s$ is the set of edges with reversed signs. On $G$ and on each induced subgraph,
\[
 H_G=\frac{Z_G}{2^{|V|}\prod_e\cosh J_e}>0,\qquad
 H_G^-=\frac{Z_G^-}{2^{|V|}\prod_e\cosh J_e}>0 .
\]
For the odd part $Q$ of a sourceless current, $\Pr(Q=q)=w(q)/H_G$ for $\partial q=0$. We keep track of
\[
 \mathcal C(Q)=\{C\text{ a component of }Q: |C\cap s|\text{ is odd}\}.
\]

\begin{lemma}[Independent sampling from a larger collection]\label{lem:cu-thinning}
There is a random collection $\mathcal M$ of vertex-disjoint connected even subgraphs, each satisfying $|C\cap s|\equiv1\pmod 2$, with law
\begin{equation}
       \Pr(\mathcal M=M)
       =\left(\prod_{C\in M}2w(C)\right)
              H^-_{G\setminus V(M)}/H_G .                            \label{eq:cu-s10-1}
\end{equation}
If $\mathcal M'$ retains each member independently with probability $1/2$, then $\mathcal M'\stackrel{\rm law}=\mathcal C(Q)$ as collections of edge sets.
\end{lemma}

\begin{proof}
In the expansion below, let $M$ contain the components for which we take $1+z_C$. The factors $-1$ on the other components give the signed sum on $G\setminus V(M)$.
\[
 \begin{aligned}
 \mathbb E\prod_{C\in\mathcal C(Q)}z_C
 &=\frac1{H_G}\sum_{\partial Q=0}w(Q)
        \prod_{C\in\mathcal C(Q)}[-1+(1+z_C)]\\
 &=\frac1{H_G}\sum_M H^-_{G\setminus V(M)}
                  \prod_{C\in M}2w(C)\frac{1+z_C}{2}.
 \end{aligned}
\]
Setting $z_C=1$ proves normalization. Each factor $(1+z_C)/2$ corresponds to retaining $C$ independently with probability $1/2$.
\end{proof}

Any fixed collection $F$ satisfying the conditions of Lemma~\ref{lem:cu-thinning} occurs as a subset of $\mathcal M$ with probability \[
      \Pr(F\subseteq\mathcal M)=
         \left(\prod_{C\in F}2w(C)\right)H_{G\setminus V(F)}/H_G.
\]
Indeed, sum~\eqref{eq:cu-s10-1} over the remaining components. Given $F\subseteq\mathcal M$, the remaining components have the law in~\eqref{eq:cu-s10-1} on $G\setminus V(F)$.

\subsubsection{Counting components on a long torus}\label{cu-many-charged-components-at-long-aspect-with-controlled-tails}

On the $n\times h$ torus take $n=kh$, $k\in\mathbb N$, and let $s$ be the $y$ seam joining the last and first rows. With $M$ time slices, the spatial and temporal couplings are $K/M$ and $\tfrac12\log\coth(g/M)$. For large $h$ we have
\begin{equation}
D_y=\frac{Z_y(n,h)}{Z(n,h)}\ge c_g e^{-C_g k},\qquad
 R_y=\frac{Z(n,2h)}{Z(n,h)^2}\le C_g e^{-c_g k}. \label{eq:cu-s10-2}
\end{equation}
The upper bound is the \hyperref[cu-supp-8]{critical transverse pressure estimate}. For the lower bound let $V=T_h^{\rm tw}/\lambda_h$, with the $y$ twist inside each column and $\lambda_h$ the largest eigenvalue of the untwisted transfer matrix. This twist preserves positive semidefiniteness. At $l=\lceil h/2\rceil$ the \hyperref[cu-supp-6]{trace bound for rectangles of bounded aspect ratio} gives
\[
 d_g\le\Tr V^h\le \|V\|^{h-l}\Tr V^l\le C_g\|V\|^{h-l},
 \qquad D_y\ge C_g^{-1}\|V\|^{kh}\ge c_g e^{-C'_g k}.
\]
At fixed $n,h$ the estimates hold with adjusted constants on sufficiently fine meshes.

Put $J=|\mathcal C(Q)|$ and $m_*=|\mathcal M|$. If $J=0$ in both copies, every component of the sum of the currents has even total multiplicity across the $y$ seam. Lemma~\ref{lem:cu-thinning} and the \hyperref[cu-supp-6]{double-cover identity} give
\begin{equation}
          (\mathbb E\,2^{-m_*})^2=\Pr(J=0)^2\le R_y .                \label{eq:cu-s10-3}
\end{equation} In the other direction, \begin{equation}
     \Pr(J\ge j)\le(1-D_y)^j,\qquad
     \Pr(m_*\ge2j)\le 2(1-D_y)^j.                                   \label{eq:cu-s10-4}
\end{equation}
Explore $Q$ in a fixed vertex order, recording all edges incident to each component. Stop after the $j$th component in $\mathcal C(Q)$. Given the exploration $\mathcal D_j$, the law on the remaining induced graph $G'$ is
\[
 \Pr(Q|_{G'}=q\mid\mathcal D_j)=
 \frac{\one_{\{\partial q=0\}}w(q)}{H_{G'}} .
\]
Adding independent bonds of probabilities $t_e$ gives the FK measure. Indeed, a bond set $B$ with $k(B)$ components, counting isolated vertices, has $2^{|B|-|V|+k(B)}$ even subsets. Its resulting weight is proportional to
\[
 2^{k(B)}\prod_{e\in B}2t_e\prod_{e\notin B}(1-t_e).
\]
Every component in $\mathcal C(Q)$ decomposes into cycles. At least one crosses $s$ an odd number of times. FK comparison and Lemma~\ref{lem:cu-thinning} give
\[
 \begin{aligned}
 \Pr(J\ge j+1)&\le \Pr(J\ge j)\sup_{G'\subseteq G}
              \Pr^{\rm FK}_{G'}(\exists\text{ open cycle }C:\ |C\cap s|\text{ odd})
             \le (1-D_y)\Pr(J\ge j),\\
 \Pr(J\ge j)&\ge \Pr(m_*\ge2j)\Pr(\mathrm{Bin}(2j,1/2)\ge j)
             \ge\tfrac12\Pr(m_*\ge2j).
 \end{aligned}
\]

There are $a,C>0$ depending only on $g$ such that for $k\ge k_0(g)$ and then sufficiently large $h$, \begin{equation}
     \Pr(ak\le m_*\le e^{Ck})\ge1-e^{-ak},\qquad
     \mathbb E m_*^r\le e^{C_r k}\quad\text{for every fixed }r\ge1.  \label{eq:cu-s10-5}
\end{equation}
Indeed, by~\eqref{eq:cu-s10-3} and~\eqref{eq:cu-s10-4},
\[
 \Pr(m_*<ak)\le 2^{ak}\sqrt{R_y},\qquad
 \Pr(m_*\ge2j)\le 2e^{-jD_y},\qquad
 \mathbb E m_*^r\le C_r D_y^{-r}.
\]
Use~\eqref{eq:cu-s10-2} with $a$ small and $C$ large.

Among the $O(k)$ dyadic intervals covering $[ak,e^{Ck}]$, take one of maximal probability. For independent copies $A,B$ of $\mathcal M$ this gives a deterministic $m\in[ak/2,e^{Ck}]$ with
\[
 \Pr(|A|,|B|\in[m,2m])=\Pr(m_*\in[m,2m])^2\ge c/k^2.
\]

\subsubsection{Number of seams avoided by a component}\label{cu-localization-if-the-free-cylinder-were-to-have-vanishing-winding}

Delete one $x$ seam (the $h$ spatial bonds at every time level) to get a cylinder, free at its two $x$ ends. Put $d_{\rm f}=1-D_y^{\mathrm f}(n,h)$. For $C\in\mathcal C(Q)$ let $b(C)$ count the $x$ seams that its edge set avoids. Then \begin{equation}
               \mathbb E\sum_{C\in\mathcal M}\frac{b(C)}n
                    \le \frac{2d_{\rm f}}{1-d_{\rm f}}.             \label{eq:cu-s10-6}
\end{equation}
Fix a seam and a component $C$ avoiding it. Restoring a seam edge $e=ij$ changes the probability $w(C)H_{G\setminus V(C)}/H_G$ by the factor
\[
 \frac{1+t_e\langle\sigma_i\sigma_j\rangle_{G\setminus V(C)}}
      {1+t_e\langle\sigma_i\sigma_j\rangle_G}\le1
\]
by GKS, with numerator one if $e$ meets $C$. Sum over $C$ and average over seams. Lemma~\ref{lem:cu-thinning} and~\eqref{eq:cu-s10-4} on the cut graph give
\[
 \frac1{2n}\mathbb E\sum_{C\in\mathcal M} b(C)
 \le \mathbb E_{\rm cut}J
 \le\sum_{j\ge1}d_{\rm f}^j=\frac{d_{\rm f}}{1-d_{\rm f}} .
\]

For a connected projection with no horizontal winding, its horizontal lift spans at least $n-b(C)$ columns. By~\eqref{eq:cu-s10-6} and the dyadic size bound,
\[
 \Pr\!\left(\max_{C\in A\cup B} b(C)>\varepsilon n
          \,\middle|\, |A|,|B|\in[m,2m]\right)
 \le \frac{C k^2d_{\rm f}}{\varepsilon(1-d_{\rm f})}.
\]
When $d_{\rm f}\to0$, take $\varepsilon=\sqrt{d_{\rm f}}$.

\subsubsection{Number of components meeting a time line}\label{cu-bounds-on-the-multiplicity-at-selected-contact-rods}

Opening all temporal edges at a site joins the components visiting that site. Fix $A$ and apply a uniformly random transformation $z$ to $B$. For each site $v$ set
\[
 z(x,y)=(\sigma x+t,y),\quad z\in\{\pm1\}\times\mathbb Z/n\mathbb Z,\qquad
 N_v=\sum_{C\in A}\one_{\{v\in\pi(C)\}}+
     \sum_{C\in B}\one_{\{v\in\pi(zC)\}}.
\]
Here $\pi$ denotes spatial projection. The map $z$ translates in $x$ after a reflection if $\sigma=-1$. For a closed walk $\gamma$ on the spatial torus, its lift to the plane has displacement
\[
 (n\operatorname{wind}_x\gamma,h\operatorname{wind}_y\gamma).
\]
For two intersecting spatial projections $C,D$ we need to know whether their union contains closed walks with linearly independent winding vectors. Write
\[
 r(C,D)=\dim_{\mathbb Q}\operatorname{span}
 \{(\operatorname{wind}_x\gamma,\operatorname{wind}_y\gamma):
                 \gamma\text{ closed in }C\cup D\}.
\]
For disjoint $C,D$ set $r(C,D)=0$.
For each tuple of at most four components choose a bounded number of time lines using only that tuple and $z$. For example, for two intersecting projections choose the time line at their first common site in lexicographic order. For any $c>0$ choose $C_*$ so that
\begin{equation}
 \Pr\!\left(\max_{v\ {\rm chosen}}N_v>\Delta\right)\le e^{-ck},
 \qquad \Delta=C_* k/\log k . \label{eq:cu-s10-7}
\end{equation}
To see this, remove a prescribed edge set $I$ from the odd part. The remaining sources are $\partial I$, so
\[
 \Pr(I\subseteq Q)
 =\frac{\prod_{e\in I}t_e}{H_G}
     \sum_{\substack{q\subseteq E\setminus I\\\partial q=\partial I}}w(q)
 \le\prod_{e\in I}t_e .
\]
Each component in $\mathcal C(Q)$ visiting $v$ uses a distinct incident spatial edge. If $N_v(Q)$ counts these components and $I_v$ is the set of incident spatial edges, then
\[
 \mathbb E\binom{N_v(Q)}r
 \le\frac{(\sum_{e\in I_v}t_e)^r}{r!}\le\frac{(4K)^r}{r!},
 \qquad
 \mathbb E\binom{N_v}r\le\sum_{a=0}^r\frac{(8K)^a(8K)^{r-a}}{a!(r-a)!}
 =\frac{(16K)^r}{r!}.
\]
The factor $2^r$ comes from retaining each component independently with probability $1/2$.

Condition on inclusion of the tuple and fix $z$. The same bound applies to the remaining components on the induced graphs. Summing over tuples with $r=\lfloor\Delta\rfloor-4$ gives
\[
 \Pr(\max_{v\ {\rm chosen}} N_v>\Delta)
 \le C\mathbb E(1+|A|+|B|)^4\frac{(16K)^r}{r!}
 \le e^{C'k}\left(\frac{16eK}{r}\right)^r\le e^{-ck}
\]
by~\eqref{eq:cu-s10-5}. Markov's inequality then gives
\[
 \Pr_{A,B}\!\left(\Pr_z(\max_{v\ {\rm chosen}}N_v>\Delta\mid A,B)>e^{-ck/2}\right)
 \le e^{-ck/2}.
\]

\subsubsection{Counting intersecting projections after translation and reflection}\label{cu-quantiles-for-the-reflected-contact-step}

Form a bipartite graph with vertex sets $A$ and $B$, each of size in $[m,2m]$. Join $v\in A$ to $w\in B$ when their projections intersect after applying $z$ to $B$. For $v\in A$ and $w\in B$ put
\[
 r_z(v,w)=r_z(w,v)=r(\pi(v),\pi(zw)).
\]
The number of vertices of degree below $m/100$ is
\[
 L(z)=\#\{v:\deg_z(v)<m/100\}.
\]
Suppose each vertex $v$ admits a permutation $z\mapsto z'_v$ such that for each vertex $w$ in the other family,
\[
 \Pr_z\bigl(v\not\sim_z w,\ r_{z'_v}(v,w)<2\bigr)=o_h(1).
\]
At fixed $k$ there are at most $4e^{2Ck}$ pairs. By a union bound the probability of any such exception is $o_h(1)$. We verify the hypothesis by reflection in Appendix~\ref{cu-supp-11}. Define
\[
 s_0=\frac{k}{\sqrt{\log k}},\quad
 s_1=k\exp((\log k)^{1/4}),\quad s_2=k^3,\quad s_3=5e^{Ck}.
\]
We distinguish two cases. Either few vertices have low degree, or many disjoint edges satisfy $r_z(v,w)=2$.

\begin{lemma}[Intersections after translation and reflection]\label{lem:cu-shifts}
Let $M(z)$ be the maximum size of a matching among the edges with $r_z(v,w)=2$. Under the permutation hypothesis above, there are absolute constants $c,c_*>0$ such that for all sufficiently large $k$ and then $h$,
\[
 \Pr_z\!\left(\{L(z)<s_0\}\ \cup\
  \bigcup_{i=0}^2\{L(z)<s_{i+1},\ M(z)\ge c_*s_i\}\right)\ge c.
\]
\end{lemma}

\begin{proof}
Put $p_i=\Pr_z(L(z)\ge s_i)$. If $p_0<1/2$, we are done. Otherwise $p_3=0$ gives a first $i$ with
\[
 p_{i+1}\le p_i/100,\qquad p_i\ge(1/2)100^{-2}.
\]

Fix $z$ with $L(z)\ge s_i$ and choose a vertex $v$ uniformly. Put
\[
 U=\#\{w\text{ in the other family}:\deg_z(w)<m/100,\ v\not\sim_z w\}.
\]
For each $w$ of degree below $m/100$, at least $0.99m$ choices of $v$ contribute. Hence
\[
 \frac{0.99}4 L(z)\le\mathbb E_v U
 \le L(z)\bigl(\tfrac18+\Pr_v(U\ge L(z)/8)\bigr).
\]
The last probability is at least $1/10$. The map $(v,z)\mapsto(v,z'_v)$ preserves the uniform law. Writing $d_2(v,z)$ for the number of neighbors $w$ with $r_z(v,w)=2$ gives
\[
 \Pr_{v,z}\bigl(d_2(v,z)\ge s_i/8,\ L(z)<s_{i+1}\bigr)
 \ge p_i/10-p_{i+1}-o_h(1)\ge c_1>0.
\]
Thus on a fraction at least $c_1/2$ of shifts, $L(z)<s_{i+1}$ and at least $c_1m$ vertices have $d_2(v,z)\ge s_i/8$.

In a maximal matching using only edges with $r_z=2$, either all these vertices are matched or every neighbor of an unmatched one is matched. Since $s_i\le4m$,
\[
 2M(z)\ge\min(c_1m,s_i/8)\ge c_2s_i .
\]
\end{proof}

The choice of thresholds ensures that for every fixed $b>0$,
\begin{equation}
         s_0=o(k),\qquad s_{i+1}\exp(-b s_i/\Delta)=o(k)              \label{eq:cu-s10-8}
\end{equation}
Indeed, $s_i/\Delta$ has order $\sqrt{\log k}$, $\exp((\log k)^{1/4})\log k$ and $k^2\log k$ for $i=0,1,2$, respectively. These bounds control the number of vertices that remain disconnected after opening time lines.

\subsection{Winding on a cylinder with free ends}\label{cu-supp-11}

Write $D_y^{\mathrm f}(w,h)$ for the twist ratio in the periodic direction of a cylinder of width $w$ and circumference $h$, free at both ends in the $x$ direction. We show that the probability of an open cycle crossing the $y$ seam an odd number of times stays bounded away from zero after the cut.

\begin{lemma}[Winding on a cylinder with free ends]\label{lem:cu-free-wind}
For every $1\le A<\infty$ there is $c_{g,A}>0$ such that
\begin{equation}
             1-D_y^{\mathrm f}(w,h)\ge c_{g,A},
        \qquad h\ge3,\quad w\ge1,\quad A^{-1}\le w/h\le A.       \label{eq:cu-s11-1}
\end{equation}
\end{lemma}

\begin{proof}
First take a large integer aspect ratio. If cutting the torus suppressed winding, most winding components would meet almost every cut.

For $n=kh$ take two independent sourceless currents with sum $N$. Write $N_y(C)$ for the total multiplicity of edges across the $y$ seam in component $C$ of $N$. By the \hyperref[cu-supp-6]{double-cover identity} and~\eqref{eq:cu-s10-2},
\[
 R_y(n,h)=\Pr\bigl(N_y(C)\in2\mathbb Z\text{ for every }C\bigr)
 \le C_g e^{-c_gk}.
\]
Suppose for arbitrarily large fixed $k$ there is a sequence $h\to\infty$ with $1-D_y^{\mathrm f}(kh,h)\to0$. We will obtain along this sequence, taking the mesh limit first,
\begin{equation}
 \liminf_{h\to\infty}R_y(kh,h)\ge\exp[-o(k)]. \label{eq:cu-s11-2}
\end{equation}
For large $k$, \eqref{eq:cu-s11-2} contradicts~\eqref{eq:cu-s10-2}.

Apply Lemma~\ref{lem:cu-thinning} before retaining the components of odd total $y$ winding. Use two independent copies of $\mathcal M$, denoted by $\mathcal A,\mathcal B$, and transform the second by a uniform isometry \[
                (x,y)\mapsto(\sigma x+t,y),\quad
    z=(\sigma,t)\in\{\pm1\}\times\mathbb Z/n\mathbb Z .
\]
Transforming the second current by $z$ preserves the joint law. Let $\mathcal E$ require the following three conditions before we retain each component independently, with $L(z),M(z)$ as in Lemma~\ref{lem:cu-shifts} and $m$ chosen by the dyadic bound.
\[
 \begin{aligned}
 &m\le|\mathcal A|,|\mathcal B|\le2m,\qquad
     \max_{C\in\mathcal A\cup\mathcal B}b(C)\le n\sqrt{d_{\rm f}},\\
 &\max_{v\ {\rm chosen}} N_v\le\Delta,\qquad \Delta=C_*k/\log k,\\
 & L(z)<s_0\quad\text{or}\quad
    L(z)<s_{i+1},\ M(z)\ge c_*s_i\quad\text{for some }0\le i\le2 .
 \end{aligned}
\]
For each intersecting pair, including pairs in the same copy, choose its lexicographically first common site. These choices depend only on the pair and the shift.

Once we verify the permutation hypothesis of Lemma~\ref{lem:cu-shifts}, a positive fraction of shifts satisfy the last condition. By~\eqref{eq:cu-s10-5}--\eqref{eq:cu-s10-7},
\[
 \Pr(\mathcal E)\ge c\bigl(c'/k^2-o_h(1)\bigr)-e^{-c''k}.
\]
For the probability that every $N_y(C)$ is even given $\mathcal E$ we will use~\eqref{eq:cu-s10-8} in the form
\begin{equation}
 \frac{s_i}{\Delta}\longrightarrow\infty,\qquad
 s_{i+1}e^{-a s_i/\Delta}=o(k)
              \quad(0\le i\le2,\ \text{every fixed }a>0).        \label{eq:cu-s11-3}
\end{equation}

\smallskip\noindent\emph{Verification of the permutation hypothesis.}

Let $C,D$ be the spatial projections of two components. Each contains a closed walk that crosses the $y$ seam an odd number of times. For closed walks with winding vectors $u,v$ on the torus,
\[
 \det(u,v)\ne0\ \Longrightarrow\ \text{the walks meet}.
\]
Indeed their algebraic intersection is nonzero, and intersecting lattice edges share a vertex. If $r(C,D)=2$, every closed walk with nonzero winding vector therefore meets $C\cup D$.

Fix $C$ and apply $z$ to $D$. We seek a permutation $z\mapsto z'_C$ depending only on $C$ such that
\[
 \Pr_z\bigl(C\cap zD=\varnothing,\ r(C,z'_C D)<2\bigr)=o_h(1).
\]
If $C$ and $zD$ are disjoint, all their nonzero winding vectors are parallel. If one such vector $u$ has $u_x\ne0$, then $u_y\ne0$ as well. Reflecting $zD$ gives
\[
 z'_C=(-\sigma,t),\qquad \det(u,(-u_x,u_y))=2u_xu_y\ne0 .
\]

It remains to consider $u_x=0$. Lift both projections to $\mathbb R\times(\mathbb R/h\mathbb Z)$. The connected lifts are compact since all horizontal windings vanish. If $a,b$ are the extreme $x$ coordinates of the lift of $C$, then $b-a\ge n-o_h(n)$. Use the reflection
\begin{equation}
                   (\sigma,t)\longmapsto(-\sigma,\,2a-t).          \label{eq:cu-s11-4}
\end{equation}

Choose closed polygonal walks with odd $y$ winding number covering the two lifts, adding out-and-back excursions as needed. Denote their coordinates by $(x_C(s),y_C(s))$ and $(x_D(r),y_D(r))$. To match the heights even when the walks turn back, consider
\[
 \Gamma_\eta=\{(s,r): y_C(s)-y_D(r)=\eta\bmod h\}.
\]
For generic small $\eta$ this level set is a union of disjoint closed polygonal curves. Indeed the difference is piecewise linear on a finite triangulation and we can avoid its vertex values. For a regular $s_*$,
\[
 \#\bigl(\Gamma_\eta\cap\{s=s_*\}\bigr)
 \equiv \deg y_D\equiv1\pmod 2 .
\]
Some component projects onto the entire $s$ circle. Otherwise each component would have degree zero and an even intersection count.

On this component choose points at $x_C=a,b$. Write $u,v$ for the limiting values of $\sigma x_D$ there along a convergent subsequence as $\eta\to0$. By continuity on the component and compactness in the limit,
\[
 [a\pm u,b\pm v]_{\rm ord}
 \subseteq\{x_C(s)\pm\sigma x_D(r):(s,r)\in\Gamma_0\},
\]
where the interval has the indicated endpoints in either order. Neither $u$ nor $v$ depends on $t$.

If $C\cap zD=\varnothing$, the first interval contains no point of $t+n\mathbb Z$. For some integer $l$ both endpoints lie strictly between $t+ln$ and $t+(l+1)n$. In particular \[
             a+u<2a-t-ln,\qquad
             b+v>2a-t-ln+2(b-a)-n .
\]
Put $t'=2a-t-ln$. The second interval contains both $t'$ and $t'+n$ unless $b+v<t'+n$. In that case
\[
 0<t'+n-(b+v)<2(n-b+a)_+ .
\]
Since $b+v$ is fixed, at most $2(n-b+a)_++2=o_h(n)$ shifts per orientation are exceptional. The two intersections join one lift of $C$ to translates of the reflected lift of $D$ a period apart. The resulting walk and a walk winding vertically have determinant
\[
 \det\begin{pmatrix}\pm1&w\\0&w_y\end{pmatrix}=\pm w_y\ne0.
\]
On a shared edge choose an endpoint as the intersection. To fix $D$ instead of $C$, write $a_D$ for the smallest horizontal coordinate of its lift. Apply the reflection~\eqref{eq:cu-s11-4} to $z^{-1}$ and invert again,
\[
 (\sigma,t)\mapsto(\sigma,-\sigma t)
 \mapsto(-\sigma,2a_D+\sigma t)
 \mapsto(-\sigma,t+2\sigma a_D).
\]

\smallskip\noindent\emph{Connecting components by opening time lines.}

Retain each listed component independently with probability $1/2$ and complete both odd parts by their conditional laws. Given the odd parts, the multiplicities on each edge are independent Poisson variables conditioned on their parities. A temporal edge in either odd part is open. Otherwise, for $\kappa=\tfrac12\log\coth(g/M)$,
\[
 \Pr(N_e>0\mid\text{both parities even})
 =1-\operatorname{sech}^2\kappa=e^{-4g/M}.
\]
At each site the probability that all $M$ temporal edges are open is at least $e^{-4g}$. We may therefore open each time line independently with probability $p_g$ in each of four independent rounds, where
\[
 1-(1-p_g)^4=e^{-4g}.
\]
Open time lines independently of the choice of retained components.

Each time line meets at most $\Delta$ components, so $d$ neighbors give at least $d/\Delta$ distinct lines. Among $d$ paths through distinct intermediate vertices, choosing one excludes at most $2\Delta$ paths using either line, or $4\Delta$ for disjoint pairs. Thus
\[
 \begin{aligned}
 \Pr(\text{no direct connection})&\le(1-p_g)^{d/\Delta},\\
 \Pr(\text{no two-step connection})&\le(1-p_g^2)^{d/(4\Delta)}.
 \end{aligned}
\]
When two components are already connected, either one can supply the common site with a neighbor. Within each round the connection events are increasing, so their joint probability is at least the product of their probabilities.

\smallskip\noindent\emph{Few vertices of low degree.}

Put $\epsilon=1/100$. If $L(z)<s_0$, require that no vertex of degree below $\epsilon m$ be retained. This has probability $2^{-L(z)}\ge2^{-s_0}$. The remaining graph has
\[
 |V|\le4m,\qquad \min_{v\in V}\deg(v)\ge\epsilon m-s_0\ge\alpha m
\]
for a fixed $\alpha>0$ since $m\ge ck$ and $s_0=o(k)$.

Choose a maximal set of vertices, called centers, such that any two have fewer than $\theta m$ common neighbors, where $\theta=\alpha^2/8$. There are at most $32/\alpha^2$ centers. In fact for $r$ centers let $d_v$ count the centers neighboring $v$. Then \[
       r^2\alpha^2 m/4\le\sum_v d_v^2
            \le 4rm+r(r-1)\theta m .
\]
Thus $r\le32/\alpha^2$. By maximality assign each remaining vertex to a center with at least $\theta m$ common neighbors. In each class retain an even number of vertices. Require the center to be retained if the class has more than one vertex. These events are independent between classes, so
\[
 \Pr(\text{class conditions})=
 (1/2)^{\#\text{singletons}}(1/4)^{\#\text{nonsingletons}}\ge4^{-r}.
\]
Let $n_v$ count the retained neighbors common to $v$ and its assigned center. Applying the binomial tail bound before conditioning gives
\[
 \Pr(\exists v:\ n_v<\theta m/4
       \mid\text{class conditions})
 \le 4^r\,4m e^{-c_\theta m}=o(1).
\]

In round one, connect each retained vertex to its assigned center through a retained common neighbor. The bound for paths of length two gives failure probability at most $e^{-c m/\Delta}$ per vertex. By positive association all these connections occur with probability at least \[
              (1-e^{-c m/\Delta})^{4m}=\exp[-o(k)]
\]
since $m/\Delta\to\infty$ and $m e^{-cm/\Delta}=O(\Delta)=o(k)$. Each connected component now contains an even number of retained vertices. Joining components preserves this property.

\smallskip\noindent\emph{A large matching among edges with $r_z=2$.}

Choose a matching of size $r\ge c s_i$ using edges with $r_z=2$. Let $R$ count pairs retained and joined in round one at their chosen time line.

Let $E$ be the event that an even number of vertices are retained. Since a third vertex remains, each pair survives with conditional probability $1/4$. Thus
\[
 \Pr(E)=\tfrac12,\qquad \mathbb E[R\mid E]=p_gr/4,\qquad
 \Pr(R\ge p_gr/8\mid E)\ge p_g/8 ,
\]
where the last bound uses $R\le r$. By the binomial tail,
\[
 \Pr(\exists v:\deg(v)\ge\epsilon m,\
       \#\{\text{retained neighbors of }v\}<\epsilon m/4)
 \le4m e^{-c_\epsilon m}.
\]
Thus both requirements hold with probability bounded below.

Since $r_z=2$ for each pair, its spatial projection meets that of every other pair. In round two connect each of the $R$ pairs to the first through any of the $R-2$ others. The two-step estimate gives
\[
 \Pr(\text{all $R$ pairs connected})\ge(1-e^{-cR/\Delta})^R
 \ge \exp[-O(\Delta)]=\exp[-o(k)] .
\]
Here $R/\Delta\to\infty$ by~\eqref{eq:cu-s11-3} and $R e^{-cR/\Delta}=O(\Delta)$.

In round three each remaining vertex can join this component through any of the $R$ pairs. Let $U$ be the retained vertices still outside it. Conditional on the earlier rounds,
\[
 \begin{aligned}
 \Pr(\deg(v)\ge\epsilon m\text{ for all }v\in U)
 &\ge (1-e^{-cR/\Delta})^{s_{i+1}}=\exp[-o(k)],\\
 \Pr(|U|>\epsilon m/8)&\le \frac{8\mathbb E|U|}{\epsilon m}
                   \le (32/\epsilon)e^{-cR/\Delta}=o(1).
 \end{aligned}
\]
The first line uses~\eqref{eq:cu-s11-3}. Positive association applies to the degree condition and $|U|\le\epsilon m/8$.

Each $v\in U$ now has at least $\epsilon m/4-|U|\ge\epsilon m/8$ retained neighbors in the component. In round four the probability of attaching all of $U$ is at least
\[
 (1-e^{-cm/\Delta})^{4m}=\exp[-o(k)].
\]
This joins all retained components on $E$. In both cases adding components with even multiplicity across the seam preserves the parity, so
\[
 \liminf_{h\to\infty}R_y(kh,h)
 \ge (cc'/k^2-e^{-c''k})\exp[-o(k)]=\exp[-o(k)] .
\]

Combining with the probability of the chosen collections and shifts, then taking the mesh and size limits in the stated order, contradicts the transverse pressure bound. Thus for some fixed $k$ and $\delta>0$ one has $1-D_y^{\mathrm f}(kh,h)\ge\delta$ for all sufficiently large $h$.

\smallskip\noindent\emph{Passage to all bounded aspect ratios.}

We transfer the winding bound to narrower strips through the largest eigenvalue on the odd subspace. For vertical transfer at width $w$ with free transverse boundaries put
\[
 S_w^{\mathrm f}=\frac{T_w^{\mathrm f}}{\|T_w^{\mathrm f}\|},\qquad
 s_l^{\mathrm f}(w)=\Tr((S_w^{\mathrm f})^l),\qquad P_-=(I-P)/2 .
\]
We need a uniform bound on $s_l^{\mathrm f}(w)$ for bounded $w/l$ and $l\ge3$.

First take periodic height $l\ge6$. Write $U_l,V_l$ for the transfer matrices in the horizontal direction with ordinary and twisted vertical bonds, respectively. Both are positive semidefinite. By the \hyperref[cu-supp-4]{square-torus twist bound} and the \hyperref[cu-supp-6]{rectangular trace estimate},
\[
 \operatorname{Tr} V_l^l\ge d_g\|U_l\|^l,\qquad
 \operatorname{Tr} V_l^{\lceil l/2\rceil}
       \le \operatorname{Tr} U_l^{\lceil l/2\rceil}
       \le C_g\|U_l\|^{\lceil l/2\rceil}.
\]
Comparing the twisted and untwisted partition functions gives $\|V_l\|/\|U_l\|\ge e^{-C'_g/l}$. For $w\ge l$, use the largest eigenvalue of $V_l$ and delete the bonds across the $x$ seam. Then
\[
 D_y^{\mathrm f}(w,l)\ge D_y(w,l)\ge c_g e^{-C'_g w/l}.
\]
For $w<l$ use~\eqref{eq:cu-s9-1}. The double-cover inequality yields
\[
 s_l^{\mathrm f}(w)\le1/D_y^{\mathrm f}(w,l)\le C_{g,A}
 \qquad(w/l\le A,\ l\ge3),
\]
adjusting the constant for bounded sizes.

Let $r_w$ be the largest eigenvalue on the odd subspace of $S_w^{\mathrm f}$. For large $w$ take $h=\lfloor w/k\rfloor$. Widening the free cylinder from $kh$ to $w$ preserves the established winding lower bound by FK comparison. Thus \[
 \delta/2\le\operatorname{Tr}\big(P_- (S_w^{\mathrm f})^h\big)
        \le r_w^{\lfloor h/2\rfloor}s_{\lceil h/2\rceil}^{\mathrm f}(w).
\] The trace upper bound at this fixed ratio gives $r_w\ge e^{-C_g/w}$. Now \[
       1-D_y^{\mathrm f}(w,H)
          =2\operatorname{Tr}\big(P_- (S_w^{\mathrm f})^H\big)/
                         s_H^{\mathrm f}(w)
          \ge 2r_w^H/s_H^{\mathrm f}(w)
\] proves \eqref{eq:cu-s11-1} at every fixed aspect ratio. For each of the finitely many remaining sizes there is positive probability of an open cycle along a column around the cylinder. Together with Lemma~\ref{lem:cu-strip-trace}, this also gives $-\log r_w\asymp_g 1/w$ for large $w$.
\end{proof}

Since the twist multiplies each term in the high-temperature expansion by $(-1)^{|Q\cap s|}$, \eqref{eq:cu-s11-1} implies that the odd part of a single sourceless current on the cylinder with free ends crosses the $y$ seam an odd number of times with probability at least $c_{g,A}/2$.

\subsection{Finite-size corrections to the pressure with free transverse boundaries}\label{cu-supp-12}

Cutting two seams leaves cylinders. To compare their pressures at different heights, let $p$ be the bulk pressure of Appendix~\ref{cu-supp-8} and denote the largest transfer eigenvalues for free and periodic boundaries by $\lambda_h^{\rm f},\lambda_h^{\rm p}$. Put
\[
       \alpha_h=\log\lambda_h^{\rm f}-hp,\qquad
       f_h=\log\lambda_h^{\rm p}-hp .
\]

\begin{lemma}[Pressure on a strip with free boundaries]\label{lem:cu-strip-pressure}
The limit $\alpha_\infty=\lim_{h\to\infty}\alpha_h$ belongs to $[-K,0]$. There are $c_g,c'_g>0$ and an integer $m=m_g$ such that for all integers $d\ge1$,
\begin{equation}
       \boxed{\displaystyle
       \alpha_d-\alpha_{2d}\ \ge\ c_g/d,\qquad
       \alpha_d-\alpha_\infty\ \ge\ c_g/d.}                         \label{eq:cu-s12-1}
\end{equation}
Moreover, the second difference satisfies
\begin{equation}
          \alpha_d+\alpha_{(2m+1)d}-2\alpha_{(m+1)d}\ge c'_g/d.     \label{eq:cu-s12-1a}
\end{equation}
\end{lemma}

\begin{proof}
We compare the two transfer directions of the same cylinder. One gives convexity in the height. The other expresses the error in a linear approximation to $\alpha_h$ in terms of the trace on a free strip.

\smallskip\noindent\emph{Convexity in the height.}

Use the column kernel of Appendix~\ref{cu-supp-9}. For period $W\ge3$ in $x$ and height $h$ with free boundaries in $y$, let $Z(W,h)$ denote the partition function of this cylinder. Put \[
  s_W(h)=\operatorname{Tr}(T_h^{\rm f}/\lambda_h^{\rm f})^W,
    \qquad S_W=T_W^{\rm p}/\lambda_W^{\rm p}.
\] On a horizontal row of $W$ trajectories, set \[
    u_W(\eta)=\exp\!\left(\frac K2\int_0^1
                           \sum_{i\bmod W}\eta_i(t)\eta_{i+1}(t)\,dt\right).
\] The exact two orientations are \begin{equation}
  Z(W,h)= e^{W(hp+\alpha_h)}s_W(h)
        =(\lambda_W^{\rm p})^{h-1}
               \langle u_W,S_W^{h-1}u_W\rangle.                    \label{eq:cu-s12-2}
\end{equation}
The two factors of $u_W$ supply the missing half-row weights, including at $h=1$. Cauchy--Schwarz for the spectral measure of $S_W$ gives
\[
 Z(W,h)^2\le Z(W,h-1)Z(W,h+1),\qquad
 \lim_{W\to\infty} W^{-1}\log Z(W,h)=hp+\alpha_h .
\]
Thus $\alpha_h$ is convex. Restoring the missing transverse seam raises the partition function by GKS, by at most $e^{WK}$. For $h\ge3$ the \hyperref[cu-supp-8]{periodic pressure estimate} yields
\[
 f_h-K\le\alpha_h\le f_h,\qquad 0\le f_h\le C_g/h .
\]
All these finite-volume comparisons pass to the continuum by bounded convergence. A bounded convex sequence is nonincreasing. Hence $\alpha_\infty\in[-K,0]$ and, for $j\ge1$,
\begin{equation}
       0\le\alpha_d-\alpha_{jd}
                          \le (j-1)(\alpha_d-\alpha_{2d}).           \label{eq:cu-s12-3}
\end{equation}

\smallskip\noindent\emph{Two bounds on the trace.}

There are $b_g,c_g,C_g>0$ with \begin{equation}
    0\le s_W(h)-1\le C_g e^{-c_g W/h}\qquad(W\ge b_g h)              \label{eq:cu-s12-4}
\end{equation} by Lemma~\ref{lem:cu-strip-trace}. In the other direction there is $\eta_g>0$ with \begin{equation}
                        s_W(W)\ge 1+\eta_g                         \label{eq:cu-s12-5}
\end{equation}
Indeed, apply Lemma~\ref{lem:cu-free-wind} with the two axes interchanged and widen the strip by FK comparison. For $h\ge W$ the leading eigenvector is even, so
\[
 s_W(h)-1\ge \Tr\big(P_-(T_h^{\rm f}/\lambda_h^{\rm f})^W\big)
 =\tfrac12(1-D_x^{\rm f}(W,h))s_W(h)\ge\eta_g.
\]
For $W\le h\le3W$ we also have $s_W(h)\le C'_g$ by the trace bound in the proof of Lemma~\ref{lem:cu-free-wind}.

\smallskip\noindent\emph{Lower bound on the second difference.}

Take an integer $m\ge3b_g$, $W=md$, and set $h_j=(j+1)d$ for $0\le j\le2m$. Define the chord $\ell_j$ and the deviation $D_j$ from it by
\[
 \ell_j=\alpha_d+j b,\qquad
 b=\frac{\alpha_{h_{2m}}-\alpha_d}{2m},\qquad
 D_j=\ell_j-\alpha_{h_j},\qquad
 \Delta=d(\alpha_d+\alpha_{h_{2m}}-2\alpha_{h_m}).
\] Convexity gives $D_j\ge0$. The $D_j$ are concave with zero endpoints, so $D_j\le2D_m=\Delta/d$ by interpolation between $j$ and the opposite endpoint at $m$.

Take the spectral measure of $S_W^d$ in the normalized vector $S_W^{(d-1)/2}u_W/\|S_W^{(d-1)/2}u_W\|$, and let $X\in[0,1]$ have that law. Put $Y=e^{d f_W-W b} X$. Both orientations of \eqref{eq:cu-s12-2} give exactly \begin{equation}
 \mathbb E Y^j=
  e^{j(d f_W-Wb)}(\lambda_W^{\rm p})^{-jd}\frac{Z(W,h_j)}{Z(W,d)}
  = e^{-W D_j}\frac{s_W(h_j)}{s_W(d)} .                             \label{eq:cu-s12-6}
\end{equation} The slope $b$ cancels. We estimate the moments of $Y$, which can exceed one.

For $j=1,2$, \eqref{eq:cu-s12-4},\eqref{eq:cu-s12-6} give \begin{equation}
 \mathbb E(Y-1)^2
         \le C_g\big(e^{-c_g m/3}+m\Delta\big).                      \label{eq:cu-s12-7}
\end{equation} Indeed the errors $|\mathbb E Y^j-1|$ are bounded by this right side using $1-e^{-W D_j}\le m\Delta$ and $W/h_j\ge m/3$. By the bounded-aspect trace upper bound at $h_{2m}\le3W$, $\mathbb E Y^{2m}\le C'_g$. Combining~\eqref{eq:cu-s12-7} with $|y^m-1|\le m|y-1|\max(1,y^{m-1})$ for $y\ge0$ and applying Cauchy--Schwarz gives \begin{equation}
       |\mathbb E Y^m-1|
        \le C''_g m\sqrt{e^{-c_g m/3}+m\Delta}.                    \label{eq:cu-s12-8}
\end{equation} On the other hand, \eqref{eq:cu-s12-4}--\eqref{eq:cu-s12-6} at $h_m\ge W$ give \begin{equation}
        \mathbb E Y^m\ge
                 e^{-m\Delta/2}\frac{1+\eta_g}{1+C_g e^{-c_g m}} . \label{eq:cu-s12-9}
\end{equation}
Take $0<\eta_g\le1$ and fix $m$ so large that~\eqref{eq:cu-s12-5} holds for $W=md$ for all $d\ge1$ and
\[
 C_ge^{-c_gm}\le\eta_g/8,\qquad C''_gm e^{-c_gm/6}<\eta_g/8.
\]
For sufficiently small $\Delta$, uniformly in $d$, \eqref{eq:cu-s12-8} and~\eqref{eq:cu-s12-9} would imply
\[
 1+\eta_g/2\le\mathbb E Y^m\le1+\eta_g/4 .
\]
This contradiction gives $\Delta\ge c'_g$. By~\eqref{eq:cu-s12-3},
\[
 c'_g\le\Delta\le d(\alpha_d-\alpha_{h_m})\le md(\alpha_d-\alpha_{2d}).
\]
Monotonicity gives the other bound in~\eqref{eq:cu-s12-1}.
\end{proof}

\subsubsection{The log cross ratio for two row deletions}\label{cu-cylinder-deletion-interaction-and-boundary-scope}

On a torus of circumference $W$ and height $2(d+1)$ delete opposite horizontal rows $A,B$ together with their incident edges. For the zero-field partition functions put
\[
 I_{\rm del}=\log\frac{Z_G Z_{G\setminus(A\cup B)}}
                         {Z_{G\setminus A}Z_{G\setminus B}} .
\] Deleting one row leaves a cylinder of height $2d+1$. Deleting both leaves two cylinders of height $d$. When $W\ge b_g(2d+2)$, the lower bound on the torus partition function, \eqref{eq:cu-s12-2} and \eqref{eq:cu-s12-4} give \[
  I_{\rm del}
     \ge W[f_{2d+2}+2(\alpha_d-\alpha_{2d+1})]
          - 2\log s_W(2d+1)
     \ge 2c_g W/d-O_g(1).
\] On a free cylinder of height $H=2a+d+2$ delete the rows at distance $a\ge d$ from each end. The heights after one and two deletions are $(a,a+d+1)$ and $(a,d,a)$, respectively. The bulk terms cancel, leaving \[
             W[\alpha_H+\alpha_d-2\alpha_{a+d+1}].
\]
Take $a=md-1$. For $W\ge b_gH$, the bound on the second difference~\eqref{eq:cu-s12-1a} and the trace bound~\eqref{eq:cu-s12-4} give
\[
 \begin{aligned}
 I_{\rm del}
 &=W[\alpha_{(2m+1)d}+\alpha_d-2\alpha_{(m+1)d}]
   +\log\frac{s_W(H)s_W(d)}{s_W(a+d+1)^2}\\
 &\ge c'_g W/d-O_g(1).
 \end{aligned}
\]

\subsection{Switching identity for two seams of bonds}\label{cu-supp-13}

Take horizontal seams $A,B$ dividing the spatial torus into two cylinders of arbitrary positive heights, each periodic in $x$. No site is deleted. With $G$ the original Trotter graph and $D=G\setminus(A\cup B)$, define the log cross ratio
\[
 I=\log\frac{Z_G Z_D}{Z_{G\setminus A}Z_{G\setminus B}}.
\]
Here a large $I$ makes it likely that the odd part of a current joins the seams inside one of the cylinders. The following switching identity gives the precise probability needed below.

\begin{lemma}[Switching at two seams]\label{lem:cu-switch-seams}
Let $n$ on $G$ and $m$ on $D$ be independent sourceless currents. Put $S=\partial(n|_B)$ and
\[
 \mathcal E=\{|C\cap S|\text{ is even for each component }C
                 \text{ of }(n+m)|_D\}.
\]
Writing $Q$ for the odd part of $n$, we have
\[
 \Pr(A\not\leftrightarrow B\text{ in }Q|_D)\le\Pr(\mathcal E)=e^{-I}.
\]
\end{lemma}

\begin{proof}
Fix the current on the two seams and put $S_A=\partial(n|_A)$. Moving all copies of edges in $B$ from $n$ to $m$ changes the required sources on $D$ according to
\[
 (S_A\mathbin{\triangle} S,\varnothing)\longmapsto(S_A,S).
\]
Pair the vertices of $S$ along paths in each component. Such paths exist exactly on $\mathcal E$. Exchanging the labeled edge copies along these paths gives a bijection with pairs of currents on $G\setminus B$ and $G\setminus A$. The weights cancel, giving
\[
 \Pr(\mathcal E)=\frac{Z_{G\setminus B}Z_{G\setminus A}}{Z_G Z_D}=e^{-I}.
\]
If no path in the odd part joins the seams, each component of that part inside either cylinder meets at most one seam. Its total number of marked endpoints is even by parity. Adding the remaining occurrences can only merge components, so $\mathcal E$ holds.
\end{proof}

\subsection{Joining four tiles to form a square annulus}\label{cu-supp-14}

A cycle that crosses the seam an odd number of times gives a path across the cut cylinder. For a square annulus we also need paths between adjacent sides. We compare two ways to join four tiles.

\subsubsection{Reflection in a free tile}\label{cu-free-cells-with-every-boundary-spin-summed}

Write $I=\{h+1,\ldots,2h\}$. Within the $3h$ square of lattice sites take the plus-shaped tile \[
       C=\{(x,y)\in\{1,\ldots,3h\}^2:x\in I\ \text{or}\ y\in I\}.
\] Give it all nearest-neighbor internal bonds, with a complete time line at each site. Write the sites on the bottom, left and top edges as \[
       A(u)=(u,1),\qquad B(v)=(1,v),\qquad
       B'(v)=(3h+1-v,3h),\qquad u,v\in I .
\] Each of these sites carries a full time line. The reflection $R(x,y)=(3h+1-y,3h+1-x)$ fixes an antidiagonal, places $A,B$ strictly on the same side, and sends $B$ to $B'$ without changing time.

On a Trotter graph, put $t_e=\tanh J_e$ with $J=K/M$ on spatial bonds and $\frac12\log\coth(g/M)$ on temporal bonds. Write \[
        H_C(S)=\sum_{\partial Q=S}\prod_{e\in Q}t_e,\qquad
        G_C(S)=H_C(S)/H_C(\varnothing)=\langle\sigma_S\rangle_C .
\] The sum includes the spins on the boundary of the tile. The set $S$ specifies spin insertions. For sets $U,V$ of pairs $(v,t)$ of a boundary index and a time slice, write $A(U),B(V),B'(V)$ for the corresponding sets. We have \begin{equation}
  G_C(A(U)\cup B(V))\ \ge\ G_C(A(U)\cup B'(V))
                  \ \ge\ G_C(A(U))\,G_C(B(V)).                       \label{eq:cu-s14-1}
\end{equation} The second inequality is GKS and reflection symmetry.

For each reflected pair write $\sigma_i=u_i+v_i$, $\sigma_{Ri}=u_i-v_i$. The uniform spin law puts equal mass on $(\pm1,0),(0,\pm1)$. Bonds occur in pairs with interactions
\[
 J(\sigma_i\sigma_j+\sigma_{Ri}\sigma_{Rj})=2J(u_i u_j+v_i v_j),
 \qquad J(\sigma_i+\sigma_{Ri})s=2Ju_i s
\]
for a spin $s$ on the diagonal. No nearest-neighbor bond jumps over it. The difference of the two insertions at $B(V)$ and its reflection is
\[
 \prod_{i\in B(V)}(u_i+v_i)-\prod_{i\in B(V)}(u_i-v_i)
 =2\!\!\sum_{\substack{S\subseteq B(V)\\|S|\ {\rm odd}}}
       \prod_{i\in S}v_i\prod_{i\in B(V)\setminus S}u_i .
\]
Multiplication by the insertion at $A(U)$ and expansion of the exponential preserve nonnegative coefficients. Every monomial has nonnegative expectation under the uniform law. Dividing by the common partition function proves~\eqref{eq:cu-s14-1}.

\subsubsection{Comparing the annulus with a cylinder}\label{cu-two-four-tile-rings-and-the-normalization}

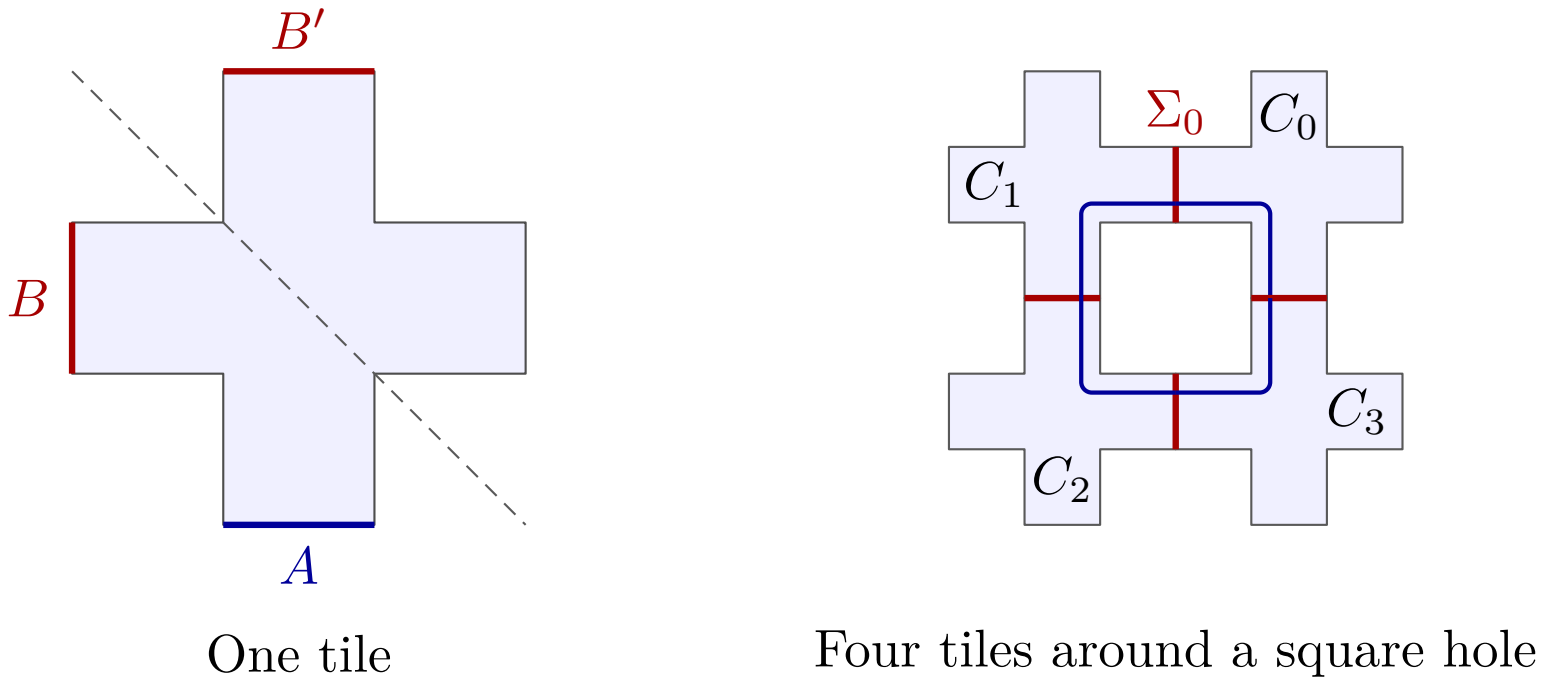
\begin{figure}[htbp]
\centering
\begin{tikzpicture}[line join=round, font=\small]
 \def\crosspath{(1,0)--(2,0)--(2,1)--(3,1)--(3,2)--(2,2)--(2,3)--(1,3)--(1,2)--(0,2)--(0,1)--(1,1)--cycle}
 \begin{scope}[x=1cm,y=1cm]
  \draw[draw=black!70,fill=blue!6] \crosspath;
  \draw[densely dashed,black!65] (0,3)--(3,0);
  \draw[very thick,blue!60!black] (1,0)--(2,0) node[midway,below] {$A$};
  \draw[very thick,red!65!black] (0,1)--(0,2) node[midway,left] {$B$};
  \draw[very thick,red!65!black] (1,3)--(2,3) node[midway,above] {$B'$};
  \node at (1.5,-.85) {One tile};
 \end{scope}
 \begin{scope}[shift={(7.3,1.5)},x=.5cm,y=.5cm]
  \foreach \angle/\i in {0/0,90/1,180/2,270/3}{
   \begin{scope}[rotate=\angle]
    \draw[draw=black!65,fill=blue!6] \crosspath;
    \node at (1.5,2.40) {$C_{\i}$};
   \end{scope}
  }
  \foreach \angle in {0,90,180,270}{
   \begin{scope}[rotate=\angle]
    \draw[red!65!black,very thick] (0,1)--(0,2);
    \draw[blue!60!black,thick,rounded corners=2pt] (0,1.25)--(1.25,1.25)--(1.25,0);
   \end{scope}
  }
  \node[red!65!black,above,inner sep=1pt] at (0,2.08) {$\Sigma_0$};
  \node at (0,-4.7) {Four tiles around a square hole};
 \end{scope}
\end{tikzpicture}
\caption{On the left, reflection across the dashed line sends $B$ to $B'$. On the right, the red segments mark the bonds between neighboring tiles. The blue curve is the spatial projection of a cycle. The cycle uses exactly one bond in $\Sigma_0$, between $C_0$ and $C_1$.}
\label{fig:cu-tiles}
\end{figure}

In a square of side $6h$, place $C_0$ in the upper right quadrant and rotate it successively by $90^\circ$ about the center to form $C_1,C_2,C_3$. To form $E$ add just the nearest-neighbor bonds
\[
 B_i(v)\longleftrightarrow A_{i+1\bmod 4}(v),\qquad i=0,1,2,3,\quad v\in I
\]
at each time, as in Figure~\ref{fig:cu-tiles}. Write $\Sigma_i$ for these bonds between $C_i$ and $C_{i+1}$ over all time slices, with each bond indexed by $(v,t)$. There are no other bonds between tiles.

Replace $B_i(v)$ by $B'_i(v)$ to form $S$. Deleting the side arms leaves a cylinder of width $h$ and circumference $12h$. The four index reversals cancel. Let $V_i$ index the bonds in $\Sigma_i$ that occur an odd number of times in the current. Then FK comparison and Lemma~\ref{lem:cu-free-wind} give
\[
 \Pr_S(|V_i|\text{ odd})=\tfrac12(1-D_S)
 \ge \tfrac12(1-D_y^{\mathrm f}(h,12h))\ge\eta_g
\]
on sufficiently fine meshes, where $D_S$ reverses the couplings on $\Sigma_i$.

Normalize the high-temperature sums by $W_E=H_E(\varnothing)/H_C(\varnothing)^4$ and likewise for $S$. The bonds from $C_{i-1}$ to $C_i$ have indices $U_i=V_{i-1}$. Summing inside the tiles gives
\[
 W_E=\sum_{\mathbf V} w(\mathbf V)\prod_{i=0}^3
       G_C(A(U_i)\cup B(V_i)),\qquad
 w(\mathbf V)=\prod_{i=0}^3\prod_{e\in V_i}t_e ,
\] For $W_S$ replace $B$ by $B'$. Define \[
 W_{\rm sep}=\sum_{\mathbf V}w(\mathbf V)
            \prod_{i=0}^3 G_C(A(U_i))G_C(B(V_i)).
\]
Here the insertions on $A$ and $B$ are evaluated on independent copies of the tile. Since $|U_i|+|V_i|$ is even in every nonzero term, the four numbers $|V_i|$ have the same parity. A superscript $o$ restricts the sum to odd $|V_i|$. By~\eqref{eq:cu-s14-1},
\begin{equation}
                 W_E\ge W_S\ge W_{\rm sep},\qquad
                 W_E^o\ge W_S^o\ge\eta_g W_S.                        \label{eq:cu-s14-2}
\end{equation}
This compares $W_E^o$ and $W_S^o$. To obtain a crossing probability on $E$ we still have to divide by $W_E$, which may be much larger than $W_S$.

\begin{lemma}[A path from $A_i$ to $B_i$ inside a tile]\label{lem:cu-ports}
For a sourceless current $n$ on $E$ let $Q$ be its odd part and $E_i=\{A_i\leftrightarrow B_i\text{ in }Q|_{C_i}\}$. For every $h$ and sufficiently fine mesh,
\[
 \Pr\Bigl(\bigcap_{i=0}^3 E_i^c\Bigr)\le\frac{W_{\rm sep}}{W_E},
 \qquad \Pr(E_i)\ge\min(\eta_g/2,1/8).
\]
\end{lemma}

\begin{proof}
Independently draw a sourceless current $m_i$ on each isolated tile. Given $\mathbf V$, the restrictions $n_i$ are independent with sources $A(U_i)\cup B(V_i)$. Let $F_i$ require each component of $n_i+m_i$ to contain an even number of vertices in $B(V_i)$.

Switch the $B(V_i)$ sources on $F_i$ as in Lemma~\ref{lem:cu-switch-seams}. For each admissible $\mathbf V$,
\[
 \Pr(F_i\mid\mathbf V)=
 \frac{G_C(A(U_i))G_C(B(V_i))}{G_C(A(U_i)\cup B(V_i))}.
\]
If $F_i$ fails, a component of $Q|_{C_i}$ already contains an odd number of vertices in $B(V_i)$ and hence also in $A(U_i)$. Thus $E_i^c\subseteq F_i$ and
\[
 \Pr\Bigl(\bigcap_i E_i^c\Bigr)
 \le \sum_{\mathbf V}\Pr(\mathbf V)\prod_i\Pr(F_i\mid\mathbf V)
 =\frac{\sum_{\mathbf V}w(\mathbf V)\prod_i G_C(A(U_i))G_C(B(V_i))}{W_E}
 =\frac{W_{\rm sep}}{W_E}.
\]
If $|V_0|$ is odd, every tile contains a path from $A_i$ to $B_i$. Rotation symmetry and~\eqref{eq:cu-s14-2} therefore give
\[
 \Pr(E_i)\ge
 \begin{cases}
 W_E^o/W_E\ge\eta_g/2,&W_E\le2W_S,\\
 (1-W_{\rm sep}/W_E)/4\ge1/8,&W_E>2W_S.
 \end{cases}
\]
\end{proof}

\subsection{Connecting paths whose spatial projections meet}\label{cu-supp-15}

If two paths visit the same site $z$ at different times, opening all temporal edges at $z$ connects them.

On a square-lattice Trotter graph with $M$ time slices, let $\ell_z$ denote the time line over $z$. Put
\[
 J_{\rm space}=K/M,\qquad \kappa=\tfrac12\log\coth(g/M).
\]
For a family of paths $\mathcal A$, let $\tau(\mathcal A)$ be the fewest sites whose time lines meet every path in the family,
\[
 \tau(\mathcal A)=\min\{|S|: S\cap\pi(\gamma)\ne\varnothing
                      \text{ for all }\gamma\in\mathcal A\}.
\]
Thus $\tau(\varnothing)=0$. We allow periodic directions. Each subdomain includes complete time lines and all time copies of its chosen spatial bonds.

Take regions $D\subseteq D'$, two disjoint unions $B_1,B_2$ of full time lines in $D$, and $A_0\subset D'$. Define
\[
 \mathcal B=\{B_1\leftrightarrow B_2\text{ in }D\}.
\]
Let $\mathcal A$ consist of the open paths in $D'$ that start in $A_0$ and enter $D$.

Assume that each $\alpha\in\mathcal A$, from its first visit to $D$, contains a segment $\alpha_D$ in $D$ satisfying
\[
 \pi(\alpha_D)\cap\pi(\gamma)\ne\varnothing
 \quad\text{for every path }\gamma:B_1\longleftrightarrow B_2\text{ in }D .
\]
Perpendicular crossings of a rectangle satisfy this condition.
\begin{lemma}[Connection at a time line]\label{lem:cu-glue}
Let $\mathcal X$ be the event that a $B_1$--$B_2$ path in $D$ is connected to $A_0$ in $D'$. Under the FK measure and the intersection assumption above, for every integer $m\ge1$,
\begin{equation}
 \boxed{\displaystyle
 \Pr(\mathcal B,\ \tau(\mathcal A)\ge m,\ \mathcal X^c)
        \le \frac{32e^{8K+2g}}m .}                                  \label{eq:cu-s15-1}
\end{equation}
\end{lemma}

\begin{proof}
Write $\mathcal F=\mathcal B\cap\{\tau(\mathcal A)\ge m\}\cap\mathcal X^c$. We will give each configuration in $\mathcal F$ at least $m$ choices of a time line to open. For each direction of the crossing the modified configuration determines that line.

\smallskip\noindent\emph{Finding the possible sites.}

Contract each connected temporal interval to a vertex, retaining each open spatial edge (a bridge) and its time. Fix an order on starting vertices by site and least time. For each direction $i$ give each directed spatial edge $e$, open or closed, an independent uniform label $p_i(e)\in[0,1]$. Choose
\[
 \gamma_i=\mathop{\rm arg\,min}_{\gamma:B_i\to B_{3-i}}^{\rm lex}
      \bigl(\operatorname{start}(\gamma),p_i(e_1),\ldots,p_i(e_{|\gamma|})\bigr)
\]
over simple open paths in $D$ stopped at their first arrival. A path may revisit a site on distinct temporal intervals.

Let $\mathcal C$ be the set reached from $A_0$ in $D'$. On $\mathcal F$, for each $\alpha\in\mathcal A$ we can choose $i$ and $z$ with
\[
 \mathcal C\cap\gamma_i=\varnothing,\qquad
 \alpha_D\not\leftrightarrow B_i\text{ in }D,\qquad
 z\in\pi(\alpha_D)\cap\pi(\gamma_i).
\]
Otherwise $\alpha_D$ would connect both $B_1$ and $B_2$. The vertex just before $\alpha$ first reaches $\ell_z$ lies outside $D$ or cannot reach $B_i$ in $D$. Hence no path from $B_i$ can first reach $\ell_z$ along $\alpha$.

Fix one such choice per site. The selected sites $S$ satisfy
\[
 \forall\alpha\in\mathcal A,\quad S\cap\pi(\alpha)\ne\varnothing,
 \qquad |S|\ge\tau(\mathcal A)\ge m.
\]

\smallskip\noindent\emph{Opening one time line.}

Keep the first entrance $e_1$ and last exit $e_2$ of $\gamma_i$ at $\ell_z$, and the edge $e_3$ where $\alpha$ first enters $\ell_z$. These are distinct since $\gamma_i$ is disjoint from $\mathcal C$. The retained set is
\[
 E=\begin{cases}
 \{e_1,e_3\},&\ell_z\subset B_{3-i},\\
 \{e_1,e_2,e_3\},&\text{otherwise}.
 \end{cases}
\]
Open the temporal bonds at $z$, retain only $E$ among its incident bridges and resample only the labels of outgoing edges. When both exits are possible require
\[
 p_i(e_2)<p_i(e_3),\qquad \Pr(p_i(e_2)<p_i(e_3))=1/2.
\]

The parts of $\gamma_i$ up to $e_1$ and from $e_2$ onward now meet at the single contracted vertex $v_z$. Their concatenation is simple because the removed portion contains all visits to $z$. The path $\alpha$ reaches $v_z$ through $e_3$, so $\mathcal X$ holds.

\smallskip\noindent\emph{Recovering the modified line.}
Let $\gamma'_i$ be the first path in lexicographic order after the change. Suppose it diverges before $e_1$. It must visit $v_z$ since it was unavailable before. The choice of $i$ excludes entry through $e_3$.

Entering through $e_1$ or $e_2$ gives a first return $w$ to $\gamma_i$ away from $z$. Consider
\[
  \text{new path up to }w\ \cup\ \gamma_i[w,B_{3-i}].
\]
By simplicity $w$ lies beyond the common initial segment. This gives an earlier crossing before the change, a contradiction.

Thus $\gamma'_i$ agrees through $e_1$ and exits by $e_2$ unless it terminates. Away from $z$ it stays in the old component, which was disjoint from $\mathcal C$. Hence
\[
 A_0\leftrightarrow v_z,\qquad
 A_0\not\leftrightarrow \gamma'_i\setminus\{v_z\}
                 \quad\text{in }D'\setminus\{v_z\}.
\]
The first relation is in $D'$. Hence the first contact with $\gamma'_i$ along any route from $A_0$ identifies $v_z$.

\smallskip\noindent\emph{Cost of the change.}

Fix $i,z,E$. Let $I_{i,z,E}$ and $O_{i,z,E}$ be the sets of configurations before and after the change, respectively. Condition on the unchanged data $\mathcal D$. If several choices of $e_1,e_2,e_3$ give $E$, fix one to order the outgoing edges.

The FK conditional opening probability lies in $[\tanh J_e,1-e^{-2J_e}]$. Whenever the change is possible we have
\[
 \begin{aligned}
 \Pr(I_{i,z,E}\mid\mathcal D)&\le\prod_{e\in E}(1-e^{-2J_e})
                               \le 2^{|E|}\prod_{e\in E}\tanh J_e,\\
 \Pr(O_{i,z,E}\mid\mathcal D)&\ge
 \tfrac12(\tanh\kappa)^M(e^{-2K/M})^{4M}\prod_{e\in E}\tanh J_e
 =\tfrac12 e^{-2g-8K}\prod_{e\in E}\tanh J_e .
 \end{aligned}
\]
At most $4M$ spatial edges must be closed. For fixed $i$ the sets $O_{i,z,E}$ are disjoint since the modified configuration determines $z$ and $E$. Integrating and using $|E|\le3$ gives
\[
 m\Pr(\mathcal F)\le\sum_{i,z,E}\Pr(I_{i,z,E})
 \le16e^{8K+2g}\sum_{i,z,E}\Pr(O_{i,z,E})
 \le32e^{8K+2g}.
\]
\end{proof}

The same proof applies when the changes are restricted to a deterministic set $W$ of sites. Use
\[
 \tau_W(\mathcal A)=\min\{|S|:S\subseteq W,\ S\cap\pi(\gamma)\ne\varnothing
                                 \text{ for every }\gamma\in\mathcal A\}
\]
and require that each $\alpha$ admit a site $z\in W$ with the same property at its first visit to $\ell_z$. The set $A_0$ may depend on the unchanged data outside $W$ if it avoids the modified time lines and is determined by the modified configuration.

\subsubsection{Connecting two sets determined by the current}\label{cu-a-separate-two-target-consequence-when-the-targets-belong-to-the-parity-graph}

Condition on the odd part $Q$ and sample $\omega=Q\cup B_{\rm ind}$ by adding independent bonds with probabilities $\tanh J_e$. In a fixed subdomain let $R,B$ be sets of space--time vertices determined by $Q$. Put
\[
 \mathcal H=\{\gamma\text{ open}:\pi(\gamma)\cap\pi(R)\ne\varnothing,\
                                    \pi(\gamma)\cap\pi(B)\ne\varnothing\}.
\]
\begin{lemma}[Connection between $R$ and $B$ conditional on $Q$]\label{lem:cu-targets}
For $R,B$ determined by $Q$ as above and every integer $m\ge1$, the probability of no connection inside the subdomain satisfies
\begin{equation}
 \Pr\big(\tau(\mathcal H)\ge 6m,\ R\not\leftrightarrow B\mid Q\big)
       \le 2(1-p)^m+(1-p^2)^m,\qquad p=e^{-2g}.                   \label{eq:cu-s15-2}
\end{equation}
\end{lemma}

\begin{proof}
Let $C_R$ be the union of the open clusters meeting $R$. Explore $C_R$ by revealing additional temporal edges only on first visiting a line. Each new line over $\pi(B)$ has probability at least $p$ of opening completely. Hence
\[
 \Pr\bigl(|\pi(C_R)\cap\pi(B)|\ge m,\ R\not\leftrightarrow B\mid Q\bigr)
 \le(1-p)^m.
\]
Interchange $R,B$ for the second bound. On disconnection, except on these two events, fewer than $2m$ time lines meet every path in $\mathcal H$ intersecting either cluster.

For $z\in\pi(R)\cup\pi(B)$, the law $\mu_z$ of the added temporal edges assigns mass at least $p$ to the fully open line $\one_z$. Write
\[
 \mu_z=(1-p)\frac{\mu_z-p\delta_{\one_z}}{1-p}+p\delta_{\one_z}.
\]
Sample from $(\mu_z-p\delta_{\one_z})/(1-p)$, then independently open the time line with probability $p$. Paths disjoint from both final clusters use no line opened in this second step. Hence, outside the two exceptions,
\[
 \tau(\mathcal H)\ge6m,\quad R\not\leftrightarrow B
 \quad\Longrightarrow\quad \tau(\mathcal H_{\rm initial})\ge4m ,
\]
where $\mathcal H_{\rm initial}$ uses only the first sample.

Choose a remaining path in $\mathcal H_{\rm initial}$. Let $I_j$ consist of a time line it shares with $R$ and one it shares with $B$. Discard all paths meeting either line and repeat. After $j$ choices,
\[
 \tau(\text{remaining paths})\ge4m-\sum_{i\le j}|I_i|\ge4m-2j.
\]
This gives $m$ disjoint sets with $1\le|I_j|\le2$.

Opening all time lines in any one $I_j$ connects $R$ to $B$. Conditional on the initial sample, the probability that all attempts fail is
\[
 \prod_{j=1}^m(1-p^{|I_j|})\le(1-p^2)^m.
\]
Adding the two exploration bounds proves~\eqref{eq:cu-s15-2}.
\end{proof}

\subsection{Open cycles in a square annulus with free boundary conditions}\label{cu-supp-16}

In Figure~\ref{fig:cu-tiles} the blue curve crosses the upper red segment once. Any projected cycle crossing this segment an odd number of times meets every path between the two boundaries.

For tiles with arms of length $Tb$ and width $b$, the radii in the maximum coordinate distance are
\[
 r_{\rm in}=Tb,\qquad r_{\rm out}=(2T+1)b.
\]
Draw a vertical ray from the center of the hole upward between the two middle columns. As in Figure~\ref{fig:cu-tiles}, $\Sigma_0$ consists of the bonds crossing this ray. We count bonds at different times separately.

\begin{lemma}[An open cycle around the hole]\label{lem:cu-annulus}
Let $\omega$ have the free FK law $\phi_{\rm ann}^{\rm f}$ on the annulus. For the odd part $Q$ of a sourceless current on the four tiles, set $V_0=Q\cap\Sigma_0$. There exist $T=T_g\in\mathbb N$ and $\rho_g>0$ such that for all sufficiently large $b$ and all sufficiently fine meshes at that $b$,
\[
 \phi_{\rm ann}^{\rm f}\bigl(\exists\text{ cycle }\Gamma\subseteq\omega:\ |\Gamma\cap \Sigma_0|\text{ is odd}\bigr)
 \ge\Pr(|V_0|\text{ odd})=\frac{W_E^o}{W_E}\ \ge\ \rho_g .
\]
\end{lemma}

\begin{proof}
Every vertex of $Q$ has even degree, so $Q$ decomposes into edge-disjoint cycles $\Gamma_j$. Hence
\[
 |V_0|=\sum_j|\Gamma_j\cap \Sigma_0|.
\]
If $|V_0|$ is odd, one cycle crosses the ray an odd number of times. Adding the independent bonds and extending from the tiles to the full annulus by FK monotonicity preserves the cycle. It remains to bound $W_E^o/W_E$ from below.

\smallskip\noindent\emph{Crossing a long rectangle.}

Use Figure~\ref{fig:cu-tiles} with $s=(2T+1)b$ and $I=\{Tb+1,\ldots,(T+1)b\}$. The tile and its three boundary sets are
\[
 C=\{(x,y)\in\{1,\ldots,s\}^2:x\in I\text{ or }y\in I\},
\qquad u,v\in I,
\]
\[
 \qquad A(u)=(u,1),\quad B(v)=(1,v),\quad B'(v)=(s+1-v,s).
\]
If $W_E^o/W_E$ were small, long rectangles would have open crossings with probability close to one. We will use them to contradict the bound on the torus.

The graph $S$ contains a cylinder of circumference $4s$ and width $b$. Reflection and Lemma~\ref{lem:cu-free-wind} at this fixed aspect ratio give
\[
 W_{\rm sep}\le W_S,\qquad W_E^o\ge W_S^o\ge c_{g,T}W_S .
\]
Every bottom-to-left crossing traverses the $Tb$ by $b$ bottom arm lengthwise. If all four arms lack such an FK crossing, then $Q$ contains no path from $A_i$ to $B_i$ inside any tile $C_i$. By positive association of the four decreasing events, rotation symmetry and Lemma~\ref{lem:cu-ports},
\begin{equation}
 \phi_E(\text{a specified arm has no long crossing})^4
       \le W_{\rm sep}/W_E\le c_{g,T}^{-1}W_E^o/W_E.                 \label{eq:cu-s16-1}
\end{equation}

Suppose $W_E^o/W_E\to0$ along a sequence $b\to\infty$ at fixed $T$. The four tiles fit on the torus of side $L=12Tb$. By FK comparison, for every translate and rotation of the $Tb$ by $b$ rectangle,
\[
 \Pr_{\rm torus}(\text{no long crossing})
 \le \left(\frac{W_E^o}{c_{g,T}W_E}\right)^{1/4}=o_b(1).
\]
At each $b$ refine the mesh so all partition ratios below differ from their continuum values by $o_b(1)$. We will choose $T$ after fixing the finite list of rectangles.

\smallskip\noindent\emph{A long path on the torus.}

On the torus sample $Q$ and add independent bonds with probabilities $\tanh J_e$. Let $F_0$ require every open cycle to cross each seam an even number of times. By the \hyperref[cu-supp-4]{lower bound on the square-torus twist ratio} and positive association of the FK measure, \[
                              \Pr(F_0)\ge d_g^2>0 .
\] Delete two horizontal seams of bonds at separation $d=\lfloor\epsilon L\rfloor$, $0<\epsilon<1/4$. Let $Z(L,j)$ denote the cylinder with $L$ periodic columns and $j$ free rows. The log cross ratio of the two deletions is \begin{equation}
 I=\log\frac{Z_{\rm tor}(L,L)Z(L,d)Z(L,L-d)}{Z(L,L)^2}
     \ge L(\alpha_d-\alpha_L)-C_g \ge c_g L/d-C_g .                 \label{eq:cu-s16-2}
\end{equation}
Indeed, in~\eqref{eq:cu-s12-2} the bulk terms cancel. The periodic pressure correction and the two numerator log traces are nonnegative. The denominator contributes at worst $-2\log s_L(L)\ge-C_g$. Lemma~\ref{lem:cu-strip-pressure} gives
\[
 \alpha_d+\alpha_{L-d}-2\alpha_L
 \ge\alpha_d-\alpha_L\ge\alpha_d-\alpha_{2d}\ge c_g/d .
\]

A path in $Q$ joining the seams has displacement at least $d-1$ in a lift. Let $\mathcal P$ denote the existence of such a displacement. By Lemma~\ref{lem:cu-switch-seams} and~\eqref{eq:cu-s16-2}, choosing $\epsilon$ sufficiently small gives
\begin{equation}
 \Pr(F_0\cap\mathcal P)
 \ge \Pr(F_0)-\Pr(\mathcal P^c)
 \ge d_g^2-e^{-I}\ge\delta_g>0. \label{eq:cu-s16-3}
\end{equation}
The constant is independent of $T$.

\smallskip\noindent\emph{Connecting two portions of the path across the seam.}

On $\mathcal P$, choose the path deterministically from $Q$. Divide coordinates by $L$, lift the starting point into the unit square and put $a=\epsilon/2$. Stop at the first displacement of size $a$ in maximum norm. Up to reflection, coordinate exchange and rounding, the lift $\gamma$ satisfies
\[
 \gamma(t)-\gamma(0)\in[-a,a]^2,\qquad
 \gamma_x(t_{\rm end})-\gamma_x(0)=a .
\]
To choose two separated subpaths, stop at
\[
 t_j=\inf\{t:\gamma_x(t)-\gamma_x(0)\ge ja/3\},\qquad
 u_j=\inf\{t\ge t_j:\|\gamma(t)-\gamma(t_j)\|_\infty\ge a/100\},
 \quad j=1,2 .
\]
Both stops precede the end. For each segment $\gamma[t_j,u_j]$ choose a rectangle on a grid of mesh $a/1000$. If the displacement $a/100$ is attained in coordinate $i$, choose its intervals with
\[
 I_i\subset\gamma_i[t_j,u_j],\quad |I_i|=a/200,\qquad
 I_{3-i}\supset\gamma_{3-i}[t_j,u_j],\quad |I_{3-i}|=3a/100.
\]
Take the path segment from the last visit to one face before the first visit to the opposite face. Call the two space--time paths $R,B$ and their rectangles $D_R,D_B$. The finite list of grid choices gives, for large $L$,
\[
 \min_{D_B} x-\max_{D_R} x>a/4,\qquad
 \operatorname{diam}_y(D_R\cup D_B)\le2a+O(a/10).
\]
Translate the second lift by $(-1,0)$. Choose a rectangle $D$ containing both rectangles with margin $a/30$. Both sides of $D$ are shorter than one, so it projects injectively to the torus.

An $R$--$B$ connection inside $D$ followed by the reverse of the original path in $Q$ would have lifted displacement
\[
 [b-(1,0)-r]+[r-b]=(-1,0),
 \qquad r\in R,\quad b\in B ,
\]
where $r,b$ denote the original lifted spatial endpoints. Thus $F_0\cap\mathcal P$ forces $R\not\leftrightarrow B$ in $D$.

Let $p=e^{-2g}$. Choose a finite integer $m$ so \begin{equation}
             2(1-p)^m+(1-p^2)^m < \delta_g/4 .                    \label{eq:cu-s16-4}
\end{equation}
For each choice of the two rectangles and their orientations, we construct $6m$ disjoint strips $P_1,\ldots,P_{6m}$ in $D$. Each strip is a chain of rectangles meeting at right angles. Every path $\alpha$ joining its ends must satisfy
\[
 \pi(\alpha)\cap\pi(R)\ne\varnothing,\qquad
 \pi(\alpha)\cap\pi(B)\ne\varnothing.
\]
Draw a segment across each rectangle perpendicular to its crossing. Extend both segments beyond the rectangles, turning above the rectangle for a vertical segment. Join the ends by horizontal and vertical segments.

Away from the corners, shorten long segments by alternating between two nearby parallel lines. Return before each corner. The segments $S_j$ satisfy
\[
 \max_j |S_j|<1/100,\quad
 d_0=\min_{|i-j|>1}\dist(S_i,S_j)>0,\quad l_0=\min_j|S_j|>0 .
\]
Draw $6m$ disjoint parallel copies within $\min(d_0,l_0)/10$ of this path. Join consecutive segments at their intersections. Each copy still crosses both rectangles.

Widen each copy to a strip of rectangles overlapping in squares at the corners. Choose their dimensions so that
\[
 0<\omega\le\text{width},\qquad
 2\,\text{width}<\text{length}<1/16 .
\]
There are only finitely many choices, so one $\omega>0$ works for all of them. After rounding to lattice sites, nonconsecutive rectangles remain disjoint. A path along the strip must therefore cross both $\pi(R)$ and $\pi(B)$.

\smallskip\noindent\emph{Choosing the aspect ratio.}

Let $J$ count all the corners of the strips and put $C_*=32e^{8K+2g}$. Choose an integer $M_0$ and then a fixed aspect ratio $T$ with
\begin{equation}
 \frac{JC_*}{M_0}<\frac{\delta_g}{4},\qquad
 \frac{2M_0}{12T}<\omega . \label{eq:cu-s16-5}
\end{equation}
We use~\eqref{eq:cu-s16-1} only at this $T$. Since $L=12Tb$,
\[
 M_0 b<\omega L/2,\qquad L/16+O(1)<Tb.
\]
In each rectangle fit $M_0$ disjoint parallel strips of width $b$. Extend each to length $Tb$ and restrict its crossing to the rectangle. For the family $\mathcal A_j$ of paths crossing rectangle $j$ lengthwise,
\[
 \Pr(\exists j:\tau(\mathcal A_j)<M_0)
 \le\sum_{\text{extended strips}}\Pr(\text{no long crossing})=o(1).
\]

In each $P_i$, let $E_j$ be the event that an open path crosses the first $j$ rectangles from the initial end to the far end of rectangle $j$. At the next corner choose coordinates so that
\[
 \text{far end}=\{0\}\times[0,t],\qquad
 \text{next rectangle}=[-t,0]\times[0,c].
\]
After its last entrance at $x=-t$, a path reaching $x=0$ crosses every vertical crossing in spatial projection.

Apply Lemma~\ref{lem:cu-glue} to the first $j+1$ rectangles, with the ends in $E_j$ as $B_1,B_2$ and the next far end as $A_0$. For simultaneous crossings $\mathcal L$ of all $P_i$, \eqref{eq:cu-s15-1} gives
\[
 \begin{aligned}
 \Pr(E_j,\tau(\mathcal A_{j+1})\ge M_0,E_{j+1}^c)&\le C_*/M_0,\\
 \Pr(\mathcal L^c)&\le o(1)+JC_*/M_0 .
 \end{aligned}
\]
The sum counts the first failed connection in each strip.

On $\mathcal P$, $Q$ determines $D,R,B$. On $\mathcal L$, disjoint projections give $\tau(\mathcal H)\ge6m$. Since $F_0$ excludes a connection in $D$, Lemma~\ref{lem:cu-targets} and~\eqref{eq:cu-s16-3}--\eqref{eq:cu-s16-4} give
\[
 \begin{aligned}
 \delta_g-JC_*/M_0-o(1)
 &\le \Pr(F_0\cap\mathcal P\cap\mathcal L)\\
 &\le\mathbb E\left[\one_{\mathcal P}
     \Pr(\tau(\mathcal H)\ge6m,\ R\not\leftrightarrow B\text{ in }D\mid Q)\right]\\
 &\le2(1-p)^m+(1-p^2)^m<\delta_g/4.
 \end{aligned}
\]
This contradicts~\eqref{eq:cu-s16-5}, proving the annulus bound.
\end{proof}

\subsection{Local connections between paths}\label{cu-supp-17}
Fix two independent currents on the $kh\times h$ torus with $M$ time slices. We will choose the two paths from the first current. Conditional on both odd parts, each time line opens independently in the sum with probability at least
\[
 (1-\operatorname{sech}^2\kappa)^M=e^{-4g},\qquad
 \kappa=\tfrac12\log\coth(g/M).
\]
Let $Q$ be the odd part of the second current. Independently of the odd parts take $\xi_{x,j}\sim\mathrm{Bernoulli}(p_*)$ independently over sites $x$ and rounds $j=1,2$. Put
\[
 p_*=e^{-4g}/4,\qquad Q^{(0)}=Q,\qquad
 Q^{(j)}=Q^{(j-1)}\cup\bigcup_{x:\xi_{x,j}=1}\ell_x .
\]
Here $\ell_x$ is the full time line. Since $1-(1-p_*)^2\le e^{-4g}$, the coupling in Lemma~\ref{lem:cu-free-wind} embeds $Q^{(2)}$ in the support of the sum.

\begin{lemma}[Local connection of two paths]\label{lem:cu-local-connection}
Let $r_h\to\infty$, $r_h\le h/4$. For a path $\gamma$ write $O_j(\gamma)=\bigcup_{x\in\gamma:\,\max_{a\le j}\xi_{x,a}=1}\ell_x$. For each fixed $k\ge1$,
\[
 \lim_{h\to\infty}\limsup_{M\to\infty}
 \sup_{\gamma_1,\gamma_2}
 \Pr\bigl(O_2(\gamma_1)\not\leftrightarrow O_2(\gamma_2)
                \text{ in }Q^{(2)}|_{B(z,r_h)}\bigr)=0 ,
\]
where $\gamma_1,\gamma_2$ range over deterministic nearest-neighbor paths from $z$ to $\partial B(z,r_h)$ in maximum distance.
\end{lemma}

We pass to a local limit and separate two cases. If an infinite component exists after round one, both paths meet it. Otherwise we find cycles around the origin in disjoint annuli. In round two we can try to connect both paths to each cycle independently.

\smallskip\noindent\emph{Local limits.}
For each spatial bond $e$ let $N_e$ be the counting measure of its odd bridge times. If $b_x(t)$ records the parity of the current on the temporal edge just after $t$, then
\[
 b_x(t)=b_x(0)+\sum_{e\ni x}N_e((0,t])\pmod 2,\qquad
 \sum_{e\ni x}N_e([0,1))=0\pmod 2 .
\]
On a finite box $D$ let $N_D=\sum_{e\in E(D)}N_e([0,1))$ and $t_M=\tanh(K/M)$. Removing a set $I$ of spatial mesh edges gives
\[
 \begin{aligned}
 \Pr(I\subseteq Q)
 &=t_M^{|I|}\frac{\sum_{q\cap I=\varnothing,\ \partial q=\partial I}w(q)}
                         {\sum_{\partial q=\varnothing}w(q)}
 \le t_M^{|I|},\\
 \mathbb E\binom{N_D}{a}
 &=\sum_{\substack{I\text{ over }E(D)\\|I|=a}}\Pr(I\subseteq Q)
 \le\binom{M|E(D)|}{a}t_M^a\le\frac{(K|E(D)|)^a}{a!}.
 \end{aligned}
\]
The inequality in the first line bounds the spin correlation with sources $\partial I$ by one. The cases $a=1,2$ give, for the bridge times $t_i$ over $E(D)$,
\[
 \begin{aligned}
 \Pr(\min_i|t_i|_{\mathbb R/\mathbb Z}\le\delta)
 &\le |E(D)|(2M\delta+2)t_M,\\
 \Pr(\min_{i\ne j}|t_i-t_j|_{\mathbb R/\mathbb Z}\le\delta)
 &\le |E(D)|^2M(2M\delta+2)t_M^2 .
 \end{aligned}
\]
Both bounds are $O_D(\delta+M^{-1})$. Tightness of $N_D$ gives a diagonal subsequence with
\[
 (N_e,b_x(0),\xi_{x,j})_{e,x\in D}
 \ \Longrightarrow\ (N_e,b_x(0),\xi_{x,j})_{e,x\in D}^{\rm lim}
 \qquad\text{for every fixed }D.
\]
The limit is translation invariant. Sending $\delta\downarrow0$ rules out simultaneous bridges and bridges at time zero. Thus for any connectivity event $F$ determined by the bridge order, the initial parities and the open time lines in $D$,
\[
 \Pr(F)=\lim_{j\to\infty}\Pr_{h_j,M_j}(F).
\]

In this limit contract connected temporal intervals to vertices. Every box meets finitely many vertices. Let $\mathcal D$ denote the data outside $D$, including crossing bridges. We first bound the cost of joining all those bridges inside $D$.

\begin{lemma}[Connecting the boundary of a box]\label{lem:cu-box}
For every fixed connected box $D$, put
\[
 W_D=\{\xi_{x,1}=1\ \forall x\in D\}\cap
       \{N_e([0,1))\ge1\ \forall e\in E(D)\}.
\]
Uniformly in the exterior,
\begin{equation}
 \Pr(W_D\mid\mathcal D)\ge c(D)>0\quad\text{almost surely}.
 \label{eq:cu-s17-2}
\end{equation}
\end{lemma}

\begin{proof}
For each $x\in D$ let $a_x$ count the crossing bridges incident to $x$. Solve for internal parities $b_e\in\{0,1\}$ on a spanning tree, using $\sum_xa_x=0\bmod2$.
\[
 \sum_{e\ni x,\ e\in E(D)} b_e=a_x\pmod2,\qquad
 N_e([0,1))=2-b_e .
\]
The prescribed bridge numbers ensure even degrees and at least one bridge per bond. Sum over their times. For a single bond the total spatial weight is
\[
 \binom M{2-b_e}t_M^{2-b_e}\ \longrightarrow\
 \begin{cases}K,&b_e=1,\\ K^2/2,&b_e=0.\end{cases}
\]
Choose $b_x(0)=0$ for all $x\in D$. Each line then contributes temporal weight at least $(\tanh\kappa)^M=e^{-2g}$. Summing unconstrained bridge sets and both choices of initial parity per site bounds the denominator. Hence
\[
 \Pr_M(W_D\mid\mathcal D)\ge
 \frac{(p_*e^{-2g})^{|D|}\min\{Mt_M,\binom M2t_M^2\}^{|E(D)|}}
      {2^{|D|}(1+t_M)^{M|E(D)|}}\ge c(D)>0 .
\]
For each event $F$ determined by finitely many exterior variables and with $\Pr(\partial F)=0$,
\[
 \Pr(F\cap W_D)=\lim_{j\to\infty}\Pr_{h_j,M_j}(F\cap W_D)\ge c(D)\Pr(F).
\]
A monotone class argument gives~\eqref{eq:cu-s17-2}.
\end{proof}

Let $N_\infty$ count the spatially unbounded components of $Q^{(1)}$. For uniqueness we use the Newman--Schulman and Burton--Keane arguments. We then show that the infinite component meets a given ray.

\begin{lemma}[Infinite components and deterministic rays]\label{lem:cu-ray}
In every such local limit, for each deterministic infinite simple ray $\gamma$,
\[
 \Pr(N_\infty\ge2)=0,\qquad
 \Pr(N_\infty=1,\ O_1(\gamma)\not\leftrightarrow\infty
                      \text{ in }Q^{(1)})=0 .
\]
\end{lemma}
\begin{proof}
\emph{Finitely many infinite components.}
The event $E_j=\{N_\infty=j\}$ is exterior measurable modulo null sets. Indeed, translate a cylinder approximation $F$ off $D$. For arbitrarily small $\delta>0$,
\[
 F+x\in\mathcal D,\qquad
 \Pr(E_j\triangle(F+x))=\Pr(E_j\triangle F)<\delta .
\]
Let $a_D$ count infinite exterior components incident to $D$ and $b_D$ count all other infinite exterior components. If $a_D>0$, opening the box joins all $a_D$ components. Thus
\[
 W_D\cap\{a_D>0\}\subseteq\{N_\infty=b_D+1\}.
\]
For $2\le j<\infty$, any box meeting two infinite components on $E_j$ has $a_D\ge2$ and $b_D\le j-2$. For $F_D=E_j\cap\{a_D\ge2,\ b_D\le j-2\}$, Lemma~\ref{lem:cu-box} gives
\[
 0=\Pr(F_D\cap W_D)\ge c(D)\Pr(F_D).
\]
Exhausting the plane by boxes gives $\Pr(E_j)=0$.

\emph{Infinitely many infinite components.}
If $\Pr(N_\infty=\infty)>0$, some box meets three infinite components with positive probability. Deleting its interior leaves at least three distinct infinite components incident to the box, so
\[
 p_D:=\Pr(W_D,\ a_D\ge3)\ge c(D)\Pr(a_D\ge3)>0 .
\]
Tile $[-R,R]^2$ by disjoint translates of $D$, discarding incomplete boxes. Contract each box satisfying $W_D$ and $a_D\ge3$ to one vertex. Attach a leaf at every bridge leaving the large square. Following the three infinite paths to their first exits gives, at each contracted vertex $v$,
\[
 \#\{\text{components containing a leaf after deleting }v\}\ge3.
\]

Prune a spanning tree of each component to its exit leaves. Each contracted vertex has degree at least three. For every nontrivial pruned tree $\mathcal T$,
\[
 \#\{v:\deg_{\mathcal T}(v)\ge3\}
 \le\sum_{\deg_{\mathcal T}(v)\ge3}(\deg_{\mathcal T}(v)-2)
 =\#\{\text{leaves of }\mathcal T\}-2 .
\]
Translation invariance and the first moment bound on bridges now imply
\[
 c_D R^2 p_D
 \le\mathbb E\#\{\text{contracted boxes}\}
 \le\sum_{e\text{ leaving }[-R,R]^2}\mathbb E N_e([0,1))
 \le C K R ,
\]
contradicting $p_D>0$.

\emph{Intersection with the ray.}
Choose $m$ sites $x_i$ of $\gamma$ with disjoint boxes $D_i=B(x_i,r)$. Write $\mathcal D_i$ for the exterior and set
\[
 E=\{N_\infty=1,\ O_1(\gamma)\not\leftrightarrow\infty\},\qquad
 B_i=\{D_i\leftrightarrow\infty\}=\{a_{D_i}>0\}.
\]
The last equality follows by taking the last exit from $D_i$. Define
\[
 F_i=B_i\cap\{\Pr(E\mid\mathcal D_i)>0\}\cap W_{D_i}.
\]
On $F_i$ the line at $x_i$ is open and reaches infinity. For $j\ne i$,
\[
 F_i\cap\{\xi_{x_j,1}=1\}
 \subseteq \{\ell_{x_j}\not\leftrightarrow\infty
                               \text{ outside }D_i\}.
\]
Indeed such an exterior path would force $\Pr(E\mid\mathcal D_i)=0$. If $F_i$ and $F_j$ both held, follow a simple infinite path to its last exit from $D_i\cup D_j$. Inside the last box its center can reach that exit while avoiding the other box. This contradicts the inclusion.

The disjointness and~\eqref{eq:cu-s17-2} imply
\[
 \begin{aligned}
 1&\ge\sum_i\Pr(F_i)\ge c(D_1)\sum_i\Pr(E\cap B_i)\\
  &\ge m c(D_1)\big[\Pr(E)-\Pr(N_\infty=1,\ B(0,r)\not\leftrightarrow\infty)\big].
 \end{aligned}
\]
First send $m\to\infty$, then $r\to\infty$. The last probability tends to zero.
\end{proof}

When $N_\infty=0$, we use the second round to join the rays to the same cycle around the origin. The following argument uses meshes fine enough for Lemma~\ref{lem:cu-annulus} at each fixed sufficiently large scale.

\begin{lemma}[Connection through disjoint annuli]\label{lem:cu-finite-rays}
For any two deterministic infinite simple rays $\gamma_1,\gamma_2$ from the origin in such a limit,
\[
 \Pr(N_\infty=0,\ O_2(\gamma_1)\not\leftrightarrow O_2(\gamma_2)
                                   \text{ in }Q^{(2)})=0 .
\]
\end{lemma}
\begin{proof}
Write $B=\{N_\infty=0\}$. On $B$ only finitely many finite components meet a fixed box $D$, so
\[
 \lim_{R\to\infty}\Pr(B,\ D\leftrightarrow \partial B(0,R)
                         \text{ in }Q^{(1)})=0.
\]
Fix $l$ and $\epsilon>0$. Choose $l$ disjoint shells $D'_i\setminus D_i$, each containing an annulus $A_i$ centered at $(1/2,1/2)$.

After fixing the inner disk $D_i$, choose the annulus $A_i$ far enough out and then the outer boundary $\partial D'_i$ far enough beyond it that in $Q^{(1)}$,
\[
 \Pr(B,D_i\leftrightarrow A_i)\le\frac{\epsilon}{2l},\qquad
 \Pr(B,A_i\leftrightarrow\partial D'_i)\le\frac{\epsilon}{2l}.
\]
Thus the event that all components meeting an annulus stay in its shell satisfies
\[
 C=\bigcap_i\bigcap_{\substack{H\text{ component of }Q\\H\cap A_i\ne\varnothing}}
        \{H\subseteq D'_i\setminus D_i\},\qquad
 \Pr(B\cap C^c)\le 2l\frac{\epsilon}{2l}=\epsilon .
\]

As in Lemma~\ref{lem:cu-annulus}, draw a ray upward from this center. Write $\Sigma$ for all spatial bonds crossing this ray at every time slice. Add independent bonds to $Q$ to obtain the FK graph $\omega$ and put
\[
 S=\{i:\exists\text{ cycle }\Gamma\subseteq\omega\cap A_i
                      \text{ with }|\Gamma\cap\Sigma|\text{ odd}\}.
\]
By Lemma~\ref{lem:cu-annulus} and FK comparison with free boundary conditions,
\[
 \Pr(i\in S\mid\omega\text{ outside }A_i)\ge\rho_g,\qquad
 |S|\ \text{stochastically dominates }\mathrm{Bin}(l,\rho_g).
\]
This comparison precedes any conditioning on $B$ or $C$.

Given $\omega$, $Q$ is uniform over the subgraphs of $\omega$ in which every vertex has even degree. For each $i\in S$ choose one such cycle $\Gamma_i$ using $\omega$ alone. For each shell count the crossings contributed by components of $Q$ contained in that shell,
\[
 w_i(Q)=\sum_{\substack{H\text{ component of }Q\\H\subseteq D'_i\setminus D_i}}
             |H\cap\Sigma|\pmod 2 .
\]
On $C$, taking the symmetric difference with $\Gamma_i$ changes only the parity in shell $i$,
\[
 Q\longmapsto Q\triangle\Gamma_i,\qquad
 w_j(Q\triangle\Gamma_i)=w_j(Q)+\one_{\{i=j\}}\pmod2 .
\]
All affected components stay inside shell $i$, so $C$ is unchanged. These operations commute and preserve the uniform law. For each $\alpha\in\{0,1\}^S$ this gives
\[
 \Pr\big(C,\ (w_i)_{i\in S}=\alpha\mid\omega\big)
     =2^{-|S|}\Pr(C\mid\omega).
\]

Drop the factor $\Pr(C\mid\omega)\le1$ before averaging. With $|S|$ as above this gives
\begin{equation}
 \begin{aligned}
 \Pr\Big(C,\sum_i w_i(Q)<j\Big)
 &\le\mathbb E\left[\Pr\big(\mathrm{Bin}(|S|,1/2)<j\mid S\big)\right]\\
 &\le\Pr(\mathrm{Bin}(l,\rho_g/2)<j).
 \end{aligned}\label{eq:cu-s17-3}
\end{equation}
Only bonds inside or leaving the shells enter the event in~\eqref{eq:cu-s17-3}, so the bound passes to the limit.

If $w_i=1$, decomposing the components in the sum into cycles gives a cycle $\Gamma$ of $Q$ in shell $i$ with $|\Gamma\cap\Sigma|$ odd. Its projection separates the origin from infinity, so
\[
 \pi(\Gamma)\cap\gamma_1\ne\varnothing,\qquad
 \pi(\Gamma)\cap\gamma_2\ne\varnothing .
\]
Choose one site in each intersection using $Q$ alone. Both time lines open in round two with probability at least $p_*^2$, independently across shells. Thus
\[
 \begin{aligned}
 &\Pr(B,\ O_2(\gamma_1)\not\leftrightarrow O_2(\gamma_2))\\
 &\quad\le\Pr(B,C^c)+\Pr\Big(C,\sum_iw_i<j\Big)+(1-p_*^2)^j\\
 &\quad\le\epsilon+\Pr(\mathrm{Bin}(l,\rho_g/2)<j)+(1-p_*^2)^j .
 \end{aligned}
\]
Send $l\to\infty$, then $j\to\infty$ and $\epsilon\downarrow0$.
\end{proof}

\begin{proof}[Proof of Lemma~\ref{lem:cu-local-connection}]
Suppose the bound fails. Translate $z$ to zero and erase loops. Along some sequence $h_j,M_j\to\infty$ with paths $\gamma_{1,j},\gamma_{2,j}$,
\[
 \Pr\big(O_2(\gamma_{1,j})\leftrightarrow O_2(\gamma_{2,j})
       \text{ inside }B(0,r_{h_j})\big)\le1-\varepsilon .
\]
Choose $M_j$ so that Lemma~\ref{lem:cu-annulus} holds on the first $j$ admissible scales. Pass to a local limit and take a further subsequence so that, for two simple rays $\gamma_1,\gamma_2$,
\[
 \gamma_{i,j}[0,l]=\gamma_i[0,l]\qquad
 (i=1,2,\ \text{each fixed prefix length }l,\ j\text{ sufficiently large}).
\]

Let $H_R$ require connection inside $B(0,R)$ using the two rays stopped at their first exits. Since $R<r_{h_j}$ eventually, local convergence gives
\[
 \Pr(H_R)=\lim_{j\to\infty}\Pr_{h_j,M_j}(H_R)\le1-\varepsilon.
\]
On $\{N_\infty=1\}$ both rays meet the same component by Lemma~\ref{lem:cu-ray}. On $\{N_\infty=0\}$ apply Lemma~\ref{lem:cu-finite-rays}. Every connection uses finitely many edges, so
\[
 1=\Pr\Big(\bigcup_R H_R\Big)=\lim_{R\to\infty}\Pr(H_R)\le1-\varepsilon,
\]
a contradiction.
\end{proof}

\subsection{Spectral gap of the periodic transfer matrix}\label{cu-supp-18}
We finish the proof of Proposition~\ref{prop:transfer-gap}. For $n=kh$ we will compare the twist ratios at lengths $n$ and $2n$. The main estimate is that for every fixed integer $k\ge1$,
\begin{equation}
 R_x(kh,h)\frac{D_x(2kh,h)}{D_x(kh,h)}
 \ge 1-C_g e^{-c'_g k}-o_{h\to\infty;k}(1).
 \label{eq:cu-s17-11}
\end{equation}
If $\lambda_2(S_h)^h$ approached one, then $R_x$ would be at most $1/2+o(1)$ at each fixed aspect ratio. Thus~\eqref{eq:cu-s17-11} would force $D_x$ to increase at every doubling once $k$ is large.

\subsubsection{Twisted double-cover identities}\label{cu-a-relative-signed-lift-estimate-at-fixed-then-large-aspect}
On the $n$ by $h$ torus take two independent sourceless currents with odd parts $Q_1,Q_2$ and sum $N$.

Suppress the arguments $(n,h)$ for the twist ratios $D_x,D_y,D_{x+y}$ and the double-cover ratios $R_x,R_y$. For example, $D_x=Z_x/Z$ is the twist ratio for the longitudinal seam, whereas $R_x=Z(2n,h)/Z(n,h)^2$. Define \[
 A=\{\text{every cycle in the support of $N$ crosses the $x$ seam an even number of times}\}.
\] On $A$, we assign to each cycle the two winding parities in the double cover \begin{equation}
           (u,v)=\big(\tfrac12\operatorname{wind}_x\bmod 2,\
                                \operatorname{wind}_y\bmod 2\big).    \label{eq:cu-s17-6}
\end{equation}
On $A$ each component of the support of $N$ admits sheet labels $\chi$ with
\[
 \chi(w)-\chi(v)=\one_{\{vw\text{ crosses the }x\text{ seam}\}}\pmod2 .
\]
Here $u$ is the horizontal winding number of a lift modulo two. Translation by $n$ preserves it. Sum over cycles of the Eulerian multigraph $N$ to obtain $(U,V)$ modulo two. Parallel pairs cancel, and $V$ is defined even off $A$.

The double-cover identities are \begin{equation}
\begin{aligned}
 \Pr(A)&=D_x,\\
 R_y&=\Pr(\text{each component of $N$ has even total multiplicity across the $y$ seam}),\\
 \mathbb E[\mathbf1_A(-1)^V]&=D_yD_{x+y},\\
 \mathbb E[\mathbf1_A(-1)^U]&=R_xD_x(2n,h),\\
 \mathbb E[\mathbf1_A(-1)^{U+V}]&=R_xD_{x+y}(2n,h).               \label{eq:cu-s17-7}
\end{aligned}
\end{equation}
Label the $N_e$ copies of each edge $e$. By the factorial weights, the set of copies assigned to the first current is uniform on the cycle space over $\mathbb F_2$. Exchanging the two currents along a cycle that crosses the $x$ seam an odd number of times reverses the sign, so
\[
 \mathbb E[(-1)^{\operatorname{wind}_x(Q_1)}\mid N]=\one_A .
\]
Averaging gives $D_x$. Multiplying by $(-1)^V$ before averaging gives $D_{x+y}D_y$ by independence.

For a cover in direction $j$, orient each edge copy $e$ and assign its tail to sheet $b_e\in\{0,1\}$. Its head lies on sheet $b_e+s_j(e)$, with $s_j$ the seam indicator. Even degree on the first sheet requires
\[
 \sum_{e\ni v} b_e=\sum_{e:\,{\rm head}(e)=v}s_j(e)\pmod2
 \quad\text{for every }v.
\]
The other sheet follows by even total degree. Writing $\mathcal Z(N)$ for the binary cycle space, the incidence system has
\[
 |\mathcal Z(N)|\prod_{C}\one_{\{\sum_{e\in C}s_j(e)=0\bmod2\}}
\]
solutions, since each consistent system is a translate of $\mathcal Z(N)$. This gives $R_j$.

Twist one lift of the $x$ seam. Off $A$, switching sheets along a cycle that crosses the $x$ seam an odd number of times pairs assignments of opposite sign. On $A$, a consistent sheet choice gives
\[
 (-1)^{\#\text{ crossings of the chosen lift}}=(-1)^U,\qquad
 (-1)^{\#\text{ crossings of both lifts of the $y$ seam}}=(-1)^V.
\]
The horizontal winding number of each lifted cycle is half its winding number on the original torus. Exchanging sheets preserves the sign since the total multiplicity across the $x$ seam is even. These counts yield the last two identities in~\eqref{eq:cu-s17-7}.

Adding the last two identities in~\eqref{eq:cu-s17-7} gives
\[
 R_x\big[D_x(2n,h)+D_{x+y}(2n,h)\big]
 =D_x+D_yD_{x+y}-4\Pr(A,U=1,V=0).
\]
Indeed, $(-1)^U(1+(-1)^V)$ vanishes for $V=1$ and equals $2-4\mathbf1_{\{U=1\}}$ for $V=0$. We need to bound the probability in the last term. When every component of $N$ has even total multiplicity across the $y$ seam, the second identity in~\eqref{eq:cu-s17-7} already gives the bound $R_y$. Otherwise we will use Lemma~\ref{lem:cu-local-connection} to join two components whose projections meet.

\begin{lemma}[Error in the double-cover identities]\label{lem:cu-cover-error}
For each fixed integer $k\ge1$ and $n=kh$, the two currents above satisfy
\[
 \Pr(A,U=1,V=0)\le R_y+o_h(1).
\]
\end{lemma}

\begin{proof}
We work on the time mesh and take the fine-mesh limit before $h\to\infty$. We first identify when a closed path in the spatial projection forces a connection between two different visits to the same time line.
\smallskip\noindent\emph{Winding in the spatial projection.}

Consider a connected subgraph $G$ of the spatial torus on which every closed walk crosses the $x$ seam an even number of times. We claim that
\begin{equation}
     \text{no even subgraph of $G$ has class } (u,v)=(1,0).        \label{eq:cu-s18-2}
\end{equation}
There are two disjoint lifts of $G$, exchanged by translation through $n$. A cycle in one lift has zero intersection with any cycle in the other. Translation preserves homology, so for any two classes in~\eqref{eq:cu-s17-6}
\[
 u v'-u'v=0\pmod 2.
\]
If $(1,0)$ occurred, every cycle would have $v'=0$. Some simple cycle then has winding vector $(4a+2,2b)$ on the original torus. Its nonzero homology implies that its complement is connected.

Closing a transverse segment through that complement gives a curve intersecting the cycle once, so
\[
 (4a+2)d-2bc=\pm1
\]
for its winding vector $(c,d)$, an impossibility.

Take a component $C$ of $Q_1$ whose space--time cycles all cross the $x$ seam an even number of times. If the same holds in $\pi(C)$, projecting the Eulerian walks to the corresponding lift and cancelling repeated edges preserves their class. By~\eqref{eq:cu-s18-2},
\[
 (u(C),v(C))=(1,0)\ \Longrightarrow\
    \exists\text{ cycle }\Gamma\subseteq\pi(C):\ \operatorname{wind}_x\Gamma\text{ is odd}.
\]
In this case a single sheet label per spatial site would contradict the odd winding number. Hence $\chi(z,t_1)\ne\chi(z,t_2)$ for some two visits to one site $z$.

\smallskip\noindent\emph{Two visits to a common site.}

Let $E$ mean that some component of $Q_1$ contains no cycle with odd $x$ winding number, although its spatial projection does. We claim
\begin{equation}
                         \Pr(A,E)=o_h(1).                           \label{eq:cu-s18-3}
\end{equation}
From $Q_1$ choose the first such component and two visits to the same site $z$ with different sheet labels. Follow each visit to distance $\lfloor h/5\rfloor$, possible since the projection meets every column. In $B(z,\lfloor h/4\rfloor)$ choose $\xi$ satisfying
\[
 s_x(vw)=\xi(w)-\xi(v)\pmod2,\qquad
 \widetilde\chi(v,t)=\chi(v,t)-\xi(v)\pmod2.
\]
The adjusted labels are constant along each path and opposite on the two paths. On $A$, any local connection in $N$ would force the labels to agree.

An opened time line meets the path at its visit time. By Lemma~\ref{lem:cu-local-connection} applied conditionally on $Q_1$,
\[
 \Pr(A\cap E)\le \mathbb E\big[\one_E
   \Pr(\text{no local connection of the chosen paths}\mid Q_1)\big]=o_h(1).
\]

\smallskip\noindent\emph{Cycles crossing the $y$ seam an odd number of times.}

Let $J$ count components of $Q_1$ containing a cycle with odd $y$ winding number. Expose whole components and their absent incident edges as in~\eqref{eq:cu-s10-4}. FK comparison on the remaining graph gives
\[
 \Pr(J\ge r)\le(1-D_y(n,h))^r\le(1-c_{g,k})^r .
\]
Let $E'$ mean that two such components have intersecting projections but remain disconnected in $N$. For each pair choose a common site and paths reaching distance $\lfloor h/5\rfloor$. By Lemma~\ref{lem:cu-local-connection},
\[
 \Pr(E')\le(1-c_{g,k})^r+\binom r2 o_h(1).
\]
Taking $h\to\infty$ and then $r\to\infty$ gives $\Pr(E')=o_h(1)$.

On $A,U=1,V=0$ the probability that $v(C)=0$ for every component is at most $R_y$. Otherwise, writing $w_C=(u(C),v(C))$,
\[
 \sum_C w_C=(1,0),\quad v(D)=1
 \quad\Longrightarrow\quad \sum_C\det(w_C,w_D)=1\pmod2.
\]
Hence $N$ determines components $C,D$ with linearly independent vectors $w_C,w_D$ over $\mathbb F_2$.

Conditional on $N$, the first current is uniform on the cycle space of each component, independently across components. The map to $(u,v)$ is linear. Its image has at most four elements and includes the vector of the whole component. Thus
\[
 \Pr\bigl(w_{Q_1\cap C}=w_C,\ w_{Q_1\cap D}=w_D\mid N\bigr)
 \ge \tfrac14\cdot\tfrac14=\tfrac1{16}.
\]
Here we sum component vectors modulo two, cancelling parallel pairs. Class $(1,0)$ forces $E$ by~\eqref{eq:cu-s18-2}. Otherwise bilinearity of the determinant gives two components of $Q_1$ with independent classes $(0,1),(1,1)$.

Decompose them into walks and again select a pair of determinant one modulo two. Their winding vectors on the original torus $(a,b),(c,d)$ satisfy
\[
 ad-bc=2\big[(a/2)d-b(c/2)\big]\equiv2\pmod4.
\]
Their projections intersect but the components lie in different components of $N$. This is $E'$.

Using~\eqref{eq:cu-s18-3} and the bound on $\Pr(E')$ gives
\[
 \Pr(A,U=1,V=0)\le R_y+16\big[\Pr(A,E)+\Pr(E')\big]=R_y+o_h(1).
\]
\end{proof}

\subsubsection{The relative error after doubling}
Substituting Lemma~\ref{lem:cu-cover-error} in the sum of the last two identities in~\eqref{eq:cu-s17-7} and dropping the nonnegative term $D_yD_{x+y}$ gives
\begin{equation}
 R_x[D_x(2n,h)+D_{x+y}(2n,h)]
     \ \ge\ D_x-4R_y-o_h(1).                                       \label{eq:cu-s17-9}
\end{equation}
For the transfer matrix $T_h^{\rm tw}$ with signed $y$ bonds inside each column, positivity gives
\[
 0\le D_{x+y}(2n,h)=
 \frac{\Tr(P(T_h^{\rm tw})^{2n})}{Z(2n,h)}
 \le\frac{\Tr((T_h^{\rm tw})^{2n})}{Z(2n,h)}
 =D_y(2n,h)\le R_y(2n,h).
\]
For the last inequality, if every cycle crosses the $y$ seam an even number of times, each component has even total multiplicity across that seam. Take the fine-mesh limit at each size as in Lemma~\ref{lem:cu-local-connection}.

To divide~\eqref{eq:cu-s17-9} by $D_x(n,h)$ use the \hyperref[cu-supp-8]{periodic pressure estimate},
\[
 f_h=\log\|T_h\|-hp=\lim_{l\to\infty}\left(l^{-1}\log Z(l,h)-hp\right),
 \qquad c_g/h\le f_h\le C_g/h .
\]
Rotation and the positive spectral representation make $Z(l,h)$ log-convex in $h$, hence $f_h$ convex. Compare secants with a fixed integer $j>2C_g/c_g$,
\[
                 f_h-f_{2h}\ge (f_h-f_{jh})/(j-1)\ge c'_g/h .
\] For $n=kh$ and every integer $k\ge1$, bounded normalized traces at length at least the transverse height give \begin{equation}
 R_y(n,h)\le C_g \exp[-n(2f_h-f_{2h})],\qquad
 D_x(n,h)\ge c_g\exp[-n f_h-C_g/k] .                                \label{eq:cu-s17-10}
\end{equation} For $R_y$ this applies when $k\ge2$. For $k=1$ use the trace bound at bounded aspect ratio.

Let $\lambda_n^{\rm tw}$ be the largest eigenvalue for transfer in $y$ with twisted rows. As in~\eqref{eq:cu-s10-2}, the \hyperref[cu-supp-4]{square-torus twist bound} and \hyperref[cu-supp-6]{trace bound for rectangles of bounded aspect ratio} give
\[
 d_g\le C_g(\lambda_n^{\rm tw}/\|T_n\|)^{\lfloor n/2\rfloor},
 \qquad
 D_x(n,h)\ge\frac{(\lambda_n^{\rm tw})^h}{C_g e^{nhp+nf_h}}
 \ge\frac{e^{nhp-C_g/k}}{C_g e^{nhp+nf_h}} .
\]

Dividing the bounds in~\eqref{eq:cu-s17-10} gives
\[
 \frac{R_y(n,h)+R_y(2n,h)}{D_x(n,h)}
 \le C_g e^{-n(f_h-f_{2h})+C_g/k}\le C'_g e^{-c'_g k}.
\]
For fixed $k$, the lower bound on $D_x(n,h)$ is uniform in $h$. Thus dividing~\eqref{eq:cu-s17-9} by $D_x(n,h)$ and using $R_x\le1$ and $D_{x+y}(2n,h)\le R_y(2n,h)$ gives~\eqref{eq:cu-s17-11}.

\begin{proof}[Proof of Proposition~\ref{prop:transfer-gap}]
Since the transfer kernel is strictly positive, $\lambda_2(S_h)<1$ for each fixed $h$. It remains to exclude a sequence $h\to\infty$ for which $\lambda_2(S_h)^h\to1$.

Write $s_n(h)=\operatorname{Tr}S_h^n$. Since all eigenvalues of $S_h$ lie in $[0,1]$ and the largest is one, \[
 R_x(n,h)=\frac{s_{2n}(h)}{s_n(h)^2}\le\frac1{s_n(h)}
                  \le \frac1{1+\lambda_2(S_h)^n}.
\]
The upper bound tends to $1/2$ for each fixed $k$. Choose $k_0,m$ so that
\[
 C_g e^{-c'_g k_0}<1/8,\quad
 \inf_h D_x(k_0h,h)\ge a_0>0,\quad (3/2)^m a_0>1 ,
\]
using~\eqref{eq:cu-s17-10}. Apply~\eqref{eq:cu-s17-11} at $k_0,2k_0,\ldots,2^{m-1}k_0$. For all sufficiently large $h$ along the sequence,
\[
 1\ge D_x(2^m k_0 h,h)\ge (3/2)^m D_x(k_0 h,h)\ge (3/2)^m a_0>1,
\]
a contradiction.
\end{proof}

\section{Interface free energies and the trajectory heat-bath gap at the critical coupling}\label{app:cu-rod}
This appendix proves Propositions~\ref{prop:wall-cost} and~\ref{prop:rod-gap}. Appendix~\ref{cu-supp-19} proves a compactness lemma for positive and signed moment sequences, and Appendix~\ref{cu-supp-20} a trace comparison for nonnegative boundary fields. Appendix~\ref{cu-supp-21} deduces Proposition~\ref{prop:wall-cost} from Proposition~\ref{prop:transfer-gap}. Appendix~\ref{cu-supp-22} bounds the dependence between two blocks separated by an overlap in terms of the interface free energy, uniformly in the exterior trajectories, and proves Proposition~\ref{prop:rod-gap} by a recursive block decomposition.

\subsection{Compactness for positive and signed moment sequences}\label{cu-supp-19}

\subsubsection{Spectral moments and the association inequality for two replicas}\label{cu-a-positive-and-a-signed-transform}

For transfer in the $x$ direction with periodic boundary conditions in the height direction, write $S=T/\lambda$ for the normalized positive semidefinite column transfer, $P$ for spin reversal and $\psi$ for the positive even unit Perron vector. With $p$ the all-plus constant column and $e_p=\mathbf1_p/\sqrt{\nu_g^{\otimes h}(p)}$, set $\alpha=\langle e_p,\psi\rangle$ and define the normalized two-point ratios \[
 a(n)=\frac{\langle e_p,S^n e_p\rangle}{|\langle e_p,\psi\rangle|^2},
 \qquad b(n)=\frac{\langle e_p,P S^n e_p\rangle}
                    {|\langle e_p,\psi\rangle|^2}.
\] The overlap $\alpha$ is positive at each finite height, although $\alpha^2$ may be exponentially small. The normalized trace bound and periodic transfer contraction in \Cref{cu-supp-6,cu-supp-17} give \begin{equation}
       \|S^h|_{\psi^\perp}\|\le q_g<1,\qquad
       \operatorname{Tr} S^h\le C_g \quad (h\ge3).                   \label{eq:cu-s19-3}
\end{equation} In particular, in a common eigenbasis of $S,P$, \begin{equation}
 a(n)=1+\sum_{i\ge2}c_i \lambda_i^n,\qquad
 b(n)=1+\sum_{i\ge2}\epsilon_i c_i \lambda_i^n,\qquad
 c_i\ge0,\quad \epsilon_i\in\{-1,1\},\quad
                  0\le\lambda_i^h\le q_g .                          \label{eq:cu-s19-4}
\end{equation} Here $\lambda_i$ refers to $S$, not the unnormalized transfer. Thus $a$ decreases to one and $\log a$ is convex. For $w$ variable columns and periodic height $h$, recall that the interface free energy is $F_{\rm per}(w,h)=\log(Z_{++}/Z_{+-})$. For $n=w+1$ we have \begin{equation}
      0<b(n)\le 1/a(n),\qquad
      2\log a(n)\le F_{\mathrm{per}}(n-1,h)=\log[a(n)/b(n)].             \label{eq:cu-s19-5}
\end{equation}

For the first inequality take the stationary infinite strip, first approximated by long finite free strips. The normalized two-point ratios are the joint probabilities of the prescribed signs on the two fixed columns divided by the product of their individual probabilities. On a Trotter graph these follow by taking large positive or negative fields on the corresponding columns after fixing the strip and mesh; equivalently take the probabilities of the fixed columns in the transfer formula. For any finite zero-field ferromagnet with nonnegative field profiles $L,R$, the association inequality for two replicas gives \[
 Z(L+R) Z(L-R) Z(0)^2\ \le\ Z(L)^2 Z(R)^2 .
\] Indeed in two zero-field replicas let $U^c$ be their disagreement set, so $U$ is their agreement set. Conditional on this set the two sets $U,U^c$ have independent zero-field Ising laws with doubled internal bonds. The ratio $Z(L+R)Z(L-R)/Z(0)^2$ is the expectation of the product of the two normalized field insertions on these sets, one with $2L$ on $U$, one with $2R$ on $U^c$. The first is increasing and the second decreasing in $U$ by GKS. Positive association of the disagreement set (Appendix~\ref{cu-supp-4}) also implies positive association of its complement. Their separate means are $Z(L)^2/Z(0)^2$ and $Z(R)^2/Z(0)^2$. This proves the inequality. For fixed boundary columns this gives $a(n)b(n)\le1$ by taking the finite-volume Perron limit. To pass to the continuum, first fix both columns on the Trotter graph at fixed spatial volume: the indicator that a sampled trajectory is plus at every mesh point converges to the indicator that it is identically plus, since a nonconstant trajectory almost surely has an interval of negative spins. Bounded convergence and then the Perron limit in the continuum give the same inequality.

The two fixed boundary columns sever the exterior; the exterior factors cancel in $a(n)/b(n)$ by spin symmetry. Thus the logarithm of this ratio gives the interface free energy without a lower bound on the overlap with the Perron vector.

\subsubsection{A bound on spectral moments from a local bound on their logarithms}\label{cu-spectral-shifting-no-unbounded-return-at-bounded-local-slope}

\begin{lemma}[Compactness for spectral moments]\label{lem:cu-moments}
In any sequence obeying \eqref{eq:cu-s19-3}--\eqref{eq:cu-s19-5}, suppose $r>h$ and \begin{equation}
                         \log a(r-h)-\log a(r)\le C                 \label{eq:cu-s19-6}
\end{equation} with fixed $C$. Then $a(r)$ is bounded by a constant depending only on $C,q_g,C_g$, uniformly over such data. The same conclusion holds for any pair of positive sequences satisfying \eqref{eq:cu-s19-3},\eqref{eq:cu-s19-4} and $0<b\le1/a$.
\end{lemma}

\begin{proof}
Otherwise take $a(r)\to\infty$, and let $m$ be the least nonnegative integer with $a(r+mh)\le 2$. Convexity bounds each subsequent log drop on this $h$-spaced grid by $C$, so $m\to\infty$. Put $r_*=r+(m-1)h$. We have \[
      2<a(r_*)\le2e^C,\qquad
      a(r_*+kh)\le 2e^{C(1+|k|)}
\] for each fixed integer $k$, eventually including negative $k$. At $r_*$ place masses $c_i\lambda_i^{r_*}$ on $x_i=\lambda_i^h\in(0,q_g]$, keeping the two signs separately. Terms at zero are irrelevant. The total mass is bounded and at least one. Every fixed negative moment is bounded by the preceding estimates, and the bound for the next higher negative moment ensures uniform integrability for passage to a limit. Thus extract weak limits on $[0,q_g]$ carrying no atom at zero; all fixed signed and unsigned integer moments converge. Moreover both limits are supported in $[e^{-C},q_g]$ by the bounds on all negative moments. For example the mass in $[0,c]$ for $c<e^{-C}$ is at most $2e^C(c e^C)^l$ for every positive integer $l$. This conclusion also shows impossibility directly if the interval is empty.

The support is finite: by \eqref{eq:cu-s19-3} the number of points with $x_i\ge e^{-C}/2$ is at most $2C_ge^C$ counting multiplicity, uniformly before the limit. Write the limiting positive and signed moment sequences as \[
 A(k)=1+\sum_j u_j x_j^k,\qquad
 B(k)=1+\sum_j v_j x_j^k ,
\] with distinct $0<x_j\le q_g<1$, $u_j>0$, $\sum u_j\ge1$. They obey $0\le B(k)\le 1/A(k)$ for every integer $k$. As $k\to-\infty$, $A(k)\to\infty$. A bounded $B(k)$ already forces every $v_j=0$, by taking the smallest $x_j$ with nonzero coefficient first. But then $B(k)=1$, impossible.
\end{proof}

The strict bound $q_g<1$ keeps the nonleading support away from the constant term at $x=1$.

\subsection{Normalized trace comparison under nonnegative fields}\label{cu-supp-20}

Let $s_b(w,h)$ be the normalized trace of the transfer in the periodic direction of a strip with a fixed nonnegative field $b$ repeated in every row, and set $R_b=s_b(w,2h)/s_b(w,h)^2$. Thus $R_b$ is the partition ratio for the unsigned double cover of that direction, with the same field on both sheets. The positive transfer gives $s_b(w,h)\le R_b^{-1}$. The comparison needed below is $R_b\ge R_0$.
The inequality $R_b\ge R_0$ holds for any \emph{nonnegative} equal fields on both replicas. On the Trotter graph let $D$ be their disagreement set. Its law has weight $Z_{2J,0}(D)Z_{2J,2b}(D^c)$ on induced subgraphs, where $b\ge0$ is the boundary field. Relative to zero field the likelihood is decreasing in $D$, since $Z_{2J,2b}(A)/Z_{2J,0}(A)$ is increasing in $A$ by expanding the fields and using GKS. The zero-field disagreement set is positively associated by Appendix~\ref{cu-supp-4}. The double-cover ratio is the expectation of a decreasing function of $D$: the probability no open FK cycle of the zero-field system on $D$ with doubled couplings has odd longitudinal winding. This proves the claimed comparison. All ratios have the continuum limits at fixed spatial volume by sampling the trajectories with law $\nu_g$ on the mesh and using bounded convergence for the spatial energies.

\subsection{Bounding the interface free energy by the periodic transfer gap}\label{cu-supp-21}
This subsection proves Proposition~\ref{prop:wall-cost}, which is~\eqref{eq:cu-s21-1} below.

For every fixed $a>0$ we prove a finite $C_{g,a}$ such that \begin{equation}
    0\le F_{\rm free}(w,h)\le F_{\rm per}(w,h)\le C_{g,a}
              \qquad (w\ge ah,\ h\ge3).                             \label{eq:cu-s21-1}
\end{equation} Here $w$ is the number of \emph{variable} columns between fixed exterior columns. The subscripts specify free or periodic boundary conditions in the height direction. Imaginary time is periodic in both cases. $F$ is the interface free energy for equal versus opposite fixed boundary columns. Each fixed column induces a field $+K$ or $-K$ on each adjacent spin trajectory, integrated over the time circle. Appendices~\ref{cu-supp-22} and~\ref{cu-supp-25} use this bound to prove polynomial convergence in trace distance.

\subsubsection{Trace bounds for nonnegative boundary fields}\label{cu-a-linear-trace-price-for-nonnegative-walls-even-at-growing-aspect}

Let $Z_{uv}(w,h)$ have free ends in $x$, periodic height $h$ in $y$, and $u,v\in\{0,+,-\}$ the end fields as above. The log cross ratio $\Xi$ for nonnegative boundary fields and the interface free energy $F_{\rm per}$ are given by\[
 \Xi(w,h)=\log\frac{Z_{++}(w,h)Z_{00}(w,h)}{Z_{+0}(w,h)^2},\qquad
 F_{\rm per}(w,h)=\log\frac{Z_{++}(w,h)}{Z_{+-}(w,h)}.
\] Reflection identifies $+0$ and $0+$. Transfer in $y$ gives \[
 \log Z_{uv}(w,h)=h\ell_{uv}(w)+\log s_{uv}(w,h),\quad
 \ell_{uv}=\log\|T_{uv}\|,\quad
 s_{uv}=\operatorname{Tr}(T_{uv}/\|T_{uv}\|)^h .
\] Each transfer here is a positive diagonal sandwich of the same nonnegative-spectrum between-row kernel. The normalized trace is at least one. By GKS and the association inequality for two replicas proved in \Cref{cu-supp-19}, \[
 0\le\Xi(w,h)\le \tfrac12 F_{\rm per}(w,h).
\] We claim \begin{equation}
 \begin{gathered}
  \xi_w:=\ell_{++}+\ell_{00}-2\ell_{+0}\in[0,K],\\
  |\Xi(w,h)-h\xi_w|\le C_g(1+w/h).                                 \label{eq:cu-s21-2}
 \end{gathered}
\end{equation} The first bounds follow on letting $h\to\infty$, since reversing one fixed boundary column costs at most $2Kh$ in log weight. To prove the error bound we need only the three nonnegative field choices. For those, write $R_{uv}=s_{uv}(w,2h)/s_{uv}(w,h)^2$. The \hyperref[cu-supp-20]{normalized trace comparison under nonnegative fields} and the zero-field double-cover identity give \[
           s_{uv}(w,h)\le R_{uv}^{-1}\le R_{00}^{-1}
                          \le (D_y^{\mathrm f})^{-1},
\] where $D_y^{\mathrm f}$ is the twist ratio in the $y$ direction for a strip of width $w$ with free ends in $x$. It is the FK probability that no occupied cycle has odd $y$ winding. If $w\le h$, embedding by deletion in an $h$-square torus gives $D_y^{\mathrm f}\ge d_g>0$ by the \hyperref[cu-supp-4]{lower bound on the square-torus twist ratio}. If $w\ge h$, restoring the missing $x$ wrap gives the lower bound $D_y(w,h)$ on the full spatial torus.

For completeness, $D_y(w,h)\ge c_g\exp(-C_g w/h)$ in this last regime. Let $\Lambda_h,\Lambda_h^-$ be the Perron roots of transfer in $x$ on periodic transverse height $h$, with, respectively, ordinary and signed $y$ seam inside the column. The signed-column interaction is still a positive diagonal factor, hence the transfer has nonnegative spectrum. The \hyperref[cu-supp-6]{rectangular normalized trace bound} gives $\operatorname{Tr}(T_h/\Lambda_h)^m\le C_g$ at $m=\lceil h/2\rceil$ (enlarge constants for bounded exceptional heights). At the same normalization the signed trace at $m$ is at most this, by the ordinary absolute high-temperature bound, whereas at $h$ it is at least $d_g$. Therefore $(\Lambda_h^-/\Lambda_h)^{h-m}\ge d_g/C_g$. Keep one leading signed term at $w$ and use the normalized ordinary trace upper bound to get the assertion. This proves \eqref{eq:cu-s21-2}.

\subsubsection{Transfer with fixed exterior columns}\label{cu-the-correct-stationary-normalization-at-fixed-exterior-columns}

Now use transfer in $x$, on columns of $h$ trajectories \emph{periodic in $y$}. In the column reference law $\nu=\nu_g^{\otimes h}$ put \[
    T(x,z)=v(x)\exp\!\left(K\int_0^1\sum_{i=1}^h x_i(t)z_i(t)\,dt\right)v(z),
 \qquad
    v(x)=\exp\!\left(\frac K2\int_0^1\sum_{i=1}^h x_i(t)x_{i+1}(t)\,dt\right)
\] with cyclic indices. Write $S=T/\Lambda_h$, $P$ for spin reversal and $\psi$ for the positive even unit Perron vector. Recall from Appendix~\ref{cu-supp-19} that $p$ is the all-plus constant column, $e_p=\mathbf1_p/\sqrt{\nu(p)}$ and $\alpha=\langle e_p,\psi\rangle$. Set $\beta=\langle v,\psi\rangle$. These numbers are strictly positive at every finite height; neither is replaced by a uniform lower bound. Set \[
 \begin{gathered} a(n)=\langle e_p,S^n e_p\rangle/\alpha^2,\quad
 b(n)=\langle e_p,P S^n e_p\rangle/\alpha^2,\\
 r(n)=\langle v,S^n v\rangle/\beta^2,\quad
 m(n)=\langle e_p,S^n v\rangle/(\alpha\beta). \end{gathered}
\] The exact identities are \begin{equation}
 F_{\rm per}(w,h)=\log[a(w+1)/b(w+1)],\qquad
 \Xi(w,h)=\log \frac{a(w+1)r(w-1)}{m(w)^2}.                         \label{eq:cu-s21-3}
\end{equation} Indeed $Z_{00}=\langle v,T^{w-1}v\rangle$, $Z_{+0}=\langle e_p,T^w v\rangle/(\sqrt{\nu(p)}v(p))$, and $Z_{++}=\langle e_p,T^{w+1}e_p\rangle/(\nu(p)v(p)^2)$, with reversal of the second unit vector for $Z_{+-}$. This accounts for both end factors and the shift by one between variable width and distance between the fixed columns.

Nonnegative spectrum gives $a(n),r(n)\ge1$. Moreover $m(w)\le1$. In a strip with free ends at $-N,w$, the chance of a constant-plus column at 0 tends as $N\to\infty$ to $\alpha\langle e_p,S^w v\rangle/\beta=\alpha^2m(w)$. Extending the strip to the right can only increase that chance: on every Trotter graph the indicator is a positive linear combination of spin monomials and GKS applies on adding edges and sites. At each fixed finite volume its mesh limit is the same event, by sampling trajectories from $\nu_g$ and bounded convergence. Sending the right end to infinity gives $\alpha^2$. Thus \eqref{eq:cu-s21-3} yields the important one-sided comparison \begin{equation}
                   \log a(w+1)\le\Xi(w,h).                          \label{eq:cu-s21-4}
\end{equation} For all $n\ge1$ the association inequality for two replicas in Appendix~\ref{cu-a-positive-and-a-signed-transform} gives $0<b(n)\le1/a(n)$ for periodic boundary conditions in the height direction.

\subsubsection{An inverse-width bound on the limiting log cross ratio per row}\label{cu-no-divergent-aligned-pressure-record}

Here we use the transfer gap on the scale of the circumference and the normalized trace bound \begin{equation}
              \|S^h|_{\psi^\perp}\|\le q_g<1,\qquad
                           \operatorname{Tr}S^h\le C_g.              \label{eq:cu-s21-5}
\end{equation} The first is the periodic transfer estimate of Appendix~\ref{cu-supp-17}; the second already follows from the square-torus twist ratio and double-cover identity. Thus Lemma~\ref{lem:cu-moments} applies to $a,b$. In particular, bounded $\log a(r-h)-\log a(r)$ for $r>h$ implies bounded $a(r)$, even when the stationary probability of the fixed column tends to zero. The gap in~\eqref{eq:cu-s21-5} is for $S^h$. The gap of $S$ itself is of order $1/h$.

Suppose $\sup_w w\xi_w=\infty$. Choose record widths $W$ with $X=1+W\xi_W\to\infty$ and $1+j\xi_j\le X$ for all $j\le W$. Fix a large constant $A>0$, set $h=\lfloor AW/\sqrt X\rfloor$, and use the transfers at this height. We have $h\to\infty$ and $h/W\to0$ by \eqref{eq:cu-s21-2}. For $j=\lfloor W/4\rfloor$, $r_0=\lfloor W/2\rfloor$, \[
 \begin{gathered}\log a(j+1)\le h X/j+C_g(1+j/h),\\
 \log a(r_0-h)-\log a(r_0)
       \le \frac{h}{r_0-h-j-1}\log a(j+1)\le C_g'(1+A^2).\end{gathered}
\] The latter bound is just convexity and monotone decrease of $\log a$ from its positive spectral representation. Hence $a(r_0)$ is bounded for this fixed $A$. By \eqref{eq:cu-s21-5}, \[
 |b(W+1)-1|\le a(W+1)-1
 \le q_g^{\lfloor(W+1-r_0)/h\rfloor}[a(r_0)-1]\longrightarrow0 .
\] It follows that $\Xi(W,h)\le F_{\rm per}(W,h)/2\to0$. But from \eqref{eq:cu-s21-2}, \[
      \Xi(W,h)\ge (X-1)h/W-C_g(1+W/h).
\] Dividing by $\sqrt X$ gives a limiting lower bound $A-C_g/A>0$ for a suitably chosen fixed $A$, a contradiction. This order of choices allows the bound on $a(r_0)$ to depend arbitrarily on the chosen $A$. Therefore \begin{equation}
                         \sup_w w\xi_w <\infty .                   \label{eq:cu-s21-6}
\end{equation}

\subsubsection{The interface free energy for widths proportional to the height or larger}\label{cu-returning-to-the-opposite-wall-test-at-bounded-aspect}

Let $a_0>0$ be fixed and suppose there is a sequence $w\ge a_0 h$ with $F_{\rm per}(w,h)\to\infty$. Heights must tend to infinity since $F_{\rm per}\le2Kh$. Put $j=\lfloor a_0h/4\rfloor$ and $n_0=j+1$. Equations \eqref{eq:cu-s21-2},\eqref{eq:cu-s21-4},\eqref{eq:cu-s21-6} bound $a(n_0)$ by a constant depending only on $g,a_0$. Thus $b(w+1)\to0$ by \eqref{eq:cu-s21-3} and monotone decrease of $a$.

For fixed $h$, $F_{\rm per}(w,h)$ decreases in $w$. One way to see it is to condition on the first variable column in the longer strip. On each resulting shorter strip, changing its incident field from that column to the all-plus one increases the ratio for the right sign by spin FKG. Integrate numerator and denominator with the same positive first-column weights. This works also with the transverse wrap. Consequently $0<b(n)\le a(n_0)e^{-F_{\rm per}(w,h)}$ for $n_0\le n\le w+1$.

To conclude, expand $a,b$ as in the moment expansion~\eqref{eq:cu-s19-4}. Put masses $c_i\lambda_i^{n_0}$ at $\lambda_i^h$, separately for the two spin-flip sectors, including the Perron mass 1 at 1. Their total mass $a(n_0)$ is bounded, so take simultaneous weak limits on $[0,1]$; call the signed difference $\omega$. For each fixed $0<t<a_0/2$, take $n=n_0+\lfloor th\rfloor$. The power functions with exponent $(n-n_0)/h$ converge uniformly on $[0,1]$ to $x^t$. The preceding estimate gives \[
                         \int x^t\,d\omega(x)=0 .
\] This Mellin transform of $\omega$, with $0^t=0$, is holomorphic on $\operatorname{Re} t>0$, so vanishes there. But \eqref{eq:cu-s21-5} implies $\omega$ has mass one at 1 and remaining support in $[0,q_g]$. As $t\to+\infty$ its Mellin transform tends to one, impossible. Thus the last inequality of \eqref{eq:cu-s21-1} holds. To compare the two boundary conditions, represent the signs of the two fixed columns by two ghost spins with zero external field. Their correlation is $(Z_{++}-Z_{+-})/(Z_{++}+Z_{+-})=\tanh(F/2)$ by spin symmetry. Deleting the transverse wrap decreases this correlation by GKS and therefore decreases the interface free energy $F$.

\subsection{From the interface free energy to the trajectory heat-bath gap}\label{cu-supp-22}

We prove Lemma~\ref{lem:traj-blocks} and Proposition~\ref{prop:rod-gap}. At $K=K_*(g,2)$, for free squares of side $L\ge1$ and square tori of side $L\ge3$, the required bound is
\[
 \lambda_{\rm meas}\ge\lambda_{\rm traj}\ge c_g(L+2)^{-C_g}.
\] Here $\lambda_{\rm meas}$ is the gap of the single-site heat bath for the $Z$-basis measurement distribution $\pi$, at rate one per site; the recursion below uses conditional trajectory heat-bath gaps uniformly over the exterior trajectories of the smaller blocks.
We first bound the dependence between the two outer strips uniformly over the exterior trajectories.

\subsubsection{Log cross ratios with arbitrary exterior trajectories}\label{cu-cross-ratios-with-arbitrary-exterior-histories}

Write $f(u,v)=\log Z(b+u+v)$ on an overlap with arbitrary signed background $b$ and face fields $-u_*\le u\le u_*,\ -v_*\le v\le v_*$. The stars are the positive full face profiles and orders are coordinatewise. For this shape, free or cylindrical, let $F_0$ denote its interface free energy at zero background field. Then \begin{equation}
 |f(u,v)+f(u',v')-f(u,v')-f(u',v)|\le 2F_0 .                 \label{eq:cu-s22-3}
\end{equation}

On a Trotter graph the mixed differences of $f$ on ordered coordinate intervals are nonnegative by spin FKG, including at signed background. Subtract the two lower-face functions to obtain $G(u,v)=f(u,v)-f(u,-v_*)-f(-u_*,v)+f(-u_*,-v_*)$. Then $G\ge0$, it increases in each argument, and $G(u_*,v)-G(u,v)$ increases in $v$. The log cross ratio in \eqref{eq:cu-s22-3} is unchanged by this subtraction, and is at most \[
 G(u,v_*)+G(u_*,v')-G(u,v')\le G(u_*,v_*).
\] Swapping $v,v'$ proves the absolute bound with the same constant even for unordered paths.

For the extremal log cross ratio add two ghost spins $\ell,r$ with positive incident couplings $u_*,v_*$. After summing the overlap spins the weight is $e^{c+a\ell+d r+J\ell r}$, with $4J=G(u_*,v_*)$. Add a field $-a$ on $\ell$ and compare its response to $r=+$ versus $r=-$. It is exactly $2\tanh J$. Ding, Song and Sun~\cite[Theorem~1.1]{DSS2023} bounds this by the same response with all background fields, including the compensating field, removed. In the comparator spin symmetry gives $4J_0=2F_0$, proving \eqref{eq:cu-s22-3}. All interactions on the Trotter graph are ferromagnetic; time bonds have strength $\tfrac12\log\coth(g/M)$ and space bonds $K/M$. For prescribed exterior trajectories with finitely many jumps the Riemann approximations converge by bounded convergence under the free single-site path law $\nu_g$, with bounds independent of the paths and mesh; $g=0$ is the constant-path case. This proves \eqref{eq:cu-s22-3} in the continuum. The argument also applies when background and face fields act at the same corners.

For a free transverse direction, $F$ increases with the height and with $K$: with both ghost spins free their correlation is $\tanh(F/2)$, and adding sites and ferromagnetic bonds increases it by GKS. For periodic boundary conditions in the height direction we use only the uniform bound of \Cref{cu-supp-21}, which does not require monotonicity in the height. Also $F(w+1,h)\le F(w,h)$. Indeed condition the first column of the longer rectangle to be a vector of trajectories $x$; the remaining $w$ columns see its incidence field on the left. The ratio of remaining partitions for right signs $+$ versus $-$ increases with this left field by FKG, so it is bounded by the value for the all-plus left column. Integrate against the same positive first-column weight in numerator and denominator.

\subsubsection{Block dynamics and the spatial torus}\label{cu-block-dynamics-and-the-spatial-torus}

As in Appendix~\ref{sec:rod-gap-overview}, write $U,V$ for the two outer strips and $O$ for the overlap separating them. On the torus, $O$ consists of two disjoint strips. Integrating out the trajectories in $O$ gives the joint density of the trajectories in $U,V$ as $a(x)b(y)\prod_i Z_i(x,y)$ relative to the product of the free single-site path laws, where $x,y$ are the collections of trajectories on $U,V$ and only the indicated face fields enter each $Z_i$. Conditioning on the exterior trajectories adds a background field and leaves $U,V$ without direct interactions. By \eqref{eq:cu-s22-3} the absolute log cross ratio is at most $D=2\sum_i F_i$, where $F_i$ are the interface free energies at zero background field in the appropriate shapes.

For completeness, the maximal correlation of the outer strips is at most $\tau=\tanh(D/4)$. Any two conditional laws of one strip given the other have likelihood ratio with essential supremum divided by infimum at most $e^D$. If the bounds are $a\le1\le b$, total variation is at most $(1-a)(b-1)/(b-a)$ by bounding the convex function $t\mapsto(t-1)_+$ on $[a,b]$ by the line through its endpoint values, with value zero in the constant case. Maximizing under $b/a\le e^D$ gives $\tau$. The two conditional-expectation kernels therefore contract oscillation by $\tau$ in each direction. Their composition on the centered functions of one strip is positive self-adjoint, and its $k$th power on each bounded centered function has $L^2$ norm at most $\tau^{2k}$ times its initial oscillation. The spectral theorem and density give operator norm at most $\tau^2$ on that centered space, proving the claim.

On centered functions, let $P_U,P_V$ be conditional expectations onto the functions of the trajectories in $U,V$, respectively. The map sending $f$ to $(P_U f,P_V f)$ has squared norm at most $1+\tau$: its product with its adjoint has identity diagonal and off-diagonal norm at most $\tau$. Thus \[
 \operatorname{Var}(f)\le
 \frac{\mathbb E\operatorname{Var}(f\mid U)+
       \mathbb E\operatorname{Var}(f\mid V)}{1-\tau}.
\] The reciprocal is $(1+e^{D/2})/2\le e^{\sum_i F_i}$. Each of the smaller blocks $U\cup O$ and $O\cup V$ has its conditional Gibbs law, and each site is counted at most twice. For the splits below, Proposition~\ref{prop:wall-cost} bounds $e^{\sum_i F_i}$ by a constant depending only on $g$. This proves Lemma~\ref{lem:traj-blocks}. The inverse gap is therefore at most $2e^{\sum_i F_i}$ times the larger of the two conditional inverse gaps.

On a free rectangle of long side $s\ge16$, take a central overlap $O$ of width $\lfloor s/4\rfloor$ and divide the rest into two outer strips $U,V$ of nearly equal width. If the aspect ratio is at most 2, the aspect ratios of the smaller blocks stay at most 2 and the longest side shrinks by a fixed factor after at most two splits. On a spatial $L\times L$ torus with $L\ge16$ first split the $x$-circle into two arcs $U,V$ alternating with two overlap arcs. Each overlap has width $\lfloor L/4\rfloor$; divide the remaining sites as equally as possible between $U,V$. Both overlaps are spatial cylinders of circumference $L$; the bound on the periodic interface free energy applies directly. The two resulting cylinders have free boundaries in $x$ and periodic boundaries in $y$. Split the $y$-circle the same way next. Now both overlaps are free rectangles and each resulting block is a rectangle with free boundaries in both directions and aspect ratio at most 2. Previously fixed trajectories along the sides induce exactly the signed background permitted in \eqref{eq:cu-s22-3}. We treat small blocks directly.

Let $H(B)$ be the supremum of the inverse trajectory heat-bath gap on a block $B$ over fixed exterior trajectories. The preceding bound gives $H(B)\le 2e^{\sum_i F_i}\max_j H(B_j)$ for the two smaller blocks, by integrating their conditional Poincar\'e inequalities over the trajectories held fixed. By the interface free energy bound in Appendix~\ref{cu-supp-21}, the multiplier is bounded by a fixed constant because each overlap has width comparable to the long side of the original block and height at most a fixed multiple of its width. Of the two initial cyclic splits, only the first has periodic overlaps. On a free rectangle the split long side shrinks to at most $5s/8+1$, so after at most two splits the maximum side has decreased by a fixed factor whenever $s\ge16$. The depth is $O(1+\log L)$. The terminal blocks are the free rectangles of long side less than $16$ and, if $L<16$, the whole torus. On each such block compare with the product of the free single-site path laws tilted by the fixed exterior fields; the internal interaction has absolute action at most $K$ times a bounded number of edges. Minimizing over constants for variance and over functions of the other trajectories for each conditional variance proves the required bounded-density comparison to product tensorization. Hence $H\le C_g(L+2)^{C_g}$. Finally, for a function of time-zero bits, conditioning on all other trajectories refines conditioning on their time-zero bits, so its Dirichlet form for the single-site heat bath dominates its Dirichlet form for the trajectory heat bath. Its variance is unchanged, giving $\lambda_{\rm meas}\ge\lambda_{\mathrm{traj}}$.
This proves Proposition~\ref{prop:rod-gap}.

\section{Comparison with the Gaussian CKG generator}\label{app:cu-quantum}
We prove Theorem~\ref{thm:critical-comparison} by comparing the spectral gap of the Gaussian CKG sampler with that of the trajectory heat bath. For a square with free or periodic boundary conditions at criticality, our target is
\[
 \lambda_L\ge c\left(\frac{\min\{1,\lambda_{\rm traj}\}}{N+2}\right)^C .
\]
Resampling one trajectory can change the spins at times $0$ and $1/2$ in $f_Y$. We first bound the effect of the exterior on their conditional distribution. We then estimate the cost of each endpoint flip in terms of the CKG energy.

\subsection{Exponential decay on the half-time interval}\label{cu-supp-23}

Fix $g>0$, $K_*=K_*(g,2)$ and $T=1/2$. We compare $[0,T]$ with the full time circle.

For an independent uniform sign $\sigma(0)$ and a Poisson process $N$ of rate $g$, set
\[
 \nu_{g,T}=\operatorname{Law}\big((\sigma(0)(-1)^{N(t)})_{0\le t\le T}\big).
\]
On a finite graph with free spatial boundary conditions the trajectory measure is
\[
 \frac1Z\exp\!\left(K_*\sum_{\langle ij\rangle}
           \int_0^T\sigma_i(t)\sigma_j(t)\,dt\right)\prod_i\nu_{g,T}(d\sigma_i).
\]

\begin{lemma}[Spatial correlations on the half-time interval]\label{lem:cu-interval-decay}
On the interval $[0,T]$ at $K_*$, allow piecewise constant longitudinal fields of either sign, arbitrary fields at individual space--time points and any consistent choice of fixed spins, including at the endpoints. For any remaining spins,
\[
 0\le \operatorname{Cov}(\sigma_x(t),\sigma_y(u))
 \le C e^{-c |x-y|_\infty},\qquad 0\le t,u\le T.
\]
Sites may be deleted or their trajectories fixed. The constants are uniform in the graph, the times, the fields and the prescribed spins, and may be chosen uniformly on compact subsets of the critical curve with $0<g<\infty$.
\end{lemma}

\subsubsection{Connections through the complementary interval}\label{cu-endpoint-enhancement-is-available-from-the-unused-interval}
We first work at zero longitudinal field. For space--time points $a,b$ on $[0,T]$, write $C_{K,\zeta}(a,b)$ for the correlation with spatial coupling $K$ and the additional interaction
\[
 \zeta\sum_{\langle xy\rangle}\big(\sigma_x(0)\sigma_y(0)+\sigma_x(T)\sigma_y(T)\big).
\]
Open paths through the other half of the time circle can connect neighboring sites at both endpoints.

\begin{lemma}[Comparison with the time circle]\label{lem:cu-endpoint-comparison}
There is $\zeta_0>0$, depending only on $g$, such that for all $K\in[K_*/2,K_*]$ and all $a,b$ on the interval,
\[
 C_{K,\zeta_0}(a,b)\le\langle\sigma_a\sigma_b\rangle_{\mathrm{circle},K}
\]
on the same finite graph with free spatial boundary conditions.
\end{lemma}

\begin{proof}
We couple the FK configurations so that every extra endpoint bond is realized by an open path through the complementary interval.

Take a time mesh with $l=1/(8\Delta)$ an integer. Use the intervals of length $1/8$ immediately before $0$ and after $T$ on the time circle. Conditional on the bonds inside $[0,T]$,
\[
 \tanh J_e\le\Pr(e\text{ open}\mid\text{other bonds})\le1-e^{-2J_e},
 \qquad \tanh J_t=e^{-2g\Delta},\quad J_{\rm space}=K\Delta.
\]
By sequential exposure the exterior contains independent open bonds with probabilities $\tanh J_e$.

In this independent configuration we need all $l$ temporal bonds at $x$ to be open and at least one bridge on $e$ among the $l-1$ interior slices. These events use disjoint bonds and have probabilities
\[
 p_1=e^{-2g\Delta l}=e^{-g/4},\qquad
 1-(1-\tanh(K\Delta))^{l-1}\ge p_2 .
\]
Fix $0<p_2<1-e^{-K_*/16}$. For small $\Delta$, keep each edge having a bridge independently with probability $p_2/[1-(1-\tanh(K\Delta))^{l-1}]$. Set $B_e=1$ if we keep $e$ and $B_e=0$ otherwise.

At $x$ represent the indicator that all $l$ temporal bonds are open as the maximum of four independent Bernoulli$(q)$ variables. Assign a different $I_{x,e}$ to each incident edge. Choose
\[
 1-(1-q)^4=p_1,\qquad 1-e^{-2\zeta_0}\le p_2q^2.
\]
For $e=xy$ the products $I_{x,e}I_{y,e}B_e$ are independent across edges and endpoints, with
\[
 \Pr(I_{x,e}I_{y,e}B_e=1)=q^2p_2\ge 1-e^{-2\zeta_0}.
\]
This dominates the conditional opening probability of each added bond. Couple the two updates so that each open bond at $0$ or $T$ has an exterior connection.

When resampling $[0,T]$, FK monotonicity preserves inclusion of connections. Strict positivity gives convergence to the two FK measures, hence
\[
 \Pr_{\mathrm{interval},K,\zeta_0}(a\leftrightarrow b)
 \le \Pr_{\mathrm{circle},K}(a\leftrightarrow b).
\]
The FK correlation identity and $\Delta\to0$ give the claim.
\end{proof}

\subsubsection{Comparing the spatial and endpoint couplings}\label{cu-one-spatial-derivative-is-controlled-by-the-sum-of-the-two-endpoint-derivatives}
To reduce $K$ while keeping the correlation from decreasing, we compare its derivatives in the two couplings. We use the enhancement method of Aizenman and Grimmett~\cite{AG1991}.

\begin{lemma}[Derivative comparison]\label{lem:cu-endpoint-derivative}

For $K\in[K_*/2,K_*]$ and $0\le\zeta\le\zeta_0$, there is a constant $C_0$ independent of the finite spatial graph and $a,b$ such that
\[
 \partial_K C_{K,\zeta}(a,b)\le C_0\,\partial_\zeta C_{K,\zeta}(a,b).
\]
\end{lemma}

\begin{proof}
For each edge $e=xy$ write $D_e(t)=\operatorname{Cov}(\sigma_a\sigma_b,\sigma_x(t)\sigma_y(t))$. Differentiating the two interaction terms gives
\[
 \partial_K C_{K,\zeta}=\sum_e\int_0^T D_e(t)\,dt,\qquad
 \partial_\zeta C_{K,\zeta}=\sum_e\big(D_e(0)+D_e(T)\big).
\]
Fix $e$ and write $D(t)=D_e(t)$. We need
\[
 D(t)\le C[D(0)+D(T)] .
\]

Take two independent copies $\sigma,\tau$ and write $c_i(t)=\sigma_i(t)\tau_i(t)$. Without interactions, $c_i$ flips at rate $2g$. Either copy is equally likely to cause each flip. Given $c$, the signs of $\sigma_i$ on successive intervals of constant $c_i$ are independent and uniform.

Only sites with equal values of $c$ interact, since
\[
 \sigma_i\sigma_j+\tau_i\tau_j
  =(1+c_i c_j)\sigma_i\sigma_j
  =2\one_{\{c_i=c_j\}}\sigma_i\sigma_j .
\]
Conditional on $c$, the FK representation joins intervals with equal values of $c$ by bridges of rate $4K$ and endpoint bonds of probability $1-e^{-4\zeta}$. Each cluster has weight two.

By independence of the two copies,
\[
 D(t)=\tfrac12\EE\big[(\sigma_a\sigma_b-\tau_a\tau_b)
   (\sigma_x(t)\sigma_y(t)-\tau_x(t)\tau_y(t))\big].
\]
Write $x_t=(x,t)$ and $y_t=(y,t)$. Since $\sigma_a\sigma_b-\tau_a\tau_b=(1-c_ac_b)\sigma_a\sigma_b$, averaging the FK cluster signs gives
\[
 \begin{aligned}
 D(t)&=2\Pr(E_t),\\
 E_t&=\{c_a\ne c_b,\ c_{x_t}\ne c_{y_t}\}\\
 &\quad{}\cap\bigl(\{a\leftrightarrow x_t,\ b\leftrightarrow y_t\}
              \cup\{a\leftrightarrow y_t,\ b\leftrightarrow x_t\}\bigr).
 \end{aligned}
\]
Each FK cluster has constant $c$. With $c_a\ne c_b$ and $c_{x_t}\ne c_{y_t}$, the expectation of the product of the four spins vanishes unless the two points of each sign of $c$ are connected.

\smallskip\noindent\emph{Conditioning outside $x,y$.}
Let $\Pr_{\rm out}$ condition on $c$ and the FK graph outside both lines, excluding incident bonds. Under $\Pr_{\rm ref}$, the initial signs are independent and uniform, and flip independently at rate $2g$. Sample incident bonds independently between equal signs.

For $N$ such bonds,
\[
 e^{-C}2^{-N}\le
 \frac{d\Pr_{\rm out}}{d\Pr_{\rm ref}}\le e^C .
\]
Isolated intervals cancel in $2^{\#\text{clusters}-\#\text{intervals}}$. Each merger contributes $1/2$. The interaction is bounded and $\Pr_{\rm ref}(N=0)$ is bounded below.

For $a$ outside the two lines, let $C_a$ be its exterior FK cluster. A path from $a$ enters line $i\in\{x,y\}$ along an edge from $C_a$. Count these choices by
\[
 m_a(i,du)=\sum_{\substack{z\sim i\\z\notin\{x,y\}}}
           \one_{\{(z,u)\in C_a\}}
 \bigl(K\,du+\zeta\,\delta_0(du)+\zeta\,\delta_T(du)\bigr).
\]
If $a$ already lies on one of the lines, put $m_a=\delta_a$. Define $m_b$ in the same way. If the exterior fixes $c_a=c_b$, then $\Pr_{\rm out}(E_t)=0$. Otherwise we consider the choices with $c_a=-c_b$.

\smallskip\noindent\emph{Comparison with the two endpoints.}
For the two entry points $(i,u)$ and $(j,v)$, set
\[
 \varpi=\one_{\{i\ne j\}}+\one_{\{i=j\}}|u-v| .
\]
For $i=j$ the sign must change between $u$ and $v$, with probability at most $2g|u-v|$ under $\Pr_{\rm ref}$.

If both points are exterior, their clusters have opposite signs and enter along distinct edges. Under $\Pr_{\rm ref}$ the bridge intensity is $4K$ and each endpoint bond opens with probability $1-e^{-4\zeta}\le4\zeta$. Summing over the possible entries gives
\[
 \Pr_{\rm out}(E_t)\le C\int\varpi\,dm_a\,dm_b .
\]

For the lower bound allow only the specified entries and at most one bridge between $x$ and $y$. For $i\ne j$ keep the signs constant and opposite.

For $i=j$ assume $u<v$ and write $c_u=c_i(u)$, $c_v=c_i(v)$. Change $c_i$ once and keep the other sign constant.
\[
 \begin{array}{c|c|c|c|c}
 \text{case}&\text{time of sign change}&\text{sign on other line}&\text{bridge time}&\text{endpoint}\\ \hline
 v\le3T/4 &(u,v)&c_v&(v,T)&0\\
 v>3T/4,\ u\ge T/4 &(u,v)&c_u&(0,u)&T\\
 v>3T/4,\ u<T/4 &(T/4,T/2)&c_v&(T/2,3T/4)&0
 \end{array}
\]
Interchange the entries if $v<u$. For $i=j$ and $u=v$ we have $\varpi=0$. The interval $I$ for the sign change has length at least $(v-u)/4$ and the bridge interval $J$ has length at least $T/4$. Thus
\[
 \Pr_{\rm ref}(\text{exactly one change, in }I)
 =2g|I|e^{-2gT}\ge c|u-v|,\qquad 4K|J|\ge K_*T/2 .
\]
Since $1-e^{-4\zeta}\asymp\zeta$, the two entry points have weight at least $c\,dm_a\,dm_b$. The probability of no further bridges or endpoint bonds is bounded below. The configuration determines the two entries, and $N\le3$. Hence
\[
 \Pr_{\rm out}(E_0)+\Pr_{\rm out}(E_T)
 \ge c\int\varpi\,dm_a\,dm_b\ge c'\Pr_{\rm out}(E_t).
\]
Averaging over the exterior, integrating and summing over edges gives
\[
 \partial_K C_{K,\zeta}\le (T/c')\sum_e[D_e(0)+D_e(T)]
 =(T/c')\,\partial_\zeta C_{K,\zeta}.
\]
\end{proof}

\subsubsection{Exponential decay in a longitudinal field}\label{cu-strict-donor-and-arbitrary-fields}

\begin{proof}[Proof of Lemma~\ref{lem:cu-interval-decay}]
Choose $\delta>0$ so that $\delta\le K_*/2$ and $C_0\delta\le\zeta_0$. For $0\le u\le\delta$, Lemma~\ref{lem:cu-endpoint-derivative} gives
\[
 \frac{d}{du}C_{K_*-u,C_0u}(a,b)
 =\big(-\partial_K+C_0\partial_\zeta\big)C_{K_*-u,C_0u}(a,b)\ge0.
\]
Monotonicity in the endpoint couplings and Lemma~\ref{lem:cu-endpoint-comparison} now give
\[
 \langle\sigma_a\sigma_b\rangle_{\mathrm{half},K_*}
 = C_{K_*,0}(a,b)\le C_{K_*-\delta,\zeta_0}(a,b)
 \le\langle\sigma_a\sigma_b\rangle_{\mathrm{circle},K_*-\delta}.
\]
Enlarge the spatial graph to the infinite lattice. At $K_*-\delta$, Bj\"ornberg and Grimmett~\cite[Theorems~6.2 and~6.6]{BG2009} give exponential decay at equal times after rescaling to death rate one, circle length $g$ and spatial parameter $2(K_*-\delta)/g$. GKS gives
\[
 \langle\sigma_x(t)\sigma_y(u)\rangle
 \le\frac{\langle\sigma_x(t)\sigma_y(t)\rangle}
          {\langle\sigma_y(u)\sigma_y(t)\rangle}
 \le C_g e^{-c_g|x-y|_\infty},
\]
since the denominator is bounded below by its free single-site value.

For large $r$ the Simon--Lieb boundary sum is $O(re^{-c_gr})<1$. Continuity and a finite cover give uniform decay on compact subsets of the critical curve.

On each ferromagnetic mesh, FKG and Ding, Song and Sun~\cite[Corollary~1.3]{DSS2023} give, for any signed field $H$,
\[
 0\le\operatorname{Cov}_H(\sigma_a,\sigma_b)
 \le\langle\sigma_a\sigma_b\rangle_{H=0}.
\]
Include each prescribed time in the mesh and send the field there to $+\infty$ or $-\infty$ to fix the spin. Fixing an entire trajectory induces fields on its neighbors. Deleting bonds decreases the zero-field bound. The estimate passes to the limit uniformly in the prescribed trajectories.
\end{proof}

We use the estimate only for fixed $0<g<\infty$. At $g=0$ the model on the interval reduces to a classical Ising model with coupling $K_*(0)/2$, but a spin cannot have different endpoints. The probability of opening an entire time line tends to zero as $g\to\infty$.

\subsection{The CKG spectral gap from the trajectory heat-bath gap}\label{cu-supp-25}

Fix a square with free or periodic boundary conditions as in Theorem~\ref{thm:critical-comparison}. Recall $S=\sqrt\sigma$, $y=\omega(1/2)$, $z=\omega(0)$ and $f_Y(\omega)=Y_{yz}/S_{yz}$ from Appendix~\ref{sec:rod-gap-comparison}. For $Y\ge0$ with $\|Y\|_2=1$, write $q(Y)=\langle Y|\mathsf G|Y\rangle$. The trajectory Poincar\'e inequality~\eqref{eq:traj-gap-definition} gives
\[
 \lambda_{\rm traj}\big(1-|\langle S,Y\rangle_{\rm HS}|^2\big)
 \le \sum_i\EE\Var(f_Y\mid\omega_{-i}).
\]
Our task is to prove Lemma~\ref{lem:one-update} for each term on the right. Fix a site $i$. Flipping $y_i$ at time $1/2$ gives the difference
\[
 S_{y^i z}\big(f_Y(y^i,z)-f_Y(y,z)\big)
 = Y_{y^i z}-\frac{S_{y^i z}}{S_{yz}}Y_{yz}.
\]
Inside a square around $i$ we approximate $Y$ by a matrix for which we can condition on the exterior trajectories. The CKG energy bounds the approximation error. Lemma~\ref{lem:cu-interval-decay} controls how much the ratio of conditional weights can vary with the exterior.

\subsubsection{Bounding single-site commutators by the CKG energy}\label{cu-theorem-and-conventions}
To make the replacement locally, we work with $R=(Y^2)^{1/p}$ for a sufficiently large even integer $p$. Indeed, for $Y=S$ we have $R e^{Q/p}\propto I$. For a single-site Pauli matrix $A$, the quantity we need to bound is
\[
 [A,Re^{Q/p}]e^{-Q/p}=AR-R(e^{Q/p}Ae^{-Q/p}).
\]
Keeping $e^{-Q/p}$ on the right lets us estimate this expression directly from the CKG energy. Both Lemmas~\ref{lem:cu-root} and~\ref{lem:cu-replacement} hold at any fixed $K\ge0$ and $g>0$.

Let $\alpha=(x,a)$ label a site and a Pauli matrix $A_\alpha=S_{x,a}$. Write $D=\ad_Q$, $\tau_v=e^{ivD}$ and $J_\alpha(w)=J_{x,a}(w)$ in the notation of Appendix~\ref{sec:setup-parent}. By Lemma~\ref{lem:gradient}\ref{it:grad-sum} and~\eqref{eq:gradient}, $q(Y)=\sum_\alpha q_\alpha(Y)$ with
\begin{equation}
 q_\alpha(Y)=\int_{\mathbb R^2}\!
 \|(\tau_v J_\alpha(w))Y-Y(e^{D/2}\tau_vJ_\alpha(w))\|_2^2\,d\mu(v,w).
 \label{eq:cu-s25-2}
\end{equation}

\begin{lemma}[CKG energy and single-site commutators]\label{lem:cu-root}
There exists $p_0(K,g)$ such that the following holds for every even integer $p\ge p_0(K,g)$. Put $s=1/p$. For every $Y\ge0$ with $\|Y\|_2=1$, the matrix $R=(Y^2)^s$ satisfies
\begin{equation}
 \sum_\alpha\|A_\alpha R-R(e^{sD}A_\alpha)\|_p^p\le C_{K,g,p}\,q(Y). \label{eq:cu-s25-3}
\end{equation}
\end{lemma}

\begin{proof}
We first apply interpolation to averages of the jump operators in~\eqref{eq:cu-s25-2}, then recover the single-site Pauli matrices.

Put $\rho=Y^2$, so $\|R\|_p=1$ and $R^{p/2}=Y$. Each interaction in $D^k A$ meets the preceding support. For bounded initial support this gives at most $C^k k!$ terms, even after deleting bonds. Choose $p_0$ so $Cs<1/2$. Then
\[
 \|D^kA\|\le C^k k!\|A\|,\qquad
 \|e^{\pm sD}A\|\le\|A\|\sum_{k\ge0}(Cs)^k\le 2\|A\|.
\]

Choose smooth compactly supported nonnegative even functions $b,\psi$ with $b(0)>0,\int\psi=1$. For a large fixed $U$, let \[
 L_\alpha=\ell_U(D)A_\alpha=c_U\int b(w/U)\,U\psi(Ur)\tau_rJ_\alpha(w)\,dw\,dr,
 \qquad \ell_U(0)=1 .
\]
Write $\ell_U(x)=\int k(t)e^{itx}dt$. Its kernel is the convolution of a bounded multiple of $e^{-t^2}U\widehat b(Ut)$ with $U\psi(Ut)$. Hence
\[
 \int |k(t)| e^{\pi|t|}(1+U|t|)\,dt\le C .
\]
Since $\ell_U(0)=1$, the multiplier $h_U(x)=(1-\ell_U(x))/x$ satisfies
\[
 h_U(x)=-i\int k(t)\int_0^t e^{ivx}\,dv\,dt,\qquad
 \int|\widehat h_U(v)|e^{\pi|v|}\,dv
 \le\int |t\,k(t)| e^{\pi|t|}\,dt\le C/U .
\]

Set $B=e^{sD}L_\alpha$, $H_1(u)=Y\tau_u B-e^{-D/2}\tau_u B\,Y$. We claim that
\[
 \|H_1(u)\|_2+\|H_1'(u)\|_2\le C_U e^{\pi|u|}\sqrt{q_\alpha(Y)}.
\] Indeed $-H_1(u)$ is the difference in~\eqref{eq:cu-s25-2} for the operator $e^{(s-1/2)D}\tau_u L_\alpha$. Completing the square in the Gaussian defining the jump operator gives
\[
 e^{aD}J_\alpha(w)=e^{aw+a^2}J_\alpha(w+2a),\qquad a=s-1/2.
\]
Substitute this identity into the integral for $L_\alpha$ and change variables to $v=u+r$ and the shifted frequency $w$. For $\alpha=(x,a')$ this gives
\[
 -H_1(u)=\int\chi_u(v,w)\mathcal B_{x,a'}(v,w)[Y]\,dv\,dw ,
\]
where
\[
 \chi_u(v,w)=c_U b((w-2a)/U)U\psi(U(v-u)) e^{aw-a^2}.
\]
For $j=0,1$ the support of $\partial_u^j\chi_u$ satisfies $|w|\le C_U$ and $|v-u|\le C_U$. Thus Cauchy--Schwarz and~\eqref{eq:gradient} give
\[
 \|H_1^{(j)}(u)\|_2^2
 \le q_\alpha(Y)\int |\partial_u^j\chi_u(v,w)|^2
                  \frac{\cosh(2\pi v)}{\gamma(w)}\,dv\,dw
 \le C_U e^{2\pi|u|}q_\alpha(Y).
\]
The same Gaussian shift with exponent $s$ gives $\|B\|\le C_U$.

For $\rho>0$ apply the three-lines theorem for Schatten norms to $e^{z^2}F(z)$, where
\[
 F(z)=\rho^z B-(e^{-zD}B)\rho^z,\qquad
 0\le\Re z\le1/2,\qquad \|F(it)\|\le2\|B\|.
\]
In an eigenbasis of $\rho$ with eigenvalues $r_a$, put $y=\log(r_a/r_b)$ for entry $(a,b)$, and decompose $B=\sum_\omega B_\omega$ with $DB_\omega=\omega B_\omega$. At $z=1/2+it$,
\[
 F(z)_{ab}=r_a^{it}\sum_\omega g_t(\omega+y)
            \big(YB_\omega-e^{-\omega/2}B_\omega Y\big)_{ab},
\]
where
\[
 g_t(x)=\frac{1-e^{-(1/2+it)x}}{1-e^{-x/2}}
 =l(x)+e^{-itx}l(-x)+\frac{1-e^{-itx}}{\sinh(x/2)},\qquad l(x)=\frac1{1+e^{-x/2}} .
\]
At zero take the continuous extension. For the first term use
\[
 l(y+\omega)=l(y)+\int\widehat{l'}(u)e^{iuy}
                       \frac{e^{iu\omega}-1}{iu}\,du .
\]
The sum over $\omega$ replaces $e^{iu\omega}-1$ by the difference $H_1(u)-H_1(0)$ in the matrix expression. The factors $e^{iuy}$ act by conjugation with $\rho^{iu}$ and preserve the Hilbert--Schmidt norm. The derivative bound and a contour shift by $\pm3\pi i/2$ give
\[
 \|H_1(u)-H_1(0)\|_2\le C_U\min(|u|,1)e^{\pi|u|}\sqrt{q_\alpha(Y)},
 \qquad |\widehat{l'}(u)|\le Ce^{-3\pi|u|/2}.
\]
For the second term translate $H_1$ by $-t$. For the last term the same contour shifts give a Fourier bound $Ce^{C|t|-3\pi|u|/2}$. Integrating yields
\[
 \|F(1/2+it)\|_2\le C_U e^{C|t|}\sqrt{q_\alpha(Y)} .
\]

Replacing $B$ by $\tau_vB$ multiplies the bound on $\Re z=1/2$ by $e^{\pi|v|}$. The factor $e^{z^2}$ controls the growth in $t$. Interpolation with parameter $2s$ gives
\[
 \|(\tau_v L_\alpha)R-R(e^{sD}\tau_v L_\alpha)\|_p
 \le C_{U,p}\big(e^{\pi|v|}\sqrt{q_\alpha(Y)}\big)^{2s}.
\]
Thus $d(L_\alpha)\le C_{U,p}q_\alpha(Y)^s$ for
\[
 d(A)=\sup_v e^{-2\pi s |v|}\|(\tau_v A)R-R(e^{sD}\tau_v A)\|_p .
\] For singular $\rho$ take the limit at each fixed $v$ by continuity.

It remains to recover the Pauli matrices. The product rule gives $d(AB)\le\|A\|d(B)+d(A)\|e^{sD}B\|$, and the Fourier bound on $h_U$ gives $d(h_U(D)A)\le(C/U)d(A)$. Since $1=\ell_U(x)+xh_U(x)$,
\[
 A_\alpha=L_\alpha+h_U(D)[Q,A_\alpha].
\]
Each commutator is a bounded linear combination of products of neighboring Pauli matrices of bounded length. Thus
\[
 d(A_\alpha)\le C_{U,p}q_\alpha(Y)^s+\sum_{\alpha'}a_{\alpha\alpha'}d(A_{\alpha'}),
\]
where the nonnegative matrix $(a_{\alpha\alpha'})$ has row and column sums at most $C_p/U$ by bounded degree. Choose $U$ so that its $\ell^p$ operator norm is at most $1/2$. Taking the $\ell^p$ norm and using $sp=1$ gives
\[
 \sum_\alpha d(A_\alpha)^p\le (2C_{U,p})^p\sum_\alpha q_\alpha(Y).
\]
Taking $v=0$ in the definition of $d$ proves~\eqref{eq:cu-s25-3}.
\end{proof}

\subsubsection{Approximating $R$ inside a square}\label{cu-erasing-the-inside-of-a-square-at-perimeter-cost}

We seek $R'$ such that $R'e^{sQ}$ acts only outside a square $D_0$ of radius $r$. At a free boundary intersect the square with the lattice. We also allow $D_0=\Lambda_L$ with $r=L$.

Put $E=D_0^c$ and delete the bonds between $D_0$ and $E$. For the resulting Hamiltonian and the Gibbs state on $D_0$ write
\[
 Q^0=Q_{D_0}+Q_E,\qquad \theta=e^{-Q_{D_0}}/Z_{D_0},\qquad W=e^{sQ}e^{-sQ^0}.
\]

\begin{lemma}[Approximation of $R$ inside a square]\label{lem:cu-replacement}
For $p,s,R,Y$ as in Lemma~\ref{lem:cu-root}, there is a matrix $T_E$ on $E$ such that
\begin{equation}
 R'=(\theta^s\otimes T_E)W^{-1},\qquad
 \|R-R'\|_p\le e^{C(r+1)} q(Y)^s,\qquad \|R'\|_p\le e^{C(r+1)} . \label{eq:cu-s25-4}
\end{equation}
The constant depends only on $K,g,p$. In particular $R'e^{sQ}= Z_{D_0}^{-s} I_{D_0}\otimes T_E e^{sQ_E}$.
\end{lemma}

\begin{proof}
We remove the dependence on the sites of $D_0$ one at a time. The order matters because each intermediate cut contributes to the cost. For $W(t)=e^{tQ}e^{-tQ^0}$,
\[
 W'(t)W(t)^{-1}=e^{tQ}(Q-Q^0)e^{-tQ}.
\]
Only $O(r+1)$ bonds meet the cut. For $0\le t\le s$ the short-time bound of Lemma~\ref{lem:cu-root} gives
\[
 \|W^{\pm1}\|\le\exp\!\left(\int_0^s\|e^{tQ}(Q-Q^0)e^{-tQ}\|\,dt\right)
 \le e^{C(r+1)} .
\]
The estimate also holds across any internal cut of $O(r+1)$ bonds. For powers of normalized Gibbs states use $|\log Z_Q-\log Z_{Q^0}|\le\|Q-Q^0\|$.

Set $F=RW(\theta^{-s}\otimes I)$ and use the norm $\|F\|_*=\|F(\theta^s\otimes I)\|_p$. For a Pauli matrix supported inside $D_0$, the choice of $W$ gives
\[
 [A_\alpha,F](\theta^s\otimes I)
 =(A_\alpha R-R(e^{sD}A_\alpha))W .
\]
Hence Lemma~\ref{lem:cu-root} bounds $\|[A_\alpha,F]\|_*$ by $e^{C(r+1)}q(Y)^s$.

Order the sites row by row so that at every step only $O(r+1)$ bonds join the sites $P$ already processed to the rest of $D_0$. Average over $P$ using the marginal $\theta_P$ of $\theta$,
\[
 T_P F=I_P\otimes\Tr_P[(\theta_P\otimes I)F].
\]
Cut the bonds from $P$ to $C=D_0\setminus P$. The resulting product Gibbs state $\nu=\nu_P\otimes\nu_C$ satisfies
\[
 \|\nu^{-s}\theta^s\|,\ \|\theta^{-s}\nu^s\|\le e^{C(r+1)} .
\]
To bound $\|(T_P F)\nu^s\|_p$, pair the partial trace with a matrix $Z$ on the complement of $P$. Omitting identity factors gives
\[
 \Tr\bigl(Z^*\Tr_P(\theta_P F)\nu_C^s\bigr)
 =\Tr\bigl[(\nu_P^{-s}\theta_P\otimes Z^*)F\nu^s\bigr].
\]
Since $\|\nu_P^s\|_p=1$, duality bounds $\|(T_PF)\nu^s\|_p$ by $\|\nu_P^{-s}\theta_P\|_{p'}\|F\nu^s\|_p$, with $1/p'=1-s$. Testing the first factor against $Z_P$ with $\|Z_P\|_p=1$ amounts to testing $\nu^{-s}\theta$ against $Z_P\otimes\nu_C^s$. Thus
\[
 \|\nu_P^{-s}\theta_P\|_{p'}\le\|\nu^{-s}\theta\|_{p'}
 \le \|\nu^{-s}\theta^s\|\|\theta^{1-s}\|_{p'}\le e^{C(r+1)}.
\]

For the next site $i$, let $\mathcal E_i$ average conjugation by the identity and the three Pauli matrices there. Marginal consistency gives $T_{P\cup\{i\}}\mathcal E_i=T_P\mathcal E_i$, hence
\[
 (T_{P\cup\{i\}}-T_P)F=(T_{P\cup\{i\}}-T_P)(F-\mathcal E_i F).
\]
Changing the weight back gives $\|T_P\|_{*\to *}\le e^{C(r+1)}$. Since $F-A_\alpha FA_\alpha=-[A_\alpha,F]A_\alpha$ and $\|\theta^{-s}A_\alpha\theta^s\|\le C$,
\[
 \|F-\mathcal E_iF\|_*
 \le\tfrac14\sum_{\alpha=(i,a)}\|[A_\alpha,F]\|_*\,\|\theta^{-s}A_\alpha\theta^s\|
 \le e^{C(r+1)}q(Y)^s.
\]
Put $I_{D_0}\otimes T_E=T_{D_0}F$. Summing over the sites in this order gives
\[
 \begin{aligned}
 \|R-R'\|_p&\le\|W^{-1}\|\sum_{P,i}\|(T_{P\cup\{i\}}-T_P)F\|_*
 \le C(r+1)^2e^{C(r+1)}q(Y)^s,\\
 \|R'\|_p&\le\|W^{-1}\|\|T_{D_0}\|_{*\to *}\|RW\|_p\le e^{C'(r+1)} .
 \end{aligned}
\]
Absorbing the polynomial factor proves~\eqref{eq:cu-s25-4}.
\end{proof}

\subsubsection{Conditioning on the exterior trajectories}\label{cu-a-consistent-signed-path-functional-and-its-exact-interior-replacement}

Divide $[0,T]$ into $m=p/2$ intervals of length $s$. Then $Y=R^m$ and $ms=T=1/2$. For $R'$ the interior spins agree at consecutive endpoints.

Let $U_B(d\eta)$ collect the contributions to $e^{-sQ}$ from trajectories in $d\eta$ on $B$, with initial column and final row. For successive trajectories $\eta_j$, put
\[
 J_B(d\eta)=e^{sQ}U_B(d\eta),\qquad
 \mathcal M_B^R(d\eta)=R J_B(d\eta_m)\cdots R J_B(d\eta_1).
\]
Then
\[
 \int J_B=I,\qquad \int\mathcal M_B^R=R^m=Y,\qquad
 \int_{\eta_{B\setminus A}}\mathcal M_B^R=\mathcal M_A^R\quad(A\subseteq B).
\]
For general $R$, the spin configurations on either side of an interval boundary need not agree. For a bounded function $f$ of the trajectories and both endpoint configurations, define
\[
 (\mathcal M_B^R[f])_{yz}=\int f(y,z;\eta)\,(\mathcal M_B^R(d\eta))_{yz},\qquad
 V(B)=\sup_{|f|\le1}\|\mathcal M_B^R[f]\|_2.
\]
The entries of $\mathcal M_B^R(d\eta)$ can be complex, so $|f|\le1$ alone does not imply $V(B)\le1$. Lemma~\ref{lem:cu-mesh} in Appendix~\ref{cu-supp-26} verifies the conditioning step by finite sums before taking the time mesh to zero.

\begin{lemma}[Bounds on $\mathcal M_B^R$ and the error in replacing $R$ by $R^\prime$]\label{lem:cu-variation}
For $R$ as in Lemma~\ref{lem:cu-root} and any spatial sets $A\subseteq B$,
\begin{equation}
 V(\varnothing)=1,\qquad V(B)\le e^{C_1|B|},\qquad V(A)\le V(B)\quad(A\subset B). \label{eq:cu-s25-5}
\end{equation}
If $R'$ is the matrix supplied by Lemma~\ref{lem:cu-replacement} for a square of radius $r$, then for every $|f|\le1$,
\begin{equation}
 \|\mathcal M_B^R[f]-\mathcal M_B^{R'}[f]\|_2
 \le e^{C(r+1+|B|)} q(Y)^s. \label{eq:cu-s25-6}
\end{equation}
\end{lemma}

\begin{proof}
For a prescribed trajectory $\eta$ on $B$, let $U_\eta(t)$ denote the evolution on $\bar B$ with Hamiltonian $Q_{\bar B}+H_\eta(t)$. Only edges crossing the cut contribute to $H_\eta(t)$. For $W_\eta(t)=e^{tQ_{\bar B}}U_\eta(t)$,
\[
 W_\eta'(t)=-e^{tQ_{\bar B}}H_\eta(t)e^{-tQ_{\bar B}} W_\eta(t),\qquad
 \|W_\eta(s)\|\le\exp\!\int_0^s C|B|\,dt .
\]
Here we used the short-time bound of Lemma~\ref{lem:cu-root}. Deleting all terms meeting $B$ also gives $\|e^{sQ}e^{-sQ_{\bar B}}\|\le e^{C|B|}$. The matrix units on $B$ have norm one. Summing the weights of the independent spin flips and bounding the interaction within $B$ gives
\[
 \int\|J_B(d\eta)\|\le
 2^{|B|} e^{sg|B|+Cs|B|}\|e^{sQ}e^{-sQ_{\bar B}}\|
 \sup_\eta\|W_\eta(s)\|\le e^{C'|B|}.
\]
Entrywise multiplication by $|f|\le1$ contracts the Hilbert--Schmidt norm. Since $m/p=1/2$, H\"older's inequality for Schatten norms gives
\[
 V(B)\le\left(\|R\|_p\int\|J_B(d\eta)\|\right)^m\le e^{C_1|B|}.
\]
Marginalization gives $V(A)\le V(B)$ and $V(\varnothing)=\|Y\|_2=1$. Replacing one factor at a time gives
\[
 \|\mathcal M_B^R[f]-\mathcal M_B^{R'}[f]\|_2
 \le m e^{Cm|B|}\max\{\|R\|_p,\|R'\|_p\}^{m-1}\|R-R'\|_p.
\]
Substituting~\eqref{eq:cu-s25-4} gives~\eqref{eq:cu-s25-6}.
\end{proof}

For $A\subset D_0$ let $B\subseteq E$ contain all exterior neighbors of $D_0$. Given the trajectories $\eta_B$, the bonds crossing the cut contribute the field
\[
 K\int_0^T\!\sum_{\substack{\langle xy\rangle\\x\in D_0,\ y\in B}}
           \sigma_x(t)\eta_y(t)\,dt .
\]
Write $dW_{\eta_B}^{y,z}$ for the positive weight of the trajectories inside $D_0$ with this field and endpoints $z_{D_0},y_{D_0}$. Given $\eta_B,y,z$, the conditional expectation of $f$ is
\[
 \mathcal K f(y,z;\eta_B)
   =\frac{\int f(y,z;\omega_A)\,dW_{\eta_B}^{y,z}(\omega)}
          {\int dW_{\eta_B}^{y,z}(\omega)} .
\]

\begin{lemma}[Replacement by a conditional expectation]\label{lem:cu-conditioning}
For these sets and every $|f|\le1$,
\[
 \mathcal M_A^{R'}[f]=\mathcal M_B^{R'}[\mathcal K f].
\]
For the original matrix $R$, the error satisfies
\begin{equation}
 \|\mathcal M_A^R[f]-\mathcal M_B^R[\mathcal K f]\|_2
 \le e^{C(r+1+|A|+|B|)}q(Y)^s. \label{eq:cu-s25-7}
\end{equation}
\end{lemma}

\begin{proof}
Write both sides as integrals over the trajectories on $A\cup B$. In each segment Lemma~\ref{lem:cu-replacement} gives
\[
 R' J_{A\cup B}(d\eta)
 =Z_{D_0}^{-s}(I_{D_0}\otimes T_E e^{sQ_E})\,U_{A\cup B}(d\eta).
\]
The factor $I_{D_0}$ forces the interior spins to agree where consecutive intervals meet. All remaining factors at fixed $y,z,\eta_B$ give an exterior coefficient $dC_{yz}(\eta_B)$. Thus
\[
 \begin{aligned}
 (\mathcal M_A^{R'}[f])_{yz}
 &=\int dC_{yz}(\eta_B)\int f(y,z;\omega_A)\,dW_{\eta_B}^{y,z}(\omega)\\
 &=\int dC_{yz}(\eta_B)\Big(\int dW_{\eta_B}^{y,z}\Big)\mathcal K f(y,z;\eta_B)
 =(\mathcal M_B^{R'}[\mathcal K f])_{yz}.
 \end{aligned}
\]
The denominator is the positive total weight $\int dW_{\eta_B}^{y,z}$. The exterior coefficient may vanish or be complex. Since $|\mathcal K f|\le1$, apply~\eqref{eq:cu-s25-6} to both terms in
\[
 \mathcal M_A^R[f]-\mathcal M_B^R[\mathcal K f]
 =(\mathcal M_A^R-\mathcal M_A^{R'})[f]
   +(\mathcal M_B^{R'}-\mathcal M_B^R)[\mathcal K f].
\]
\end{proof}

\subsubsection{Influence of boundary trajectories}\label{cu-positive-bridge-estimates-and-few-boundary-queries}

At $K=K_*$ we use Lemma~\ref{lem:cu-interval-decay} to control the effect of boundary trajectories on the ratio of weights after flipping an endpoint spin.

Take $D_0$ to be a square in the plane, intersected with the lattice at a free boundary. On the torus require that the square project injectively. Using the weights in Lemma~\ref{lem:cu-conditioning}, write
\[
 F_i^{D_0}(y,z;\eta_B)=\frac{\int dW_{\eta_B}^{y^i,z}}{\int dW_{\eta_B}^{y,z}},
 \qquad F_i(y,z)=\frac{S_{y^i z}}{S_{yz}} .
\]

\begin{lemma}[Influence of boundary trajectories on the center and the endpoint ratio]\label{lem:cu-path-influence}
For $b\ge4$ let $\mu_\eta,\mu_{\eta'}$ be the conditional laws of the trajectory at the center under two choices of boundary trajectories at distance $b$, with the same spins fixed elsewhere. Either assignment may omit the boundary interaction. Then
\[
 e^{-\epsilon_b}\le\frac{d\mu_\eta}{d\mu_{\eta'}}\le e^{\epsilon_b},
 \qquad \epsilon_b\le C(b+1)e^{-cb}.
\]
With only endpoints and exterior trajectories prescribed, for $\dist_\infty(i,B)\ge r$,
\begin{equation}
 \sup_{y,z,\eta_B}|F_i^{D_0}(y,z;\eta_B)-F_i(y,z)|\le C e^{-cr}.
 \label{eq:cu-s25-8}
\end{equation}
\end{lemma}

\begin{proof}
Remove the center site. Prescribing either of two trajectories there induces fields on at most four neighbors. Interpolate between these two fields with parameter $u$, and between two exterior assignments with parameter $v$. For the resulting partition function $Z(u,v)$, let $H_1,H_2$ denote the two field increments in the exponent. Then
\[
 \log\frac{Z(1,1)Z(0,0)}{Z(1,0)Z(0,1)}
 =\int_0^1\!\int_0^1\operatorname{Cov}_{u,v}(H_1,H_2)\,du\,dv .
\]
Write $H_j=\int_0^T\sum_x h_{j,x}(t)\sigma_x(t)\,dt$. The supports have size at most $4$ and $C(b+1)$, respectively, and their separation is at least $b-2$. Lemma~\ref{lem:cu-interval-decay} gives
\[
 |\operatorname{Cov}_{u,v}(H_1,H_2)|
 \le C\sum_{x,y}\int_0^T\!\int_0^T
 |h_{1,x}(t)h_{2,y}(t')|e^{-c|x-y|_\infty}\,dt\,dt'
 \le C'(b+1)e^{-cb}.
\]
This bounds the oscillation of $\log(d\mu_\eta/d\mu_{\eta'})$. Normalization puts zero between its infimum and supremum, proving the density bound.

Next fix the trajectories of the neighbors $\omega_{\partial i}$ and let $f_i(\omega_{\partial i})$ be the ratio of single-site weights integrated with final spins $-y_i$ and $y_i$, respectively. Comparing the free weights $\sinh(gT)$ and $\cosh(gT)$ gives
\[
 e^{-8KT}\tanh(gT)\le f_i\le e^{8KT}\coth(gT),\qquad
 F_i^{D_0}(y,z;\eta_B)=\mathbb E_{\eta_B}^{y,z} f_i .
\]
For $r\ge5$ condition successively on the trajectories of the neighbors. Apply the density bound with $b=r-1$, keeping the preceding trajectories fixed. If $\mu_\eta^{\partial i}$ denotes their joint law, then
\[
 \left|\log\frac{d\mu_\eta^{\partial i}}{d\mu_{\eta'}^{\partial i}}\right|
 \le4\epsilon_{r-1},\qquad
 |\mathbb E_\eta^{y,z} f_i-\mathbb E_{\eta'}^{y,z} f_i|
 \le \|f_i\|_\infty(e^{4\epsilon_{r-1}}-1)\le Ce^{-c'r}.
\]
Conditioning on the exterior trajectories expresses $F_i$ as an average of $F_i^{D_0}$ with positive weights. The oscillation bound also holds when the exterior spins jump between intervals, since the fields they induce are piecewise constant. Increase $C$ for $r<5$.
\end{proof}

The bound $V(B)\le e^{C_1|B|}$ in~\eqref{eq:cu-s25-5} can offset the exponential decay in~\eqref{eq:cu-s25-8}. We will apply the conditional expectation in~\eqref{eq:cu-s25-7} using only a random subset of $B$. To take a matrix norm afterwards, the same subset must work for every endpoint pair.

\begin{lemma}[Sampling conditional on a random subset of the boundary]\label{lem:cu-boundary-sampling}
Suppose $\dist_\infty(A,B)\ge w$ in Lemma~\ref{lem:cu-conditioning}. For each $|f|\le1$ there are random subsets $U_\xi\subseteq B$, independent of the endpoint spins and boundary trajectories, and functions $|f_\xi|\le1$ such that
\begin{equation}
 \mathcal K f=\mathbf E_\xi f_\xi(y,z;\eta_{U_\xi}),\qquad
 \mathbf E_\xi e^{a|U_\xi|}\le e^{\epsilon(w)|A|}.
 \label{eq:cu-s25-9}
\end{equation}
Here $a>0$ is fixed and $\epsilon(w)\to0$ as $w\to\infty$, uniformly in the volume.
\end{lemma}

\begin{proof}
Following Anand and Jerrum~\cite{AJ2022}, sample one trajectory at a time in balls of radius $b$. For the trajectory at the center write $\mu_\eta$ when the unknown boundary trajectories equal $\eta$ and $\mu_0$ when the corresponding bonds are absent. Keep all prescribed spins fixed.

By Lemma~\ref{lem:cu-path-influence} we can choose $b$ with
\[
 d=O(b),\qquad\mu_\eta\ge e^{-\epsilon_b}\mu_0,\qquad d(1-e^{-\epsilon_b})<1/2,
\]
where $d$ bounds the number of unknown boundary sites. Thus
\[
 \delta=1-e^{-\epsilon_b},\qquad d\delta<1/2,\qquad
 \mu_\eta=(1-\delta)\mu_0+\delta\,\frac{\mu_\eta-(1-\delta)\mu_0}{\delta}.
\]
Draw from $\mu_0$ with probability $1-\delta$. Otherwise sample the boundary trajectories recursively, then draw the center trajectory from the second distribution above. The boundary law factors as
\[
 \nu(d\eta)=\prod_{j=1}^{d'}\nu(d\eta_j\mid\eta_1,\ldots,\eta_{j-1}),\qquad d'\le d.
\]

To verify the law, stop the recursion at depth $l$ and draw directly from the conditional law there. Induction using the chain rule gives the law at the center
\[
 (1-\delta)\mu_0+\delta\int\frac{\mu_\eta-(1-\delta)\mu_0}{\delta}\,\nu(d\eta)
 =\int\mu_\eta\,\nu(d\eta).
\]
Each recursive call either stops or makes at most $d$ further calls. Use a branching process with $d$ children with probability $\delta$ and zero otherwise. Coupling all depths with the same draws bounds the truncation error by
\[
 \Pr(\text{the tree reaches depth }l)\le(d\delta)^l\to0 .
\]
For the total number $N_\xi$ of vertices, the generating function satisfies
\[
 F(z)=\mathbf E z^{N_\xi}=z(1-\delta+\delta F(z)^d),\qquad F(1)=1 .
\]
The implicit function theorem at $(z,F)=(1,1)$ gives
\[
 1-d\delta>0 \quad\Longrightarrow\quad
 \mathbf E e^{aN_\xi}<\infty\quad\text{for some }a>0 .
\]

Trajectories with finitely many jumps form a standard Borel space, so the same uniform draws work for all endpoints. Let $U_{\xi,i}$ include all sites in $B$ reachable by the tree rooted at $i$, even on unused branches. Each step examines at most $C_b$ sites within distance $C_b$, so
\[
 |U_{\xi,i}|\le C_bN_\xi,\qquad U_{\xi,i}\ne\varnothing\ \Longrightarrow\ N_\xi\ge w/C_b,
\]
and hence $\mathbf E_\xi e^{a|U_{\xi,i}|}$ is bounded by
\[
 1+\mathbf E\big[e^{a C_b N_\xi}\mathbf1_{\{N_\xi\ge w/C_b\}}\big]
 =:e^{\epsilon(w)}\ \longrightarrow\ 1
\]
for sufficiently small $a>0$. Use independent trees for the sites of $A$ and condition each draw on the trajectories already sampled. Taking the union gives
\[
 U_\xi=\bigcup_{i\in A}U_{\xi,i},\qquad
 \mathbf E_\xi e^{a|U_\xi|}\le\prod_{i\in A}\mathbf E_\xi e^{a|U_{\xi,i}|}
 \le e^{\epsilon(w)|A|}.
\]
The same $U_\xi$ works for all endpoint configurations. Evaluating $f$ on the sampled trajectories gives $f_\xi$ in~\eqref{eq:cu-s25-9}.
\end{proof}

\subsubsection{Bounding $V(B_j)$ on successive square boundaries}\label{cu-successive-rings-decrease-the-signed-variation-exponent}

Fix $i$ and put
\[
 D_j=\{x\in\Lambda_L:\dist_\infty(i,x)<j\},\qquad
 B_j=\{x\in\Lambda_L:\dist_\infty(i,x)=j\}.
\]
On the torus take $j<L/3$. We need the growth rate of $V(B_j)$ in~\eqref{eq:cu-s25-5} to be smaller than the decay rate in~\eqref{eq:cu-s25-8}.

\begin{lemma}[Growth of $V(B_r)$ with the radius]\label{lem:cu-annular-variation}
For every $\eta>0$ there exist $C_\eta,r_0$ independent of the volume and $i$ such that for $r_0\le r<L/6$,
\begin{equation}
 V(B_r)\le C_\eta e^{\eta r}+e^{C_\eta r}q(Y)^s. \label{eq:cu-s25-10}
\end{equation}
\end{lemma}

\begin{proof}
For $r\le j<j+w\le2r$, both boundaries have at most $16r$ sites. By Lemmas~\ref{lem:cu-conditioning} and~\ref{lem:cu-boundary-sampling}, conditioning on $B_{j+w}$ replaces a function on $B_j$ by an average over random subsets $U\subseteq B_{j+w}$, up to an error controlled by $q(Y)^s$.

With $V_j=V(B_j)$, monotonicity and~\eqref{eq:cu-s25-5} give $V(U)\le\min\{V_{j+w},e^{C_1|U|}\}$. Thus
\[
 V_j\le \mathbf E\min\{V_{j+w},e^{C_1 |U|}\}
           +e^{C_2 r}q(Y)^s,\qquad
 \mathbf E e^{a |U|}\le e^{16\epsilon(w)r}.
\]
We keep the error proportional to $q(Y)^s$ separate throughout the iteration. Suppose $V_{j+w}\le e^{br}+D$ with $D\ge0$. For $\theta=\min\{1/2,a/(2C_1)\}$,
\[
 \min\{V_{j+w},e^{C_1|U|}\}
 \le D+\min\{e^{br},e^{C_1|U|}\}
 \le D+e^{(1-\theta)br+\theta C_1|U|}.
\]
Taking the expectation gives
\begin{equation}
 V_j\le e^{[(1-\theta)b+16\epsilon(w)]r}+D+e^{C_2r}q(Y)^s.
 \label{eq:cu-s25-11}
\end{equation}
Start at $j=r+kw\le2r$ with $V_{r+kw}\le e^{16C_1r}$ by~\eqref{eq:cu-s25-5}. Iterating~\eqref{eq:cu-s25-11} inwards gives
\[
 V_r\le\exp\!\left[r\left(16C_1(1-\theta)^k+
            16\epsilon(w)\sum_{l=0}^{k-1}(1-\theta)^l\right)\right]
            + k e^{C_2r}q(Y)^s .
\]
Choose $w$ with $16\epsilon(w)/\theta<\eta/2$, then $k$ with $16C_1(1-\theta)^k<\eta/2$. Taking $r_0\ge kw$ gives~\eqref{eq:cu-s25-10}.
\end{proof}

\subsubsection{From the two endpoint spins to the spectral gap}\label{cu-from-the-two-physical-endpoints-to-the-original-gap}

\begin{proof}[Proof of Lemma~\ref{lem:one-update}]
We first reduce the variance of a trajectory update to the mean square change in $f_Y$ when one endpoint spin is flipped. Recall $f_Y(\omega)=Y_{yz}/S_{yz}$ for $y=\omega(1/2)$ and $z=\omega(0)$.

Write $\pi_{\rm pair}(y,z)=S_{yz}^2$ for the joint law in~\eqref{eq:rod-pair}. Conditioning on the trajectories off $i$ fixes the endpoint pairs off $i$, so the law of total variance gives
\[
 \EE\Var(f_Y\mid\omega_{-i})
 \le\EE_{\pi_{\rm pair}}\Var(f_Y\mid y_{-i},z_{-i}).
\]
Given $\omega_{-i}$, the single-site density relative to $\nu_g$ lies between $e^{-8K}$ and $e^{8K}$ by Appendix~\ref{sec:rod-heat-bath}. Write $\pi_i$ for the conditional law of $(y_i,z_i)$ given the other endpoint pairs. Averaging the density bound gives
\[
 \min_{a,b\in\{\pm1\}}\pi_i(a,b)
 \ge e^{-8K}\min_{a,b}\nu_g(\omega_i(1/2)=a,\omega_i(0)=b)
 =e^{-8K}\frac{\sinh^2(g/2)}{2\cosh g}=:\delta_g'>0.
\]
Join any two endpoint pairs by at most two flips. Cauchy--Schwarz on this path gives, writing $u^{(j)}$ for a flip of coordinate $j$,
\[
 \Var_{\pi_i} f
 =\tfrac12\sum_{u,v}\pi_i(u)\pi_i(v)|f(u)-f(v)|^2
 \le\frac1{\delta_g'}\sum_u\pi_i(u)\sum_{j=1}^2|f(u^{(j)})-f(u)|^2 .
\]
Let $X_i$ flip spin $i$ and let $\odot$ denote entrywise multiplication. Relabeling $y$ by $y^i$ gives
\[
 \begin{aligned}
 \EE_{\pi_{\rm pair}}|f_Y(y^i,z)-f_Y(y,z)|^2
 &=\sum_{y,z} S_{y^i z}^2 |f_Y(y^i,z)-f_Y(y,z)|^2\\
 &=\sum_{y,z}\left|Y_{y^i z}-\frac{S_{y^i z}}{S_{yz}}Y_{yz}\right|^2
 =\|X_iY-F_i\odot Y\|_2^2 ,
 \end{aligned}
\]
with the same value for the second flip since $Y=Y^*$ and $S=S^{\mathsf T}$.

For $r_0\le r<L/6$ apply Lemma~\ref{lem:cu-replacement} on $D_r$. Condition on the exterior trajectories as in Lemma~\ref{lem:cu-conditioning}, flipping $y_i$ only in the interior kernel. Then
\[
 X_i (R')^m=\mathcal M_{B_r}^{R'}[F_i^{D_r}] .
\]
Since $\mathcal M_{B_r}^R[1]=Y$, we can separate the error in replacing $Y$ from the influence of the exterior,
\[
\begin{aligned}
 X_iY-F_i\odot Y
 &=X_i\big(Y-(R')^m\big)
    +(\mathcal M_{B_r}^{R'}-\mathcal M_{B_r}^{R})[F_i^{D_r}]\\
 &\quad+\mathcal M_{B_r}^{R}[F_i^{D_r}-F_i].
\end{aligned}
\]
Apply~\eqref{eq:cu-s25-6} to the first two terms, using the empty set for the first and the uniform bound on $F_i^{D_r}$ for the second. For the last term, combine~\eqref{eq:cu-s25-8} with the definition of $V(B_r)$. This gives
\begin{equation}
 \|X_iY-F_i\odot Y\|_2
 \le e^{Cr}q(Y)^s+C e^{-cr}V(B_r)
 \le C e^{-c' r}+e^{C' r}q(Y)^s. \label{eq:cu-s25-12}
\end{equation}
The last inequality uses Lemma~\ref{lem:cu-annular-variation} with $\eta<c$. Returning to the two flips gives the claimed bound
\[
 \big(\EE\Var(f_Y\mid\omega_{-i})\big)^{1/2}
 \le \sqrt{2/\delta_g'}\,\|X_iY-F_i\odot Y\|_2
 \le Ce^{-c'r}+Ce^{C'r}q(Y)^{1/p}.
\]
\end{proof}

It remains to apply the trajectory Poincar\'e inequality. We must first pass from the positive matrices in Lemma~\ref{lem:one-update} to the matrices orthogonal to $S$ in the variational formula for the CKG gap.

\begin{proof}[Proof of Theorem~\ref{thm:critical-comparison}]
For a Hermitian matrix $Z$ with $\langle S,Z\rangle_{\rm HS}=0$ and $\|Z\|_2=1$, write $Z=Z_+-Z_-$. The CKG semigroup preserves positivity in the coordinates~\eqref{eq:parent-def}. Thus $\langle Z_+|e^{-t\mathsf G}|Z_-\rangle\ge0$, with equality at zero. Its right derivative there gives $\langle Z_+|\mathsf G|Z_-\rangle\le0$, so
\[
 q(Z)\ge q(Z_+)+q(Z_-),\qquad
 \langle S,Z_+\rangle_{\rm HS}=\langle S,Z_-\rangle_{\rm HS}
 =\tfrac12\langle S,|Z|\rangle_{\rm HS}\le\tfrac12.
\]
It follows that
\[
 \sum_{\pm}\operatorname{dist}_2(Z_\pm,\mathbb C S)^2
 =1-\sum_{\pm}|\langle S,Z_\pm\rangle_{\rm HS}|^2\ge\tfrac12 .
\]
The part with larger distance thus has norm at least $1/2$. Normalizing it gives $Y\ge0$ with
\[
 \|Y\|_2=1,\qquad \operatorname{dist}_2(Y,\mathbb C S)^2\ge1/4,\qquad q(Y)\le4q(Z).
\]
Since $\Var(f_Y)=1-|\langle S,Y\rangle_{\rm HS}|^2$, the Poincar\'e inequality for the trajectory heat bath and Lemma~\ref{lem:one-update} give
\begin{equation}
 \lambda_{\mathrm{traj}}(1-|\langle S,Y\rangle_{\rm HS}|^2)\le
 C N\big(e^{-c'r}+e^{C'r}q(Y)^s\big)^2. \label{eq:cu-s25-13}
\end{equation}
The same estimate holds with the spectral gap of the single-site heat bath that resamples $(y_i,z_i)$ given all other endpoint pairs.

For $r\ge L/6$, apply Lemma~\ref{lem:cu-replacement} on the whole lattice. Now $R'=a\sigma^s$ for a scalar $a$, so $(R')^m=a^mS$. By~\eqref{eq:cu-s25-6} with $B=\varnothing$,
\begin{equation}
 \operatorname{dist}_2(Y,\mathbb C S)\le e^{C(L+1)}q(Y)^s. \label{eq:cu-s25-14}
\end{equation}

Let $u=(N+2)/\min\{1,\lambda_{\rm traj}\}$ and $r=\lceil A\log u\rceil$. Choose $A$ large enough that $r\ge r_0$ and $2CN e^{-2c'r}\le\lambda_{\rm traj}/8$. If $r<L/6$, then~\eqref{eq:cu-s25-13} yields
\[
 \lambda_{\rm traj}/8\le 2CN e^{2C'r}(4q(Z))^{2s}.
\]
If $r\ge L/6$, then~\eqref{eq:cu-s25-14} gives $1/2\le e^{C(6r+1)}(4q(Z))^s$. Thus both cases give $q(Z)\ge cu^{-C}$ since $r=O(\log u)$.

If $Z=Z_1+iZ_2$ is orthogonal to $S$ and $Z_1,Z_2$ are Hermitian, then each is orthogonal to $S$. Self-adjointness and preservation of adjoints give
\[
 q(Z)=q(Z_1)+q(Z_2)\ge cu^{-C}(\|Z_1\|_2^2+\|Z_2\|_2^2)=cu^{-C}\|Z\|_2^2 .
\]
Taking the infimum proves~\eqref{eq:rod-gap-comparison-overview}.
\end{proof}

\subsection{The path identities on a finite time mesh}\label{cu-supp-26}

We verify Lemma~\ref{lem:cu-conditioning} by finite sums, keeping $R,R'$ and the CKG energy fixed. Take $s=1/p$, $m=p/2$ and $M\in4p\mathbb N$. On each segment let $U_{B,M}(\eta)$ be the contribution from the trajectory $\eta$ on $B$ to the Trotter product
\[
 U_M=(e^{(g/M)\sum X_i}\,e^{(K/M)\sum Z_iZ_j})^{M/p}.
\]
Here $\eta$ specifies the spins at every mesh point of a segment, including both endpoints. Set $J_{B,M}(\eta)=e^{sQ}U_{B,M}(\eta)$ and define $\mathcal M^R_{B,M}$ as in Appendix~\ref{cu-a-consistent-signed-path-functional-and-its-exact-interior-replacement} with these kernels. Summing over all trajectories gives $Y_M=(Re^{sQ}U_M)^m\to Y$.

\begin{lemma}[Conditioning on a finite mesh]\label{lem:cu-mesh}
For $A,B,D_0$ as in Lemma~\ref{lem:cu-conditioning}, let $\mathcal K_M$ be the conditional expectation for the interior Trotter weights with the prescribed endpoints. Then
\[
 \mathcal M^{R'}_{A,M}[f]=\mathcal M^{R'}_{B,M}[\mathcal K_M f].
\]
For all sufficiently large $M$ at fixed volume, the estimates~\eqref{eq:cu-s25-6} and~\eqref{eq:cu-s25-7} hold on this mesh with constants independent of the volume and $M$.
\end{lemma}

\begin{proof}
We first bound the error in replacing $R$ by $R'$.

At fixed $\eta$, factor out the matrix unit and the independent spin-flip weight on $B$. On $\bar B$, let $L_j$ be the Trotter approximation and $P_j$ the exact exponential for the field in slice $j$. At fixed volume, uniformly in $\eta$,
\[
 \max\{\|L_j\|,\|P_j\|\}\le e^{C_N/M},\quad
 \|L_j-P_j\|\le C_N M^{-2},\quad
 \left\|\prod_jL_j-\prod_jP_j\right\|\le e^{C_N/p}(M/p)C_N M^{-2}.
\]
After multiplying by $e^{sQ_{\bar B}}$ this error still tends to zero. For the exact propagator use the estimate of Lemma~\ref{lem:cu-variation}. Summing the positive free weights gives, for $M$ sufficiently large at fixed $N$,
\[
 \sum_\eta\|J_{B,M}(\eta)\|\le2e^{C|B|},\qquad
 V_M(B):=\sup_{|f|\le1}\|\mathcal M^R_{B,M}[f]\|_2\le C'e^{C_1|B|}.
\]
Here $V_M(\varnothing)=\|Y_M\|_2\le2$. Telescoping the $m$ factors as in~\eqref{eq:cu-s25-6} gives
\[
 \|(\mathcal M^R_{B,M}-\mathcal M^{R'}_{B,M})[f]\|_2
 \le m(2e^{C|B|})^m \max\{\|R\|_p,\|R'\|_p\}^{m-1}\|R-R'\|_p .
\]

For each segment, the choice of $R'$ gives
\[
 R' e^{sQ}U_{A\cup B,M}(\eta)
 =Z_{D_0}^{-s}\bigl(I_{D_0}\otimes T_E e^{sQ_E}\bigr) U_{A\cup B,M}(\eta).
\]
Thus interior indices agree at segment boundaries. Keep the two exterior configurations at each such boundary separate. At fixed endpoints let $C_{yz,M}(\eta_B)$ be the exterior factor and $W^{y,z}_{\eta_B,M}(\omega)$ the positive weight of an interior trajectory $\omega$. Summing inside first gives
\[
 \begin{aligned}
 (\mathcal M_{A,M}^{R'}[f])_{yz}
 &=\sum_{\eta_B}C_{yz,M}(\eta_B)
             \sum_\omega W^{y,z}_{\eta_B,M}(\omega)f(y,z;\omega_A)\\
 &=\sum_{\eta_B}C_{yz,M}(\eta_B)
             \Big(\sum_\omega W^{y,z}_{\eta_B,M}(\omega)\Big)
                            \mathcal K_M f(y,z;\eta_B)\\
 &=(\mathcal M_{B,M}^{R'}[\mathcal K_M f])_{yz}.
 \end{aligned}
\]
This identity applies even if $C_{yz,M}(\eta_B)=0$. Replacing $R'$ by $R$ on both sides gives~\eqref{eq:cu-s25-7}. Changing the final interior spin in the inner sum gives the endpoint ratio as in the proof of Lemma~\ref{lem:one-update}.
\end{proof}

\subsubsection{Passage to the continuum}

At fixed volume obtain the noninteracting spins on the mesh by sampling the rate-$g$ spin-flip processes at the mesh times. Let $w_M,w$ be the zero-field spatial weights on the mesh and interval. Bounded convergence gives, for expectations under the noninteracting trajectory law,
\[
 \sup_{|f|\le1}
 \left|\frac{\mathbb E(fw_M)}{\mathbb E w_M}
       -\frac{\mathbb E(fw)}{\mathbb E w}\right|
 \le\frac{2\mathbb E|w_M-w|}{\mathbb E w_M}\longrightarrow0.
\]
There are finitely many required subgraphs at each volume. Apply this bound first at zero field, then apply~\cite[Corollary~1.3]{DSS2023} on the mesh. For arbitrary longitudinal fields and fixed spins we obtain
\[
 0\le\operatorname{Cov}_{M,H}(\sigma_x(t),\sigma_y(u))
 \le\langle\sigma_x(t)\sigma_y(u)\rangle_{M,0}
 \le2Ce^{-c|x-y|_\infty}.
\]
Thus Lemmas~\ref{lem:cu-path-influence} and~\ref{lem:cu-boundary-sampling} use the same constants on sufficiently fine meshes. The recursion uses finite conditional laws and a common set of boundary sites for all matrix entries.

Apply Lemma~\ref{lem:cu-annular-variation} to $V_M/2$ as $V_M(\varnothing)\le2$. The number of iterations is independent of $M$. Since $U_M^m\to e^{-Q/2}$ has a strictly positive limit entrywise,
\[
 Y_M\to Y,\qquad
 \frac{(U_M^m)_{y^iz}}{(U_M^m)_{yz}}\to\frac{S_{y^iz}}{S_{yz}} .
\]
Taking the limit at fixed volume gives~\eqref{eq:cu-s25-12} with volume-independent constants.

\subsection{Polynomial mixing at criticality}\label{cu-sec-proof}
\begin{proof}[Proof of Theorem~\ref{thm:tfim-critical-gap}]
Let $g>0$ and $K=K_*(g)$. By Proposition~\ref{prop:rod-gap}, $\lambda_{\mathrm{traj}}\ge c_g(L+2)^{-C_g}$ for squares with free or periodic boundary conditions. Theorem~\ref{thm:critical-comparison} therefore gives
\[
 \lambda_L\ge c\left(\frac{\min(1,\lambda_{\mathrm{traj}})}{N+2}\right)^{C}\ge c'(L+2)^{-C'},
\]
where $N=L^2$ and each site has update rate one. Since $\|Q\|\le (2K+g)N$, Proposition~\ref{prop:conversions}\ref{it:gap-mix} and~\ref{it:gap-mlsi} give
\[
 \begin{aligned}
 \log\lambda_{\min}(\sigma)^{-1}&\le N(\log2+4K+2g),\\
 \tmix(\varepsilon)&\le \lambda_L^{-1}
 \left[\tfrac{N}{2}(\log2+4K+2g)+\log\frac1{2\varepsilon}\right],\\
 \alpha_L&\ge\frac{\lambda_L}{2(2+N(\log2+4K+2g))}\ge c''(L+2)^{-C'-2}.
 \end{aligned}
\]
The second line gives~\eqref{eq:tfim-critical-mix} for $0<\varepsilon\le1/2$.
\end{proof}

\subsection{An exponential bound at arbitrary coupling}\label{cu-sec-every-coupling}
The replacement on the whole lattice requires no bound on the trajectory heat-bath gap or the correlations on the half-time interval. It gives the upper bound on the mixing time in Corollary~\ref{cor:tfim-gap-exp} at every coupling.

\begin{proof}[Proof of Corollary~\ref{cor:tfim-gap-exp}]
Fix $g>0$ and $K\ge0$. Apply Lemmas~\ref{lem:cu-replacement} and~\ref{lem:cu-variation} with $D_0=\Lambda_L$ and $B=\varnothing$. As in~\eqref{eq:cu-s25-14}, for every $Y\ge0$ with $\|Y\|_2=1$,
\[
 \operatorname{dist}_2(Y,\mathbb CS)\leq e^{C(L+1)}q(Y)^{1/p},
\]
with $C,p$ depending only on $K,g$. For Hermitian $Z$ with $\langle S,Z\rangle_{\rm HS}=0$ and $\|Z\|_2=1$, choose $Y$ as in the proof of Theorem~\ref{thm:critical-comparison}. Then
\[
 \tfrac12\le\operatorname{dist}_2(Y,\mathbb CS)\le e^{C(L+1)}(4q(Z))^{1/p},
 \qquad q(Z)\ge2^{-p-2}e^{-pC(L+1)} .
\]
Splitting into Hermitian parts yields the same bound for $\lambda_L$. Use $\log\lambda_{\min}(\sigma)^{-1}\le L^2(\log2+4K+2g)$ in Proposition~\ref{prop:conversions}\ref{it:gap-mlsi} and~\ref{it:gap-mix}. For $\varepsilon>1/2$ use $\tmix(\varepsilon)\le\tmix(1/2)$.
\end{proof}

\section{Exponential slowing down in the ordered TFIM}\label{sec:ordered}
We prove the exponential upper bound on the CKG spectral gap in Theorem~\ref{thm:tfim-slow-gap}\ref{it:slow-gap-ordered}. The observable $F$ of Appendix~\ref{sec:tfim-ordered-outline} distinguishes the two ordered phases. Its energy is small because, with high probability, changing the spins in any one ball leaves $F$ unchanged.

We use a variational form of the quantum bottleneck argument~\cite{GKZ2024,RPBK2026}. The Peierls estimate in~\cite{GKZ2024} requires large $K$ and small $g/K$. We apply the counting argument to blocks of spins and use FK clusters to control their majority signs throughout the ordered phase.

\subsection{From stability under local changes to a spectral gap bound}\label{sec:ord-transfer}
Fix $g>0$ and $K>K_*(g)=K_*(g,2)$. We consider both free and periodic boundary conditions. Write $d_{\rm gr}$ for graph distance in $(\Lambda_L,E_{L,b})$. As in Appendix~\ref{sec:critical}, we use the open graph ball
\[
 B_{\rm gr}(x,r)=\{y:d_{\rm gr}(x,y)<r\}.
\]
Measuring the Gibbs state $\sigma$ in the $Z$ basis gives the distribution $\pi$. We identify a real function of $z\in\{\pm1\}^{\Lambda_L}$ with its diagonal observable,
\[
 \pi(z)=\langle z|\sigma|z\rangle,\qquad F=\sum_z F(z)|z\rangle\langle z|.
\]

\begin{definition}[Observable stable under changes in a ball]\label{def:witness}
For $r\ge1$ and $p\ge0$, call $F:\{\pm1\}^{\Lambda_L}\to[-1,1]$ \emph{stable under changes in a ball of radius $r$} with exceptional probability at most $p$ if there is a set $\mathcal G$ such that
\[
 \pi(F)=0,\qquad |F|=1\text{ on }\mathcal G,\qquad \pi(\mathcal G^c)\le p,
\]
and for all $x\in\Lambda_L$, $z\in\mathcal G$ and $z'$,
\[
 z'=z\text{ outside } B_{\rm gr}(x,r)\quad\Longrightarrow\quad F(z')=F(z).
\]
\end{definition}

For $p<1$, Proposition~\ref{prop:stable-to-gap} bounds the gap by the sum of two contributions. The first comes from $\mathcal G^c$ and the second from truncating the CKG generator to the ball,
\[
 \lambda_L\le \frac{2L^2}{1-p}\big(C_0p+3C_1 e^{-\theta r}\big).
\]
The constants are those of Lemmas~\ref{lem:gradient} and~\ref{lem:cut}.

\begin{proof}[Proof of Proposition~\ref{prop:stable-to-gap}]
Take $\mathsf A=\mathsf L_F$ and $Y=\mathsf A\Omega$. By Definition~\ref{def:witness},
\[
 \langle\Omega,Y\rangle=\Tr(\sigma F)=0,\qquad
 \|Y\|^2=\Tr(\sigma F^2)\ge\pi(\mathcal G)\ge1-p.
\]
The variational formula in Definition~\ref{def:gap} therefore gives
\[
 \lambda_L\le\frac{1}{1-p}\sum_{x\in\Lambda_L}\langle Y|\mathsf G_x|Y\rangle.
\]
Since $\mathsf G_x\Omega=0$ and $\mathsf G_x$ is self-adjoint, we can express each summand in terms of changes in $F$,
\[
 2\langle Y|\mathsf G_x|Y\rangle=\langle\Omega|[\mathsf A,[\mathsf G_x,\mathsf A]]|\Omega\rangle .
\]
Indeed, $\mathsf A|z,u\rangle=F(z)|z,u\rangle$ for $|z,u\rangle=\operatorname{vec}(|z\rangle\langle u|)$. For any $\mathsf T$ on $\mathfrak h$,
\[
 \langle z',u'|[\mathsf A,[\mathsf T,\mathsf A]]|z,u\rangle
 =-(F(z')-F(z))^2\langle z',u'|\mathsf T|z,u\rangle.
\]
If $\mathsf T$ is supported in $B_{\rm gr}(x,r)$, a nonzero matrix element requires $z=z'$ outside the ball. Stability then makes the difference zero whenever $z$ or $z'$ lies in $\mathcal G$. With $\Pi=\mathsf L_{\one_{\mathcal G^c}}$, this gives
\[
 [\mathsf A,[\mathsf T,\mathsf A]]=\Pi[\mathsf A,[\mathsf T,\mathsf A]]\Pi,\qquad
 \|\Pi\Omega\|^2=\pi(\mathcal G^c).
\]
Since $\|\mathsf A\|\le1$, we obtain
\begin{equation}\label{eq:ord-double-comm}
 |\langle\Omega|[\mathsf A,[\mathsf T,\mathsf A]]|\Omega\rangle|
 \le 4\|\mathsf T\|\pi(\mathcal G^c)\qquad(\supp\mathsf T\subseteq B_{\rm gr}(x,r)).
\end{equation}

Use Lemma~\ref{lem:cut} with $k=\lceil r\rceil$. Graph distances are integers, so $B_{\rm gr}(x,k)=B_{\rm gr}(x,r)$ and
\[
 \|\mathsf G_x^{(k)}\|\le C_0,\qquad
 \|\mathsf G_x-\mathsf G_x^{(k)}\|\le3C_1e^{-\theta k}\le3C_1e^{-\theta r}.
\]
Apply~\eqref{eq:ord-double-comm} to $\mathsf G_x^{(k)}$ and use $\|[\mathsf A,[\mathsf T,\mathsf A]]\|\le4\|\mathsf T\|$ for the difference. This yields
\[
 2\langle Y|\mathsf G_x|Y\rangle
 \le4C_0p+4\|\mathsf G_x-\mathsf G_x^{(k)}\|
 \le4(C_0p+3C_1e^{-\theta r}).
\]
Summing over the $L^2$ sites proves the bound.
\end{proof}

We will use a radius proportional to $L$ so that both terms are exponentially small.
\begin{corollary}\label{cor:witness-rates}
Suppose that for some $P,a>0$, all $L\ge L_1\ge1000$ and both boundary conditions there exists a stable observable with
\[
 r=\lfloor L/1000\rfloor,\qquad p\le Pe^{-aL}.
\]
Then $\lambda_L\le Ce^{-cL}$ for all sufficiently large $L$.
\end{corollary}

\begin{proof}
For $L\ge\max(L_1,2000,\log(2P)/a)$, we have $p\le1/2$ and $r\ge L/2000$. Set $k=\min(a,\theta/2000)$. Proposition~\ref{prop:stable-to-gap} gives
\[
 \lambda_L\le4L^2(C_0P+3C_1)e^{-kL}\le Ce^{-kL/2},
 \qquad C=4(C_0P+3C_1)\sup_{x\ge0}x^2e^{-kx/2}.
\]
\end{proof}

\subsection{Crossings of the block lattice}
We now construct $F$ and reduce the exceptional probability to an estimate on the signs of neighboring blocks.

\subsubsection{The crossing observable}\label{sec:ord-observable}
As in Appendix~\ref{sec:tfim-ordered-outline}, choose a block size $b_0\ge1$ independent of $L$. Set
\[
 w=\Bigl\lfloor\frac{L}{16b_0}\Bigr\rfloor,\qquad o=\Bigl\lfloor\frac L4\Bigr\rfloor .
\]
For each block $U=U_k$, define its majority sign by
\[
 U_k=(o,o)+b_0k+\{0,\dots,b_0-1\}^2,\qquad
 \ell_U(z)=\sgn\!\left(\sum_{x\in U}z_x\right),\qquad \sgn(0)=0 .
\]
The indices $k\in\{0,\dots,4w-1\}^2$ form a square grid with nearest-neighbor edges. The blocks lie in $[o,L/2)^2$, so periodic boundaries do not change the grid.

A crossing of sign $s\in\{-1,1\}$ is a path of adjacent blocks of sign $s$ joining opposite sides. As in Figure~\ref{fig:tfim-reading-block-signs}, set
\[
 F(z)=\begin{cases}
 s&\text{if there are horizontal and vertical crossings of sign }s,\\
 0&\text{otherwise}.
 \end{cases}
\]
Let $H_{\rm top},H_{\rm bottom}$ require horizontal crossings within the top and bottom $w$ rows, respectively. Define $V_{\rm left},V_{\rm right}$ using vertical crossings in the leftmost and rightmost $w$ columns. Figure~\ref{fig:tfim-strip-crossings} illustrates the event
\[
 \mathcal G=H_{\rm top}\cap H_{\rm bottom}\cap V_{\rm left}\cap V_{\rm right}.
\]

\begin{proposition}[Stability of the crossing observable]\label{prop:crossing-stable}
For $L\ge\max(32b_0,1000)$, the observable $F$ is stable in the sense of Definition~\ref{def:witness} with
\[
 r=\lfloor L/1000\rfloor,\qquad p=\pi(\mathcal G^c)
 \le\pi(H_{\rm top}^c)+\pi(H_{\rm bottom}^c)+\pi(V_{\rm left}^c)+\pi(V_{\rm right}^c).
\]
\end{proposition}

\begin{proof}
Every horizontal crossing meets every vertical crossing. Their common block forces their signs to agree, so $F$ is well defined and $|F|=1$ on $\mathcal G$. Since $\prod_x X_x$ commutes with $Q$,
\[
 \pi(-z)=\pi(z),\qquad F(-z)=-F(z),\qquad \pi(F)=0.
\]
Two sites $y,y'$ in opposite horizontal strips satisfy
\[
 d_{\rm gr}(y,y')\ge|y_2-y'_2|\ge2wb_0+1>2r,
\]
since the grid spans less than half the lattice and $w\ge L/(32b_0)$. The same holds for opposite vertical strips.

A ball of radius $r$ therefore misses one strip in each direction. On $\mathcal G$ the two unaffected crossings determine $F$ even after the change. The probability estimate follows by a union bound.
\end{proof}

To bound the probability of a missing crossing, call a block edge $e=UU'$ open on the event
\[
 M_e=\{\ell_U=\ell_{U'}\ne0\}.
\]
The FK estimate below controls simultaneous failures of $M_e$ for separated edges. Write $k(e)$ for the index of the left block of a horizontal edge or the lower block of a vertical edge. For an integer $A\ge0$, call a set of edges $S$ \emph{$A$-separated} if
\[
 |k(e)-k(e')|_\infty>2A+2\qquad(e,e'\in S,\ e\ne e').
\]
At most two edges have the same index $k(e)$. Thus
\[
 \#\{e':|k(e)-k(e')|_\infty\le 2A+2\}\le D(A):=2(4A+5)^2.
\]

\begin{lemma}[Peierls bound for a strip]\label{lem:band-peierls}
Let $w\ge1$ and $\delta=\varepsilon^{1/D(A)}<1/3$ with $\varepsilon>0$. Suppose
\[
 \pi\Bigl(\bigcap_{e\in S}M_e^c\Bigr)\le\varepsilon^{|S|}\qquad\text{for every $A$-separated set }S.
\]
The probability that a given strip has no crossing along its length is at most $4(4w-1)(3\delta)^w/(1-3\delta)$.
\end{lemma}

\begin{proof}
For any set $C$ of block edges, select one edge at a time and discard all edges within distance $2A+2$ of its index. Each selection removes at most $D(A)$ edges, including the selected one. The resulting set $S$ is $A$-separated and $|S|\ge|C|/D(A)$, so
\begin{equation}\label{eq:ord-all-sets}
 \pi\Bigl(\bigcap_{e\in C}M_e^c\Bigr)\leq\varepsilon^{|S|}\leq\delta^{|C|}.
\end{equation}

A horizontal crossing is a left-to-right path of open block edges. If none exists, trace the boundary of the blocks reachable from the left. The planar duality argument of~\cite[Section~6.1]{Grimmett2006} gives a self-avoiding dual path from bottom to top across closed edges of the rectangle.

The path crosses $k\ge w$ distinct edges. There are $4w-1$ choices for the first edge along the bottom row and at most three choices at each subsequent step. By~\eqref{eq:ord-all-sets},
\[
 \pi(H_{\rm bottom}^c)\le(4w-1)\sum_{k\ge w}3^{k-1}\delta^k
 \le\frac{4(4w-1)(3\delta)^w}{1-3\delta}.
\]
The count is the same for the other three strips.
\end{proof}

\subsubsection{Neighboring block signs}\label{sec:ord-blocks}
We prove the hypothesis of Lemma~\ref{lem:band-peierls} by assigning spins to FK clusters. For $T\ge3$ take the Trotter graph $G_T$ of $(\Lambda_L,E_{L,b})$ at coupling $K$ and zero longitudinal field (Appendix~\ref{sec:static-fk}).

Write $\PP_T,\EE_T$ for probability and expectation under the Edwards--Sokal coupling. The FK configuration $\omega$ has law $\phi_{G_T}$.

Given $\omega$, assign independent signs $S_{\mathcal C}$ to the clusters, each uniform on $\{\pm1\}$. The time-zero spins and their limiting law satisfy
\[
 \sigma_{x,0}=S_{\mathcal C}\quad\text{if }(x,0)\in\mathcal C,\qquad
 \PP_T(\sigma_{\cdot,0}=z)\xrightarrow[T\to\infty]{}\pi(z)
\]
by Lemma~\ref{lem:trotter-fk}\ref{it:B-tfk-law}. We evaluate $M_e$ on these spins.

\begin{proposition}[Agreement of neighboring block signs]\label{prop:neighbor-signs}
There is an integer $A_0=A_0(K,g)\ge28$ such that for every $\varepsilon\in(0,1)$ one can choose $b_0,T_0$ with
\[
 \PP_T\!\left(\bigcap_{e\in S}M_e^c\right)\le\varepsilon^{|S|},
 \qquad
 \pi\!\left(\bigcap_{e\in S}M_e^c\right)\le\varepsilon^{|S|}
\]
for every $A_0$-separated set $S$ and both boundary conditions, whenever
\[
 T\ge T_0,\qquad L\ge L_2:=\max(32b_0,8(A_0b_0+1)).
\]
\end{proposition}

The proof in Appendix~\ref{app:ordered-block-signs} shows that a single FK cluster usually determines both majority signs. We first use the proposition to finish the spectral gap estimate.

\begin{proof}[Proof of Theorem~\ref{thm:tfim-slow-gap}\ref{it:slow-gap-ordered}]
Choose $\varepsilon=4^{-D(A_0)}$ in Proposition~\ref{prop:neighbor-signs}. Then $\delta=1/4$. For $L\ge\max(L_2,1000)$, Proposition~\ref{prop:crossing-stable} and Lemma~\ref{lem:band-peierls} give
\[
 \pi(\mathcal G^c)\le 4\cdot16(4w-1)(3/4)^w\le \frac{16L}{b_0}e^{-2aL},\qquad
 a=\frac{\log(4/3)}{64b_0},
\]
where $L/(32b_0)\le w\le L/(16b_0)$. Since $Le^{-aL}\le1/(ea)$, Corollary~\ref{cor:witness-rates} applies with $P=16/(eab_0)$.
\end{proof}

\begin{remark}
Only the distribution of the measured spins enters the construction of $F$. On the torus the grid stays away from the boundary of the fundamental square, so $L$ can be even or odd.
\end{remark}

\subsection{FK clusters and the majority signs of neighboring blocks}\label{app:ordered-block-signs}
For $D\in\{U,U'\}$ write the magnetization as a sum over FK clusters,
\[
 \sum_{x\in D}\sigma_{x,0}=\sum_{\mathcal C} S_{\mathcal C}\,n_{\mathcal C}(D),\qquad
 n_{\mathcal C}(D)=\#\{x\in D:(x,0)\in\mathcal C\}.
\]
To prove Proposition~\ref{prop:neighbor-signs} we show that many sites in each block connect to distance $12b_0$ through one cluster. We then count the sites in other large clusters and average the signs of the small ones.

\subsubsection{Boundary conditions and magnetization}\label{sec:ord-inputs}
We first relate magnetization in the ordered phase to FK connection probabilities. For a finite $D\subset\Z^2$ and $y\in D$ write
\[
 n_{\rm ext}^D(y)=\#\{x\notin D:|x-y|_1=1\},\qquad
 \partial_{\rm in}D=\{y\in D:n_{\rm ext}^D(y)>0\}.
\]
Fixing the exterior spins to $+1$ adds a field $k n_{\rm ext}^D$ at coupling $k$. For $\mathbf h\ge0$, write
\[
 \langle\cdot\rangle_D^{+,\mathbf h}
 =\langle\cdot\rangle_{Q_D(k,g,\mathbf h+k n_{\rm ext}^D)},\qquad
 \langle\cdot\rangle_D^+=\langle\cdot\rangle_D^{+,0},\qquad
 \langle\cdot\rangle_D=\langle\cdot\rangle_{Q_D(k,g,0)} .
\]

On $D\times(\R/\Z)$ let $\phi_D$ denote the free FK measure with bridge rate $2k$ and death rate $g$~\cite{AKN1994,BG2009,Grimmett2008}. To obtain $\phi_D^+$, connect the inner endpoint of each bond leaving $D$ to the ghost vertex $\mathfrak g$ at rate $2k$. The Edwards--Sokal identities are
\begin{equation}\label{eq:ord-st-rep}
 \langle Z_xZ_y\rangle_D=\phi_D\bigl((x,0)\leftrightarrow(y,0)\bigr),\qquad\langle Z_x\rangle^+_D=\phi^+_D\bigl((x,0)\leftrightarrow\mathfrak g\bigr).
\end{equation}
The first follows from the time-zero spin law~\cite[Section~2.3, Eqs.~(2.10)--(2.11)]{BG2009} and the FK representation~\cite[Proposition~2.1.7 and Eq.~(2.1.23)]{Bjornberg2009}. For the second, add one site $z$ with zero transverse field and $n^D_{\rm ext}(y)$ bonds to each $y$~\cite{AKN1994}. Its spin is constant in time. By spin-flip symmetry,
\[
 \langle Z_xZ_z\rangle_{D\cup\{z\}}=\langle Z_x\mid Z_z=1\rangle_{D\cup\{z\}}=\langle Z_x\rangle_D^+ .
\]
The time line at $z$ thus serves as the ghost.

Enlarging the box moves the fixed spins farther from the center. The next lemma gives the resulting comparison of magnetizations.

\begin{lemma}[Domain monotonicity under plus boundary conditions]\label{lem:plus-mono}
Let $D\subseteq D'$ be finite subsets of $\Z^2$, let $x\in D$, $k\geq0$ and $\mathbf h\in[0,\infty)^{D'}$. Then, at coupling $k$,
\[
 \langle Z_x\rangle^{+,\mathbf h|_D}_D\geq\langle Z_x\rangle^{+,\mathbf h}_{D'} .
\]
\end{lemma}

\begin{proof}
In the Trotter Ising measure $\mu'$ on $D'$ with plus boundary conditions, fix all the spins in the added region to $+1$. For this increasing event $\mathcal E$, the FKG inequality gives
\[
 \mathcal E=\{\sigma_{y,t}=1\text{ for }(y,t)\in(D'\setminus D)\times\Z_T\},\qquad
 \mu'(\sigma_{x,0}\mid\mathcal E)\ge\mu'(\sigma_{x,0}).
\]
Each bond from $y\in D$ to $D'\setminus D$ now contributes $k/T$ to the field at $(y,t)$. The total field is
\[
 \frac{h_y+k n_{\rm ext}^{D'}(y)}T+\frac{k}T
    \#\{z\in D'\setminus D:|y-z|_1=1\}=\frac{h_y+k n_{\rm ext}^D(y)}T.
\]
Thus the conditional law on $D$ has plus boundary conditions. Take $T\to\infty$ using Lemma~\ref{lem:trotter-fk}\ref{it:B-tfk-law}.
\end{proof}

We use the boxes $B_R=\{0,\dots,2R\}^2$ centered at $o_R=(R,R)$ from Proposition~\ref{prop:Kstar}. Write $B_R(x)=x+\{-R,\dots,R\}^2$. The next lemma relates the plus boundary condition to the spontaneous magnetization $m^*$ of Definition~\ref{def:Kstar}.

\begin{lemma}[Magnetization and infinite-volume FK measures]\label{lem:ordered-inputs}
Fix $g>0$.
\begin{enumerate}[label=\textup{(O\arabic*)}]
\item\label{it:ord-plus} At every $k\ge0$, $\lim_{R\to\infty}\langle Z_{o_R}\rangle_{B_R}^+=m^*(k,g)$.
\item\label{it:ord-agree} Outside a countable set $\mathcal X_g$ of couplings, the free and wired infinite-volume FK measures coincide.
\item\label{it:ord-limits} For $k\notin\mathcal X_g$, $\phi_{B_R(0)}$ and $\phi^+_{B_R(0)}$ converge on local events to the free and wired measures, respectively. Both limits are invariant and mixing under spatial translations. Almost surely there is at most one unbounded cluster, and every space--time point $p$ satisfies
\[
 \phi_{\rm wired}(p\leftrightarrow\infty)=m^*(k,g).
\]
\item\label{it:ord-ghs} In a finite ferromagnetic Ising model with nonnegative fields the third joint cumulant satisfies $u_3(s_x,s_y,s_z)\le0$.
\end{enumerate}
\end{lemma}

\begin{proof}
For~\ref{it:ord-plus}, put $m_R^+(h)=\langle Z_{o_R}\rangle_{B_R}^{+,h\one}$. After aligning the centers, Lemmas~\ref{lem:plus-mono} and~\ref{lem:static-mono} give
\[
 m_{R+1}^+(h)\le m_R^+(h),\qquad m_R^+(h)\le m_R^+(h')\quad(0\le h\le h').
\]
At $h>0$ the infinite-volume state is unique~\cite[Section~6, before Eq.~(6.2)]{BG2009}. Thus $\lim_Rm_R^+(h)=m_\infty(k,g,h)$, the free boundary limit. By Proposition~\ref{prop:Kstar}\ref{it:prelim-Kstar-mono} and finite-volume continuity at $h=0$,
\[
 m^*(k,g)=\inf_{h>0}\inf_R m_R^+(h)
         =\inf_R\inf_{h>0}m_R^+(h)=\inf_Rm_R^+(0)=\lim_{R\to\infty}m_R^+(0),
\]
which proves~\ref{it:ord-plus}. Rescaling the time circle to length $g$ gives $m^*(k,g)=M_+^g(2k/g)$ in the normalization of~\cite[Eqs.~(1.1), (6.1)--(6.2)]{BG2009}.

For~\ref{it:ord-agree} and~\ref{it:ord-limits}, the free and wired limits, their agreement outside a countable set, uniqueness of the unbounded cluster and the percolation identity follow from~\cite[Remark~6.1 and Eq.~(6.5)]{BG2009}. Triviality of the tail $\sigma$-fields gives mixing under spatial translations.

To identify the limit for our plus boundary condition, let $\phi_R^{\rm w}$ wire the boundary at radius $R$. Under $\phi^+_{B_R(0)}$ the exterior endpoints of the outgoing bonds are identified. Boundary monotonicity gives, for increasing local events $A$ in the box,
\[
 \phi_{R+1}^{\rm w}(A)\le \phi^+_{B_R(0)}(A)\le \phi_R^{\rm w}(A).
\]
Both bounds converge to the wired limit. Part~\ref{it:ord-ghs} is the Griffiths--Hurst--Sherman (GHS) inequality~\cite{GHS1970}.
\end{proof}

The block estimates require bounds conditional on the edges outside a box. We record how such conditioning affects the finite FK measure $\phi_T^{G,k,\mathbf h}$ on the Trotter graph of Appendix~\ref{sec:static-fk}. We write $\phi_T^{G,k}$ when $\mathbf h=0$ and keep $g$ fixed.

On a finite multigraph $(V',E')$ let $\phi$ have cluster weight two and couplings $J_e\ge0$. For $\Gamma\subseteq E'$, write $\phi^\xi_\Gamma$ for the law on $\Gamma$ after identifying vertices connected by open edges in the exterior configuration $\xi$.

Write $\phi^0_\Gamma$ for free boundary conditions and $\phi^{\rm w}_\Gamma$ for the law identifying all vertices incident to exterior edges. Opening every exterior edge need not identify all these vertices. The following statements complement~\ref{fk:fkg}--\ref{fk:fe}.

\begin{enumerate}[label=\textup{(FK4)}]
\item\label{fk:D-dmp} \emph{Domain Markov property.} For any exterior configuration $\xi$ of positive probability,
\[
 \phi(\omega|_\Gamma\in\cdot\mid\omega|_{E'\setminus\Gamma}=\xi)=\phi^\xi_\Gamma.
\]
For an increasing event $A$ on $\Gamma$, every $\xi$, and every exterior event $\mathcal P$ of positive probability,
\[
 \phi^0_\Gamma(A)\leq\phi^\xi_\Gamma(A)\leq\phi^{\rm w}_\Gamma(A),\qquad
 \phi^0_\Gamma(A)\leq\phi(A\mid\mathcal P)\leq\phi^{\rm w}_\Gamma(A).
\]
Both inequalities reverse for decreasing events.
\end{enumerate}

\begin{proof}[Proof of~\ref{fk:D-dmp}]
We give the finite graph argument for~\cite[Lemmas~4.13--4.14]{Grimmett2006}. With $\xi$ fixed, let $k^\xi(\omega)$ count the clusters after identifying vertices connected through $\xi$. The weight on $\Gamma$ is proportional to
\[
 2^{k^\xi(\omega)}\prod_{e\in\Gamma}p_e^{\omega_e}(1-p_e)^{1-\omega_e},\qquad p_e=1-e^{-2J_e}.
\]
This proves the conditional law. For a partition $\Pi$, let $\phi^\Pi,k^\Pi$ denote the law and cluster count after identifying vertices in each part. If $\Pi_2$ merges parts of $\Pi_1$, opening an edge decreases $k^{\Pi_2}$ only if it also decreases $k^{\Pi_1}$. Thus
\[
 \frac{d\phi^{\Pi_2}}{d\phi^{\Pi_1}}(\omega)\ \propto\
 2^{k^{\Pi_2}(\omega)-k^{\Pi_1}(\omega)}
 \quad\text{is increasing in }\omega .
\]
Apply FKG under $\phi^{\Pi_1}$, first comparing free boundary conditions with $\xi$ and then $\xi$ with wired boundary conditions. Averaging over $\xi\in\mathcal P$ gives the conditional bounds.
\end{proof}

We will also condition on edges when some vertices have already been identified.
\begin{enumerate}[label=\textup{(FK5)}]
\item\label{ord:identifications} \emph{Prescribed identifications.} Given the exterior edges under $\phi^\Pi$, the FK law on $\Gamma$ uses the identifications generated by $\Pi$ and the open exterior paths. Thus for increasing $A$ on $\Gamma$ and exterior $\mathcal P$ of positive probability,
\[
 \phi^\Pi(A\mid\mathcal P)\ge\phi^0_\Gamma(A).
\]
The inequality reverses for decreasing events.
\end{enumerate}

Indeed, add a tree of auxiliary edges of coupling one in each part of $\Pi$. If $E_\Pi$ denotes their union and $\widehat\phi$ the enlarged FK law, then
\[
 \phi^\Pi(A\mid\mathcal P)=\widehat\phi(A\mid\mathcal P,\ \omega_e=1\text{ for all }e\in E_\Pi).
\]
Apply~\ref{fk:D-dmp} with these additional exterior edges.

\subsubsection{Two consequences of spontaneous magnetization}
We need a lower bound on free correlations at arbitrarily large distances and a lower bound on magnetization with plus boundary conditions. For the latter, let
\[
 I_{n,h}=\{0,\ldots,n\}\times\{0,\ldots,h\},\qquad
 P_{n,h}=\{y\notin I_{n,h}:\dist_1(y,I_{n,h})=1\}.
\]
Fix all spins in $P_{n,h}$ to $+1$. At coupling $k$ this gives $\langle\cdot\rangle^{\rm pin}_{n,h,k}=\langle\cdot\rangle_{I_{n,h}}^+$.

\begin{lemma}[Free correlations and magnetization with plus boundary conditions]\label{lem:ord-couplings}
One can choose $K_*(g)<u<v<K$ with $v\notin\mathcal X_g$. For any such choice let $p_u=m^*(u,g)>0$ and $a_v=m^*(v,g)>0$.
\begin{enumerate}
\item\label{it:ord-floor} At coupling $v$, for each integer $r\ge1$ the correlation is nondecreasing in $R\ge r$ and satisfies
\[
 \lim_{R\to\infty}\langle Z_{o_R}Z_{o_R+re_1}\rangle_{B_R}\ge a_v^2.
\]
\item\label{it:ord-pin} For $n,h\ge0$, $x\in I_{n,h}$ and $k\ge u$, $\langle Z_x\rangle^{\rm pin}_{n,h,k}\ge p_u$.
\end{enumerate}
\end{lemma}

\begin{proof}
The choice is possible by~\ref{it:ord-agree} and positivity follows from Proposition~\ref{prop:Kstar}. For~\ref{it:ord-floor}, monotonicity follows from Lemma~\ref{lem:static-mono}. Translate the center to $0$ and write $\phi_v$ for the common infinite-volume FK law at $v$.

For $R\ge n\ge r$, a connection inside $B_n(0)$ suffices for a connection in $B_R(0)$. Using~\eqref{eq:ord-st-rep} and taking $R\to\infty$ first gives
\[
 \lim_{R\to\infty}\langle Z_{o_R}Z_{o_R+re_1}\rangle_{B_R}
 \ge\lim_{n\to\infty}\phi_v\big((0,0)\leftrightarrow(re_1,0)\text{ inside }B_n(0)\big)
 =\phi_v\big((0,0)\leftrightarrow(re_1,0)\big).
\]
By~\ref{it:ord-limits}, two points in unbounded clusters are connected. Positive association~\cite[Theorem~2.2.14]{Bjornberg2009} passes to the limit by approximating each connection to infinity by a connection to $\partial_{\rm in} B_n(0)$. Hence
\[
 \phi_v\big((0,0)\leftrightarrow(re_1,0)\big)
 \ge\phi_v\big((0,0)\leftrightarrow\infty\big)\phi_v\big((re_1,0)\leftrightarrow\infty\big)=a_v^2.
\]
For~\ref{it:ord-pin}, enclose $I_{n,h}$ in $B_R(x)$. Lemma~\ref{lem:plus-mono}, \ref{it:ord-plus} and monotonicity in $k$ give
\[
 \langle Z_x\rangle^{\rm pin}_{n,h,k}\ge\lim_{R\to\infty}\langle Z_x\rangle_{B_R(x)}^+=m^*(k,g)\ge p_u.
\]
\end{proof}

We fix such $u,v$ for the rest of this appendix, and put
\begin{equation}\label{eq:ord-mtau}
 m=\tfrac12\min(1,p_u,a_v^2),\qquad\tau=2m^2(v-u).
\end{equation}
Then $0<m\leq\frac12$ and $\tau>0$.
The factor $m$ will control the number of sites connected to a distant boundary. The factor $\tau$ will give the exponential rate in the crossing estimate.

From here on we measure spatial distance by $|x-y|_\infty$, using periodic distances on the torus. A path inside $D$ uses only edges with both endpoints in $D\times\Z_T$. In continuous time we use $D\times(\R/\Z)$. Such paths cannot visit the ghost. An exterior edge of $D$ is any edge with at least one endpoint outside $D\times\Z_T$.

Write $\partial B_j(x)=\{y:|y-x|_\infty=j\}$. In a connection event a set of sites includes all times above those sites. Define
\[
 A_j(x)=\{(x,0)\leftrightarrow\partial B_j(x)\text{ inside }B_j(x)\}.
\]
Stopping a path when it first reaches distance $j$ gives $A_{j'}(x)\subseteq A_j(x)$ for $j'\ge j$.

\begin{lemma}[Connection from a site to distance $r$]\label{lem:ord-seed}
For every integer $r\ge1$ there are $R_r\ge r$ and $T_{\rm seed}(r)$ such that
\[
 \phi_T^{B_{R_r},K}\big(A_r(o_{R_r})\big)\ge 3m/4\qquad (T\ge T_{\rm seed}(r)).
\]
\end{lemma}

\begin{proof}
Choose $R_r$ so that the correlation in Lemma~\ref{lem:ord-couplings}\ref{it:ord-floor} exceeds $3m/4$, using $a_v^2\ge2m$. With $x=o_{R_r}$, monotonicity~\ref{fk:mono} and Lemma~\ref{lem:trotter-fk}\ref{it:B-tfk-conn} give, for sufficiently large $T$,
\[
 \phi_T^{B_{R_r},K}(A_r(x))\ge\phi_T^{B_{R_r},v}\big((x,0)\leftrightarrow(x+re_1,0)\big)>3m/4 .
\]
\end{proof}

\subsubsection{A longitudinal field along a row}
To prove that a wide rectangle is likely to contain a vertical crossing, we will first add fields along its top and bottom rows. To remove them we need to know how much a distant plus boundary changes the magnetization on a row carrying a positive field.

At coupling $v$, put $\ell_R=\{0,\ldots,2R\}\times\{R\}$. Use $\langle\cdot\rangle_R^{0,s}$ and $\langle\cdot\rangle_R^{+,s}$ for the free and plus states on $B_R$ with field $s\one_{\ell_R}$. By Lemma~\ref{lem:static-mono},
\[
 0\le d_R(s):=\langle Z_{o_R}\rangle_R^{+,s}-\langle Z_{o_R}\rangle_R^{0,s}\le1 .
\]

\begin{lemma}[Influence of the boundary on a row with positive field]\label{lem:ord-line}
For $v$ as in Lemma~\ref{lem:ord-couplings} and $\tau$ as in~\eqref{eq:ord-mtau},
\[
 \lim_{R\to\infty} d_R(s)=0\quad(0<s\le v),\qquad
 \int_0^v d_{r_{\rm st}}(s)\,ds\le\tau/8\quad\text{for some integer }r_{\rm st}\ge1 .
\]
\end{lemma}

A positive field on widely separated sites favors the plus phase. We first identify the limiting spin laws at zero field. We then compute how the field changes the relative weights of the two phases.

Translate $o_R$ to $0$, so $B_R$ becomes $B_R(0)$ and $\ell_R$ lies on the horizontal axis. Write $z_{x,\theta}$ for the space--time spin. Under the common infinite-volume FK measure $\phi_v$, assign independent uniform signs to the bounded clusters. Give the unbounded cluster sign $+1$ or $-1$ to obtain $\mu_+$ or $\mu_-$, respectively. Set $\mu_{\rm f}=(\mu_++\mu_-)/2$.

\begin{lemma}[Limits of the spin laws at zero field]\label{lem:ord-spin-limits}
At coupling $v$ the free and plus spin laws on $B_R(0)$ converge on finite lists of space--time points to $\mu_{\rm f}$ and $\mu_+$, respectively. Writing $z_\Lambda$ for the product over a finite list $\Lambda$, we have
\begin{equation}\label{eq:ord-factorize}
 \mu_\pm\bigl(z_{\Lambda_1}z_{\Lambda_2+ne_1}\bigr)-\mu_\pm(z_{\Lambda_1})\,\mu_\pm(z_{\Lambda_2})\to0\qquad(n\to\infty).
\end{equation}
Both conclusions also hold for products containing factors $e^{t\bar z_x}$, where $\bar z_x=\int_0^1 z_{x,\theta}\,d\theta$ and $t$ is fixed.
\end{lemma}

\begin{proof}
Fix a finite list $\Lambda$ inside $B_n(0)$ and group its points by open connections inside that box. Only groups reaching $\partial B_n(0)$ can merge outside. Let $E_n$ be the event that at least two groups reach this boundary. By uniqueness of the unbounded cluster,
\[
 \phi_v(E_n)\longrightarrow0 .
\]
Indeed, each bounded cluster meeting $\Lambda$ eventually stays inside the box. Points of $\Lambda$ in the unbounded cluster are eventually connected inside it. For fixed $n$ the grouping and boundary connections are local, so by~\ref{it:ord-limits},
\[
 \lim_{R\to\infty}\phi_{B_R(0)}(E_n)=
 \lim_{R\to\infty}\phi^+_{B_R(0)}(E_n)=\phi_v(E_n).
\]
Off $E_n$ exterior connections cannot change the grouping. Assigning independent uniform signs to its groups gives the free limit as $n\to\infty$.

For the plus limit we must also identify the group connected to the ghost. For $p=(x,\theta)\in\Lambda$, time translation and~\eqref{eq:ord-st-rep} give
\[
 \phi^+_{B_R(0)}(p\leftrightarrow\mathfrak g)=\langle Z_x\rangle^+_{B_R(0)}
 \longrightarrow a_v .
\]
The limit follows from Lemma~\ref{lem:plus-mono} and~\ref{it:ord-plus} applied to $B_{R-|x|_\infty}(x)\subseteq B_R(0)\subseteq B_{R+|x|_\infty}(x)$. A connection to the ghost must reach $\partial B_n(0)$. Consequently
\[
 \lim_{R\to\infty}\phi^+_{B_R(0)}(p\leftrightarrow\partial B_n(0),\ p\not\leftrightarrow\mathfrak g)
 =\phi_v(p\leftrightarrow\partial B_n(0))-a_v\xrightarrow[n\to\infty]{}0.
\]
Summing over the list shows that assigning $+1$ to the group reaching the boundary gives the plus limit.

For~\eqref{eq:ord-factorize}, surround each list by a box of radius $l$. In each box assign the prescribed sign to all groups reaching its boundary and average over the other signs. Denote the resulting conditional moments by $f_{1,l},f_{2,l}$, with the second box translated by $ne_1$.

When the boxes are disjoint these local averages give the joint conditional moment unless a bounded cluster from one list reaches its box boundary. Thus
\[
 \left|\mu_\pm(z_{\Lambda_1}z_{\Lambda_2+ne_1})-\phi_v(f_{1,l}f_{2,l})\right|
 \le 2\sum_{i=1}^2\sum_{p\in\Lambda_i}
 \phi_v(p\leftrightarrow\partial B_l(0),\ p\not\leftrightarrow\infty).
\]
The same bound applies to each individual moment. At fixed $l$, mixing in~\ref{it:ord-limits} factorizes the average of the two local functions as $n\to\infty$. The right-hand side tends to zero as $l\to\infty$.

For the last assertion expand
\[
 e^{t\bar z_x}=\sum_{k\ge0}\frac{t^k}{k!}\int_{[0,1]^k}\prod_{i=1}^k z_{x,\theta_i}\,d\theta_1\cdots d\theta_k.
\]
Each series is bounded absolutely by $e^{|t|}$, so the two limits pass through the integrals and sums.
\end{proof}

\begin{proof}[Proof of Lemma~\ref{lem:ord-line}]
It suffices to bound the boundary influence when the field acts on finitely many sites of the row. Write $M_R(\mathbf h)$ for the central magnetization with free boundary and put
\[
 b_y=v n_{\rm ext}^{B_R(0)}(y),\qquad
 \tilde d_R(\mathbf h)=M_R(\mathbf h+\mathbf b)-M_R(\mathbf h).
\]
Increasing any $h_x\ge0$ can only decrease this difference. Indeed, in the Trotter approximation $\bar z_x^{(T)}=T^{-1}\sum_{\theta\in\Z_T}z_{x,\theta}$, differentiation gives
\[
 \partial_{h_x}\tilde d_R^{(T)}(\mathbf h)=
 \int_0^1\sum_y b_y\,u_{3,\mathbf h+\lambda\mathbf b}
       (z_{0,0},\bar z_x^{(T)},\bar z_y^{(T)})\,d\lambda\le0 .
\]
Multilinearity and GHS~\ref{it:ord-ghs} give the sign. Pass to the limit by Lemma~\ref{lem:trotter-fk}. For any finite subset $S$ of the translated central row and $0<t\le s$, once the box contains $S$ we obtain
\begin{equation}\label{eq:ord-line-reduction}
 0\leq d_R(s)\leq\tilde d_R(t\one_S).
\end{equation}

The field on $S$ multiplies the zero-field weight by $W_S=\exp(t\sum_{x\in S}\bar z_x)$~\cite[Eq.~(2.4)]{BG2009}. Applying Lemma~\ref{lem:ord-spin-limits} to the two normalized expectations in~\eqref{eq:ord-line-reduction} yields
\[
 \limsup_{R\to\infty}d_R(s)
 \le \frac{\mu_+(z_{0,0}W_S)}{\mu_+(W_S)}-\frac{\mu_{\rm f}(z_{0,0}W_S)}{\mu_{\rm f}(W_S)}.
\]
For one site let $w_\pm(t)=\mu_\pm(e^{t\bar z_0})$. Only the unbounded cluster contributes to the mean spin, so
\[
 w_\pm(0)=1,\qquad w_\pm'(0)=\pm a_v .
\]
Fix $0<t\le s$ small enough that $w_+(t)>w_-(t)>0$. Take $S=\{n_1e_1,\ldots,n_ke_1\}$ with $0<n_1<\cdots<n_k$. Send $n_k$ to infinity first, then $n_{k-1}$, down to $n_1$. At each step~\eqref{eq:ord-factorize} separates one factor, giving
\[
 \mu_\pm(W_S)\longrightarrow w_\pm(t)^k,\qquad
 \mu_\pm(z_{0,0}W_S)\longrightarrow\pm a_v w_\pm(t)^k.
\]
Substitute these limits using $\mu_{\rm f}=(\mu_++\mu_-)/2$. For every $k$,
\[
 0\leq\limsup_{R\to\infty}d_R(s)
 \leq a_v-a_v\frac{w_+(t)^k-w_-(t)^k}{w_+(t)^k+w_-(t)^k}
 =\frac{2a_v w_-(t)^k}{w_+(t)^k+w_-(t)^k}.
\]
The right-hand side vanishes as $k\to\infty$. Since $0\le d_R\le1$, dominated convergence gives the integral bound.
\end{proof}

\subsubsection{Crossings of a rectangle}\label{sec:ord-static}
For a wide rectangle $S$ we will bound the probability that no open path joins its bottom and top rows. A path may start and end at any times. For $S=\{x_0,\ldots,x_0+n\}\times\{y_1,\ldots,y_2\}$, write
\[
 \mathrm{Cr}(S)=\big\{\{x_0,\ldots,x_0+n\}\times\{y_1\}
 \leftrightarrow\{x_0,\ldots,x_0+n\}\times\{y_2\}\text{ inside }S\big\}.
\]
We will apply fields along two rows outside $S$. The conditions below keep those rows far enough from $S$ to apply Lemma~\ref{lem:ord-line}.

\begin{lemma}[Exponential bound on the probability of a failed crossing]\label{lem:ord-surface}
Let $n$, $h$, $p$, $q$, $x_0$, $y_0$, $N_1$ and $H_1$ be integers, and let
\[
 \Lambda=I_{N_1,H_1},\qquad I=(x_0,y_0)+I_{n,h},\qquad S=(x_0,y_0+p)+I_{n,q-p}.
\]
Suppose that
\[
 1\le x_0,\quad x_0+n<N_1,\quad r_{\rm st}<y_0,\quad y_0+h+r_{\rm st}<H_1 ,
\]
\[
 r_{\rm st}<p<q<h-r_{\rm st},\qquad 16v\max(h+1,r_{\rm st})\le\tau(n+1).
\]
Then
\[
 \limsup_{T\to\infty}\phi_T^{\Lambda,v}\bigl(\mathrm{Cr}(S)^c\bigr)\leq e^{-\tau(n+1)/4}.
\]
\end{lemma}

The key comparison is between two boundary conditions. Reversing the spins just below $I$ rules out connections between oppositely fixed spins in the FK expansion. Write $P$ for the translate of $P_{n,h}$ surrounding $I$ and $P_-$ for its bottom row. Fix the spins in $P$ at all times according to
\[
 \sigma^+_{x,t}=1,\qquad \sigma^\mp_{x,t}=1-2\one_{\{x\in P_-\}}\qquad(x\in P).
\]
Let $\mu^+_k,\mu^\mp_k$ and $Z^+_T(k),Z^\mp_T(k)$ be the corresponding Trotter Ising laws and partition functions. Temporal bonds in $I$ have coupling $J_T$. Spatial bonds meeting $I$ have coupling $k/T$.

\begin{lemma}[Reversing the bottom boundary spins]\label{lem:ord-ratio}
For the rectangle $I$ above and $\tau$ from~\eqref{eq:ord-mtau},
\[
 \liminf_{T\to\infty}\log\frac{Z^+_T(v)}{Z^\mp_T(v)}\ge\tau(n+1).
\]
\end{lemma}

\begin{proof}
Differentiate with respect to the spatial coupling. Summing over the bonds $\{a,a'\}$ meeting $I$ gives
\[
 \partial_k\log\frac{Z^+_T(k)}{Z^\mp_T(k)}=\frac1T\sum_{t\in\Z_T}\sum_{\{a,a'\}}\bigl(\mu^+_k(\sigma_{a,t}\sigma_{a',t})-\mu^\mp_k(\sigma_{a,t}\sigma_{a',t})\bigr).
\]
The exterior spins induce fields $\gamma,\gamma'$ on $I\times\Z_T$ with $|\gamma'|\le\gamma$. For independent samples $\sigma,\sigma'$ under the two laws, Ginibre's inequality~\cite[Proposition~3]{Ginibre1970} gives, with $\sigma_A=\prod_{\alpha\in A}\sigma_\alpha$,
\[
 (\mu^+_k\otimes\mu^\mp_k)\big[(\sigma_A\pm\sigma'_A)(\sigma_B\pm\sigma'_B)\big]\ge0
\]
for all four sign choices. Indeed, the field term at $\alpha$ equals
\[
 \gamma_\alpha\sigma_\alpha+\gamma'_\alpha\sigma'_\alpha
 =\tfrac12(\gamma_\alpha+\gamma'_\alpha)(\sigma_\alpha+\sigma'_\alpha)
 +\tfrac12(\gamma_\alpha-\gamma'_\alpha)(\sigma_\alpha-\sigma'_\alpha).
\]
Both coefficients are nonnegative, and the pair couplings agree. Expanding the joint weight thus reduces the inequality to condition (Q3) for Ising spins~\cite[Eq.~(1.2), Example~4 and Model~1]{Ginibre1970}.

For singleton sets take opposite signs. Expanding the product with each sign choice gives
\begin{equation}\label{eq:ord-ginibre}
 \bigl|\mu^+_k(\sigma_\alpha)\mu^\mp_k(\sigma_{\alpha'})-\mu^+_k(\sigma_{\alpha'})\mu^\mp_k(\sigma_\alpha)\bigr|\leq\mu^+_k(\sigma_\alpha\sigma_{\alpha'})-\mu^\mp_k(\sigma_\alpha\sigma_{\alpha'}).
\end{equation}
Taking $B=\varnothing$ yields $|\mu^\mp_k(\sigma_\alpha)|\le\mu^+_k(\sigma_\alpha)$, which also gives~\eqref{eq:ord-ginibre} for a bond to a fixed spin. Hence every summand in the derivative is nonnegative.

Fix a time $t$ and a column $x$ of $I$. Along this column put
\[
 \alpha_i=((x,y_0-1+i),t),\qquad m_i^+=\mu_k^+(\sigma_{\alpha_i}),\qquad
 m_i^\mp=\mu_k^\mp(\sigma_{\alpha_i})\qquad(0\le i\le h+2).
\]
If all $m_i^+>0$, put $\rho_i=m_i^\mp/m_i^+$. The left side of~\eqref{eq:ord-ginibre} for $\alpha_i,\alpha_{i+1}$ is $m_i^+m_{i+1}^+|\rho_i-\rho_{i+1}|$. Since $\rho_0=-1$ and $\rho_{h+2}=1$,
\[
 \sum_{i=0}^{h+1}m_i^+m_{i+1}^+|\rho_i-\rho_{i+1}|
 \ge(\min_i m_i^+)^2\,|\rho_{h+2}-\rho_0|=2(\min_i m_i^+)^2 .
\]
By~\eqref{eq:ord-ginibre} this bounds the column's contribution from below. If any $m_i^+$ vanishes, the same lower bound is zero and follows from nonnegativity. By time translation, $\mu^+_k(\sigma_{y,t})=\mu^+_k(\sigma_{y,0})=:m_T(y;k)$. Summing the vertical contributions yields
\[
 \partial_k\log\frac{Z^+_T(k)}{Z^\mp_T(k)}\geq2\sum_{x=x_0}^{x_0+n}\min_{y_0\leq y\leq y_0+h}m_T((x,y);k)^2 .
\]
For $k\in[u,v]$, Lemmas~\ref{lem:trotter-fk}\ref{it:B-tfk-conn} and~\ref{lem:ord-couplings}\ref{it:ord-pin} imply
\[
 \lim_{T\to\infty}m_T((x,y);k)=\langle Z_{(x-x_0,y-y_0)}\rangle^{\rm pin}_{n,h,k}\ge p_u\ge m.
\]
In the Edwards--Sokal expansion the reversed boundary permits exactly the configurations with no open path from $P_-$ to $P\setminus P_-$ through $I$. Their weights are unchanged, so $Z^\mp_T(u)\le Z^+_T(u)$. Integrating and applying Fatou's lemma gives
\[
 \liminf_{T\to\infty}\log\frac{Z^+_T(v)}{Z^\mp_T(v)}
 \ge 2(n+1)\int_u^v m^2\,dk=\tau(n+1).
\]
\end{proof}

Let $\mathcal F$ be the union of the top and bottom rows of $I$. Deleting the bonds to the left and right boundary spins leaves a field on $\mathcal F$. We next bound how much the probability of a missing crossing increases when we remove this field.

For $\lambda\in[0,v]$ let $\psi^\lambda$ denote the FK measure on the Trotter graph of $\Lambda$ at coupling $v$, with ghost edges of coupling $\lambda/T$ on $\mathcal F\times\Z_T$ only. Thus $\psi^0=\phi_T^{\Lambda,v}$ on the original edges. Write $\mathcal D=\mathrm{Cr}(S)^c$.

\begin{lemma}[Removing the fields on the two rows]\label{lem:ord-remove-rows}
Under the hypotheses of Lemma~\ref{lem:ord-surface}, let $d^{(T)}_{r_{\rm st}}$ be the Trotter approximation to the difference in Lemma~\ref{lem:ord-line}. Then
\[
 \log\phi_T^{\Lambda,v}(\mathcal D)=\log\psi^0(\mathcal D)\leq\log\psi^v(\mathcal D)+2(n+1)\int_0^vd^{(T)}_{r_{\rm st}}(\lambda)\,d\lambda+4r_{\rm st}v .
\]
\end{lemma}

\begin{proof}
We express the logarithmic derivative in terms of connections to $\mathfrak g$. For a single ghost edge $\{\alpha,\mathfrak g\}$ with coupling $J$, sum its two FK weights, multiplying both by $e^J$. Relative to the graph without this edge, the factor is
\[
 \begin{cases}
 e^J &\text{if }\alpha\leftrightarrow\mathfrak g\text{ without this edge},\\
 e^J(e^{-2J}+\tfrac12(1-e^{-2J}))=\cosh J &\text{otherwise}.
 \end{cases}
\]
The logarithmic derivative is $1$ or $\tanh J$, respectively, the conditional probability of connection to the ghost. Since $\mathcal D$ depends only on edges inside $S$, this calculation applies to both the numerator and denominator of $\psi^\lambda(\mathcal D)$. Summing over ghost edges gives
\[
 -\partial_\lambda\log\psi^\lambda(\mathcal D)=\frac1T\sum_{y\in\mathcal F}\sum_{t'\in\Z_T}\Bigl[\psi^\lambda\bigl((y,t')\leftrightarrow\mathfrak g\bigr)-\psi^\lambda\bigl((y,t')\leftrightarrow\mathfrak g\mid\mathcal D\bigr)\Bigr].
\]

For $y=(x_0+i,y')\in\mathcal F$ with $r_{\rm st}\le i\le n-r_{\rm st}$, set $B=B_{r_{\rm st}}(y)$. The assumptions on the margins give
\[
 B_{r_{\rm st}+1}(y)\subseteq\Lambda,\qquad B\cap S=\varnothing,\qquad
 B\cap\mathcal F=\ell,
\]
where $\ell$ is the translate of the central row $\ell_{r_{\rm st}}$. Let $E_y$ consist of all edges incident to $B\times\Z_T$, including ghost edges. Thus $\mathcal D$ is an exterior event for $E_y$.

Using only $E_y$, let $\mathcal A_0$ require a connection from $(y,t')$ to the ghost. Let $\mathcal A_1$ also allow a connection to the outer endpoint of any bond leaving $B$. Stopping the path at its first exit gives
\[
 \mathcal A_0\subseteq\{(y,t')\leftrightarrow\mathfrak g\}\subseteq\mathcal A_1 .
\]
Apply~\ref{fk:D-dmp} to $\mathcal A_0$ conditional on $\mathcal D$ and to $\mathcal A_1$ without conditioning. This gives
\[
 \psi^\lambda((y,t')\leftrightarrow\mathfrak g)-
 \psi^\lambda((y,t')\leftrightarrow\mathfrak g\mid\mathcal D)
 \le\phi^{\rm w}_{E_y}(\mathcal A_1)-\phi^0_{E_y}(\mathcal A_0).
\]
Under the free law the outer endpoints have degree one and do not affect $\mathcal A_0$. Wiring identifies them with the ghost, which has incident edges outside $E_y$. Parallel ghost couplings add since $e^{-2J}e^{-2J'}=e^{-2(J+J')}$. The two fields at $z\in B$ are therefore
\[
 \frac{\lambda\one_\ell(z)+v n_{\rm ext}^B(z)}{T}
 \quad\text{and}\quad \frac{\lambda\one_\ell(z)}{T}.
\]
By~\eqref{eq:B-es} and time translation the difference of connection probabilities equals $d^{(T)}_{r_{\rm st}}(\lambda)$. At most $4r_{\rm st}$ sites near the ends of the rows remain. Bounding each contribution there by one yields
\[
 -\partial_\lambda\log\psi^\lambda(\mathcal D)
 \le 2(n+1)d^{(T)}_{r_{\rm st}}(\lambda)+4r_{\rm st}.
\]
Integration over $[0,v]$ proves the claim.
\end{proof}

\begin{proof}[Proof of Lemma~\ref{lem:ord-surface}]
First bound $\psi^v(\mathcal D)$ using Lemma~\ref{lem:ord-ratio}. Delete the $2(h+1)$ spatial bonds to the left and right boundary spins, writing $Z_T^{+,\rm c},Z_T^{\mp,\rm c}$ for the resulting partition functions. Each deleted bond contributes at most $v$ in absolute value after summing over time, so
\[
 \frac{Z_T^{\mp,\rm c}(v)}{Z_T^{+,\rm c}(v)}
 \le e^{4(h+1)v}\frac{Z_T^\mp(v)}{Z_T^+(v)} .
\]
Define $\psi_I^v$ directly on the Trotter graph of $I$, with free spatial boundary and the same two row fields. In the Edwards--Sokal expansion the ratio on the left equals $\psi_I^v(\mathcal N)$, where
\[
 \mathcal N=\{\text{no open path inside }I\text{ joins bottom and top vertices with open ghost edges}\}.
\]
A bottom-to-top path crosses $S$. Take its first visit to row $y_0+q$ and the last visit to row $y_0+p$ preceding it. Thus $\mathcal D\subseteq\mathcal N$. Enlarging the graph from $I$ to $\Lambda$ decreases the probability of $\mathcal D$ by~\ref{fk:mono}. Hence
\[
 \psi^v(\mathcal D)\le\psi_I^v(\mathcal D)\le\psi_I^v(\mathcal N)
 \le e^{4(h+1)v}\frac{Z_T^\mp(v)}{Z_T^+(v)} .
\]
By Lemma~\ref{lem:ord-ratio} and the width assumption,
\[
 \limsup_{T\to\infty}\log\psi^v(\mathcal D)\leq4(h+1)v-\tau(n+1)\leq-\tfrac34\tau(n+1).
\]
Next, $0\le d_{r_{\rm st}}^{(T)}(\lambda)\le1$ by~\ref{fk:mono}. Lemma~\ref{lem:trotter-fk}\ref{it:B-tfk-conn} and dominated convergence give
\[
 \lim_{T\to\infty}\int_0^v d_{r_{\rm st}}^{(T)}(\lambda)\,d\lambda
 =\int_0^v d_{r_{\rm st}}(\lambda)\,d\lambda\le\tau/8
\]
by Lemma~\ref{lem:ord-line}. Removing both fields by Lemma~\ref{lem:ord-remove-rows} now gives
\[
 \limsup_{T\to\infty}\log\phi_T^{\Lambda,v}(\mathcal D)
 \le-\tfrac34\tau(n+1)+2(n+1)\tfrac{\tau}{8}+4r_{\rm st}v
 \le-\tfrac14\tau(n+1).
\]
\end{proof}

We need crossings that start near a given site. First we find a short interval of possible starting sites. We can then translate the rectangle to place this interval where it is needed.

\begin{lemma}[A crossing from a short interval]\label{lem:interval}
Assume the hypotheses of Lemma~\ref{lem:ord-surface}. For a subset $W$ of the bottom row of $S$, set
\[
 \mathcal D_W=\{W\not\leftrightarrow\text{top row of }S\text{ inside }S\}.
\]
For $T\ge T_*$ and each integer $1\le a\le n+1$ there is an interval $W$ of $a$ consecutive sites with
\[
 \phi_T^{\Lambda,v}(\mathcal D_W)\le e^{-\tau a/10}.
\]
At fixed $g,u,v$, the threshold $T_*$ depends only on the rectangles $\Lambda,I,S$.
\end{lemma}

\begin{proof}
Partition the bottom row into $k=\lceil(n+1)/a\rceil$ intervals $W_i$ of length $a$, except possibly the last. The events $\mathcal D_{W_i}$ are decreasing. By FKG and Lemma~\ref{lem:ord-surface}, for all sufficiently large $T$,
\[
 \prod_i\phi_T^{\Lambda,v}(\mathcal D_{W_i})\le
 \phi_T^{\Lambda,v}\Big(\bigcap_i\mathcal D_{W_i}\Big)
 =\phi_T^{\Lambda,v}(\mathrm{Cr}(S)^c)\le e^{-\tau(n+1)/5}.
\]
Since $k\le2(n+1)/a$, at least one factor is at most $e^{-\tau(n+1)/(5k)}\le e^{-\tau a/10}$. Extending this interval to length $a$ can only decrease the probability.
\end{proof}

Write $\mathrm{LC}_s(x)$ for the event that an open path starts within distance $s/4$ of $x$ and reaches distance $2s$. Stopping at the first visit to $\partial B_{2s}(x)$ shows that
\[
 \mathrm{LC}_s(x)=\{B_{\lfloor s/4\rfloor}(x)\leftrightarrow\partial B_{2s}(x)\text{ inside }B_{2s}(x)\}.
\]

\begin{lemma}[An open path from near the center to distance $2s$]\label{lem:ord-face}
There are integers $A_{\rm f}\ge3$, $s_{\rm f}\ge16$ and constants $C_{\rm f},c_{\rm f}>0$ such that for each integer $s\ge s_{\rm f}$ and all $T\ge T_{\rm f}(s)$,
\[
 \phi_T^{B_{A_{\rm f}s},K}\big(\mathrm{LC}_s(o_{A_{\rm f}s})^c\big)\le C_{\rm f}e^{-c_{\rm f}s}.
\]
\end{lemma}

\begin{proof}
Take $s_{\rm f}=\max(16,2r_{\rm st}+3)$, $A_{\rm f}=\lceil48v/\tau\rceil+4$ and $a=\lceil s/8\rceil$. To obtain a vertical crossing of height $2s$, take
\begin{gather*}
 p=r_{\rm st}+1,\qquad q=p+2s,\qquad h=q+r_{\rm st}+1,\qquad n+1=\max(\lceil48vs/\tau\rceil,a),\\
 x_0=1,\qquad N_1=n+2,\qquad y_0=r_{\rm st}+1,\qquad H_1=y_0+h+r_{\rm st}+1.
\end{gather*}
The margins hold by construction. Both width conditions in Lemma~\ref{lem:ord-surface} follow from
\[
 h+1=2s+2r_{\rm st}+3\le3s,\qquad \tau(n+1)\ge48vs.
\]
By Lemma~\ref{lem:interval}, for $T\ge T_{\rm f}(s):=T_*$ there is an interval $W$ of length $a$ with $\phi_T^{\Lambda,v}(\mathcal D_W)\le e^{-\tau a/10}$. Translate its left endpoint to $o_{A_{\rm f}s}$. The translated rectangle fits inside $B_{A_{\rm f}s}$ since
\[
 n+2\le 48vs/\tau+2+s\le A_{\rm f}s,\quad y_0+p\le s,\quad H_1-(y_0+p)\le3s .
\]
Each crossing from $W$ starts within $a-1\le s/4$ of the center and reaches vertical distance $2s$. Increasing the domain and coupling can only increase this probability by~\ref{fk:mono}. Hence
\[
 \phi_T^{B_{A_{\rm f}s},K}\big(\mathrm{LC}_s(o_{A_{\rm f}s})^c\big)
 \le\phi_T^{\Lambda,v}(\mathcal D_W)\le e^{-\tau a/10}\le e^{-\tau s/80}.
\]
\end{proof}

\subsubsection{Local uniqueness of long FK connections}
Lemma~\ref{lem:ord-face} gives a path from near the center to distance $2s$. To use that path to extend a connection from a given site, we must show that the two paths usually belong to the same cluster within a larger box.

For integers $s\ge2$ and $A\ge1$, let $\mathrm{TA}^A_s(c)$ be the event that some $p,q\in B_{\lfloor s/2\rfloor}(c)\times\Z_T$ satisfy
\[
 p\leftrightarrow\partial B_s(c),\quad q\leftrightarrow\partial B_s(c)
 \quad\text{inside }B_s(c),\qquad
 p\not\leftrightarrow q\quad\text{inside }B_{As}(c).
\]
Identifications affect the FK probabilities. Every path in this event must use open edges of the original graph.

\begin{lemma}[Local uniqueness]\label{lem:ord-unique}
There are integers $A_{\rm u}\ge1$, $s_{\rm u}\ge2$ and a constant $C_{\rm u}$ such that for each integer $s\ge s_{\rm u}$ and all $T\ge T_{\rm u}(s)$,
\[
 \PP^\Pi\big(\mathrm{TA}^{A_{\rm u}}_s(o_{A_{\rm u}s})\big)\le C_{\rm u}s^{-3}.
\]
Here $\PP^\Pi$ is the FK law at $K$ on the Trotter graph of $B_{A_{\rm u}s}$, with any partition $\Pi$ of its vertices as in~\ref{ord:identifications}. The threshold $T_{\rm u}(s)$ is uniform in $\Pi$.
\end{lemma}

We prove the lemma by revealing the edges from the outside in. As the radius decreases, two clusters reaching the current boundary can merge, or one may fail to reach the next boundary. We bound the expected number of clusters left after each step.

Translate the center to $0$ and abbreviate $\mathrm{TA}^{A_{\rm u}}_s(0)$ by $\mathrm{TA}_s(0)$. Write $\PP,\EE$ for probability and expectation under $\PP^\Pi$. For an integer $s/2<j\le3s/4$, reveal the edges whose two spatial endpoints have distance at least $j$ from $0$. Let $\mathcal H_j$ denote the information revealed. Set
\[
 N_j=\#\{\text{clusters of revealed open edges meeting both }\partial B_j(0)\text{ and }\partial B_s(0)\}.
\]
After its last visit to $\partial B_j(0)$, each of the two paths in $\mathrm{TA}_s(0)$ stays in the revealed region. Their final segments must belong to different clusters, so
\begin{equation}\label{eq:ord-TA-reduction}
 \mathrm{TA}_s(0)\subseteq\{N_j\ge2\}\qquad (s/2<j\le3s/4).
\end{equation}

We will need conditional bounds that hold for every configuration of the other edges. The two possible conditional opening probabilities of an FK edge of coupling $J_e$ are $\tanh J_e$ and $1-e^{-2J_e}$, according to whether its endpoints are disconnected or connected without it. Thus
\[
 \PP(\text{all temporal edges at }x\text{ are open}\mid\text{other edges})
 \ge(\tanh J_T)^T=e^{-2g}.
\]
We call such a time line open. For a spatial bond and a time set $\Theta\subseteq\Z_T$, the conditional probability of an open copy at some $t\in\Theta$ is at least
\begin{equation}\label{eq:ord-entry-times}
 1-(1-\tanh(K/T))^{|\Theta|}
 \geq 1-e^{-K|\Theta|/T}\geq (1-e^{-K})|\Theta|/T .
\end{equation}
We used $1-\tanh x=e^{-x}/\cosh x$ and concavity of $t\mapsto1-e^{-Kt}$ on $[0,1]$. The probability that every copy in $\Theta$ is closed is at least $e^{-2K|\Theta|/T}$. These bounds follow by conditioning on one edge at a time.

We first locate open time lines on $\partial B_j(0)$ that connect to $\partial B_s(0)$ using the edges already revealed. Mark each site with this property, excluding the four corners.

\begin{lemma}[Connections from a boundary interval]\label{lem:ord-boundary-interval}
One can choose $A_{\rm u}$ depending only on $K,g$ so that for all $T\ge T_{\rm ct}(s)$, any interval $W$ of $\alpha$ consecutive sites on a side of $\partial B_j(0)$ excluding the corners satisfies
\begin{equation}\label{eq:ord-contacts}
 \PP(W\text{ contains no marked site})\le Ce^{-c\alpha},\qquad 1\le\alpha\le s.
\end{equation}
The constants are uniform in $j,s,\Pi$.
\end{lemma}

\begin{proof}
Rotate the square so that the chosen side faces up and measure height from this side. We first look for paths starting at height $d_0=2r_{\rm st}+2$. We then connect these paths to open time lines at height zero.

Use $W$ also for the horizontal coordinates of its sites. For $x\in W$ put
\[
 I_x=\{t\in\Z_T:((x,d_0),t)\leftrightarrow\text{height }d_0+s
              \text{ by a path at heights }\ge d_0\}.
\]
We claim that
\begin{equation}\label{eq:ord-contact-window}
 \PP(I_x=\varnothing\text{ for all }x\in W)\leq e^{-\tau\alpha/10}.
\end{equation}
For a crossing of height $s$, take $a=\alpha$ in Lemma~\ref{lem:interval} with
\begin{gather*}
 y_0=p=r_{\rm st}+1,\qquad q=p+s,\qquad h=q+r_{\rm st}+1,\qquad H_1=y_0+h+r_{\rm st}+1,\\
 x_0=1,\qquad N_1=n+2,\qquad n+1=\max\{s,\lceil16v(h+1+r_{\rm st})/\tau\rceil\}.
\end{gather*}
These choices satisfy the margins and width conditions of Lemma~\ref{lem:ord-surface}. For $T\ge T_*$, Lemma~\ref{lem:interval} gives an interval $W'$ of length $\alpha$ on the row at height $y_0+p=d_0$ with
\[
 \phi_T^{\Lambda,v}(\mathcal D_{W'})\le e^{-\tau\alpha/10}.
\]
Translate the rectangle horizontally so that $W'$ lies above $W$. The translated rectangle starts at height zero and lies in the revealed region, even if it extends past a corner. Its dimensions satisfy
\[
 n+2\le C(K,g)s,\qquad H_1\le C(K,g)s .
\]
Choose $A_{\rm u}$ large enough to contain every such translate in $B_{A_{\rm u}s}(0)$. Any crossing starting in $W'$ makes some $I_x$ nonempty. By~\ref{ord:identifications} and~\ref{fk:mono}, the probability of no such crossing is at most its free probability at $v<K$. This proves~\eqref{eq:ord-contact-window}.

We next show that many $I_x$ are nonempty. For $U\subseteq W$ close all spatial edges incident to the lines at $(x,d_0)$ for $x\in U$. This decreasing event $\mathcal Z_U$ closes at most $4T|U|$ edges, so
\[
 \PP(\mathcal Z_U)\ge e^{-8K|U|}.
\]
On $\mathcal Z_U$ the sets $I_x$ for $x\in U$ are empty. By positive association of decreasing events and~\eqref{eq:ord-contact-window},
\[
 e^{-8K|U|}\PP(I_x=\varnothing\text{ for }x\in W\setminus U)
 \le\PP(I_x=\varnothing\text{ for all }x\in W)\le e^{-\tau\alpha/10}.
\]
For $0<\epsilon<1/2$, the number of sets of size at most $\epsilon\alpha$ is bounded by $e^{\alpha h_2(\epsilon)}$, where $h_2(t)=-t\log t-(1-t)\log(1-t)$. Indeed, under independent Bernoulli$(\epsilon)$ sampling, each such set has probability at least $e^{-\alpha h_2(\epsilon)}$. Therefore
\[
 \PP\big(\#\{x:I_x\ne\varnothing\}\le\epsilon\alpha\big)
 \le \exp\!\big[\alpha(h_2(\epsilon)+8K\epsilon-\tau/10)\big].
\]
Choose $\epsilon$ small enough to make the exponent negative.

A nonempty $I_x$ may contain very few times. If $0<|I_x|<\delta T$ with $0<\delta<1$, the temporal component of any $t\in I_x$ lies in $I_x$. Its endpoints give two closed temporal edges at cyclic separation at most $\lceil\delta T\rceil$. Conditional on all edges off this line, the probability of such a pair is at most
\[
 T\lceil\delta T\rceil(1-e^{-2g/T})^2\le4g^2(\delta+T^{-1}).
\]
For $T\ge1/\delta$ we can bound the joint probability of these pairs by conditioning on successive time lines. Summing over subsets of $W$ gives
\[
 \PP\big(\#\{x:0<|I_x|<\delta T\}\ge\epsilon\alpha/2\big)
 \le 2^\alpha(8g^2\delta)^{\epsilon\alpha/2}.
\]
Take $\delta$ small enough that $2(8g^2\delta)^{\epsilon/2}<1$. Combining both bounds gives
\[
 \PP\big(\#\{x:|I_x|\ge\delta T\}<\epsilon\alpha/2\big)\le C_\star e^{-c_\star\alpha}.
\]

Now condition only on the edges with both endpoints at heights at least $d_0$. These determine all $I_x$. For each $x$ with $|I_x|\ge\delta T$, require open time lines at heights $0,\ldots,d_0-1$ above $x$ and bridges between successive lines. Require the last bridge to height $d_0$ at a time in $I_x$.

These requirements connect the original site to height $d_0+s$ and hence to $\partial B_s(0)$. By~\eqref{eq:ord-entry-times}, their conditional probability given the other edges is at least
\[
 \eta_0=e^{-2gd_0}(1-e^{-K})^{d_0}\delta .
\]
Different $x$ use disjoint sets of edges. Successive conditioning gives
\[
 \PP(W\text{ contains no marked site})
 \le C_\star e^{-c_\star\alpha}+(1-\eta_0)^{\epsilon\alpha/2}.
\]
This proves~\eqref{eq:ord-contacts} with $T_{\rm ct}(s)=\max(T_*,\lceil1/\delta\rceil)$, uniformly in $\Pi$.
\end{proof}

Two marked sites can be close on $\partial B_j(0)$ and still belong to different clusters. To connect them, we use the edges just inside the boundary. We allow arbitrary sets of arrival times because a cluster without a marked site may meet a time line only briefly.

\begin{lemma}[Connecting two sites inside the boundary]\label{lem:ord-connect-boundary}
For every $\zeta>0$ there are $\Delta,T_\zeta$ and $c_\zeta>0$ depending only on $\zeta,K,g$. Assume $j>2\Delta$, $T\ge T_\zeta$. Let $x,y$ be distinct noncorner sites of $\partial B_j(0)$ with shorter boundary arc of length $\ell<j$. Fix $\Theta_x,\Theta_y\subseteq\Z_T$ given $\mathcal H_j$.

There is a set $\mathcal S_{x,y}$ of unrevealed edges within distance $\ell+4\Delta$ of $x$, with both endpoints at radii greater than $j-\Delta$. Let $\mathcal J_{x,y}$ be the event of a connection from $\{x\}\times\Theta_x$ to $\{y\}\times\Theta_y$ using only these edges. Then
\begin{equation}\label{eq:ord-strip-join}
 \PP(\mathcal J_{x,y}\mid\omega\text{ off }\mathcal S_{x,y})
 \ge c_\zeta e^{-\zeta\ell}\,\frac{|\Theta_x|}{T}\frac{|\Theta_y|}{T}.
\end{equation}
\end{lemma}

\begin{proof}
We want a cost of at most $\zeta$ per lattice step in the exponent. First choose an integer $b$ with $e^{-\zeta b}<a_v^2/2$. Lemma~\ref{lem:ord-couplings}\ref{it:ord-floor} gives $H\ge b$ with free correlation at distance $b$ greater than $a_v^2/2$ at coupling $v$. By Lemma~\ref{lem:trotter-fk}\ref{it:B-tfk-conn} and~\ref{fk:mono}, for $T\ge T_\zeta$,
\[
 \phi_T^{B_H,K}\big((o_H,0)\leftrightarrow(o_H+be_1,0)\big)\ge e^{-\zeta b}.
\]
This bound holds for either coordinate direction and either orientation.

Put $h_0=H+2$ and $\Delta=3H+10$. Project the shorter arc onto $\partial B_{j-h_0}(0)$ by restricting each coordinate to $[-j+h_0,j-h_0]$. Each noncorner site has one inward bond. Require open copies of these bonds at times in $\Theta_x,\Theta_y$, respectively. Their individual lower bounds from~\eqref{eq:ord-entry-times} are
\[
 (1-e^{-K})|\Theta_x|/T,\qquad (1-e^{-K})|\Theta_y|/T .
\]
From each inward neighbor, a path of at most $2h_0$ steps reaches the projection while staying at radii between $j-h_0$ and $j-1$. Require open time lines and a bridge on each step to reach the projection at time zero.

Since $\ell<j$, the projected arc has at most two straight pieces. Split each into steps of length $b$ and a remainder of length less than $b$. For each full step use the connection at time zero in the box of radius $H$ about its starting point. All these boxes satisfy
\[
 j-\Delta<j-h_0-H\le |z|_\infty\le j-h_0+H<j
 \qquad\text{for each site }z\text{ in a box}.
\]
Use open time lines and bridges on the two remainders. The two remainders and the paths to the projections have total length at most $2b+4h_0$.

Take $\mathcal S_{x,y}$ to be the union of the edges used in these requirements, including all edges inside the boxes. It has the stated support since the arc has length at most $\ell$ and each box extends at most $H$ from its center.

Conditional on the other edges,~\ref{ord:identifications} bounds each box connection below by its free probability. All requirements are increasing, so FKG bounds their intersection below by the product. The bounded lengths contribute a positive constant, and the full steps contribute at least
\[
 (e^{-\zeta b})^{\lfloor\ell/b\rfloor}\ge e^{-\zeta\ell}.
\]
Multiplying by the two inward bond probabilities proves~\eqref{eq:ord-strip-join}.
\end{proof}

We now count the clusters that remain distinct down to radius $j-\Delta$. We choose $\alpha$ large enough to find marked sites and $\zeta$ small enough to connect consecutive ones.

With $c$ from~\eqref{eq:ord-contacts}, fix
\[
 c\kappa\ge5,\qquad \alpha=\lceil\kappa\log s\rceil,\qquad 0<2\zeta\kappa<1/4 .
\]
Take $\Delta$ from Lemma~\ref{lem:ord-connect-boundary}. Let $G_j$ require a marked site in every interval of $\alpha$ consecutive sites along each side of $\partial B_j(0)$, excluding the corners. For large $s$, $\alpha\le s$, $2\alpha+2<j$ and $j>2\Delta$.

\begin{lemma}[Decrease in the number of clusters]\label{lem:ord-cluster-decrease}
For sufficiently large $s$, $T\ge T_\zeta$ and $s/2<j-\Delta<j\le3s/4$, on $G_j$ we have
\begin{equation}\label{eq:ord-cluster-decrease}
 \EE\!\left[(N_{j-\Delta}-1)_+\mid\mathcal H_j\right]
 \leq (1-s^{-1/2})(N_j-1)_+ .
\end{equation}
\end{lemma}

\begin{proof}
Each cluster counted by $N_{j-\Delta}$ contains one counted by $N_j$. Indeed, take the part of a path to $\partial B_s(0)$ after its last visit to $\partial B_j(0)$. Distinct clusters at $j-\Delta$ contain disjoint sets of clusters at $j$.

Condition on $\mathcal H_j$ and assume $G_j$. We will specify $N_j-1$ events. Each has probability at least $s^{-1/2}$. If $k$ occur, at most $N_j-k$ clusters can still be counted at radius $j-\Delta$.

\smallskip\noindent\emph{Clusters containing marked sites.}
Consecutive marked sites in cyclic order along the boundary have distance at most $2\alpha+2$, including at corners. Joining the clusters of consecutive sites gives a connected graph. Take a spanning tree on its $m_j$ vertices.

For each of the $m_j-1$ tree edges, choose the two corresponding marked sites. Their entire time lines are open. With $\Theta_x=\Theta_y=\Z_T$,~\eqref{eq:ord-strip-join} gives
\[
 \PP(\mathcal J_{x,y}\mid\mathcal H_j)\ge c_\zeta e^{-\zeta(2\alpha+2)}\ge s^{-1/2}
\]
for large $s$, since $2\zeta\kappa<1/4$.

\smallskip\noindent\emph{Clusters without a marked site.}
For each remaining cluster $\mathcal C$ counted by $N_j$, record the times it visits noncorner sites $x$ of $\partial B_j(0)$,
\[
 \Theta_x(\mathcal C)=\{t:(x,t)\in\mathcal C\},\qquad
 V(\mathcal C)=\sum_x|\Theta_x(\mathcal C)|/T .
\]
If $V(\mathcal C)<1$, require all inward bonds at these times to be closed. Corners have no inward bond. Thus $\mathcal C$ cannot reach $\partial B_{j-\Delta}(0)$ on this event, whose conditional probability is at least
\[
 \prod_x e^{-2K|\Theta_x(\mathcal C)|/T}=e^{-2KV(\mathcal C)}\ge e^{-2K}\ge s^{-1/2}
\]
for all sufficiently large $s$.

If $V(\mathcal C)\ge1$, we instead connect $\mathcal C$ to a cluster containing a marked site. For each $x$ with $\Theta_x(\mathcal C)\ne\varnothing$, choose a marked site $y$ at boundary distance at most $2\alpha+2$. Its time line belongs to a different cluster. By~\eqref{eq:ord-strip-join},
\[
 \PP(\mathcal J_{x,y}\mid\omega\text{ off }\mathcal S_{x,y})
 \ge c_\zeta e^{-\zeta(2\alpha+2)}|\Theta_x(\mathcal C)|/T.
\]
We need several disjoint sets $\mathcal S_{x,y}$ when the visits are spread over many $x$. Each set is supported within distance $2\alpha+2+4\Delta$ of $x$. Partition the sites by their coordinates modulo $2(2\alpha+2+4\Delta)+1$. Within each class the supports are disjoint.

There are at most $C_{\rm col}(1+\alpha+\Delta)^2$ classes, so one class $U$ satisfies
\[
 \sum_{x\in U}\frac{|\Theta_x(\mathcal C)|}{T}
 \ge\frac{V(\mathcal C)}{C_{\rm col}(1+\alpha+\Delta)^2}.
\]
Require at least one connection for that class. By successive conditioning on the disjoint sets of edges, its conditional probability is at least
\[
 1-\exp\!\left(-\frac{c_\zeta e^{-\zeta(2\alpha+2)}V(\mathcal C)}
                         {C_{\rm col}(1+\alpha+\Delta)^2}\right)
 \ge 1-\exp\!\left(-\frac{c's^{-1/4}}{(1+\log s)^2}\right)\ge s^{-1/2}
\]
for sufficiently large $s$. Here we used $V(\mathcal C)\ge1$ and $2\zeta\kappa<1/4$.

\smallskip\noindent\emph{Counting the mergers.}
There are $(m_j-1)+(N_j-m_j)=N_j-1$ events. Let $k$ count those that occur. The realized tree edges form a forest. For each other cluster that joins it, retain only one connection. Each such cluster adds one leaf, so each retained connection reduces the count by one.

Each cluster with $V(\mathcal C)<1$ whose inward bonds all stayed closed is isolated in the forest and cannot reach the next radius. Thus
\[
 N_{j-\Delta}\le N_j-k,\qquad
 \EE[k\mid\mathcal H_j]\ge s^{-1/2}(N_j-1).
\]
Since $k\le N_j-1$, linearity of conditional expectation gives
\[
 \EE[(N_{j-\Delta}-1)_+\mid\mathcal H_j]
 \le N_j-1-\EE[k\mid\mathcal H_j]\le (1-s^{-1/2})(N_j-1).
\]
This proves~\eqref{eq:ord-cluster-decrease} without assuming independence of the events.
\end{proof}

\begin{proof}[Proof of Lemma~\ref{lem:ord-unique}]
By~\eqref{eq:ord-TA-reduction} we need a radius with $\PP(N_j\ge2)\le C_{\rm u}s^{-3}$. Apply Lemma~\ref{lem:ord-cluster-decrease} at successive radii
\[
 j_i=\lfloor3s/4\rfloor-i\Delta,\qquad 0\le i\le m_s:=\lfloor s/(8\Delta)\rfloor .
\]
For large $s$ all these radii exceed $s/2$. Take $T\ge T_{\rm u}(s):=\max(T_{\rm ct}(s),T_\zeta)$. At each radius there are at most $8s$ boundary intervals to check. By~\eqref{eq:ord-contacts},
\begin{equation}\label{eq:ord-Gj}
 \PP\Bigl(\bigcup_{0\leq i\leq m_s}G_{j_i}^c\Bigr)\leq8s^2Ce^{-c\alpha}\leq8Cs^{-3}\qquad(T\geq T_{\rm ct}(s)).
\end{equation}
Each cluster counted at $j_0$ meets a temporal component on $\partial B_{j_0}(0)$. Each time line has at most one more component than closed temporal edges. Hence
\[
 \EE N_{j_0}\le8j_0\big(1+T(1-e^{-2g/T})\big)\le8j_0(1+2g).
\]
Since $\mathcal H_{j_i}$ includes all information revealed at the earlier radii, multiply~\eqref{eq:ord-cluster-decrease} by $\one_{\bigcap_{i'\le i}G_{j_{i'}}}$ and take expectations. Dropping $G_{j_i}$ on the right at each step gives
\[
 \EE\Bigl[(N_{j_{m_s}}-1)_+\one_{\bigcap_{i'<m_s}G_{j_{i'}}}\Bigr]\leq8j_0(1+2g)(1-s^{-1/2})^{m_s}.
\]
Combining this estimate with~\eqref{eq:ord-Gj} yields
\[
 \PP(N_{j_{m_s}}\geq2)
 \leq 8Cs^{-3}+8j_0(1+2g)(1-s^{-1/2})^{m_s}
 \leq C_{\rm u}s^{-3}
\]
for large $s$, since $(1-s^{-1/2})^{m_s}\le e^{-m_s/\sqrt{s}}$. All bounds are uniform in $\Pi$.
\end{proof}

\subsubsection{Extending a connection to a larger distance}
Local uniqueness lets us join a path from $(x,0)$ to distance $j$ to the longer path of Lemma~\ref{lem:ord-face}. Repeating this step doubles the distance each time.

Write $a_*=\max(A_{\rm u},A_{\rm f})$. For the boxes $B_R(x)$ used below we require
\[
 2R+2\le L,\qquad B_R(x)\subseteq\Lambda_L\quad\text{for free boundary conditions}.
\]
The induced spatial graph is then a copy of the square in $\Z^2$ under either boundary condition.

\begin{lemma}[Extension from radius $r$ to radius $\bar r$]\label{lem:ord-dyadic}
Let $\max(s_{\rm u},s_{\rm f})\le r<\bar r$ be integers. Suppose $B_{a_*\bar r}(x)$ satisfies the box conditions above. For both boundary conditions and all $T\ge T_1(r,\bar r)$,
\[
 \PP_T\bigl(A_r(x)\setminus A_{\bar r}(x)\bigm|\mathcal P\bigr)\leq\frac{2\bigl(C_{\rm u}+6C_{\rm f}/c_{\rm f}^3\bigr)}{r^3}.
\]
for every event $\mathcal P$ of positive probability determined by the exterior edges of $B_{a_*\bar r}(x)$.
\end{lemma}

\begin{proof}
For $r\le j<\bar r$, on $A_j(x)\cap\mathrm{LC}_j(x)$ we have two vertices within distance $j/2$ of $x$ connected to $\partial B_j(x)$. Unless $\mathrm{TA}_j(x)$ holds, they are connected to each other. Following the second path to distance $2j$ gives
\[
 A_j(x)\setminus A_{2j}(x)\subseteq\mathrm{TA}_j(x)\cup\mathrm{LC}_j(x)^c .
\]
Here $\mathrm{TA}_j(x)=\mathrm{TA}^{A_{\rm u}}_j(x)$. The event $\mathrm{LC}_j(x)$ is determined inside $B_{A_{\rm f}j}(x)$ since $A_{\rm f}\ge3$.

Condition on the exterior edges of $B_{A_{\rm u}j}(x)$. By~\ref{fk:D-dmp} they induce identifications on its boundary. Lemma~\ref{lem:ord-unique} is uniform in these identifications. For the decreasing event $\mathrm{LC}_j(x)^c$,~\ref{fk:D-dmp} gives an upper bound by the free law on $B_{A_{\rm f}j}(x)$. Combining these estimates with Lemma~\ref{lem:ord-face} gives
\[
 \PP_T(A_j(x)\setminus A_{2j}(x)\mid\mathcal P)
 \le C_{\rm u}j^{-3}+C_{\rm f}e^{-c_{\rm f}j}
 \le (C_{\rm u}+6C_{\rm f}c_{\rm f}^{-3})j^{-3}.
\]
Both boxes lie in $B_{a_*\bar r}(x)$. Take $T_1(r,\bar r)$ to be the maximum of $T_{\rm u}(j),T_{\rm f}(j)$ over $j=2^ir<\bar r$. Now use
\[
 A_r(x)\setminus A_{\bar r}(x)\subseteq\bigcup_{i:\,2^ir<\bar r}
 \big(A_{2^ir}(x)\setminus A_{2^{i+1}r}(x)\big),\qquad
 \sum_{i\ge0}(2^ir)^{-3}\le2r^{-3}.
\]
\end{proof}

\subsubsection{The majority signs of two neighboring blocks}\label{sec:ord-local}
We return to Proposition~\ref{prop:neighbor-signs}. For each edge $e=UU'$ of the block lattice, we seek an event $\mathcal G_e$ determined by the FK edges near $U,U'$ such that
\[
 \PP_T(\mathcal G_e^c\mid\text{exterior edges})\le q_{\rm g},\qquad
 \PP_T(M_e^c\mid\omega)\le\eta\quad(\omega\in\mathcal G_e),\qquad
 q_{\rm g}+\eta\le\varepsilon .
\]
The first bound will hold for every exterior configuration of positive probability. The second will use only the signs of small clusters inside the box.

Choose the separation parameter before fixing $\varepsilon$. With $a_*=\max(A_{\rm u},A_{\rm f})$ and the constants from Lemma~\ref{lem:ord-dyadic}, put
\[
 A_0=24a_*+4,\qquad C'=32\Bigl(C_{\rm u}+\frac{6C_{\rm f}}{c_{\rm f}^3}\Bigr).
\]
Given $\varepsilon\in(0,1)$, choose $r$, then take $R_r$ from Lemma~\ref{lem:ord-seed} and define $c_r$ by
\[
 r\ge\max(s_{\rm u},s_{\rm f}),\qquad \frac{C'}{mr^3}<\frac\varepsilon3,\qquad
 c_r=\frac{m}{40(2R_r+1)^2}.
\]
For block size $b_0\ge R_r$ we will obtain
\[
 q_{\rm g}=\frac{C_{\rm u}}{(6b_0)^3}+2e^{-c_rb_0^2}+\frac{C'}{mr^3},
 \qquad \eta=4\exp\!\left(-\frac{m^2b_0^2}{32(8r+1)^2}\right).
\]
Take $b_0$ large enough that $C_{\rm u}/(6b_0)^3+2e^{-c_rb_0^2}+\eta\le2\varepsilon/3$.

For $L\ge L_2=\max(32b_0,8(A_0b_0+1))$, use the block index $k(e)$ from Appendix~\ref{sec:ord-observable} to locate the box around $e$,
\[
 c_e=(o,o)+b_0 k(e),\qquad \mathcal D_e=B_{A_0b_0}(c_e).
\]
All sites in $U\cup U'$ are within $2b_0$ of $c_e$. The box stays inside the lattice because $o>A_0b_0$ and $L/2+A_0b_0<L$. The definition of $A_0$ gives
\[
 B_{6A_{\rm u}b_0}(c_e)\subseteq\mathcal D_e,\qquad
 B_{12a_*b_0}(x)\cup B_{R_r}(x)\subseteq\mathcal D_e\quad(x\in U\cup U').
\]
These boxes satisfy the conditions of Lemma~\ref{lem:ord-dyadic}. For $A_0$-separated edges the corners satisfy
\[
 |c_e-c_{e'}|_\infty\ge(2A_0+3)b_0>2A_0b_0
 \quad\Longrightarrow\quad \mathcal D_e\cap\mathcal D_{e'}=\varnothing .
\]

Recall that $A_j(x)$ requires a path from $(x,0)$ to distance $j$. Define $\mathcal G_e$ by the following three conditions, with the counts required for each $D\in\{U,U'\}$.
\begin{enumerate}[label=\textup{(G\arabic*)}]
\item\label{it:ord-G1} All vertices above $B_{3b_0}(c_e)$ that reach $\partial B_{6b_0}(c_e)$ inside $B_{6b_0}(c_e)$ are connected to each other inside $\mathcal D_e$.
\item\label{it:ord-G2} At least $mb_0^2/2$ sites $x\in D$ satisfy $A_r(x)$.
\item\label{it:ord-G3} At most $mb_0^2/8$ sites $x\in D$ satisfy $A_r(x)\setminus A_{12b_0}(x)$.
\end{enumerate}
These conditions depend only on the edges inside $\mathcal D_e$. We first show how they determine the majority signs.

Call an FK cluster small if its spatial diameter is less than $2r$, and large otherwise. Recall that $n_{\mathcal C}(D)$ counts sites $x\in D$ with $(x,0)\in\mathcal C$.

\begin{lemma}[A common cluster in the two blocks]\label{lem:ord-occupancy}
On $\mathcal G_e$ some large cluster $\mathcal W$ satisfies, for both $D=U,U'$,
\[
 n_{\mathcal W}(D)\ge\tfrac38mb_0^2,\qquad
 \sum_{\substack{\mathcal C\ne\mathcal W\\\mathcal C\text{ large}}}n_{\mathcal C}(D)\le\tfrac18mb_0^2.
\]
Every small cluster meeting $D\times\{0\}$ lies in $\mathcal D_e\times\Z_T$ and satisfies $n_{\mathcal C}(D)\le(8r+1)^2$.
\end{lemma}

\begin{proof}
By~\ref{it:ord-G2} and~\ref{it:ord-G3}, in each block
\[
 \#\{x\in D:A_{12b_0}(x)\}\ge\tfrac12mb_0^2-\tfrac18mb_0^2=\tfrac38mb_0^2.
\]
A path contributing to this count starts within $2b_0$ of $c_e$ and reaches distance at least $12b_0-2b_0$ from $c_e$. Thus it meets $\partial B_{6b_0}(c_e)$. By~\ref{it:ord-G1} the counted vertices in both blocks belong to one cluster $\mathcal W$ of diameter at least $12b_0$.

For $x\in D$ in any other large cluster, the diameter bound and the triangle inequality give a vertex at distance at least $r$ from $x$. Thus
\[
 (x,0)\in\mathcal C\ne\mathcal W,\quad\diam_{\rm spatial}(\mathcal C)\ge2r
 \quad\Longrightarrow\quad A_r(x)\setminus A_{12b_0}(x).
\]
Condition~\ref{it:ord-G3} bounds the number of these sites. Finally, a small cluster through $(x,0)$ projects into $B_{2r}(x)\subseteq\mathcal D_e$, which contains $(4r+1)^2\le(8r+1)^2$ sites.
\end{proof}

The common cluster contributes more spins to each block than all other large clusters combined. We now bound the probability that the small clusters change either majority.

\begin{lemma}[Contribution of the small clusters]\label{lem:ord-signs}
For $e=UU'$ put
\[
 X_D=\sum_{\mathcal C\text{ small}} S_{\mathcal C}\,n_{\mathcal C}(D),\qquad
 H_e=\{\max(|X_U|,|X_{U'}|)\ge mb_0^2/4\}.
\]
Then $M_e^c\cap\mathcal G_e\subseteq H_e$ and $\PP_T(H_e\mid\omega)\le\eta$ for every $\omega\in\mathcal G_e$.
\end{lemma}

\begin{proof}
Fix $\omega\in\mathcal G_e$. For $D=U,U'$, Lemma~\ref{lem:ord-occupancy} gives
\[
 S_{\mathcal W}\sum_{x\in D}\sigma_{x,0}
 \ge n_{\mathcal W}(D)-\sum_{\substack{\mathcal C\ne\mathcal W\\\mathcal C\text{ large}}} n_{\mathcal C}(D)-|X_D|
 \ge\tfrac14mb_0^2-|X_D|.
\]
Off $H_e$ both majorities therefore equal $S_{\mathcal W}$. Conditional on $\omega$, the signs in $X_D$ are independent and uniform, and
\[
 \sum_{\mathcal C\text{ small}}n_{\mathcal C}(D)^2\le(8r+1)^2\sum_{\mathcal C}n_{\mathcal C}(D)=(8r+1)^2b_0^2.
\]
By Hoeffding's inequality~\cite{Hoeffding1963},
\[
 \PP_T(|X_D|\ge mb_0^2/4\mid\omega)
 \le 2\exp\!\left(-\frac{(mb_0^2/4)^2}{2(8r+1)^2b_0^2}\right)=\eta/2.
\]
Sum over the two blocks.
\end{proof}

It remains to estimate how often the three FK conditions fail. We keep the exterior edges arbitrary so the same bound will apply after conditioning on the other boxes.

\begin{lemma}[Conditional probability of $\mathcal G_e^c$]\label{lem:ord-onebox}
There exists $T_2=T_2(K,g,\varepsilon)$ such that for all $T\ge T_2$, $L\ge L_2$, both boundary conditions and every block edge $e$,
\[
 \PP_T(\mathcal G_e^c\mid\mathcal P)\le q_{\rm g}
\]
for any event $\mathcal P$ of positive probability determined by the exterior edges of $\mathcal D_e$.
\end{lemma}

\begin{proof}
Take
\[
 T_2=\max\{T_{\rm seed}(r),T_{\rm u}(6b_0),T_1(r,12b_0)\}.
\]
For~\ref{it:ord-G1}, a failure implies $\mathrm{TA}_{6b_0}(c_e)$ because $B_{6A_{\rm u}b_0}(c_e)\subseteq\mathcal D_e$. Condition on the exterior of this smaller box. By~\ref{fk:D-dmp} and Lemma~\ref{lem:ord-unique}, uniformly in the induced identifications,
\[
 \PP_T(\text{\ref{it:ord-G1} fails}\mid\mathcal P)
 \le\PP_T(\mathrm{TA}_{6b_0}(c_e)\mid\mathcal P)\le C_{\rm u}(6b_0)^{-3}.
\]

For~\ref{it:ord-G2}, fix $D=U$ or $U'$. Partition its sites by their coordinates modulo $2R_r+1$ into $\nu_r\le(2R_r+1)^2$ classes. Within a class the boxes $B_{R_r}(x)$ are disjoint. For any subset $\mathcal T$ of one class, successive conditioning,~\ref{fk:D-dmp} and Lemma~\ref{lem:ord-seed} give
\[
 \PP_T\Bigl(\bigcap_{x\in\mathcal T}A_r(x)^c\Bigm|\mathcal P\Bigr)\leq\bigl(1-\tfrac34m\bigr)^{|\mathcal T|}.
\]
The use of the free law here is valid because $A_r(x)^c$ is decreasing. For class $i$ let $n_i$ be its size and $X_i$ the number of sites satisfying $A_r(x)$. Expand
\[
 e^{-X_i/4}=\prod_{x\text{ in class }i}\big(e^{-1/4}+(1-e^{-1/4})\one_{A_r(x)^c}\big).
\]
The subset bound and $1-e^{-1/4}\ge1/5$ give
\[
 \EE_T\bigl[e^{-X_i/4}\bigm|\mathcal P\bigr]\leq\bigl(1-\tfrac34m(1-e^{-1/4})\bigr)^{n_i}\leq e^{-3mn_i/20}.
\]
For $X=\sum_i X_i$, H\"older's inequality gives
\[
 \EE_T[e^{-X/(4\nu_r)}\mid\mathcal P]
 \le\prod_i\EE_T[e^{-X_i/4}\mid\mathcal P]^{1/\nu_r}
 \le e^{-3mb_0^2/(20\nu_r)}.
\]
Thus by Markov's inequality
\[
 \PP_T(X\le mb_0^2/2\mid\mathcal P)
 \le e^{mb_0^2/(8\nu_r)-3mb_0^2/(20\nu_r)}
 =e^{-mb_0^2/(40\nu_r)}\le e^{-c_rb_0^2}.
\]

For~\ref{it:ord-G3}, apply Lemma~\ref{lem:ord-dyadic} with $\bar r=12b_0$ to each $x\in D$. Since $B_{12a_*b_0}(x)\subseteq\mathcal D_e$,
\[
 \PP_T(A_r(x)\setminus A_{12b_0}(x)\mid\mathcal P)
 \le\frac{2(C_{\rm u}+6C_{\rm f}c_{\rm f}^{-3})}{r^3}.
\]
Summing over $D$ and using Markov's inequality gives
\[
 \PP_T(\text{\ref{it:ord-G3} fails in }D\mid\mathcal P)
 \le\frac{8}{mb_0^2}\,\frac{2b_0^2(C_{\rm u}+6C_{\rm f}c_{\rm f}^{-3})}{r^3}
 =\frac{C'}{2mr^3}.
\]
Counting~\ref{it:ord-G1} once and the other two conditions for each block gives
\[
 \PP_T(\mathcal G_e^c\mid\mathcal P)
 \le\frac{C_{\rm u}}{(6b_0)^3}+2e^{-c_rb_0^2}+\frac{C'}{mr^3}=q_{\rm g}.
\]
\end{proof}

For separated edges we average the signs first, then condition on the exterior of each box in turn.

\begin{lemma}[Joint bound for separated block edges]\label{lem:ord-product}
For every $A_0$-separated set $S$, both boundary conditions, $L\ge L_2$ and $T\ge T_2$,
\[
 \PP_T\Big(\bigcap_{e\in S}M_e^c\Big)\le(q_{\rm g}+\eta)^{|S|}.
\]
\end{lemma}

\begin{proof}
For $\omega\in\mathcal G_e$, Lemmas~\ref{lem:ord-occupancy} and~\ref{lem:ord-signs} give $M_e^c\subseteq H_e$ and $\PP_T(H_e\mid\omega)\le\eta$. These $H_e$ use signs of small clusters in disjoint boxes $\mathcal D_e$. Conditional independence of the signs gives
\[
 \PP_T\Bigl(\bigcap_{e\in S}M_e^c\Bigr)\leq\EE_T\Bigl[\prod_{e\in S}\bigl(\one_{\mathcal G_e^c}+\eta\bigr)\Bigr]=\sum_{S'\subseteq S}\eta^{|S\setminus S'|}\,\PP_T\Bigl(\bigcap_{e\in S'}\mathcal G_e^c\Bigr).
\]

For nonempty $S'\subseteq S$ and $e\in S'$, all other events $\mathcal G_{e'}^c$ in this intersection are determined outside $\mathcal D_e$. By Lemma~\ref{lem:ord-onebox},
\[
 \PP_T\Big(\bigcap_{e'\in S'}\mathcal G_{e'}^c\Big)
 \le q_{\rm g}\,\PP_T\Big(\bigcap_{e'\in S'\setminus\{e\}}\mathcal G_{e'}^c\Big)
 \le q_{\rm g}^{|S'|},
\]
by induction from $S'=\varnothing$. Substituting in the sum gives $(q_{\rm g}+\eta)^{|S|}$ by the binomial theorem.
\end{proof}

\begin{proof}[Proof of Proposition~\ref{prop:neighbor-signs}]
By the choice of $r,b_0$ in Appendix~\ref{sec:ord-local}, $q_{\rm g}+\eta\le\varepsilon$. Lemma~\ref{lem:ord-product} gives the first bound with $T_0=T_2$. At fixed $L$ the event depends only on the time-zero spins, so Lemma~\ref{lem:trotter-fk}\ref{it:B-tfk-law} gives
\[
 \pi\Big(\bigcap_{e\in S}M_e^c\Big)=\lim_{T\to\infty}\PP_T\Big(\bigcap_{e\in S}M_e^c\Big)\le\varepsilon^{|S|}.
\]
\end{proof}

\section*{Statements and Declarations}
\paragraph*{Competing interests}
The authors declare no competing interests.

\paragraph*{Data availability}
No datasets were generated or analyzed in this study.

\paragraph*{Funding}
The work of Z.D. is supported by the National Science Foundation under Grant No.~CDS\&E-2552598.
The work of J.L. is supported in part by the National Science Foundation via award DMS-2309378.

\end{document}